\documentclass[a4paper,11pt]{article}
\usepackage{jheppub}   %
\usepackage{amsthm}
\usepackage{booktabs,enumitem,longtable}
\usepackage{tikz}
\usetikzlibrary{arrows.meta}
\newtheorem{theorem}{Theorem}[section]
\newtheorem{proposition}[theorem]{Proposition}
\newtheorem{lemma}[theorem]{Lemma}
\newtheorem{corollary}[theorem]{Corollary}
\theoremstyle{definition}
\newtheorem{definition}[theorem]{Definition}

\theoremstyle{remark}
\newtheorem{remark}[theorem]{Remark}
\newtheorem{example}[theorem]{Example}

\newcommand{\C}{\mathbb{C}}
\newcommand{\Z}{\mathbb{Z}}
\newcommand{\R}{\mathbb{R}}
\newcommand{\cH}{\mathcal{H}}
\newcommand{\cC}{\mathcal{C}}
\newcommand{\cF}{\mathfrak{F}}
\newcommand{\Sym}{\operatorname{Sym}}
\newcommand{\Var}{\operatorname{Var}}
\newcommand{\Cov}{\operatorname{Cov}}
\newcommand{\tr}{\operatorname{tr}}
\newcommand{\Inv}{\operatorname{Inv}}
\newcommand{\hA}{\hat{A}}
\newcommand{\dP}{\mathrm{dP}}
\newcommand{\gA}{\mathsf{A}}
\newcommand{\gB}{\mathsf{B}}
\newcommand{\gC}{\mathsf{C}}
\newcommand{\fq}{\mathfrak{f}}   %
\newcommand{\dfc}{\varsigma}
\newcommand{\Sgen}{S_{\mathrm{gen}}}   %

\title{Quantum Error Correction in Quiver Gauge Theories}

\author{Mark Raugas}
\affiliation{Institute for Quantum Science, Pacific Northwest National Laboratory,\\1100 Dexter Ave N, Seattle, WA 98109, U.S.A.}
\emailAdd{raugas@pnnl.gov}

\abstract{
Motivated by recent work relating
non-stabilizerness (``magic'') to back-reaction in holographic codes, we ask
what happens in a skewed stabilizer code when its skew, the small rotation that gives it magic, is gauged.
The skew is absorbed into a Gauss constraint, and a non-abelian constraint
supplies the area operator of tensor networks with bulk gauge symmetry. We consider quiver gauge theories of
D3-branes at Calabi--Yau singularities, where the Gauss law and the F-term
conditions select the protected chiral operators, and we take the space they
span as a code, defined for every quiver gauge theory. The simplest codes with a non-abelian constraint are spaces of
intertwiners: exact codes with a logical area operator. At rank two,
quiver code states are superpositions of spin networks. We define non-local magic without a Pauli group as the tripartite
part $\mathfrak m$ of the skew. The proto-area depends on the logical entropy at second order in the skew; when the
skew leaves the supports of the reference state, this comes from sectors that state does not occupy.
On the bonds of a tensor network, quiver cells give a
Ryu--Takayanagi formula whose state-dependent part sums the area operators of
the cut cells. An orbifold quiver taken as a lattice gives a radial
direction within one code, in which the skew of a region follows the number of its
plaquettes rather than its boundary, numerically.
Seiberg duality can change the
correctable errors and wall crossing changes the code. For $\C^3/\Z_3$ the Berry curvature of
the codes over the marginal deformation is given at leading order by a closed formula, has
Chern numbers independent of the rank and is not of $tt^*$ type.
In a skewed code the defect of the JLMS relation is the Bregman
divergence of minus the proto-area, and the response of the proto-area to a
skew differs in form and in order from the displacement of an extremal cut.
}


\begin{document}

\maketitle
\flushbottom

\section{Introduction and summary}

\subsection{Motivation}
In holography the map from bulk to boundary degrees of freedom is a quantum
error-correcting code~\cite{ADH}: a bulk operator can be reconstructed on any
boundary region whose entanglement wedge contains it, and the
Ryu--Takayanagi area~\cite{RT,FLM} is an operator in the centre of the
reconstructed algebra~\cite{Harlow}. In gravity this area depends on the
bulk state, through back-reaction on the geometry.
Exact holographic codes built from perfect or random stabilizer
tensors~\cite{HaPPY,HNQTWY} have area terms that are independent of the
bulk state. Cao showed that no stabilizer code supports a non-trivial area
operator~\cite{CaoArea}, and Cao et al.\ related non-local magic to the
non-flatness of the entanglement spectrum and to back-reaction~\cite{CaoMagical}.
Cao, Cheng, Karthikeyan, Li and Preskill~\cite{CCKLP} then considered ``skewed''
codes $V^{(\epsilon)}=e^{i\epsilon \mathcal X}V^{(0)}$ with $V^{(0)}$ an exact subsystem
code and $\mathcal X$ Hermitian with global support (skewed codes were introduced
in~\cite{CaoLackey}, see also~\cite{CPW}), and showed that a ``proto-area''
term responds to the bulk state, with strength governed by a tripartite
non-local magic of the Choi state. Witten~\cite{WittenEWR} showed that in
this framework, with an area of order $1/G$, the corrections to
entanglement-wedge reconstruction are exponentially small relative to those
of the area function, and noted that there is an area function but no area
operator.

The first question pursued here is what happens if the parameter $\epsilon$
is made dynamical and gauged, as one expects to be necessary for any
eventual diffeomorphism-invariant description. The answer is that the skew
is absorbed into a constraint: the code becomes the invariant subspace of a
Gauss law, and when the constraint is non-abelian the area operator, absent
from stabilizer codes, appears as the Casimir data of the representations
that cross a cut. Codes of this kind are already familiar from lattice
gauge theory and from the singlet sectors of matrix
models~\cite{DMMW,Milekhin,GaussLaw}, and the mechanism is that of
holographic tensor networks with bulk gauge symmetry, in which a
non-abelian gauge group yields the area operator
$\sum_\alpha P_\alpha\log d_\alpha$ in the centre of the gauge-invariant
algebra~\cite{DMW,QiGauge}; superpositions of spin networks carry one in
the same way~\cite{CLO}, and abelian gauging of a stabilizer code does
not~\cite{CaoArea}. %
The natural place to look for such codes in holography~\cite{Maldacena,GKP,WittenAdS,AGMOO} is the gauge theory
itself, and the gauge theories with the best understood duals beyond
$\mathcal N=4$ are those of D3-branes at Calabi--Yau
singularities~\cite{KW}. Their field content is a quiver, a directed graph
with a unitary gauge group at each node and a matrix of fields on each
arrow, and their interactions are fixed by a superpotential, a polynomial
in the matrices whose derivatives, the F-terms, vanish on supersymmetric
states (\S\ref{sec:bgquiver}). There the Gauss law is supplemented by the
F-term conditions, and the subspace they select together is the space of
protected chiral operators. This is the quiver code. Code subspaces around
half-BPS states of $\mathcal N=4$ have been considered in~\cite{BMcode};
here the code is the protected sector itself, selected by the Gauss law
and the F-terms, and we study what this constraint does to the skew, the
response of the proto-area and the error correction.

For quantum information these theories are a controlled laboratory: the
code is fixed by the theory, with no choice of encoding; its constraint is
non-abelian, so that an area operator is present from the start; and the
theories come in families, related by dualities and by exactly marginal
deformations, along which a code can be followed. For string theory the
language of codes gives the protected operators an operational content:
the gauge and F-term constraints play the part of the checks of a code,
the recovery of the logical state from part of the quiver is the analogue
of entanglement-wedge reconstruction, and spin networks, whose links carry
the quanta of area in loop quantum
gravity~\cite{RovelliSmolin}, are the simplest codes
of this kind (\S\ref{sec:singlet}). Once the code is an object of the gauge
theory, the structures of the gauge theory become questions about codes,
and these questions, more than the original one, are what most of the
paper is about.

\emph{What is protected, and against what?} The natural errors are the
loss of quanta and the erasure of the fields of some of the arrows. The
flavour symmetries act as superselection rules, and one may ask how far
they, and the supersymmetry, account for the correction of such
errors~\cite{BCCCZ}.

\emph{Is a duality an equivalence of codes?} Seiberg-dual
theories~\cite{SeibergDuality} have the same protected operators but
different elementary fields. The code as a space of protected operators is then the same; whether
the errors that it corrects are the same is a separate question, and they
are not always the same.

\emph{What happens along a family of theories?} A superconformal theory
usually lies in a continuous family, its conformal
manifold~\cite{LeighStrassler}. The codes then form a family too: their
dimension can jump where protected operators are lifted, and where it does
not they form a bundle whose connection transports logical states. The
Berry connection of states over a conformal manifold has been
studied~\cite{BNPberry} and its curvature has recently been proposed as a
probe of black-hole microstates~\cite{CCMP}; for four-dimensional
theories with four supercharges it is not known whether it obeys
equations of $tt^*$ type~\cite{NP}, and at weak coupling the code makes the
curvature computable.

\emph{How does protection depend on the supersymmetry?} It has been
suggested that more supercharges mean better protected logical information
and fewer logical operations~\cite{BCCCZ}. Orbifolds of $\mathcal N=4$ with
eight and with four supercharges, treated by one computation, allow this to
be examined.

\emph{What replaces magic?} These codes are built from identical bosons and
in general have no Pauli group, so that the stabilizer measures of
magic~\cite{CaoMagical} are not available, and functionals with the same
purpose have to be defined from the entanglement spectrum and the sector
structure alone. We define two kinds: the \emph{magic functionals} of the
entanglement spectrum and the sector (\S\ref{sec:magic}), and the tripartite
part $\mathfrak m$ of the skew, the form the tripartite non-local magic of~\cite{CCKLP} takes in
these codes (\S\ref{sec:tripartite}).

The settings are those of classical interest in AdS/CFT: the conifold, the
orbifold $\C^3/\Z_3$ (the cone over $\dP_0=\mathbb P^2$) and the cone over $\mathbb P^1\times\mathbb P^1$, with
the $\mathcal N=2$ quiver of $\C^2/\Z_2\times\C$ and the $\mathcal N=4$ theory
for comparison, and the orbifolds $\C^3/\Z_k$ and $\C^3/(\Z_k\times\Z_m)$, whose quivers form a ring and a torus. The paper gives a definition of an error-correcting code
for every quiver gauge theory, theorems on what it protects, and an answer
to each of the questions above: Seiberg duality changes the encoding and
with it, in general, the correctable errors; marginal deformations organize the codes
into bundles with walls, whose positions and Chern numbers we obtain for the
$\beta$-deformation of $\C^3/\Z_3$ at every rank $N\ge2$ ($N\ge3$ at level three), whose curvature is given by a closed formula, and whose
holonomy we compute numerically; over the gauge couplings of the
$\mathcal N=2$ quiver the curvature is given by the same operators that decide the
correction of errors; and protection depends on which deformations a theory
admits and not on the number of its supercharges alone. The computations
are at weak coupling and for operators of low dimension; the numerical
ones are mostly at small rank, and many of the exact results hold at every rank.

The original question is answered in part. The area operator of a quiver
code is the sum of $\log\dim R$ over the representations $R$ that cross a cut, and
at large occupation it responds to matter as an operator, linearly in the state. A
dependence of the proto-area on the entropy of the logical state, of the
form that~\cite{CCKLP} found, appears wherever the code is recoverable up
to a small skew, and we determine it at second order in the skew.
The dependence is their effect, with their coefficient, when the skew is Hermitian
and commutes with the reference state of the recovery, whatever the
spectrum of that state; numerically, this is the case for a cut through a link of
$\C^3/\Z_3$. For a cut through the colour indices, where the skew is of
order $n/N^3$ for $n$ strings at rank $N$, and for a cut of an orbifold quiver taken as a lattice,
where it depends inversely on the number of sites, the dependence looks the
same but, when there are few strings (closed paths of quanta, \S\ref{sec:ring}), has another origin: the
region tells the logical states apart by the weight they put in Schmidt levels, or in sectors of
the flux, where the reference state has none.

\subsection{Summary of results}
Numerical work was done mainly in
Python with NumPy and SciPy, in double precision unless stated, with ranks
and dimensions for the homology computed in exact arithmetic, over the
rationals or modulo primes as stated. The longest
rings at finite density, the Euler characteristics at $N=3$, level
four, the evolved logical qutrit at $N=4$ and the quench of eight strings on the ring were computed with ports of the same algorithms to Rust. The ports agree
with the Python code where both run, and they use the Rust Lamellar HPC
runtime~\cite{Lamellar} for runs distributed over processes and nodes.
Methods and checks are described where each
computation appears, and for the proto-area in
Appendix~\ref{app:numerics}. Where feasible, proofs of portions of the work and the exact coefficients behind several
numerical statements were also checked in the proof assistant Lean~4 with
its library Mathlib, about $3100$ theorems and lemmas in all, with the analytic facts
it lacks, such as the Hermite--Genocchi formula, and the physical
inputs stated in the text taken as hypotheses.\footnote{Theories that Mathlib lacks
were developed for these checks in a general form: the von Neumann entropy, partial trace
and purification of matrices, Klein's inequality and the relative entropy; the singular
value and Schmidt decompositions and Schatten norms, with the von Neumann trace and
H\"older inequalities; the derivative of $\operatorname{tr}f$ along a line for $C^1$
functions $f$, the logarithm of a matrix as a resolvent integral with its Fr\'echet
derivative, and Danskin's envelope theorem; the Haar probability measure of a compact
group, the twirl and the Reynolds operator, the first and second moments of the Haar
measure on the unitary group and the commutant of $U\otimes U$; the isotypic block
decomposition of a family of operators closed under adjoints; semistandard Young tableaux,
the branching rule and the bialternant and hook-content formulas for Schur polynomials;
the Fischer inner product on polynomials; and the bosonic Fock space truncated by total
occupation.}

The Lean checks accompany the paper as ancillary files; the code and the logs are
described in the data availability statement at the end of the paper. %

\paragraph{Quiver Codes} A quiver with superpotential $W$ and ranks $N$ at
its nodes is the field content of a gauge theory, each arrow a matrix of
chiral fields. Take one oscillator for each matrix entry of each arrow; the
states of a given occupation are the polynomials of that degree in the
entries, with the Fock inner product. The \emph{quiver code} is the
subspace of polynomials that are invariant under the gauge group and
orthogonal to all multiples of the F-terms $\partial W/\partial\phi_a$. It is
the space of gauge-invariant chiral operators that are not descendants at
leading order, realized as a subspace and not as a quotient. Gauge
invariance and the F-term conditions play the part of the checks, the
occupation and flavour charges that of a grading, and subsets of the arrows
that of the regions that may be lost. The code is the harmonic
space of a complex of which this is the part of degree zero; a working
definition is provided in \S\ref{sec:quiver} with a complete statement in
\S\ref{sec:plan}.

\paragraph{From the skew angle to a Gauss law
(\S\ref{sec:gauging}--\S\ref{sec:singlet}).} Promoting the skew angle to the
angle of a quantum reference frame returns a stabilizer code when the
generator is a single Pauli string and the unskewed code is a stabilizer
code, the magic residing in the state of the frame.  A collective abelian
charge can leave magic in the gauge-invariant state, whose
robustness of magic is exactly $9/8$ for four qubits. 

The smallest code with a non-abelian constraint, the singlet
of four qubits, which is the decoherence-free subspace
of~\cite{ZRnoiseless,LCW}, has non-commuting area operators (as
multipartite edge modes do~\cite{ASW}) and is an exact skew of a
$[[4,1,2]]$ code through the angle $\arccos(1/\sqrt3)$.  The stabilizer
R\'enyi entropy of its Choi state is given in closed form for every logical
basis, and lies between $\log(18/7)$ and $\log(18/5)$.

Spaces of
intertwiners are exact codes for every cut that divides their legs, with a logical area
operator, and for four legs no subspace is recoverable from either side.
For four spins $\tfrac12$ and a one-three spin cut, where the
recovered Choi state is a stabilizer state, we prove that at leading order,
for every deformation, the perturbative non-local magic of~\cite{CCKLP} is
four times the squared distance to the nearest exact code, and the response
of the proto-area is one third of it, as their Theorem~5.1 states.

For a six-leg code skewed by a
volume operator across the cut, the
proto-area depends on the logical spectrum through the function $f_2$
of~\cite{CCKLP}.  This has a small coefficient because only a sixth to three
tenths of the skew is its tripartite part $\mathfrak m$. The second-order theory then gives the
coefficient to $1\%$ at the smallest deformation and to $3\times10^{-4}$ extrapolated to zero deformation.
In units of $\mathfrak m$ the coefficient tends to the single-map value,
$1.31$ in a fit by $f_2$ over twelve qutrit spectra, when the deformation vanishes and then the spin grows. The function %
$f_2$ also fits, from spin about $4$, the response of a
code of coherent intertwiners whose logical variable is the shape of half
a polyhedron, with a skew that falls geometrically in the spin. There,
the coefficient per unit squared skew rises to $1.09$ near $j=6$ and then falls, with no limit in
sight at $j=30$, while in units of $\mathfrak m$ it stays at $1.13$ from
$j=6$, numerically for spins up to $30$.

We also find numerically that a relative twist of the two halves is recoverable from neither %
side. The area of a cut that crosses a given one is a function of the area of the given cut and
of the dihedral angle conjugate to it, by the classical three-term
recursion of $6j$ symbols~\cite[(34.5.11)]{DLMF} and its semiclassical
solution~\cite{SchultenGordon,BLS}, so that the skew
angle of a coherent intertwiner is the dihedral angle of the tetrahedron it
describes. %

\paragraph{The code and its area operator (\S\ref{sec:quiver}).} The
degree-zero code is a graded piece of the invariant functions on the
representations of the Jacobian algebra. Reduced states of gauge-invariant states have a block structure
that gives an entropy formula with an area operator
$\sum_v\log\dim R_{\alpha_v}$, which has an exact expansion in $1/N$. 
The block structure itself is that of any non-abelian Gauss
law~\cite{Donnelly,DMMW,DMW}. At level two (two quanta of each multiplet) the variance of the area is
of order $1/N^2$, exactly: $N^2\Var(\hA)$ tends to $72/19$ for the conifold, where
$\Var(\hA)=\tfrac{18}{19}\log^2\frac{N+1}{N-1}$, and to $272/83$ for $\C^3/\Z_3$.
Its coefficient is not fixed by the central charge $a$, as it would be for an
area: $a\Var(\hA)$ instead tends to $243/152$ and to $204/83$.

\paragraph{Proto-area and back-reaction (\S\ref{sec:response},
\S\ref{sec:network}, \S\ref{sec:lattice}).} In the frame of the nearest
exactly recoverable code, a code of logical dimension $d$ is an exact code with reference state
$\chi$ plus a skew of squared norm $d\,\epsilon^2$. For a reference state
that is not flat, this is not the frame of largest coherent information,
but in it the skew is well defined (Appendix~\ref{app:numerics}). At
second order, the dependence of the proto-area of~\cite{CCKLP} on the
logical spectrum is determined by where the skew lies.

If it is
Hermitian, within the supports of $\chi$, and commutes with
$\chi$ reduced to the region, the response (of the \emph{first kind}) is
$\frac{d^2}{d^2-1}\epsilon^2f_2$ for every spectrum of $\chi$, as we
prove in Corollary~\ref{cor:universal}. If it moves weight to sectors or
levels that $\chi$ does not occupy, the response (of the \emph{second
kind}) is different, which Proposition~\ref{prop:sector} proves.
For one map
it has a closed form, which $f_2$ fits with a coefficient between
$d^2/(d^2-1)$ and $\tfrac32$ times that (Proposition~\ref{prop:rank1}).

A skew between levels of unequal weight that no recovery removes responds
less at every logical spectrum, and never negatively, but the response falls only slowly with the ratio of the weights:
near the flat spectrum it is $0.95$, $0.60$ and $0.17$ of the full coefficient for level
ratios $2$, $10$ and $100$ as shown in Corollaries~\ref{cor:unequal} and~\ref{cor:between}.
When the skew
lies on the levels of $\chi$, the coefficient $b_2$ of $f_2$ lies between $\frac{d^2}{d^2-1}\mathfrak m$ and $\frac{d^2}{d^2-1}\epsilon^2$ at second order. The
general second-order formula (Propositions~\ref{prop:levels} and~\ref{prop:multimap}) reproduces
the measured response to a few per cent or better when the skew is small and
the reference levels lie well above it. It agrees with Theorem~4.5 of~\cite{CCKLP}, up to 
an additional correction that takes the form of a cross term between levels of unequal weight 
(\S\ref{sec:levels}). For a skew outside the supports of
the reference levels the proto-area has an exact form, whose terms of
fourth and sixth order we give in closed form
(Propositions~\ref{prop:fourth} and~\ref{prop:sixth}). 

On long rings with two
strings, those terms account for the remainder of the second-order formula.
On the lattice cuts with few strings, $\mathfrak m$ is nearly the
whole skew, numerically.
For a cut through a link of $\C^3/\Z_3$ at level two, the recoverable
algebras are trivial for $N\le5$, and the complement recovers a qutrit up to a small
skew. At each of the $43$ local maxima of the coherent information $I_c$ examined, for $N=2,\dots,5$, which
define such a qutrit, the response is, numerically, of the first kind, $b_2=\tfrac98\epsilon^2$
up to a correction of order $\epsilon^4$: the mechanism of~\cite{CCKLP},
with a reference state that is not flat. The skew itself depends on the
maximum, $\epsilon^2=3\times10^{-4}$ to $6\times10^{-3}$, and equals
$(\log3-I_c)/2$ to about one per cent (Proposition~\ref{prop:complement}). For the orbifold $\C^3/\Z_k$ taken as a lattice the %
code is recovered from the complement of a plaquette up to a skew $\epsilon^2\approx1.35/k$,
and for $\C^3/(\Z_k\times\Z_m)$, the triangular lattice on a torus, from
the complement of a triangle up to $\epsilon^2\approx0.62/(km)$; the skew, which is the same at $N=2$ and $3$ to two digits, numerically, and the
remainder of the second-order formula follow the number of plaquettes of
a region, not its boundary. Numerically, with two
strings, on rings to $k=1280$ and on tori to $32\times32$, the response is of the
second kind, with $b_2\to1.61\,\epsilon^2$ for one plaquette on the ring and $1.64\,\epsilon^2$ on the torus. With more strings the
part of the first kind is largest at three, $17\%$ in the dilute limit, and falls as $0.41/n$ on
the torus and $0.60/n$ on the ring for $n$ strings (exact codes with
three strings; for more, a model of a dilute gas, the limit at fixed $n$ of the
part of the exact code with at most one bound pair, whose expansion in $1/n$ we obtain
in closed form).

The code
states are then gauge-projected condensates~\eqref{eq:condensate}, one for each
brane, and at rank two superpositions of spin networks on the quiver. We
prove that such condensates lie in the code and that, for $n$ strings on a
torus with both sides longer than $n$ or a ring longer than $2n$, they
are a basis of it at every rank (Proposition~\ref{prop:condensate}). This form makes the
ring at finite density of strings computable by a transfer matrix. For $n$ strings
on a ring of length $k$ the logical states are free strings with and
without one bound pair when $n^2/k$ is below a tenth, and distributions
over the number of pairs above it. Numerically, for $k\le640$, the coefficient $b_2/\epsilon^2$ of the response falls smoothly with
the density $n/k$, from $1.5$ to about one at $0.3$ on rings of length up to $80$, and below one on longer ones, with the skew of
order $1/k$ and most of it outside the heavy levels (the Schmidt levels of large weight) of the reference
state throughout. From $k=80$ the fall is that of the regularized
$\mathfrak m_1$, the response staying near $1.4$--$1.5$ times $\mathfrak m_1$ up to $k=320$ at density $0.3$; on shorter
rings it is not.

When we cut through the colour indices, the
code is recovered from the complement of a small block up to a skew of
order $N^{-3}$ at two quanta, and the response is again mostly of the second kind.
For a block of one colour, the state of the block is obtained exactly at
any occupation (Proposition~\ref{prop:corner}): at occupation of order $N^2$,
diagrams that differ macroscopically have no coherence on the block, the
skew falls as $N^{-2}$, and the response is that of~\cite{CCKLP},
$b_2=\tfrac43\epsilon^2$, numerically to $N=128$.

We show that the low moments of a block are
fixed by invariance and thermal at leading order. Semiclassically, by sampling, a block
of size of order $N$ has an area of order $N^2$ that is nearly
independent of the diagram. At large occupation the area of a link cut
is proved to be $N^2$ times the logarithmic energy of the level density
of the Young diagram, and its change under added quanta is exact.
With one impurity of a second flavour the code is sector-adapted, each
code state lying in a single sector, which we prove, and, numerically, the impurity is
spread evenly over the links; with two the sectors mix at second order, at
a rate that falls as the inverse square of the separation of the levels,
with a constant fixed by the second row ($\tfrac23$ for a single box),
numerically for two rows.

Quiver cells on a HaPPY network give a
Ryu--Takayanagi formula~\cite{RT,FLM} whose state-dependent part is the sum over the
cut cells, which is proved for independent cells. When the flavour
symmetry of the network is gauged, we prove that the flux through a bond
is the charge beyond it.  In the Gaussian approximation, its vacuum weight is a heat kernel, the central
limit of $M$ independent charges, reached at the rate $1/M$ for sums
invariant under conjugation, and its parameter is fixed by the flavour
central charge
$t_b\approx55\,n_b/N^2$ for $\C^3/\Z_3$, with $n_b$ bonds per unit cutoff area.

The logical system that
remains is the choice of diagram. Tiles joined by colour links are shown to be equivalent to 
the quiver with the nodes identified. Numerically, a coupling on
the links removes the flux and the area operator of the cut, but not the
skew or the response.  We infer that at these occupations the response of the
proto-area is not carried by the area operator itself.

\paragraph{What is protected (\S\ref{sec:kl}).} On subcodes of fixed flavour
weight, the erasure of a singly occupied arrow between distinct nodes is exactly
correctable, for every quiver, as well as the loss or gain of one quantum when
the weight fixes the occupations and no arrow is a loop. On a conifold subcode
of level two the erasure of a colour row leaks $\log3/(N(N+1))+O(N^{-3})$.
We also show that when the
weight does not fix the occupations the loss of a quantum is correctable
if and only if the compressed number operators are scalar, when parallel arrows
carry distinct flavour charges (\S\ref{sec:dualweight}).  Errors 
that leave the gauge-invariant space reduce by Schur's lemma to
conditions on invariant operators. The loss of a whole side of a cut
reveals the sector.

\paragraph{Duality and BPS states (\S\ref{sec:fi}--\S\ref{sec:seiberg}).} Seiberg duality
in this context is a change of encoding and not an equivalence of codes. The two toric
phases of $\mathbb P^1\times\mathbb P^1$ have codes of the same dimension and
flavour content in every case computed, but only one corrects the loss of a single quantum,
because a meson of one phase is a pair of quanta of the other. For that
phase, the correction is proved at all ranks, and so is the failure of the
other for $N\ge2$: at level two its code contains a state with no quantum of a meson
arrow and a state with one (Proposition~\ref{prop:phaseII}).

For Kronecker quivers, where no mesons are created, we show that
the code, up to dualization, and the correction of losses are preserved, but
not the area operator. In the stable range, levels at most the smallest rank, the code in all degrees is the symmetric
algebra on cyclic homology and is invariant under mutation, given a graded
form of the Keller--Yang equivalence (Theorem~\ref{thm:stable}); beyond it
the two phases differ in higher degree in the three cases probed, by homology certified in exact
arithmetic or by exact Euler characteristics.

Fayet--Iliopoulos
parameters select baryonic sectors. At the flop wall of the conifold the code
dimension has a kink, in closed form for $N=1$ and in exact dimensions for $N=2$,
and at level two the area operator is exactly logical, for every $N\ge2$. For a general rank vector the codes are the sections of the powers of the
polarization on King's moduli space (the power is the level), and in two cases they count BPS states
(\S\ref{sec:vector}): for Kronecker quivers with $m$ arrows and rank vector $(1,k)$ the
level-one code is the halo Fock space $\Lambda^k\C^m$, of dimension equal to
the BPS index~\cite{Reineke,Denef,DGR}, with the area operator diagonal on it.
For the conifold with rank vector $(1,2)$ the code away from the wall has
one state for each baryon level and none with mesons.

\paragraph{Families of codes (\S\ref{sec:dp0}--\S\ref{sec:beta}).} For
$\C^3/\Z_3$ the free inner product is the two-point function at the free
point, and the code is the kernel of the one-loop dilatation operator.
Along the $\beta$-deformation $W_q$, with $q=1$ undeformed, the code at level two has dimension $14$ for
generic $q$ and jumps to $83$ where $q^3=1$, to $20$ where $q^3=-1$ and to
$57$ at $q=0$; we prove that this holds for every $N\ge2$ and that there
are no other jumps in the complex $q$-plane. The states protected only on a wall leave the homology together with
classes of higher degree, the Euler characteristic being constant, and
near $q=1$ they are lifted by a positive operator of order $|1-q|^2$, which
we obtain in closed form for every $N$; its smallest positive eigenvalue
grows as $2N/5$.

Elsewhere the codes form a bundle.  We show that, at leading order in the
coupling, its curvature is given by a closed formula and is that of the Chern connection of the
chiral-ring bundle. The
chiral primary of the marginal operator and one state of level two are exact coherent states of
spin $\frac12$ and spin one on the sphere of the coupling; the blocks of
rank one, two and four have first Chern numbers $-1$, $-6$ and $-17$ for
every $N\ge2$ ($N\ge3$ for the last), and that of rank two has holonomy
equal to all of $U(2)$, numerically for $N=2$ and $3$; at large
$N$ the curvature is additive over products, under a gap
assumption, with couplings of order $N^{-3}$.

The curvature is not of $tt^*$ form, for every $N\ge2$. At the next
order the code does not mix with gaugino bilinears; this is shown, given
the form of the Konishi anomaly. The dependence on the gauge coupling is
then reduced to a two-loop normalization, known for the operators of length two of the parent
$\beta$-deformed theory up to an overall constant and sign~\cite{PSZ}.  This can be 
interpeted as a
curvature along the gauge coupling at two loops for $q\ne1$ and $N\ge3$, absent at
$q=1$.

\paragraph{Supersymmetry (\S\ref{sec:susy}).} The protected fraction of the
invariants increases with the supersymmetry, $0.72$, $0.30$ and $0.11$ for
$\mathcal N=4$, $2$ and $1$ at level two and $N=2$. We show that on the marginal line of
the $\mathcal N=2$ quiver no state is lifted: the code at the coupling
ratio $\kappa$ is the code at $\kappa=1$ rescaled by
$\bar\kappa^{-N_{Z_1}}$, with $N_{Z_1}$ the number of quanta of one adjoint.
The curvature over the gauge
couplings is given by the compression and the leakage of the number
operators of the adjoints, which decide whether the
loss of an adjoint quantum is correctable. This loss is not recoverable in the sectors that
mix adjoints and bifundamentals. At tree level, the curvature on Coulomb branch operators
has the $tt^*$ form exactly, by an identity, and, numerically, on operators chiral only under
$\mathcal N=1$ it does not, a control for the result on $\C^3/\Z_3$. 
The mass deformation to $\mathcal N=2^*$ leaves
only the invariants of the vector-multiplet scalar, for every $N$ and cutoff in the degree.

\paragraph{Time dependence and extremal cuts (\S\ref{sec:dynamics}).} In a
skewed code the relative entropy of two logical states on a region exceeds
that of the recovered states by the JLMS defect. We prove that the defect is
the Bregman divergence of minus the proto-area
(Proposition~\ref{prop:jlmstbregman}). Numerically, on twenty codes, it is of
second order in the skew and its coefficient follows $b_2$ and not
$\mathfrak m$. For a qubit code that quantity is a direct sum of single maps, such as
the colour cut, it is in closed form at every order in the skew
(Proposition~\ref{prop:jlmstdirect}). For the ring it follows in closed
form from the exact form of the proto-area. States of $\C^3/\Z_3$ at level
two evolved off the kernel of the one-loop dilatation operator keep the exact
division of the entropy of a cut into an area term, a Shannon term and a bulk
term, and along the evolution of the link-cut qutrit the skew changes by a
factor of two to three while $b_2/\epsilon^2$ stays within about one per cent,
numerically for $N=2,3,4$. The response to a skew is not the displacement of
an extremal cut: the two differ in form and in order
(Proposition~\ref{prop:hessians}) and in a discrete family of cuts the
displacement term vanishes until two cuts tie
(Proposition~\ref{prop:qesdiscrete}). 

For a flat reference state
$\mathfrak m$ is, at second order, a quarter of the capacity of entanglement
that the skew creates (Proposition~\ref{prop:capacity}); for unequal levels it
is the second-order form of no functional
$\tr\sigma\,g(-\log\sigma-S(\sigma))$ of the modular spectrum
(Proposition~\ref{prop:mdynforms}). On random tensor networks with two
competing cuts and a quiver cell on every bond the proto-area of a logical
qutrit responds linearly to its entropy deficit, with the sign of the
displacement term, numerically for the cell of $\C^3/\Z_3$ at $N=2$; and up
to five strings released on the ring at $N=1$ entangle an interval with its
complement at the speed of a free string, numerically.

\paragraph{Magic and scaling (\S\ref{sec:magic}, \S\ref{sec:scaling}).} The
fidelity with any family of flat states is bounded by a function of the
Schmidt spectrum alone, which bounds non-local stabilizer-fidelity magic for every abelian Pauli
structure. This is the step of~\cite{VLH,Sierant} that uses flatness alone: for qubits and for qudits of prime dimension the bound is
attained, which is their closed form. %
Two magic functionals replace the stabilizer measures:
$\Lambda_\beta$, which penalizes non-flatness and fluctuation of the area,
and the additive $\Theta$, which measures indefiniteness of the sector. For
bosons, both are taken relative to a Gaussian reference. For $\C^3/\Z_3$ the
discrete symmetry group of order $27$ supplies a Pauli group on baryonic
orbits, to which $\Theta$ is related (\S\ref{sec:paulimagic}). A squeezed state
of the conifold code is solved exactly, with entropy, capacity and area
variance of order $N^2$.

\paragraph{Organization.} The notation is collected in \S\ref{sec:notation};
background on each subject is recalled at the start of the section that
uses it. Sections~\ref{sec:gauging}--\ref{sec:singlet} treat the gauged skew
angle and singlet codes; \S\ref{sec:quiver}--\S\ref{sec:magic} the quiver
code, the response of the proto-area (\S\ref{sec:response}), error
correction and magic; \S\ref{sec:network}--\S\ref{sec:scaling}
networks, the gauging of the flavour and colour symmetries, the quiver as
a lattice, large occupation, cuts through the colour indices, strings on
a lattice (\S\ref{sec:lattice}), and scaling; \S\ref{sec:fi}--\S\ref{sec:seiberg} baryonic sectors,
rank vectors and duality; \S\ref{sec:dp0}--\S\ref{sec:susy} the orbifold
theories, their marginal deformations and the comparison across
supersymmetry. Section~\ref{sec:plan} states the definition in full,
\S\ref{sec:dynamics} treats time dependence, extremal cuts and the JLMS relation, and
\S\ref{sec:physics} discusses the implications, the scope of the results
and the open problems. Appendix~\ref{app:dp} lists the del Pezzo data, Appendix~\ref{app:numerics} summarizes the numerical methods, and
Appendices~\ref{app:fourth}--\ref{app:dyn} contain the longer proofs.

\paragraph{Reading guide.} Readers from quantum information who are new to
quiver gauge theories can start from the background paragraphs at the head
of \S\ref{sec:quiver} and read \S\ref{sec:quiver}--\S\ref{sec:lattice} as
a unit; \S\ref{sec:fi}--\S\ref{sec:susy} use more of the gauge theory,
recall Seiberg duality, conformal manifolds and supersymmetry multiplets
where they enter, and can be read later. Readers from string theory will
find magic, skewed codes and the proto-area recalled in
\S\ref{sec:gauging}, the Knill--Laflamme condition at the head of
\S\ref{sec:quiver}, and spin networks at the head of \S\ref{sec:singlet}
and in Appendix~\ref{app:spinnet}; \S\ref{sec:fi}--\S\ref{sec:susy} use
mainly \S\ref{sec:quiver} and \S\ref{sec:kl}.

\subsection{Related work}\label{sec:related}
Singlet sectors of large-$N$ matrix models as codes were studied
in~\cite{Milekhin}, gauge theories with edge modes in holographic codes
in~\cite{DMMW}, random tensor networks with bulk gauge symmetry, whose
area operator is the $\log d_\alpha$ term used here, in~\cite{DMW,QiGauge},
and fixed-area states in~\cite{DHM,AR}; brane tilings, introduced
in~\cite{HananyKennaway,Tilings}, are
reviewed in~\cite{Yamazaki}. The closest work is the following.

\paragraph{Gauss-law codes.} Lacambra, Chatwin-Davies, Honda and
Hoehn~\cite{GaussLaw} construct codes from lattice gauge theories with compact
abelian gauge group, using quantum reference frames~\cite{CCHM}. Their Gauss-law code is the full gauge-invariant space, as is $\cH^G$ here, and with matter
it factorizes into Wilson loops and dressed matter; their vacuum code is the
matter-vacuum sector, with gauge-invariant charge excitations as errors. With
bosonic matter the physical space contains oscillators, as here. Their results
are complementary to ours. Their gauge groups are abelian, so every dimension
$\dim R_\alpha$ is one and the area operator of Lemma~\ref{lem:block} vanishes;
the structure studied here is exactly the non-abelian part. Their errors are
Wilson lines, classified by the Gauss-law violation they create, whereas we
consider erasure of modes within the invariant space; and they have no
analogue of the F-term constraint. Their correctable sets, given by sections of
the Gauss-law map, are the abelian case of Theorem~\ref{thm:charged}, where
errors that leave $\cH^G$ are treated. Codes for truncated $SU(2)$ lattice gauge theory are considered
in~\cite{Yao}, and stabilizer codes built from the Gauss law of $\Z_2$
lattice gauge theory, for any number of errors, in~\cite{MNHYB}. Gauss's law has
also been used for error detection and correction in quantum simulations of
lattice gauge theories~\cite{Stryker,RRW}.

\paragraph{Superselection rules and supercharges.} Two general ideas used
here have precedents. Bao, Cao, Chatwin-Davies, Cheng and
Zhu~\cite{BCCCZ} observe that a superselection rule implies the
orthogonality part of the Knill--Laflamme condition, with one codeword in
each sector and errors that respect the rule, and apply this to the isospin
sectors of quantum chromodynamics. In \S4.3 of~\cite{BCCCZ} it is
suggested that the superselection rules generated by supersymmetry have the
same interpretation, a larger number of conserved supercharges
corresponding to logical qubits that are better protected and admit fewer
logical operations, and a smaller number to weaker protection and more
operations. The suggestion is examined in \S\ref{sec:susy}, where codes of
theories with $\mathcal N=4$, $2$ and $1$ are compared. Our codes lie inside one sector and the
errors considered change the sector, but the step by which off-diagonal
terms vanish in Proposition~\ref{prop:onebody} and in
Theorem~\ref{thm:charged} is of that kind. Lin~\cite{LinSupercharge}
attaches a fermionic register to an abelian stabilizer code and obtains the
code as the degree-zero harmonic space of a nilpotent supercharge, for use
in the diagnosis of decoders. Definition~\ref{def:homological} is the
analogue for the non-abelian constraints of a quiver gauge theory, with the
supercharge of the field theory and with homology in higher degree that has
a physical meaning (\S\ref{sec:betalift}, \S\ref{sec:betaloop}).

\paragraph{Codes from fusion categories and from quiver moduli.}
Rayan~\cite{RayanDFT} develops a general framework in which codes are fusion
spaces of a unitary fusion category, errors are defect insertions, and
syndromes are projectors onto total-charge sectors of clusters; its main exact
result is a sector-by-sector Knill--Laflamme criterion, and it contains a
conditional threshold theorem. The examples are Ising anyons; quivers,
gauge constraints on oscillators, entanglement and magic do not appear; Higgs
bundles enter as a proposed direction. The relation to
Theorem~\ref{thm:charged} is described in \S\ref{sec:charged}: our codes are
invariants of a compact group in a Fock space rather than fusion spaces of a
finite category, but the organization of errors by charge sector is the same.

Building on that framework, Rayan and Sundbo~\cite{QuiverModuli}
construct exact finite-dimensional codes from moduli of twisted cyclic and
argyle quivers on $\mathbb P^1$, that is, chains and cycles of bundles with
twisted maps between them. The physical space is spanned by the sheets of a
regular fibre of a cyclic Hitchin map, the noise is the monodromy action of
the symmetric group, and the code is a gauge-fixed Specht factor tensored with
a Kostka multiplicity space; Grassmannians with their Pl\"ucker quantization
appear in a higher-rank example. The points of contact are the level-one
Kronecker code of Proposition~\ref{prop:kronecker}, the Schur-lemma mechanism
of Theorem~\ref{thm:single}, and the frame dependence noted after
Proposition~\ref{prop:reflection}. The quivers there carry no superpotential,
stability is slope stability of Higgs bundles rather than King stability with
Fayet--Iliopoulos parameters, and entanglement, area operators, magic, and
duality are not considered.

\paragraph{Entangled matrices and gauged codes.} Frenkel and
Hartnoll~\cite{FrenkelHartnoll} show that for matrix quantum mechanics a
partition of the matrix entries gives an entanglement entropy with a term
equal to the logarithm of the dimension of the representation carried by a
block, the Gauss-law entanglement, and~\cite{FFHS} relates it to minimal
areas; cuts of this kind are studied as target-space or matrix
entanglement in~\cite{MazencRanard,DKLMT,GHJP}. The area operator of a
cut through the colour indices in
\S\ref{sec:colour} is this quantity for a quiver; what is added here is the
code, its recovery from the complement of a block, and the proto-area. The
gauging of a symmetry at the level of states is due to~\cite{HaegemanGauging}
and was applied to holographic codes in~\cite{DCCW}; in
\S\ref{sec:gaugedcell} it is applied to the flavour symmetry of a network of
quiver cells.

\paragraph{Spin networks and holographic codes.} Spin-network states have
been used as holographic tensor networks in~\cite{HanHung,CLO},
with intertwiner entanglement studied in~\cite{Livine18}; local $SU(2)$
invariance excludes absolutely maximally entangled states and general
holographic codes~\cite{OMSGS}. Our intertwiner codes are single nodes, and
the network of \S\ref{sec:network} places quiver cells on a network of
perfect tensors rather than imposing $SU(2)$ invariance on its tensors. The
quantum tetrahedron, with its area and dihedral-angle variables, is treated
in~\cite{BaezBarrett,BianchiHaggard}.

\paragraph{Marginal deformations, chiral rings and Berry curvature.} The
results of \S\ref{sec:beta} touch three bodies of work. The dependence of the
chiral ring of $q$-deformed $\mathcal N=4$ theories on $q$, with special
behaviour at roots of unity and a relation to orbifolds with discrete
torsion, goes back to~\cite{BJL}; the one-loop chiral ring of the
$\beta$-deformed theory is determined in~\cite{MPPSZ}, whose prescription
coincides with our definition of the code; and the one-loop spectrum on the
conformal manifolds of $\mathcal N=1$ orbifolds, with recombination on
special loci, is the subject of~\cite{MPS}.

The connection on bundles of
operators over a conformal manifold is identified with a Berry connection
in~\cite{BNPberry}, where for chiral primaries of two-dimensional
$(2,2)$ and four-dimensional $\mathcal N=2$ theories it is shown to obey the
$tt^*$ equations; for $\mathcal N=1$ the structure of the bundles is analysed
in~\cite{NP}, which leaves open whether equations of that type hold. The
Berry curvature of BPS states under marginal deformations is proposed
in~\cite{CCMP} as a diagnostic of black-hole microstates: it is computed
there for the D1--D5 theory, for half- and quarter-BPS states of
$\mathcal N=4$ Yang--Mills, where it vanishes, and for supersymmetric SYK
models, where Chern numbers over spheres in the space of couplings are also
obtained; $\mathcal N=1$ theories and the $\beta$-deformation are named there
as open. For BPS states of quiver quantum mechanics on its Higgs branch the
curvature is computed at the Gepner point in~\cite{BKMS}. Relative to these,
what \S\ref{sec:beta} contributes is an explicit weak-coupling evaluation for
an $\mathcal N=1$ quiver theory, in which the intermediate states are the lifted
chiral operators, the coherent-state structure and Chern numbers, a term-by-term
comparison with the $tt^*$ form, and the reading of the family as
error-correcting codes with holonomic logical operations. Holonomic
computation in degenerate subspaces is an established idea in quantum
information~\cite{ZanardiRasetti}, and has been carried out within
error-correcting codes~\cite{OBL}.

\subsection{Notation}\label{sec:notation}
{\small
\begin{longtable}{lp{0.74\textwidth}}
\toprule
$N$, $\mathcal N$ & rank of the gauge group at each node; number of supersymmetries, in units of four supercharges\\
$Q$, $W$ & quiver and superpotential\\
$\phi_a$, $a_{f,ij}$ & the matrix of fields of the arrow $a$; the oscillator of the arrow $f$ with colour indices $i,j$\\
$G$, $T$ & gauge group $\prod_vU(N_v)$; torus of flavour symmetries. $G(q)$ with an argument is the one-loop operator of \S\ref{sec:beta}; in \S\ref{sec:skew}, \S\ref{sec:dynamics} and Appendix~\ref{app:dyn} $G$ without an argument is the one-loop dilatation operator whose kernel is the code\\
$d$, $\zeta$ & logical dimension (from \S\ref{sec:bgskew}; $d_\alpha$ is the dimension of the representation of a sector $\alpha$) and, in the statements of \S\ref{sec:kl}, in \S\ref{sec:vector}--\S\ref{sec:seiberg}, \S\ref{sec:plan} and \S\ref{sec:physics}, the rank vector $(N_v)$; character of $G$, the integrated Fayet--Iliopoulos parameter\\
$\cH$, $\cH^G$ & Fock space of the oscillators; its gauge-invariant subspace\\
$\cC$, $\cC_0$, $\cC_\bullet$ & the code; its degree-zero part; the harmonic space in all degrees\\
$K_\bullet$ & the Koszul--Tate complex\\
$P$, $\mathcal M_\alpha$ & projector on the code (in \S\ref{sec:bgmagic}, a Pauli string); stabilizer R\'enyi entropy\\
$n$, level & occupation or weight of $T$. At level $n$ each multiplet of $\dP_0$ or of the conifold carries $n$ quanta (for $\dP_0$, the dimension of the operators divided by three); for a rank vector the level is the power of the polarization (\S\ref{sec:vector}). In \S\ref{sec:lattice} $n$ is the number of strings, $V$ the number of sites and $l$ a partition labelling a code state\\
$N_f$ & number operator of the arrow $f$\\
$D_a$ & the differential operator obtained from the F-term of the arrow $a$\\
$\delta$, $\theta_a$, $c^*_v$ & Koszul--Tate differential; antifields of the arrows and of the nodes\\
$H_\bullet$ & homology of the complex\\
$\Sigma$, $\hA$, $\dfc$ & subset of arrows defining a cut; area operator; its defect (\S\ref{sec:defect})\\
$p_\alpha$ & weight of the sector $\alpha$ of a cut\\
$C$, $\Lambda_\beta$, $\Theta$ & capacity of entanglement; flatness functional with penalty $\beta$; type functional (\S\ref{sec:magic}). $C$ also denotes a Casimir (\S\ref{sec:inner}) and, with an index, a chiral ring coefficient (\S\ref{sec:betatt})\\
$\fq$ & fugacity of the grand-canonical ensemble\\
$q$ & parameter of the $\beta$-deformation, $W_q$ (\S\ref{sec:beta}); $q=1$ is undeformed\\
$\kappa$, $\tau_v$, $g_v$, $y_v$ & ratio of the gauge couplings of the $\mathcal N=2$ quiver; complexified coupling of the node $v$; its gauge coupling; $y_v=g_v^2$ (\S\ref{sec:susy})\\
$F$ & curvature of the bundle of codes\\
$\omega$ & Fubini--Study form on the sphere of the parameter $q$, the unit of curvature in \S\ref{sec:beta}; with a subscript, a reference state (\S\ref{sec:relative}); in \S\ref{sec:discrete} and \S\ref{sec:betafam}, $e^{2\pi i/3}$\\
$C_v$ & multiplication by the marginal operator at the node $v$, projected on the code\\
$m$ & mass of the hypermultiplet in \S\ref{sec:n2star}; a multiplet of parallel arrows in \S\ref{sec:quiver}; elsewhere a count or index defined where used\\
$V$, $\lambda_i$, $\log$ & encoding isometry; eigenvalues of the logical state; natural logarithm (entropies and $I_c$ are in nats)\\
$A$, $\bar A$, $A_1$, $A_2$ & a region and its complement; the factors of $A$ after recovery, $A_1$ a copy of the logical system (\S\ref{sec:bgskew}); $A_i$, $B_k$ are also the arrows of the conifold\\
$\chi$, $K$, $\epsilon^2$, $\mathcal X$ & reference state on $A_2\bar A$; the skew; its squared norm per logical state; generator of the skew (\S\ref{sec:bgskew}). In \S\ref{sec:gauging}, \S\ref{sec:singlet} and \S\ref{sec:skew} $\epsilon$ is also the skew angle, and in \S\ref{sec:gaugedcell} a cutoff length\\
$I_c$, $S_{PA}$ & coherent information of the code toward a region; proto-area\\
$\mu_m$; $D$, $J$; $r_d(\lambda)$ & Schmidt weights (levels) of $\chi$; the parts of the skew within the supports of $\chi$ that a recovery cannot and can remove (Appendix~\ref{app:numerics}; in \S\ref{sec:qutrit} and \S\ref{sec:levels} the operators of~\cite{CCKLP}); the response function~\eqref{eq:rank1}\\
$f_1,f_2$; $b_1,b_2$; $N_D$ & the functions~\eqref{eq:f12}; their fitted coefficients, of order $\epsilon^2$ and quoted as $b_2/\epsilon^2$; the quantity of~\cite{CCKLP} built from the part of the skew that no recovery removes (\S\ref{sec:qutrit})\\
$\mathfrak m$, $\mathfrak m_\eta$ & tripartite part of the skew (Definition~\ref{def:tripartite}); its regularized form (Definition~\ref{def:regtripartite}), $\mathfrak m_1$ at $\eta=1$\\
$R$, $\mathrm{ct}(R)$, $\nu$, $c$ & Young diagram (in \S\ref{sec:kl} and \S\ref{sec:tripartite}, the reference system, which is written $r$ in \S\ref{sec:singletmagic} and \S\ref{sec:dynamics}); the sum of its contents; occupation per oscillator $n/N^2$; $\mathrm{ct}(R)/N^3$\\
$M$, $k$, $t$ & size of a block of colour indices (in \S\ref{sec:gaugedcell}, a number of charges); length of the ring of $\C^3/\Z_k$ (in \S\ref{sec:gaugedcell}, the flavour central charge); coupling of a link (in \S\ref{sec:levels} and \S\ref{sec:tripartite}, the ratio of two level weights)\\
\bottomrule
\end{longtable}}

\section{Gauging the skew angle}\label{sec:gauging}

This section has two parts. The first recalls the notions of~\cite{CCKLP}
used throughout: the magic of a code, skewed codes, the proto-area and the
functions $f_1,f_2$ through which it depends on the logical state. The
second answers the first question of the introduction in the simplest
setting, by making the skew angle a quantum reference frame and gauging
it. An abelian gauging keeps the magic but gives no area operator, which
is why the rest of the paper turns to non-abelian constraints.

\paragraph{Magic of a code.}\label{sec:bgmagic}
We recall the notions used in~\cite{CaoArea,CaoMagical,CCKLP}. An encoding
isometry $V:\cH_L\to\cH_P$ from a logical to a physical space is represented by
its Choi state
$|V\rangle=d^{-1/2}\sum_i|i\rangle_r\otimes V|i\rangle$ with $d=\dim\cH_L$, in which a reference
system $r$ is maximally entangled with the code. Properties of the code are
then properties of a state. For a state $\phi$ of $n$ qubits the stabilizer
R\'enyi entropy~\cite{LOH} is
\begin{equation}
\mathcal M_\alpha(|\phi\rangle)=\frac{1}{1-\alpha}\log\Big[2^{-n}\sum_{P}|\langle\phi|P|\phi\rangle|^{2\alpha}\Big],
\end{equation}
the sum being over Pauli strings; it vanishes exactly on stabilizer states.
The magic of a code is defined in~\cite{CCKLP} as $\mathcal M(V):=\mathcal M(|V\rangle)$. For a
bipartite state, \emph{non-local magic} is the minimum of a magic measure over
local unitaries $U_A\otimes U_B$, that is, the magic that cannot be removed by
acting on the two sides separately. For the Choi state of a skewed code
\cite{CCKLP} introduce a perturbative version for three parties: the
reference, the recoverable bulk, and the remaining geometric entanglement.

\paragraph{Skewed codes.}\label{sec:bgskew}
A skewed code~\cite{CaoLackey,CCKLP} is $V^{(\epsilon)}=e^{i\epsilon \mathcal X}V^{(0)}$, where $V^{(0)}$ is an
exact code and $\mathcal X$ (written $W$ in~\cite{CCKLP}) is the effective generator of small unitaries
$e^{i\epsilon \mathcal X_k}$ inserted at each layer of the encoding circuit. The
\emph{proto-area} of a boundary region is its entropy minus the entropy of the
bulk degrees of freedom recoverable from it. For an exact stabilizer code this
is independent of the bulk state; for skewed codes it increases with the bulk
entropy~\cite{CCKLP}, which they compare with the response of an extremal
surface to the bulk state.

The statement that we test is the following. Let the logical system, of
dimension $d$, be recoverable from a region $A$: there is a unitary on
$A$ after which $A=A_1\otimes A_2$ with $A_1$ a copy of the logical system
and the code states are $|i\rangle_{A_1}|\chi\rangle_{A_2\bar A}$, with a
reference state $\chi$ that does not depend on $i$. For a skewed code they
are $|i\rangle|\chi\rangle+K_i$ instead, and we write
$\epsilon^2=\tfrac1d\sum_i\|K_i\|^2$ for the squared skew; this is the
quantity called $\epsilon^2$ throughout, and it depends on the recovery.
In~\cite{CCKLP} the recovery is chosen to maximize the coherent information~\cite{SchumacherNielsen}
of the channel from the logical system to $A_1$ (the choice of frame made
here is discussed in Appendix~\ref{app:numerics}), and the proto-area is
$S_{PA}=S(\rho_A)-S(\sigma_{A_1})$. Theorem~4.2 of~\cite{CCKLP} is that,
for $\chi$ with a flat spectrum of full rank on $A_2$ and on $\bar A$ and a
logical state with eigenvalues $\lambda_i$, averaged over unitaries of the
logical system, $S_{PA}=S(\chi)-\langle S_{\rm corr}\rangle$ with
$\langle S_{\rm corr}\rangle$ a combination, with non-negative
coefficients of second order in the skew, of a constant and of
\begin{equation}\label{eq:f12}
f_1(\lambda)=\frac1{2d}\sum_{i\ne j}(\lambda_i-\lambda_j)\log\frac{\lambda_i}{\lambda_j},
\qquad
f_2(\lambda)=\frac2d-2+\frac1{2d}\sum_{i\ne j}\frac{(\lambda_i+\lambda_j)^2}{\lambda_i-\lambda_j}\log\frac{\lambda_i}{\lambda_j} .
\end{equation}
Both vanish at the flat spectrum and decrease as the entropy of $\lambda$
grows, so the proto-area increases with the entropy of the logical state.

The relation of $f_1$ and $f_2$ to the entropy of $\lambda$ is as follows. With $\rho$ the logical
state and $\tau=\mathbf 1/d$,
\begin{equation}\label{eq:f12ent}
\begin{aligned}
f_1&=D(\rho\|\tau)+D(\tau\|\rho)
=\big(\log d-S(\rho)\big)-\Big(\log d+\tfrac1d\tr\log\rho\Big),\\
f_2&=f_1+\frac2d\int_0^\infty\!ds\,\Big(\tr\frac{\rho}{\rho+s}\Big)^{\!2}-2 ,
\end{aligned}
\end{equation}
the first because $\sum_{i\ne j}(\lambda_i-\lambda_j)(\log\lambda_i-\log\lambda_j)
=2d\sum_i\lambda_i\log\lambda_i-2\sum_j\log\lambda_j$, the second from
$(\lambda_i+\lambda_j)^2=(\lambda_i-\lambda_j)^2+4\lambda_i\lambda_j$ and
$(\log a-\log b)/(a-b)=\int_0^\infty ds/((a+s)(b+s))$. So $f_1$ is the
relative entropy between the logical state and the maximally mixed one,
taken in both orders: the deficit of entropy, which is what a response of
an area to bulk entropy would be, and a term in $\tr\log\rho$, the
logarithm of a determinant. The function $f_2$ adds to this the integral
of the square of a trace of a resolvent. Near the flat spectrum both
are multiples of the deficit,
\begin{equation}\label{eq:f12flat}
f_1\simeq2\,(\log d-S),\qquad f_2\simeq\tfrac23\,(\log d-S),
\end{equation}
for every $d$: with $\lambda_i=1/d+\delta_i$ and $\sum_i\delta_i=0$,
$\log d-S=\tfrac d2\sum_i\delta_i^2+O(d^3\|\delta\|_\infty^3)$,
$f_1=d\sum_i\delta_i^2+O(d^3\|\delta\|_\infty^3)$ and
$f_2=\tfrac d3\sum_i\delta_i^2+O(d^3\|\delta\|_\infty^3)$. The response %
of~\cite{CCKLP} is therefore linear in the entropy of the logical state
for states close to maximally mixed. (For the response averaged over a GUE
generator at a fixed recovery the entropy likewise fixes it to this order,
and for $d\ge3$ the third moment of the spectrum enters at the
next~\cite{XiaXu}.) For purer states $f_2$ grows as
$-\tfrac1d\log\lambda_{\min}$ while the entropy stays bounded, and what the
response adds has the form of a determinant and of a double trace.

The coefficient of $f_1$ comes from the part of the skew that a unitary on
$A$ generates, and vanishes for the optimal recovery; the coefficient of
$f_2$ comes from the part that no such unitary generates, and is what
\cite{CCKLP} relate to the non-local magic of the Choi state. Their
expressions for the two, and what follows from them, are in
\S\ref{sec:skew}.

\subsection{Frame construction}
To gauge a parameter is to make it a degree of freedom and to impose
invariance under its shifts. We make $\epsilon$ the orientation of a
quantum reference frame~\cite{BRS}, a physical system whose state
records it. The correspondence between such frames and
error-correcting codes is developed in~\cite{CCHM} and applied to lattice gauge
theories in~\cite{GaussLaw}; error correction of reference-frame
information, and codes covariant under a continuous group with their
approximate Eastin--Knill limits, are treated
in~\cite{HNPS,Faist}. Here the frame is a rotor with angle operator
$\hat\epsilon$ and conjugate momentum $\hat p$, and the unitary
$e^{i\epsilon \mathcal X}$ is replaced by $U=\exp(i\hat\epsilon\otimes \mathcal X)$, which acts on
the frame and the code together. A shift of the angle is now a gauge
transformation. Since $U\hat pU^\dagger=\hat p-\mathcal X$, the corresponding Gauss
constraint is $\hat p=\mathcal X$, and the invariant code is
\begin{equation}\label{eq:gauged}
V_{\rm phys}|i\rangle=\sum_w|p=w\rangle\otimes\Pi_wV^{(0)}|i\rangle ,
\end{equation}
with $\Pi_w$ the spectral projectors of $\mathcal X$: the frame records the eigenvalue
of $\mathcal X$. A general frame state $\psi(\epsilon)$ in place of the invariant
one gives
$\sum_w e^{iw\hat\epsilon}|\psi\rangle\otimes\Pi_wV^{(0)}|i\rangle$; a sharply
peaked $\psi$ reproduces the ungauged skewed code. The constraint
$\hat p=\mathcal X$ has the form of the constraints of parametrized field
theory, with local angles $\epsilon_k$ playing the role of many-fingered time.

\begin{proposition}[single Pauli]\label{prop:pauli} %
If $V^{(0)}$ is a stabilizer code and $\mathcal X=P$ is a Pauli string, then \eqref{eq:gauged} is a stabilizer code, with
the rotor truncated to a qubit $a$ and Gauss law $Z_aP=1$. Tracing out a general
frame state leaves a skew by $\epsilon_0$ followed by $P$-dephasing
$\sigma\mapsto\frac{1+\lambda}2\sigma+\frac{1-\lambda}2P\sigma P$ of strength
$\lambda=|\langle e^{2i\hat\epsilon}\rangle_\psi|$, where
$\langle e^{2i\hat\epsilon}\rangle_\psi=\lambda\,e^{2i\epsilon_0}$. The expectations of the Pauli
strings that anticommute with $P$, which carry the non-stabilizer part of the Pauli spectrum,
are scaled by $\lambda$; the others are unchanged.
\end{proposition}
\begin{proof}
The Gauss law $\hat p=P$ restricts the rotor to $p=\pm1$, the qubit $a$ with
$\hat p=Z_a$, and on it
$V_{\rm phys}=(H_a\otimes1)\,C_aP\,(|{+}\rangle_a\otimes V^{(0)})$, with $C_aP$ the
controlled-$P$: a Clifford circuit applied to $V^{(0)}$. The stabilizers of $V_{\rm phys}$ are
generated by $Z_aP$, the stabilizers of $V^{(0)}$ that commute with $P$, and $X_as$ for the
stabilizers $s$ that anticommute with $P$; logical operators are dressed in the same way. The
second statement follows from
$\langle\psi_-|\psi_+\rangle=\langle e^{2i\hat\epsilon}\rangle_\psi$ for
$|\psi_\pm\rangle=e^{\pm i\hat\epsilon}|\psi\rangle$.
\end{proof}

Thus the magic of the skewed code is not a property of the gauged code, which
is a stabilizer code, but of the state of the frame: it is controlled by the
order parameter $\langle e^{2i\hat\epsilon}\rangle$. This quantity is not gauge
invariant and vanishes in the invariant state, in the manner of Elitzur's
theorem; there is no spontaneous breaking of the frame symmetry. In~\cite{GaussLaw} the frame is built from a spanning tree
of the lattice and logical operators are relational observables; here a single
global frame suffices. The skewed code of~\cite{CCKLP} is the unitary gauge of a
St\"uckelberg description, and a fixed $\epsilon$ is the classical limit of a
quantum reference frame.

\begin{example}[{$[[5,1,3]]$}]
The Choi state is the six-qubit perfect tensor. For any Pauli $P$ outside its
stabilizer group the nonzero values of the Pauli spectrum of $e^{i\epsilon P}|V\rangle$ are
$32$ values $\pm1$, $32$ of $\pm\cos2\epsilon$ and $32$ of $\pm\sin2\epsilon$, so
\begin{equation}
\mathcal M_2=-\log\frac{7+\cos 8\epsilon}{8}\approx4\epsilon^2,
\end{equation}
equal to $\log(4/3)$ at $\epsilon=\pi/8$. For $P=X_1$ the gauged code has
stabilizers including $ZXIXZ\cdot X_a$ and dressed logical $\bar Z X_a$.
\end{example}

\subsection{Collective charges}
The single Pauli is special. Consider instead a collective charge
$\mathcal X=\sum_{k=1}^{n_P}P_k$ built from $n_P$ commuting Paulis on different qubits, for
which the magic of the ungauged skewed state is additive in $n_P$. A gauge
transformation shifts $\epsilon$, so all skewed codes with this $\mathcal X$ lie on one
orbit, and only relational quantities survive the constraint. The invariant
state is the $U(1)$ twirl of a product state, and the question is whether it
is a mixture of stabilizer states. For $n_P\le3$ it is: a $\Z_4$ twirl by $S$
gates already suffices. For $n_P=4$ it is not.

\begin{proposition}[robustness of the twirled state]\label{prop:robust} %
Let $\rho$ be the twirl of $|{+}\rangle^{\otimes4}$ under the collective
rotation about $Z$, so that $\langle x|\rho|y\rangle=\tfrac1{16}$ when $x$
and $y$ have equal weight and zero otherwise. Its robustness of magic~\cite{HowardCampbell,HeinrichGross} is
exactly $9/8$.
\end{proposition}
\begin{proof}
Let
\begin{multline*}
\mathcal W=-\tfrac1{12}+\tfrac5{12}Z^{\otimes4}-\tfrac13\big(X^{\otimes4}+Y^{\otimes4}\big)
+\tfrac{17}{72}\sum(XX+YY)-\tfrac1{18}\sum ZZ\\
+\tfrac1{18}\sum XXYY+\tfrac1{72}\sum(XXZZ+YYZZ),
\end{multline*}
the sums being over the placements of the letters on the four qubits ($6$
pairs in the first two, $6$ and $12$ arrangements in the last two). Then
$\tr(\mathcal W\rho)=9/8$, and $|\tr(\mathcal W\sigma)|\le1$ for each of the $36{,}720$
stabilizer states $\sigma$ of four qubits~\cite{AaronsonGottesman}, with equality on $266$ of them;
so every decomposition $\rho=\sum_sx_s\sigma_s$ has
$\sum_s|x_s|\ge9/8$. Conversely $\rho$ is a combination of six stabilizer
states with weights $\tfrac14,\tfrac14,\tfrac14,\tfrac14,\tfrac1{16},
-\tfrac1{16}$, of total absolute value $9/8$. Both statements
were verified in exact rational arithmetic, the expectation values of
Pauli operators in stabilizer states being $0$ or $\pm1$, by an enumeration of the
stabilizer states and a linear program. The lower bound %
also follows without enumeration from the witness
$\mathcal W'=\tfrac16\big[\sum(XX+YY)+\sum XXYY\big]$, for which
$\tr(\mathcal W'\rho)=9/8$: in a stabilizer state at most one member of a family of pairwise
anticommuting Pauli strings has a nonzero expectation, so
$\sum_{A\in F}\epsilon_A\tr(A\sigma)\le1$ when $|\epsilon_A|\le1$, and $\pm\mathcal W'$ is a
convex combination of such sums over families $F$ of five Pauli strings.
The bounds are attained: $\tr(\mathcal W'\sigma)=1$ on $16$ stabilizer
states and $-1$ on one.
\end{proof}

So gauge-invariant magic exists for collective abelian
charges, and it does not require the frame symmetry to be broken.

\subsection{Abelian versus non-abelian}
Magic is not yet an area operator. In lattice gauge theory with gauge group
$G$, the entanglement entropy across a cut through a link carrying the
irreducible representation $R$ contains the term $\log\dim R$
\cite{Donnelly}, and this is the term that plays the role of an area. For
abelian $G$ every irreducible representation has dimension one. Abelian
gauging can therefore retain magic, as just shown, but it gives a trivial area
operator, in parallel with the result of~\cite{CaoArea} for stabilizer codes.
A non-trivial area operator requires the generators $\mathcal X_k$ to close into a
non-abelian algebra, and the rest of the paper is concerned with that case.

\section{The singlet code and spin networks}\label{sec:singlet}

The smallest codes defined by a non-abelian Gauss constraint are spaces of
$SU(2)$ singlets, that is, of intertwiners in the sense of spin networks.
They are the simplest test of the claim of \S\ref{sec:gauging} that such a
constraint produces an area operator, and the simplest codes with a
constraint on which the response of the proto-area of~\cite{CCKLP} can be
checked. Four facts are established: the area operator is logical and the
areas of crossing cuts do not commute; the singlet code is a skew of a
stabilizer code through an angle of order one; the variable conjugate to
an area is a dihedral angle, recoverable from neither side; and a small
skew, with the response found in~\cite{CCKLP}, requires a subspace of the
intertwiners (\S\ref{sec:intrec}).

\paragraph{Gauge constraints and spin networks.}\label{sec:bggauss}
The space of gauge-invariant states of degrees of freedom on the two sides
of a cut is not a tensor product: it is a sum over the representations
$\alpha$ of the gauge group carried across the cut, of products of a factor
for each side. The algebra of either side then has a centre, which
measures $\alpha$, and the entropy of a state is the Shannon entropy of the
weights $p_\alpha$, plus $\sum_\alpha p_\alpha\log d_\alpha$ for
representations of dimension $d_\alpha$, plus the entropy within the
sectors~\cite{Donnelly,CHR,DMMW}. The second term is the expectation of an
operator, and is the area operator of the codes in this paper. For
matrices the cut may also divide the colour indices, and the same term
then measures the representation carried by a block~\cite{FrenkelHartnoll,FFHS}.

A spin network is a graph with a representation of $SU(2)$ on each link
and an invariant tensor, an intertwiner, at each node. For a node with
four links the intertwiners have a basis labelled by the spin of a pair of
links; these recoupling bases, one for each of the three pairings, are
related by $6j$ symbols, which
are the amplitudes of a tetrahedron in the Ponzano--Regge
model~\cite{PR} and at large spin are governed by its volume and
dihedral angles~\cite{PR,Roberts}. Coherent intertwiners~\cite{LS} are the
projections on the invariants of products of spin coherent states
$|j,n\rangle$, of maximal spin along a unit vector $n$, and describe a
polyhedron with face normals $n$ and face areas proportional to the spins.

\subsection{Four spin-$\tfrac12$ legs}
The $J=0$ subspace of four qubits, the decoherence-free subspace that
protects a qubit against collective noise~\cite{ZRnoiseless,LCW},
is two-dimensional, with a basis labelled by
the total spin $j_{12}\in\{0,1\}$ of the first two. It lies inside the
$[[4,2,2]]$ code and is not a stabilizer code. For an invariant state with
amplitudes $c_j$ in this basis,
\begin{equation}
S(12)=H(|c|^2)+\sum_j|c_j|^2\log(2j+1),
\end{equation}
so the area operator for the cut $12|34$ is $\log(2j_{12}+1)$, with eigenvalues
$0$ and $\log 3$. A cut through a node of a spin network is a cut through
the internal link of its recoupling, and the area is the logarithm of the
dimension of what that link carries. The eigenbases of the area operators for the cuts $12|34$ and
$13|24$ are related by a $6j$ symbol, with overlaps $-1/2$ and $\sqrt3/2$, so
the area operators of crossing cuts do not commute (non-commuting area
operators also arise from multipartite edge modes~\cite{ASW}, and the
commutators of intersecting area operators in gauged tensor networks are
raised in~\cite{DMW}). In the basis $j_{12}\in\{0,1\}$ the Choi state has
$\mathcal M_2=\log(18/7)$, the minimum over logical bases. Its dependence
on the basis is through a single direction, that of the triple product
$S_1\cdot(S_2\times S_3)$, which on the code is $\tfrac{\sqrt3}4Y_L$, with
$Y_L$ the logical Pauli $Y$ of the basis $j_{12}\in\{0,1\}$.

\begin{proposition}[magic of the singlet code over logical bases]\label{prop:singletmagic}
For the logical basis $\{U|i\rangle\}$, write $Y_L=\sum_bc_b\,\sigma'_b$ with
$\sigma'_b=U\sigma_bU^\dagger$ its logical Paulis, so that $c\in S^2$. The
Choi state has
\begin{equation}\label{eq:singletm2}
\mathcal M_2=\log\frac{18}{4+3\sum_bc_b^4},
\end{equation}
which lies between $\log(18/7)$ and $\log(18/5)$. The minimum is attained
exactly when $Y_L$ is, up to sign, one of the logical Paulis of the basis,
and the maximum exactly when $|c_b|=1/\sqrt3$ for every $b$. The only other
critical value is $\log(36/11)$.
\end{proposition}
\begin{proof}
The Choi state of the basis $\{U|i\rangle\}$ is $(U^T\otimes1)|V\rangle$. For a
Pauli string $Q$ on the four qubits, $\langle1\otimes Q\rangle$ does not depend on
$U$, and these terms contribute $40/9$ to $\sum_P\langle P\rangle^4$; the vector
$t(Q)=(\langle\sigma_b\otimes Q\rangle)_{b=x,y,z}$ is rotated by the rotation $R$
of $U^T$. The code vectors are real, so $\langle P\rangle=0$ unless $P$ contains
an even number of $Y$: $t(Q)$ lies along the $y$ axis if $Q$ contains an odd
number of $Y$, and in the $xz$ plane otherwise. The cyclic permutation of
qubits $1,2,3$ preserves the code, acts on it as a real orthogonal map of
order three, a rotation by $2\pi/3$ about the $y$ axis, and permutes the
strings $Q$. The quartic $q(u)=\sum_Q(u\cdot t(Q))^4$ restricted to the $xz$
plane is therefore invariant under this rotation, and the only such binary
quartics are the multiples of $(u_x^2+u_z^2)^2$. The nonzero $t(Q)$ are
$\pm e_y/\sqrt3$ ($24$ strings), $\pm\tfrac23e_z$ ($12$) and
$(\pm1/\sqrt3,0,\pm1/3)$ ($24$), so
$q(u)=\tfrac83\big(u_y^4+(u_x^2+u_z^2)^2\big)$. The terms with $b=x,y,z$ sum to
$\sum_aq(r_a)$ over the rows $r_a$ of $R$. Their $y$ components form the unit
vector $w=Re_y$, so $q(r_a)=\tfrac83\big(w_a^4+(1-w_a^2)^2\big)$ and
$\sum_aq(r_a)=\tfrac83\big(1+2S\big)$ with $S=\sum_aw_a^4$. For the strings with
$t(Q)=\pm e_y/\sqrt3$ the logical operator $V^\dagger QV$ is $\pm Y_L/\sqrt3$,
and $t$ in the new basis lists its coefficients on the $\sigma'_b$ up to
signs, so $|w_a|=|c_a|$. Hence $2^{-5}\sum_P\langle P\rangle^4=(4+3S)/18$,
which is~\eqref{eq:singletm2}. On the unit sphere $S\le(\sum_aw_a^2)^2=1$, with
equality exactly when $w$ is a coordinate vector, and $S\ge\frac13(\sum_aw_a^2)^2$
by Cauchy--Schwarz, with equality exactly when $|w_a|=1/\sqrt3$. The critical
points of $S$ on the sphere are the points whose nonzero coordinates have
equal moduli, with $S=1,\tfrac12,\tfrac13$, and $U\mapsto w$ is a submersion
onto the sphere. %
\end{proof}

\subsection{As a skew of a stabilizer code}
Among the $30$ stabilizer $[[4,1,2]]$ subcodes of $[[4,2,2]]$, nine have
principal angles $(0,\arccos(1/\sqrt3))$ to the singlet code (third stabilizer
$-P$ with $P\in\{XX,YY,ZZ\}$ on a pair). For these,
$V=e^{i\epsilon \mathcal X}V^{(0)}$ exactly, with $\epsilon=\arccos(1/\sqrt3)\approx54.74^\circ$
and
\begin{equation}
\mathcal X=\frac{1}{2\sqrt2}\big(-L_1-L_2+L_3+L_4\big)\Pi_{422},
\end{equation}
$L_i$ the weight-three logical Paulis of $[[4,2,2]]$ in the classes of
$IYXZ, IYZX, IZXY, IZYX$. The stabilizer subcode has zero area operator for
$12|34$, so the skew generates the entire eigenvalue $\log 3$. The angle is not
small: the singlet code is a skewed stabilizer code in the sense
of~\cite{CCKLP}, but far outside the perturbative regime considered there.

\subsection{The response and non-local magic for the cut $123|4$}\label{sec:singletmagic}
For the cut that separates one spin from the other three the situation is
different, and the statement of~\cite{CCKLP} that relates the response of
the proto-area to magic can be tested directly. The singlet code has
distance two, so the logical qubit is recovered exactly from $A=\{1,2,3\}$,
with $A=A_1\otimes A_2$, $A_2$ of dimension four and a flat reference state
of rank two. In the recovered frame its Choi state is a stabilizer state,
two Bell pairs and a fixed qubit: the magic $\log(18/7)$ of the code is
removed by the unitary on $A$ and is local to this cut. We deform the code
by $e^{i\epsilon \mathcal X}$ and compute, in the frame of the nearest exact code
(Appendix~\ref{app:numerics}), the squared skew $\epsilon^2$, which for this
code equals the tripartite part $\mathfrak m$ of \S\ref{sec:tripartite}
(Proposition~\ref{prop:nlstab}), the coefficient $b_2$ of the fit~\eqref{eq:ccklpfit} of \S\ref{sec:response}, the stabilizer R\'enyi entropy
$\mathcal M_2$ of the recovered Choi state on $r$, $A_1$, $A_2$, $\bar A$, and the
perturbative tripartite non-local magic $\mathcal M_2^{NL}$ of~\cite{CCKLP}, the
minimum of $\mathcal M_2$ at leading order over unitaries
$\exp i\epsilon(T_{A_1A_2}+T_{A_1\bar A}+T_{A_2\bar A})$, with $\mathcal M_2$ in
nats; computing it is a linear problem (Proposition~\ref{prop:nlstab} of \S\ref{sec:tripartite}).
Three things are seen. First, where there is a skew, the recovered Choi state is a
stabilizer state and every invariant state is maximally mixed on spin~$4$, so
Proposition~\ref{prop:nlstab} gives, at leading order and for every deformation,
\begin{equation}
b_2=\tfrac43\,\epsilon^2,\qquad \mathcal M_2^{NL}=4\,\epsilon^2,\qquad b_2=\tfrac13\mathcal M_2^{NL},
\end{equation}
which the fits reproduce to four digits, numerically, for two Pauli strings and
four random deformations. %
The
stabilizer entropy itself is larger: at leading order $\mathcal M_2$ exceeds
$4\epsilon^2$ by $4\|\chi-\chi_0\|^2$, with $\chi$ the reference state of the nearest
exact code in its Schmidt basis and $\chi_0$ the flat one of the stabilizer frame, a
magic local to $A_2\bar A$ that $T_{A_2\bar A}$ removes. %
The first is~\eqref{eq:universal} of \S\ref{sec:coefficient} for $d=2$, and the last
is Theorem~5.1 of~\cite{CCKLP} with its coefficient,
$\tfrac{\alpha-1}{2\alpha}(1-d^{-2})^{-1}=\tfrac13$ at $\alpha=d=2$. The
second says what the perturbative non-local magic is here: four times the
squared distance from the code to the nearest exactly recoverable one. So
for this code of four spins the response of the proto-area, the skew and
the non-local magic are one quantity, as~\cite{CCKLP} state for skewed
stabilizer codes; the base code need not be a stabilizer code, provided
its recovered Choi state is one.

Second, a coupling across the cut that is
built from $\sigma^z$ alone leaves no skew at all. On invariant states
$\sigma^z_4=-(\sigma^z_1+\sigma^z_2+\sigma^z_3)$, so the Gauss law moves
the operator to $A$, where the recovery removes it; the same holds for the
anisotropy $\sum_{a<b}\sigma^z_a\sigma^z_b$ and for local fields. To skew the code a coupling
must fail to commute with the constraint.

Third, the restriction to
leading order in the definition of $\mathcal M_2^{NL}$ matters. Without it the
minimum of $\mathcal M_2$ over the same unitaries is zero, numerically, while
$b_2$ is unchanged, so the perturbative quantity and not the full minimum
controls the response. %

\subsection{Large spin}
At large spin an intertwiner describes a classical tetrahedron, whose
areas are sharp; this subsection asks which states share that property.
For four spin-$j$ legs the distribution of the area in a Livine--Speziale
coherent intertwiner~\cite{LS} has a closed form, and the area is sharp in
it; in an eigenstate of a crossing area it is not.

\begin{proposition}[the area in a coherent intertwiner]\label{prop:cohtetra}
Let $n_1,\dots,n_4$ be unit vectors and
$\iota=P_0\,|j,n_1\rangle|j,n_2\rangle|j,n_3\rangle|j,n_4\rangle$. The
weight of $j_{12}=k$ in $\iota$ is proportional to
\begin{equation}\label{eq:cohtetra}
(2k+1)\left[\frac{(2j)!^2}{(2j-k)!\,(2j+k+1)!}\right]^2
(s_{12}s_{34})^{2j-k}\,\Big|\sum_{r=0}^k\binom kr^{\!2}(ad)^r(bc)^{k-r}\Big|^2 ,
\end{equation}
with $s_{ab}=\tfrac12(1-n_a\cdot n_b)$ and
$a=\langle-n_3|n_1\rangle$, $b=\langle-n_3|n_2\rangle$,
$c=\langle-n_4|n_1\rangle$, $d=\langle-n_4|n_2\rangle$ the overlaps of
spin-$\tfrac12$ coherent states. For the regular tetrahedron
$s_{12}=s_{34}=|ad|=|bc|=\tfrac23$ and $ad/bc=e^{\pm i\pi/3}$, and as
$j\to\infty$
\begin{equation}\label{eq:cohlimit}
\langle j_{12}\rangle=\frac{2j}{\sqrt3}+O(1),\qquad
\Var(j_{12})=\frac j3+O(1).
\end{equation}
\end{proposition}
\begin{proof}
Write each spin $j$ as $2j$ symmetrized spinors. The component of
$|j,n_1\rangle|j,n_2\rangle$ of total spin $k$ consists of $2j-k$ singlet
pairs, each contributing $s_{12}$ to the norm, and the symmetrized product
of $k$ spinors $n_1$ and $k$ spinors $n_2$; its squared norm is
$(2k+1)(2j)!^2/((2j-k)!(2j+k+1)!)\;s_{12}^{2j-k}\sum_r\binom kr^2
(1-s_{12})^r$. The pairing of the spin-$k$ components of the two pairs
into a singlet is the overlap of one symmetrized product with the time
reverse of the other, a permanent with constant blocks, equal to
$\sum_r\binom kr^2(ad)^r(bc)^{k-r}$ divided by the two norms, and the
singlet carries a factor $(2k+1)^{-1/2}$. This gives~\eqref{eq:cohtetra}.
The sum is $(bc)^k(1-z)^kP_k\big(\tfrac{1+z}{1-z}\big)$ with $z=ad/bc$ and
$P_k$ the Legendre polynomial, of modulus
$|1+\sqrt z|^{2k+1}/2\sqrt{\pi k}$ at large $k$ for $|z|=1$, $z\ne-1$. For the regular tetrahedron $|1+\sqrt z|^2=2+\sqrt3$, so the
logarithm of~\eqref{eq:cohtetra} is, up to terms that vary slowly,
$2\log\frac{(2j)!^2}{(2j-k)!(2j+k+1)!}+2k\log(2+\sqrt3)$. Its derivative
vanishes where $(2j+k)/(2j-k)=2+\sqrt3$, that is, at $k=2j/\sqrt3$, and
its second derivative there is $-8j/(4j^2-k^2)=-3/j$. For the regular
tetrahedron Corollary~\ref{cor:cohconst} below makes this precise. %
\end{proof}

For the regular tetrahedron the factor
$(s_{12}s_{34})^{2j-k}|bc|^{2k}|1-z|^{2k}=(4/9)^{2j}$ does not depend on
$k$, and the expansion can then be carried to every order.

\begin{corollary}[the constants of the regular tetrahedron]\label{cor:cohconst}
For the regular tetrahedron the cumulants of $j_{12}$ have asymptotic
expansions in integer powers of $1/j$, with the same coefficients for
integer and half-integer $j$. They begin
\begin{equation}\label{eq:cohconst}
\langle j_{12}\rangle=\frac{2j}{\sqrt3}-\frac{2-\sqrt3}4-\frac{\sqrt3}{64\,j}+O(j^{-2}),\qquad
\Var(j_{12})=\frac j3+\frac18+\frac1{16\,j}+O(j^{-2}).
\end{equation}
\end{corollary}
\begin{proof}
The weight is $p(k)\propto(2k+1)w_k^2Q_k^2$, with $w_k$ the bracket
in~\eqref{eq:cohtetra} and $Q_k=|P_k(i\sqrt3)|$. Stirling's series for
$w_k$, and Darboux's method for $Q_k$, whose generating function is
$(1-\rho u)^{-1/2}(1+u/\rho)^{-1/2}$ with $\rho=2+\sqrt3$, give expansions
with remainders uniform in $k$. At $k=2j/\sqrt3+\sqrt j\,y$ they give
$\log p=\mathrm{const}-\tfrac32y^2+\sum_{m\ge1}j^{-m/2}w_m(y)$ with
polynomials $w_m$ of the parity of $m$, for $|y|\le j^{\delta}$. The weight
outside this window is smaller than any power of $j$, because the
exponent is concave, and Poisson summation replaces the sum of the
Gaussian approximant over $k$ by its integral up to $O(e^{-2\pi^2j/3})$.
The Gaussian moments then give the expansions, and the parity of $w_m$
excludes half-integer powers. The constants follow by hand from $w_1,w_2$,
and the terms in $1/j$ from $w_3,w_4$ by exact algebra in
$\mathbb Q(\sqrt3)$. The details are in Appendix~\ref{app:m-cohconst}.
\end{proof}

The mean is the classical length %
$|n_1+n_2|\,j$, and the variance is half that of either pair alone,
$2j/3$, since the pairing multiplies two Gaussian weights. The relative
spread of the area is $1/(2\sqrt j)$, which is small at large
spin. By contrast, eigenstates of the
spin in a crossing channel have a relative spread of order one in $j_{12}$.
A regime in which the area fluctuates weakly is therefore a property of a
restricted set of states, a window of the code subspace, and not of large spin
alone.

\subsection{Crossing cuts, the dihedral angle and the Ponzano--Regge amplitude}\label{sec:pr}
The area operators of crossing cuts do not commute, as for four spins
$\tfrac12$. This subsection identifies the variable conjugate to an area,
the one that a skew of the code rotates, as a dihedral angle of the
tetrahedron. The relation between the area operators of crossing cuts is classical.
Write $a=j+\tfrac12$, $\kappa=k+\tfrac12$ with $k=j_{12}$, and let
$C_{23}=(S_2+S_3)^2$, whose eigenvalue $l(l+1)$ gives the area
$\log(2l+1)$ of the cut $23|14$.

On the singlets of four spins $j$, $C_{23}$ is tridiagonal in the basis
$|k\rangle$: its eigenvectors are recoupling coefficients, that is $6j$
symbols, and its eigenvalue equation is their three-term recursion in
$k$~\cite[(34.5.11)]{DLMF}, \cite[eq.~(5)]{BLS}. If $e^{i\hat\Theta}$ denotes the shift
$|k\rangle\mapsto|k+1\rangle$, the symbol of $C_{23}$ at large spin is
\begin{equation}\label{eq:symbol}
\lambda^2=(4a^2-\kappa^2)\sin^2\frac\Theta2 ,
\end{equation}
the length of the sixth edge of a tetrahedron with four edges $a$ and a
fifth edge $\kappa$ opposite to it, $\Theta$ being the interior dihedral
angle at the edge $\kappa$; this is the semiclassical form of the
recursion, in which the shift in one spin acts through the dihedral angle
at that edge~\cite{SchultenGordon,BLS}. %

So the variable conjugate to the area label of a cut is, as on the quantum
tetrahedron~\cite{BianchiHaggard}, the dihedral angle
of the tetrahedron at the edge dual to the cut, and the area of the
crossing cut is a function of the two. This is the precise form of the
statement that the skew angle is a dihedral angle. In the construction of
\S\ref{sec:gauging} the frame is a rotor with angle $\hat\epsilon$ and
momentum $\hat p=\mathcal X$; the four-leg space of intertwiners is that
construction with $\mathcal X$ the area label, $\hat\epsilon=\hat\Theta$, and no
logical system besides: it consists of the frame alone, which is why no
subspace of it is recoverable from either side (\S\ref{sec:intrec}). The
commutator of the two areas is the third quantity of the tetrahedron:
$[C_{12},C_{23}]=-4i\,S_1\cdot(S_2\times S_3)$, the triple product, in the
symbol
$\{\kappa^2,\lambda^2\}=24V$ with $V$ the volume, and it is this operator,
for a neighbouring triple of legs, that generates the skew of
\S\ref{sec:intrec}.

The unitary that relates the two bases is, up to signs,
$U_{kl}=\sqrt{(2k+1)(2l+1)}\,\*\{j\,j\,k;\,j\,j\,l\}$, the amplitude that the
Ponzano--Regge model assigns to this tetrahedron~\cite{PR}. Its
asymptotic form~\cite{PR,SchultenGordon,Roberts},
$U_{kl}^2\approx\frac{4\kappa\lambda}{12\pi V}\cos^2\!\big(S_{\rm
Regge}+\tfrac\pi4\big)$ with $S_{\rm Regge}=\sum_e(j_e+\tfrac12)\theta_e$
over the six edges and $\partial S_{\rm Regge}/\partial\kappa$ the exterior
dihedral angle $\pi-\Theta$, is the WKB solution of the
recursion~\cite{SchultenGordon,BLS}. Averaged over the oscillation the envelope gives
\begin{equation}\label{eq:arcsine}
p(\lambda\,|\,\kappa)=\frac{2}{\pi\sqrt{4a^2-\kappa^2-\lambda^2}},\qquad
0\le\lambda\le\lambda_{\max}=\sqrt{4a^2-\kappa^2},
\end{equation}
which is the law of~\eqref{eq:symbol} for a dihedral angle uniform on
$[0,\pi]$: an eigenstate of one area is the invariant state of the frame.
This limit does not need the asymptotics. Write $\lambda=l+\tfrac12$. The
moment $\langle k|C_{23}^m|k\rangle$ is a sum over walks of $m$ steps of
at most one unit in $k$, so it involves only matrix elements within $m/2$
of $k$, and divided by $\lambda_{\max}^2$ these are $\tfrac12$ on the
diagonal and $-\tfrac14$ off it up to terms of order $m/(2j-k)$ and
$1/k^2$, whose first-order part is odd under the reflection of a walk.
Hence $\langle k|C_{23}^m|k\rangle/\lambda_{\max}^{2m}=\binom{2m}{m}4^{-m}
+O(k^{-2}+(2j-k)^{-2})$, the moments of $\sin^2(\Theta/2)$, and since that
law has compact support, the law of $\lambda/\lambda_{\max}$ in the state
$|k\rangle$ tends to~\eqref{eq:arcsine}, with all its moments, whenever
$k\to\infty$ and $2j-k\to\infty$. At fixed $k$ it does not: at $k=0$ the
weights are $(2l+1)/(2j+1)^2$. In the limit $\lambda$ has mean
$(2/\pi)\lambda_{\max}$ and relative spread $\sqrt{\pi^2/8-1}=0.483$,
which is the spread of order one referred to above, while
$\langle\lambda^2\rangle=\lambda_{\max}^2/2-\tfrac18$ exactly. A coherent %
intertwiner is sharp in $\kappa$ and in $\Theta$ to relative order
$j^{-1/2}$; it is the sharply peaked frame state that, in
\S\ref{sec:gauging}, reproduces an ungauged skewed code, and its skew
angle is the dihedral angle of the tetrahedron it describes. The angle is
thus a property of the state and not a parameter of the code.

For five legs the changes of cut compose by the Biedenharn--Elliott
identity~\cite[(34.5.16)]{DLMF}, the move of the Ponzano--Regge model that
replaces two tetrahedra by three~\cite{BLS}. %

\subsection{Recovery, and the skew of a subspace}\label{sec:intrec}
A comparison with~\cite{CCKLP} needs a logical system recoverable from one
side of a cut and a small skew; this subsection asks where intertwiner
codes provide both.
The space of intertwiners is an exact code for every cut that divides the legs. For $n$
legs and a cut into $k$ and $n-k$,
$\mathrm{Inv}=\bigoplus_JM_J\otimes\bar M_J$ with $M_J$ the multiplicity
of $J$ among the $k$ legs, each sector carrying the pair of dimension
$2J+1$: the side with $\bar M_J$ reconstructs $\bigoplus_J\mathrm{End}(\bar M_J)$,
the centre is $J$, and the area operator $\log(2J+1)$ is logical. This is
the structure that reappears for the flux through a cut of a gauged network
in \eqref{eq:gausscut}, where the area is the logarithm of the dimension of
a space of intertwiners. Three consequences follow. For four legs $M_J$ and
$\bar M_J$ are one-dimensional, and every logical state is seen by either side
only through the weights $p_J$. The coherent information of every
subspace toward either side vanishes, as random subspaces at spin
$3$ confirm to $10^{-15}$, numerically; it is the entropy of the side less that of the other side, for the
maximally mixed logical state purified by a reference, and it equals the logarithm
of the logical dimension exactly when the side recovers the subspace. So the
variable conjugate to the area, the dihedral angle of the tetrahedron (\S\ref{sec:pr}), is in neither wedge. A coherence between sectors of
different $J$ is recoverable from neither side for any $n$. And the
proto-area of~\cite{CCKLP} is the mean $\langle\hA\rangle$ of the area operator, linear in the state:
the law \eqref{eq:ccklpfit} has nothing to act on in the full space.

A skew appears for a subspace, as for the quiver code inside $\cH^G$. With
six legs of spin $j$, the cut $123|456$ and intermediate spins $k=j_{12}$,
$k'=j_{45}$, the code $|i\rangle=\sum_J\sqrt{p_J}\,|k_0,J;k_i,J\rangle$,
$i=1,2,3$, with $p_J\propto2J+1$, is exactly recoverable from the legs
$456$ and has a flat $\chi$; the recovery acts on $\bar M_J$ and leaves the pair untouched, which loses nothing (Appendix~\ref{app:spinnet}). We skew it by
$\exp(\epsilon\mathcal V)$ with $\mathcal V=[C_{23},C_{34}]$, $C_{ab}=(S_a+S_b)^2$; up to a factor, $\mathcal V$
is the triple product $S_2\cdot(S_3\times S_4)$: a volume
operator with two legs on one side of the cut and one on the other. At
$j=2$ the squared skew is quadratic in the deformation parameter
($1.2\times10^{-4}$, $5.0\times10^{-4}$, $2.0\times10^{-3}$,
$8.3\times10^{-3}$ at $\epsilon\|\mathcal V\|=0.03,0.06,0.12,0.25$). The basis
vectors $|k,J;k',J\rangle$ carry the phases of the Condon--Shortley
coupling, which are those of the spin network with a Wigner $3j$ symbol at
each node; the one other choice of phases that changes the code is
discussed in Appendix~\ref{app:spinnet}.
The response of this code, and of the code of coherent intertwiners
below, is analysed in \S\ref{sec:intresponse}, after the tools of
\S\ref{sec:response} are in place.

\paragraph{Coherent intertwiners: a small skew at large spin.} A skew
need not be imposed. Take six legs of spin $j$ and the states
$|i\rangle\propto P_0\big(|j,a_1\rangle|j,a_2\rangle|j,a_3\rangle\otimes
|j,b^i_4\rangle|j,b^i_5\rangle|j,b^i_6\rangle\big)$, the projections on
the singlets of products of coherent states with $\sum a+\sum b=0$: the
coherent intertwiners of~\cite{LS} for a polyhedron with six faces. Two
choices of the $b^i$ behave in opposite ways.

\emph{Twist.} Let $b^i$ be one triple rotated about its sum by angles
$\phi_i$, so that the logical variable is the twist of one half of the
polyhedron relative to the other. Since the projection is invariant under
a common rotation, a twist of the legs $456$ is the opposite twist of the
legs $123$: the variable is shared between the sides, as is the dihedral
angle of \S\ref{sec:pr}. When the two halves are congruent the coherent
information vanishes by the symmetry that exchanges them; for a generic
pair of triples and twists of $0^\circ$, $40^\circ$, $80^\circ$ it is
$0.12$, $0.10$, $0.09$ of $\log3$ toward $A$ at $j=\tfrac32,2,\tfrac52$,
and the opposite toward $\bar A$. The twist is recoverable from neither
side.

\emph{Shape.} Let $b^i$ be the three cyclic orders of one generic triple;
this is the \emph{code of coherent intertwiners} of the later sections.
The total spin of the legs $456$ is symmetric in them, so the collective
state that $\bar A$ can see is the same for every $i$, and the logical
variable, the shape of the half $456$ at fixed closure vector, lies in the
factors $\bar M_J$. Exact recovery from $A$ fails only because the three
shapes are not orthogonal within those factors, whose dimension is at most
$2j+1$. For a triple with pairwise angles $40^\circ$, $95^\circ$,
$125^\circ$, for which the three orders differ in $j_{45}$ by about $j/2$,
the coherent information $I_c$ toward $A$ before recovery rises from
$0.844\log3$ at $j=2$ to $0.998\log3$ at $j=6$ and is $\log3$ to three digits
from $j=15$; the spin $J$ through the cut grows in proportion to $j$, with mean
$3.59$ at $j=2$ and $53.76$ at $j=30$ and a spread that grows as $\sqrt j$, from
$0.94$ to $3.60$; and the squared skew $\epsilon^2$, in the frame of the nearest
exact code (\S\ref{sec:tripartite}), is $0.11$ at $j=2$, $1.1\times10^{-3}$ at
$j=6$ and $3.9\times10^{-14}$ at $j=30$, numerically. The overlap of two of the
projected states before they are made orthonormal falls from
$1.8\times10^{-2}$ at $j=2$ to $1.4\times10^{-16}$ at $j=20$.

The squared skew falls by a factor
$1.85$ for each half unit of spin at $j=2$ and $1.65$ at $j=20$, at large
spin about as $e^{-0.96j}$ times a power of $j$, and the area grows as
$\log(2\langle J\rangle+1)$ with a relative spread of $J$ that falls as
$j^{-1/2}$. So codes of coherent
intertwiners do have a regime of small skew at large spin, with the
non-orthogonality of semiclassical shapes in the place of an imposed
generator, provided the logical variable is a shape on one side of the
cut and not the twist across it.

\section{Quiver codes}\label{sec:quiver}

This section defines the code of a quiver gauge theory, the object of the
rest of the paper, and computes its area operator in two examples. The
code is the space of protected chiral operators, realized as a subspace of
a Fock space with the Gauss law and the F-terms as its checks; its area
operator is the logarithm of the dimension of the representations that
cross a cut, and fluctuates at order $1/N^2$; and the code is not a small
skew of an exact code, its small parameter being instead the spacing of
the area spectrum (\S\ref{sec:skew}).

\paragraph{Quiver gauge theories and their chiral rings.}\label{sec:bgquiver}
A quiver is a directed graph. As the field content of a supersymmetric
gauge theory, each node $v$ carries a gauge group $U(N_v)$ and each arrow
from $s$ to $t$ a chiral multiplet in the bifundamental representation,
that is, an $N_s\times N_t$ matrix of fields. The superpotential $W$ is a
sum of traces of products of the matrices around closed paths. Its
derivatives $\partial W/\partial\phi_a$ are the F-terms; in a
supersymmetric vacuum they vanish, and as operators they are descendants,
supersymmetry variations of other operators, so that they and their
multiples drop out of the protected spectrum.
The gauge-invariant holomorphic polynomials in the fields, taken modulo the
F-terms, form the \emph{chiral ring}. Algebraically, the path algebra of
the quiver modulo the F-terms is the Jacobian algebra of $(Q,W)$, and the
chiral ring is the ring of invariant functions on its representations of
rank vector $(N_v)$. By the first fundamental theorem of invariant
theory the invariants are generated by traces of closed
paths~\cite{Procesi,LBP}; at finite $N$ these satisfy trace relations, which
will matter repeatedly.

Such theories arise on D3-branes at a singular point of a Calabi--Yau
threefold~\cite{DouglasMoore,DGM,KS,LNV,KW,MorrisonPlesser,GLR}. At large $N$
they are dual to string theory on $AdS_5$ times the base of the
cone~\cite{KW,Gubser,AFHS,MorrisonPlesser}, which is why their codes are candidates for
holographic codes; the code itself depends only on the quiver and $W$.
The vacuum moduli space of one brane is
the singularity itself, and the chiral ring is its coordinate ring in the
abelian case. The examples used here are cones over del Pezzo surfaces
(Appendix~\ref{app:dp}): the orbifold $\C^3/\Z_3$, the cone over $\mathbb P^2$,
with three nodes and nine arrows $X_i,Y_i,Z_i$ and
$W=\varepsilon_{ijk}\tr X_iY_jZ_k$; the conifold, with two nodes, arrows
$A_i,B_i$ and a quartic superpotential~\cite{KW}; and the cone over
$\mathbb P^1\times\mathbb P^1$. For toric singularities the quiver and its
superpotential are encoded in a brane tiling~\cite{Tilings}, and one
singularity may have several quivers, its \emph{toric
phases}~\cite{FHH}; $\mathbb P^1\times\mathbb P^1$ has two.

With unitary gauge groups each node has an abelian factor. Operators
neutral under all of them are \emph{mesonic}; those charged under them,
built with determinants, are \emph{baryonic}. A Fayet--Iliopoulos
parameter at a node selects a baryonic sector, and corresponds in the
mathematics to King's stability parameter for representations of the
quiver~\cite{King,GLR,ReinekeModuli}.

\paragraph{Error correction.}\label{sec:bgqec}
A code is a subspace $\cC$ of a physical Hilbert space, with projector $P$.
A set of errors $\{E_a\}$ is exactly correctable on $\cC$ if and only if
\begin{equation}\label{eq:KL}
PE_a^\dagger E_bP=c_{ab}\,P
\end{equation}
for a matrix of numbers $c_{ab}$: this is the Knill--Laflamme
condition~\cite{KnillLaflamme}. It says that no measurement of the
operators $E_a^\dagger E_b$ distinguishes one state of the code from
another, so that the environment, which sees which error occurred, learns
nothing about the encoded state. We use the condition in three forms. The
\emph{erasure} of a region, a subset of the degrees of freedom whose
location is known, is correctable when~\eqref{eq:KL} holds for all
operators supported on the region; equivalently the region is uncorrelated
with a reference system that is maximally entangled with the code, which is
the form used in holographic codes~\cite{HaPPY}. The \emph{loss} of a
quantum, for a code built from oscillators, is the set of annihilation
operators; here~\eqref{eq:KL} involves the compressions $PN_fP$ of number
operators, and the condition is that these be multiples of $P$. Finally,
when a symmetry divides the states into charge sectors, operators of
different charge have vanishing matrix elements between states of one
sector, and the off-diagonal part of~\eqref{eq:KL} holds
automatically~\cite{BCCCZ}. Approximate error correction and universal recovery
maps are treated in~\cite{JRSWW,CHPSSW}.

Two refinements are needed. When the condition holds only up to an
operator in the centre of an algebra acting on the code, the code corrects
the algebra and not the whole space, and the central operator plays the
part of an area: this is the structure of holographic codes with gauge
constraints~\cite{Harlow,DMMW,DMW}, and it is where the area operator of this
section comes from. And a code may be defined by two families
of mutually compatible checks arising from a complex, the code being its
homology; this is the pattern of the Calderbank--Shor--Steane construction,
which the homological form of our definition follows (\S\ref{sec:qcoh}).

\subsection{Working definition}
Let $Q=(Q_0,Q_1,s,t)$ be a quiver with superpotential $W$, all ranks equal to
$N$, and let parallel arrows be grouped into multiplets $m$ with flavour space
$F_m$. Fix occupation numbers $n_m$.

\begin{definition}[quiver code, working form]\label{def:quiver} %
The \emph{physical space} is
\begin{equation}
\cH=\bigotimes_m\Sym^{n_m}\!\big(F_m\otimes V_{s(m)}\otimes\bar V_{t(m)}\big),
\qquad V_v\cong\C^N,
\end{equation}
realized as polynomials in the matrix entries with the Bargmann--Fock inner
product. The \emph{Gauss-invariant space} is $\cH^G$, $G=\prod_vU(N)$. For each
arrow $a$ and matrix entry let $D_a$ be the differential operator obtained from
$\partial W/\partial\phi_a$ by replacing every field with the corresponding
derivative. The \emph{code space} is
\begin{equation}
\cC=\{\psi\in\cH^G:\ D_a\psi=0\ \text{for all }a\}.
\end{equation}
\end{definition}

\begin{lemma}\label{lem:fterm} %
Suppose that the F-terms are homogeneous for a grading of which $\cH$ is a
graded piece (the occupation numbers $(n_m)$, or the total degree). Then
$\cC$ is the orthogonal complement in $\cH^G$ of $I_W\cap\cH^G$, where $I_W$ is
the ideal generated by the F-terms. Hence $\dim\cC$ equals the dimension of the
corresponding graded piece of $(\C[\mathrm{Rep}(Q,N)]/I_W)^G$.
\end{lemma}
\begin{proof}
In the Bargmann--Fock inner product multiplication by a coordinate is adjoint
to differentiation, so $D_a\psi=0$ for all $a$ if and only if $\psi\perp I_W$.
Since the F-terms are homogeneous, $I_W$ is a graded ideal, and the orthogonal
projector onto $\cH$, which takes the component of the given grade, maps $I_W$
onto $I_W\cap\cH$. Since $I_W$ is $G$-stable and $G$ is compact, the orthogonal
projector onto $\cH^G$ maps $I_W\cap\cH$ onto $I_W\cap\cH^G$.
\end{proof}
Without the homogeneity the first statement can fail. For a single loop at one
node with $N=1$, $W=x^2/2+x^3/3$ and occupation number one, $\cH=\C x$; the
ideal $(x+x^2)$ contains no nonzero multiple of $x$ alone, so $I_W\cap\cH=0$,
while $D=\partial+\partial^2$ maps $x$ to $1$ and $\cC=0$. Superpotentials with
mass terms, such as the deformation $\mathcal N=2^*$ of~\S\ref{sec:n2star}, are
of this kind. There the code is defined as the complement of the ideal, and it
coincides with the space of states annihilated by the $D_a$, since the
polynomials in $Z$ are orthogonal to the whole ideal
(Proposition~\ref{prop:n2star}).

\subsection{Arrow bipartitions and the area operator}
\begin{figure}[t]
\centering
\begin{tikzpicture}[>={Stealth[length=5pt]},
  node/.style={circle,draw,thick,minimum size=17pt,inner sep=0pt,font=\small},
  bnode/.style={node,double,double distance=1.2pt},
  arr/.style={->,line width=0.5pt},
  cut/.style={->,line width=1.3pt}]
\begin{scope}
\node[bnode] (a1) at (90:1.55) {1};
\node[bnode] (a2) at (330:1.55) {2};
\node[node]  (a3) at (210:1.55) {3};
\foreach \b in {-14,0,14}{
  \draw[cut] (a1) to[bend left=\b] (a2);
  \draw[arr] (a2) to[bend left=\b] (a3);
  \draw[arr] (a3) to[bend left=\b] (a1);}
\node[font=\small] at (38:1.75) {$X_i$};
\node[font=\small] at (270:1.35) {$Y_i$};
\node[font=\small] at (142:1.75) {$Z_i$};
\node[font=\small] at (0,-2.15) {$\mathrm{dP}_0=\mathbb C^3/\mathbb Z_3$, cut $\{X\}$};
\end{scope}
\begin{scope}[xshift=6.2cm,yshift=0.25cm]
\node[bnode] (b1) at (-1.5,0) {1};
\node[bnode] (b2) at (1.5,0) {2};
\draw[cut] (b1) to[bend left=38] (b2);
\draw[cut] (b1) to[bend left=18] (b2);
\draw[arr] (b2) to[bend left=18] (b1);
\draw[arr] (b2) to[bend left=38] (b1);
\node[font=\small] at (0,1.0) {$A_1,A_2$};
\node[font=\small] at (0,-1.0) {$B_1,B_2$};
\node[font=\small] at (0,-2.4) {conifold, cut $\{A\}$};
\end{scope}
\end{tikzpicture}
\caption{The two quivers studied in detail, with the cuts used for the
numerical results. The arrows of the cut are drawn heavy and the nodes at which
arrows of both sides meet are drawn double; the Casimir operators of the groups
at those nodes, acting on the cut, generate the centre, and the area operator
is the logarithm of the dimension of the corresponding representation. Each
line stands for an $N\times N$ matrix of oscillators.}
\label{fig:quivers}
\end{figure}
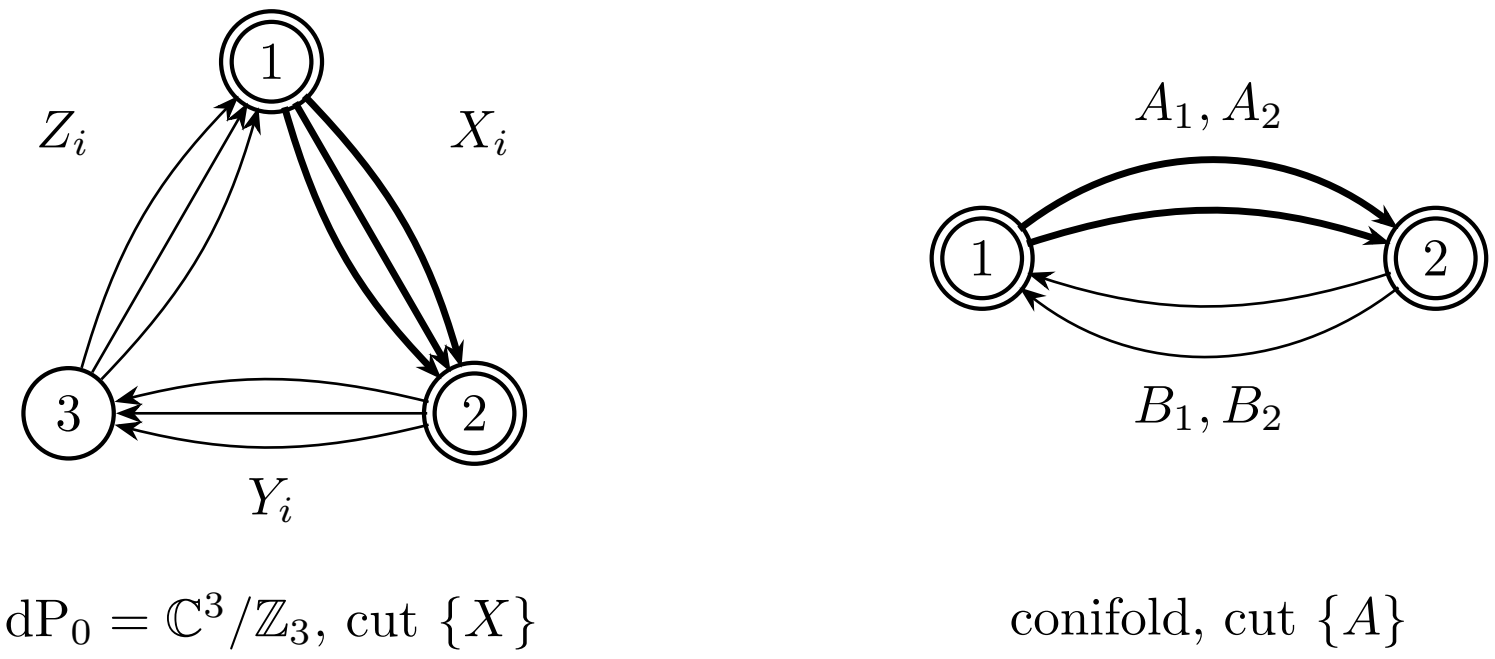

The quivers and cuts used below are shown in figure~\ref{fig:quivers}.
A bipartition of the physical space is a division of the arrows into two
sets, $Q_1=\Sigma\sqcup\bar\Sigma$; we call $\Sigma$ the cut. A node is a
\emph{boundary node} if it meets arrows on both sides. At each boundary node
$v$ the oscillators of the arrows of $\Sigma$ carry a representation of
$U(N)_v$. Let $\alpha=(\alpha_v)$ label its isotypic components (the
subspaces on which it is a multiple of one irreducible representation), the
\emph{sectors}, with projectors $P_\alpha$, and let
$d_\alpha=\prod_v\dim R_{\alpha_v}$ be the dimension of the corresponding
irreducible representation of the groups at the boundary nodes.

\begin{lemma}[block structure; cf.~\cite{Donnelly,DMMW,DMW}]\label{lem:block} %
For $\psi\in\cH^G$,
\begin{equation}
\rho_\Sigma=\bigoplus_\alpha p_\alpha\,\sigma_\alpha\otimes\frac{\mathbf 1_{d_\alpha}}{d_\alpha},
\qquad
S(\Sigma)=H(p)+\langle\hA\rangle+\sum_\alpha p_\alpha S(\sigma_\alpha),
\end{equation}
with $\hA=\sum_\alpha\log d_\alpha\,P_\alpha$.
\end{lemma}
\begin{proof}
Decompose $\cH_\Sigma=\bigoplus_\alpha M_\alpha\otimes R_\alpha$ and
$\cH_{\bar\Sigma}=\bigoplus_\alpha M'_\alpha\otimes R^*_\alpha$. By Schur's lemma
the invariant in $R_\alpha\otimes R_\alpha^*$ is unique and maximally entangled.
\end{proof}

To see how the area depends on the state at large $N$, we expand the
area operator in $1/N$.
\begin{proposition}[expansion of the area operator]\label{prop:thooft} %
For a Young diagram $\lambda\vdash n$ let $S_\lambda(\C^N)$ be the
irreducible representation of $U(N)$ that it labels, $f_\lambda$ the
dimension of the irreducible representation of $S_n$, and $c(\square)$ the
content (column minus row) of a box. Then
\begin{equation}
\log\dim S_\lambda(\C^N)=n\log N+\log\frac{f_\lambda}{n!}
+\sum_{\square\in\lambda}\log\Big(1+\frac{c(\square)}{N}\Big)
= n\log N+\log\frac{f_\lambda}{n!}+\frac{c(\lambda)}{N}+O\!\Big(\frac{n^3}{N^2}\Big),
\end{equation}
where $c(\lambda)=\sum_\square c(\square)$. Hence
$\hA=\hA_{\rm lead}+\hA_0+\hA_1/N+\dots$ with $\hA_0=\sum_v\log(f_{\alpha_v}/n!)$
and $\hA_1=\sum_vc(\alpha_v)$.
\end{proposition}
\begin{proof}
This is the hook-content formula together with $f_\lambda=n!/\prod_\square h(\square)$, with $h(\square)$ the hook length of a box.
\end{proof}

The leading term is a constant on a sector of fixed occupation. At level two
the sectors at each boundary node are the symmetric and antisymmetric squares,
of dimensions $d_S=N(N+1)/2$ and $d_A=N(N-1)/2$; $\hA_0$ is then constant as
well, and
$\Var(\hA)=\log^2\!\frac{N+1}{N-1}\,\Var(\#A)$, where $\#A\in\{0,1,2\}$ counts
the boundary nodes in the antisymmetric sector. Since
$\log\frac{N+1}{N-1}\approx2/N$, the area variance at level two is of order
$1/N^2$. At level three $\hA_0$ fluctuates, and the variance has a part that
does not decrease with $N$.

\subsection{The cases computed}
If $\hA$ behaves as an area, its fluctuations should be suppressed as the
inverse of the central charge $a\propto N^2$, which counts the degrees of
freedom of the theory and is proportional to the inverse of Newton's
constant of the dual. The two examples test the $1/N^2$ law and whether
its coefficient is fixed by $a$.

\paragraph{$\dP_0$.} The quiver of $\C^3/\Z_3$, the cone over the del Pezzo
surface $\dP_0=\mathbb P^2$, has nodes $1,2,3$ and arrows $X_i:1\to2$,
$Y_i:2\to3$, $Z_i:3\to1$ with $i=1,2,3$, superpotential
$W=\varepsilon_{ijk}\tr X_iY_jZ_k$ and central charge $a=3N^2/4$. The link cut takes the quanta on the $X$ arrows as one side and the $Y$ and
$Z$ quanta as the other, and the sectors are labelled by the symmetry type, $S$ or
$A$, of the $X$ quanta at nodes $1$ and $2$.
\begin{itemize}[nosep]
\item Level one (one quantum of each type). The Gauss constraint leaves $27$ states, the
flavour space $(\C^3)^{\otimes3}$ times a chain of maximally entangled pairs
in colour; this is a stabilizer code. The F-terms project the flavour factor
onto $\Sym^3\C^3$, of dimension $10$. The area operator is the constant
$2\log N$.
\item Level two. The invariant space has dimension $216$ for
$N=1$ and $756$ for $N\ge2$, and the code has dimension $28$ and $83$
respectively, in agreement with the count of functions on
$\Sym^N(\C^3/\Z_3)$.
\end{itemize}
The
space of gauge invariants and its division into sectors, $270+108+108+270$,
are the same for all $N\ge2$, as is $\dim\cC$, and the sector weights of the
maximally mixed code state are rational functions of $N$. At each node the invariant colour tensors of the two
incoming and the two outgoing lines are the two pairings, independent for
$N\ge2$; their symmetric and antisymmetric combinations, of norms
$2N(N\pm1)$, are the sectors. In this basis $N$ enters only through
$\vartheta=\frac{N-1}{N+1}$, in the F-term conditions (contracting two lines gives
$N$ for one pairing and $1$ for the other), and $N\to-N$ is $\vartheta\to1/\vartheta$, which
exchanges $S$ and $A$ at every node. Under the flavour $SU(3)$ the code is
$2\cdot[6,0]\oplus[2,2]$, of dimension $28+28+27$, for every $N\ge2$ and in
the limit $N\to\infty$: the two copies of $[6,0]$ are the flavour-symmetric
states of colour type $SS$ and $AA$, and the $[2,2]$ multiplet carries
sector weights $w_\alpha$, which tend to $(\frac29,\frac5{18},\frac5{18},\frac29)$.
Hence $83\,p_\alpha=28\,[\alpha\in\{SS,AA\}]+27\,w_\alpha$, and
\begin{equation}\label{eq:dp0weights}
p_{SS,AA}=\frac{204N^3\mp63N^2-38N\pm9}{166N(3N^2-1)},\qquad
p_{SA}=p_{AS}=\frac{45(N^2-1)}{166(3N^2-1)}
\end{equation}
exactly; the formula was also checked on the full
$756$-dimensional problem in exact arithmetic for $N\le14$. %

As $N\to\infty$ the weights $(p_{SS},p_{SA},p_{AS},p_{AA})$ tend to $(34,\tfrac{15}2,\tfrac{15}2,34)/83$. The sum
$p_{SS}+p_{AA}=\frac{2(102N^2-19)}{83(3N^2-1)}$ and the weight $p_{SA}$ are
even in $N$. The difference $p_{AA}-p_{SS}=\frac{9(7N^2-1)}{83N(3N^2-1)}$ is
odd, so the weights of $SS$ and $AA$ approach each other only as $1/N$:
$N(p_{AA}-p_{SS})\to21/83$. Since
$\Var(\#A)=p_{SS}+p_{AA}-(p_{AA}-p_{SS})^2=\frac{68}{83}+\frac{389}{6889N^2}+O(N^{-4})$
and $N^2\log^2\frac{N+1}{N-1}=4+\frac{8}{3N^2}+O(N^{-4})$, the quantity
$N^2\Var(\hA)$ tends to $272/83=3.277$ ($4.03$ at $N=2$). %

At $N=\infty$ the limit can be
read off by hand: distinct trace structures are orthogonal, the code consists
of the single traces with fully symmetric flavour ($\Sym^6\C^3$, dimension
$28$) and the double traces with flavour in $\Sym^2(\Sym^3\C^3)$ ($55$), the
colour swaps at nodes $1$ and $2$ change the number of traces and have zero
trace on the code, and their product, which on Bose-symmetric states is the
exchange of the two $X$ flavours, has trace $28+25=53$; so
$p_{SS}=p_{AA}=\frac14(1+\frac{53}{83})$ and
$p_{SA}=p_{AS}=\frac14(1-\frac{53}{83})$.

\begin{figure}[t]
\centering
\includegraphics[width=0.62\textwidth]{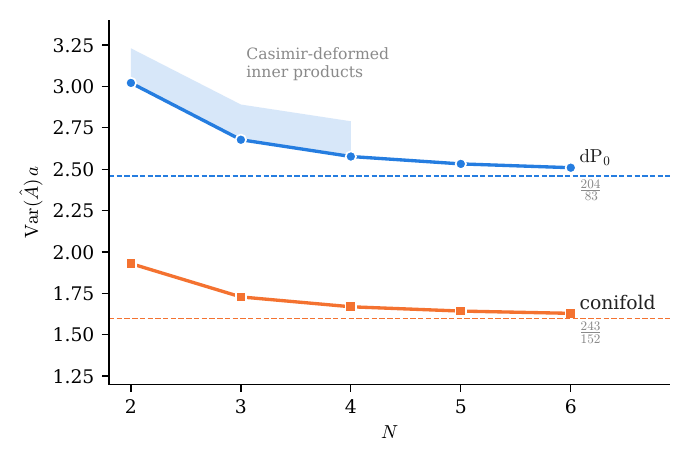}
\caption{The area variance at level two multiplied by the central charge $a$,
for the maximally mixed code state. For $\dP_0$ the values are exact,
$\tfrac34N^2\log^2\frac{N+1}{N-1}\Var(\#A)$ with the weights~\eqref{eq:dp0weights},
and the dashed line is their limit, $\tfrac{204}{83}=\tfrac34\cdot\tfrac{272}{83}$; the %
band shows the largest value found when the inner product is deformed by a
Casimir weight (\S\ref{sec:inner}), computed for $N\le4$. For the conifold the
values are exact, $\tfrac{27}{64}\cdot\tfrac{18}{19}N^2\log^2\frac{N+1}{N-1}$,
with limit $\tfrac{243}{152}$. Both curves are flat at large $N$, which is the
$1/N^2$ law, and they tend to different constants, which is the failure of the
proposal that $\Var(\hA)\,a$ is universal.}
\label{fig:variance}
\end{figure}

The sector
projectors do not preserve $\cC$: they act on the two copies of $[6,0]$ as
projectors and on the $[2,2]$ multiplet as $w_\alpha$ times the identity, so
their compressions fail to be projectors by $\sqrt{27}\,w_\alpha(1-w_\alpha)$
in Frobenius norm. The largest deviation tends to $65\sqrt3/108=1.042$. The %
leakage of the area operator nevertheless tends to zero, because the spacing
of its eigenvalues, $\log\frac{N+1}{N-1}$, does. The area operator exists on the
code only as a compression, whose variance is given in \S\ref{sec:skew}. The %
$\dP_0$ code is an approximate code in the sense of~\cite{CCKLP}. The area
variance of this code and of the conifold code below, multiplied by the central charge, is shown in
figure~\ref{fig:variance}.

The $1/N^2$ law does not depend on the choice of the free inner product.
Under the Casimir weight $h=e^{-tC}$ of \S\ref{sec:inner}, with $C$ the sum
of the quadratic Casimirs of the boundary nodes acting on $\Sigma$, which for
$\dP_0$ at level two takes the values $\pm2$ per node relative to its mean, the
sector weights of the maximally mixed code state move by order one for
$|t|\le1$, but $N^2\Var(\hA)$ changes by at most $8.3\%$ for $N\le4$,
numerically; the band in figure~\ref{fig:variance} shows the largest value.
The $1/N^2$ law is thus a property of the eigenvalue spacing of $\hA$ and is
insensitive to the inner product within this family.

\paragraph{Conifold.} The quiver has nodes $1,2$ and arrows $A_i:1\to2$,
$B_i:2\to1$ with $i=1,2$, superpotential
$W=\varepsilon^{ij}\varepsilon^{kl}\tr A_iB_kA_jB_l$ and central charge
$a=27N^2/64$~\cite{KW,Gubser}. The cut is the set of $A$ arrows.
\begin{itemize}[nosep]
\item Level two: $\dim\cH^G=20$, $\dim\cC=19$ ($N\ge2$); the removed state is
$W$ itself. The sector weights are $(9/19,1/38,1/38,9/19)$ for every $N\ge2$;
they do not depend on $N$. %
In the basis used for $\dP_0$, the two pairings of the $A$ with the $B$
indices at each node, whose symmetric and antisymmetric combinations are
the sectors, exchanging the two $A$ quanta multiplies by the product of the
two node signs, so the flavour state of each pair is symmetric in $SS$ and
$AA$ and antisymmetric in $SA$ and $AS$: the sectors of $\cH^G$ have
dimensions $9,1,1,9$. The F-terms meet $\cH^G$ only in $W$, since
$\tr A_m\partial_{A_i}W$ and $\tr B_m\partial_{B_k}W$ are antisymmetric in
their two flavours. $W$ is antisymmetric in both flavour pairs, so it lies in
$SA\oplus AS$, with weight $\tfrac12$ on each, because the node norms
$2N(N\pm1)$ enter both as the same product. Hence
$19\,p_\alpha=\dim\cH^G_\alpha-\langle W|\Pi_\alpha|W\rangle/\langle W|W\rangle$,
which gives these weights, and
$\Var(\#A)=18/19$ and $\Var(\hA)N^2=\tfrac{18}{19}N^2\log^2\frac{N+1}{N-1}\to72/19$.
Since $W$ lies where $\#A=1$, the area operator commutes with
the code projector.
\item Level three: $\dim\cH^G=60,84$ and $\dim\cC=52,72$ for $N=2$, $N\ge3$.
Without the factor $N^2$, $\Var(\hA)=3.26,1.80$ and $\Var(\hA_0)=0.438,0.437$ at $N=3,4$.
\end{itemize}

\paragraph{Comparison.} $\Var(\hA)\,a$ tends to $204/83\approx2.46$ for $\dP_0$ and
to $243/152\approx1.60$ for the conifold. The $1/N^2$ arises from Young-diagram contents with an
$O(1)$ quiver-dependent coefficient that does not track $1/a$, so the
coefficient of the area variance is not fixed by the central charge.

\paragraph{Method.} Two independent implementations were used: one in which
states are polynomials in the matrix entries, and one in an
occupation-number basis with sparse constraint matrices, which serves
\S\ref{sec:fi} and \S\ref{sec:vector}. They agree on the conifold at $N=2$
at levels two and three, and $\dim\cH^G$ and $\dim\cC_0$ agree with
independent counts. Both are described, with the checks and the range
reached, in Appendix~\ref{app:m-impl}.

\subsection{The defect}\label{sec:defect}
Let $P$ be the projector onto $\cC_0$ and define the defect by
$\dfc^2=\frac1{\dim\cC}\tr\big(P\hA(1-P)\hA P\big)$, the mean squared norm of the
component of $\hA\psi$ outside the code.
\begin{proposition}\label{prop:defect} %
(i) $\dfc=0$ if and only if $I_W\cap\cH^G$ is invariant under $\hA$.
(ii) $\dfc\le\tfrac12(A_{\max}-A_{\min})$, the half-width of the spectrum of
$\hA$ on $\cH^G$. In particular $\dfc\le\log\frac{N+1}{N-1}$ at level two.
\end{proposition}
\begin{proof}
(i) $\hA$ is self-adjoint and preserves $\cH^G$, and by Lemma~\ref{lem:fterm}
the orthogonal complement of $\cC_0$ in $\cH^G$ is $I_W\cap\cH^G$. (ii) The
leakage is unchanged by subtracting a constant from $\hA$; take the midpoint of
the spectrum.
\end{proof}
This explains the two cases. For the conifold at level two and $\zeta=0$ the
ideal contributes the single state $W$, which lies in the two mixed sectors,
where $\hA$ takes the single value $\log d_S+\log d_A$; so $W$ is an eigenvector
and $\dfc=0$. For $\dP_0$ the ideal contributes $673$ states that are not
adapted to the area sectors. There the measured values are
$\dfc^2=0.148,0.065,0.037$ for $N=2,3,4$, that is $\dfc^2N^2\approx0.59$ in
each case: the code is approximate at order $1/N$ and becomes exact as
$N\to\infty$ at fixed occupation. The same holds off the wall for the conifold
(\S\ref{sec:fi}).

\subsection{The quiver code as a skewed code}\label{sec:skew}
The codes of~\cite{CCKLP} are rotations $e^{i\epsilon \mathcal X}V^{(0)}$ of an exact
code, and it is shown there that this form is equivalent to an approximate
Knill--Laflamme condition. A quiver code with non-zero defect can be put in
the same form, and the comparison shows in what respect it is, and is not,
a small perturbation of an exact code. In this subsection $\mathcal X$ is the
generator of the skew and $\epsilon$ its angle, as in \S\ref{sec:gauging};
$\epsilon^2$ is not the squared skew.

Let $\Pi_\alpha$ be the projectors on the sectors of the cut, so that
$\hA=\sum_\alpha a_\alpha\Pi_\alpha$, and let $P_0$ be a projector of rank
$\dim\cC$ on $\cH^G$ that commutes with every $\Pi_\alpha$. A code with projector
$P_0$ is exact in the sense that its defect vanishes. If
$P=e^{i\epsilon \mathcal X}P_0e^{-i\epsilon \mathcal X}$ then, to leading order in $\epsilon$,
\begin{equation}\label{eq:skewdefect}
\dfc^2=\frac{\epsilon^2}{\dim\cC}\,\bigl\|(1-P_0)\,[\mathcal X,\hA]\,P_0\bigr\|^2 ,
\end{equation}
the norm being the Hilbert--Schmidt norm: the defect is the skew angle times
the part of the commutator of the generator with the area operator that
leaves the code. A generator that commutes with $\hA$ produces no defect.

For a given code there is a canonical choice. Among the projectors of rank
$\dim\cC$ commuting with the $\Pi_\alpha$ take $P_0$ nearest to $P$, that is, with
$\tr PP_0$ largest; it is spanned by the eigenvectors of the operators
$\Pi_\alpha P\Pi_\alpha$ with the $\dim\cC$ largest eigenvalues. The direct rotation
from $P_0$ to $P$ is $e^{i\epsilon \mathcal X}$, with $\epsilon \mathcal X$ determined by the
principal angles between the two subspaces. For $\C^3/\Z_3$ at level two,
with the link cut and sectors labelled by
the symmetry of the two colour indices, $P_0$ has $28$ states in $SS$ and
$55$ in $AA$, and $27$ angles are non-zero, for $N=2$ to $5$; the largest
angle is $0.808$, $0.911$, $0.956$, $0.982$, the r.m.s.\ angle rises from
$0.461$ to $0.560$ and $\dfc^2N^2$ falls from $0.594$ to $0.581$,
numerically. %
Three things are seen. Of the $83$ states of the code, $56$ lie exactly in
a single sector and $27$ do not; these are the two copies of $[6,0]$ and the
$[2,2]$ multiplet above~\eqref{eq:dp0weights}. For those $27$ the angles are of order
one and do not decrease with $N$; the generator $\mathcal X$ is entirely
off-diagonal in the sectors. The quiver code is therefore not a skew of an
exact code by a small angle: like the singlet code of \S\ref{sec:singlet},
which is a skew through $\arccos(1/\sqrt3)\approx0.955$, it is far from the
perturbative regime of~\cite{CCKLP}, and~\eqref{eq:skewdefect} overestimates
the defect by a factor of $2.4$ to $3.7$. Finally, the defect is nevertheless
small, of order $1/N$, and for a different reason: the eigenvalues of the
area operator differ by at most $2\log\frac{N+1}{N-1}\approx4/N$, so that the
commutator in~\eqref{eq:skewdefect} is of order $1/N$ whatever the angle.
The small parameter of these codes is the spacing of the area spectrum and
not the angle of the skew. The compressed operator $P\hA P$ has the full
range of the area spectrum, since the code contains states of pure $SS$ and
of pure $AA$ type.

\paragraph{The skew and the dynamics.} The generator of the skew has a
direct meaning when the code is the kernel of a positive operator $G$, as it
is for $\C^3/\Z_3$, where $G=\sum_aD_a^\dagger D_a$ is the one-loop
dilatation operator (\S\ref{sec:dp0}). For $\psi$ in the code,
$G\hA\psi=[G,\hA]\psi$, so the component of $\hA\psi$ outside the code is
$G^+[G,\hA]\psi$, and
\begin{equation}\label{eq:defectdyn}
\dfc^2=\frac1{\dim\cC}\,\tr\Bigl(P\,[G,\hA]^\dagger\,(G^+)^2\,[G,\hA]\,P\Bigr).
\end{equation}
This is exact. The defect is %
therefore the failure of the area operator to commute with the operator
whose kernel defines the code. Equation~\eqref{eq:defectdyn} has the form
of the curvature formula~\eqref{eq:Fformula}, with the derivative of $G$
along a coupling replaced by its derivative $i[G,\hA]$ along the flow
$e^{it\hA}$ generated by the area operator: $\dim\cC\,\dfc^2\,dt^2$ is the metric,
in the sense of the quantum geometric tensor, of the family of codes
$e^{it\hA}\cC$. An exact code is one that this flow leaves in place. The
same structure appears in \S\ref{sec:susy}, where the leakage of a number
operator is the curvature of the code bundle in the direction that the
operator generates.

\paragraph{Area, bulk entropy and the division of the code.} On $\cH^G$ the
entropy formula of Lemma~\ref{lem:block} is an exact Ryu--Takayanagi formula with
a central area operator: $\cH^G=\bigoplus_\alpha M_\alpha\otimes\bar M_\alpha$,
with $M_\alpha$ the flavour space of the quanta in the cut and
$\bar M_\alpha$ the multiplicity space of the complement, and for any state
the entropy of the cut is $\langle\hA\rangle$ plus the entropy of the state
on the algebra $\bigoplus_\alpha\mathrm{End}(M_\alpha)$. The sectors are the
analogue of states of fixed area~\cite{DHM}. The code is a subspace of
$\cH^G$ that the algebra does not preserve. For the maximally mixed state
of the code, with a reference $R$ that purifies it, $\langle\hA\rangle$ follows
from~\eqref{eq:dp0weights}, and for $N=2$ to $5$ the bulk term
$S(\Sigma)-\langle\hA\rangle$ is $2.79$ to $2.83$, $I(R{:}\Sigma)$ falls from
$3.18$ to $3.15$ and $I(R{:}\bar\Sigma)$ rises from $5.66$ to $5.69$,
numerically. %
The area term grows as $4\log N$ while the bulk term is independent of $N$
to within one per cent and close to its maximum $\log18$, the logarithm of
$\sum_\alpha\dim M_\alpha=18$, the total dimension of the flavour spaces of the cut. The mutual informations, which sum
to $2\log\dim\cC$, show that the division of the logical information between
the two sides does not depend on $N$ either. The commutator of the dynamics
with the area operator is
$\|[G,\hA]\|/\|G\|=3\log\frac{N+1}{N-1}\,\bigl(\frac{N^2-1}{113N^2+54}\bigr)^{1/2}$
in Frobenius norm, which falls as $6/(\sqrt{113}\,N)=0.564/N$. %

The variance of the area in the code separates into two parts,
\begin{equation}
\frac1{\dim\cC}\tr(P\hA^2P)-\langle\hA\rangle^2=\Var\bigl(P\hA P\bigr)+\dfc^2 ,
\end{equation}
the variance of the eigenvalues of the compressed operator and the leakage.
The first is the dependence of the area on the logical state: $P\hA P$ is a
logical operator that is not a multiple of the identity, whose variance
tends to $\frac{56}{83}$ times the square of the spacing
$\log\frac{N+1}{N-1}$ of the area spectrum ($\frac{14}{83}$ of the square of
its range). The second is the part of the fluctuation that no logical
operator accounts for; it comes from the $[2,2]$ multiplet alone and tends
to $\frac{12}{83}$ times the square of the spacing. The leakage fraction, the
share of the second, rises from $0.147$ at $N=2$ to $0.172$ at $N=5$ and tends to $\frac{3}{17}=0.176$. %

\paragraph{Reading in gravitational terms.} With $1/N^2$ in the place of
Newton's constant these statements have familiar counterparts, which we
record as an interpretation and not as a result. The space $\cH^G$ is
kinematical: on it the area is a central, superselected quantity and the
Ryu--Takayanagi formula is exact, as for states of fixed area. The code is
the space of states annihilated by the dynamics, and the dynamics does not
commute with the area, by an amount of order $1/N$; physical states are
then superpositions of areas, through angles of order one, while the
fluctuation of the area is small because its spectrum is finely spaced.
The dependence of the area on the logical state, the operator $P\hA P$, is
the counterpart of linearized back-reaction: it is linear in the state, is
of order $1/N$, and does not commute with the logical operators supported
on the cut. The flow $e^{it\hA}$ is the counterpart of the relative boost
conjugate to the area, and the defect measures how far the code moves under
it.

\paragraph{Comparison with the proto-area.} In~\cite{CCKLP} the proto-area is the
entropy of a region less the entropy of the bulk state recovered from it
by the best recovery, and its dependence on the bulk entropy is not linear.
The operator $\hA$ gives an area term whose expectation is linear in the
state: over random logical states of entropy $s$ its mean does not depend
on $s$, while the bulk term rises from $2.65$ to $2.83$ as $s$ goes from $0$
to $\log\dim\cC$ ($N=3$). The two notions agree for exact codes and need not
agree here. To compare them one needs the recovery, and for that a division
of the logical system into the parts recoverable from each side; the code
has prime dimension $83$ and no such tensor factorization, so the division
must be made at the level of algebras. A symmetric substitute, half the
mutual information of the two sides, which equals the area term for an
exact subsystem code with a product bulk state, is not usable:
numerically, for $N\le5$, it falls with $s$ because it also counts the
correlations of the logical state across the cut.

\paragraph{The recoverable algebras.} The division can be computed. On
$\cH^G=\bigoplus_\alpha M_\alpha\otimes\bar M_\alpha$ the operators
supported on the cut form $\bigoplus_\alpha\mathrm{End}(M_\alpha)$, of dimension
$90$, and those supported on the complement form
$\bigoplus_\alpha\mathrm{End}(\bar M_\alpha)$, of dimension $6642$, of which $4608$
act non-trivially on the code; the two share the centre spanned by the four
sector projectors. A logical operator is exactly reconstructible on a side
when it is the compression of an operator of that side commuting with $P$.
For $N=2,\dots,5$ the only such operators, on either side, are the scalars:
the exact recoverable algebras are trivial, and complementary recovery in
the sense of operator-algebra error correction~\cite{BKK,Harlow} holds only
approximately. To grade the approximation, let
$\lambda(O)=\bigl(\|(1-P)OP\|^2+\|(1-P)O^{T}P\|^2\bigr)/
\bigl(\|OP\|^2+\|O^{T}P\|^2\bigr)$ be the relative leakage of $O$. Its
spectrum on each side begins with one operator and then octets. For $N=2$ to
$5$ the first operator has relative leakage $0.088$ to $0.158$ on the cut and
$0.007$ to $0.025$ on the complement, and the octets $0.430$ to $0.445$ on the
cut and $0.147$ to $0.195$ on the complement, numerically. %
On the cut the single nearly preserved operator is central, a combination
of the sector projectors that separates the doubly symmetric sector from
the rest (coefficients $-1$, $0.28$, $0.28$, $0.77$ on the four sectors at
$N=5$): a two-valued coarsening of $\hA$. On the complement the first
operator is the same one improved by a non-central admixture (weight in the
centre $0.92$ to $0.86$). The next levels are octets, which we read as
partial charges of the flavour $SU(3)$ on one side of the cut; the total
charges commute with $P$ and the partial ones do not. This identification
rests on the multiplicities only. Nothing else lies below $0.13$ on the
complement or below $0.43$ on the cut. The picture is therefore that of a
code whose approximate centre is one classical bit of area, readable from
either side, with no quantum logical algebra attached to the cut and none
exactly attached to its complement. The leakages of the central operator
grow slowly with $N$ and appear to saturate, in line with the largest principal
angles above. The coherent information of the maximally mixed code toward
the complement, $I(R\!:\!\bar\Sigma)-\log\dim\cC$, is $1.24$ to $1.27$
nats, against $\log 83=4.42$ for exact recovery, so some quantum information is recoverable there in
the asymptotic sense, but not as an algebra of this single copy. The
proto-area of~\cite{CCKLP} for these codes is thus a matter of optimized
approximate recovery, not of algebraic reconstruction.

\paragraph{Recovery and the proto-area.} We have carried out the
optimization in the simplest form. For a region $A$ and a logical state
$\rho$ on a subcode, purified by a reference $R$, let
$I_c=S(\rho_A)-S(\rho_{\bar A})$ be the coherent information toward $A$.
Maximizing over subcodes of dimension $k$ with the maximally mixed state
(converged ascent on the Grassmannian from many random starts,
$N=2,\dots,5$) gives, toward the complement of the cut, the following.
One qubit is recovered exactly: a single maximum, with entanglement
infidelity of the Petz map~\cite{Petz,BarnumKnill} below $10^{-13}$. For $k=3$ and $4$ there are
many isolated local maxima, one for nearly every start
(\S\ref{sec:qutrit}). A qutrit is recovered
to a Petz infidelity equal to its squared skew, from $0.03\%$ to
$0.6\%$ over the maxima, and $k=4$ to $9$--$10\%$. For $8\le k\le 32$ the
maximum is again unique, on a plateau $I_c=1.35$--$1.37$ nats, after which
$I_c$ falls to the value $1.24$--$1.27$ of the whole code. Toward the cut
no subcode has positive coherent information. Apart from the skew of the
qutrit, these figures do not depend appreciably on $N$, numerically. %

We evaluated two versions of the proto-area: with the entropy of the
recovered bulk state taken
as $I_c$, and with it taken as the entropy of the state returned by the Petz
recovery built on the maximally mixed state of the subcode. For the first
there is an identity valid for any code: the proto-area is then
$S(\rho_{\bar A})$, and its excess over the average for an ensemble of pure
logical states realizing $\rho$ is the Holevo information about the logical
state that reaches $\bar A$. It is therefore non-negative, and vanishes
exactly when $A$ recovers the subcode. In both versions, on the complement
of the cut, the proto-area less $\langle\hA\rangle$ rises monotonically
with the entropy $s=\log j$ of logical states maximally mixed on random
$j$-dimensional subspaces: on the exactly recovered qubit not at all; on
the best subcode with $k=4$ by $0.012$--$0.016$ (coherent) and
$0.24$--$0.26$ (Petz) between $s=0$ and $s=\log4$; on the whole code by
$0.13$--$0.14$ and $0.80$--$0.82$. The part carried by the sector label is
below $0.02$ throughout. In sign and monotonicity this is the behaviour
found in~\cite{CCKLP}.

For the code as a whole the mechanism differs from theirs in two respects. First, the rotation from the
nearest sector-adapted code to the code, which removes the defect $\dfc$,
has almost no effect on recovery: along it $I_c/\log k$ changes by at most $0.03$ and the rise of the
proto-area by less than a third, and the sector-adapted code is itself
far from recoverable. The defect measures the failure of the area operator
to be logical; the failure of recovery across the cut has a different
origin, the entanglement of logical states between the two factors of each
sector imposed by the F-terms. Second, there is no small parameter: the
exactly recoverable part is a qubit in a code of dimension $83$, and neither
it nor the errors scale with $N$ at this occupation. The comparison
with~\cite{CCKLP} at the level of coefficients, their coefficient $c_2$ of $f_2$ and the
non-local magic, would require a regime in which a large part of the code is
recoverable up to a small skew; level two with the link cut is not such
a regime.

The test of~\cite{CCKLP} on the part of the code that is recoverable up to a
small skew, the nearly recovered qutrit, is in \S\ref{sec:response}.

\paragraph{Cautions.} The nearest sector-adapted code becomes less well
determined as $N$ grows, the gap that separates the $\dim\cC$ chosen eigenvalues
from the rest falling from $0.25$ at $N=2$ to $0.04$ at $N=5$. The
exact code $P_0$ is not a stabilizer code and its spectrum is not flat, so
that it already has an area operator; the dependence of the area on the
state then has a part that comes from the sector label, present for $P_0$,
and a part that comes from the skew, and only the second is of the kind
studied in~\cite{CCKLP}. These cautions rest on numerical results for
$N\le5$.

\subsection{Q-cohomology form of the definition}\label{sec:qcoh}
The working definition keeps the degree-zero part of a complex. The whole
complex is needed where protected states leave degree zero, on the walls
of the $\beta$-deformation (\S\ref{sec:beta}) and under Seiberg duality
outside the stable range (\S\ref{sec:seiberg}), and it presents the code
as the ground space of a supersymmetric Hamiltonian with two families of
checks, as in a CSS code.

\paragraph{The homological description.}\label{sec:bghom}
The quotient of a polynomial ring by an ideal can be resolved: one adjoins
an odd generator for each generator of the ideal, with a differential that
sends it to that generator, and the homology of the resulting Koszul
complex in degree zero is the quotient. If the generators of the ideal
satisfy relations, the complex has homology in higher degree, and Tate's
construction adjoins further generators to remove it. For the F-terms of a
quiver there are always such relations, one for each node, because $W$ is
gauge invariant. The resulting Koszul--Tate complex, with one odd generator
for each arrow and one even generator of degree two for each node, is the
complex of antifields of the Batalin--Vilkovisky formalism, and in the
language of algebra it is the complex of representations of the Ginzburg
differential graded algebra of $(Q,W)$~\cite{Ginzburg}. Its gauge-invariant
homology is the \emph{representation homology} of~\cite{BKR,BR}. In degree
zero it is the chiral ring; the higher degrees are the fermionic partners
that appear in the supersymmetric cohomology of the gauge theory.

Two facts are used. The cyclic homology of the Ginzburg algebra is
invariant under mutation~\cite{Keller98,KY}, and it maps to the
representation homology by trace maps that are isomorphisms onto the
generators when the rank is large compared with the degree, the
\emph{stable range}~\cite{BR}. Outside that range trace relations intervene.

We adopt the full $Q$-cohomology, with $U(N)$ nodes; here $Q$ is the
supercharge, represented by $\delta$, and not the quiver. For each arrow $a$
introduce an odd generator $\theta_a$ (the antifield of $\phi_a$), transforming
as $\partial W/\partial\phi_a$, and for each node $v$ an even adjoint generator
$c^*_v$ of homological degree $2$ (the antifield of the ghost). The
Koszul--Tate differential is
\begin{equation}
\delta\theta_a=\frac{\partial W}{\partial\phi_a},\qquad
\delta c^*_v=\mu_v:=\sum_{s(a)=v}\phi_a\theta_a-\sum_{t(a)=v}\theta_a\phi_a ,
\end{equation}
where $\mu_v$ is the Noether cycle of the node $v$; $\delta\mu_v=0$ because $W$
is gauge invariant.

\begin{definition}[quiver code, homological form]\label{def:homological}
Let $K_\bullet=\big(\C[\phi,c^*]\otimes\Lambda[\theta]\big)^G$ in a fixed charge
sector, with the Fock inner product. The code space is the harmonic space
$\cC_\bullet=\ker(\delta\delta^\dagger+\delta^\dagger\delta)\cong H_\bullet(K,\delta)$.
\end{definition}

\begin{remark}
\begin{enumerate}[label=(\roman*),nosep]
\item $\cC_0$ is the bosonic code of Definition~\ref{def:quiver}: in degree $0$,
harmonic means $\delta^\dagger\psi=0$, which is $D_a\psi=0$.
\item $\cC_\bullet$ is the ground space of the supersymmetric Hamiltonian
$\{\delta,\delta^\dagger\}$, and the construction is of CSS type, with $\delta$
and $\delta^\dagger$ as the two families of checks. For an abelian
stabilizer code the corresponding construction, with one fermionic mode for
each check and the code as the harmonic space of degree zero, is given
in~\cite{LinSupercharge}; the present complex differs in that the checks do
not commute, the differential is that of the gauge theory, and the
generators $c^*_v$ of degree two are required for the homology to be that of
the gauge-invariant problem.
\item Lemma~\ref{lem:block} and Proposition~\ref{prop:thooft} use only gauge
invariance and hold in every degree.
\item The graded Euler characteristic of $K_\bullet$ is an integral over the gauge
group of a plethystic exponential~\cite{BFHH}, of the form of an index. It is not the full
superconformal index~\cite{KMMR,Romelsberger}, since only the letters $\phi$, $\theta$ and $c^*$ enter,
and it is not invariant under Seiberg duality outside the stable range: the
two phases of $\mathbb P^1\times\mathbb P^1$ have different Euler
characteristics in the cases of \S\ref{sec:nonab} where the level exceeds $N$.
\item $K_\bullet$ is the invariant part of the functions on the representation
scheme of the Ginzburg dg algebra of $(Q,W)$; see \S\ref{sec:stable}.
\item Every infinitesimal symmetry of $W$ gives a $1$-cycle. Gauge symmetries are
killed by $c^*$; global symmetries survive and give the current multiplets,
dual to bulk gauge fields.
\end{enumerate}
\end{remark}

\paragraph{Homology of $\dP_0$.} The table gives the dimensions of the complex and of its
homology in each degree, from numerical ranks, at level $n$, the sector with $n$
quanta of each of $X$, $Y$, $Z$ (charge $(n,n,n)$).
\begin{center}
\begin{tabular}{cccl}
\toprule
$n$ & $N$ & $\dim K_\bullet$ & $\dim H_\bullet$\\
\midrule
1 & $1,2$ & $27,27,3$ & $10,\ 8,\ 1$\\
2 & $1$ & $216,486,378,108,6$ & $28,\ 45,\ 30,\ 8,\ 1$\\
2 & $2,3$ & $756,1458,864,162,9$ & $83,\ 115,\ 48,\ 8,\ 1$\\
3 & $1$ & $1000,3240,4374,3189,1296,243,10$ & $55,\ 108,\ 91,\ 55,\ 32,\ 8,\ 1$\\
\bottomrule
\end{tabular}
\end{center}
At $n=1$ the eight classes in degree $1$ are the $SU(3)$ flavour currents.
Without $c^*$ the degree-$1$ homology at $n=1$ is $10$-dimensional; the two
extra classes are the relative $U(1)$ Noether cycles. The element
$u=\sum_v\tr c^*_v$ is closed because the overall $U(1)$ acts trivially, and it
accounts for the top classes ($1$, $8$) in each row. It is removed by passing to
$G/U(1)$: replacing $\tr c^*_{v_0}$ by $u$ as a generator exhibits
$K_\bullet=K'_\bullet\otimes\C[u]$ as complexes, with $K'$ the Koszul--Tate
complex of $G/U(1)$ and $\delta u=0$, so by the K\"unneth formula
$H_\bullet(K)=H_\bullet(K')\otimes\C[u]$. The homology of $K'$ therefore has
dimensions $(10,8)$, $(28,45,20)$, $(83,115,38)$ and $(55,108,63,10,2)$ in the
four rows. For $N=1$ this was confirmed by computing $K'$ directly, with one
ghost antifield omitted.
The homology at $(2,2,2)$ is the same for $N=2$ and
$N=3$. Degree-$2$ homology is non-zero: the F-terms are not a complete
intersection even after accounting for symmetries, so the derived structure is
essential.

The construction of the complex and the rank computations are described in Appendix~\ref{app:m-koszul}.

\section{The response of the proto-area}\label{sec:response}
For a region $A=A_1\otimes A_2$ that recovers a logical system on $A_1$,
the proto-area of~\cite{CCKLP} is $S_{PA}=S(\rho_A)-S(\sigma_{A_1})$, the
entropy of the region less that of the recovered logical state. For an
exact code it does not depend on the logical state, as the area term of a
stabilizer code does not depend on the bulk state. For a code that is a
small skew of an exact one it does, and~\cite{CCKLP} find at second order
a dependence on the logical spectrum through the function $f_2$
of~\eqref{eq:f12}, with a coefficient that they relate to the non-local
magic of the code. This dependence is the form that~\cite{CCKLP} propose
for back-reaction in a code, and its coefficient says which property of the code makes the area
respond to the bulk state. This section tests the statement
of~\cite{CCKLP} on the codes of this paper and determines what else can
happen. The skew is defined only after a recovery, a unitary on $A$; in
its frame the code is $\mathbf 1\otimes|\chi\rangle+K$, with $\chi$ the
reference state on $A_2\otimes\bar A$ and $K$ the skew, of squared norm
$d\,\epsilon^2$ for logical dimension $d$. Two recoveries are natural: the
one that minimizes $\epsilon^2$, which gives the nearest exact code, and
that of~\cite{CCKLP}, which maximizes the coherent information of the
channel into $A_1$; they agree at leading order for a flat $\chi$. The
numbers for the ring and for the colour cut at two quanta are in the frame of the nearest exact code, the other
numbers at the recovery reached by ascent of the coherent information;
where the levels of $\chi$ are not very unequal the two give
$b_2/\epsilon^2$ within a few per cent (Appendix~\ref{app:numerics}); on the
link-cut qutrit they agree to four digits, and on the colour cut
$\epsilon^2$ agrees to $0.6\%$. %
The results are these.
\begin{itemize}
\item A Hermitian skew within the supports of $\chi$ that commutes with
$\chi_{A_2}$ gives $S_{PA}(\mathrm{flat})-\langle S_{PA}(\lambda)\rangle
=\frac{d^2}{d^2-1}\epsilon^2f_2(\lambda)$ for every spectrum of $\chi$,
proved at second order in Corollary~\ref{cor:universal}. This is the
mechanism of~\cite{CCKLP}. Numerically, it is the whole response for the cut
through a link of $\C^3/\Z_3$ (\S\ref{sec:qutrit}).
\item A skew into sectors of the flux, or Schmidt levels, that $\chi$ does
not occupy gives a different response
(Proposition~\ref{prop:sector}), in closed form for a single map
(Proposition~\ref{prop:rank1}); for a qubit $f_2$ fits it with a
coefficient between $\tfrac43$ and $2$. Numerically, this is the response of the lattice cuts and
of the colour cut at low occupation (\S\ref{sec:ring}, \S\ref{sec:lattice},
\S\ref{sec:colour}).
\item A skew between levels of very different weight, or one that leaves
the logical information recoverable, gives little or no response, so that
$b_2/\epsilon^2$ can lie well below $d^2/(d^2-1)$, as for the code of
intertwiners (\S\ref{sec:intresponse}).
\end{itemize}
We call the responses of the first two items responses of the first and
of the second kind. The general statement is Proposition~\ref{prop:levels}; the codes are
compared in \S\ref{sec:responsecodes}, and the numerical methods are in
Appendix~\ref{app:numerics}.

\subsection{The link cut of $\C^3/\Z_3$: a recoverable qutrit}\label{sec:qutrit}
On the nearly recoverable qutrit of \S\ref{sec:skew} ($\C^3/\Z_3$ at level
two, the link cut) the setting
of~\cite{CCKLP} holds as stated, and their result can be tested. The
result holds: at every choice of the qutrit the response is $\tfrac98\epsilon^2$,
the value $d^2/(d^2-1)$ of \S\ref{sec:coefficient}, although $\chi$ is not
flat. The complement of the cut has blocks
of dimension $45,36,36,45$, each divisible by three, so
$A=A_1\otimes A_2$ with $A_1=\C^3$ and $A_2$ of dimension $54$, and
$\bar A$ is the cut, of dimension $18$. The logical qutrit is a subcode
of largest coherent information toward $A$, and it is not unique: the
coherent information has isolated local maxima on the Grassmannian, one
for nearly every random start, each isolated up to the action of the real
flavour $SO(3)$, along which everything below is constant: at the best maximum for each $N$ the Hessian has exactly
three zero modes, the tangents of the orbit, numerically. We therefore state the results
per maximum: first what holds at every maximum, then the ranges over
$43$ maxima sampled from the best to the worst found at $N=2,\dots,5$. We
optimize a unitary on $A$, block-diagonal in the sectors, to maximize the
coherent information of the recovered channel into $A_1$; it reaches
$1.050$ to $1.096$, against $\log3=1.099$, falling linearly with $\epsilon^2$
along the maxima.

In the recovered frame the encoding is $\mathbf 1\otimes|\chi\rangle+K$ with
$|\chi\rangle\in A_2\otimes\bar A$ of full Schmidt rank $18$, whose entropy
depends on $N$ but hardly on the maximum ($2.63$--$2.67$ at $N=2$, $2.84$--$2.86$
at $N=5$, against $\log18=2.89$), and a skew of squared norm
$\epsilon^2=\|K\|^2/3$ that is fixed by the coherent information of the
code channel alone,
\[
\epsilon^2=\tfrac12\big(\log3-I_c\big)\big(1+O(\epsilon)\big),
\]
by Proposition~\ref{prop:complement} below, since $\chi$ has full rank and
the skew lies within its levels or between levels of nearly equal weight
($\langle f\rangle-1=0.0004$ to $0.0027$ in~\eqref{eq:icskew}).
The skew itself
depends on the maximum: $\epsilon^2=1.1\times10^{-3}$ to
$5.4\times10^{-3}$ at $N=2$ and $2.8\times10^{-4}$ to $5.2\times10^{-3}$ at
$N=5$, with medians $2.8\times10^{-3}$ and $1.9\times10^{-3}$.
Following~\cite{CCKLP} we split the skew using
$M=\tr_{\bar A}(K\langle\chi|)$: the anti-Hermitian part of $M$ on the
support of $\chi$ (their $J$) and the part leaving the support are
generated to first order by unitaries on $A$, and the Hermitian part
(their $D$) is not. In the frame of the nearest exact code the skew is all
$D$, as their optimal recovery requires at leading order; after the ascent
of the coherent information the squared norm of $J$ is $1$--$5\times10^{-5}$
of that of $D$ (Appendix~\ref{app:numerics}). %

The proto-area $S(\rho_A)-S(\sigma_{A_1})$, averaged over Haar-random
logical bases for twelve non-flat logical spectra $\lambda$ ($2000$ samples each),
satisfies at every maximum
\begin{equation}\label{eq:ccklpfit}
S_{PA}(\text{flat})-\langle S_{PA}(\lambda)\rangle=b_1f_1(\lambda)+b_2f_2(\lambda),
\qquad b_2=\big(\tfrac98-6.4\,\epsilon^2\big)\epsilon^2,\quad |b_1|\le0.14\,\epsilon^2,
\end{equation}
with $f_1,f_2$ the functions~\eqref{eq:f12} and $R^2\ge0.996$; $f_2$ alone
fits as well and $f_1$ alone does not ($R^2=0.96$--$0.98$). The coefficient
of $f_2$, from $2000$ unitaries with a control variate, is
$b_2/\epsilon^2=1.088$ to $1.124$ over the $43$ maxima. Along the maxima it
follows $1.124-6.4\,\epsilon^2$ (correlation $-0.99$), with intercept
$1.124$--$1.125$ at each $N$, which is $\tfrac98$; $b_1$ is at the level
of the sampling error. In absolute terms $b_2$ is a property of the maximum,
$3\times10^{-4}$ to $6\times10^{-3}$. With $D=M+M^{\dagger}$ and
$N_D=\tr D^2-\tfrac13\tr_{A_2}(\tr_{A_1}D)^2$, the quantity that
\cite{CCKLP} identify with the tripartite non-local magic of the Choi state
at this order, $N_D/\epsilon^2$ depends on the maximum ($0.50$--$0.84$),
and so does $b_2/N_D=1.30$--$2.24$, while $b_2/\epsilon^2$ does not.
So on the part of the quiver code that is recoverable up to a small skew
the response is that of~\cite{CCKLP}, numerically. %

\subsection{The coefficient for a flat reference state}\label{sec:coefficient}
For a reference state $\chi$ that is flat and
of full rank $d_\chi$ on $A_2$ and on $\bar A$, the second-order formula
of~\cite{CCKLP} (their Appendix~A.2) gives, in our normalization,
\begin{equation}\label{eq:prefactor}
b_2=\frac{d\,d_\chi}{4(d^2-1)}\,N_D ,
\end{equation}
with $d$ the logical dimension; synthetic codes confirm it, numerically. It has a simple consequence. After the optimal recovery the skew
that remains is of the type that enters $N_D$; if none of it acts
trivially on the logical factor, $N_D=4d\epsilon^2/d_\chi$ and
\begin{equation}\label{eq:universal}
b_2=\frac{d^2}{d^2-1}\,\epsilon^2 ,
\end{equation}
that is, $\tfrac43$, $\tfrac98$, $\tfrac{16}{15}$ of $\epsilon^2$ for
$d=2,3,4$.
At this order the quantity that~\cite{CCKLP} relate to non-local magic is
the squared norm of the part of the skew that no recovery on $A$ removes,
and the response of the proto-area is that norm times a number that
depends on the logical dimension alone. The qutrit above, at
$1.09$--$1.12$ against $\tfrac98$, is of this kind.

The codes of this paper depart from the assumptions in two ways.
(i) The reference state $\chi$ is not flat. Then~\eqref{eq:prefactor},
with $d_\chi$ the rank, overestimates $b_2$ (with $d_\chi$ replaced by
$1/\tr\chi_{A_2}^2$ it is right to about $15\%$); on the qutrit of
\S\ref{sec:qutrit} it gives $b_2/N_D=1.69$ at the rank and $1.09$--$1.58$ at
the effective rank, against the measured $1.30$--$2.24$. What
replaces~\eqref{eq:universal} is the subject of \S\ref{sec:levels}.
(ii) In a code with sectors the skew can move weight to a value of the
sector label, or to a Schmidt level, that $\chi$ does not occupy, a change that
both sides read and that no recovery on $A$ undoes. For gauge-invariant codes
the sector label is the flux through the cut, so this is a response to a
change in the distribution of the area operator, which the formula
of~\cite{CCKLP}, with one sector of full rank, does not contain; it is
the subject of \S\ref{sec:sectorterm}. Conversely, a part of the skew
that changes $\chi$ and leaves the logical information recoverable counts
in $\epsilon^2$ and gives no response. These statements hold on synthetic
codes, numerically.

\subsection{Skew into a sector that the reference state does not occupy}\label{sec:sectorterm}
The response in (ii) can be derived by the method of~\cite{CCKLP}.

\begin{proposition}[response to a skew into a new sector]\label{prop:sector} %
Let the code states be $|i\rangle_{A_1}|\chi\rangle$ in a sector in which
$\chi$ is flat of rank $r$, plus $X|i\rangle$ in a second sector that
$\chi$ does not occupy, with $X$ of first order in the skew. For a logical
state $\rho$ put $\ell(\rho)=\tr(X^\dagger X\rho)$,
$\Phi(\rho)=\tr_{\bar A}(X\rho X^\dagger)$, the state of $A$ in the new
sector, and $\Psi(\rho)$ its image on $A_1$ under the recovery in that
sector. Then, up to terms of fourth order,
\begin{equation}\label{eq:sectorpa}
S_{PA}(\rho)=(1-\ell)\log r+\ell-\tr\Phi\log\Phi+\tr\big(\Psi(\rho)\log\rho\big) .
\end{equation}
Averaged over unitaries of the logical system at fixed spectrum $\lambda$,
with $g=\log d-S(\lambda)$ and
$h=-\log d-\tfrac1d\sum_i\log\lambda_i$, so that $f_1=g+h$,
\begin{equation}\label{eq:sectorterm}
S_{PA}(\mathrm{flat})-\langle S_{PA}(\lambda)\rangle
=b\,d\,h(\lambda)-a\,g(\lambda)+\Big[\tilde S\big(\Phi(\tfrac1d)\big)-\big\langle\tilde S(\Phi(\rho))\big\rangle\Big],
\end{equation}
where $\tilde S(\Phi)=-\tr\Phi\log\Phi$ and
\[
a=\frac{d\,t_2-t_1}{d(d^2-1)},\qquad b=\frac{d\,t_1-t_2}{d(d^2-1)},\qquad
t_1=\tr\Psi(\mathbf 1),\quad
t_2=\sum_{i,j}\langle i|\Psi(|i\rangle\langle j|)|j\rangle .
\]
\end{proposition}
\begin{proof}
The state of $A$ is block-diagonal in the sector. Unitarity of the skew
replaces $\rho$ in the first sector by
$\tau=\rho-\tfrac12\{X^\dagger X,\rho\}$, so that block contributes
$-\tr\tau\log\tau+(1-\ell)\log r$ to $S(\rho_A)$ and the second
contributes $-\tr\Phi\log\Phi$. The recovered state is
$\tau+\Psi(\rho)$, and to this order
$S(\tau+\Psi)=-\tr\tau\log\tau-\ell-\tr(\Psi(\rho)\log\rho)$; the
difference is~\eqref{eq:sectorpa}. For the average, $\ell$ has mean
$t_1/d$ whatever $\lambda$, and the integral of
$\tr(\Psi(U\Lambda U^\dagger)\,U\log\Lambda\,U^\dagger)$ over the unitary
group is $a\,\tr(\Lambda\log\Lambda)+b\,\tr\log\Lambda$.
\end{proof}

The term $-\ell\log\epsilon^2$ hidden in $\tr\Phi\log\Phi$ is larger than
the rest but does not depend on the logical state after the average. Of
the three terms of~\eqref{eq:sectorterm}, the first is the leaked weight
times $h$ when the new sector returns none of the logical information to
$A_1$ ($t_2=t_1/d$, so $a=0$ and $b\,d=t_1/d$), and it vanishes, with the
others, when the sector returns all of it. The functions $h$ and $f_2$
have the same singularity, $-\tfrac1d\log\lambda_j$, as an eigenvalue
tends to zero, which is why $f_2$ fits a response that is not of its form.
The simplest case has a closed form.

\begin{proposition}[a single map into a new sector]\label{prop:rank1}
Let the skew outside the reference be $|s\rangle\langle b|$ for one
logical state $|b\rangle$, with $w=\langle s|s\rangle$ and the recovery
recording it on $A_1$ as $|b\rangle$. Then
\begin{equation}\label{eq:rank1}
\begin{aligned}
S_{PA}(\tfrac1d)-\langle S_{PA}(\lambda)\rangle&=w\,r_d(\lambda),\\
r_d(\lambda)&=\frac1d\Big[\Delta_d(\lambda)-H_d+1\Big]+\frac{S(\lambda)-\sum_j\log\lambda_j}{d(d+1)},\\
\Delta_d(\lambda)&=\sum_i\frac{\lambda_i^d\log\lambda_i}{\prod_{j\ne i}(\lambda_i-\lambda_j)},
\end{aligned}
\end{equation}
with $H_d$ the harmonic number, and the skew from the nearest exact code,
which is also its $\mathfrak m$ (\S\ref{sec:tripartite}), is
$\epsilon^2=w(d-1)/d^2$. For $d=2$,
\[
r_2(\lambda)=\frac{\lambda_1^2\log\lambda_1-\lambda_2^2\log\lambda_2}{2(\lambda_1-\lambda_2)}-\frac14
-\frac{(2\lambda_1+\lambda_2)\log\lambda_1+(\lambda_1+2\lambda_2)\log\lambda_2}{6}
\]
and $\epsilon^2=w/4$. The ratio of $w\,r_d$ to $\epsilon^2f_2$ tends to
$d^2/(d^2-1)$ as an eigenvalue tends to zero, and at the flat spectrum
it is $\tfrac32\,d^2/(d^2-1)$: from $2$ to
$\tfrac43$ for a qubit and from $\tfrac{27}{16}$ to $\tfrac98$ for a
qutrit. Near the flat spectrum
\begin{equation}\label{eq:rank1flat}
w\,r_d(\lambda)\simeq\frac{w}{d+1}\,\big(\log d-S(\lambda)\big).
\end{equation}
\end{proposition}
\begin{proof}
In~\eqref{eq:sectorpa}, $\Phi(\rho)=\rho_{bb}$ times a fixed state and
$\Psi(\rho)=w\rho_{bb}|b\rangle\langle b|$, so that up to terms linear in
$\rho$, $S_{PA}=w\,[\rho_{bb}\langle b|\log\rho|b\rangle-\rho_{bb}\log\rho_{bb}]$.
With $p_i=|\langle b|i\rangle|^2$ in the eigenbasis of $\rho$,
$\rho_{bb}=\sum_i\lambda_ip_i$ and
$\langle b|\log\rho|b\rangle=\sum_ip_i\log\lambda_i$, and under the average
$p$ is uniform on the simplex. Then
$\langle p_ip_j\rangle=(1+\delta_{ij})/(d(d+1))$ gives the second term
of $r_d$. For the first, the Hermite--Genocchi formula gives
$\langle\varphi(\sum_i\lambda_ip_i)\rangle=(d-1)!\,\Phi[\lambda_1,\dots,\lambda_d]$,
the divided difference of a function with $\Phi^{(d-1)}=\varphi$; for
$\varphi=x\log x$, $\Phi=x^d(\log x-H_d+1)/d!$, and the divided difference
of $x^d$ at $d$ points is $\sum_i\lambda_i=1$. The part of the skew
proportional to the identity on $A_1$ is a change of the reference state,
which leaves $(|b\rangle\langle b|-\tfrac1d)\otimes|\sigma\rangle$ of
squared norm $w(1-\tfrac1d)$. For~\eqref{eq:rank1flat}, with
$\lambda_i=\tfrac1d+\delta_i$ and $\|\delta\|^2=\sum_i\delta_i^2$, the divided
difference of $g=x^d\log x$ changes at second order by
$g^{(d+1)}(\tfrac1d)\,\|\delta\|^2/(2\,(d+1)!)=d\,\|\delta\|^2/(2(d+1))$, and
$S-\sum_j\log\lambda_j$ by $(d^2-d)\,\|\delta\|^2/2$, so that
$r_d\simeq d\,\|\delta\|^2/(2(d+1))$, while $\log d-S\simeq d\,\|\delta\|^2/2$; the ratio to
$\epsilon^2f_2$ then follows from~\eqref{eq:f12flat}.
\end{proof}
\noindent Sampling and exact codes of this kind with $d=2,3,4$ agree
with~\eqref{eq:rank1}, numerically.

For a qubit the logarithmic singularity of $w\,r_2$ is that of
$\tfrac43\epsilon^2f_2$, and the difference is a bounded function: a
response of this kind passes for the law of~\cite{CCKLP} with a
coefficient between $\tfrac43$ and $2$ that depends on the spectra of the fit ($1.6565$ on the nine qubit spectra of Appendix~\ref{app:numerics}, and $1.3101$ on its twelve
qutrit spectra, where the range is $\tfrac98$ to $\tfrac{27}{16}$). This is what is found for the
lattice cuts and the colour cut at low occupation
(\S\ref{sec:ring}, \S\ref{sec:lattice}, \S\ref{sec:colour}). These two numbers, the single-map
coefficients quoted in what follows, are least-squares fits of $\tfrac{d^2}{d-1}r_d$ by $f_2$ alone;
what is exact is~\eqref{eq:rank1} spectrum by spectrum. %

For several maps the same division holds, and it shows what is universal.
\begin{proposition}[several maps into new sectors]\label{prop:multimap} %
Let $Y$ be the code restricted to the complement of the supports of the
reference levels on both sides, a map of first order from the logical
system to $A_1\otimes A_2^{o}\otimes\bar A^{o}$, with
$\Phi(\rho)=\tr_{\bar A}(Y\rho Y^\dagger)$ and $\Psi=\tr_{A_2}\Phi$ as in
Proposition~\ref{prop:sector}. Put $t_1=\|Y\|^2$,
$t_2=\|\tr_{A_1}Y\|^2$, so that $\mathfrak m$ for the block is
$\epsilon_{oo}^2=(d\,t_1-t_2)/d^2$. Then, up to terms of fourth order,
\begin{equation}\label{eq:multimappa}
S_{PA}(\rho)=S(\chi_{A_2})\,(1-\ell)+\ell+S(A_2|A_1)_{\Phi(\rho)}-D\big(\Psi(\rho)\,\big\|\,\rho\big),
\end{equation}
with $S(A_2|A_1)_\Phi=\tilde S(\Phi)-\tilde S(\Psi)$ and
$D(\Psi\|\rho)=\tr\Psi\log\Psi-\tr\Psi\log\rho$ for the unnormalized
states, and after the average over the logical unitary
\begin{equation}\label{eq:multimap}
S_{PA}(\tfrac1d)-\langle S_{PA}(\lambda)\rangle
=\frac{d^2}{d^2-1}\,\epsilon_{oo}^2\,h(\lambda)-a\,g(\lambda)+E_\Phi(\lambda),
\qquad
E_\Phi(\lambda)=\tilde S\big(\Phi(\tfrac1d)\big)-\big\langle\tilde S(\Phi(\rho))\big\rangle,
\end{equation}
with $a=(d\,t_2-t_1)/(d(d^2-1))$ and $g$, $h$ as in
Proposition~\ref{prop:sector}. The function $E_\Phi$ is non-negative and
bounded, has no singularity as an eigenvalue of $\lambda$ tends to zero,
is additive over blocks of $Y$ with orthogonal images on $A$, is
homogeneous of degree one in $\Phi$, and does not change when $\Phi$ is
multiplied by a fixed state of another factor or composed with an
isometry of $A$. In particular:
\begin{enumerate}[nosep]
\item the part of the response that is singular as an eigenvalue tends to
zero is $\tfrac{d^2}{d^2-1}\,\epsilon_{oo}^2$ times that of $f_2$, for any
number of maps and any $d$: the coefficient of~\cite{CCKLP} with
$\mathfrak m$ for the block;
\item for maps of rank one that both sides tell apart,
$Y=\sum_\beta\sqrt{w_\beta}\,|s_\beta\rangle\langle b_\beta|$ with
$\Phi(\rho)=\sum_\beta w_\beta\langle b_\beta|\rho|b_\beta\rangle\,\sigma_\beta$
and $\sigma_\beta\sigma_{\beta'}=0$ for $\beta\ne\beta'$,
whatever their number, their weights and the logical vectors $b_\beta$,
$E_\Phi=\big(\sum_\beta w_\beta\big)\big[\tfrac1d(\Delta_d(\lambda)-H_d+1)+\tfrac1d\log d\big]$;
if moreover each is recorded on $A_1$ as its own $b_\beta$ then
$t_2=t_1$ and the response is $\big(\sum_\beta w_\beta\big)\,r_d(\lambda)$,
that of~\eqref{eq:rank1} with the same coefficient in units of
$\epsilon_{oo}^2$;
\item for $d=2$ and a block that is pure on $\bar A$, a single map $M$
whose Gram matrix $M^\dagger M$ has eigenvalues $e_1\ge e_2$,
$\langle\tilde S(\Phi)\rangle=\big[I(\lambda_1e_1)-I(\max(\lambda_1e_2,\lambda_2e_1))\big]/\big((\lambda_1-\lambda_2)(e_1-e_2)\big)$
with $D=\lambda_1\lambda_2e_1e_2$ and
$I(\nu)=-\tfrac12\nu^2\log\nu+\tfrac14\nu^2+D\log^2\nu-D\log D\log\nu+\tfrac{D^2}{2\nu^2}\log\tfrac{\nu}{D}+\tfrac{D^2}{4\nu^2}$.
\end{enumerate}
\end{proposition}
\begin{proof}
\eqref{eq:multimappa} is~\eqref{eq:sectorpa} for a reference state of any
spectrum, with $\tilde S(\Phi)+\tr(\Psi\log\rho)$ written as
$[\tilde S(\Phi)-\tilde S(\Psi)]-[\tr\Psi\log\Psi-\tr\Psi\log\rho]$.
In~\eqref{eq:sectorterm}, $b\,d=(d\,t_1-t_2)/(d^2-1)$, and
$t_2=\sum_{i,j}\langle i|\Psi(|i\rangle\langle j|)|j\rangle=\|\tr_{A_1}Y\|^2$,
while the squared norm of $Y$ less its part $\mathbf 1_{A_1}\otimes\tfrac1d\tr_{A_1}Y$
is $t_1-t_2/d$; this gives the first term of~\eqref{eq:multimap}.
$E_\Phi\ge0$ because $\tilde S$ is concave and the average of $\Phi(\rho)$
is $\Phi(\tfrac1d)$; it is continuous on the closed simplex of spectra,
so the singularity is that of $h$, which is that of $f_2$. Homogeneity:
$\tilde S(c\,\Phi)=c\,\tilde S(\Phi)-c\log c\,\tr\Phi$, and the average of
$\tr\Phi(\rho)$ does not depend on $\lambda$; the same argument gives the
invariance under a fixed factor. For statement~2,
$\Phi(\rho)=\bigoplus_\beta w_\beta\langle b_\beta|\rho|b_\beta\rangle$ times fixed states, so each term is the average of $x\log x$ over the simplex
computed in the proof of Proposition~\ref{prop:rank1}, which does not
depend on $b_\beta$, and with $t_2=t_1=w$ the three terms
of~\eqref{eq:multimap} add up to $w\,r_d$. For statement~3 the
eigenvalues of $M\rho M^\dagger$ are the roots of $\nu^2-T\nu+D$, with
$T=c\,(\lambda_1e_1+\lambda_2e_2)+(1-c)(\lambda_1e_2+\lambda_2e_1)$ and
$c$ uniform on $[0,1]$ under the Haar measure; with $T=\nu+D/\nu$ the
integral over $T$ of $-\nu\log\nu-\tfrac D\nu\log\tfrac D\nu$ is elementary.
\end{proof}
\noindent So the coefficient of a fit by $f_2$ is
$\tfrac{d^2}{d^2-1}\kappa_h-\alpha\,\kappa_g+\kappa_E$, where $\kappa_h$
and $\kappa_g$ are the coefficients of $h$ and $g$ on the spectra of the
fit ($1.276$ and $0.693$ for the qubit spectra used here, $1.164$ and
$0.678$ for the qutrit spectra),
$\alpha=a/\epsilon_{oo}^2=d(d\tau-1)/((d^2-1)(d-\tau))$ with
$\tau=t_2/t_1\in[0,d]$, and $\kappa_E$ is that of
$E_\Phi/\epsilon_{oo}^2$. It is a single number, that
of~\eqref{eq:rank1}, when the maps are of rank one, both sides tell
them apart, and each is recorded as its source. Otherwise it depends on
$\tau$ and on $\Phi$: on synthetic blocks it ranges from $1.34$ to
$2.6$ for a qubit and from $1.15$ to $1.97$ for a qutrit, numerically. %

For the
ring with two strings, where three sectors carry $0.83$ to $0.85$ of the block,
each through up to three maps, the sum of the three terms of~\eqref{eq:multimap} is $1.61$ at $k=20$ and at
$k=80$, against $1.66$ for a single map, and the formula exceeds the
measured response by $36\%$ at $k=20$ and $10\%$ at
$k=80$. This excess is the term of fourth order of
Proposition~\ref{prop:fourth}, which applies to the ring exactly (one
reference level, no part of the skew with only one side outside the
supports), and what then remains is the term of sixth order of
Proposition~\ref{prop:sixth}, numerically (\S\ref{sec:ring}). %

The terms neglected in~\eqref{eq:multimappa} can be written down,
because for a skew of this kind the proto-area has an exact form.
\begin{proposition}[the exact form and the terms of fourth order]\label{prop:fourth}
Let the code be $(1+X)(\mathbf 1\otimes|\chi\rangle)+Y$, with $\chi$
normalized, $X$ an operator on $A_1$ times the span of the reference
levels on $A_2$, $Y$ as in Proposition~\ref{prop:multimap}, and no part of
the code with exactly one of $A_2$, $\bar A$ outside the supports of the
levels. Then, with $\tilde\rho=\rho\otimes\chi_{A_2}$ and no condition of
smallness,
\begin{equation}\label{eq:exactpa}
S_{PA}(\rho)=\tilde S\big((1+X)\tilde\rho(1+X)^\dagger\big)+\tilde S\big(\Phi(\rho)\big)
-\tilde S\big(\tr_{A_2}[(1+X)\tilde\rho(1+X)^\dagger]+\Psi(\rho)\big).
\end{equation}
If moreover $X$ has no part orthogonal to $\mathbf 1\otimes|\chi\rangle$,
so that all of the skew is in $Y$, then
$(1+X)\tilde\rho(1+X)^\dagger=\tau\otimes\chi_{A_2}$ up to a unitary of
the logical system, with $\tau=C\rho C$, $C=(1-N)^{1/2}$ and $N=Y^\dagger Y$;
the expansion has only even orders, and, for $\rho>0$ and $\|N\|<1$, in the
eigenbasis of $\rho$,
\begin{equation}\label{eq:fourth}
S_{PA}(\rho)=S^{(2)}(\rho)+\tfrac12\sum_{i,j}L(\lambda_i,\lambda_j)\Big[|\Psi_{ij}|^2-(\lambda_i+\lambda_j)\,\mathrm{Re}\,(N_{ij}\Psi_{ji})\Big]+r_6 ,
\end{equation}
where $S^{(2)}$ is the right side of~\eqref{eq:multimappa} and
\[
|r_6|\le\frac{\tr\Psi^3}{6m^2}+\frac{\|\tau-\rho\|\tr\Psi^2}{2m'^2}+\frac{\tr\Psi\,\|\tau-\rho\|^2}{2m'^2}
+\frac{\tr\Psi\,\|\tau-\rho+\tfrac12\{N,\rho\}\|}{\lambda_{\min}(\rho)},
\]
$m=\lambda_{\min}(\tau)$, $m'=\min(m,\lambda_{\min}(\rho))$, each term of
sixth order. The remainder of the second order has a sign:
$0\le S_{PA}-S^{(2)}-\tr\Psi(\log\tau-\log\rho)\le\tfrac12\sum_{a,b}L(\tau_a,\tau_b)|\Psi_{ab}|^2\le\tr\Psi^2/(2m)$.
\end{proposition}
\noindent The proof is in Appendix~\ref{app:fourth}. The term of fourth
order does not depend on $\chi$, and its size relative to the second is
$\|\Psi\|/\lambda_{\min}(\rho)$, not $\epsilon^2$: the expansion is in the
leaked weight relative to the smallest eigenvalue of the logical state.
With a part of $X$ orthogonal to the reference, \eqref{eq:exactpa}
expanded by the formula of Dalecki\u{\i} and Kre\u{\i}n~\cite{DaleckiiKrein} gives~\eqref{eq:levels} at
second order and terms of third order (Appendix~\ref{app:fourth}); a part
$Y'$ with $A_2$ inside the support and $\bar A$ outside, which does not respond
at second order, adds $\mathcal G=\tr_{\bar A}(Y'\rho Y'^\dagger)$ to the state
on the levels and so, when $X$ has a part orthogonal to the reference, the
term of third order
$-\sum_{a,b}L(p_a,p_b)\,\mathrm{Re}\big(\delta_{1,ab}\,\mathcal G_{ba}\big)$,
with $\delta_1=X\tilde\rho+\tilde\rho X^\dagger$ in the eigenbasis of
$\tilde\rho$ with eigenvalues $p_a$, and at fourth order the coupling
$\sum_{a,\alpha}|G_{a\alpha}|^2(\log\phi_\alpha-\log p_a)/p_a$ of the
eigenvalues $p_a$ of $\tilde\rho$ and $\phi_\alpha$ of $\Phi$, with
$G=\tr_{\bar A}(Y'\rho Y^\dagger)$, which contains $\log\epsilon^2$.
A part with $A_2$ outside and $\bar A$ inside must be removed by the
recovery, which is always possible, or it responds at second order. On
synthetic codes the bound on $r_6$ holds with a margin of $8$ to $11$,
numerically. %

The remainder of~\eqref{eq:fourth} has a closed form of the same kind.
\begin{proposition}[the term of sixth order]\label{prop:sixth} %
In the setting of~\eqref{eq:fourth}, let $R_u=(\rho+u)^{-1}$, and let
$D_2=-\tfrac12\{N,\rho\}$ and $D_4=\tfrac14N\rho N-\tfrac18\{N^2,\rho\}$ be
the parts of second and fourth order of $\tau-\rho$. Up to terms of eighth
order the remainder $r_6$ of~\eqref{eq:fourth} is
\begin{equation}\label{eq:sixth}
S_6(\rho)=\int_0^\infty\tr\Big[\Psi R_uD_4R_u-\int_0^1\Psi R_u(D_2+t\Psi)R_u(D_2+t\Psi)R_u\,dt\Big]du ,
\end{equation}
that is, in the eigenbasis of $\rho$,
\begin{multline*}
S_6=\sum_{i,j}L(\lambda_i,\lambda_j)(D_4)_{ij}\Psi_{ji}\\
+\sum_{i,j,k}\log[\lambda_i,\lambda_j,\lambda_k]\Big[(D_2)_{ij}(D_2)_{jk}\Psi_{ki}+\Psi_{ij}\Psi_{jk}(D_2)_{ki}+\tfrac13\Psi_{ij}\Psi_{jk}\Psi_{ki}\Big],
\end{multline*}
with $\log[x,y,z]=-\int_0^\infty du/\big((x+u)(y+u)(z+u)\big)$ the second
divided difference of $\log$. It does not depend on $\chi$, and of the
outside block only $N$ and $\Psi$ enter; at the flat state
$S_6(\tfrac1d)=-\tfrac1{6d}\tr\big(3\bar\Psi N^2-3\bar\Psi^2N+\bar\Psi^3\big)$
with $\bar\Psi=\Psi(\mathbf 1)$. For $\rho=U\,\mathrm{diag}(\lambda)\,U^\dagger$
it is a polynomial of degree six in the entries of $U$ and six in those of
$\bar U$, so that its average over the logical unitary at fixed spectrum,
and with it the term $R_6(\lambda)=S_6(\tfrac1d)-\langle S_6(\lambda)\rangle$
of the response, is a finite sum over pairs of permutations of at most
six elements, given by the Weingarten formula.
\end{proposition}
\noindent The proof is in Appendix~\ref{app:fourth}. Relative to the
second order the term is of size $(\|\Psi\|/\lambda_{\min}(\rho))^2$, so
that the fits by $f_2$ are set by the steepest spectra. On synthetic codes
of a qubit and of a qutrit the remainder of~\eqref{eq:fourth} relative to
the response, divided by $\epsilon^4$, tends to the ratio $-b(R_6)/b(R_2)$
of the coefficients of the fits by $f_2$ of the terms of sixth and of second
order, and with $S_6$ it is of relative order $\epsilon^6$, numerically. %

\subsection{A reference state of any spectrum}\label{sec:levels}
Proposition~\ref{prop:sector} assumes a flat $\chi$ and treats a sector
as a unit. Neither is right for the lattice cut of \S\ref{sec:ring},
where the sector without flux has two Schmidt levels with weights in the
ratio $49$. The unit that works is the Schmidt level.

\begin{proposition}[response relative to the levels of $\chi$]\label{prop:levels} %
Let $\chi=\sum_m\sqrt{\mu_m}\,|u_m\rangle|v_m\rangle$ on
$A_2\otimes\bar A$, each level $m$ in one sector, and let the code states
be $|i\rangle|\chi\rangle+K|i\rangle$ with $K=(X\otimes\mathbf 1)\chi$,
$X$ an operator of first order on $A_1$ times the span of the $u_m$, which preserves the sector. Write $X=H+\Xi$ with $H$ Hermitian and $\Xi$
anti-Hermitian, and $H^{mn}$, $\Xi^{mn}$ for their $d\times d$ blocks from
level $n$ to level $m$, in the eigenbasis of a logical state $\rho$ with
eigenvalues $\lambda_i$. With $p=\lambda_i\mu_m$, $p'=\lambda_j\mu_n$ and
$L(p,p')=(\log p-\log p')/(p-p')$, $L(p,p)=1/p$,
\begin{equation}\label{eq:levels}
\begin{aligned}
S_{PA}(\rho)&=S(\chi_{A_2})+\ell(\rho)-Q_A+Q_{A_1}+O(X^3),\\
Q_A&=\tfrac12\sum_{m,n}\sum_{i,j}L(p,p')\,\big|H^{mn}_{ij}(p+p')-\Xi^{mn}_{ij}(p-p')\big|^2,\\
Q_{A_1}&=\tfrac12\sum_{i,j}L(\lambda_i,\lambda_j)\,\big|\bar H_{ij}(\lambda_i+\lambda_j)-\bar\Xi_{ij}(\lambda_i-\lambda_j)\big|^2,
\end{aligned}
\end{equation}
where the sum over $m,n$ runs over pairs of levels in the same sector,
$\bar H=\sum_m\mu_mH^{mm}$, $\bar\Xi=\sum_m\mu_m\Xi^{mm}$, and $\ell$ is
linear in $\rho$. The average over unitaries of the logical system at
fixed spectrum follows from
$\langle|(U^\dagger BU)_{ij}|^2\rangle=[d\,\tr B^\dagger B-|\tr B|^2]/(d(d^2-1))$
for $i\ne j$ and $[\tr B^\dagger B+|\tr B|^2]/(d(d+1))$ for $i=j$, and the
average of $\ell$ does not depend on the spectrum.
\end{proposition}
\begin{proof}
For a state with eigenvalues $p_a$ and a perturbation
$\delta=\delta_1+\delta_2$, the entropy is
$S_0-\sum_a\delta_{aa}\log p_a-\tfrac12\sum_{a,b}L(p_a,p_b)|(\delta_1)_{ab}|^2$
to second order. The state of $A$ is
$(1+X)(\rho\otimes\chi_{A_2})(1+X)^\dagger$, with
$(\delta_1)_{ab}=H_{ab}(p_a+p_b)-\Xi_{ab}(p_a-p_b)$, and the recovered state
on $A_1$ is its partial trace, whose first-order part has the same form
with $\bar H$, $\bar\Xi$ and the eigenvalues $\lambda$. The terms in
$\delta_{aa}$ are linear in $\rho$.
\end{proof}
\noindent The remainder of~\eqref{eq:levels} is of third order, given by
the terms of third order of the formula of Dalecki\u{\i} and Kre\u{\i}n applied
to~\eqref{eq:exactpa} (Appendix~\ref{app:fourth}); their closed form, and
what of them survives the average over the logical unitary, are given in
Proposition~\ref{prop:third} below. %
The kernel $L$ is that of the Bogoliubov--Kubo--Mori metric $g$, and with
$\sigma=\rho\otimes\chi_{A_2}$ and $\delta$ the first-order change of the
state of $A$,
$Q_A-Q_{A_1}=\tfrac12\big[g_\sigma(\delta,\delta)-g_{\tr_{A_2}\sigma}(\tr_{A_2}\delta,\tr_{A_2}\delta)\big]$
is the part of that metric lost under the partial trace. At fixed recovery %
the same loss, for a change of the logical state rather than of the code,
is minus the Hessian of the proto-area, and at a product reference it is
the squared norm of the part of the tangent that the Petz map does not
retain~\cite{LiProto}. %

\begin{corollary}[a Hermitian skew that commutes with the reference state]\label{cor:universal} %
If $\Xi=0$ and $H^{mn}=0$ whenever $\mu_m\ne\mu_n$, then to second order
\[
S_{PA}(\tfrac1d)-\langle S_{PA}(\lambda)\rangle=\frac{d^2}{d^2-1}\,\epsilon^2\,f_2(\lambda)
\]
for every spectrum $\mu$ of the reference state, with
$\epsilon^2=\tfrac1d\sum_{m,n}\mu_n\tr(H^{mn\dagger}H^{mn})$ the skew
relative to the nearest exact code.
\end{corollary}
\begin{proof}
For $\mu_m=\mu_n=\mu$, $L(\lambda_i\mu,\lambda_j\mu)=L(\lambda_i,\lambda_j)/\mu$, so with
$g_{ij}=L(\lambda_i,\lambda_j)(\lambda_i+\lambda_j)^2$,
$Q_A-Q_{A_1}=\tfrac12\sum_{i,j}g_{ij}\big[\sum_{m,n}\mu_n|H^{mn}_{ij}|^2-|\bar H_{ij}|^2\big]$.
The terms $i=j$ have $g_{ii}=4\lambda_i$ and an average that does not
depend on $i$, so they do not depend on the spectrum. For $i\ne j$ the
average of $|B_{ij}|^2$ is $[d\tr B^\dagger B-|\tr B|^2]/(d(d^2-1))$, and
$\sum_{i\ne j}g_{ij}=2d\,(f_2(\lambda)+2-2/d)$ from~\eqref{eq:f12}. The
isometry of the code gives $\bar H=0$ at first order, and a block with
$\mu_m=\mu_n$ and $\tr H^{mn}\ne0$ is a change of $\chi$, so that
$\tr H^{mn}=0$ relative to the nearest exact code. What is left is %
$d\sum\mu_n\tr(H^{mn\dagger}H^{mn})/(d^2-1)=d^2\epsilon^2/(d^2-1)$ times
$f_2$.
\end{proof}

\begin{proposition}[the terms of third order]\label{prop:third}
In the setting of Proposition~\ref{prop:fourth}, in the frame of the
nearest exact code ($\sum_m\mu_mX^{mm}=0$), write $X=H+\Xi$ as in
Proposition~\ref{prop:levels}, $\mathcal Q=\Xi^\dagger\Xi+[H,\Xi]$, and $p_a=\lambda_i\mu_m$,
$a=(i,m)$, for the eigenvalues of $\tilde\rho$. Up to terms linear in
$\rho$, the term of third order of $S_{PA}(\rho)$ is, in the eigenbasis
of $\tilde\rho$,
\begin{equation}\label{eq:third}
\sum_{a,b,c}K(p_a,p_b,p_c)\,H_{ab}H_{bc}H_{ca}
-2\sum_{a,b}p_ap_b\,L(p_a,p_b)\,\mathrm{Re}\big(H_{ab}\mathcal Q_{ba}\big),
\end{equation}
with the symmetric kernel
\[
K(x,y,z)=-\frac23\int_0^\infty\frac{(xy+yz+zx)\,u-xyz}{(x+u)(y+u)(z+u)}\,du ,
\]
for which $K(x,x,x)=-\tfrac23x$ and $K(x,x,y)+K(y,y,x)=-\tfrac23(x+y)$.
It does not depend on the part $Y$ outside the levels, and it is odd in
the skew. Under the hypotheses of Corollary~\ref{cor:universal}, with or
without $\tr H^{mn}=0$, its contribution to
$S_{PA}(\tfrac1d)-\langle S_{PA}(\lambda)\rangle$ is
\begin{equation}\label{eq:thirdavg}
-c\,f_3(\lambda),\qquad
f_3(\lambda)=\sum_{i,j,k=1}^dK(\lambda_i,\lambda_j,\lambda_k)+\tfrac23d^2 ,
\end{equation}
where $c=\sum_gw_g\langle\mathrm{Re}\tr(h^g_{12}h^g_{23}h^g_{31})\rangle$, $w_g$ runs
over the distinct weights of $\chi_{A_2}$, $h^g_{ij}$ is the matrix
$(H^{mn}_{ij})$ over the levels of weight $w_g$ in an eigenbasis of the
logical state, and the average is over the logical unitary. For $d=2$,
$f_3=0$: the response has no term of third order, for every spectrum of
$\chi$. For $d\ge3$, $f_3$ is not zero, and if $\tr H^{mn}=0$, then
$c=\sum_gw_g\big[(d^2-2)\tr H_g^3+2\tr(H_g^{\Gamma})^3\big]/\big(d(d^2-1)(d^2-4)\big)$,
with $H_g$ the part of $H$ on the levels of weight $w_g$ and $\Gamma$ the
partial transpose on $A_1$.
\end{proposition}
\noindent The proof is in Appendix~\ref{app:fourth}. So for a logical
qubit Corollary~\ref{cor:universal} holds up to terms of fourth order.
The cancellation is between the terms with the logical indices
$(1,1,2)$ and $(2,2,1)$, which have the same average; state by state they
differ, and the term of third order is constant in $\rho$ only in special
cases (for two levels of equal weight with $\tr H^{mn}=0$ and
$\sum_mH^{mm}=0$ it is $-\tfrac16\tr H^3$). It vanishes for every $\rho$
and every $d$ when the levels split into two classes and $X$ connects
only levels of different classes, as in Corollary~\ref{cor:unequal}.
For a qubit the absence of a term of third order rests on the setting,
which excludes a part $Y'$ with $A_2$ inside the
supports and $\bar A$ outside. With such a part the response of a qubit has a
term of third order: for $X$ Hermitian and diagonal in the levels, with
blocks $x_m$, and $\Omega_m=\sum_bW_{m,b}W_{m,b}^\dagger$ for the blocks
$W_{m,b}$ of $Y'$ from the level $m$ to the states $b$ of $\bar A$ outside, the
term of third order quoted after Proposition~\ref{prop:fourth} contributes
\[
\tfrac23\,f_2(\lambda)\sum_m\tr\big(x_m\Omega_m\big)
\]
to $S_{PA}(\tfrac12)-\langle S_{PA}(\lambda)\rangle$. It has the profile of the
second order and is odd in the skew. The ring with two strings, read with
every level of $\chi$ as a reference level, has such a part, $9\%$ and $4\%$
of its skew at $k=16$ and $32$, and with the skew scaled by $s$ its response
is $b_2(s)f_2$ up to terms of fourth order in $s$ with
$b_2(s)/\epsilon^2(s)$ proportional to $1+0.094\,s$ and $1+0.046\,s$,
numerically.

For
$d=3$, $f_3$ takes both signs, with coefficient $b(f_3)=0.55$ on the twelve
spectra of the fit; on synthetic codes the term of third order is a few per
cent of the second times $\epsilon$, of the sign of a cubic invariant of the
skew and not a property of the levels, numerically. %

\begin{corollary}[levels of unequal weight]\label{cor:unequal}
Let the skew connect two levels $m$, $n$ of weights $\mu_m$ and
$\mu_n=t\mu_m$, in the frame of the nearest exact code, so that
$X^{mn}=x$ and $X^{nm}=t\,x^\dagger$ with $\tr x=0$. Then to second order
\begin{equation}\label{eq:unequal}
S_{PA}(\tfrac1d)-\langle S_{PA}(\lambda)\rangle
=\frac{d}{d^2-1}\,\epsilon^2\,\frac{t}{1+t}\,\big[g_t(\lambda)-g_t(\tfrac1d)\big],
\qquad
g_t(\lambda)=\sum_{i\ne j}\frac{(\lambda_i+\lambda_j)^2}{\lambda_i-t\lambda_j}\,\log\frac{\lambda_i}{t\lambda_j}.
\end{equation}
At $t=1$ this is $\tfrac{d^2}{d^2-1}\epsilon^2f_2$, and for $t\to0$ it is
$\tfrac{d}{d^2-1}\,\epsilon^2\,t\log\tfrac1t\,\big[\sum_{i\ne j}\lambda_j^2/\lambda_i-(d-1)\big]$.
\end{corollary}
\begin{proof}
The removable part of the skew vanishes when
$\mu_nX^{mn}=\mu_m(X^{nm})^\dagger$ (Appendix~\ref{app:numerics}). Then
$(\delta_1)_{(im),(jn)}=x_{ij}\,\mu_n(\lambda_i+\lambda_j)$,
$L(\lambda_i\mu_m,\lambda_j\mu_n)=\mu_m^{-1}\log(\lambda_i/t\lambda_j)/(\lambda_i-t\lambda_j)$,
the two blocks contribute equally to $Q_A$, the terms $i=j$ are linear in
$\lambda$, $Q_{A_1}$ has no contribution, and
$\epsilon^2=\mu_n(1+t)\tr(x^\dagger x)/d$.
\end{proof}
\noindent So a skew that no recovery removes responds less when it
connects levels of unequal weight, at every logical spectrum, but the response falls only slowly with $t$.
\begin{corollary}[the skew between levels of unequal weight]\label{cor:between} %
For $0<t\le1$,
\[
\frac t{1+t}\big[g_t(\lambda)-g_t(\tfrac1d)\big]=\int_0^1\omega_t(s)\,\Phi_s(\lambda)\,ds,\qquad
\omega_t(s)=\frac t{(1-s(1-t))(t+s(1-t))},
\]
with $\Phi_s(\lambda)=\tfrac12\sum_{i\ne j}\big[(\lambda_i+\lambda_j)^2/(s\lambda_i+(1-s)\lambda_j)-\tfrac4d\big]\ge0$ and
$\int_0^1\Phi_s\,ds=d\,f_2$. Hence the response~\eqref{eq:unequal} is non-negative, increases with $t$, and is at most
$\tfrac{d^2}{d^2-1}\epsilon^2f_2(\lambda)$, at every spectrum $\lambda$; its ratio to that value lies between $\tfrac mM\psi(t)$ and
$\tfrac Mm\psi(t)$ when all $\lambda_i$ lie in $[m,M]$, with $\psi(t)=6t\big[(1+t)\log\tfrac1t-2(1-t)\big]/(1-t)^3$, for every $d$,
so it tends to $\psi(t)$ at the flat spectrum; and its coefficient in a fit by $f_2$ is
$\tfrac{d^2}{d^2-1}\phi(t)\epsilon^2$ with $0\le\phi(t)\le1$ increasing, $\phi(1)=1$, for any set of spectra not all flat. If, in the
frame of the nearest exact code, all of the skew lies within the supports of the reference levels, then to second order
\[
\frac{d^2}{d^2-1}\,\mathfrak m\;\le\;b_2=\frac{d^2}{d^2-1}\Big[\mathfrak m+\sum_{\mu_m>\mu_n}\phi(\mu_n/\mu_m)\,\epsilon_{mn}^2\Big]\;\le\;\frac{d^2}{d^2-1}\,\epsilon^2,
\]
with $\epsilon_{mn}^2$ the part of $\epsilon^2$ in the blocks between the levels $m$ and $n$.
\end{corollary}
\begin{proof}
With $L(a,b)=\int_0^1d\theta/(\theta a+(1-\theta)b)$ and $\theta=st/(1-s(1-t))$,
$L(a,tb)=\int_0^1ds/\big((1-s(1-t))(sa+(1-s)b)\big)$; the same for $L(b,ta)$ with $s\to1-s$, and the two prefactors add
up to $\omega_t(s)(1+t)/t$. This gives the integral for each pair $i\ne j$, symmetrized with $\omega_t(s)=\omega_t(1-s)$. The
identity $(a+b)^2=4\big((1-s)a+sb\big)\big(sa+(1-s)b\big)+(1-2s)^2(a-b)^2$, whose first term divided by $sa+(1-s)b$ is
linear and sums over the ordered pairs to $\sum_{i\ne j}\tfrac4d$ since $\sum_i\lambda_i=1$, gives
$\Phi_s(\lambda)=\tfrac12(1-2s)^2\sum_{i\ne j}(\lambda_i-\lambda_j)^2/(s\lambda_i+(1-s)\lambda_j)\ge0$. Further $\omega_1=1$ and
$\partial_t\log\omega_t=s(1-s)(1-t^2)/\big(t(1-s(1-t))(t+s(1-t))\big)\ge0$. If all $\lambda_i$ lie in $[m,M]$ the sum lies between
$\tfrac1M$ and $\tfrac1m$ times $\sum_{i\ne j}(\lambda_i-\lambda_j)^2$, and $3\int_0^1\omega_t(s)(2s-1)^2ds=\psi(t)$. The coefficient of $f_2$ alone is
$\sum f_2y/\sum f_2^2$, monotone in $y$ since $f_2\ge0$ (the case $t=1$). For the bound, $\bar H=\bar\Xi=0$ in this frame,
so $Q_{A_1}=0$ and $Q_A$ is a sum over pairs of levels; the pairs within an eigenspace give $\tfrac{d^2}{d^2-1}\mathfrak m$
(Proposition~\ref{prop:tripartite}, statement~3), and each pair of unequal weights, whose blocks are those of
Corollary~\ref{cor:unequal} in this frame, gives $\tfrac{d^2}{d^2-1}\phi\,\epsilon_{mn}^2$ in the fit.
\end{proof}
\noindent On the twelve qutrit spectra $\phi=0.97$, $0.86$, $0.73$, $0.51$, $0.30$ and $0.08$ at
$t=\tfrac12,\tfrac15,\tfrac1{10},\tfrac1{30},\tfrac1{100},\tfrac1{1000}$; the dependence on the spectrum is no longer that of $f_2$ alone. %
An exact code with a logical qutrit and two levels agrees with~\eqref{eq:unequal}
to $10^{-5}$ for $t$ from $1$ to $10^{-2}$, numerically.

So~\eqref{eq:universal} does not need a flat reference state: it needs a
skew that is Hermitian and block-diagonal in the eigenspaces of
$\chi_{A_2}$. Blocks between levels of different weight bring other
functions of the spectrum, through $L(\lambda_i\mu_m,\lambda_j\mu_n)$, and
an anti-Hermitian part brings $f_1$ in the same way
($\sum_{i\ne j}L(\lambda_i,\lambda_j)(\lambda_i-\lambda_j)^2=2d\,f_1$).

For a flat $\chi$ and no anti-Hermitian part ($\Xi=0$), \eqref{eq:levels} gives the term $c_2f_2$ of~\cite{CCKLP}.
For unequal levels the comparison with their Theorem~4.5 is as follows.
Their operators $D$ and $J$, the commutator and the anticommutator of the
deformation with $|\chi\rangle\langle\chi|$ traced over $\bar A$, have
blocks which in the present normalization are
$D^{mn}=H^{mn}(\mu_m+\mu_n)-\Xi^{mn}(\mu_m-\mu_n)$ and
$J^{mn}=H^{mn}(\mu_m-\mu_n)-\Xi^{mn}(\mu_m+\mu_n)$, and
\begin{equation}\label{eq:levelsJD}
H^{mn}_{ij}(p+p')-\Xi^{mn}_{ij}(p-p')
=\tfrac12(\lambda_i+\lambda_j)\,D^{mn}_{ij}+\tfrac12(\lambda_i-\lambda_j)\,J^{mn}_{ij}.
\end{equation}
The square of the first term gives their coefficients $c_2^{mn}$ with the
functions $f_2^{mn}$, and that of the second their $c_1^{mn}$ with
$f_1^{mn}$; the traces over $A_1$ and the subtraction of $Q_{A_1}$ have
the form of theirs. There is in addition the cross term
$\tfrac14L(p,p')(\lambda_i^2-\lambda_j^2)\,\mathrm{Re}\,(D^{mn}_{ij}\bar J^{mn}_{ij})$,
whose average vanishes for $\mu_m=\mu_n$ and not otherwise, and which we
do not find among the coefficients listed in their appendix.

In an exact
model with a logical qutrit, levels $(0.8,0.2)$ and a random Hermitian
deformation, averaged over the $216$ Clifford unitaries of the qutrit, an
average exact at this order, the cross term is between $12\%$ and $33\%$ of
the response in two instances, numerically. %
The form of their theorem
is not affected, since $\sum_{i,j}L(p,p')(\lambda_i^2-\lambda_j^2)$ is a
combination of $f_1^{mn}$, $f_2^{mn}$ and a constant; what changes is
that the coefficients of these functions are not functions of $J$ alone
and of $D$ alone, and that their signs do not follow block by block.

Note also that a Hermitian skew between levels of unequal weight has a
block $J^{mn}\ne0$: for a reference state that is not flat, the division
into $D$ and $J$ is not the division into what a recovery cannot and can
remove. Their Lemma~4.1, that the optimal recovery is the one for which
the coefficient of $f_1$ vanishes, is stated for a flat $\chi$; for a
general $\chi$ their decomposition is an existence statement, and
Theorem~4.5, like \eqref{eq:levels}, holds in any frame in which the skew
is small. The anti-Hermitian part is kept here, so
that the frame need not be the one that removes it.

Two points of use.
First, \eqref{eq:levels} is in effect an expansion in the skew attached to a level
relative to the weight of that level, $\|K^{m\,\cdot}\|^2/\mu_m$, and a
level for which this is not small is not a reference state: it is
treated with the rest of the skew, exactly in its own block, by
Proposition~\ref{prop:multimap}. A level much heavier than $\epsilon^2$
satisfies the condition, but the converse does not hold when the skew is
spread over many levels: for the six-leg codes of
\S\ref{sec:intrec} the ratio stays below $(\epsilon\|\mathcal V\|)^2$ for every
level at every spin, while the weight of a level falls to $2.2\,\epsilon^2$ at
$j=40$, and the second-order account holds there as at $j=2$, numerically. %
Second, for a $\chi$ that is not flat $\ell(\rho)$ has a part of first
order in the skew whose average vanishes and whose fluctuation dominates
the sampling error of the response; it is subtracted as described in
Appendix~\ref{app:numerics}, and~\eqref{eq:levels} holds on synthetic codes,
numerically.

\subsection{Non-local magic without a Pauli group}\label{sec:tripartite}
The perturbative tripartite non-local magic of~\cite{CCKLP} is the
stabilizer entropy of the recovered Choi state, minimized at leading order
over unitaries on each pair of the factors $A_1$, $A_2$, $\bar A$; their
Theorem~5.1 relates the coefficient of $f_2$ to it. This quantity
requires a Pauli group and a recovered Choi state that is a stabilizer
state. For four spins $\tfrac12$ it is four times the squared
distance to the nearest exact code (\S\ref{sec:singletmagic} and
Proposition~\ref{prop:nlstab}), and near a
stabilizer state $\mathcal M_2$ is four times the squared displacement. This
suggests a definition that needs neither.
\begin{definition}[tripartite part of the skew]\label{def:tripartite} %
Let a region $A=A_1\otimes A_2$ recover a logical system of dimension $d$
on $A_1$, and let $\bar A$ be its complement. In the frame of the nearest
exact code write the encoding isometry as $B+K$, where
$B=\mathbf 1_{A_1}\otimes\chi$ is the exact code, with reference state
$\chi$ on $A_2\otimes\bar A$, and $K$ is the skew, $\|K\|^2=d\,\epsilon^2$.
The \emph{tripartite part of the skew} is
\begin{equation}\label{eq:tripartite}
\mathfrak m=\frac1d\,\min_{T}\big\|K-i\big(T_{A_1A_2}+T_{A_1\bar A}+T_{A_2\bar A}\big)B\big\|^2 ,
\end{equation}
where each $T_{XY}$ runs over the Hermitian operators on $X\otimes Y$.
\end{definition}
\noindent Thus $0\le\mathfrak m\le\epsilon^2$, and $\mathfrak m$ is the
squared distance, at leading order, from the code to the exact codes when a
unitary may act on each pair of $A_1$, $A_2$ and $\bar A$; the minimization
is a linear problem. When the recovered Choi state of the exact code is a
stabilizer state, $\mathcal M_2^{NL}=4\mathfrak m$ at leading order
(Proposition~\ref{prop:nlstab} below). So $\mathfrak m$ takes
the place of the tripartite non-local magic of~\cite{CCKLP} in codes of
gauge invariants, which have no Pauli group. It is not the stabilizer
entropy of states of abelian or non-abelian lattice gauge
theories~\cite{FalcaoMagic,SantraMagic}, nor the
Schmidt-gauge non-local magic of~\cite{TFG,FGSchmidt}. Related
characterizations of tripartite non-local magic are the part of the
quadratic stabilizer R\'enyi coefficient that survives the removal of all
pairwise perturbations~\cite{Lozano} and the flatness of the marginal,
reflected and negativity spectra~\cite{Akella}.
\begin{proposition}\label{prop:tripartite} %
Write $K=(X\otimes\mathbf 1)\chi$ on the support of $\chi$, with blocks
$X^{mn}$ between Schmidt levels as in Proposition~\ref{prop:levels}, and
let $K$ be the displacement of an isometry. Then
\begin{equation}\label{eq:tripartiteform}
\mathfrak m=\frac1d\sum_{E}\mu_E\,\Big\|H_E-\mathbf 1_{A_1}\otimes\tfrac1d\tr_{A_1}H_E\Big\|^2
+\frac1d\,\Big\|K_{oo}-\mathbf 1_{A_1}\otimes\tfrac1d\tr_{A_1}K_{oo}\Big\|^2 ,
\end{equation}
where $E$ runs over the eigenspaces of $\chi_{A_2}$, $\mu_E$ is the
eigenvalue, $H_E$ is the Hermitian part of the block of $X$ within $E$, and
$K_{oo}$ is the part of $K$ outside the support of $\chi$ on both $A_2$ and
$\bar A$. In particular:
\begin{enumerate}[nosep]
\item blocks of the skew between levels of different weight do not
contribute, whatever their form;
\item neither do the parts that leave the support of $\chi$ on one side
only;
\item for a skew within the eigenspaces of $\chi_{A_2}$, of any spectrum,
the response of the proto-area is
$S_{PA}(\tfrac1d)-\langle S_{PA}(\lambda)\rangle=\tfrac{d^2}{d^2-1}\,\mathfrak m\,f_2(\lambda)$
at second order, with no condition on the traces of its blocks; in the
frame of the nearest exact code the skew within an eigenspace is Hermitian.
\end{enumerate}
\end{proposition}
\begin{proof}
The three kinds of generator displace $B$ as follows. $T_{A_1A_2}$ gives
$K=(X\otimes\mathbf 1)\chi$ with $X$ anti-Hermitian, including every
component that leaves the support of $\chi$ on $A_2$ alone. $T_{A_2\bar A}$
gives $\mathbf 1_{A_1}\otimes\delta\chi$ with $\delta\chi$ any vector
tangent to the unit sphere at $\chi$. For $T_{A_1\bar A}=\sum_at_a\otimes u_a$,
$(\mathbf 1\otimes u)\chi=(v\otimes\mathbf 1)\chi$ with
$v_{mn}=\sqrt{\mu_m/\mu_n}\,u_{nm}$, so the displacement has
$X^{mn}=i\sqrt{\mu_m/\mu_n}\,y$ and $X^{nm}=i\sqrt{\mu_n/\mu_m}\,y^\dagger$
with $y=\sum_at_a(u_a)_{nm}$ an arbitrary matrix, that is
$X^{nm}=-(\mu_n/\mu_m)(X^{mn})^\dagger$, together with every component that
leaves the support on $\bar A$ alone. For $\mu_m=\mu_n$ this is again
anti-Hermitian and adds nothing to $T_{A_1A_2}$. For $\mu_n=t\mu_m$,
$t\ne1$, the pair $(K^{mn},K^{nm\dagger})$ is proportional to
$(\sqrt t,-1)$ for $T_{A_1A_2}$ and to $(1,-\sqrt t)$ for $T_{A_1\bar A}$,
which are independent, so the two together remove the block. What is left
within an eigenspace is the Hermitian part less what $T_{A_2\bar A}$
removes, the parts proportional to $\mathbf 1_{A_1}$ that it removes from the
diagonal blocks being tied by the normalization of $\chi$, a condition that $\mathrm{Re}\,\tr B^\dagger K=0$
meets for an isometry; and outside the support on both sides everything but the part
proportional to $\mathbf 1_{A_1}$. Statement~3 is the computation of
Corollary~\ref{cor:universal}, in which the average over unitaries gives
$d\,\tr(H^{mn\dagger}H^{mn})-|\tr H^{mn}|^2$ for each block, which is $d$
times the corresponding term of~\eqref{eq:tripartiteform}. The condition
$\Xi=0$ of Corollary~\ref{cor:universal} holds within the eigenspaces because
$K$ is orthogonal to the displacements by $T_{A_1A_2}$; in another frame an
anti-Hermitian part within an eigenspace, which $\mathfrak m$ does not see,
adds a term in $f_1$.
\end{proof}
The closed form agrees with the direct minimization
of~\eqref{eq:tripartite}, numerically.

When the Choi state of the exact code is a stabilizer state, $\mathfrak m$ is
a quarter of the perturbative non-local magic of~\cite{CCKLP}, and when the
code is also maximally mixed on $\bar A$ it is the whole skew.
\begin{proposition}[non-local magic at a stabilizer Choi state]\label{prop:nlstab}
Let $A=A_1\otimes A_2$ recover a logical system of dimension $d$ on $A_1$, let
$B=\mathbf 1_{A_1}\otimes\chi$ be an exact code whose Choi state $|s\rangle$ is a
stabilizer state, and let the code be $B+K$, depending smoothly on a deformation
with $K\to0$; define $\mathfrak m$ by~\eqref{eq:tripartite} at this $B$. Then at
leading order in the deformation
\begin{equation}\label{eq:nlstab}
\mathcal M_2^{NL}=4\,\mathfrak m .
\end{equation}
If moreover the code is maximally mixed on $\bar A$, then $\mathfrak m=\epsilon^2$ at
leading order, so that $\mathcal M_2^{NL}=4\epsilon^2$ and
$b_2=\frac{d^2}{d^2-1}\,\epsilon^2=\frac{d^2}{4(d^2-1)}\,\mathcal M_2^{NL}$.
\end{proposition}
\begin{proof}
For a unit vector $\psi$ near $|s\rangle$ write $\delta_\perp=(1-|s\rangle\langle s|)\psi$.
Then $\mathcal M_2(\psi)=4\|\delta_\perp\|^2$ at second order, by the expansion of
Appendix~B of~\cite{CCKLP}, which holds at every stabilizer state. With the signs
of the stabilizer group chosen so that $g|s\rangle=|s\rangle$,
$\langle\psi|g|\psi\rangle=1-\|\delta_\perp\|^2+\langle\delta_\perp|g|\delta_\perp\rangle$, and
the last terms sum to zero over the group because $\sum_gg=2^n|s\rangle\langle s|$;
every other Pauli string has $\langle s|P|s\rangle=0$ and contributes at fourth
order. The Choi map $Y\mapsto|Y\rangle=d^{-1/2}\sum_i|i\rangle_r\,Y|i\rangle$ multiplies
norms by $d^{-1/2}$ and commutes with operators on $A_1A_2\bar A$, so
$e^{iT}|B+K\rangle=|s\rangle+|K+iTB\rangle$ up to terms of second order in $K$ and $T$,
which is also why the order of the factors in~\cite{CCKLP} does not matter. Hence
$\mathcal M_2^{NL}=4\min_T\|(1-|s\rangle\langle s|)\,|K+iTB\rangle\|^2$ over
$T=T_{A_1A_2}+T_{A_1\bar A}+T_{A_2\bar A}$. A multiple of the identity, which is
among these generators, changes only the component along $i|s\rangle$. The
component along $|s\rangle$, $\mathrm{Re}\langle s|K\rangle=-\|K\|^2/2d$, is of second
order because the code is an isometry. The projection can therefore be
dropped, and the minimum is $\frac1d\min_T\|K+iTB\|^2=\mathfrak m$.

The reference state $\chi$ is a stabilizer state, as $|s\rangle$ is, so its Schmidt
spectrum is flat. If the code is maximally mixed on $\bar A$, the support of
$\chi$ on $\bar A$ is all of $\bar A$, and $(\mathbf 1\otimes u)\chi=(u^T\otimes\mathbf 1)\chi$
for every operator $u$ on $\bar A$, with $u^T$ its transpose in the Schmidt basis,
an operator on the support of $\chi$ on $A_2$. Every $T_{A_1\bar A}B$ is then a
$T'_{A_1A_2}B$ with $T'$ Hermitian, and the minimum in~\eqref{eq:tripartite} may be
taken over $T_{A_1A_2}+T_{A_2\bar A}$ alone. Their displacements $iT_{A_1A_2}B$ and
$\mathbf 1\otimes iT_{A_2\bar A}\chi$, the latter any vector tangent at $\chi$ to the
unit sphere, span the tangent space at $B$ of the exact codes
$U_A(\mathbf 1\otimes\chi')$, which form a smooth manifold near $B$ because $\chi$ has
full rank on $\bar A$. At leading order $d\epsilon^2$ is the squared distance of $K$
from this space, so $\epsilon^2=\mathfrak m$. In the frame of the nearest exact
code the skew is orthogonal to the same space, so it is Hermitian and lies
within the support of $\chi$, and Corollary~\ref{cor:universal} gives $b_2$.
\end{proof}
\noindent For $\mathcal M_\alpha$ with $\alpha>1$ the factor $4$ becomes $2\alpha/(\alpha-1)$.
At leading order $\mathfrak m$ does not change when $B$ is replaced by the nearest
exact code, which lies within the order of the skew, provided levels of $\chi$
that differ by the order of the skew are counted as one eigenspace (the third
consequence below). For the code of four spins $\tfrac12$ and the cut $123|4$
the hypotheses hold for every deformation (\S\ref{sec:singletmagic}). %

Three consequences of Proposition~\ref{prop:tripartite}. First, statement~3 is Theorem~5.1 of~\cite{CCKLP} for
$\alpha=2$, with $\mathcal M_2^{NL}$ replaced by $4\mathfrak m$, for a reference
state of any spectrum and with no Pauli group; the condition that none of
the skew act trivially on the logical factor, needed
in~\eqref{eq:universal}, is absorbed in the definition. Second, for a
reference state that is not flat the response is not a function of
$\mathfrak m$. A skew between two levels of weights $\mu$ and $t\mu$
that no recovery on $A$ removes has $\mathfrak m=0$ for every $t\ne1$: it
is undone by a unitary on $A_1\otimes\bar A$ together with one on $A$. Yet
the proto-area responds to it, by Corollary~\ref{cor:between}, with
$0.95$ of the full coefficient at $t=\tfrac12$ near the flat spectrum. So the response
of~\cite{CCKLP} has a part not carried by $\mathfrak m$: correlation of the
logical factor with the complement alone, which a flat reference state
cannot distinguish from a unitary on $A$.

Third, $\mathfrak m$ is
not continuous in the spectrum of $\chi$. The generator that removes a
block between levels of ratio $t$ is $(1+t)/(1-t)$ times the block, so
the removal is of leading order only when the splitting of the levels is
large compared with the skew. In the setting of~\cite{CCKLP}, a fixed
exact code and a deformation that tends to zero, this is no restriction.
For a given code it means that $\mathfrak m$ is defined relative to a
resolution of the spectrum of $\chi$ and to a floor below which a level
does not count as part of the support. The two are one scale, set by the
size of the generator on $A_1\otimes\bar A$, and
Definition~\ref{def:regtripartite} below replaces both by a cost on that
generator. In the codes of gauge
invariants the levels of $\chi$ within a sector are degenerate in
multiplets of the colour group, so the eigenspaces are not accidental.

\paragraph{A form without a resolution.} A definition by finite unitaries
on the pairs of factors does not serve: the exact code $B$ is a singular
point of the map from the three unitaries and $\chi$ to the code, and in
the code of Corollary~\ref{cor:unequal} with two levels the squared
distance to $U_{A_1A_2}U_{A_1\bar A}(\mathbf 1\otimes\chi')$, minimized
over the unitaries and $\chi'$, is of order $\epsilon^4$ at every ratio of
the levels, $t=1$ included, where $\mathfrak m=\epsilon^2$, numerically,
for $t$ from $0.2$ to $1$ and
$\epsilon^2$ from $10^{-4}$ to $0.09$; the minimization gives an upper bound on the minimum. %
So $\mathfrak m$ is a property of the tangent directions at $B$, and what
can be asked of a given code is that the generators stay bounded. The
generators on $A$ and on $A_2\otimes\bar A$ are applied exactly in the
frame of the nearest exact code; the one on $A_1\otimes\bar A$ is not.
\begin{definition}[regularized tripartite part]\label{def:regtripartite}
With the notation of Definition~\ref{def:tripartite} and $\eta>0$,
\begin{equation}\label{eq:regtripartite}
\mathfrak m_\eta=\frac1d\,\min_{T}\Big[\big\|K-i\big(T_{A_1A_2}+T_{A_1\bar A}+T_{A_2\bar A}\big)B\big\|^2
+\frac{\eta\,\epsilon^2}{2}\,\big\|T_{A_1\bar A}\big\|_2^2\Big] ,
\end{equation}
with $\|\cdot\|_2$ the Hilbert--Schmidt norm on $A_1\otimes\bar A$.
\end{definition}
\begin{proposition}\label{prop:regtripartite}
Write $K$ in the Schmidt bases of $\chi$, completed to bases of $A_2$ and
$\bar A$ with $\mu=0$ outside the support, and let $K^{mn}$ be its
$d\times d$ block with $A_2$ in level $m$ and $\bar A$ in level $n$. In
the frame of the nearest exact code
\begin{equation}\label{eq:regtripartiteform}
\mathfrak m_\eta=\frac1d\sum_{m,n}w_\eta(\mu_m,\mu_n)\,\Big\|K^{mn}-\tfrac1d\,\tr K^{mn}\Big\|^2,
\qquad
w_\eta(\mu,\mu')=\frac{\eta\,\epsilon^2(\mu+\mu')}{\eta\,\epsilon^2(\mu+\mu')+(\mu-\mu')^2},
\end{equation}
with $w_\eta(0,0)=1$. Moreover:
\begin{enumerate}[nosep]
\item $\mathfrak m_\eta$ does not decrease with $\eta$; it tends to
$\epsilon^2$ as $\eta\to\infty$, and to~\eqref{eq:tripartiteform}, with the
exact eigenspaces and the exact support, as $\eta\to0$ and also, in units
of $\epsilon^2$, as $K\to0$ at fixed $\chi$ and $\eta$;
\item for $\eta>0$ it is continuous in $K$ and $\chi$, in particular where
two levels cross and where the weight of a level tends to zero;
\item the minimizing generator has $\|T_{A_1\bar A}\|_2^2\le d/(2\eta)$;
\item $w_\eta\ge\tfrac12$ exactly when
$(\mu_m-\mu_n)^2\le\eta\,\epsilon^2(\mu_m+\mu_n)$: two levels count as one
eigenspace when their relative splitting is below
$\epsilon\sqrt{\eta/(\mu_m+\mu_n)}$, and a level counts as outside the
support when its weight is below $\eta\,\epsilon^2$.
\end{enumerate}
\end{proposition}
\begin{proof}
For a pair $a=(j,m)$, $b=(i,n)$ take the coordinates
$(K_{ab},\bar K_{ba})$. By the proof of
Proposition~\ref{prop:tripartite} the generator on $A$ displaces the pair
along $(\sqrt{\mu_n},-\sqrt{\mu_m})$ with an arbitrary coefficient, and the
generator on $A_1\otimes\bar A$, with matrix element $\zeta$ between the
two, by $i\zeta\,(\sqrt{\mu_m},-\sqrt{\mu_n})$. The component of the pair
along the unit vector $v=(\sqrt{\mu_m},\sqrt{\mu_n})/\sqrt{\mu_m+\mu_n}$,
which is orthogonal to the first direction, is the part $D_{ab}$ that no
recovery on $A$ removes, and the second displacement has the component
$i\zeta c$ along $v$, with $c=(\mu_m-\mu_n)/\sqrt{\mu_m+\mu_n}$. The first
generator is free and removes what the second produces off $v$; the cost
of $\zeta$ is $\eta\epsilon^2|\zeta|^2$. So the pair contributes
$\min_\zeta\big(|D_{ab}-i\zeta c|^2+\eta\epsilon^2|\zeta|^2\big)
=|D_{ab}|^2\,\eta\epsilon^2/(\eta\epsilon^2+c^2)=w_\eta|D_{ab}|^2$. The part
of $D$ proportional to $\mathbf 1_{A_1}$ is removed by the free generators,
and a traceless $\zeta$ does not restore it; for $\mu_m=\mu_n=0$ no
generator acts. In the frame of the nearest exact code the removable part
vanishes, so that $|D_{ab}|^2=|K_{ab}|^2+|K_{ba}|^2$, which
gives~\eqref{eq:regtripartiteform}. Statements~1, 2 and~4 are read off
$w_\eta$. For~3, the minimizer has
$|\zeta|=|D_{ab}||c|/(\eta\epsilon^2+c^2)\le|D_{ab}|/(2\epsilon\sqrt\eta)$,
and the sum of $|D_{ab}|^2$ over the pairs is at most $d\,\epsilon^2$.
\end{proof}
\noindent The closed form agrees with the direct minimization
of~\eqref{eq:regtripartite}, also in a general frame with $D_{ab}$ in place
of $K_{ab}$, numerically. The parameter $\eta$ is the inverse square of the
largest generator admitted, and we quote $\eta=1$ with the values at
$\tfrac14$ and $4$. It is not removed: where the levels of $\chi$ have no
gap on the scale of the skew the value depends on it, logarithmically.
Nor is $\mathfrak m_\eta$ the quantity to which the proto-area responds when heavy
levels of unequal weight are connected: by Corollary~\ref{cor:unequal} the
response to such a block does not depend on the size of the skew, and the
weight $w_\eta$ does.

For the link-cut qutrit
$\mathfrak m_\eta/\epsilon^2$ depends on the local maximum that defines
the qutrit: it is $0.52$--$0.88$, $0.71$--$0.96$ and $0.88$--$0.99$ for
$\eta=\tfrac14,1,4$ over $43$ maxima ($N=2,\dots,5$), uncorrelated with
$\epsilon^2$. The response is $0.97$--$1.00$ of $\tfrac98\epsilon^2$ at every
one of them; for the six-leg codes at the
smallest deformation $\mathfrak m_\eta/\epsilon^2$ is within $0.01$ of the strict value with a floor at
$\epsilon^2$, $0.165$, $0.288$ and $0.221$ at $j=2,\tfrac52,3$, for the three
values of $\eta$; for two
strings on the ring it is $0.97$, $0.99$, $0.99$ at $k=16,32,64$ for
$\eta=1$ ($0.96$ to $0.99$ over the three values), numerically.

The tripartite part $\mathfrak m$ is symmetric under the exchange of $A_2$ and $\bar A$,
while the skew from the nearest exact code is not. For a pair of entries
of $K$ between levels of weights $\mu_m$ and $\mu_n$, a generator on $A$
displaces the pair along $(\sqrt{\mu_n},-\sqrt{\mu_m})$ and one on
$A_1\otimes\bar A$ along $(\sqrt{\mu_m},-\sqrt{\mu_n})$. For equal weights
the two directions coincide; for a heavy level and a light one they are
nearly orthogonal, the cosine of the angle between them being
$2\sqrt{\mu_m\mu_n}/(\mu_m+\mu_n)$. So the part of the skew between a
heavy level on $A_2$ and a light one on $\bar A$, which the frame of the
nearest exact code leaves, is what a unitary on $A_1\otimes\bar A$
removes: the mirror image of what the recovery on $A$ has removed. On the
ring at densities $0.1$ to $0.3$ a finite unitary on $A_1\otimes\bar A$,
applied to the code in that frame, leaves $0.40$ to $0.68$ of
$\epsilon^2$, within $0.03$ of $\mathfrak m$ with no floor, numerically,
for $k=20$ to $80$. %
The recovery on $A_1\otimes\bar A$ is formal, since no party holds $A_1$
together with $\bar A$: the exchange is a complementarity of the cut, not
a duality of the code.

The same pairs of levels give the skew as the complement sees it, and the
coherent information of the code channel.
\begin{proposition}[the skew and the complement]\label{prop:complement}
Let $V=B+K$ be an encoding isometry in the frame of the nearest exact
code, as in Definition~\ref{def:tripartite}, with
$\chi=\sum_m\sqrt{\mu_m}\,|u_m\rangle|v_m\rangle$, the $u_m$ and $v_m$
completed to bases of $A_2$ and $\bar A$ with $\mu=0$ outside the support,
and $K^{mn}$ the $d\times d$ block of $K$ with $A_2$ in level $m$ and
$\bar A$ in level $n$. Put $\chi_{\bar A}=\tr_{A_2}|\chi\rangle\langle\chi|$
and $\rho^{ij}_{\bar A}=\tr_A\big(V|i\rangle\langle j|V^\dagger\big)$ for an
orthonormal basis $|i\rangle$ of the logical system. As $K\to0$ at fixed
$\chi$:
\begin{enumerate}[nosep]
\item with $K_{oo}$ the part of $K$ outside the support of $\chi$ on both
sides,
\begin{equation}\label{eq:complementskew}
\epsilon^2=\frac1{2d}\sum_{i,j}\ \sum_{\mu_m+\mu_n>0}
\frac{\big|\langle v_m|\,\rho^{ij}_{\bar A}-\delta_{ij}\,\chi_{\bar A}\,|v_n\rangle\big|^2}{\mu_m+\mu_n}
+\frac1d\,\|K_{oo}\|^2+O(\epsilon^3) ,
\end{equation}
and the terms with $\mu_m=\mu_n$, together with $\|K_{oo}\|^2/d$ less its
part proportional to $\mathbf 1_{A_1}$, are
$\mathfrak m$ to the same order;
\item if $K$ does not leave the support of $\chi$ on $\bar A$, in
particular if $\chi_{\bar A}$ has full rank, then the coherent
information $I_c=S(A)-S(\bar A)$ of the code channel at the maximally
mixed logical state, purified by a reference $R$, satisfies
\begin{equation}\label{eq:icskew}
\begin{aligned}
\log d-I_c=I(R:\bar A)&=\frac2d\sum_{m,n}f(\mu_m,\mu_n)\,\|K^{mn}\|^2+O(\epsilon^3)
=2\,\langle f\rangle\,\epsilon^2+O(\epsilon^3),\\
f(\mu,\mu')&=\frac{(\mu+\mu')\,(\log\mu-\log\mu')}{2\,(\mu-\mu')} ,
\end{aligned}
\end{equation}
with $f(\mu,\mu)=1$ and $\langle f\rangle\ge1$ the mean of $f$ with the
weights $\|K^{mn}\|^2$. In particular $\log d-I_c=2\epsilon^2+O(\epsilon^3)$
when the skew lies within the eigenspaces of $\chi_{A_2}$, for every $d$.
\end{enumerate}
The constants in the remainders depend on $\chi$. No stationarity of
$I_c$ is assumed.
\end{proposition}
\begin{proof}
Write $a=(c,m)$ for an index of $A_1$ and a level of $A_2$, $b=(i,n)$ for a
logical index and a level of $\bar A$, and $K_{ab}$ for the entries of $K$.
In the frame of the nearest exact code $\chi$ is proportional to
$\tr_{A_1}V$, so that $\tr_{A_1}K=-\tfrac d2\epsilon^2\chi$ is of second
order, and the distance is stationary under unitaries on $A$, which is
$\sqrt{\mu_n}\,K_{(cm),(in)}=\sqrt{\mu_m}\,\bar K_{(in),(cm)}$ for all
entries; in particular $K$ has no entry with $A_2$ outside the support and
$\bar A$ inside. The part of
$\langle v_n|\rho^{ij}_{\bar A}|v_{n'}\rangle=\sum_{c,m}V_{(cm),(in)}\bar V_{(cm),(jn')}$
of first order in $K$ is
$\delta^{ij}_{nn'}=\sqrt{\mu_n}\,\bar K_{(in),(jn')}+\sqrt{\mu_{n'}}\,K_{(jn'),(in)}$.
With the stationarity condition this is
$\bar K_{(in),(jn')}(\mu_n+\mu_{n'})/\sqrt{\mu_n}$ for $\mu_n>0$ and
$\sqrt{\mu_{n'}}\,K_{(jn'),(in)}$ for $\mu_n=0$, and in both cases
$|\delta^{ij}_{nn'}|^2/(\mu_n+\mu_{n'})=|K_{(in),(jn')}|^2+|K_{(jn'),(in)}|^2$.
The sum over $i,j$ and over the pairs with $\mu_n+\mu_{n'}>0$ counts every
entry of $K$ twice, except those outside the support on both sides, which
do not appear in $\delta$; this is~\eqref{eq:complementskew}, the terms of
second order in $\rho^{ij}_{\bar A}$ entering at order $\epsilon^3$. By
Proposition~\ref{prop:tripartite}, $\mathfrak m$ is the Hermitian part
of the blocks within the eigenspaces, which in this frame is all of them,
and $K_{oo}$, each less a part proportional to $\mathbf 1_{A_1}$, which
within the support is of second order.

For the second statement purify the maximally mixed logical state by $R$.
The state of $RA\bar A$ is pure, so $S(A)=S(R\bar A)$, and $S(R)=\log d$
because $V$ is an isometry: $\log d-I_c=S(R)+S(\bar A)-S(R\bar A)$. Put
$\sigma_0=\tfrac1d\mathbf 1\otimes\chi_{\bar A}$,
$\rho_{R\bar A}=\sigma_0+\Delta$ and
$\rho_R\otimes\rho_{\bar A}=\sigma_0+\Delta'$, with
$\Delta'=\tfrac1d\mathbf 1\otimes\tr_R\Delta$. Under the hypothesis both
are supported on the support of $\sigma_0$, where the entropy is analytic:
with eigenvalues $p_b=\mu_n/d$ of $\sigma_0$ it is
$S(\sigma_0)-\tr(\Delta\log\sigma_0)-\tfrac12\sum_{b,b'}L(p_b,p_{b'})|\Delta_{bb'}|^2$
up to third order, as in the proof of Proposition~\ref{prop:levels}. The
linear terms of the two states agree, because $\log\sigma_0$ acts on
$\bar A$ alone, and $\Delta'$ is the projection of $\Delta$ on the
operators $\mathbf 1\otimes(\cdot)$, orthogonal for the weights
$L(p_b,p_{b'})$, which do not depend on the index of $R$. So
$I(R:\bar A)=\tfrac12\sum L(p_b,p_{b'})|(\Delta-\Delta')_{bb'}|^2$, and
$\Delta-\Delta'$ has the entries $\tfrac1d\delta^{ij}_{nn'}$ at first
order, the trace over $R$ of $\delta$ being of second order. With
$L(p_b,p_{b'})=d\,L(\mu_n,\mu_{n'})$ and the identity above,
$I(R:\bar A)=\tfrac1{2d}\sum(\mu_n+\mu_{n'})L(\mu_n,\mu_{n'})\big[|K_{(in),(jn')}|^2+|K_{(jn'),(in)}|^2\big]$,
which is~\eqref{eq:icskew}. Finally $f\ge1$ because the logarithmic mean
of two numbers is at most their arithmetic mean.
\end{proof}
\noindent Between two levels of ratio $t$,
$f=(1+t)\log(1/t)/(2(1-t))$: $1.04$ at $t=\tfrac12$ and $1.41$ at
$t=\tfrac1{10}$; it diverges as a level empties, which is why the second
statement needs the hypothesis on the support. With a part outside the support
on $\bar A$ the states of $\bar A$ and of $R\bar A$ acquire eigenvalues of
order $\epsilon^2$, the defect $\log d-I_c$ can have terms of order
$\epsilon^2\log(1/\epsilon)$, and the expansion does not apply. So for
a reference state of full rank the coherent information of the code
channel measures the skew from the nearest exact code with no recovery to
optimize, and~\eqref{eq:complementskew} is the condition of Knill and
Laflamme as a norm: the skew is the dependence of the state of the
complement on the logical state, and it belongs to $\mathfrak m$ where that
dependence commutes with $\chi_{\bar A}$. Both statements agree with
synthetic codes with $d=2,3,4$, of three reference spectra, to a remainder of
order $\epsilon^3$, numerically. %

\paragraph{The codes of this paper.} In the frame of the nearest exact
code, with the levels of $\chi$ heavier than $\epsilon^2$ as reference,
$\mathfrak m/\epsilon^2$ is $0.978$ to $0.995$ on the ring with two strings
for $k=16$ to $64$, and $0.996$ and $0.998$ on the torus with one triangle at
$6\times6$ and $10\times10$, of which $0.953$ to $0.992$ of $\epsilon^2$
lies outside the support of the reference state;
for the six-leg codes it is $0.165$, $0.288$ and $0.221$ at
$j=2,\tfrac52,3$, of which $0.107$, $0.178$ and $0.166$ lies outside, in the
best frame of $40$ random starts, which $40$ more do not improve, with the
phases of the basis of Appendix~\ref{app:spinnet}; on the link-cut qutrit
nothing lies outside, and over its $13$ and $12$ local maxima at $N=2$ and $3$
$\mathfrak m/\epsilon^2$ is $0.15$ to $0.56$ at resolution $10^{-6}$ and
$1.00$ to $1.01$ at resolutions $0.1$ and $0.3$, numerically; for the
lattices the value does not depend on the resolution.

On the lattice cuts with few strings,
$\mathfrak m$ is the whole skew, and it is the second term
of~\eqref{eq:tripartiteform}: weight moved outside the support of the
reference state on both sides. The response is then $\mathfrak m$ times
the coefficient of Proposition~\ref{prop:sector}, about $1.5$ to $1.6$
(\S\ref{sec:ring}, \S\ref{sec:lattice}), and not $d^2/(d^2-1)$: the
non-local magic of~\cite{CCKLP} is there in full, with another
coefficient. The codes of intertwiners are taken up in \S\ref{sec:intresponse}.

On the qutrit the skew, $\epsilon=0.02$ to $0.08$ depending on the
maximum, is comparable with the relative splittings of the eighteen levels,
so the value of $\mathfrak m$ depends on the resolution, $0.13$--$0.56$ of
$\epsilon^2$ at the finest for $N=2$ to $5$ and $1$ at the coarsest, and the
measured response, $(1.09$--$1.12)\,\epsilon^2$
against $\tfrac98\epsilon^2$, is that of the coarse value at every maximum: by
Corollary~\ref{cor:unequal} the proto-area does not resolve splittings of this
size. So in every code evaluated the response is accounted for by
$\mathfrak m$ at a resolution well above the skew, with the coefficient of the
kind of skew present.

\subsection{The codes of this paper}\label{sec:responsecodes}
Applied to the codes of this paper, with the levels of $\chi$ above the
skew as reference and everything else in its own block,
Propositions~\ref{prop:levels} and~\ref{prop:multimap} give the following
division of the response.
\begin{center}
\setlength{\tabcolsep}{4pt}%
\begin{tabular}{lccccc}
\toprule
code & $\mu_m/\epsilon^2$ & $b_2/\epsilon^2$ & levels & rest & pred./meas.\\
\midrule
link-cut qutrit, $N=2$ & $2.6$ to $107$ & $1.09$--$1.12$ & $1.12$ & $0$ & $1.006$--$1.029$\\
link-cut qutrit, $N=3$ & $4.4$ to $146$ & $1.09$--$1.12$ & $1.12$ & $0$ & $1.003$--$1.031$\\ %
six-leg code, $j=2$ & $540$ & $0.20$ & $0.07$ & $0.13$ & $0.997$\\
six-leg code, $j=\tfrac52$ & $470$ & $0.35$ & $0.12$ & $0.22$ & $0.995$\\
six-leg code, $j=3$ & $320$ & $0.27$ & $0.06$ & $0.20$ & $0.992$\\ %
ring, $k=192$ & one above $1$ & $1.54$ & $3\times10^{-4}$ & $1.60$ & $1.042$\\
colour cut, $N=8$ & five above $1$ & $1.45$ & $0.21$ & $1.25$ & $1.007$\\ %
coherent intertwiners, $j=3$ & none above $1$ & $0.99$ & -- & -- & $1.11$--$1.20$\\
coherent intertwiners, $j=10$ & $504$ above $1$ & $1.07$ & $0.85$ & $0.22$ & $0.996$\\ %
\bottomrule
\end{tabular}
\end{center}
($\mu_m$ are the Schmidt weights of $\chi$; coefficients of $f_2$ alone, in units of $\epsilon^2$; ``levels''
is the part from~\eqref{eq:levels}, ``rest'' that from the exact block; $2000$
sampled unitaries with the subtraction~(a) of Appendix~\ref{app:numerics} for the link-cut qutrit, a quadrature of $1488$ and $992$ points for the ring and the colour cut, a product rule on $U(3)/T^3$ for the six-leg code and the coherent intertwiners;
twelve spectra for a qutrit and nine for a qubit; for the six-leg code $\chi$ is flat, with $15$, $28$ and
$35$ levels, and for it and the coherent intertwiners the frame is that of
\S\ref{sec:tripartite}.)

For the link-cut qutrit every level of $\chi$ is above the skew at every
local maximum, nothing is outside their supports, and \eqref{eq:levels}
alone gives the response, spectrum by spectrum, with an excess of
$5.3\,\epsilon^2$ in relative terms along the maxima, a term of the next
order: an instance of the mechanism of~\cite{CCKLP} with a reference state
that is not flat. For the six-leg code of \S\ref{sec:intrec}, whose %
$\chi$ is flat, the two parts are comparable: most of the skew is of the
types that produce no response, which is why $b_2/\epsilon^2$ is small,
and of what responds about two thirds to three quarters is weight moved to values of the spin
through the cut that $\chi$ does not occupy. For the ring the response is
all of the second kind. The code of coherent intertwiners is treated in
\S\ref{sec:intresponse}.

The colour cut
($n=2$, $M=1$, a logical qubit) is close to the ring: one level of $\chi$
carries $0.73$, $0.86$, $0.92$ and $0.95$ of the weight at $N=4,6,8,10$,
four or five levels lie above $\epsilon^2$, and with these as reference
the prediction is $1.070$, $1.020$, $1.007$ and $1.006$ of the measured
response (spectrum by spectrum $0.989$ to $0.9999$), of which
\eqref{eq:levels} supplies $0.17$ to $0.21$ of $\epsilon^2$ for $N\le8$
and $0.04$ at $N=10$, where one level has fallen below the skew; the
division between the two parts depends on that threshold and their sum
does not. So the response of the colour cut is mostly that of weight
moved off a dominant level, as on the ring; the colour cut reaches
$b_2=1.45\,\epsilon^2$ at $N=10$, and the ring tends to $1.613\,\epsilon^2$.

Equation~\eqref{eq:levels} applied to all the
levels of $\chi$, including those below the skew for which it is not
justified, gives, numerically, $1.329$, $1.332$, $1.333$, $1.333$ of $\epsilon^2$ on the
colour cut and $1.12$ on the qutrit, that is $d^2/(d^2-1)$ in both cases
although neither reference state is flat: their skew is Hermitian and nearly
diagonal in the levels, so that Corollary~\ref{cor:universal} applies.

\subsection{The codes of intertwiners}\label{sec:intresponse}
This subsection gives the response of the two codes of intertwiners of
\S\ref{sec:intrec}: the six-leg code skewed by a volume operator, and the
code of coherent intertwiners, whose skew is not imposed.

\paragraph{The six-leg code.} At $j=2$, for the deformations $\epsilon\|\mathcal V\|=0.03$ to $0.25$ of
\S\ref{sec:intrec}, the
proto-area falls from its value at the flat logical spectrum as
$b_1f_1+b_2f_2$ with $b_2=0.195$--$0.212\,\epsilon^2$ throughout and $f_2$ alone
giving $R^2=0.9993$--$0.9999$. So the law holds for a code of spin networks
skewed by a volume operator across the cut, and the skew angle of
\cite{CCKLP} has here a geometric generator.

Two reservations. The
part in $f_1$ is not removed by our recovery ($b_1/b_2=0.09$--$0.14$ at
$\epsilon\|\mathcal V\|=0.03$, $0.06$--$0.10$ at $0.06$ and $0.01$--$0.04$ at $0.12$,
falling with the deformation). And the coefficient is not that
of~\eqref{eq:universal}: it is $b_2=0.195$, $0.350$ and $0.269$ times
$\epsilon^2$ at $j=2,\tfrac52,3$ in the frame of the nearest exact code,
with $R^2=0.998$--$0.999$, against $\tfrac98$, while $b_2/N_D$ is
$4.2$, $7.4$ and $14.0$ against $1.4$, $2.6$ and $3.3$
from~\eqref{eq:prefactor} at ranks $15$, $28$ and $35$.

Both reservations are departure~(ii) of \S\ref{sec:coefficient}: the volume operator
moves most of the weight to other values of the spin through the cut,
part of which leaves the logical information recoverable and part of
which responds without entering $N_D$; the two ratios do not vary
smoothly with the spin, numerically, at $j=2,\tfrac52,3$, with the average over
logical states by a product rule on $U(3)/T^3$. %

For the codes of intertwiners skewed by the volume operator
(\S\ref{sec:intrec}; smallest deformation, the fractions changing by less
than $0.01$ up to the largest), $\mathfrak m$ is only a sixth to three
tenths of the skew. The rest leaves the support of the reference state on one
side of the cut only, is undone by a unitary on a pair of factors, and
does not respond at second order. This is why the coefficient of the response in units of
$\epsilon^2$ is small and varies with the spin. In units of
$\mathfrak m$ it does not: the levels and the outside block of
Proposition~\ref{prop:multimap}, with coefficients $1.21$ to $1.26$, give
$b_2=1.18$ to $1.21$ times $\mathfrak m$ at the three spins, within $1\%$ of the
measured value with no parameter, as in the table of
\S\ref{sec:responsecodes}; the single-map coefficient $1.31$ of
Proposition~\ref{prop:rank1} would give $2$ to $5\%$ more, so the skew outside
the support is not a single map, numerically. %

On the codes of
intertwiners the outside block is not of the kind of statement~2 of
Proposition~\ref{prop:multimap}: one
sector carries $0.57$ to $0.72$ of it, the maps of each sector, apart from
the colour factor, have Gram matrices of rank two or three on the logical
index, and $\tau=2.1$ to $2.3$. The three terms of~\eqref{eq:multimap} are $1.31$, $-2.18$ and
$2.08$ of $\epsilon_{oo}^2$ at $j=2$.

At large spin the block does become of the
kind of statement~2. Write $e=\epsilon\|\mathcal V\|$; the limits that follow are
taken as $e\to0$ at fixed $j$, and then $j\to\infty$.
\begin{proposition}[codes of intertwiners at large spin]\label{prop:largespin}
For the six-leg codes of intertwiners, with integer or half-integer $j$ and
with the quantities at leading order in $e$ given by
Propositions~\ref{prop:tripartite} and~\ref{prop:multimap}:
\begin{enumerate}
\item $4j^3\le\|\mathcal V\|\le4(j+1)^3$, and the square of $\mathcal V$ in each logical
state tends to $\tfrac7{32}\|\mathcal V\|^2$, of which $\tfrac27$ changes $j_{45}$
alone, $\tfrac27$ changes $j_{12}$ alone, and $\tfrac37$ changes both by one
unit in the same direction;
\item $\epsilon^2/e^2\to\tfrac1{16}+\tfrac1{48}=\tfrac1{12}$, the first term
leaving the support on the complement only and the second leaving it on both
sides; the part within the eigenspaces of the reference state vanishes, so
$\mathfrak m/\epsilon^2\to\tfrac14$; and $\tau\to1$;
\item the response of the outside block, in units of $\epsilon_{oo}^2$, tends at
every spectrum $\lambda$ of full rank to $\tfrac92r_3(\lambda)$, that
of~\eqref{eq:rank1}; so its coefficient tends to the single-map coefficient,
and so does $b_2/\mathfrak m$, while $b_2/\epsilon^2$ tends to a quarter of it.
On the twelve qutrit spectra of the fit these limits are $1.3101$ and $0.3275$,
the three terms of~\eqref{eq:multimap} tending to $1.3091$, $-0.2541$ and $0.2550$;
\item the sector $J=2j$ ($2j+\tfrac12$ for half-integer $j$), which the code
does not occupy, receives weight $w_e$ per logical state with
$jw_e\to\tfrac9{64}$, as a change of the reference state, and
$\liminf j(\tau-1)\ge9$.
\end{enumerate}
\end{proposition}
\noindent The proof is in Appendix~\ref{app:largespin}. In outline: the
commutator is $\mathcal V=2[S_2\cdot S_4,\,C_{123}-C_{12}]$, so each component of
$\mathcal V|i\rangle$ is a sum of at most three products of a reduced matrix element
of $S_2$, one of $S_4$ and a difference of Casimirs, in closed form. For
$J=xj$ with $x$ in a compact subset of $(0,2)$ the components are, up to
relative corrections $O(1/j)$, $4j^3\sqrt{p_J}$ times the Fourier components
of the classical generator $4i\,S_2\cdot(S_4\times S_3)$, with $S_2$ and
$S_4$ at $60^\circ$ from $j_{12}$ and $j_{45}$, $S_3=-S_6$ at angle $\theta$
from $j_{12}$, and $p_J\,dJ=d\cos\theta/2$: $\mp\tfrac38\cos\theta$ for the moves of $j_{12}$
and $j_{45}$ in the same direction, $\mp\tfrac{\sqrt3}8\sin\theta$ for
$j_{12}$ alone, $\pm\tfrac{\sqrt3}8\sin\theta$ for $j_{45}$ alone, the same
for the three logical states, and zero for opposite moves.

The quantities of
items~1 and~2 are Riemann sums of integrals over $\cos\theta$. In an
occupied sector the outside block is two maps of rank one, from $k_1$ and
$k_3$ into $k_1-1$ and $k_3+1$, whose records on the complement become
orthogonal, and the coefficient differs from the single-map value by terms
bounded by their overlap (item~3). The unoccupied sector is fed by $J=2j-1$
alone, where $\theta=0$; its block tends to $\mathbf 1_{A_1}\otimes y$ and adds
$2w_e$ per logical state to $t_2-t_1$ (item~4). %
The sector $J=2j$ adds the same amount to the second and third terms
of~\eqref{eq:multimap} and nothing to their sum.

The exact first-order
tensor, evaluated up to $j=10^4$, approaches the limits as $1/j$, with
$j(\tau-1)\to9$, item~4 with equality, and
$\|\mathcal V\|-4j^3\to(6-2\sqrt3)\,j^2$, numerically. %

The shortfall of the predicted $b_2$ from the measured one at the smallest
deformation is of higher order in the deformation. Extrapolated to
$\epsilon\to0$ at each spin, the levels and Proposition~\ref{prop:multimap}
give the measured $b_2$ to $3\times10^{-4}$ at every $j$ from $2$ to $40$;
at $\epsilon\|\mathcal V\|=0.03$ they give $0.991$ to $0.993$ of it at every $j\ge4$,
a shortfall of about $9\,(\epsilon\|\mathcal V\|)^2$ that does not depend on the spin,
although the reference levels fall from $540$ to $2.2$ times $\epsilon^2$
between $j=2$ and $40$. %

So at large spin the outside block responds as a single map would
(Proposition~\ref{prop:largespin}), although $\tau$ is still $1.2$ at
$j=40$ ($2.3$ at $j=2$). %

\paragraph{The code of coherent intertwiners.} For the triple of \S\ref{sec:intrec} the response is as
follows.
\begin{center}
\small
\begin{tabular}{c|cccc}
$j$ & $\mathfrak m/\epsilon^2$ & $b_2/\epsilon^2$ & $b_2/\mathfrak m$ & $R^2$ ($f_2$)\\\hline
$2$ & $0.9732$ & $0.752$ & $0.772$ & $0.959$\\
$3$ & $0.9921$ & $0.988$ & $0.996$ & $0.989$\\
$4$ & $0.9773$ & $1.064$ & $1.089$ & $0.998$\\
$6$ & $0.9657$ & $1.087$ & $1.125$ & $1.0000$\\
$10$ & $0.9547$ & $1.074$ & $1.125$ & $1.0000$\\
$15$ & $0.9376$ & $1.059$ & $1.130$ & $1.0000$\\
$20$ & $0.9265$ & $1.048$ & $1.132$ & $1.0000$\\
$30$ & $0.9135$ & $1.035^*$ & $1.133^*$ & --
\end{tabular}
\end{center} %
Here $\mathfrak m$, with
the levels of $\chi$ above $\epsilon^2$ as reference, is in the frame of
the nearest exact code, as is $\epsilon^2$ in \S\ref{sec:intrec}, and $b_2$ and $R^2$ are as
in \S\ref{sec:response}, by a product rule on $U(3)/T^3$; at $j=30$ ($^*$)
$b_2$ is from the second-order expressions of \S\ref{sec:levels} with no
subtraction of entropies, which agree with the product rule to
$6\times10^{-4}$ for $8\le j\le23$.
The proto-area follows the law of~\cite{CCKLP} with a part
in $f_1$ that recedes ($b_1/b_2=2.2$, $0.70$, $0.18$ and $0.03$ at
$j=\tfrac52$, $3$, $4$ and $\tfrac{11}2$, and below $0.01$ in magnitude
from $j=7$; at $j=2$ the part in $f_1$ dominates).

The coefficient is not the $\tfrac98$
of~\eqref{eq:universal}. In units of $\epsilon^2$ it rises, numerically, to $1.087$ at
$j=6$ and then falls, to $1.048$ at $j=20$ and $1.035$ at $j=30$, and reaches no
limit by $j=30$. In units of $\mathfrak m$ it is $1.124$
to $1.133$ for $6\le j\le30$, while $\mathfrak m/\epsilon^2$ falls from
$0.97$ to $0.91$ and is still falling at $j=30$. The excess over %
$\tfrac98$ is the response of the skew between levels of unequal weight:
with every level of $\chi$ as reference, the second-order value of
Corollary~\ref{cor:between}, with $\phi$ fitted on the spectra used, agrees
with the measured coefficient to $2\times10^{-3}$ at $j=10$ and $15$ and for
the triple opened by $1.15$. Numerically, within a sector the leading levels of $\chi$ fall nearly
geometrically,
with a ratio $t_\chi$ that does not depend on the spin, $2.1\times10^{-3}$ for this
triple ($6\times10^{-5}$, $4\times10^{-4}$ and $9\times10^{-3}$ when it is
opened by $0.7$, $0.85$ and $1.15$), and the skew outside $\mathfrak m$
connects neighbouring levels, for which $\phi\approx0.1$ ($0.3$ at
$1.15$): this is why the coefficient is close to $\tfrac98$ in units of
$\mathfrak m$ and why the remainder depends on the triple. %

From $j=\tfrac72$ some levels of $\chi$ exceed $\epsilon^2$, about $j^3$ of
them at large spin; with them as reference Proposition~\ref{prop:levels} and
the exact block give together $0.996$ to $0.999$ of the measured $b_2$ for
$7\le j\le20$, and at large spin Proposition~\ref{prop:levels} alone carries
the response for this triple, though not for wide ones, numerically.

The
coefficient depends on the opening of the triple, the factor by which its
angles are scaled, $1$ being the triple of the table above. At $j=20$,
$b_2/\mathfrak m$ is $1.125$ for the openings $0.7$ and $0.85$, $1.13$ at $1$
and $1.20$ at $1.15$, while $\mathfrak m/\epsilon^2$ falls from $0.998$ to
$0.93$ and $\epsilon^2$ falls as about $e^{-0.76j}$, $e^{-0.96j}$ and
$e^{-1.16j}$ for the openings $0.85$, $1$ and $1.15$: $\tfrac98$ appears where
$\mathfrak m$ is nearly the whole skew, numerically.
The ratio $b_2/N_D$ is, numerically, below~\eqref{eq:prefactor} at the rank of
$\chi$ ($22$ against $52$ at $j=\tfrac{11}2$), as it must be for a $\chi$
that is far from flat ($j\le30$). %

Over $200$ triples of angles, for $j\le10$, and $20$ of them to $j=30$,
the code depends on the angles alone: the mirror image, the order of the
triple and the phase of the cone of $\bar A$ change it by less than
$10^{-4}$. An equilateral triple gives no code ($I_c=0$ at every spin),
since its three orders are rotations of one another, and triples near
one, or with all angles small, give poor ones. At each spin the share of
the skew outside $\mathfrak m$ is a function of the ratio $t_\chi$ of the
leading levels to within $0.1$ of a decade, and not of the overlap
(spread $0.7$ of a decade). Where $t_\chi\lesssim2\times10^{-3}$,
$\tfrac98$ times the skew within the levels plus $\tfrac98\,\phi$ times the
rest agrees with the measured $b_2$ to $3\times10^{-4}$ at $j=20$. At second order this is
Corollary~\ref{cor:between}: with $u$ the share of $\epsilon^2$ between levels of unequal weight,
$\tfrac98\le b_2/\mathfrak m=\tfrac98\big(1+\langle\phi\rangle u/(1-u)\big)\le\tfrac98/(1-u)$, so that
$b_2/\mathfrak m$ tends to $\tfrac98$ as $\epsilon\to0$ when $\mathfrak m$
is nearly the whole skew.
The approach to $\tfrac98$ is set by a few light levels of $\chi$ with a skew
comparable to their weight; with them in the exact outside block and the
term of third order of Proposition~\ref{prop:third}, the second order gives
$b_2$ to $2\times10^{-4}\epsilon^2$ for $12\le j\le24$, numerically. %

For wide triples, $t_\chi\gtrsim5\times10^{-2}$ (the opening $1.35$,
or nearly planar), $\chi$ has many levels lighter than their share of
the skew. Proposition~\ref{prop:levels} with every level as reference
then falls short of $b_2$ by $10$ to $26\%$ at $j=20$, and the
response is that of the exact outside block once the levels below
$100\,\epsilon^2$ are put in it (to $2\times10^{-3}$ at $j=15$). There
$b_2/\epsilon^2$ is $0.83$ to $0.85$, and across all the triples
$b_2/\mathfrak m$ ranges from $0.89$ to $1.33$, numerically. So $\tfrac98$ in units
of $\mathfrak m$ is the limit of a small skew between well separated
levels, not a property of every such code ($j\le30$). %

\section{Error correction}\label{sec:kl}
So far ``code'' has meant a subspace. This section asks what it protects:
which errors satisfy the Knill--Laflamme condition~\eqref{eq:KL}, so that
the environment that records the error learns nothing about the encoded
state. The natural errors are the erasure of modes or of whole arrows and
the loss or gain of a quantum. At fixed flavour weights the erasure of a
singly occupied arrow and, for a quiver without loops at a node, the loss
or gain of one quantum are exactly correctable (Theorem~\ref{thm:single}, Corollary~\ref{cor:loss}), and the
information protected is the label of the area sector.
Charge conservation enters throughout, in the manner of~\cite{BCCCZ}:
operators of different charge have vanishing matrix elements between states
of the code, which lies in one charge sector, so that only the diagonal
terms of the Knill--Laflamme condition remain to be checked.
We first test erasure for the conifold code of \S\ref{sec:quiver} at level
two. The erasure of a region $E$, a set of oscillator
modes, is exactly correctable if and only if the mutual information
$I(R:E)$ vanishes in the Choi state, where $R$ is the reference
(\S\ref{sec:bgqec}). For the full code, $\dim\cC=19$, no region of the $A$
arrows is correctable: one mode gives $I(R:E)=0.146$, $0.055$, $0.029$ nats
at $N=2,3,4$ and a whole arrow $1.315$ for every $N$, numerically.

\paragraph{Single modes.} The full code is not an erasure code even for a single mode. Occupation
numbers in $E$ measure the flavour weights, which are logical. The value for a
whole arrow is independent of $N$.

\paragraph{Fixed flavour weights.} Fixing the flavour weights leaves a three-dimensional subcode whose basis
is labelled by the area sectors. It corrects exactly the erasure of any single
mode and of an entire arrow ($N^2$ modes), for each of the four arrows
(Theorem~\ref{thm:single}).
Viewed as a code on four arrows it has distance two, like the four-qubit
singlet code of \S\ref{sec:singlet}. The reason is that a single quantum has a
reduced state fixed by colour invariance, and cannot detect the symmetry type
of a pair.

\paragraph{Colour rows.} Erasure of a colour row is corrected only approximately, with
$I(R:E)N^2=1.27,1.04,1.04,1.04$ for $N=2,\dots,5$: the error falls as $1/N^2$
(Theorem~\ref{thm:row}). This is the large-$N$ protection of singlet sectors
found in~\cite{Milekhin}.

\paragraph{Flavour and colour information.} For all $A$ arrows $I(R:A)=\log\dim\cC$, and hence also $I(R:B)=\log\dim\cC$: each
side sees the classical sector label and no coherence between sectors. This is
the structure of an operator-algebra code whose logical algebra on either side
is the centre.

\subsection{Two exact results}
The zeros of the subcode and the $1/N^2$ law of the colour rows can be established analytically.

\begin{theorem}[single-quantum erasure]\label{thm:single} %
Let $(Q,W,d)$ be any quiver with any superpotential and rank vector, and
consider any subspace of $\cH^G$ at fixed flavour occupations. Suppose an arrow
$f$ between two distinct nodes has occupation one. Then for every operator $O$
supported on a set $E$ of modes of $f$ and all states $\psi,\psi'$ in the
subspace, $\langle\psi'|O|\psi\rangle=c(O)\langle\psi'|\psi\rangle$. Hence the
erasure of any set of modes of $f$, including the whole arrow, is exactly
correctable.
\end{theorem}
\begin{proof}
On the sector with one quantum of $f$, an operator supported on $E$ either
changes the occupation of $f$, in which case its matrix elements in the
subspace vanish, or acts as $c_0+o$ with $o$ a one-body operator on the colour
space $V_s\otimes\bar V_t$ of that quantum. Then
$\langle\psi'|o|\psi\rangle=\tr(o\,\tau)$ with $\tau$ the one-body transition
density. Gauge invariance of $\psi$ and $\psi'$ gives $g\tau g^{-1}=\tau$ for
$g\in U(d_s)\times U(d_t)$, and $V_s\otimes\bar V_t$ is irreducible, so by
Schur's lemma $\tau=\langle\psi'|\psi\rangle\,\mathbf 1/(d_sd_t)$. This is the
Knill--Laflamme condition.
\end{proof}
The theorem gives every zero of the subcode.
The mechanism, protection of a multiplicity space by Schur's lemma, is the same
as in the codes of Rayan and Sundbo~\cite{QuiverModuli}, where the noise is the
monodromy action of a symmetric group on the sheets of a cyclic Hitchin fibre
and the logical factor is a Kostka multiplicity space. Here the noise is the
erasure of modes and the commutant is that of the colour group, so the two
statements are parallel rather than equivalent.

\begin{theorem}[colour-row erasure]\label{thm:row} %
For the three-dimensional conifold subcode above and $E$ one colour row of the
$A$ arrows, the Choi state is classical--quantum between $R$ and $A$, and
$I(R:E)$ is the Holevo quantity of the three reduced states. These are
block-diagonal in the set of quanta lying in $E$ (none, the first, the second,
both), with weights
\begin{equation}
w_{12}^S=\frac{2}{N(N+1)},\quad w_1^S=\frac{N-1}{N(N+1)},\qquad
w_{12}^A=0,\quad w_1^A=\frac1N ,
\end{equation}
according to the sector at node~$1$; the state in a one-quantum block is
maximally mixed, and in the two-quantum block it is the normalized projector of
the sector at node~$2$. Consequently
\begin{equation}
I(R:E)=\frac{\log3}{N(N+1)}+O(N^{-3}) .
\end{equation}
\end{theorem}
\begin{proof}
The code is spanned by $|SS\rangle$, $|AA\rangle$ and the combination of
$|SA\rangle$ and $|AS\rangle$ orthogonal to $W$, which has equal weight on the
two; here $|s_1s_2\rangle$ is the product of the
maximally entangled states between the $A$ pair and the $B$ pair in the sector
$s_v$ at node $v$. Tracing out $B$ annihilates all coherences between
different sector labels, which gives the classical--quantum form with reduced
states $\pi_{s_1}\otimes\pi_{s_2}$, $\pi_s=\Pi_s/d_s$. The weights are the
diagonal matrix elements of $\pi_{s_1}$ with one or both row indices equal to
the erased row, and the marginal of $\pi_{s_2}$ on one factor is maximally
mixed. To leading order only the two-quantum block distinguishes the states;
it occurs with probability $w^S_{12}/3$ in the symmetric and $w^S_{12}/6$ in
the antisymmetric node-$2$ sector, each identifying one code state, which
contributes $\tfrac12w_{12}^S\log3$. The other blocks differ between code
states by $O(N^{-2})$ in weights of order $N^{-1}$ or $1$, contributing
$O(N^{-3})$.
\end{proof}
The exact Holevo quantity built from these spectra agrees with the direct
computation to all digits for $N=2,\dots,5$, and $N(N+1)\,I\to\log3=\log\dim\cC$; the remainder lies between
$0$ and $2N^{-3}$ for every $N\ge2$, and, numerically, close to $\tfrac23N^{-3}$ for large $N$. The mechanism is general: %
information about the sector labels reaches a region only when two quanta that
share a node both lie in it, and the leak is that probability times $\log\dim\cC$.

\subsection{Regions on both sides, and level three}
For regions that contain modes of more than one arrow, or of arrows on
both sides of the node, the mutual information $I(R:E)$ of the subcode has
a closed form. %
Two modes can leak, because two quanta can occupy them. Each arrow holds one %
quantum, so the reduced state of two modes is diagonal in their occupations,
and $I(R:E)$ is a sum over the four occupations. The conditional states of
$R$ have eigenvalues rational in $N$, which gives $I(R:E)$ in closed form
for every $N\ge2$; it agrees with the direct computation at $N=2,3$. On the same side both
quanta can sit at one position only in the sector $SS$, with probability
$4/(N^2(N+1)^2)$ there and zero in the other two code states, and
\begin{equation}
I(R:E)=\frac{4\log3}{3N^2(N+1)^2}+\frac{32}{9N^6}+O(N^{-7}) .
\end{equation}
On opposite sides the leak is of order $N^{-2}$:
\begin{equation}
I(R:E)=\frac{5\log3-4\log2}{3N^2}-\frac{1+\log\frac{3N}4}{3N^3}+O\Big(\frac{\log N}{N^4}\Big),
\qquad \frac{5\log3-4\log2}3=0.907 .
\end{equation}
The two quanta are found together, with probability $1/(3N^2)$ at leading
order, when $A_1$ and $B_1$ are contracted with each other at both nodes,
and then the state of $R$ is pure, which gives $\tfrac13\log3$. One quantum
found without the other, with probability $4/(3N^2)$, excludes that
contraction and leaves $R$ maximally mixed on two states, which gives
$\tfrac43\log\tfrac32$. So on opposite sides the leak is not only the
probability of the pair times $\log\dim\cC$. Two whole arrows
on opposite sides reveal the classical label completely, $I(R:E)=\log3$;
an arrow with one mode on the other side gives $0.184$ and $0.091$, and the
two colour rows at node~1 give $1.099$ and $0.699$, at $N=2,3$,
numerically. So the subcode has
distance two in modes and in arrows, with approximate protection beyond that
controlled by the probability of finding two quanta in the region.

At level three with flavour occupations $(2,1)$ on each side the code has
$\dim\cC=5$ ($N=2$) and $\dim\cC=7$ ($N=3$). Modes of the singly occupied flavour, and its
whole arrow, give $I=0$, as Theorem~\ref{thm:single} requires. One mode of the
doubly occupied flavour gives, numerically, $0.038$ and $0.010$ at $N=2,3$; its whole arrow gives
$0.535$ and $0.601$, of order one, since it always contains two quanta.

\subsection{Errors that leave the invariant space}\label{sec:charged}
The results above concern erasure, described within $\cH^G$. A local error
generally violates the Gauss law, and one may instead use the violation as a
syndrome. For abelian lattice gauge theories this is the subject
of~\cite{GaussLaw}: errors creating different charge configurations are jointly
correctable, and maximal correctable sets are sections of the Gauss-law map.
The non-abelian version is as follows. Call a family $E=(E_m)_{m=1}^{d_\sigma}$
of operators on $\cH$ a tensor operator of type $\sigma$ if
$U(g)E_mU(g)^\dagger=\sum_nD^\sigma_{nm}(g)E_n$ for an irreducible unitary
representation $\sigma$ of $G$.

\begin{theorem}[charged errors]\label{thm:charged} %
Let $E$ and $F$ be tensor operators of irreducible types $\sigma$ and $\tau$.
For all $\psi,\psi'\in\cH^G$,
\begin{equation}
\langle\psi'|E_m^\dagger F_n|\psi\rangle
=\delta_{\sigma\tau}\,\delta_{mn}\,\frac1{d_\sigma}\,
\langle\psi'|\Gamma(E,F)|\psi\rangle,\qquad
\Gamma(E,F)=\sum_kE_k^\dagger F_k ,
\end{equation}
where $\delta_{\sigma\tau}$ vanishes for inequivalent types, the bases of
equivalent types are identified so that $D^\sigma=D^\tau$, and $\Gamma(E,F)$ is
gauge invariant. Consequently a set of tensor operators is correctable on a
code $\cC\subset\cH^G$ with projector $P$ if and only if
$P\,\Gamma(E,F)\,P\propto P$ for every pair of the same type in the set.
\end{theorem}
\begin{proof}
Since $\psi$ and $\psi'$ are invariant, the matrix
$X_{mn}=\langle\psi'|E_m^\dagger F_n|\psi\rangle$ satisfies
$X=D^\sigma(g)^\dagger XD^\tau(g)$ for all $g$, so it intertwines $\tau$ and
$\sigma$. By Schur's lemma it vanishes for inequivalent types and is otherwise
$\tr X/d_\sigma$ times the identity. Invariance of $\Gamma$ follows from
unitarity of $D^\sigma$.
\end{proof}
The syndrome is thus the type of colour charge at each node, measured by the
Casimir operators of the Gauss generators, together with the component $m$;
neither measurement disturbs the reduced, gauge-invariant data. For abelian $G$
every $d_\sigma=1$, the type is the charge configuration, and the statement
reduces to that of~\cite{GaussLaw}; a section of the Gauss-law map is a choice,
for each type, of errors with $\Gamma\propto P$. Two features are new in the
non-abelian case: the record left by an error has a dimension, and $\Gamma$ is
in general a non-trivial invariant operator rather than a multiple of the
identity.

The theorem can also be read in the framework of Rayan~\cite{RayanDFT} for
codes in fusion spaces of unitary fusion categories. There the state space is
decomposed by the total charge of a cluster of tensor factors, a commuting
algebra of charge projectors is called syndrome-admissible when it can be
measured without exposing logical information and resolves the chosen errors,
and exact correctability is shown to be equivalent to Knill--Laflamme
conditions imposed sector by sector. Theorem~\ref{thm:charged} is the
corresponding statement for the representation category of the compact group
$G$, with the Casimir operators of the Gauss generators as the
syndrome-admissible algebra; what the group structure adds is that errors of
different types are orthogonal automatically, and that the condition within a
type is on a single invariant operator. The decomposition of
Lemma~\ref{lem:block} is likewise the analogue, for a cut of the arrows, of the
decomposition by total charge used there. The central algebra $Z_\Sigma$ of a cut
is in that terminology a diagnostic algebra that is in general not
syndrome-admissible: by Proposition~\ref{prop:regionloss} below, measuring it
can reveal the logical label.

\begin{corollary}[loss or gain of one quantum]\label{cor:loss} %
Let $(Q,W,d)$ be any quiver without loops at a node, and $\cC\subset\cH^G$ any
subspace of fixed flavour occupations $n_f$. The set consisting of the identity
and all $a_{f,ij}$ and $a^\dagger_{f,ij}$, for all arrows $f$ and colour
indices, is exactly correctable, with
\begin{equation}
P\,a^\dagger_{f,ij}a_{f',i'j'}P=\delta_{ff'}\delta_{ii'}\delta_{jj'}\frac{n_f}{d_sd_t}P,
\qquad
P\,a_{f,ij}a^\dagger_{f',i'j'}P=\delta_{ff'}\delta_{ii'}\delta_{jj'}\frac{n_f+d_sd_t}{d_sd_t}P .
\end{equation}
\end{corollary}
\begin{proof}
For $s\ne t$ the operators $a_{f,\cdot\cdot}$ form a tensor operator of the
irreducible type $\bar V_s\otimes V_t$, and $\Gamma(a_f,a_{f'})=\sum_{ij}
a^\dagger_{f,ij}a_{f',ij}$ is the flavour generator, which equals $n_f$ for
$f=f'$ and changes the flavour occupations otherwise. All remaining pairs
change the occupations.
\end{proof}
In contrast to Theorem~\ref{thm:single} no arrow need be singly occupied: an
erasure of a known mode includes the operators $a^\dagger_{ij}a_{ij}$, whose
non-invariant parts have two-body $\Gamma$, whereas a loss is a single
irreducible tensor operator. The F-terms play no role, so the statement holds
for the code $\cC_0$ at fixed flavour weights.

\begin{proposition}[loss of a region]\label{prop:regionloss} %
Let $\Sigma$ be a set of arrows as in Lemma~\ref{lem:block}, and for a basis
$|\alpha,\mu,m\rangle$ of $\cH_\Sigma=\bigoplus_\alpha M_\alpha\otimes R_\alpha$ let
$L_{\alpha\mu m}=\langle\alpha,\mu,m|_\Sigma\otimes\mathbf 1$ be the operators
removing all quanta of $\Sigma$. For fixed $\alpha,\mu$ these form a tensor
operator of type $R_\alpha^*$, and for $\psi\in\cH^G$
\begin{equation}
\langle\psi|\Gamma(L_{\alpha\mu},L_{\alpha\nu})|\psi\rangle
=p_\alpha\,(\sigma_\alpha)_{\nu\mu} .
\end{equation}
Hence the type $\alpha$ occurs with probability $p_\alpha$, the component $m$ is
uniformly distributed, and the entropy of the colour record is $\log d_\alpha$:
the expectation of the area operator is the mean entropy of the charge left
behind by the loss of $\Sigma$. The loss is correctable on a code exactly when
$p_\alpha\sigma_\alpha$ is the same for all code states, which is the condition
for the erasure of $\Sigma$.
\end{proposition}
\begin{proof}
Lemma~\ref{lem:block} and Theorem~\ref{thm:charged}.
\end{proof}
The three terms of $S(\Sigma)$ in Lemma~\ref{lem:block} are therefore the entropy of
the syndrome type, the entropy of the colour record, and the entropy of the
gauge-invariant data within a type. A code whose basis consists of area
sectors is at the opposite extreme from correctability: the syndrome measures
the logical label.

\paragraph{Numerical check.} For the conifold subcode with $\dim\cC=3$ at $N=2$ and
$N=3$, the Gram matrices of all single losses and gains on the $A$ arrows agree
with Corollary~\ref{cor:loss} to $2\times10^{-15}$, and the loss of the pair
$A_1A_2$ dephases the code completely in the area basis, numerically: the
classical label is recovered from the syndrome and no quantum information
survives, as for two whole arrows on opposite sides. %

\section{Magic functionals of a state}\label{sec:magic}

Magic, or non-stabilizerness, measures how far a state is from the
stabilizer states, which Clifford circuits prepare and a classical computer
simulates efficiently~\cite{AaronsonGottesman}. In holographic codes it
matters for another reason: a stabilizer state has a flat entanglement
spectrum across every cut, so in a stabilizer code the area term neither
fluctuates nor responds to the bulk state~\cite{CaoArea}, and non-local
magic is what allows it to~\cite{CaoMagical}. A Pauli group needs a
factorization into qudits with a fixed basis. The codes of
\S\ref{sec:quiver} are built from identical bosons and are spaces of gauge
invariants, which across a cut are sums over sectors and not tensor products
(Lemma~\ref{lem:block}); they carry no
canonical Pauli group, so the stabilizer R\'enyi entropy and its relatives are
not available, except at level one, where the system is a set
of qudits (\S\ref{sec:projector}). What does survive is the characterization
of stabilizer states by their flat entanglement spectra. We therefore take
flatness as the starting point: a bound on the fidelity with flat states that
needs no Pauli structure (\S\ref{sec:flatbound}), whose perturbative form is the
capacity of entanglement~\cite{YaoQi}, and the functionals built on it in
\S\ref{sec:capacity}--\S\ref{sec:type}, which we call the
\emph{magic functionals}. They are distinct from $\mathfrak m$
(\S\ref{sec:tripartite}), which measures the skew of a code rather than the
spectrum of a state.

\subsection{Projector magic at level one}\label{sec:projector}
At level one the flavour degrees of freedom of $\dP_0$ are
three qutrits, and the mixed-state stabilizer entropy
$\tilde{\mathcal M}_2(\rho)=-\log\big[\sum_P|\tr\rho P|^4/\sum_P|\tr\rho P|^2\big]$, with
$P$ running over Weyl operators~\cite{LOH}, can be applied to the normalized code
projector. For the code defined by the Gauss constraint alone
$\tilde{\mathcal M}_2=0$; with the F-terms $\tilde{\mathcal M}_2=-\log(0.4055)=0.903$, independent
of $N$. So the F-terms are the source of magic at this level. Both cuts of the
Choi state have flat spectra, however, so this magic is local in the sense of
\S\ref{sec:bgmagic} and does not bear on the area operator.
The value is obtained by summing directly over the $729$ Weyl operators of three qutrits applied
to the projector onto $\Sym^3\C^3$; the colour factor is a stabilizer state and
does not contribute.

\subsection{The flatness bound}\label{sec:flatbound}
The following bound is the step of~\cite{VLH,Sierant} that uses only the
flatness of stabilizer spectra, stated for an arbitrary family of flat
states.
\begin{theorem}\label{thm:flat} %
Let $\psi$ be a pure state on $\cH_A\otimes\cH_B$ with Schmidt probabilities
$\lambda_1\ge\lambda_2\ge\cdots$, and let $\cF$ be any set of pure states with
flat spectra across $A|B$ and ranks in $R$. Then
\begin{equation}
\sup_{\phi\in\cF}|\langle\phi|\psi\rangle|^2\le\max_{r\in R}\frac1r\Big(\sum_{i\le r}\sqrt{\lambda_i}\Big)^2 .
\end{equation}
\end{theorem}
\begin{proof}
With coefficient matrices, $\langle\phi|\psi\rangle=\tr(\Phi^\dagger\Psi)$ and
von Neumann's trace inequality gives
$|\tr(\Phi^\dagger\Psi)|\le\sum_i\sigma_i(\Phi)\sigma_i(\Psi)$, with
$\sigma_i(\Phi)=r^{-1/2}$ for $i\le r$ and $\sigma_i(\Psi)=\sqrt{\lambda_i}$.
\end{proof}

The bound uses nothing about the states in $\cF$ except their spectra, and so
holds for the stabilizer states of any Pauli structure on the two factors.
Define $\Lambda_R(\psi)$ as minus the logarithm of the right-hand side, and
write $\Lambda$ when $R$ consists of all ranks. In that case the bound is
attained by the flat state whose Schmidt vectors are the first $r$ Schmidt
vectors of $\psi$, so $\Lambda(\psi)$ is minus the logarithm of the largest
fidelity of $\psi$ with a flat state. It vanishes exactly when $\psi$ is flat.
\begin{corollary}
(i) $\Lambda_R$ is invariant under local unitaries and bounds the non-local
stabilizer-fidelity magic from below, for any abelian Pauli structure on the
factors. (ii) Near a flat spectrum $\Lambda\approx C/4$, with
$C=\Var(-\log\rho)$ the capacity of entanglement.
\end{corollary}
\begin{proof}
(i) The bound depends only on the Schmidt spectrum. Stabilizer states have
flat spectra across any bipartition, so they form an admissible family $\cF$,
and the bound is unchanged by the local unitaries over which non-local magic
is minimized. (ii) Write $\lambda_i=(1+\epsilon_i)/r$ with $\sum_i\epsilon_i=0$. Then
$(\sum_i\sqrt{\lambda_i})^2/r=1-\tfrac14\overline{\epsilon^2}+O(\epsilon^3)$,
while $C=\overline{\epsilon^2}+O(\epsilon^3)$.
\end{proof}
For qubits, and for qudits of prime dimension $p$ with $R=\{p^k\}$, the
bound of~(i) is attained, so that the non-local stabilizer-fidelity magic
equals $\Lambda_{\{2^k\}}$, respectively $\Lambda_{\{p^k\}}$: this closed
form was obtained in~\cite{VLH,Sierant} (for two qubits
in~\cite{QianWang}). Part~(i) is the fidelity analogue of the lower bound
on non-local magic by anti-flatness in~\cite{CaoMagical}. %
The exact qubit statement of~\cite{Tirrito}, that the Clifford-orbit average of
anti-flatness is proportional to the linear stabilizer entropy, relies on the
Clifford group being a $3$-design with one extra quartic invariant
and is not expected to generalize.

\subsection{Capacity decomposition}\label{sec:capacity}
By the corollary, the capacity of entanglement $C=\Var(-\log\rho)$ is the
perturbative form of $\Lambda$. Its decomposition shows how much of the
non-flatness of a cut is fluctuation of the area, the part that bears on
back-reaction. By Lemma~\ref{lem:block} the modular
Hamiltonian $-\log\rho_\Sigma$ of a gauge-invariant state is the sum of the
area operator $\hA$ and a remainder $h$ that acts on the gauge-invariant data,
so the capacity separates into the variance of the area, the variance of $h$,
and a cross term. For the cut $X|rYZ$ of the $\dP_0$ Choi state at level
two, $\rho_X$ is invariant on each sector under the flavour $SU(3)$, which acts
irreducibly on $M_\alpha$, of dimension $m_\alpha=6,3,3,6$; so
$h=-\log(p_\alpha/m_\alpha)$. At $N=2,3,4$ the capacity is $C=1.506$, $0.660$,
$0.404$, of which the area variance is $1.007$, $0.397$, $0.215$,
and the three terms are functions of the
weights~\eqref{eq:dp0weights}. The variance of the area and the cross term
scale as $1/N^2$, with $N^2\Var(\hA)\to\frac{272}{83}$ and
$2N^2\Cov(\hA,h)\to\frac{84}{83}+\frac{1260}{6889}\log\frac{34}{15}=1.162$, while
$\Var(h)\to\frac{1020}{6889}\log^2\frac{34}{15}=0.099$. %
The cross term, which measures the correlation of the
area with the state of the gauge-invariant data, is the natural candidate for
the analogue of the tripartite non-local magic of~\cite{CCKLP} among
functionals of a state. Where a code is recoverable up to a small
skew, however, the quantity that controls the response of the proto-area at
second order is a property of the code, the squared norm of the Hermitian part of the skew that
no recovery removes (\S\ref{sec:response}), with $\mathfrak m$ its
tripartite part (\S\ref{sec:tripartite}).

For a flat reference state the capacity gives $\mathfrak m$ a reading of its
own, with no recovery and no parameter. %
For a skew inside the support of $\chi$, with $C(A)$ and $C(\bar A)$ the
capacities of the Choi state of the code on the region and on its complement,
\begin{equation}\label{eq:capm}
C(A)-C(\bar A)=4\,\mathfrak m
\end{equation}
at second order, so $\mathfrak m$ is a quarter of the capacity that the skew
creates inside the levels of the reference state, the counterpart
of~\eqref{eq:nlstab} for the capacity. Proposition~\ref{prop:capacity}
proves this together with the case of a general reference state, in which the
difference still has no parameter but has no definite sign. The
cross term is not a function of $\mathfrak m$: an exact code with two sectors
has a cross term and $\mathfrak m=0$, while a skewed code with one sector has
$\mathfrak m>0$ and no cross term.

\subsection{The family $\Lambda_\beta$}\label{sec:lambdabeta}
Flatness alone does not distinguish a state of definite area from a
superposition of sectors with different areas, provided the total spectrum is
flat. Whether such superpositions should count as free is a choice: in the
language of holography, whether a superposition of geometries is as classical
as a single one. We make the choice a parameter by penalizing the variance of
the area in the free state.
\begin{definition}
$\displaystyle\Lambda_\beta(\psi)=\inf_{\phi\ \mathrm{flat}}\big[-\log|\langle\phi|\psi\rangle|^2+\beta\,\Var_\phi(\hA)\big]$.
\end{definition}
\begin{proposition}\label{prop:lambdabeta} %
$\Lambda_\beta$ is concave and non-decreasing in $\beta$; $\Lambda_0=\Lambda$;
$\Lambda_\infty$ is the bound with area-definite free states; where
differentiable, $d\Lambda_\beta/d\beta$ is the area variance of the optimizer;
and $\Lambda_\beta=\inf_v[g(v)+\beta v]$, where $g(v)$ is the optimum under the
hard constraint $\Var(\hA)\le v$. It is invariant under local unitaries
commuting with $\hA$.
\end{proposition}
\begin{proof}
An infimum of affine functions of $\beta$ with non-negative slopes; the rest is
the envelope theorem and the definition of the Legendre--Fenchel transform.
\end{proof}

\begin{proposition}\label{prop:lambdaprops} %
(i) For $\beta>0$, $\Lambda_\beta(\psi)=0$ if and only if $\psi$ is flat and an
eigenstate of $\hA$. (ii) $\Lambda_\beta$ does not increase under local
isometries $V_A\otimes V_B$ with $V_A$ intertwining the area operators.
(iii) For two independent systems with $\hA=\hA_1+\hA_2$,
$\Lambda_\beta(\psi_1\otimes\psi_2)\le\Lambda_\beta(\psi_1)+\Lambda_\beta(\psi_2)$.
\end{proposition}
\begin{proof}
(i) In finite dimension the infimum is attained; both terms are non-negative
and vanish together only for $\phi=\psi$ flat with zero area variance. (ii)
Such an isometry maps flat states to flat states, preserves overlaps and
preserves the area variance. (iii) A product of flat states is flat, overlaps
multiply and variances add.
\end{proof}
The inequality in (iii) is strict in general: by \S\ref{sec:network} the
left-hand side grows only logarithmically in the number of factors.

The discrete counterpart replaces the penalty by a hard constraint: the free
states are the flat states whose sector weights lie in a subcomplex $K$ of
the simplex $\Delta(S)$ on the sector set $S$, the pullbacks
$\cF_K=\mathrm{Flat}\times_{\Delta(S)}K$. Taking for $K_\tau$ the Vietoris--Rips complex of
$S$ under area distance, which admits superpositions only of sectors whose
areas differ pairwise by at most $\tau$, gives a functor $(\R_{\ge0},\le)\to$ resource theories.
We treat this as the hard-constraint approximation of $\Lambda_\beta$.

\begin{figure}[t]
\centering
\includegraphics[width=0.62\textwidth]{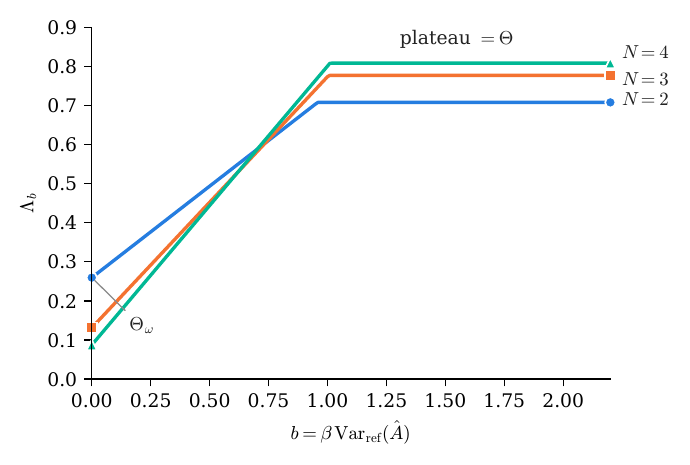}
\caption{The functional $\Lambda_b$ for the Choi state of the $\dP_0$ code at
level two, cut $\{X\}$, against the standardized penalty
$b=\beta\,\Var_{\rm ref}(\hA)$. For $0<b<1$ the values are upper bounds from
Schmidt-aligned flat states. The value at $b=0$ is the relative type functional
$\Theta_\omega$ and the plateau is the type functional $\Theta$
(\S\ref{sec:type}).}
\label{fig:lambda}
\end{figure}

For $\dP_0$ at level two and the cut $\{X\}$, in the standardized variable
$b=\beta\,\Var_{\rm ref}(\hA)$ of \S\ref{sec:scaling}, $\Lambda_b$ rises linearly to
a kink at $b\approx0.96$, $1.01$, $1.01$ for $N=2,3,4$ and is constant beyond
it, as figure~\ref{fig:lambda} shows; for $0<b<1$ the values are upper
bounds from Schmidt-aligned flat states. %

\subsection{Magic relative to a Gaussian reference}\label{sec:relative}
In a bosonic sector the natural free states are Gaussian, and these are not
flat: the squeezed state of Proposition~\ref{prop:squeezed} has capacity
$O(N^2)$ and no non-Gaussianity. Flatness detects stabilizer-type magic; it
does not detect departure from a free field. We therefore measure magic
relative to a reference~\cite{GPB}.

\begin{definition}[reference and relative quantities]\label{def:relative}
A \emph{reference} is a Gaussian state $\omega_\Sigma$ of the arrows in $\Sigma$,
invariant under the gauge group; the basic choice is the test field at
fugacity $\fq$,
\begin{equation}
\omega_\Sigma^{(\fq)}=(1-\fq)^{m_\Sigma}\,\fq^{\hat n_\Sigma},
\end{equation}
with $m_\Sigma$ the number of modes and $\hat n_\Sigma$ the number operator. Here the
\emph{fugacity} $\fq=e^{-\mu}\in[0,1)$ is the statistical weight of one quantum in
the grand-canonical ensemble: a configuration with $n$ quanta has weight $\fq^n$,
and the mean occupation per mode is $\bar n=\fq/(1-\fq)$, so $\fq=\bar n/(1+\bar n)$.
The vacuum is the limit $\fq\to0$, and simple excited or squeezed references are
allowed.

\emph{Convention (matching).} Unless stated otherwise the reference is fixed by
the state: it is the Gaussian state with the same one-body density matrix as
the reduced state $\rho_\Sigma$ on $\Sigma$. For a gauge-invariant state this matrix is proportional to the
identity in colour and is a Hermitian matrix in flavour; in its eigenbasis the
reference is a product of test fields with fugacities
$\fq_f=\bar n_f/(1+\bar n_f)$, where $\bar n_f$ is the mean occupation per mode
in the flavour direction $f$. For flavour-symmetric states this is a single
fugacity $\fq=\bar n_\Sigma/(m_\Sigma+\bar n_\Sigma)$, with $\bar n_\Sigma=\langle\hat n_\Sigma\rangle$.
We also record the \emph{relative entropy} $D_\omega(\psi)=S(\rho_\Sigma\|\omega_\Sigma)$,
which for the matched reference equals $S(\omega_\Sigma)-S(\rho_\Sigma)$ and is the
standard relative entropy of non-Gaussianity.
For a state $\psi$ with reduced state $\rho_\Sigma$ define the \emph{relative
capacity}
\begin{equation}
C_\omega(\psi)=\tr\rho_\Sigma(\log\rho_\Sigma-\log\omega_\Sigma)^2-S(\rho_\Sigma\|\omega_\Sigma)^2 ,
\end{equation}
the variance of the relative modular operator. A pure state is
\emph{$\omega$-flat} if $\rho_\Sigma=\Pi\omega_\Sigma\Pi/\tr(\Pi\omega_\Sigma)$ for a projector
$\Pi$ commuting with $\omega_\Sigma$; let $\cF_\omega$ be the set of such states and
\begin{equation}
\Lambda^{\omega}_\beta(\psi)=\inf_{\phi\in\cF_\omega}\big[-\log|\langle\phi|\psi\rangle|^2+\beta\Var_\phi(\hA)\big].
\end{equation}
\end{definition}

\begin{proposition}\label{prop:relative} %
(i) If the support of $\rho_\Sigma$ lies in that of $\omega_\Sigma$ (otherwise
$C_\omega$ is infinite), $C_\omega(\psi)=0$ if and only if $\psi$ is $\omega$-flat; in
particular the relative capacity of the reference itself vanishes.
(ii) For $\omega=\omega^{(\fq)}$ and $\psi$ of definite occupation $n_\Sigma$, the
$\omega$-flat states of that occupation are the flat states, $C_\omega$ is the
capacity of entanglement, and $\Lambda^\omega_0=\Lambda_0$. For $\beta>0$,
$\Lambda^\omega_\beta\le\Lambda^{(n_\Sigma)}_\beta$, where in $\Lambda^{(n_\Sigma)}_\beta$
the flat free states have the occupation of $\psi$, with equality if the
$\omega$-flat free states are required to have it too; we take these restricted
forms as the convention for states of definite occupation.
(iii) For a gauge-invariant $\psi$ with modular Hamiltonian $\hA+h$,
$C_{\omega^{(\fq)}}(\psi)=\Var\big(\hA+h-\hat n_\Sigma\log(1/\fq)\big)$.
(iv) For any $\psi$ with Schmidt probabilities $\lambda^\downarrow$,
\begin{equation}
\sup_{\phi\in\cF_\omega}|\langle\phi|\psi\rangle|^2\le
\max_{\Pi}\Big(\sum_i\sqrt{\lambda^\downarrow_i\,\omega^\downarrow_{\Pi,i}}\Big)^2 ,
\end{equation}
where $\omega^\downarrow_\Pi$ is the ordered spectrum of $\Pi\omega_\Sigma\Pi/\tr(\Pi\omega_\Sigma)$.
\end{proposition}
\begin{proof}
(i) The variance of $\log\rho_\Sigma-\log\omega_\Sigma$ in $\rho_\Sigma$ vanishes exactly when
this operator is constant on the support of $\rho_\Sigma$. (ii) On a fixed-$n_\Sigma$
subspace $\omega^{(\fq)}$ is proportional to the identity. An $\omega$-flat state
$\phi$ that is spread over several occupations has overlap with $\psi$ equal to
that of its component of occupation $n_\Sigma$, which is flat, times the square root
of the weight of that component; this cannot increase the fidelity, which
gives the statement at $\beta=0$, but it can lower the area variance, so for
$\beta>0$ only the inequality holds in general. (iii) Substitute
$\log\omega^{(\fq)}_\Sigma=\hat n_\Sigma\log \fq+\mathrm{const}$. (iv) Von Neumann's trace
inequality, as in Theorem~\ref{thm:flat}.
\end{proof}

By (ii) every fixed-occupation result of this paper is unchanged; for a
product of test fields the same statements hold flavour by flavour. With the
matching convention the squeezed state $|z\rangle$ has $\fq_1=|z|^2$ and $\fq_2=0$. By (i) the
squeezed state of Proposition~\ref{prop:squeezed}, whose modular Hamiltonian is
$\hat n_\Sigma\log(1/\fq)$, has zero relative capacity with respect to the test field
at the same $\fq$. What remains for a general state is the departure of its
modular Hamiltonian from that of the free field, which is the quantity the
programme of~\cite{CaoMagical,CCKLP} is concerned with. The reference is defined
on $\Sigma$ alone, so it exists for every quiver, including $\dP_0$ where the cubic
analogue of the squeezed state is not normalizable.

\paragraph{Examples: Bell-type states.} A Bell pair is a stabilizer state with a
flat spectrum, so its flatness magic is zero; embedded in bosonic modes it is
not Gaussian. It therefore separates flatness from Gaussianity. In the single-flavour
conifold sector, with the matched reference:
\begin{center}\footnotesize\setlength{\tabcolsep}{3pt}
\begin{tabular}{lcccc}
\toprule
State & Gaussian & $C$ & $C_\omega$ & $D_\omega$\\
\midrule
Squeezed $|z\rangle$ & yes & $N^2\fq\log^2\fq/(1-\fq)^2$ & $0$ & $0$\\
Bell pair $N^{-1}\tr(A_1B_1)|0\rangle$ & no & $0$ & $0$ & $N^2g(N^{-2})-\log N^2$\\
$(|0\rangle+\text{Bell})/\sqrt2$ & no & $\log^2N$ & $\tfrac14\log^2(2+N^{-2})$ & below\\
$(|(2)\rangle+|(1,1)\rangle)/\sqrt2$ & no & $\log^2\frac{N+1}{N-1}$ & $\log^2\frac{N+1}{N-1}$ & below\\
\bottomrule
\end{tabular}
\end{center}
Here $g(\bar n)=(1+\bar n)\log(1+\bar n)-\bar n\log\bar n$. The entries
marked ``below'' are, numerically, $D_\omega=0.262,0.184,0.167,0.153$ for the
superposition with the vacuum at $N=1,2,3,\infty$ and $D_\omega=2.03,1.63$ for
the two-sector state at $N=2,3$. For $N=1$ the third state is the two-mode
state $(|00\rangle+|11\rangle)/\sqrt2$, with $\fq=1/3$. %

Three points follow. First, a Bell pair of definite occupation is
$\omega$-flat: its relative capacity vanishes although it is not Gaussian, and
its non-Gaussianity is seen only by $D_\omega$. The two functionals are
complementary: $D_\omega$ measures distance from the free field, $C_\omega$ the
fluctuation of that distance, and $C_\omega$ vanishes on fixed-area-like states.
Second, when occupations are superposed the ordinary capacity grows as
$\log^2N$ because the two branches have ranks $1$ and $N^2$, whereas the
relative capacity stays $O(1)$: the reference absorbs the degeneracy of the
free field. Third, for superpositions of area sectors at fixed occupation the
relative capacity is the area variance found earlier, of order $1/N^2$.

\subsection{The type functional}\label{sec:type}
The family $\Lambda_\beta$ penalizes fluctuations of the area. It does not
penalize superpositions of sectors of equal area, in particular of sectors
that differ only by abelian charges, which have none. A second functional
records these.
\begin{definition}[type functional]\label{def:type}
For a cut $\Sigma$ with sector projectors $P^\Sigma_\alpha$ of the centre, including the
abelian charges, and a state $\psi$ with weights
$p^\Sigma_\alpha=\langle\psi|P^\Sigma_\alpha|\psi\rangle$,
\begin{equation}
\Theta_\Sigma(\psi)=-\log\max_\alpha p^\Sigma_\alpha .
\end{equation}
For a family $\mathcal S$ of cuts, whose sector projectors commute because they
act on different arrows, $\Theta_{\mathcal S}(\psi)=-\log\max p_{\alpha\beta\cdots}$
with $p_{\alpha\beta\cdots}$ the joint weights.
\end{definition}
\begin{proposition}\label{prop:theta} %
(i) $\Theta_\Sigma(\psi)$ is minus the logarithm of the largest fidelity of $\psi$
with a state of definite sector, attained by the normalized projection onto
the most probable sector. (ii) $0\le\Theta_\Sigma\le H(p^\Sigma)$, with $\Theta_\Sigma=0$
exactly for states of definite sector; it is the min-entropy of the syndrome
type of Proposition~\ref{prop:regionloss}. (iii) $\Theta_\Sigma$ is invariant under
gauge-invariant unitaries acting on one side of the cut. (iv) It is additive:
$\Theta(\psi_1\otimes\psi_2)=\Theta(\psi_1)+\Theta(\psi_2)$ for independent
systems. (v) Let $\Lambda^{\rm sec}$ be defined as $\Lambda_0$ but with free
states required to be flat and of definite sector, and let $\psi_\alpha$ be the
normalized projection of $\psi$ onto sector $\alpha$. Then
\begin{equation}
\Lambda^{\rm sec}(\psi)=\min_\alpha\big[-\log p_\alpha+\Lambda_0(\psi_\alpha)\big]
\ \ge\ \max\big(\Theta_\Sigma(\psi),\,\Lambda_\infty(\psi)\big).
\end{equation}
\end{proposition}
\begin{proof}
(i) A state $\phi$ in sector $\alpha$ has
$|\langle\phi|\psi\rangle|^2=p_\alpha|\langle\phi|\psi_\alpha\rangle|^2\le p_\alpha$.
(ii) follows, with the standard inequality between min-entropy and Shannon
entropy. (iii) Such unitaries commute with the Casimirs. (iv) The weights of a
product are products. (v) The first equality is the identity in (i) with
$\phi$ flat; the bounds hold because $\Lambda_0\ge0$ and because states of
definite sector have definite area.
\end{proof}
Thus the sector-definite endpoint of the interpolation decomposes exactly into
a cost of type and a cost of flatness within the chosen sector, and $\Theta$ is
the first of these optimized alone. Three features distinguish it from
$\Lambda_\beta$: it needs no parameter; it is additive, so that like the
capacity it is extensive in a network; and it responds to abelian sectors.
When the most probable sector is flat and the sectors have distinct areas,
$\Theta$ coincides with $\Lambda_\beta$ at large $\beta$. This is the case for
the Choi state of the $\dP_0$ code at level two, where the plateau of
figure~\ref{fig:lambda} is
$-\log p_{\Lambda^2\Lambda^2}$. For the conifold at level two the Choi state
has $\Theta=\log(19/9)=0.747$, and for the Kronecker code with $m=4$, $k=2$ and
two arrows on each side, $\Theta=\log(3/2)$. For baryonic states the two
functionals separate completely (\S\ref{sec:paulimagic}).

\paragraph{Relative form.} A Gaussian state is not of definite sector, so in
the ensemble $\Theta$ contains a free-field contribution, as the capacity
does. For the test field with one flavour the sector weights are the Schur
measure $p^\omega_\lambda=(1-\fq)^{N^2}\fq^{|\lambda|}(\dim S_\lambda\C^N)^2$, and
$\Theta(\omega^{(\fq)})$ grows roughly in proportion to $N$, as does the
Shannon entropy $H(p^\omega)$: at $\fq=0.5$ it is $1.96$, $3.29$, $4.71$,
$5.94$ for $N=2,\dots,5$, against $H(p^\omega)=2.95$, $4.57$, $6.22$, $7.87$,
numerically, while $S(\omega)=N^2s(\fq)$, with $s(\fq)$ the entropy of one mode (Proposition~\ref{prop:squeezed}). The
contribution is therefore subleading to the entropy but much larger than the
values of order one found for the codes. The squeezed state of
\S\ref{sec:direct} has the same Schur measure as sector weights, so these
values are also its $\Theta$. %
We define, for a
reference $\omega$ with sector weights $p^\omega_\alpha$,
\begin{equation}
\Theta_\omega(\psi)=-\log\max_K
\frac{\big(\sum_{\alpha\in K}\sqrt{p_\alpha p^\omega_\alpha}\big)^2}{\sum_{\alpha\in K}p^\omega_\alpha},
\end{equation}
the maximum being over sets $K$ of sectors. This is minus the logarithm of the
largest classical fidelity between the type distribution of $\psi$ and that of
a state $\Pi\omega\Pi/\tr(\Pi\omega)$ with $\Pi$ a projector in the centre.
\begin{proposition}\label{prop:thetarel} %
(i) $0\le\Theta_\omega\le\Theta$, and $\Theta_\omega(\psi)=0$ exactly when the
type distribution of $\psi$ is that of $\omega$ restricted to a set of sectors;
in particular for states of definite sector, for the reference, and for the
squeezed state with the matched test field. (ii) $\Theta_\omega$ is
subadditive on independent systems, but not additive. (iii) The relative
entropy separates into a type part and a part within sectors,
$D_\omega(\psi)=D(p\|p^\omega)+\sum_\alpha p_\alpha S(\rho_\alpha\|\omega_\alpha)$,
with $\rho_\alpha$, $\omega_\alpha$ the normalized blocks. (iv) Let $\psi$ have
fixed occupation on $\Sigma$ and reduced state maximally mixed within each sector,
and let $\omega$ be a test field, so that $p^\omega_\alpha$ is proportional to
the dimension $D_\alpha$ of the sector. Then $\Theta_\omega(\psi)=\Lambda_0(\psi)$.
\end{proposition}
\begin{proof}
(i) Singletons $K$ give $\max_\alpha p_\alpha$; the ratio is at most one by the
Cauchy--Schwarz inequality, with equality when $p\propto p^\omega$ on $K$ and
$p$ vanishes elsewhere. (ii) Product sets are admissible, which gives subadditivity. It is strict in
general: for the sector weights $p=(0.051,0.307,0.641)$, $(0.509,0.458,0.033)$
and reference weights $(0.210,0.710,0.079)$, $(0.017,0.485,0.497)$ of two
independent systems the sum of the two values is $0.90$ and the value for the
product is $0.53$. %
(iii) Both states are block-diagonal in the sectors; this is the chain rule. (iv) The spectrum of
$\rho_\Sigma$ consists of the values $p_\alpha/D_\alpha$ with multiplicity
$D_\alpha$. In Theorem~\ref{thm:flat} the quantity
$(\sum_{i\le r}\sqrt{\lambda_i})^2/r$ is convex in $r$ within a group of equal
eigenvalues, so its maximum is attained on a union of whole sectors, where it
equals the expression defining $\Theta_\omega$; conversely every $K$ is
realized by a flat state.
\end{proof}
The hypothesis of (iv) holds exactly for the Choi states at level two.
\begin{lemma}\label{lem:typeclassical} %
Let the cut consist of one multiplet with flavour space $F$ carrying two
quanta, and let the code be invariant under a flavour group acting
irreducibly on $\Sym^2F$ and on $\Lambda^2F$. Then the reduced Choi state on
the cut is maximally mixed within each sector.
\end{lemma}
\begin{proof}
$\Sym^2(F\otimes V\otimes\bar V)=\Sym^2F\otimes(S^2V\otimes S^2\bar V\oplus
\Lambda^2V\otimes\Lambda^2\bar V)\oplus\Lambda^2F\otimes(S^2V\otimes\Lambda^2\bar
V\oplus\Lambda^2V\otimes S^2\bar V)$, so the multiplicity space of each of the
four sectors is $\Sym^2F$ or $\Lambda^2F$. The code projector is invariant
under the flavour group, and the partial trace over the complement leaves a
state on the cut that commutes with the flavour group acting on the cut alone.
By Schur's lemma it is a multiple of the identity on each multiplicity space,
and it is maximally mixed on the colour factor by Lemma~\ref{lem:block}.
\end{proof}
This applies to $\dP_0$ with flavour group $SU(3)$ and to the conifold with
$SU(2)$; for $\dP_0$ at $N=2,3$ the reduced Choi state on the $X$ arrows has
exactly this form, numerically. %
At level three the multiplicity spaces are in general reducible, for example
$S^3F\oplus S_{(2,1)}F\oplus\Lambda^3F$ for the pair of mixed-symmetry sectors,
and the lemma does not extend.

For $\dP_0$ at level two the reference
weights of the sectors $(SS,SA,AS,AA)$ are proportional to
$(6d_S^2,3d_Sd_A,3d_Sd_A,6d_A^2)$, and $\Theta_\omega$ equals the value at
$b=0$ in figure~\ref{fig:lambda}, as part (iv) and the lemma require. With the earlier remark that $\Theta$ is
the plateau, the two type functionals are the two ends of the
$\Lambda_b$ curve for these states: at fixed occupation the family
$\Lambda_\beta$ interpolates from $\Theta_\omega$ to $\Theta$. %
The conclusion is that $\Theta_\omega$ carries no information beyond
$\Lambda_0$ at fixed occupation, but is the appropriate form of the type
functional in the ensemble, where $\Theta$ itself is dominated by the
free-field term; and that the type part of $D_\omega$ is available at no
cost.

\section{Radial direction: networks, lattices and colour cuts}\label{sec:network}

In holography the entropy of a boundary region is the area of a minimal
surface in the bulk~\cite{RT} for a static state, and of an extremal
surface in general~\cite{HRT}, so an area belongs to a cut of space at a
position in the radial direction. A single quiver code has an area
operator for every cut by arrows (Lemma~\ref{lem:block}) but no space in
which the cut lies. This section collects the constructions in which a cut is, or stands for,
a cut of space. They are: a tensor network with a quiver cell on each
bond, in two models (\S\ref{sec:models}), with the gauging of its flavour
symmetry (\S\ref{sec:gaugedcell}); a long orbifold quiver taken as a
lattice (\S\ref{sec:ring}), and what colour links between tiles add to it
(\S\ref{sec:colourlink}); the single cell at occupation of order $N^2$
(\S\ref{sec:direct}--\S\ref{sec:impurity}); and cuts through the colour
indices (\S\ref{sec:colour}).

To obtain a radial direction we use the quiver code as a building block of
a tensor network. The HaPPY network~\cite{HaPPY} tiles the hyperbolic disc
with perfect tensors, each proportional to an isometry from any set of at
most half of its legs to the rest, and the entropy of a boundary region is,
up to the bulk entropy, $\log D$ times the number of bonds of its minimal
cut: a discrete Ryu--Takayanagi formula with an area that does not depend
on the bulk state. Take such a network with bond dimension $D$, and on each bond place one
conifold cell, with the $A$ arrows feeding the bulk leg of one adjacent tile
and the $B$ arrows that of the other, so that every bond of the network
carries the cut of a quiver code. The six-leg perfect tensors required exist
for every bond dimension $D$: a tensor product of perfect tensors is perfect,
and they are known for prime powers~\cite{Raissi}, the small cases being quoted
from the literature rather than checked here. The encoding map is
$V_{\rm HaPPY}\circ\bigotimes_\ell V_\ell$, with $V_\ell$ the encoding of the
cell on the bond $\ell$. For a boundary region $\mathcal R$ with minimal cut
$\gamma_{\mathcal R}$, complementary recovery in the network gives
\begin{equation}
S(\mathcal R)=|\gamma_{\mathcal R}|\log D+\sum_{\ell\in\gamma_{\mathcal R}}S_\ell+S_{\rm bulk}(\text{wedge}),
\qquad
\hat{\mathcal A}=|\gamma_{\mathcal R}|\log D+\sum_{\ell\in\gamma_{\mathcal R}}\hA_\ell .
\end{equation}
This is a Ryu--Takayanagi formula in which the area operator
$\hat{\mathcal A}$ has a constant part from the network and a fluctuating part
from the cells on the cut. For the maximally mixed code state at level two
the reduced state of one link has three distinct eigenvalues,
$3/(19d_S^2)$, $3/(19d_A^2)$ and $1/(38d_Sd_A)$, with multiplicities
$3d_S^2$, $3d_A^2$ and $2d_Sd_A$, and a single cell has $S_{\rm link}=3.04$, $4.83$, $6.03$, $C_{\rm link}=1.30$,
$0.62$, $0.41$ and $\Var(\hA)=1.14$, $0.46$, $0.25$ at $N=2,3,4$. %
For a cut through $m$ bonds the cells are independent, so variance and capacity
are additive: $C=m\,C_{\rm link}$ is proportional to the area, and
$C/S=C_{\rm link}/(\log D+S_{\rm link})$. The fidelity-based bound $\Lambda$ is
not additive: a Gaussian estimate of the spectrum of
$\rho^{\otimes m}$ gives
\begin{equation}
\Lambda_m\approx\tfrac12\log(2\pi mC_{\rm link})-\log4,
\end{equation}
which agrees with the exact spectrum to $0.02$ by $m=64$. This is consistent
with the conjecture of~\cite{CaoMagical}, made for conformal field
theories, that non-local magic is linear in
entropy but sublinear when approximation is allowed, and identifies the capacity
as the extensive quantity.

These figures are for a network of independent cells with a global flavour
symmetry and the maximally mixed code of each cell, which includes the
orientation within the flavour multiplets. With the flavour symmetry gauged
(\S\ref{sec:gaugedcell}) the orientation is not a logical degree of freedom
and the entropy of a cut bond is that of its flux. The spectrum of
$\rho^{\otimes m}$ is a multinomial over the three classes of eigenvalues, from
which $\Lambda_m$ is evaluated exactly.

\paragraph{Proto-area of the network.} The questions of \S\ref{sec:response}
can be put to a cut of the network. Let the bulk state be a product over
the cells, the cell on the bond $\ell$ being in a logical state of spectrum
$\lambda_\ell$, and let $\mathcal R$ be a boundary region for which the network has
complementary recovery, with wedge $\mathcal E(\mathcal R)$ and cut $\gamma_{\mathcal R}$. A cell on a
bond of $\gamma_{\mathcal R}$ has one half among the bulk legs of $\mathcal E(\mathcal R)$ and the other
outside; every other cell lies wholly on one side.

\begin{proposition}[proto-area of a cut]\label{prop:netpa} %
Under these assumptions $\rho_{\mathcal R}$ is, up to a unitary on $\mathcal R$ and a pure
ancilla, the product of the maximally mixed halves of the $|\gamma_{\mathcal R}|$ cut bonds,
each of entropy $\log D$, the states of the cells inside
$\mathcal E(\mathcal R)$, and the reduced states of the halves $h_\ell(\mathcal R)$ of the cells on the
cut. With the recovery that decodes the network and then recovers each cell
separately, the proto-area of~\cite{CCKLP} is
\begin{equation}\label{eq:netpa}
S_{PA}(\mathcal R)=|\gamma_{\mathcal R}|\log D+\sum_{\ell\in\gamma_{\mathcal R}}S^{\rm cell}_{PA}\big(h_\ell(\mathcal R);\lambda_\ell\big),
\end{equation}
the sum of the proto-areas of the cut cells for the side that $\mathcal R$ holds, each
evaluated in the logical state of its cell, on which it depends and not only through
its spectrum $\lambda_\ell$.
The cells inside the wedge do not contribute.
\end{proposition}
\begin{proof}
The network restricted to $\mathcal E(\mathcal R)$ is an isometry from its bulk legs and the
cut bonds to $\mathcal R$, up to a unitary on $\mathcal R$; a cell inside is recovered
exactly, so its entropy cancels between $S(\rho_{\mathcal R})$ and the recovered bulk
entropy; a cell on the cut contributes the entropy of its half less the
entropy recovered from that half.
\end{proof}
The recovery used is the product recovery. For two $\dP_0$ cells cut
through a link (\S\ref{sec:qutrit}) it is also the best unitary on the two
halves that preserves the sectors of both cells, numerically. %

The proposition
reduces the cut of the network to the cut of one cell. For the $\dP_0$ cell
with the cut through a link, the half made of two links recovers a qutrit
up to a skew $\epsilon^2$ of $3\times10^{-4}$ to $6\times10^{-3}$, depending
on which of the local maxima of \S\ref{sec:qutrit} is chosen, and the other half
nothing. If the logical system of each cell is such a qutrit, a region
holding the larger halves has
\begin{equation}\label{eq:netlaw}
S_{PA}(\mathcal R)=|\gamma_{\mathcal R}|\big(\log D+s_0\big)-b_2\sum_{\ell\in\gamma_{\mathcal R}}f_2(\lambda_\ell),
\qquad b_2=\tfrac98\epsilon^2\big(1+O(\epsilon^2)\big),
\end{equation} %
on average over the logical bases, with $s_0$ the value at the flat spectrum and $f_2\ge0$ the function of
\eqref{eq:f12}. The complementary region, which holds the smaller
halves, recovers nothing of the cut cells, and its proto-area is the
entropy of those halves. Two consequences: the part of the proto-area that
depends on the logical state is extensive in the cut, so that for a uniform
bulk state it is a fixed fraction, of order $b_2f_2/(\log D+s_0)$, of the
area; and it depends on the cells of the cut alone. In a network of
independent cells matter inside the wedge has no effect on the area of its
boundary. Such an effect requires a coupling between cells, to which we turn.

\subsection{Coupled cells: the Flavour model and the Colour model}\label{sec:models}
The cells above are independent. In principle they are coupled by gauge links
between tiles. We model a link with gauge group $G$ at coupling $t$ by the
heat-kernel state, the analogue on $G$ of a Gaussian centred at the
identity with width set by $t$, whose sectors are the representations $R$
of the electric flux on the link and whose sector weights are
\begin{equation}\label{eq:hk}
p_R=\frac{d_R^2\,e^{-tC_2(R)}}{Z(t)},\qquad \hA_{\rm link}=\log d_R ,
\end{equation}
so that cutting the link contributes $S=-\sum_Rp_R\log(p_R/d_R)$.

\paragraph{Weak coupling.} With $x=\lambda+\rho$ the Casimir is
$C_2(R)=c\,(|x|^2-|\rho|^2)$, with $c>0$ fixed by its normalization. We take
$c=1$ for $U(N)$, so that $C_2(R)=\sum_i\lambda_i(\lambda_i+N+1-2i)$ and the
fundamental has $C_2=N$, as in~\cite{DouglasKazakov}, and $c=\tfrac12$ for
$SU(N)$, with $|x|^2$ taken in the hyperplane $\sum_ix_i=0$; this is the
normalization with generators of index $\tfrac12$ in the fundamental, in
which $C_2=j(j+1)$ for $SU(2)$. The values of $t$ quoted in the paper refer
to these normalizations. The dimension is
$d_R=\Delta(x)/\Delta(\rho)$ with $\Delta(x)=\prod_{i<j}(x_i-x_j)$. Write
$r=\operatorname{rank}G$ and $P=\tfrac12N(N-1)$ for the number of positive roots,
so that $\dim G=r+2P$. The capacity of the cut link is $C=\Var(\log(p_R/d_R))$.

\begin{proposition}[heat-kernel link at weak coupling]\label{prop:hkweak}
Let $G=U(N)$ or $SU(N)$. As $t\to0$,
\begin{equation}\label{eq:hkweak}
S=\frac{\dim G+\operatorname{rank}G}{4}\log\frac1t+O(1),\qquad
\Var(\hA_{\rm link})\to\frac14\sum_{j=1}^{N}\big[j^2\psi'(1+j)-\psi'(2)\big],
\end{equation}
and $C-\Var(\hA_{\rm link})\to\tfrac12\operatorname{rank}G$.
\end{proposition}
\begin{proof}
The weights are $p\propto\Delta(x)^2e^{-ct|x|^2}$ on the strictly dominant
points of the shifted weight lattice $L=\rho+\Lambda_{\rm w}$, of rank $r$ (for
$SU(N)$ in the hyperplane $\sum_ix_i=0$). The summands below are Weyl invariant
and vanish on the walls, so the sums may be taken over all of $L$. Put
$u=(2ct)^{1/2}x$. Then $\log\Delta(x)^2=\log\Delta(u)^2+P\log\frac1{2ct}$ and
$tC_2=\tfrac12|u|^2-ct|\rho|^2$, and every expectation that enters, of
$(\log\Delta(u)^2)^k|u|^{2m}$ with $k,m\le2$, is a ratio of Riemann sums of mesh
$(2ct)^{1/2}$ of $\Delta^2(\log\Delta^2)^k|u|^{2m}e^{-|u|^2/2}$. These functions
are continuous, since $s\log^ks\to0$ as $s\to0$, and bounded by a polynomial
times $e^{-|u|^2/2}$, so their Riemann sums converge to their integrals over
the real span of $L$, and the expectations converge to those of the density
$\propto\Delta(u)^2e^{-|u|^2/2}$, the Gaussian unitary ensemble for $U(N)$. The joint
cumulants of $\ell=\log\Delta(u)^2$ and $Q=\tfrac12|u|^2$ in this ensemble are
derivatives at $\gamma=s=1$ of $\log Z(\gamma,s)$, with
$Z(\gamma,s)=\int|\Delta|^{2\gamma}e^{-s|u|^2/2}du=s^{-(r+2P\gamma)/2}Z(\gamma,1)$.
For $U(N)$, $Z(\gamma,1)=(2\pi)^{N/2}\prod_{j=1}^N\Gamma(1+j\gamma)/\Gamma(1+\gamma)$
is the Mehta integral~\cite[eqs.~(1.5)--(1.6)]{ForresterWarnaar}; for $SU(N)$ it is this
divided by the integral over the centre of mass, which does not depend on
$\gamma$. Hence $\Var\ell=\sum_{j=1}^N[j^2\psi'(1+j)-\psi'(2)]$,
$\Var Q=\tfrac12(r+2P)=\tfrac12\dim G$ and
$\operatorname{Cov}(\ell,Q)=-\partial_\gamma\partial_s\log Z=P$. Since
$\hA_{\rm link}=\tfrac12\ell+{\rm const}$ and $\log(p_R/d_R)=\hA_{\rm link}-Q+{\rm const}$,
this gives the variance and
$C\to\Var(\hA_{\rm link})+\tfrac12\dim G-P=\Var(\hA_{\rm link})+\tfrac12r$.
Finally $S=\log Z_t-\langle\hA_{\rm link}\rangle+\langle tC_2\rangle$ with
$Z_t=\sum_Rd_R^2e^{-tC_2(R)}$, and the same Riemann sums give
$\log Z_t=(P+\tfrac r2)\log\frac1t+O(1)$,
$\langle\hA_{\rm link}\rangle=\tfrac P2\log\frac1t+O(1)$ and
$\langle tC_2\rangle=O(1)$, so the coefficient of $\log\frac1t$ is
$\tfrac12(P+r)=\tfrac14(\dim G+\operatorname{rank}G)$.
\end{proof}
The limiting variances are $\pi^2/8-1=0.2337$, $0.7111$ and $1.4351$ for
$N=2,3,4$. Since $j^2\psi'(1+j)=j-\tfrac12+O(1/j)$, they are
$\tfrac18N^2-\tfrac14(\tfrac{\pi^2}6-1)N+O(\log N)$. The lattice sums reach
both limits to $10^{-4}$ at $t=10^{-3}$, numerically. %

\paragraph{Flavour model.} $G$ is the flavour group, i.e.\ the isometry group of
$Y_5$, whose gauge fields propagate in the bulk: a global symmetry of the
boundary theory is a gauge symmetry of the bulk. Five-dimensional gauge theory
is infrared free, with dimensionless coupling $t\sim g_5^2/\ell\sim1/(N^2\ell)$,
so $t\to0$ at long distance. In that limit any flavour charge can be carried
off by link flux at no cost, the Gauss constraint on matter stops binding, and
the independent-cell model is recovered. By Proposition~\ref{prop:hkweak},
applied to each factor of $G$ (the heat-kernel weight of a product group is the
product of the weights), the link contributes
$2\log(1/t)$ with variance $\pi^2/4-2=0.467$ for the conifold ($SU(2)\times SU(2)$) and
$2.5\log(1/t)$ with variance $0.711$ for $\dP_0$ ($SU(3)$). With $t\sim1/N^2$
these are $O(\log N)$ edge terms. Capacity per entropy falls as
$1/\log(1/t)$: the link approaches a fixed-area state in relative terms.
The coefficient of $1/N^2$ in $t$, fixed in~\eqref{eq:tb}, is large, so that this
logarithmic regime begins only at large $N$.

\paragraph{Colour model.} $G=U(N)$ acts on colour indices: tiles carry open
colour indices and neighbouring tiles are joined by colour links, so that the
network is a $U(N)$ lattice gauge theory with quiver matter. The sector measure
\eqref{eq:hk} is that of two-dimensional Yang--Mills theory on a sphere. With
the 't~Hooft scaling $t=\lambda/N$:
\begin{itemize}[nosep]
\item weak coupling: entropy $\tfrac{N^2+N}{4}\log(1/t)$, area variance
$\approx N^2/8$, capacity $O(N^2)$. Area and capacity both scale as $N^2\propto a$,
as in holography;
\item strong coupling: the trivial representation dominates, the area is small,
and the leading corrections are the few-quanta sectors of \S\ref{sec:quiver};
\item the two regimes are separated at large $N$ by the Douglas--Kazakov
transition~\cite{DouglasKazakov}, at $t_c=\pi^2/(2N)$: the weight
of~\cite{DouglasKazakov} is $e^{-AC_2/2N}$ with the same $C_2$, and the
transition is at the area $A=\pi^2$, where the density $\sqrt{2Nt}/\pi$ of
the $x_i$ at the centre of the weak-coupling semicircle reaches one, the
largest density the lattice allows. This is $t_c=1.64$ and $1.23$ for $N=3$
and $4$, and the exact lattice sums show a crossover near $t\sim1$: at $t=3$
the entropy is below $0.02$, at $t=1$ it is $2.6$ for $U(3)$ and $U(4)$, and
by $t=0.03$ the area variance has reached the limits of
Proposition~\ref{prop:hkweak} within $0.5\%$, numerically.
\end{itemize}
The Colour model is not a model of bulk gauge fields: colour is not a bulk
gauge symmetry. Its role is to supply the $N^2$ area and to connect the
few-quanta sectors with the geometric regime. The Flavour model is the physical
bulk statement.
The weights \eqref{eq:hk} are those of a gauge link. An arrow of a
quiver is matter, and its sectors are weighted by the number of quanta and
not by the Casimir: $p_\kappa\propto\fq^{|\kappa|}d_\kappa(N)^2$ in
Proposition~\ref{prop:squeezed}. Both are the Plancherel measure with a
Boltzmann factor, and they differ in the energy. The second is what the
quiver gives; \S\ref{sec:ring} takes the quiver itself as the lattice, and
\S\ref{sec:colourlink} shows that tiles with matter joined by colour links
are a quiver, on whose code the weight $e^{-tC_2}$ acts.

\paragraph{Response of the area to the enclosed charge.} With coupled cells
the Gauss law ties the flux through a cut to the charge inside it. Take the
Flavour model with $G=SU(2)$ and a cut through $m$ bonds carrying spins
$j_1,\dots,j_m$, each with the weights \eqref{eq:hk}, and let the matter
inside carry spin $J$. The constraint projects the inner ends of the bonds
on total spin $J$; the outer side is then maximally mixed on the
$J$-isotypic part of $V_{j_1}\otimes\dots\otimes V_{j_m}$, of dimension
$N_J(j)\,d_J$ with $N_J$ the multiplicity, and
\begin{equation}\label{eq:gausscut}
S=H(p_J)+\big\langle\log\big(N_J(j)\,d_J\big)\big\rangle_{p_J},\qquad
p_J(j)\propto N_J(j)\,d_J\prod_id_{j_i}e^{-tC_2(j_i)} .
\end{equation}

The area term is the logarithm of the dimension of the space of
intertwiners with the charge, not the sum of the link areas. This is the
area operator of the singlet code of \S\ref{sec:singlet}: there the cut
passes through one node, $N_J=1$ and the area is $\log(2j_{12}+1)$; here
the cut bonds and the charge meet in one intertwiner, and the decomposition
$\bigoplus_JM_J\otimes\bar M_J$ of \S\ref{sec:intrec} is that of the
outer side, with $N_J=\dim M_J$. For large
fluxes the two differ by
$2\log(2J+1)-\tfrac32\log\sigma^2-(J+\tfrac12)^2/2\sigma^2$ with
$\sigma^2=\tfrac13\sum_iC_2(j_i)$. Exact sums for $m=2,3,4$ and $t$ between
$1$ and $0.03$ give
\begin{equation}\label{eq:gaussresp}
\begin{gathered}
\big\langle\log N_Jd_J\big\rangle-\big\langle\log N_0\big\rangle
\approx a\log(2J+1)+b\,C_2(J),\\
\Big\langle\sum_i\log d_{j_i}\Big\rangle_J-\Big\langle\sum_i\log d_{j_i}\Big\rangle_0
\approx\kappa\,\frac{t}{m}\,C_2(J),
\end{gathered}
\end{equation}
with $a$ rising toward $2$ as the fluxes grow and equal to $1$ exactly for
$m=2$, where $N_J=1$, $b$ negative and of order $t$, and
$\kappa=0.42$--$0.58$ for $t\le0.1$, numerically. %
So a charge inside the
cut raises the area term by about twice the logarithm of its dimension, and
raises the flux through each bond in proportion to its Casimir and to the
coupling. With $t\sim1/N^2$ the second is the analogue of a first law: the
change of the area of a surface is the coupling times a quadratic charge of
the matter it encloses, shared among the bonds of the surface. This is a
linear response, the area being an operator on the flux sectors; a
dependence on the entropy of the enclosed state arises here only through
the spread of $J$. The model is the heat-kernel state of~\eqref{eq:hk},
not a state derived from the quiver. %

\subsection{The coupled-cell state from the quiver}\label{sec:gaugedcell}
The heat-kernel weights \eqref{eq:hk} were assumed in \S\ref{sec:models}; here the quiver determines
them. Let the matter of the network be the cells, with the flavour
group $G$ acting on the half of each cell that lies in a tile, and gauge
this symmetry at the level of the state~\cite{HaegemanGauging}: with a link
space $L^2(G)$ on each bond,
\begin{equation}\label{eq:gaugingmap}
\mathcal G_t|\psi\rangle=\int\prod_vdg_v\ \bigotimes_vU_v(g_v)|\psi\rangle
\otimes\bigotimes_{\ell=(v,w)}|K_t(g_vg_w^{-1})\rangle ,
\end{equation}
where $|K_t(g)\rangle$ is the heat-kernel state centred at $g$, and the limit
$t\to0$ is the gauging map of~\cite{HaegemanGauging}. Gauging maps have been applied
to holographic codes in~\cite{DCCW}. The Gauss law now holds at every tile.

\begin{proposition}[flux and charge]\label{prop:flux}
Let a bond separate the network into two parts and let the matter state be
invariant under the global action of $G$. In $\mathcal G_t|\psi\rangle$ the
flux through that bond is the conjugate of the charge of the matter beyond
it, for every $t$: the weights of the link sectors are the probabilities
$p_\Lambda$ that the matter on one side transforms as $\Lambda$, and the
entropy across the bond, with the link divided in the standard way, is
$H(p)+\langle\log d_\Lambda\rangle$ plus the entropy of the multiplicities,
as it was before gauging. The parameter $t$ enters only through the closed
loops of the network.
\end{proposition}
\begin{proof}
Integration over $g_v$ and $g_w$ projects the two ends of the link, each
with the matter on its side, on the singlet; the link is then in the
representation conjugate to that of the matter. For an invariant state the
reduced state of one side is
$\bigoplus_\Lambda p_\Lambda\,(\mathbf 1/d_\Lambda)\otimes\sigma_\Lambda$
before gauging, and the divided link reproduces the factor
$\mathbf 1/d_\Lambda$. A flux that is not fixed by the charges circulates
around a loop, and only such fluxes are weighted by $K_t$.
\end{proof}
So the sectors of the Flavour model are the symmetry-resolved sectors of
the quiver state, and their weights are computed, not assumed. For the cell
they are simple.

\begin{proposition}[flux of a symmetric multiplet]\label{prop:symflux}
Let a code state of $\dP_0$ at level $n$ belong to a multiplet
$\Sym^{3n}$ of the flavour group. Then the half of the cell on one link
transforms as $\Sym^{n}$ and the other half as $\Sym^{2n}$.
\end{proposition}
\begin{proof}
The multiplet is generated from a state of a single flavour by the total
lowering operators, so its dependence on the flavour indices of the $3n$
quanta is totally symmetric, and so is its restriction to the quanta of one
link.
\end{proof}
A bond that cuts such a cell therefore carries one representation, with
area $\log\binom{n+2}{2}$ and no fluctuation: neither the weights
$d_R^2e^{-tC_2}$ nor an entropy growing as $\log(1/t)$. At level two the
code is $2\,\Sym^6\oplus(4,2)$, of dimensions $28+28+27$. For the two
symmetric multiplets the half on the link $X$ is in the $\mathbf 6$ with
probability one and the flavour area $\log6$ has no defect; their
highest-weight states are $\chi_R(X_1Y_1Z_1)|0\rangle$ for the two
diagrams. For $(4,2)$ the flux fluctuates: $p(\mathbf 6)=0.545$, $0.487$,
$0.468$, $0.459$ for $N=2,\dots,5$, with variance $0.12$ of the flavour
area; matching the ratio $p(\mathbf 6)/p(\bar{\mathbf 3})$ to \eqref{eq:hk}
would need $t=0.60$--$0.77$, a strong coupling.

\paragraph{The logical system of a gauged cell.} In the gauged network the
orientation within a multiplet is carried off by the flux, and what remains
of a cell is the space of multiplicities: $\C^2$ for $\Sym^6$ and $\C$ for
$(4,2)$ at level two, and in general, for the symmetric multiplets, the
span of the diagrams $R$. The logical system is the choice of diagram. For
a cut through a link it is central. With the flavour index held by a
purifier, the two halves have entropies $\log12$ and $\log30$, that is, the
logarithm of the dimension of the flux plus one bit for the diagram, and
the coherent information of the diagram qubit vanishes toward either half,
with the purifier on either side ($N=2,\dots,5$). The code is then exact,
with area operator $2\log d_R+\log d_\Lambda$, and the area responds to
matter linearly, through Proposition~\ref{prop:arearesp}.

The nearly recoverable qutrit of \S\ref{sec:qutrit} does not survive. At
every local maximum it is spread over the three multiplets, the two copies
of $\Sym^6$ and the $(4,2)$, with weights of about $0.3$, $0.1$ and $0.55$,
and uses the orientation, so it is not
invariant, and the gauging removes it. The law \eqref{eq:netlaw} holds for
the network of independent cells with a global flavour symmetry; in the
network with the flavour symmetry gauged, which is the one that
corresponds to a bulk with gauge fields, a cut through the links has an
area operator and no dependence of the proto-area on the entropy of the
logical state. That dependence is found for the invariant logical system,
the diagrams, with the cut through the colour indices
(\S\ref{sec:colour}).

\paragraph{The weight of the flux.} The fluxes that the charges of the
matter do not fix are those of the vacuum of the gauge field, and their
weight follows from the two-point function of the flavour current of the
quiver. Three steps give it.

(i) With generators of index $\tfrac12$ in the fundamental, the coefficient
of $\langle J^a_\mu(x)J^b_\nu(0)\rangle=C_J\delta^{ab}I_{\mu\nu}(x)/x^6$ is
fixed by the anomaly~\cite{AFGJ},
\begin{equation}\label{eq:kflav}
C_J=\frac{3k}{4\pi^4},\qquad k\,\delta^{ab}=-3\tr\big(R\,T^aT^b\big),
\end{equation}
the trace running over the fermions. For $\dP_0$ the $3N^2$ triplets of
R-charge $\tfrac23$ give $k=\tfrac32N^2$; this agrees with the free-field
value $3N^2\cdot\tfrac12\,(\tfrac1{4\pi^4}+\tfrac1{2\pi^4})$, as it must for
an orbifold of $\mathcal N=4$, and with a third of the parent's value at rank
$3N$. For the conifold each $SU(2)$ has $k=\tfrac34N^2$.

(ii) The charge of a region $A$ fluctuates in the vacuum. At equal times the
correlator of the charge densities is $-C_J\delta^{ab}/|x|^6$ at separation
$x$, with a contact term that makes its integral vanish, so that
$\langle Q^a_AQ^b_A\rangle=\delta^{ab}C_J\int_A\!\int_{\bar A}|x-y|^{-6}$;
for a planar boundary and separations larger than $\epsilon$,
\begin{equation}\label{eq:qvar}
\frac{\langle Q^a_AQ^b_A\rangle}{\mathrm{Area}}=\frac{\pi C_J}{4\epsilon^2}\,\delta^{ab}.
\end{equation}

(iii) By Proposition~\ref{prop:flux} the flux through the cut $\gamma_A$ is
the charge of $A$. A charge that is the sum of many small independent
contributions, with $\langle Q^aQ^b\rangle=\sigma^2\delta^{ab}$, is
distributed over representations as
$p_\Lambda\propto d_\Lambda^2e^{-C_2(\Lambda)/2\sigma^2}$: the weights
\eqref{eq:hk} with $t=1/2\sigma^2$ and $C_2=\sum_aT^aT^a$ for the generators
of (i), that is $c=\tfrac12$. The approach to this limit, with its rate,
is the following.

\begin{proposition}[central limit of the flux]\label{prop:fluxclt}
Let $p_\Lambda=d_\Lambda m_\Lambda/\dim V^{\otimes M}$, with $m_\Lambda$ the
multiplicity of $\Lambda$ in $V^{\otimes M}$, be the distribution of the
total charge of $M$ independent quanta, let $q_\Lambda$ be the
weights~\eqref{eq:hk} at $t=1/2\sigma^2$ on the representations of the same
triality as $V^{\otimes M}$ (parity of $2J$ for $SU(2)$), and let
$y=\sqrt t\,(\lambda+\rho)$, in the hyperplane $\sum_iy_i=0$. For $y$ in a
compact set
\begin{equation}\label{eq:fluxedge}
\frac{p_\Lambda}{q_\Lambda}=\mathcal N_M\big(1+\sqrt t\,A_1(y)+t\,A_2(y)+O(t^{3/2})\big),
\end{equation}
with $\mathcal N_M$ independent of $\Lambda$, where
\begin{enumerate}[label=(\alph*)]
\item for $M$ spins $\tfrac12$, $t=2/M$: $A_1=0$ and
$A_2=-\tfrac1{24}|y|^4+\tfrac12|y|^2-\tfrac58$;
\item for $M/2$ triplets and $M/2$ antitriplets, $t=3/M$: $A_1=0$ and
$A_2=-\tfrac1{48}|y|^4+\tfrac{13}{24}|y|^2-\tfrac53$;
\item for $M$ triplets, $t=3/M$: $A_1=\tfrac12\,y_1y_2y_3$.
\end{enumerate}
The total variation distance $\delta_M=\tfrac12\sum_\Lambda|p_\Lambda-q_\Lambda|$
obeys $M\delta_M\to c_2$ in (a), $M\delta_M\to c_{3\bar3}$ in (b) and
$\sqrt M\,\delta_M\to\tfrac{35}{32\sqrt\pi}=0.617082$ in (c), where, with
$u_\pm=6\pm\sqrt{15}$ and $v_\pm=13\pm\sqrt{41}$,
\begin{equation}\label{eq:fluxtv}
\begin{aligned}
c_2&=\frac{(\sqrt{15}-1)\,u_+^{3/2}e^{-u_+/2}+(\sqrt{15}+1)\,u_-^{3/2}e^{-u_-/2}}{6\sqrt{2\pi}}=0.389551,\\
c_{3\bar3}&=\frac{(2441\sqrt{41}+14517)\,e^{-v_+/2}+(2441\sqrt{41}-14517)\,e^{-v_-/2}}{48}=0.895015 .
\end{aligned}
\end{equation}
In (c) the mean difference of the Dynkin labels tends to
$\langle a-b\rangle\to\tfrac{9\sqrt3}{4\pi}=1.240490$.
\end{proposition}
\begin{proof}
The weights of $V^{\otimes M}$ are the end points of a walk of $M$ independent
steps, each uniform on the weights of $V$, and the Weyl character formula
gives $m_\Lambda/\dim V^{\otimes M}=\sum_{w\in W}\varepsilon(w)P_M(x-w\rho)$, with
$x=\lambda+\rho$ and $P_M$ the law of the walk. The local Edgeworth
expansion on the lattice~\cite{BhattacharyaRao} writes $P_M$, to any order
in $\sqrt t$, as $\exp\big(\sum_{k\ge3}K_k(-\partial)/k!\big)$ applied to the
Gaussian of variance $1/t$ in each direction, with $K_k$ the cumulant forms
of the walk. This operator commutes with $W$ and with translations, so the
alternating sum acts on the Gaussian alone, and the Weyl denominator formula
turns it into $e^{-t|x|^2/2}\prod_{\alpha>0}2\sinh(t\langle\alpha,x\rangle/2)$,
while $q_\Lambda\propto d_\Lambda e^{-t|x|^2/2}\prod_{\alpha>0}\langle\alpha,x\rangle$.
Expanding in $\sqrt t$, $A_1$ comes from the third cumulant alone and $A_2$
from the fourth, from the square of the third and from the first correction
of the $\sinh$. The third cumulant is a cubic invariant of $W$; $SU(2)$ has
none, and that of $\bar{\mathbf 3}$ is minus that of $\mathbf 3$, so $A_1=0$
in (a) and (b). Under $q$ the law of $y$ tends to the density
$\propto\prod_{\alpha>0}\langle\alpha,y\rangle^2e^{-|y|^2/2}$ of the
eigenvalues of a traceless GUE matrix, for which $|y|^2$ is a $\chi^2$
variable with $\dim G$ degrees of freedom. Since
$\delta_M=\tfrac12\langle|p_\Lambda/q_\Lambda-1|\rangle_q$, the constants are
$\langle|A_2-\tfrac14|\rangle$ over $\chi^2_3$, $\tfrac32\langle|A_2-1|\rangle$
over $\chi^2_8$, and $\tfrac{\sqrt3}{4}\langle|y_1y_2y_3|\rangle=\tfrac{\sqrt3}4\cdot\tfrac{35}{8\sqrt{3\pi}}$,
all elementary integrals, and $\langle a-b\rangle\to\langle-3y_2A_1\rangle$
over the chamber $y_1>y_2>y_3$. The tails are controlled by the moments of
$C_2$ under $p$, which are polynomials in $M$. The limit law of $y$ is that
of~\cite{TateZelditch,PostnovaReshetikhin}.
\end{proof}
The exact distributions, computed by the Pieri rule, reach these constants
and the form~\eqref{eq:fluxedge}, numerically. %
In R\'enyi divergence the approach is of the order of $\delta_M^2$. Since
$\langle p_\Lambda/q_\Lambda-1\rangle_q=0$, \eqref{eq:fluxedge} gives, on
compact sets of $y$,
$D_\alpha(p\|q)=\tfrac\alpha2\big\langle(p_\Lambda/q_\Lambda-1)^2\big\rangle_q\,(1+o(1))$
for every fixed $\alpha>0$, $D_1$ being the Kullback--Leibler divergence. With
$\operatorname{Var}A_2=\tfrac14$ over $\chi^2_3$ and $\tfrac{19}{36}$ over
$\chi^2_8$, and $\langle A_1^2\rangle=\tfrac14\langle(y_1y_2y_3)^2\rangle=\tfrac{10}9$,
this is
\[
M^2D_\alpha\to\tfrac12\,\alpha\ \text{in (a)},\qquad
M^2D_\alpha\to\tfrac{19}8\,\alpha\ \text{in (b)},\qquad
M\,D_\alpha\to\tfrac53\,\alpha\ \text{in (c)}.
\]
We do not bound the tails, where in case (c) $p_\Lambda/q_\Lambda$ is large;
the exact distributions reach these limits within $0.1\%$ for
$\alpha=\tfrac12,1,2,4$, numerically. %
The third cumulant is odd under conjugation, so for any sum of independent
charges invariant under conjugation the first correction is of order $t$,
that is $1/M$. The vacuum is invariant under conjugation, so the faster rate
applies, and the heat-kernel form is that of the vacuum fluctuation of the
flux, with its parameter fixed. If
the network has $n_b$ bonds on the cut for each area $\epsilon^2$ of the
boundary, each bond has variance $\sigma_b^2=\pi C_J/4n_b$ and
\begin{equation}\label{eq:tb}
t_b=\frac{2n_b}{\pi C_J}=\frac{8\pi^3n_b}{3k},\qquad
t_b=\frac{16\pi^3}{9}\,\frac{n_b}{N^2}\approx55.1\,\frac{n_b}{N^2}\ \ (\dP_0),\qquad
t_b\approx110\,\frac{n_b}{N^2}\ \ (\text{conifold}),
\end{equation}
and the total flux through a cut of $|\gamma|$ bonds has $t=t_b/|\gamma|$.
In the two-derivative bulk theory the same coefficient is the coupling,
$L/g_5^2=\pi^2C_J/6=k/8\pi^2$~\cite{FMMR}, which reproduces
$L/g_5^2=N^2/16\pi^2$ for $\mathcal N=4$; \eqref{eq:tb} is the statement
$t\sim g_5^2/\ell$ of the Flavour model with its coefficient.

The coefficient in~\eqref{eq:tb} is large. The bonds are at weak coupling, $t_b<1$, only for
$N>7.4\sqrt{n_b}$ in $\dP_0$ and $N>10.5\sqrt{n_b}$ in the conifold; below
that the vacuum flux is mostly in the trivial representation and the
fluxes of \S\ref{sec:gaugedcell}, fixed by the charges, dominate. At
$N=32$, $n_b=1$, a bond of $\dP_0$ has $t_b=0.054$ and entropy $11.3$, of
which the leading term $\tfrac{5}{2}\log(1/t_b)$ of \eqref{eq:hkweak} is
$7.3$; the remaining $4.0$ is the constant term, already at its
$t\to0$ value. The response \eqref{eq:gaussresp} of the
flux to an enclosed charge becomes
$\kappa\,t_b\,C_2(J)/m\approx28\,n_b\,C_2(J)/(mN^2)$ for $\dP_0$: of order
$1/N^2$, with a coefficient set by $k$. The constant $n_b$ depends on the
network and is of order one, and \eqref{eq:qvar} is
the leading, area term for a planar boundary. Equation~\eqref{eq:kflav} and the bulk normalization are quoted from the
literature and checked on free fields and on $\mathcal N=4$; the remainder is
derived here; the passage from independent small charges to the vacuum of
the gauge field is the Gaussian approximation.

\subsection{The quiver as the lattice: a deconstructed direction}\label{sec:ring}
The Colour model need not be imposed. A bifundamental arrow is a link
between two gauge groups, and a quiver with many nodes is a lattice gauge
theory whose sites are the nodes; for the orbifolds
$\C^3/\Gamma$~\cite{DGM,KS,LNV} the nodes form a discrete circle or torus.
The code of such a quiver is the Colour model with its state supplied: the
Gauss law holds at every node, Lemma~\ref{lem:block} gives the area operator
of a region of arrows as the sum of $\log d$ over its boundary nodes, and
the weights of the sectors are those of the code. The radial cut of a
network and the cut of a cell are then the same kind of cut.

The orbifold of $\C^3$ by $\Z_k$ gives a quiver with $k$ nodes on a ring.
At long wavelengths a long circular quiver behaves as a gauge theory with
one more dimension, whose lattice sites are the
nodes~\cite{Deconstruction}, so that a set of consecutive arrows is a
region of space; this is the only cut by arrows used here for which that
is so.

\begin{figure}[t]
\centering
\includegraphics[width=0.86\textwidth]{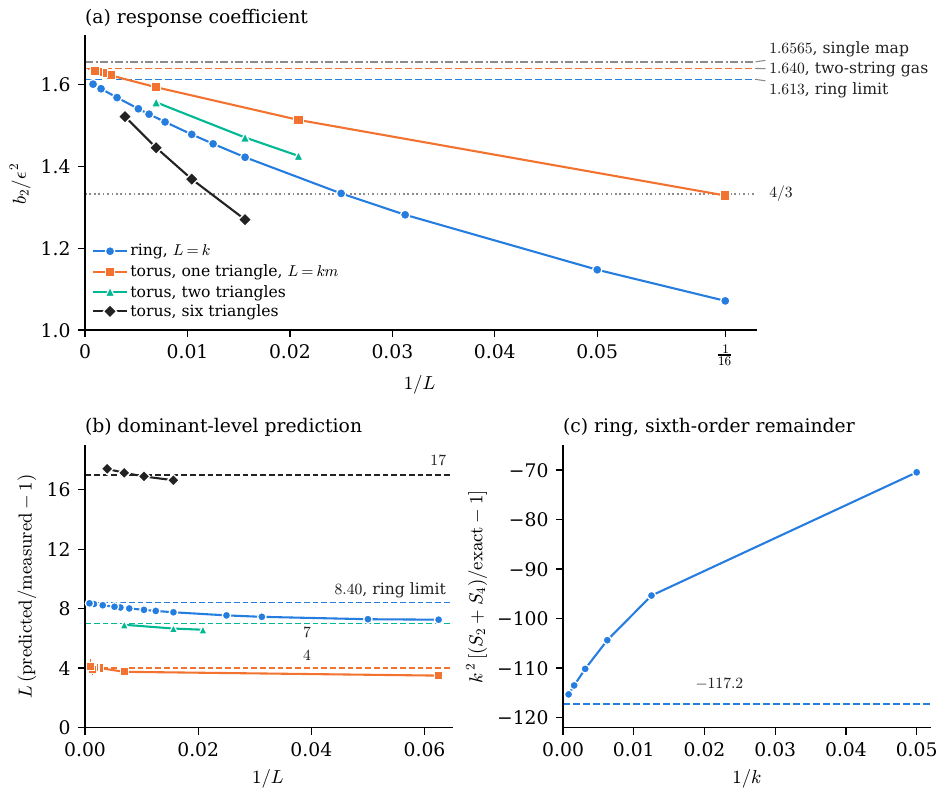}
\caption{The response coefficient of a plaquette of the ring and of regions of the torus
tends to the values of a dilute string gas, and the prediction with the dominant level
of the reference state as reference converges as $1/L$. (a) $b_2/\epsilon^2$ against the
inverse size, $L=k$ for the plaquette of the ring with $k=16$ to $1280$ and $L=km$ for
one, two and six triangles of the $k\times m$ torus, all at $N=2$; the horizontal lines
are $\tfrac43$, the limit $1.613$ of the ring, the value $1.640$ of the two-string gas
and the coefficient $1.6565$ of a single map into a new sector, and the dotted curve is
$1.640-6.6/(km)$. (b) $L$ times the excess of the predicted over the measured response;
the dashed lines are the limit $8.40$ of the ring and $4$, $7$ and $17$ for one, two and
six triangles, and the bars show the rounding of the torus ratios to three decimals.
(c) The remainder on the ring after the term of fourth order, times $k^2$, with its
limit $-117.2$.}
\label{fig:ringresponse}
\end{figure}

We take $\C^3/\Z_k$ with weights $(1,1,-2)$: nodes $i\in\Z_k$, arrows
$\Phi^a_i:i\to i+1$ forming a doublet and $Z_i:i\to i-2$, and
$W=\sum_i\varepsilon_{ab}\tr\Phi^a_i\Phi^b_{i+1}Z_{i+2}$; $k=3$ is $\dP_0$.
In the highest-weight sector of the flavour group the F-term operators
that act are $\sum_r\big(a_{Z_{i+1},pr}a_{\Phi_{i-1},rq}
-a_{\Phi_{i+1},pr}a_{Z_{i+2},rq}\big)$, which move a closed string
$\Phi_i\Phi_{i+1}Z_{i+2}$ from one plaquette to the next. With two strings
the invariants are $3k+k(k+1)/2$ products of traces of closed paths, and
the code has dimension two for every $k\ge5$ and $N\ge2$
(Proposition~\ref{prop:condensate}): the two
diagrams again. In the code the quanta are spread evenly over the ring (a
window of three arrows holds $10/k$ of the six). Let $\bar A$ be one
plaquette, the three arrows among three consecutive nodes, and $A$ the
rest. The code is recovered from $A$ up to a deficit $k(\log2-I_c)$
between $2.52$ and $2.20$ for $k=5$ to $16$ at $N=3$, nearly independent of
$N$, with $I_c/\log2$ rising from $0.26$ to $0.80$, and the Holevo
information reaching the plaquette falls from $0.16$ to $0.05$,
numerically. %
The small parameter
that the three-node cell lacks is the inverse length of the ring: the erasure
probability $\tfrac13$ of \S\ref{sec:impurity} is $1/k$ at $k=3$. The
logical system is invariant under the flavour group, so the code survives the
gauging of \S\ref{sec:gaugedcell}, and the cut is a cut of the lattice.
The plaquette commutes with the three groups at its nodes, so
Lemma~\ref{lem:block} applies with $U(N)^3$: its entropy is
$\langle\hA\rangle+S_{\rm bulk}$ with $\hA$ the logarithm of the dimension
of the representation carried by its three arrows. With the code written in
the sectors of these groups, and the translation-invariant combinations
alone to reach long rings, the test of \S\ref{sec:response} for $A$ gives,
at $N=2$, a skew $\epsilon^2\approx1.35/k$ from the nearest exact code,
$k\epsilon^2$ falling from $1.43$ at $k=16$ to $1.35$ at $k=192$ and $1.34$
at $k=1280$. The proto-area of $A$ falls from its value at the flat logical
spectrum within the span of $f_1$ and $f_2$ for every $k$, with
$R^2\ge0.9996$ for the two-parameter fit. As the ring grows the part in
$f_1$ keeps falling and the coefficient of $f_2$ rises, from
$1.07\,\epsilon^2$ at $k=16$ to $1.54\,\epsilon^2$ at $k=192$, towards its
limit $b_2=1.613\,\epsilon^2$ derived below, as
figure~\ref{fig:ringresponse}(a) shows. It is
above the $1.45\,\epsilon^2$ found for the cut through the colour indices
at $N\le10$ in \S\ref{sec:colour}, which rises again at larger $N$; both
have a logical qubit, for
which~\eqref{eq:universal} gives $\tfrac43$, and both exceed it, by a fifth
and by about a tenth; the account below shows that on the ring
the comparison with~\eqref{eq:universal} is not the relevant one.
For $N=3$ the figures agree with those of $N=2$ to two digits up to $k=32$,
and $b_2/\epsilon^2$ is $1.43$ at $k=64$, numerically. The recovery is
restricted to unitaries that are block-diagonal in the sectors; allowing
any unitary on $A$, with the colour factors written out, changes nothing
at $k=8$. The area of the plaquette is $\langle\hA\rangle\approx4.7/k$,
somewhat below the count of strings cut by its boundary, $8\log2/k=5.5/k$
for two strings each crossing with probability $2/k$ and carrying $2\log N$.

\paragraph{Where the response comes from.} The reference state of the
plaquette and its complement is far from flat. The sector without flux
has two Schmidt levels with weights in the ratio $49$, and the sectors
with flux have weight $0.96$ to $0.98$ of $\epsilon^2$ each: one level
carries all but a weight of order $\epsilon^2\sim1/k$, and it is a
product state of the plaquette and the rest. A division of the skew by
sector with $\chi$ taken flat in each, which is what
\eqref{eq:universal} and Proposition~\ref{prop:sector} assume, gives
$0.75$ to $0.78$ of the measured response for $k\ge128$. With
Proposition~\ref{prop:levels} and the dominant level alone as reference,
everything else in its own block, the predicted response divided by the
measured one is $1.455$ at $k=16$ and $1.042$ at $k=192$, for $N=2$.
The excess over one is the term of fourth order of
Proposition~\ref{prop:fourth}, $8.40/k$ in the limit derived below, as
figure~\ref{fig:ringresponse}(b) shows, and
with that term the remainder is the term of sixth order of
Proposition~\ref{prop:sixth}: $-115/k^2$ at $k=1280$, against the limit
$-117.2/k^2$ below, as figure~\ref{fig:ringresponse}(c) shows; with it what
is left falls about as $1/k^3$.
At $k\le32$ the expansion, whose
parameter is the leaked weight over the smallest eigenvalue of the
logical state, does not converge on the steepest spectra: the parameter is $6.9$ at
$k=20$ for the eigenvalue $0.02$, while~\eqref{eq:exactpa} reproduces the
measured response exactly, numerically. %
For a long ring both limits have closed forms. As $k$ grows the outside
block tends, numerically, to that of
the string gas of \S\ref{sec:density}: in the basis $|F\rangle$,
$|B\rangle$ of \S\ref{sec:gas}, $kN=\mathrm{diag}(6,\tfrac{147}{38})$ and
$k\Psi(\rho)_{ij}=C_{ij}\rho_{ij}$ with $C_{FF}=6$, $C_{BB}=\tfrac{147}{38}$
and $C_{FB}=2\sqrt{2s}=\tfrac4{19}\sqrt{114}$, the last from the two
sectors that both logical states reach in the same state of the
plaquette. With this block Propositions~\ref{prop:fourth}
and~\ref{prop:sixth}, averaged exactly, give the limits $8.40/k$ of the
excess and $-117.2/k^2$ of the remainder, that is $6.26\,\epsilon^2$ and
$-65.0\,\epsilon^4$ with $k\epsilon^2\to\tfrac{375}{152}-\tfrac2{19}\sqrt{114}$,
and $b_2\to1.613\,\epsilon^2$. %

With the four levels of weight above $\epsilon^2/10$ as reference
the prediction does not converge to the measured response, as expected for levels no heavier than the skew, and
the part~\eqref{eq:levels} of the prediction, which is the part that
\cite{CCKLP} describe, is below $10^{-3}$, numerically. So on a long ring the response of the
proto-area, its component along $f_1$ included, is of the second kind,
that of \eqref{eq:sectorpa}: weight of order $1/k$ moved from a product state
into the second level of the flux-free sector and into the sectors with
flux, where it is seen from both sides. The coefficient
$b_2$, $1.613\,\epsilon^2$ in the limit, is the projection of that
response on $f_2$; for a skew that is a single map into a new sector the
closed form is~\eqref{eq:rank1}, with fitted coefficient $1.6565$ on these
spectra, and the ring and the torus mix several such maps. %

So for a cut of the lattice in a code that is invariant under the flavour
group, the proto-area of~\cite{CCKLP} depends on the logical state through
a small skew, of order the inverse length of the ring, with a dependence
on the spectrum that their function $f_2$ fits but that is not produced
by the mechanism of their formula, numerically. This is the radial statement that the %
network of \S\ref{sec:gaugedcell} lacked. Two dimensions, more
strings and a form of the code states that reaches finite density are in
\S\ref{sec:lattice}.

\subsection{Colour Gauss laws across tiles}\label{sec:colourlink}
The Colour model of \S\ref{sec:models} joins tiles that carry open colour
indices by links. With matter on the tiles it is not a new construction.

\begin{proposition}[colour gauging is gluing]\label{prop:glue}
Let $\cF_1$ and $\cF_2$ be Fock spaces of two tiles, each with an open node
on which $U(N)$ acts, and let the two nodes be joined by a link with
Hilbert space $L^2(U(N))$, on which $(g_1,g_2)$ acts by
$U\mapsto g_1Ug_2^{-1}$. Then the states of
$\cF_1\otimes L^2(U(N))\otimes\cF_2$ invariant under both groups are, by
$\Psi\mapsto\Psi(1)$, isometric to the invariants of the diagonal $U(N)$ in
$\cF_1\otimes\cF_2$, that is, to the invariant space of the quiver in which
the two nodes are identified. Under this map the electric sector $R$ of the
link is the sector of the centre of Lemma~\ref{lem:block} for the division
of the arrows at that node into those of the two tiles, the entropy of a
cut through the link is that of the lemma, the Casimir of the link is the
Casimir of the node restricted to one tile, and a superpotential with the
link variable inserted where a path crosses becomes the superpotential of
the glued quiver.
\end{proposition}
\begin{proof}
An invariant state is a function $\Psi:U(N)\to\cF_1\otimes\cF_2$ with
$\Psi(g_1Ug_2^{-1})=\rho_1(g_1)\rho_2(g_2)\Psi(U)$. Then
$\Psi(U)=\rho_1(U)\Psi(1)$, and $\Psi(1)$ is invariant under the stabilizer
of $U=1$, the diagonal group; conversely every diagonal invariant extends.
Since $\rho_1$ is unitary, $\int|\Psi(U)|^2dU=|\Psi(1)|^2$. If
$\Psi(1)=\sum_R\Psi_R$ with $\Psi_R$ in the isotypic component $R$ of
$\cF_1$, then $\Psi(U)=\sum_R\rho_R(U)\Psi_R$ is the Peter--Weyl
decomposition in the link variable. The remaining statements follow by
evaluating at $U=1$.
\end{proof}

So a network of tiles with colour Gauss laws imposed across the links is
one quiver gauge theory, and its code is the code of that quiver; the ring
of \S\ref{sec:ring} is an instance, with any division of the arrows at a
node in the place of a link. As for the flavour symmetry
(Proposition~\ref{prop:flux}), the flux is fixed by the charge: the factor
$d_R^2$ of~\eqref{eq:hk} is the multiplicity of a link without matter, and
with matter the weights are those of the code. What the Colour model adds
is the state of the link. A link in the heat-kernel state at coupling $t$
acts on the invariants as $e^{-t\hat C_2/2}$, with $\hat C_2$ the central
Casimir, so that the code becomes
\begin{equation}\label{eq:dressed}
\cC_t=e^{-\frac t2\sum_v\hat C_{2,v}}\,\cC_0 ,
\end{equation}
the sum being over the links cut. At $t=0$ this is the quiver code and as
$t\to\infty$ its projection on the sector without flux.

We evaluate~\eqref{eq:dressed} on the ring with two strings, with a link at
each of the three nodes of the plaquette $\bar A$, and repeat the analysis
of \S\ref{sec:ring}. For $N=2$ and $k=64$ the coupling of the link
suppresses the flux, the probability of no flux rising from $0.94$ at $t=0$
to one, and for $t\gtrsim1$ the area operator of the cut vanishes on the
code. The skew falls from $1.37/k$ to $0.63/k$ and no further, with
$k\epsilon^2$ between $0.61$ and $0.73$ at $t=\infty$ for $k=16$ to $96$
and for $N=3$: strong coupling of the links does not give %
independent tiles, because the strings still move between the plaquette
and its complement through the terms of the superpotential that cross the
cut, and the number of strings inside remains entangled with the rest.
The law of~\cite{CCKLP} holds at every $t$, with $b_2/\epsilon^2$ between
$1.42$ and $1.55$ at $k=64$ and between $1.47$ and $1.59$ at $k=96$,
numerically.

At $t=\infty$ the entropy of the plaquette is %
entirely the term of Lemma~\ref{lem:block} that comes from the
gauge-invariant data, and the response of the proto-area to the logical
state is unchanged in form. In this code, therefore, the dependence of the
proto-area on the logical state is not carried by the operator
$\sum\log d$: at $t=0$ that operator accounts for $0.07$ of an entropy of
$0.50$, and the response survives its removal. The area operator of
Lemma~\ref{lem:block} and the proto-area of~\cite{CCKLP} are different
quantities here, and they need not be related before the occupation is of
order $N^2$, where the first is large; these statements are numerical, for
$N=2$ to $k=96$ and $N=3$ to $k=32$. %

\subsection{Direct evaluation in the quiver code at $n\sim N^2$}\label{sec:direct}
The geometric regime, occupation of order $N^2$ with area and area variance
of order $N^2$ as in holography (\S\ref{sec:scaling}), can be reached inside
the conifold code itself. States
built from $A_1$ and $B_1$ alone are annihilated by all F-term operators, since
each of these removes two arrows of different flavour. This single-flavour
sector is therefore contained in $\cC_0$. By the Cauchy identity it has one
gauge-invariant state for each partition $\kappa$ with at most $N$ rows,
\begin{equation}
|\kappa\rangle=\frac{f_\kappa}{n!\,d_\kappa(N)}\,\chi_\kappa(A_1B_1)|0\rangle,
\qquad \hA|\kappa\rangle=2\log d_\kappa(N)\,|\kappa\rangle ,
\end{equation}
using $\|D^\kappa_{IJ}(A)\|^2=n!/f_\kappa$ in the Fock inner product. Every
basis state is area-definite and the area operator is exactly logical here.

\begin{proposition}[squeezed state]\label{prop:squeezed}
Let $|z\rangle=\exp(z\,\tr A_1B_1)|0\rangle$ and $\fq=|z|^2<1$. Then
\begin{equation}
|z\rangle=\sum_\kappa z^{|\kappa|}d_\kappa(N)\,|\kappa\rangle,\qquad
p_\kappa=(1-\fq)^{N^2}\fq^{|\kappa|}d_\kappa(N)^2 ,
\end{equation}
the reduced state on the $A$ arrows has modular Hamiltonian
$|\kappa|\log(1/\fq)+\mathrm{const}$, and
\begin{equation}
S=N^2s(\fq),\quad s(\fq)=-\log(1-\fq)-\frac{\fq\log \fq}{1-\fq},\qquad
C=N^2\frac{\fq\log^2\fq}{(1-\fq)^2},\qquad \langle n\rangle=\frac{N^2\fq}{1-\fq}.
\end{equation}
\end{proposition}
\begin{proof}
$(\tr M)^n=\sum_{\kappa\vdash n}f_\kappa\chi_\kappa(M)$ and the norm above give
the expansion. Alternatively $|z\rangle$ is a product of $N^2$ two-mode squeezed
vacua pairing the modes $A_{ab}$ and $B_{ba}$; the normalization is the Cauchy
identity $\sum_\kappa \fq^{|\kappa|}d_\kappa^2=(1-\fq)^{-N^2}$.
\end{proof}

With $x_i=\kappa_i+N-i$ the sector measure is $\Delta(x)^2\prod_i\fq^{x_i}$ on
distinct non-negative integers, a Meixner ensemble: the same log-gas as the
Colour link \eqref{eq:hk}, with a geometric weight in place of the Gaussian one.
As $\fq\to1$,
\begin{equation}
\Var(\hA)\to\sum_{j=0}^{N-1}\big[(j+1)^2\psi'(j+2)+j^2\psi'(j+1)-\psi'(2)\big]
=N^2-\frac{\pi^2}6N+O(\log N),
\end{equation}
with values $2\pi^2/3-5=1.580$, $5.069$, $10.520$ for $N=2,3,4$. The proof is
that of Proposition~\ref{prop:hkweak} with the Laguerre weight. With
$h=\log(1/\fq)$ and $u=hx$, $\hA=\log\Delta(u)^2+N(N-1)\log\frac1h+{\rm const}$
and the modular Hamiltonian is $\sum_iu_i+{\rm const}$. The expectations of
$(\log\Delta(u)^2)^k(\sum_iu_i)^m$ with $k,m\le2$ are ratios of Riemann sums of
mesh $h$ on $[0,\infty)^N$ of continuous functions bounded by a polynomial times
$e^{-\sum_iu_i}$, and they converge to those of the density
$\propto\Delta(u)^2e^{-\sum_iu_i}$, the Laguerre unitary ensemble. Its cumulants
follow from the Laguerre case of the Selberg integral~\cite[\S2]{ForresterWarnaar},
\begin{equation*}
\int_{[0,\infty)^N}|\Delta(u)|^{2\gamma}e^{-s\sum_iu_i}\,du
=s^{-N-N(N-1)\gamma}\prod_{j=0}^{N-1}\frac{\Gamma(1+j\gamma)\Gamma(1+(j+1)\gamma)}{\Gamma(1+\gamma)} :
\end{equation*}
the second derivative in $\gamma$ at $\gamma=s=1$ is the limit above, and the
second derivative in $s$ gives $\Var(\sum_iu_i)=N^2$, the limit of $C$ in
Proposition~\ref{prop:squeezed}. The large-$N$ form follows from
$j^2\psi'(1+j)=j-\tfrac12+O(1/j)$. The lattice sums reproduce $S$ and $C$
of Proposition~\ref{prop:squeezed} and approach the limit of $\Var(\hA)$
with a difference that falls roughly as $h^3$, numerically. %
At $\fq=0.5$ the area variance is already $1.483$, $4.758$ and $9.896$ for
$N=2,3,4$. The state with weights $\fq^{|\kappa|}$ only (maximally mixed
with a fugacity) has a larger one, e.g.\ $15.97$ against $5.067$ at $N=3$,
$\fq=0.9$.

\begin{remark}
(i) At fixed $\fq$ the occupation is $n\sim N^2$ and area, area variance and
capacity are all $O(N^2)$: holographic scaling is realized within the quiver
code, without separate Colour links. The node contraction of the quiver is
itself a colour link, with Meixner weights.
(ii) As $\fq\to1$ capacity per entropy tends to $1/\log\frac{1}{1-\fq}$, the same logarithmic
decay as for the heat-kernel link.
(iii) For $\fq\ll1/N^2$ the state is concentrated on few quanta and the earlier
regime is recovered.
(iv) $|z\rangle$ is Gaussian, so its $O(N^2)$ capacity is a free-field
effect, present at zero non-Gaussianity; its capacity relative to the test
field at the same $\fq$ vanishes (\S\ref{sec:relative}).
(v) The analogous $\dP_0$ state $\exp(z\tr X_1Y_1Z_1)|0\rangle$ is not
normalizable; there one must use a fugacity on normalized states.
\end{remark}

\subsection{The area operator at large occupation and its response}\label{sec:arearesp}
The single-flavour sector exists for $\dP_0$ as well: states built from
$X_1,Y_1,Z_1$ alone meet no F-term, and they are spanned by
$\chi_R(X_1Y_1Z_1)|0\rangle$ with $R$ a diagram of at most
$N$ rows. For a cut through one link the two boundary nodes both carry $R$,
so $\hA=2\log d_R(N)$ on such a state and
$S(\Sigma)=\langle\hA\rangle+H(p)$ for a superposition with weights $p_R$.
This is the entropy that Frenkel and Hartnoll call Gauss-law
entanglement~\cite{FrenkelHartnoll,FFHS}, the logarithm of the dimension of
the representation carried by the degrees of freedom of a region; in the
orbifold parent the diagrams $R$ label the half-BPS states dual to the
geometries of~\cite{LLM}, with $l_i=r_i+N-i$ the levels of the fermions.

\begin{remark}[other cones]\label{rem:loops} %
The construction applies to other toric quivers. A perfect matching of the
brane tiling is a set of arrows that contains exactly one arrow of each term
of $W$~\cite{Tilings}. If two perfect matchings $p$ and $q$ are disjoint,
each term of $W$ has one arrow in $p$ and another in $q$, so each term of
every F-term still contains an arrow of $p\cup q$. Every gauge-invariant
state built from the remaining arrows alone is then annihilated by the
F-terms, and lies in the code at every $N$. When $p$ and $q$ are the
matchings at the two ends of an edge of the toric diagram, the remaining
arrows form, in every case below, a single closed loop through all the
nodes, and the states $\chi_R(\text{loop})|0\rangle$ have the structure
of~\eqref{eq:bell}, one maximally entangled pair at each node. The loops
of this kind are:
\begin{center}\small
\begin{tabular}{lcc}
\toprule
quiver & loops & length\\
\midrule
$\dP_0$ & $3$ & $3$\\
conifold & $4$ & $2$\\
$\mathbb P^1\times\mathbb P^1$, phase I & $4$ & $4$\\
$\mathbb P^1\times\mathbb P^1$, phase II & $0$ & --\\
$\dP_1$ & $2$ & $4$\\
$\dP_2$, phase of~\cite[(14.1)]{HananySeong} & $1$ & $5$\\
$\dP_2$, phase of~\cite[(14.11)]{HananySeong} & $0$ & --\\
$\dP_3$, each of its four phases & $0$ & --\\
\bottomrule
\end{tabular}
\end{center}
The quivers and superpotentials of $\dP_1$--$\dP_3$ are those
of~\cite[(16.1), (14.1), (14.11), (12.1), (12.12), (12.14), (12.16)]{HananySeong},
compared with~\cite{FFHH,Tilings}; that of model~III of $\dP_3$ is written out in
Appendix~\ref{app:dp}.\footnote{The superpotential printed for model~III
of $\dP_3$ in~\cite[\S4]{FFHH} is not that of a brane tiling: the fields
$X_{15}$, $Y_{15}$, $X_{35}$, $Y_{35}$, $X_{56}$ and $Y_{56}$ each appear in two
terms with the same sign, whereas in a tiling every arrow appears in exactly
two terms with opposite signs. We use the superpotential of the same phase
in~\cite[(12.14)]{HananySeong}, which satisfies this.} An edge has such a loop
exactly when its zig-zag path meets every term of $W$, which we checked edge
by edge in every phase; in no phase of $\dP_3$ does a set of arrows that omits
at least two arrows of every term of $W$ contain a closed loop. For
$\dP_1$--$\dP_3$ the code at $N=1$ has one state for each lattice point of the
dual cone, and at $N=2,3$ and low degree its dimensions are those of the
coordinate ring of the $N$-th symmetric product of the cone, numerically.
\end{remark}

For $\dP_0$, two exact statements describe how this area depends on the state.

\begin{proposition}[continuum form]\label{prop:areacont}
Let $R$ have rows $r_1\ge\dots\ge r_N$, $l_i=r_i+N-i$, and let the $l_i/N$
have density $\rho$, $0\le\rho\le1$, $\int\rho=1$, in the limit
$N\to\infty$ with $|R|\sim N^2$. Then
\begin{equation}\label{eq:areacont}
\log d_R(N)=N^2\Big(\tfrac12\iint\rho(u)\rho(v)\log|u-v|\,du\,dv+\tfrac34\Big)+O(N\log N).
\end{equation}
\end{proposition}
\begin{proof}
Weyl's formula $d_R=\prod_{i<j}(l_i-l_j)/(j-i)$, with
$\sum_{i<j}\log(j-i)=\tfrac12N^2\log N-\tfrac34N^2+O(N\log N)$.
\end{proof}

\begin{proposition}[response]\label{prop:arearesp}
Adding a box to row $i$ of $R$ changes $\log d_R$ by
\begin{equation}\label{eq:beta}
\beta_i=\sum_{j\ne i}\log\Big(1+\frac{1}{l_i-l_j}\Big),
\end{equation}
and adding boxes to two different rows $i,k$ changes it by
$\beta_i+\beta_k-\log\big(1-(l_i-l_k)^{-2}\big)$. Adding two boxes to the
same row gives
$2\beta_i+\sum_{j\ne i}\log\big(1-(l_i-l_j+1)^{-2}\big)$.
\end{proposition}
\begin{proof}
Weyl's formula; in the product for two rows the factor of the pair $(i,k)$
is unchanged.
\end{proof}

Thus the area is $N^2$ times the logarithmic energy of the level density,
and its first variation is a potential: for $|R|\sim N^2$,
$\beta_i\to\mathrm{P}\!\int\rho(v)\,dv/(u_i-v)$, of order one and of either
sign in the interior of the density and of order $\log N$ at the edge of a
region with $\rho=1$. For small diagrams the edge value is what was found
above: $\log d$ is $\log\frac{N(N\pm1)}{2}$ at level two. The second
variation is an interaction between quanta: two boxes in different rows
raise the area by more than the sum, by $(l_i-l_k)^{-2}$ at large
separation, and two in the same row by less. Both propositions agree with
exact values of $d_R$, up to $N=320$ for~\eqref{eq:areacont}, numerically. For the ensemble
of diagrams in an $N\times N$ box with weights $\fq^{|R|}$ the mean area
and the entropy $H(p)$ rise together up to half filling: at $N=7$, from
$\langle\hA\rangle=2.3$, $H=1.4$ at $\fq=0.3$ to $23.2$ and $8.1$ at
$\fq=1$, with $d\langle\hA\rangle/d\langle n\rangle$ falling from $2.6$ to
zero.

In this sector the code is exact and the area operator is logical, so the
proto-area of~\cite{CCKLP} equals $\langle\hA\rangle$: the area responds to
the matter content through \eqref{eq:beta}, as an operator and linearly in
the state. The dependence on the entropy of the logical state found
in~\cite{CCKLP} and, for a qutrit at level two, in \S\ref{sec:qutrit},
requires states of mixed flavour, on which the F-terms act. The natural
computation is therefore a background diagram with $|R|\sim N^2$ carrying a
few quanta of a second flavour, which the next subsection treats.

\subsection{Impurities on a single-flavour background}\label{sec:impurity}
Let each link of $\dP_0$ carry $n$ quanta, of which $m$ in all have flavour
$2$ and the rest flavour $1$, and cut through the link $X$. The sectors are
pairs $(R,S)$ of diagrams with $n$ boxes at the two ends of the link.

\begin{proposition}[one impurity]\label{prop:oneimp}
For $m=1$ the invariant space is spanned by states with the same diagram
$R$ at every node, $3c_R$ for each $R$, where $c_R$ is the number of corners
of $R$, and the F-term operator preserves $R$. Hence the code is
sector-adapted and $\hA=2\log d_R$ is logical.
\end{proposition}
\begin{proof}
A link without impurity carries $(T,T)$; with two such links gauge
invariance forces the same diagram on the third. Each term of
$\sum D^\dagger D$ acts on two links and is non-zero only if the impurity is
on one of them; the third link fixes the diagram.
\end{proof}
Numerically ($N=2$, $n\le4$; $N=3$, $n=2$) the code has dimension $c_R$ in
each block, $\sum_Rc_R$ in all, and the number of impurities on the cut
compressed to the code is $\tfrac13P$. The channel from a logical state at
fixed $R$ to the cut is therefore an erasure channel of probability
$\tfrac23$, and to the complement one of probability $\tfrac13$: the
coherent information of any such subcode of dimension $k$ toward the
complement is $\tfrac13\log k$ (found to five digits), and the coherent
version of the proto-area of the complement is
$2\log d_R+h(\tfrac13)+\tfrac13S(\lambda)$, with $h(p)=-p\log p-(1-p)\log(1-p)$, linear in the entropy
$S(\lambda)$ of the logical state. The F-terms spread the impurity evenly
over the three links, and a cut through one link holds a third of it.

For $m=2$ the sectors mix, and the code is a rotation of a sector-adapted
one. The states that are rotated are the highest-weight states of the new
flavour multiplets, one for each diagram with two rows at $N=2$; all
others are descendants of sector-definite states. Each rotated state is
concentrated on one sector $(R,R)$, and its angle $\theta$ depends on the
separation $\Delta=l_1-l_2$ of the two levels of $R$: for $N=2$ and
$n\le8$, $\sin^2\theta$ is $0.52$ to $0.67$ at $\Delta=1$ for $r_2=1$ to $4$
and falls as $\Delta^{-2}$, numerically. %
The rotation is a
second-order effect. Let $|p\rangle$ be the invariant state with the two
impurities on $Z$ and $X$, each with its box in the second row of $R$ at
both ends of its link, and $|v\rangle$ the state that differs from it only
at node~$1$, which carries $R'=(r_1+1,r_2-1)$, both boxes lying in the
first row there. With $d=\Delta+1$, the axial distance between the places of
a box in the two rows, $G=\sum_aD_a^\dagger D_a$ acts on these two states as
\begin{equation}\label{eq:improt}
(4r_2-2)\,\mathbf 1+2\begin{pmatrix}1/d&\sqrt{1-d^{-2}}\\ \sqrt{1-d^{-2}}&-1/d\end{pmatrix}+2d\,|v\rangle\langle v|,
\end{equation}
to $10^{-13}$ for $r_2\le6$, $n\le53$, numerically. The middle term is
twice the exchange of the two impurities at node~$1$, in Young's orthogonal
form, and $2d$ is the excess of the quadratic Casimir of $R'$ over that of
$R$: the coupling is of order one and the cost of moving a box between the
rows is twice their separation. At large $\Delta$ the rotated state $\psi$
has both impurities in the second row, distributed over the links as two
quanta lowered to the second flavour at $N=1$ with $r_2$ quanta per link:
on two different links with weight $2r_2/(3r_2-1)$, a third of it on each
pair of links, and on one link otherwise. Outside the sector $(R,R)$ the
weight of order $\Delta^{-2}$ is that of $|v\rangle$ and of its image at
node~$2$, each entering with amplitude
$\langle v|G|p\rangle\langle p|\psi\rangle/\langle v|G|v\rangle\simeq
\langle p|\psi\rangle/\Delta$; hence, for fixed $r_2$,
\begin{equation}\label{eq:imprate}
\Delta^2\sin^2\theta\;\to\;\frac{4r_2}{3(3r_2-1)},
\end{equation}
which is $\tfrac23$ for $r_2=1$. A basis of $U(2)$ spin networks, of
dimension about $13.5n$, reaches $n=116$; fitted in $1/\Delta$ for
$\Delta\ge30$, the limits agree with~\eqref{eq:imprate} to $10^{-5}$ for
$r_2\le4$ and approach it from below, slowly, for $5\le r_2\le10$,
numerically. %
At $n=2$ the angles are $0.808$ and
$0.911$ for $N=2,3$, the largest angles of the first table of
\S\ref{sec:skew}. In both sectors the number of impurities on the cut,
compressed to the code, is $\tfrac m3P$. For a background with levels
separated by order $N$ this suggests that the area operator is logical up
to a rotation of order $1/N^2$ per pair of rows, with a constant fixed by
the shape; the evidence is for two rows only.

Recovery does not improve with the background: for $m=2$, $N=2$ and $n=3$
the best subcodes of dimension two and three have coherent information
$0.39$ and $0.35$ of $\log k$ toward the complement and none toward the
cut, close to the erasure value $\tfrac13$, numerically. %
No subcode of these sectors is recoverable up to a small skew, so the
law~\eqref{eq:ccklpfit} has nothing to act on here: with a cut through a
link the proto-area rises with the entropy of the impurity state linearly
and at order one, through the spreading of the impurity over the links,
and the nearly recoverable qutrit of \S\ref{sec:qutrit} must involve all
three flavours. %

\subsection{Colour cuts}\label{sec:colour}
A cut that leaves the matter on one side is a cut through the colour
indices, as in the work of Frenkel and Hartnoll on entangled
matrices~\cite{FrenkelHartnoll,FFHS}. In the brane picture the colour
indices of a field label the branes on which its open string ends, so such
a cut divides the branes rather than space, and the region can be a small
fraction $M/N$ of them. The question is then the one asked of a holographic
code, whether the logical state can be read from all but a few branes, and
the size of the block is a small parameter. Fix $M<N$ and let $\Sigma_M$ consist
of the oscillators of all three links with both indices among the first
$M$: the $M\times M$ blocks. The complement holds the other $N-M$ colours
and every string attached to them. For a gauge-invariant state the entropy
does not depend on which $M$ colours are chosen.

\begin{lemma}[colour cut]\label{lem:colour}
For $\psi\in\cH^G$ the reduced state on $\Sigma_M$ commutes with the
subgroup $U(M)^3$ acting on the blocks, and
\begin{equation}
S(\Sigma_M)=\langle\hA_M\rangle+S_{\rm bulk},\qquad
\hA_M=\sum_\mu\log d_\mu\,\Pi_\mu ,
\end{equation}
where $\mu$ runs over the representations of $U(M)^3$ carried by the
blocks and $d_\mu$ is the dimension.
\end{lemma}
\begin{proof}
As in Lemma~\ref{lem:block}, with $U(M)^3\subset U(N)^3$ in the place of the
groups at the boundary nodes; it acts on $\Sigma_M$ and on its complement
separately.
\end{proof}
The operator $\hA_M$ is the Gauss-law entanglement
of~\cite{FrenkelHartnoll} for the region $\Sigma_M$. For $M=1$ the group is
abelian and $\hA_1=0$. We computed the decomposition from the
highest-weight vectors of $U(M)^3$ in the Fock space of the blocks, and
took $A$ to be the complement of a small block.

\paragraph{The geometry qubit.} At level two the single-flavour
code is spanned by $\chi_R(X_1Y_1Z_1)|0\rangle$ with $R$ the symmetric or
the antisymmetric diagram. These two states were expanded directly for
$N\le10$. With $A$ the complement of $\Sigma_M$:
\begin{center}
\begin{tabular}{c|cccc|cccc}
 & \multicolumn{4}{c|}{$M=1$} & \multicolumn{4}{c}{$M=2$}\\
$N$ & $I_c/\log2$ & $\epsilon^2$ & $b_2/\epsilon^2$ & $b_1/b_2$
 & $I_c/\log2$ & $\epsilon^2$ & $b_2/\epsilon^2$ & $\langle\hA_2\rangle$\\\hline
$4$ & $0.967$ & $1.40\times10^{-2}$ & $1.40$ & $0.39$ & $0.542$ & $0.197$ & $0.74$ & $1.030,\ 0.933$\\ %
$5$ & $0.983$ & $7.25\times10^{-3}$ & $1.44$ & $0.25$ & $0.765$ & $0.100$ & $1.01$ & $0.788,\ 0.731$\\
$6$ & $0.990$ & $4.29\times10^{-3}$ & $1.45$ & $0.19$ & $0.864$ & $0.058$ & $1.18$ & $0.609,\ 0.573$\\
$8$ & $0.995$ & $1.90\times10^{-3}$ & $1.45$ & $0.14$ & $0.943$ & $0.024$ & $1.35$ & $0.387,\ 0.371$\\
$10$ & $0.998$ & $1.02\times10^{-3}$ & $1.45$ & $0.12$ & $0.971$ & $0.012$ & $1.42$ & $0.265,\ 0.257$
\end{tabular}
\end{center}
The notation is that of \S\ref{sec:response}: $\epsilon^2$ is taken from
the nearest exact code under unitaries on $A$ block-diagonal in the
sectors, and $b_2/\epsilon^2$ from the fit by $f_2$ alone; the last column
gives the eigenvalues of $P\hA_2P$, for the antisymmetric and the
symmetric diagram.

Three things follow. First, the code is recoverable from the complement of
a small block up to a skew that vanishes at large $N$:
$\epsilon^2N^3=0.89$--$1.02$ for $M=1$ and $12.3$--$12.6$ for $M=2$; the cut
through a link has no such small parameter. Second, the proto-area of~\cite{CCKLP} for $A$ rises with the entropy of the
logical state as \eqref{eq:ccklpfit}, with $R^2\ge0.9999$ for the
two-parameter fit, and the coefficient of $f_2$ alone is near
$1.45\,\epsilon^2$ over this range of $N$. This is not the limit: for $M=1$
the sums of Proposition~\ref{prop:corner} below reach any $N$, and in the
frame of the nearest exactly recoverable code $\epsilon^2N^3$ rises to
$1.93$ at $N=4096$, toward $2$, while the rise of the proto-area tends to
$\epsilon^2(f_2+\tfrac13f_1)$, for which the fit by $f_2$ alone gives
$1.66\,\epsilon^2$, numerically. %
At large $N$ the skew sits in four cells of the block,
$(n_x,n_y,n_z)=(1,1,1)$, $(1,1,0)$, $(1,0,1)$ and $(0,1,1)$, of weight
$N^{-3}$ each, in which the two diagrams leave the complement in the same
state up to a sign: a response of the second kind. The logical system here is the choice of
diagram, which in the orbifold parent is the choice of
geometry~\cite{LLM}: a superposition or mixture of two geometries, read
from all but a few of the branes. Third, the Gauss-law area of the block
depends on the diagram: $P\hA_2P$ is diagonal in the basis of diagrams, and
larger for the antisymmetric one. But $\hA_M$ is far from logical, its
defect being $0.3$--$0.6$ for $M=2$: each code state is a superposition of
many representations of the block.

\paragraph{Impurities.} The codes of \S\ref{sec:impurity} behave in the same
way. For $m=1$ the numbers are those of $m=0$, the states being flavour
descendants. For $m=2$ the code at level two is a qutrit, with
$I_c/\log3=0.917$ and $0.964$ toward the complement of one colour at
$N=3,4$, $\epsilon^2=5.3\times10^{-2}$ and $2.3\times10^{-2}$, and
$R^2=0.998$, $0.998$ for the fit; at level three the three diagrams at %
$N=3$ give $I_c/\log3=0.922$. The impurity, which a cut through a link could not
recover, is recovered here to the same accuracy as the diagram.

\paragraph{Structure of the single-flavour states.} Toward larger
occupation we use the following. The sector of $n$ quanta on a link is
$\bigoplus_RR(V_s)\otimes R(V_t)^*$, and
\begin{equation}\label{eq:bell}
\chi_R(X_1Y_1Z_1)|0\rangle\ \propto\ \bigotimes_{v}|\Phi_R\rangle_v ,
\end{equation}
a maximally entangled pair of dimension $d_R$ at each node, shared between
the outgoing and the incoming link. The reduced state of one link is thus
$P_{R}/d_R^2$, the normalized projector on $R\otimes R^*$, and is invariant
under both of its groups. Invariance fixes the low moments of any block.

\begin{proposition}[block moments]\label{prop:moments} %
In the state \eqref{eq:bell} let $\nu=n/N^2$ and let
$\mathrm{ct}(R)=\tfrac12\sum_ir_i(r_i-2i+1)$ be the sum of the contents of
$R$. For one oscillator $e$ of a link, and for the oscillators $X_{11}$,
$Y_{11}$ of adjacent links,
\begin{align}
\langle n_e\rangle&=\nu,\qquad
\langle n_e(n_e-1)\rangle=2\mathcal P+2\mathcal Q,\\
\mathcal P&=\frac{n(n-1)(N^2+1)-4N\,\mathrm{ct}(R)}{N^2(N^2-1)^2},\qquad
\mathcal Q=\frac{2\,\mathrm{ct}(R)(N^2+1)-2Nn(n-1)}{N^2(N^2-1)^2},\\
\langle n_{X_{11}}n_{Y_{11}}\rangle&=\mathcal P'+\mathcal Q',\quad
\mathcal P'=\frac{n^2N-nN-2\,\mathrm{ct}(R)}{N^3(N^2-1)},\quad
\mathcal Q'=\frac{(nN+2\,\mathrm{ct}(R))N-n^2}{N^3(N^2-1)} .
\end{align}
\end{proposition}
\begin{proof}
By invariance
$\langle a^\dagger_{ij}a^\dagger_{kl}a_{i'j'}a_{k'l'}\rangle$ on one link
is $\mathcal P$ times the two pairings of both indices plus $\mathcal Q$ times the two
pairings with rows or columns exchanged. Contracting gives
$\langle\hat n(\hat n-1)\rangle=n(n-1)$ and the operator that exchanges
the row indices of two quanta, which is $2\sum_{a<b}(ab)=2\,\mathrm{ct}(R)$
on $R$. For adjacent links the invariants are $\delta_{jj'}\delta_{kk'}$
and $\delta_{jk}\delta_{j'k'}$ at the common node; the contractions are
$n^2$ and, by the Gauss law at that node, the quadratic Casimir
$nN+2\,\mathrm{ct}(R)$.
\end{proof}
The formulas agree with the states expanded directly ($N=4$, $n=2,3,4$, all
diagrams, to eight digits). At occupation $n=\nu N^2$, with
$c=\mathrm{ct}(R)/N^3$ of order one,
\begin{equation}\label{eq:thermalblock}
\langle n_e(n_e-1)\rangle=2\nu^2+\frac{4(c-\nu^2)}{N}+O(N^{-2}),\qquad
\langle n_{X_{11}}n_{Y_{11}}\rangle=\nu^2+\frac{\nu+2c-\nu^2}{N}+O(N^{-2}).
\end{equation}
So a block of fixed size is thermal at leading order, with mean occupation
$\nu$ per oscillator whatever the diagram; the shape of the diagram enters
at order $1/N$ through $c$; and adjacent links are correlated at order
$\nu/N$, by quanta that share a colour index at a node. That all moments
of a fixed block are thermal at leading order is, heuristically, the expected
behaviour of a corner of an invariant ensemble.

For a block of one colour the reduced state is known beyond these moments.
Write $x,y,z$ for the oscillators $X_{11},Y_{11},Z_{11}$, and say that a
partition $\nu$ of at most $N-1$ rows \emph{interlaces} $R$ if $R/\nu$ is a
horizontal strip; these $\nu$ label the representations of $U(N-1)$ in $R$,
each once.

\begin{proposition}[the corner of one colour]\label{prop:corner} %
Let $R,R'$ be diagrams of $n$ boxes, $|R\rangle,|R'\rangle$ the
states~\eqref{eq:bell}, and $A$ the complement of the block $\{x,y,z\}$.
\begin{enumerate}[label=(\alph*)]
\item $\tr_A|R'\rangle\langle R|$ is diagonal in the occupation numbers
$(n_x,n_y,n_z)$.
\item It vanishes unless some $\nu$ interlaces both $R$ and $R'$, that is,
unless $\max(R_{i+1},R'_{i+1})\le\min(R_i,R'_i)$ for all $i<N$.
\item Let $j$ be the number of quanta in the first column of $X$, which by
the Gauss law is the number in the first row of $Y$. In
$|R\rangle$ its law is $P_R(j)=[s^j]\,s_R(s,1,\dots,1)/s_R(1,\dots,1)$, and
\begin{equation}\label{eq:twolink}
\begin{gathered}
P_R(n_x=a,\,n_y=b)=\sum_jP_R(j)\,p(a|j)\,p(b|j),\\
p(a|j)=\binom{j-a+N-2}{N-2}\Big/\binom{j+N-1}{N-1}.
\end{gathered}
\end{equation}
\item If $R'$ is $R$ with one box moved, from content $c$ to content $c'$,
\begin{equation}\label{eq:cornercoh}
\langle R|\,n_xn_yn_z\,|R'\rangle=\frac{\big((N+c)(N+c')\big)^{3/2}}{N^3(N+1)^3},
\end{equation}
and the matrix elements of functions of one or two of $n_x,n_y,n_z$ vanish;
if $R$ and $R'$ differ by more than one box, \eqref{eq:cornercoh} is zero.
On the diagonal, with $t$ running over the removable boxes of $R$, of
content $c_t$, and $q_t=d_{R-t}/d_R$,
\begin{equation}\label{eq:cornerdiag}
\langle n_xn_yn_z\rangle_R=\frac{n^3+3n\sum_t(N+c_t)^2q_t+3\sum_t(N+c_t)^3q_t+\sum_t(N+c_t)^3}{N^3(N+1)^3}.
\end{equation}
\end{enumerate}
\end{proposition}
\begin{proof}
(a) Both states have $n$ quanta on each link, and an operator
$|b'\rangle\langle b|$ of the block changes the number on a link unless
$b=b'$. (b) Operators of the block commute with the subgroup
$U(1)\times U(N-1)$ at each node. Restricted to it $R$ is the sum of the
$\nu$ that interlace it, without multiplicity, so by Schur's lemma the
compression of such an operator to a map between the sectors of $R'$ and of
$R$ on a link is a combination of the identifications of the common $\nu$
at its two ends, and it vanishes when there is none. (c) The first column of $X$ is a state of $j$ quanta in
$\mathrm{Sym}^j(V_1)$ and the other columns carry $\nu(V_1)$, with
$|R/\nu|=j$ and $R\subset\mathrm{Sym}^j\otimes\nu$; the law of $\nu$ is
$d_\nu/d_R$, which gives $P_R$. The projector on $n_x=a$ acts on
$\mathrm{Sym}^j$, and the partial trace of the projector on $R$ over $\nu$
is a multiple of the identity of $\mathrm{Sym}^j$. So once the first node is
traced out, $n_x$ is, given $\nu$, the occupation of one mode in the
maximally mixed state of $j$ quanta in $N$ modes. The same holds for $n_y$
in the first row of $Y$ once the third node is traced out, with the same
$\nu$ at the second node. (d) $x$ maps the sector $R'$ to the sectors
$\rho=R'-\text{box}$, as a product of the two maps
$\langle e_1|P_{R'}$ at its ends, and only $\rho=R-\text{box}=R'-\text{box}$
contributes. The sum over the common $\nu$ at a node is
$\tr_\rho\big(\langle e_1|P_R|e_1\rangle\langle e_1|P_{R'}|e_1\rangle\big)$,
which invariance and $\tr P_RP_{R'}=0$ fix to be $d_Rd_{R'}/(d_\rho N(N+1))$;
the norms of the sectors give $N+c$ and $N+c'$. On the diagonal the same
argument, with $\tr P_{R-t}P_{R-s}=\delta_{ts}d_{R-t}$, gives
$(1+\delta_{ts}/q_t)/(N(N+1))$ at each node, and $\sum_t(N+c_t)q_t=n$.
\end{proof}
Part~(c) contains Proposition~\ref{prop:moments}, with
$\langle j^2\rangle=(n^2+nN+2\,\mathrm{ct}(R))/(N(N+1))$. The last term
of~\eqref{eq:cornerdiag} and~\eqref{eq:cornercoh} are the closed strings of
the block. All four parts agree with the states expanded directly; the
matrix elements $\langle R|P(n_x,n_y,n_z)|R'\rangle$ themselves are a finite
sum over the $\nu$ that interlace both diagrams and over horizontal strips,
weighted by the fundamental reduced Wigner coefficients of
$U(N)\supset U(N-1)$~\cite{WerryIsaacGould,Molev}, which reproduces the expansion to $10^{-13}$ ($n=2$ for $N=4,\dots,10$, $n=3$
for $N\le6$, $n=4$ at $N=4$, all pairs of diagrams) and is used below. %

\paragraph{The area of a thermal block.} For $M=2$ the thermal value of the
Gauss-law area is in closed form. A link block decomposes as
$\bigoplus_\rho\rho\otimes\rho^*$ with $\rho$ of spin $j$, and with
$\fq=\nu/(1+\nu)$,
\begin{equation}\label{eq:areath}
\langle\hA_2\rangle_{\rm th}=3\sum_{j,j'}w_jw_{j'}\,
\frac{\sum_{J=|j-j'|}^{j+j'}(2J+1)\log(2J+1)}{(2j+1)(2j'+1)},\qquad
w_j=\frac{(1-\fq)^3\fq^{2j}(2j+1)^2}{1+\fq}.
\end{equation}
It is $24\nu\log2$ at small $\nu$, $5.08$ at $\nu=1$ and $11.07$ at
$\nu=10$, growing as $3\log\nu$, and it is between $0.27$ and $0.33$ of
the entropy $12\,s(\fq)$ of the block for $0.02\le\nu\le20$. This is the
area of a block of two colours in a background of occupation $\nu N^2$, at
leading order and for any diagram.

\paragraph{Strings.} At a fixed number of quanta the thermal limit is not
reached and a different picture is exact enough. The state is a gas of $n$
closed strings $X_{ij}Y_{jk}Z_{ki}$ with independent colours. With
$x=M/N$, a string has exactly one segment in the block with probability
$3x^2(1-x)$ and then carries $2\log M$, the logarithm of the dimension of its two ends; it
never has exactly two; and with all three inside, probability $x^3$, it is
a closed string of the block and carries none. For $n=2$, $M=2$ the
estimate $12x^2(1-x)\log2$ exceeds the measured area of the antisymmetric
diagram in the table above by at most $1.4\%$ for $N=4,\dots,10$. The Gauss-law area counts
the strings that the boundary of the block cuts. The closed strings of
the block are what the block learns of the code: operators such as
$n_{X_{11}}n_{Y_{11}}n_{Z_{11}}$ have matrix elements between different
diagrams, \eqref{eq:cornercoh} for two diagrams that differ by one box and
of order $N^{-3}$ at a few quanta, while those supported on one or two links do
not. This accounts for the skew: $\epsilon^2N^3$ is $0.91$--$1.02$ at
$n=2$ and $1.20$--$1.48$ at $n=3$ ($N=3,\dots,6$, $M=1$, at the recovery reached by ascent of the coherent information), about in the %
ratio of $n$.

At level four and $N=4$ there are five diagrams, and on a qutrit among
them chosen for its recovery the proto-area follows the law of~\cite{CCKLP}
with $b_2=1.20$--$1.24\,\epsilon^2$, %
against $\tfrac98$ from~\eqref{eq:universal}, numerically. At occupation $\nu N^2$ the same count would give a skew of order
$\nu M^3/N$. For one colour and two diagrams that is not what happens: the matrix element~\eqref{eq:cornercoh}
does not grow with the occupation, while the weight of the cells of the block that carry it does, and the skew is of
order $N^{-6}$ (below). The qutrit at level four, being
chosen for its recovery, tests neither. What can be said at $n\sim N^2$ is in the next two paragraphs.

\paragraph{What a block sees at occupation $N^2$.} At $n=\nu N^2$ the
states cannot be expanded, but they can be sampled. The Husimi function
of $|R\rangle$ is $|\chi_R(XYZ)|^2e^{-\tr(X^\dagger X+Y^\dagger Y+Z^\dagger
Z)}$ on triples of complex matrices; it is positive, its marginal on the
entries of a block is the Husimi function of the reduced state of the
block, and moments of $|x_e|^2$ are anti-normally ordered moments of the
occupation numbers. Sampled by Hamiltonian Monte Carlo at $\nu=1$ for
$N=16$ to $48$ and four diagrams, a rectangle of $N/2$ rows, two with rows
falling linearly and one with two slopes, of content sums $c=0.75$ and
about $0.33$, $0.17$ and $0.33$, it reproduces the three moments of
Proposition~\ref{prop:moments} at relative precision $10^{-4}$, which
tests the proposition at $n=N^2$. For a pair of diagrams let
$\chi^2=\delta\mu^T\Sigma^{-1}\delta\mu$ be the distance between the
distributions of five invariants of an $M\times M$ block, with the bias
from sampling noise subtracted, a lower bound on the distinguishability of
the reduced states of the block. For the pairs that differ in $c$,
\begin{equation}\label{eq:blockchi}
\chi^2\approx a(M)\,\frac{(\delta c)^2}{N^2},\qquad a(1)\approx1.2,\quad a(2)\approx18,\quad a(3)\approx90 ,
\end{equation}
which grows about as $M^4$, with no trend in $N$ from $16$ to $48$, while
for the pair of equal $c$, $\chi^2$ is below $2\times10^{-4}$, numerically:
at this precision a block of fixed size sees a smooth diagram through the
single number $c$, at order $1/N$, as the two moments
of~\eqref{eq:thermalblock} suggested. Diagrams that differ by moving one
box have $\delta c$ of order $1/N^2$ and are separated by $\chi^2$ of order
$a(M)/N^6$, and diagrams that differ macroscopically, with $\delta c$ of
order one, by $a(M)/N^2$ only: a block of fixed size does not tell two
geometries apart at large $N$, and a block with $M$ of order $N$ does. The
sampling does not measure the coherences between diagrams in the state of
the block, the skew or the proto-area; for one colour they are in the next
paragraph. %

\paragraph{One colour at occupation $N^2$, exactly.} For $M=1$
Proposition~\ref{prop:corner} replaces the sampling. Let $p_R(b)$,
$b=(n_x,n_y,n_z)$, be the distribution of the block in $|R\rangle$,
$T(b)=\langle R|P(b)|R'\rangle$, $\bar p=\tfrac12(p_R+p_{R'})$, and
\begin{equation}\label{eq:chiX}
\chi^2=\sum_b\frac{(p_R-p_{R'})^2}{\bar p},\qquad X^2=\sum_b\frac{T^2}{\bar p}.
\end{equation}
By part~(a) the code of the two diagrams is $\sum_b|b\rangle\otimes|\phi^i_b\rangle$
with the $\phi_b$ in orthogonal subspaces of $A$ for different $b$, and the
nearest exactly recoverable code, for unitaries on $A$ block-diagonal in the
sectors, is found cell by cell: its overlap with the code is
$F=\tfrac12+\tfrac12\sum_b(p_Rp_{R'}-T^2)^{1/2}$ and $\epsilon^2=2(1-\sqrt F)$.
When the relative differences are small in every cell,
\begin{equation}\label{eq:cornerskew}
\epsilon^2=\tfrac14\big(\tfrac14\chi^2+X^2\big),\qquad
I_c=\log2-2\epsilon^2,\qquad
S_{PA}(\text{flat})-\langle S_{PA}(\lambda)\rangle=\tfrac43\,\epsilon^2f_2(\lambda),
\end{equation}
the last by expanding the proto-area to second order and averaging over the
logical bases: the response is~\eqref{eq:universal} for $d=2$, with $f_2$
alone. Three consequences.

First, by part~(b), diagrams that differ macroscopically have no common
$\nu$ and no coherence at all: the complement tells them apart exactly, the
block sees a mixture, and the skew is $\chi^2/16$. For a rectangle of $N/2$
rows against a diagram of two steps ($\delta c=-0.5$ at $\nu=1$, $-0.055$ at
$\nu=\tfrac14$) the sum over $\nu$ has at most 257 terms; for $N=16$ to
$128$ the ratio $\chi^2N^2\nu^2(1+\nu)^2/(24\,\delta c^2)$ tends to one,
$0.989$ and $0.979$ at $N=128$ for $\nu=\tfrac14$ and $1$, and
$b_2/\epsilon^2=1.3334$, as~\eqref{eq:cornerskew} requires, numerically.
So $\chi^2\to24\,(\delta c)^2/(\nu^2(1+\nu)^2N^2)$ for this pair: for
the state of the block the constant $a(1)$ of~\eqref{eq:blockchi} is then
$24/(\nu^2(1+\nu)^2)$, $6$ at $\nu=1$, where the five invariants of the
sampling gave the lower bound $1.2$.
For smooth diagrams \eqref{eq:twolink} gives the state of two of the three
oscillators at any $N$: for the two diagrams with rows falling linearly the
ratio of its $\chi^2$ to $12\,(\delta c)^2/(\nu^2(1+\nu)^2N^2)$ falls to
$1.016$ at $N=128$, $\nu=1$, and for the pair of equal $c$ $\chi^2N^4$ is
about $0.04$: beyond $c$ two oscillators see the diagram at order
$N^{-4}$, numerically. %

Second, for two diagrams that differ by one box the coherence is there, but
\eqref{eq:cornercoh} is of order $N^{-3}$ while every cell has weight of
order one, so $X^2$ and $\chi^2$ are of order $N^{-6}$. For the rectangle
and the same with the last box of its last row moved to the first row,
$\epsilon^2N^6$ grows from $38.4$ to $63.2$ at $\nu=\tfrac14$ and from
$16.0$ to $24.8$ at $\nu=1$ for $N=16$ to $128$, with $X^2$ equal to
$m^2/(\nu(1+\nu))^3$, $m$ the matrix element~\eqref{eq:cornercoh}, up to a
factor that approaches one, numerically. This is far below the %
$\epsilon^2$ of order $N^{-3}$ of two quanta.

Third, in all these cases the fit by $f_2$ alone gives
$b_2/\epsilon^2=1.330$--$1.337$, with $|b_1/b_2|<0.02$ in the two-parameter
fit, against $\tfrac43$: at occupation $N^2$ the response of the proto-area
of a block of one colour is that of~\cite{CCKLP}. The $1.4$--$1.5$ of the
table at two quanta is the other regime, in which the skew sits in a few
cells that the reference state hardly occupies and where the relative
differences are of order one. Not obtained: the full distribution $p_R(b)$ for a diagram with
of order $N$ corners, for which the sum over $\nu$ has exponentially many
terms; and blocks of more than one colour, for which the branching is not
free of multiplicity. The sums are exact, and so is the average of the
proto-area over the logical bases, which for a qubit is an integral over the
sphere, done by quadrature. %

\paragraph{Macroscopic blocks.} For a block with $M=xN$ and occupation
$\nu N^2$ we use the semiclassical counterpart of \eqref{eq:bell}: matrices
$X=U_1DU_2^\dagger$, $Y=U_2DU_3^\dagger$, $Z=U_3DU_1^\dagger$ with
independent Haar unitaries $U_v$ and $D^2$ the row lengths of $R$. This
ensemble reproduces Proposition~\ref{prop:moments} up to the term $\nu/N$,
which is the normal-ordering correction. The charge of the blocks under
$U(M)_v$ is the moment map, at the first node
$H_1=X_cX_c^\dagger-Z_c^\dagger Z_c$ with $X_c,Z_c$ the $M\times M$
corners, and we take for the area the logarithm of the dimension of the
representation whose highest weight is the spectrum $h$ of $H_v$,
\begin{equation}\label{eq:areamacro}
\hA_M\approx\sum_v\sum_{i<j}\log\frac{h_i-h_j+j-i}{j-i}.
\end{equation}
For $M=2$ and Gaussian corners this gives $11.02$ and $13.05$ at
$\nu=10,20$, against the exact $11.07$ and $13.08$ of \eqref{eq:areath},
and $6.52$ against $6.71$ at $\nu=2$. Sampling at $N=120$:
\begin{center}
\begin{tabular}{c|ccccccc}
$x$ & $0.1$ & $0.3$ & $0.5$ & $0.7$ & $0.8$ & $0.9$ & $0.95$\\\hline
$\nu=10$ & $0.052$ & $0.489$ & $1.31$ & $2.37$ & $2.35$ & $1.57$ & $0.89$\\
$\nu=1$ & $0.023$ & $0.214$ & $0.55$ & $0.93$ & $0.92$ & $0.62$ & $0.36$
\end{tabular}
\end{center}
(values of $\hA_M/N^2$ for the rectangular diagram). The area is of order
$N^2$: at $x=0.3$, $\nu=10$ it is $0.455$, $0.482$, $0.494$, $0.499$ times
$N^2$ for $N=40,80,160,320$, for the triangular diagram. %
It grows as $x^2$ at small $x$, where the block
is thermal and the area is a fixed fraction of its entropy, turns over near
$x=0.75$ and vanishes at $x=1$, where $H_v=0$ by the Gauss law of the whole
state: in colour space a block has no boundary smaller than itself, and the
area roughly follows the number of oscillators in the smaller of the block
and its complement. Four diagrams of the same occupation agree within $3\%$
at every $x$, numerically, so the Gauss-law area of a colour block is
nearly a function of $x$ and $\nu$ alone; the shift $j-i$
in~\eqref{eq:areamacro} is the quantum correction of Weyl's formula and is
not controlled at $\nu$ of order one. %

\paragraph{Limits.} The numerical results are at levels two to
four, where the block is nearly empty: $S(\chi)$ is small and $\chi$ is far from
flat, and the quantity $N_D$ of \S\ref{sec:response}, normalized for a flat
$\chi$, is not proportional to $b_2$; we compare with $\epsilon^2$ instead.
The statements at occupation $\nu N^2$ rest on
Proposition~\ref{prop:moments} and on \eqref{eq:areath}, for a block of
fixed size, whose area is of order one. For a block with $M$ of order $N$
the area is of order $N^2$ in the semiclassical ensemble above. The
region is a fixed block and not the relational subsystem of~\cite{FFHS}.
Apart from Lemma~\ref{lem:colour} and Propositions~\ref{prop:moments} and~\ref{prop:corner}, the results of this subsection are
numerical.

\section{Strings on a lattice}\label{sec:lattice}
The ring of \S\ref{sec:ring} has a cut of fixed size and two strings,
closed paths of quanta that the F-terms move from plaquette to plaquette.
At low occupation the protected states of an orbifold quiver are gases of
such strings and their bound states, and a region learns the logical state
from where the strings are and how they are joined; the lattice gives the
region a volume and a boundary, so it is the setting in which to ask how
the response of the proto-area grows with the region and with the number
of strings. This section takes the lattice cut further: to two dimensions; to three strings and, in a dilute
limit, to any number; and to a form of the code states that does not
require the solution of the F-term equations. The codes are those of
$\C^3/(\Z_k\times\Z_m)$, and the question throughout is that of
\S\ref{sec:response}: of which kind is the response of the proto-area.
The answer at low density is that it is of the second kind, weight moved
into sectors that the reference state does not occupy, with a share of
the mechanism of~\cite{CCKLP} that is largest at three strings, $17\%$,
and falls as the inverse of their number. At finite density on the ring
the skew stays mostly outside the heavy levels of the reference state and
the coefficient falls to about one at $k\le80$, and below one on longer
rings (\S\ref{sec:density}).

\subsection{A two-dimensional lattice}\label{sec:torus}
For $\C^3/(\Z_k\times\Z_m)$ with
weights $(1,0,-1)$ and $(0,1,-1)$ the quiver is the triangular lattice on
a torus: arrows $X_p:p\to p+(1,0)$, $Y_p:p\to p+(0,1)$,
$Z_p:p\to p-(1,1)$ and $W=\sum_p\tr X_pY_{p+x}Z_{p+x+y}-\tr
Y_pX_{p+y}Z_{p+x+y}$, one term for each triangle. A string is a triangle,
the F-terms move it to its neighbours, and with two strings (two quanta
of each type) the code has dimension $1$ at $N=1$ and $2$ at $N\ge2$ on
every torus with $k,m\ge3$, and its states are invariant under
translations (Proposition~\ref{prop:condensate}). The singularity is
not isolated; at $N=1$ the kernel of the F-term operators has one state
for each invariant monomial that contains two or more of $x,y,z$, as for
an isolated singularity, and for a single type of field one state for each
multiset of closed lines, the branches on which fractional branes separate
along a fixed line, which the charge sector of the code does not contain
(the same holds on the ring at even $k$). For the cut around one triangle
the figures follow the ring with the number of sites in the place of its
length, at $N=2$: $km\,\epsilon^2$ is $0.68$ on the $4\times4$ torus and
$0.624$ from $24\times24$ on, and $km\,\langle\hA\rangle$ is $4.03$ on $4\times4$.
The coefficient is $1.594$, $1.623$, $1.629$, $1.632$ and $1.634$
at $km=144$, $400$, $576$, $784$ and $1024$, that is $1.640-6.6/(km)$ to
within $10^{-3}$, as panel (a) of figure~\ref{fig:ringresponse} shows: it rises to $1.640$, the value at two strings
of the model of \S\ref{sec:gas}, and from $20\times20$ on it exceeds the limit $1.613$ of the ring ($1.54$ at $k=192$).
The prediction of Proposition~\ref{prop:levels}, with the dominant level
of $\chi$ as reference, divided by the measured response is close to
$1+4/(km)$ and tends to $1$, reaching $1.004$ at $32\times32$, as panel (b)
shows, and spectrum by spectrum it is within $2\times10^{-4}$ of one from
$20\times20$ on; keeping four levels changes it by less than
$10^{-3}$ and keeping five, the fifth being comparable to the skew, gives
$0.89$ to $0.93$.

For larger regions, the arrows with both ends in four nodes (two
triangles, $14$ arrows cut) or in a node and its six neighbours (six
triangles, $18$ arrows cut, with the Gauss law of the central node inside
the region), $km\,\epsilon^2$ is $1.18$ and $3.0$ against $0.62$, and the
deficit of coherent information before recovery is in the ratio
$1:1.9:5.1$ on the $8\times8$ torus. Both follow the number of triangles
in the region, $1:2:6$, with a correction from the boundary, and not the
number of arrows cut, $1:1.2:1.5$.

The reference state still has a single
level above the skew, the region with no string in it, and the response is
of the same kind: for the two and the six triangles the ratio of the predicted to the measured response falls
as $1+7/(km)$ and $1+17/(km)$, against $1+4/(km)$ for one triangle, as panel
(b) of figure~\ref{fig:ringresponse} shows, and $b_2/\epsilon^2$ stays below
its value for one triangle on tori of the same size, as panel (a) shows. The remainder of the second-order formula too is in proportion to the number of triangles. So with two strings the skew and the
response of a region count the plaquettes it contains: a dilute gas of
strings gives a volume law for what the region learns about the logical
state, and a larger region does not by itself bring the code into the
regime of~\cite{CCKLP}. That requires a reference state with many levels
above the skew. The torus values are numerical, with two strings and a
quadrature of $1488$ points over the logical unitaries.

\subsection{A third string}\label{sec:third}
A third string tests whether adding strings moves the response toward the
first kind. The skew of the lattice cut does not depend
on the rank: $km\,\epsilon^2$ is $0.68$ and $0.67$ at $N=2$ and $3$ on
the $4\times4$ torus and $0.72$ and $0.72$ on $3\times3$. What the region %
learns of the logical state it learns from where the strings are and how
they are joined into traces, not from colour, in contrast with the colour
cut. With $n$ strings ($n$ quanta of each type, $k,m>n$) the code has
dimension the number of partitions of $n$ into at most $N$ parts
(Proposition~\ref{prop:condensate}), and for
$n=3$ at $N=2$ it is again a qubit. For the cut around one triangle,
$km\,\epsilon^2$ falls with a third string, from $0.659$ to $0.511$ on the
$5\times5$ torus and from $0.641$ to $0.477$ on $7\times7$, toward $0.623$
and $0.428$ in the dilute limit of \S\ref{sec:gas}. The area
$\langle\hA\rangle$ is in the ratio $1.50$ of the numbers of strings on the
$4\times4$ torus. With a third string the skew for each site falls, the
levels that hold one string at the cut are twice as heavy in units of the
skew, a fifth level rises above it, and the part of the response
from~\eqref{eq:levels}, with the levels above $\epsilon^2$ as reference,
goes from $3\%$ to $11$--$13\%$ on tori from $5\times5$ to $7\times7$, and
from $2\%$ to $9\%$ on $4\times4$, rising with the size toward the
values of the dilute limit, $4\%$ and $17\%$, numerically at $N=2$.

\subsection{A dilute gas of strings}\label{sec:gas}
Exact codes with more strings are limited by the enumeration of words
(\S\ref{sec:condensate}), so we use a model at first order in the density.
It shows that the share of the first kind does not keep rising with the
number of strings: it is largest at three strings.
The code with two strings is spanned by $|F\rangle$, two free strings,
the projection on the code of $(\sum_t\tr t)^2|0\rangle$ over all
triangles $t$, and by its complement $|B\rangle$, a bound pair (the single
trace of six arrows). On $V$ sites each object touches a given region with
probability of order $1/V$, so that to first order in the density
\begin{equation}\label{eq:gas}
\begin{aligned}
|F_n\rangle&=a_F\,|\emptyset\rangle|n\rangle+\sqrt n\;t_1\otimes|n-1\rangle,\\
|B_n\rangle&=a_B\,|\emptyset\rangle|n-2,\mathrm{pair}\rangle+\sqrt{n-2}\;t_1\otimes|n-3,\mathrm{pair}\rangle+t_B\otimes|n-2\rangle,
\end{aligned}
\end{equation}
where $|\emptyset\rangle$ is the empty region, $t_1$ and $t_B$ are the
parts of the one-string state and of $|B\rangle$ that touch the region,
as tensors between the region and the outside, the kets on the right are
the mutually orthogonal states of the objects left outside, and $a_F$,
$a_B$ normalize. For one triangle $V|t_1|^2=2$ exactly (the string on the
triangle and on each of the three triangles that share an arrow with it,
$\tfrac12$ each) and $V|t_B|^2=\tfrac{439}{134}=3.2761$, of which
$\tfrac{639}{335}=1.907$ is in the sectors of $t_1$, for every $V$ and every
$q_{\max}\ge2$. These values are exact.

The states with two strings split
into orthogonal blocks by the occupation of the arrows, and in each block
the invariants are spanned by the contractions of the indices at the
nodes: products of two triangle traces, which are $p_1^2$ on the diagonal
configurations of \S\ref{sec:condensate} ($s_i=x_iy_iz_i$), and single
traces of six arrows, which are $p_2$. A code state therefore has one
overlap with every product and one with every single trace, and
$|B\rangle$, being orthogonal to $|F\rangle$, is the one with no overlap
with the products: $|B\rangle\propto\sum_pG_p^{-1}f_p$, with $G_p$ the
Gram matrix of block $p$ and $f_p$ equal to $1$ on single traces and $0$
on products. It is a sum of local states, and it has no weight where the
region holds a whole triangle as a singlet. Four kinds of block hold a
single trace: a triangle twice, two triangles sharing an arrow, two
sharing a node, and a hexagon. At $N=2$ their Gram matrices have diagonal
$224$, $80$, $64$, $64$ and off-diagonal $208$, $64$, $32$, the hexagon having a single invariant and no off-diagonal entry, so that
$f_p\cdot G_p^{-1}f_p=\tfrac{56}{1728}$, $\tfrac{60}{1728}$,
$\tfrac{36}{1728}$, $\tfrac{27}{1728}$. There are $2$, $3$, $9$, $2$ of
them per site, and $4$, $9$, $33$, $9$ touch the triangle, whence
$V|t_B|^2=(4\cdot56+9\cdot60+33\cdot36+9\cdot27)/(2\cdot56+3\cdot60+9\cdot36+2\cdot27)$.

The qubit $\{F_n,B_n\}$ is the exact code for $n=2$ up to terms
of order $1/V^2$, is the limit of the exact code for $n=3$, which the exact
codes of \S\ref{sec:third} approach as $1/V$, and for $n\ge4$ at
$N=2$ is the part of the code with at most one pair. We analyse it as the
exact codes are, in the limit $V\to\infty$ at fixed $n$.

The levels with one string at the cut grow in proportion to $n$, from
$1.3\,\epsilon^2$ at two strings to $92\,\epsilon^2$ at $64$, and are
soon far above the skew, as the mechanism of~\cite{CCKLP} requires; but
the skew they carry is the difference between the amplitudes $\sqrt n$
and $\sqrt{n-2}$, of relative size $1/n$ on a weight $n/V$, so that their
part of the response is $0.68\,\epsilon^2/n$ at large $n$
(exactly $\frac{3c^2+4}{6w}\,\epsilon^2/n$, below). It is largest at three
strings and then falls. What remains, and what $b_2\to1.6565\,\epsilon^2$
measures, is the bound pair at the cut in sectors of flux that no free
string reaches, of weight $1.37/V$ whatever $n$: the response of
Proposition~\ref{prop:sector}. (When the bound pair is removed from those
sectors by hand the response is $1.32\,\epsilon^2$, and~\eqref{eq:levels}
gives $\tfrac43\epsilon^2$, as Corollary~\ref{cor:universal} requires.)
In the limit of many strings the skew is a single map,
$|s\rangle\langle B|$ from the logical state $|B\rangle$ into sectors
outside the reference, of weight $w=1.37/V$, and the response is that of
Proposition~\ref{prop:rank1}, $w\,r(\lambda)$ with $\epsilon^2=w/4$; the
response measured on the model agrees with it spectrum by spectrum for
every $n$ from $2$ to $128$, numerically.

The model has a closed form. The one-string state touches the triangle
in four sectors of weight $\tfrac1{2V}$ each, and $|B\rangle$ in three of
them with weight $s/V$ each, $s=\tfrac{213}{335}=0.6358$ (the blocks that
touch the triangle through one of its arrows only, $2$, $7$ and $2$ of the
last three kinds: $s=(2\cdot60+7\cdot36+2\cdot27)/670$), and in new sectors
with weight $w/V$, $w=\tfrac{439}{134}-3s=\tfrac{917}{670}=1.369$. In each of the three sectors a unitary on the
outside combines the two terms of $|B_n\rangle$ that hold the same state
of the region, so that the amplitudes of the two logical states there are
$\sqrt{n/2V}$ and $\sqrt{(n-c)/2V}$ with $c=2-2s=\tfrac{244}{335}=0.728$, and in the
fourth $\sqrt{n/2V}$ and $\sqrt{(n-2)/2V}$. Half the difference is a
Hermitian skew within a level, and the part in new sectors is a single
map, so that for $n\ge3$
\begin{equation}\label{eq:gasclosed}
V\epsilon^2=\frac w4+\frac18\Big[3\big(\sqrt n-\sqrt{n-c}\big)^2+\big(\sqrt n-\sqrt{n-2}\big)^2\Big],
\qquad
Vb_2=1.6565\,\frac w4+\frac43\cdot\frac18\Big[\ \cdots\ \Big],
\end{equation}
with the same bracket, $\tfrac43$ from Corollary~\ref{cor:universal} and
$1.6565$ the fitted coefficient of Proposition~\ref{prop:rank1}, that of $4r_2$
by $f_2$ alone on the nine spectra. At $n=2$ the fourth sector holds one of the two logical states
only, its level is lighter than the skew, and its term is a second single
map, with the coefficient $1.6565$. This gives $V\epsilon^2=\tfrac{975}{536}-\tfrac32\sqrt{213/335}=0.623$,
$0.428$, $0.399$, $0.376$, \dots, $0.3435$ and $b_2/\epsilon^2=1.640$,
$1.592$, $1.611$, $1.627$, \dots, $1.655$ at $n=2,3,4,6,\dots,128$,
which the response measured on the model reproduces to three digits, numerically.

For many strings, since
$(\sqrt n-\sqrt{n-a})^2=a^2/(\sqrt n+\sqrt{n-a})^2=\frac{a^2}{4n}+O(n^{-2})$, %
\begin{equation}
V\epsilon^2=\frac w4+\frac{3c^2+4}{32\,n}+O(n^{-2})
=\frac{917}{2680}+\frac{156877}{897800\,n}+O(n^{-2}),\qquad
Vb_2\to1.6565\,\frac w4=0.567 .
\end{equation}
The part of~\eqref{eq:levels} is $\tfrac43$ of the second term, that is
$\frac{3c^2+4}{6w\,n}\,\epsilon^2=\frac{89644}{131655}\,\frac{\epsilon^2}n=0.681\,\frac{\epsilon^2}n$
at leading order, and its share of $b_2$ is $0.411/n$. Each
$(\sqrt n-\sqrt{n-a})^2$ decreases with $n$, so the share decreases for
$n\ge3$. It is $0.168$ at $n=3$ and $0.040$ at $n=2$, where the fourth
sector enters $b_2$ with the coefficient $1.6565$; the measured
response gives $0.17$ and $0.04$. The maximum at three strings is
thus a property of the closed form. Its constants are exact functions of
the inputs; the share also uses the fitted coefficient $1.6565$.
So for a cut of this lattice the response of the proto-area is not
brought to the form of~\cite{CCKLP} by adding strings at low density: a
region tells the logical states apart by a composite object being at the
cut, which is weight in a new sector, and not by a small change in a
state that the region already holds. The model is of first order in
$n/V$; regions that hold several strings at once, the regime of finite
density, are outside it, and so are logical states other than these two.
The measured values are numerical, at $N=2$, by a quadrature of $1600$ points
over the unitary group, with the term linear in $\rho$ subtracted from
the prediction as from the measurement.

Since $\epsilon^2$ is itself of
order $1/V$, terms of order $(n/V)^2$ are a relative correction of order
$n^2/V$, the chance that two of the strings meet. On the ring, where exact
codes with many strings can be computed, this is the size of the error of
the model (\S\ref{sec:density}).

\subsection{The code as projected condensates}\label{sec:condensate}
The states of these codes
can be written down without solving the F-term equations. For any quiver
with superpotential, a coherent state $\exp(\sum_a\tr\phi_a a^\dagger)|0\rangle$
at a point $\phi$ of the F-flat locus is annihilated by every F-term
operator, because the annihilation operators act on it as multiplication
by $\phi$ and $\partial_aW(\phi)=0$; and the projection $P_G$ on
gauge-invariant states commutes with $\sum_aD_a^\dagger D_a$. On the torus
quiver the diagonal configurations $X_p=\mathrm{diag}(x_i)$,
$Y_p=\mathrm{diag}(y_i)$, $Z_p=\mathrm{diag}(z_i)$ are F-flat, and the
coefficient of $\prod_i(x_iy_iz_i)^{l_i}$ gives
\begin{equation}\label{eq:condensate}
|l\rangle=P_G\prod_{i=1}^N\big(\tilde a^\dagger_{X,i}\tilde a^\dagger_{Y,i}\tilde a^\dagger_{Z,i}\big)^{l_i}|0\rangle,
\qquad \tilde a^\dagger_{T,i}=\sum_p(a^\dagger_{T_p})_{ii},
\end{equation}
$l_i$ quanta of each type in the zero-momentum mode of the diagonal
colour $i$: $N$ condensates, one for each brane, made gauge invariant.

The states~\eqref{eq:condensate} lie in the code by the argument just given,
and they are all of it:
\begin{proposition}\label{prop:condensate} %
Let $N\ge1$ and $n\ge1$. On the torus quiver of $\C^3/(\Z_k\times\Z_m)$ with
$k,m>n$, the code with $n$ quanta of each type has dimension the number
$p_N(n)$ of partitions of $n$ into at most $N$ parts, the
states~\eqref{eq:condensate} with $l_1\ge\dots\ge l_N\ge0$ and
$\sum_il_i=n$ are a basis of it, and every state of the code is invariant
under the translations of the lattice. The same holds on the ring of
\S\ref{sec:ring} with $k>2n$, for the code with $2n$ quanta of $\Phi$ and
$n$ of $Z$ in the highest-weight sector and the states
$P_G\prod_i(\tilde a^\dagger_{\Phi,i})^{2l_i}(\tilde a^\dagger_{Z,i})^{l_i}|0\rangle$.
\end{proposition}
\begin{proof}
The inner product of the coherent state at $\phi$ with $f|0\rangle$ is
the value of the polynomial $f$ at $\phi$. For gauge-invariant $f$,
therefore, $\langle l|f\rangle$ is $\prod_i(l_i!)^3$ times the coefficient
of $\prod_is_i^{l_i}$, $s_i=x_iy_iz_i$, in the restriction of $f$ to the
diagonal configurations. Let $M_p=X_pY_{p+x}Z_{p+x+y}$, a closed path at
the node $p$. The restriction of $\tr M_p^j$ is the power sum
$p_j=\sum_is_i^j$, and the products $p_{\lambda_1}p_{\lambda_2}\cdots$
over the partitions $\lambda$ of $n$ span the symmetric polynomials of
degree $n$ in $s_1,\dots,s_N$, a space of dimension $p_N(n)$ on which the
coefficients of the monomials $\prod_is_i^{l_i}$ with $l_1\ge\dots\ge l_N$
are a basis of the dual. So the states $|l\rangle$ are linearly
independent.

By Lemma~\ref{lem:fterm} the dimension of the code is that of the
invariants modulo $I_W$, and the invariants are spanned by products of
traces of closed paths~\cite{LBP}. A closed path with $a$, $b$ and $c$
arrows of the three types has $a\equiv c$ modulo $k$ and $b\equiv c$
modulo $m$; since $a,b,c\le n<k,m$, it has $a=b=c$. The F-terms are
$X_pY_{p+x}-Y_pX_{p+y}$ and the two like it for the other pairs of types,
so two paths from the same node with the same number of arrows of each
type have the same matrix modulo $I_W$. The trace of a closed path through
$p$ with $j$ arrows of each type is then $\tr M_p^j$ modulo $I_W$, and,
moving the first arrow of the path to its end,
$\tr M_p^j\equiv\tr M_{p+x}^j\equiv\tr M_{p+y}^j$. Hence the invariants
with $n$ quanta of each type are spanned modulo $I_W$ by the products
$\prod_r\tr M_0^{\lambda_r}$, the power sums of the eigenvalues of a
single $N\times N$ matrix; these are the images of the symmetric
polynomials of degree $n$ in $N$ variables under the homomorphism that
sends the elementary symmetric polynomials to the coefficients of the
characteristic polynomial of $M_0$, and span a space of dimension at
most $p_N(n)$. The two bounds agree. A translation is unitary, preserves
$I_W$, and by the above changes an invariant of this degree by an element
of $I_W$; so it fixes every state of the code. On the ring
$M_p=\Phi_p\Phi_{p+1}Z_{p+2}$ and $s_i=x_i^2z_i$: a closed path with $a$
arrows $\Phi$ and $c$ arrows $Z$ has $a\equiv2c$ modulo $k$, hence $a=2c$
when $k>2n$, the F-terms that act are
$Z_{p+1}\Phi_{p-1}-\Phi_{p+1}Z_{p+2}$, and the factor is
$\prod_i(2l_i)!\,l_i!$.
\end{proof}
\noindent The conditions on $k$ and $m$ are needed. On a shorter torus or
ring closed paths of a single type, which wind around it, enter the
sector, and their traces depend on the line: with two strings at $N=2$
the code has dimension $12$ on the $2\times2$ torus, $5$ on $2\times3$ and
$4$ on the ring with $k=4$, by exact ranks. %
More generally, in every charge sector that contains no closed path of a
single type missing a node, the code is the dual of the functions of that
charge on $\Sym^N(\C^3/\Gamma)$, one state for each multiset of $N$
invariant monomials; the proof is the same, with the theorem that the
invariants of commuting matrices are the multisymmetric
functions~\cite{Vaccarino} in the place of the characteristic
polynomial. %
At $N=1$ the amplitude of an
occupation $\{n_e\}$ with balanced flow is $\prod_e(n_e!)^{-1/2}$, a gas
of closed currents on the lattice. For $N\ge2$ the projection is an
integral over $U(N)$ at each node of a product over arrows, that is, a
tensor network on the lattice with the flux as the label of each arrow.
This form removes the enumeration of words, which is what limits the
number of strings, and on the ring it makes finite density a problem of a
transfer matrix (\S\ref{sec:density}).

\subsection{Finite density on the ring}\label{sec:density}
The form~\eqref{eq:condensate} makes strings at finite density
computable on the ring $\C^3/\Z_k$ of \S\ref{sec:ring}, where the states
are $|l\rangle=P_G\prod_i(\tilde a^\dagger_{\Phi,i})^{2l_i}(\tilde a^\dagger_{Z,i})^{l_i}|0\rangle$.
At $N=2$ the Fock space of an arrow, under the groups at its two ends,
is the sum over the number of quanta $q$ and a spin $j\le q/2$ of one
copy of $V_{q,j}\otimes V_{q,j}^*$, and the condensate puts the same
magnetic quantum number at the two ends. The projection $P_G$ at a node
is the projector on the invariants of the four arrows that meet there:
conservation of the number of quanta and total spin zero. So the code
states are superpositions of spin networks on the graph of the ring,
with four-valent nodes, the intertwiner spaces of \S\ref{sec:singlet},
and the amplitudes form a matrix product along the ring; a cut between
two nodes is crossed by one arrow $\Phi$ and two arrows $Z$.

The code
tensor of a region is needed only up to an isometry on the outside, that
is, through the Gram matrix of the outside, which is the product of
transfer matrices of the doubled network. The number of quanta and the
magnetic quantum number of each colour through a cut are conserved and
vanish for the condensate; this reduces the bond of the doubled network
to $53$ states when no arrow carries more than $q_{\max}=2$ quanta and to
$229$ for $q_{\max}=3$, and the numbers of quanta of each colour in ket
and bra are carried as exact counters. No words are enumerated and the
arithmetic is exact in double precision.

For two strings, where $q_{\max}=2$ is exact, the method reproduces the
code and the response of \S\ref{sec:ring} to the digits given, and for more
strings raising $q_{\max}$ from $3$ to $4$ changes $b_2/\epsilon^2$ by at most
$0.008$ at the nine points compared, numerically.
All numbers below are in the frame of the nearest exact code
(Appendix~\ref{app:numerics}), with the alignment iterated until the
removable part of the skew is below $10^{-17}$.

The logical qubit is spanned by two neighbouring condensates,
$l=(l_1,l_2)$ and $(l_1+1,l_2-1)$, with $l_1+l_2=n$; we label it by the
two values of $\Delta=l_1-l_2$. Each is the projection of a condensate in
a single mode, the sum over the ring, diagonal in colour, and no string
is placed anywhere. As vectors the two are close: one minus their
normalized overlap is $0.13$ for $[0,2]$ with four strings at $k=20$ and
$6\times10^{-4}$ with twenty-four at $k=80$, so the code is the common
state and the normalized difference.

\paragraph{What the two logical states are.} A projected condensate does
not have a definite number of bound pairs. For two strings and one
matrix $M$, the average over the group of $M_{11}M_{22}$ is
$\tfrac16\big((\tr M)^2+2\det M\big)$: the state of weight $(1,1)$ is a
superposition of two free strings and of the pair. In norm a pair costs
a factor $n^2/k$, the chance that two of $n$ strings meet. The Gram
matrix of all the condensates with $n$ strings has eigenvalues that fall
as $1$, $n^2/k$, $(n^2/k)^2$: each condensate is the state of free
strings, with an amplitude of order $\sqrt{n^2/k}$ on one pair and of
order $n^2/k$ on two. So there are two regimes. For $n^2\ll k$ every
qubit $[\Delta,\Delta+2]$ is, at leading order, the same space, free
strings with or without one pair: the code of \S\ref{sec:gas}. For
$n^2\gg k$ each condensate is a broad distribution over the number of
pairs and the qubit is that distribution and its tangent; then, if the
amplitudes were those of bosons as in \S\ref{sec:gas}, the skew would be
set by the variance of the number of pairs in the span and not by a
difference of one pair. A test of the first statement is to compare two
qubits at fixed $n$ as $k$ grows, with $q_{\max}=3$. The skews of $[0,2]$
and of the second qubit approach each other, their ratio being $0.96$ at
$n=4$, $k=640$, after a dip near $n^2/k\approx0.15$, and $1.00$ at $n=8$,
$k=320$, and $\tan\theta$, with $\theta$ the larger principal angle between
the two spans, falls as $\sqrt{n^2/k}$ at the largest $k$, numerically. For
qubits of a definite number of pairs the model of \S\ref{sec:gas} would give ratios of $1.22$
and $0.32$ instead (\S\ref{sec:punctures}), and at finite density
$0.38$ down to $0.11$, where the ring has $0.75$ to $0.98$.
The spans coincide only for $n^2/k\lesssim0.1$, and
they do not all approach the code of \S\ref{sec:gas} at the same rate.

\paragraph{The gas of strings on the ring.} The model of \S\ref{sec:gas}
can be compared here with exact codes of many strings. On the diagonal
configurations, with $s_i=x_i^2z_i$, a gauge-invariant state $O|0\rangle$
has overlap with $|l\rangle/\prod_i(2l_i)!\,l_i!$ equal to the coefficient of
$s_1^{l_1}s_2^{l_2}$ in $O(s)$, and a closed path that carries $w$ strings
gives the power sum $p_w=\sum_is_i^w$. The condensates span the code
(Proposition~\ref{prop:condensate}), so the projection of $O|0\rangle$ on
it is $\sum_l|l\rangle(G^{-1}v_O)_l$, with the condensates so normalized, $G$ their Gram
matrix and $v_O(l)$ that coefficient. At $N=2$ the
products $p_1^{n-2m}p_2^m$ with $0\le m\le n/2$ are a basis of the code
with $m$ pairs each. $|F_n\rangle$ is the projection of $p_1^n$
($v=\binom n{l_1}$), and the part of the code with at most one pair is the
span $E_1$ of $p_1^n$ and $p_1^{n-2}p_2$
($v=\binom{n-2}{l_1-2}+\binom{n-2}{l_1}$). $|B_n\rangle$ is the part of
$E_1$ orthogonal to $|F_n\rangle$. At $n=2$ this reproduces the
enumerated code of \S\ref{sec:ring} at $k=8$ and $12$ to $10^{-15}$. These
statements are exact.

What the model assumes is~\eqref{eq:gas}: at most
one object at the region, orthogonal states of the objects outside, and
the amplitudes $\sqrt n$, $\sqrt{n-2}$. Its inputs are exact, by the
block decomposition of \S\ref{sec:gas}. The one-string
state touches the plaquette with weight $1/k$ in each of three sectors,
$k|t_1|^2=3$. On the ring the hexagon does not occur, and there is one block of each other kind
per site, so that the norm of $|B\rangle$ is $k(56+60+36)/1728=\tfrac{19}{216}k$;
three, four and five of them touch the plaquette, and
$k|t_B|^2=(3\cdot56+4\cdot60+5\cdot36)/152=\tfrac{147}{38}$ at every $k$:
$s=\tfrac{60+36}{152}=\tfrac{12}{19}$ in each of two of those sectors, in the same state of
the region; none in the third; and $w=\tfrac{99}{38}$ in eleven new sectors. The
argument of~\eqref{eq:gasclosed} then gives
\begin{equation}
k\epsilon^2=\frac w4+\frac14\Big[2\big(\sqrt n-\sqrt{n-c}\big)^2+\big(\sqrt n-\sqrt{n-2}\big)^2\Big],\qquad c=2-s=\tfrac{26}{19},
\end{equation}
that is $1.343$ ($\tfrac{375}{152}-\tfrac2{19}\sqrt{114}$), $0.889$, $0.809$, $0.746$, $0.719$, $0.683$, $0.667$ at
$n=2,3,4,6,8,16,32$, and $\frac w4+\frac{2c^2+4}{16\,n}+O(n^{-2})=\tfrac{99}{152}+\tfrac{699}{1444\,n}+O(n^{-2})$
for many strings ($\tfrac{99}{152}=0.651$). The model, analysed
as the exact codes are, gives the same values to four digits, with
$b_2/\epsilon^2=1.61$, $1.57$, $1.59$, $1.62$, $1.63$, $1.64$, $1.65$ and
a share of~\eqref{eq:levels} (one-string levels as reference) of $0.16$
at $n=4$, falling as $0.60/n$: the part of the levels is
$\frac{2c^2+4}{3w\,n}\,\epsilon^2=\frac{1864}{1881}\,\frac{\epsilon^2}n$ at
leading order, and $b_2\to1.6565\,\epsilon^2$, the fitted single-map coefficient.

The exact codes can be compared with the model, with $E_1$ as the exact
code and $\theta$ the larger principal angle between $E_1$ and a qubit of
two condensates, at $n^2/k=1$, $0.1$ and $0.025$ for $n=4$, $8$ and $16$,
with $q_{\max}=3$; the errors of the model are summarized below.
For the qubit $[0,2]$,
$\sin\theta$ is $0.83$ to $0.93$ at $n^2/k=1$ and $0.17$ to $0.32$ at
$n^2/k=0.025$, numerically.

The model is the limit of the exact
code at fixed $n$, and its error is of first order in $n^2/k$, not $n/k$.
With $1-\epsilon^2_{\rm model}/\epsilon^2_{\rm exact}=a/k+b/k^2+\dots$ at
large $k$, $a$ is fixed by the blocks of at most three triangles, as the
inputs are by those of two, and follows from their exact local data:
\begin{center}\small
\begin{tabular}{c|ccccccc}
$n$ & $2$ & $3$ & $4$ & $6$ & $8$ & $16$ & $32$\\\hline
$a$ & $0.410$ & $5.657$ & $14.15$ & $44.82$ & $92.96$ & $460.4$ & $2037$\\
$2n(n-2)$ & $0$ & $6$ & $16$ & $48$ & $96$ & $448$ & $1920$\\
$a/2n(n-2)$ & -- & $0.94$ & $0.88$ & $0.93$ & $0.97$ & $1.03$ & $1.06$
\end{tabular}
\end{center}
($a$ is an exact surd at $n=2$ and exact, of degree $16$ over $\mathbb{Q}$,
at $n=3$.) Numerically, the ratio rises with $n$ from $n=4$ on, to $1.08$ at $n=64$, with
$a/n^2\to2.21$. Each $a$ is a real
algebraic number: at fixed $n$ the entries of the Gram matrices of $E_1$ are polynomials in $k$ with rational
coefficients for $k>2n$, so $1-\epsilon^2_{\rm model}/\epsilon^2_{\rm exact}$ is a semialgebraic
function of $1/k$ defined over $\mathbb{Q}$, and the limit $a$ of $k$ times it is algebraic
whenever it is finite~\cite{BCR}, as it is exactly for $n\le4$ and numerically for $n\le64$.
At the largest $k$ computed the exact codes give
$k(1-\epsilon^2_{\rm model}/\epsilon^2_{\rm exact})$ $2$ to $6\%$ below $a$
for $n=6$, $8$, $16$, the next term being negative, numerically.

At fixed $n^2/k$ the error settles as $n$ grows:
$k(1-\epsilon^2_{\rm model}/\epsilon^2_{\rm exact})$ is $0.79$ to $0.83$
times $2n(n-2)$ at $n^2/k=0.1$ for $n=4$ to $32$. The model is therefore
within $5\%$ of $\epsilon^2$ for $n^2/k\le0.025$, $8$ to $16\%$ low at
$n^2/k=0.1$ and $22$ to $29\%$ low at $n^2/k=1$, and its $b_2/\epsilon^2$ is
within $3\%$ for $n^2/k\le0.1$, numerically; at $n^2/k=1$ the levels with
one string at the cut carry much less of the response than in the model.
The condensate qubits approach $E_1$ with
$\tan\theta\simeq\alpha\sqrt{n^2/k}$, $[0,2]$ being the slower: from $n=4$
to $32$, $\alpha$ falls from $2.1$ to $1.0$ for it and rises from $0.27$ to
$0.51$ for $[\tfrac n2,\tfrac n2+2]$. For $[0,2]$, ``the same space'' in the
sense above therefore means $n^2/k$ well below $0.1$, since at $n^2/k=0.1$
the angle is still $\sin\theta=0.31$ to $0.56$, numerically at $N=2$.

\paragraph{The coefficient.} For the qubit $[0,2]$ the coefficient falls
with the density $n/k$, from $1.4$--$1.5$ below $0.025$ to $0.89$--$1.05$ at
$0.3$ on rings of length $k=20$ to $80$, numerically with $q_{\max}=3$.
At a given
density it varies with the length by up to $0.15$, with no fixed sign, so it is
not a function of the density alone, and it is not a function of $n^2/k$: at
$n^2/k=0.2$ it is $1.15$, $1.29$ and $1.42$ for two, four and eight
strings. The second qubit, $\Delta=n/2$, gives the same to within about $0.2$. So what
$n^2/k$ decides is which states the logical ones are, and what the
density decides is the coefficient; at density $0.3$ and $k\le80$ it is near one,
below the $\tfrac43$ of Corollary~\ref{cor:universal} and below the range
of Proposition~\ref{prop:rank1}.
On longer rings at that density it keeps falling while the skew settles:
for $[0,2]$ it is $0.93$ and $0.86$ at $k=160$ and $320$, and for the
second qubit $0.80$ and $0.70$, numerically with $q_{\max}=4$.

The skew remains of order $1/k$ throughout, $k\epsilon^2$ lying between
$0.83$ and $1.41$, and the pair $f_1,f_2$ fits the response throughout, with
a coefficient of $f_1$ between $0.1$ and $0.6$ of $\epsilon^2$ for $[0,2]$ at
$k\le80$ that does not vanish in any frame (Appendix~\ref{app:numerics}) and
falls on longer rings at density $0.3$, to $0.03$ and $0.017$ of $\epsilon^2$
at $k=160$ and $320$, numerically.

\paragraph{Where the skew lies.} With the levels of the reference state
heavier than $\epsilon^2$ as reference, between four and ten levels,
most of the skew is outside them at every density, $0.62$ to $0.88$ of it.
In the dilute series the prediction of~\eqref{eq:levels} with these levels
converges on the measured response, $1.074$ to $1.007$ of it for four
strings at $k=80$ to $640$, as it does for two strings; at densities $0.1$ to
$0.3$ it does not, being between $0.74$ and $1.41$ of the measured response,
because the weights of the levels have no gap around $\epsilon^2$ there and
the second-order theory has no small parameter, numerically.

\paragraph{The tripartite part at finite density.} The regularized form of
Definition~\ref{def:regtripartite} needs no choice of reference levels.
At $\eta=1$, $\mathfrak m_\eta/\epsilon^2$ is $0.98$ to $1.00$ in the dilute
series and falls with the density at $k=80$, to $0.65$--$0.74$ at density $0.3$.
The part that is lost is of
one kind: it connects the heavy level of a block of given flux and charge
on $A_2$ with a light level of the same block on $\bar A$, so it leaves
the support on the side of $\bar A$ only, is removed by a small generator
on $A_1\otimes\bar A$, and gives no response at second order. There is no
skew between two distinct levels heavier than $\epsilon^2$ in any row,
since each block of flux and charge has one such level; so
Corollary~\ref{cor:unequal} between reference levels does not operate
here.

In units of the regularized $\mathfrak m_1$ the coefficient stays at
$1.4$--$1.5$ from $k=80$ to $320$: $b_2/\mathfrak m_1=1.42\pm0.05$ over the
nine rows at $k=80$, where $b_2/\epsilon^2$ is $1.20\pm0.18$, and
$1.50\pm0.05$ over the ten rows with $k\ge160$, while $\mathfrak m_1/\epsilon^2$
falls at density $0.3$ to $0.62$ and $0.48$ at $k=320$ for the two qubits.
At $k=40$ and $20$ the ratio $b_2/\mathfrak m_1$ is lower, $1.30\pm0.07$ and $1.13\pm0.08$, numerically.

The dependence on the length is not a correction of fourth order in a
fixed code. With the skew scaled by $s$ and the code made an isometry
again, $b_2/\epsilon_s^2$ at density $0.3$ rises from $0.90$ to $1.05$ at
$k=20$, is constant at $1.05$ to $1.06$ at $k=40$ and falls from $1.02$ to
$0.89$ at $k=80$ as $s$ goes from $1$ to $\tfrac18$, numerically for the
qubit $[0,2]$. As $s\to0$ every level is heavy relative to the skew, and the
limit is that of~\eqref{eq:levels} with all levels as reference, $\tfrac43$
times $\mathfrak m$ of Proposition~\ref{prop:tripartite} plus the part
between unequal levels. So at $k=80$ the fall of the coefficient with the
density is the fall of $\mathfrak m$, with a coefficient near that of
weight moved into new sectors; at $k=20$ and $40$ the coefficient is
already near its value for a vanishing skew, and no quantity of second
order built on a division of the levels into heavy and light accounts
for it.

So for strings at finite density on this lattice cut the logical states are
free strings with and without one pair for $n^2/k$ below a tenth and
distributions over the number of pairs above it, and the coefficient falls
smoothly with the density, from $1.5$ to about one at $0.3$ for $k\le80$ and
below one on longer rings, its fall from $k=80$ to $320$ being the fall of
$\mathfrak m$.

\subsection{The boundary of a region as a set of punctures}\label{sec:punctures}
At rank two the code states are superpositions of spin networks on the
quiver (\S\ref{sec:condensate}), and the results of this section can be
restated in the terms used for the entropy of a surface in loop gravity,
where the area of a surface is carried by the spin-network links that
pierce it, its punctures, and the entropy of a horizon is a count of their
states. The comparison measures the area operator of the code, and the
dependence of the proto-area on the logical state, in those units.
A region of the lattice meets the rest at its boundary nodes, and the
sector label of Lemma~\ref{lem:block} at a node is a charge and a spin
$j$: the node is a puncture of spin $j$ when $j>0$. The area operator is
\begin{equation}
\hA=\sum_{\text{punctures }p}\log(2j_p+1),
\end{equation}
the abelian charges contributing no dimension. This is the entanglement
entropy of a spin network across a surface~\cite{DonnellyLQG}, and the
term $\log(2j+1)$ for each puncture is the number of its magnetic states
in the counting of the states of a surface with
punctures~\cite{ABCK}. The entropy of the region for a state of
the code is the sum of three parts (Lemma~\ref{lem:block}): the area, the
entropy $H(p)$ of the labels, that is, of the configuration of punctures,
and the entanglement within the sectors. For a plaquette (three boundary
nodes), $N=2$ and the maximally mixed code:
\begin{center}\footnotesize\setlength{\tabcolsep}{4pt}
\begin{tabular}{lcccccccc}
\toprule
lattice, strings & $V\langle n\rangle$ & $V\langle\hA\rangle$ & $\langle\hA\rangle/\langle n\rangle$ & $\langle\hA\rangle/\langle a\rangle$ & $P_1/P_{1/2}$ & area & labels & within\\
\midrule
ring $k=16$, $2$ & $6.37$ & $4.58$ & $0.719$ & $0.7981$ & $0.067$ & $0.19$ & $0.58$ & $0.23$\\
ring $k=64$, $2$ & $6.53$ & $4.66$ & $0.713$ & $0.7986$ & $0.051$ & $0.15$ & $0.62$ & $0.24$\\
torus $6\times6$, $2$ & $5.68$ & $4.06$ & $0.714$ & $0.7985$ & $0.054$ & $0.17$ & $0.68$ & $0.15$\\
torus $5\times5$, $3$ & $8.54$ & $6.09$ & $0.713$ & $0.7985$ & $0.051$ & $0.20$ & $0.64$ & $0.16$\\
torus $4\times4$, $3$ & $8.44$ & $6.05$ & $0.717$ & $0.7981$ & $0.061$ & $0.21$ & $0.63$ & $0.15$\\
\bottomrule
\end{tabular}
\end{center}
($V$ the number of sites, $\langle n\rangle$ the mean number of punctures,
$a=\sum_p\sqrt{j_p(j_p+1)}$, $P_j$ the probability of spin $j$ at a
boundary node; the last three columns are the fractions of the entropy of the plaquette.)
The values are numerical. Four things are seen.

First, the strings make a dilute gas of punctures of spin $\tfrac12$.
The punctures come in pairs, a string entering the region and leaving it
(the probability of a single puncture is a tenth of that of a pair or
less),
their number is proportional to the number of strings and inversely to
the volume, $2.8$ per string on the torus and $3.3$ on the ring, and
spin one, two strands at one node, is fifteen to twenty times rarer than
spin $\tfrac12$. The area per puncture is $0.713$ to $0.719$, against
$\log2=0.693$.

Second, the ratio of the area to $a$, the sum of $\sqrt{j(j+1)}$, which in loop
gravity is the ratio of the entropy counted by the magnetic states to the
area of the surface in units of $8\pi\gamma\ell_P^2$~\cite{RovelliSmolin,ABCK}, is $0.798$ in every
case, within $0.3\%$ of the value $\log2/\sqrt{3/4}=0.8004$ for spin
$\tfrac12$ alone, on the ring and on the torus, for two and three strings
and at densities from $0.03$ to $0.19$. This is the ratio that gives the
value $\log2/(\pi\sqrt3)$ of the Immirzi parameter in the counting
of~\cite{ABCK}; later countings include the sum over
configurations and the constraint that the punctures form a
singlet~\cite{DL,ENP}.

Third, the area is the smallest of the three parts of the entropy. The
configuration of the punctures carries $0.6$ to $0.7$ of it and the area
$0.15$ to $0.2$. In the count of the states of a surface the sum over
configurations is part of the count; here it is the entropy of a
distribution that the code fixes.

Fourth, the proto-area. For the complement of the plaquette, from which
the logical system is recovered, the proto-area at the flat logical
spectrum is the entropy of the reference state, and it falls by
$b_2f_2(\lambda)$ as the logical state becomes purer
(\S\ref{sec:ring}, \S\ref{sec:torus}). Since $\epsilon^2$ is inversely
proportional to the volume, as $\langle\hA\rangle$ and $\langle n\rangle$
are, the response is a fixed multiple of the area: with two strings
\begin{equation}
\frac{b_2}{\langle\hA\rangle}=0.45\ \text{(ring)},\quad0.25\ \text{(torus)},
\qquad
\frac{b_2}{\langle n\rangle}=0.32,\quad0.18 ,
\end{equation}
from $kb_2=2.08$ and $kmb_2=1.02$. The dependence of
the proto-area on the logical state is thus of the order of a third of
$f_2$ for each puncture, the same order as the $\log2$ that the puncture
contributes to the area: with two strings the logical state, the choice
of diagram, is not a small part of the state of the region.

With $n$
strings at low density the area grows as $n$ while the response does not
($Vb_2$ falls from $1.02$ to $0.57$ in the model of
\S\ref{sec:gas}), so that
\begin{equation}
\frac{b_2}{\langle\hA\rangle}\approx\frac{0.27}{n}
\end{equation}
on the torus for many strings: the dependence of the proto-area of a
surface on one logical qubit is a correction of relative order one over
the number of strings, that is, over the number of punctures on a surface
of fixed size. In the model of \S\ref{sec:gas} this is exact at first
order in the density. There a string touches the triangle with two
punctures of spin $\tfrac12$ with probability $\tfrac3{2V}$, so that
$\langle n\rangle=3n/V$ and $\langle\hA\rangle=3\log2\,n/V$, the area of
a puncture being $\log2$, and by~\eqref{eq:gasclosed}
\begin{equation}\label{eq:kappa}
\varrho(n)=\frac{b_2}{\langle\hA\rangle}
=\frac{1}{3\log2\;n}\Big[1.6565\,\frac w4+\frac16\Big(3\big(\sqrt n-\sqrt{n-c}\big)^2+\big(\sqrt n-\sqrt{n-2}\big)^2\Big)\Big]
\ \longrightarrow\ \frac{0.273}{n},
\end{equation}
with $n\varrho=0.33$, $0.31$, $0.29$, $0.28$ at $n=3,4,8,16$. The
numerator is the probability that the bound pair, which is where the two
logical states differ, is at the region in a sector that the outside does
not see, times a coefficient; it does not grow with the number of
punctures, and the area does.

The same model says what would make the ratio stay finite. The
amplitudes $\sqrt n$ and $\sqrt{n-c}$ are those of bosons: when the
region already holds an object in a given sector with appreciable
probability, a logical state that differs by one more of them changes
the amplitude by a relative $1/(2n)$ only, and the skew is a Hermitian
one within a level, of the kind of~\cite{CCKLP}. If the logical system
is the number $m$ of bound pairs, with $d$ values around $\bar m$, the
sectors reached by a pair become levels of weight $\bar mw/V$, the skew
is $(\sqrt m-\langle\sqrt m\rangle)/\sqrt{\bar m}$ on them, and by
Corollary~\ref{cor:universal}
\begin{equation}\label{eq:kappam}
Vb_2\simeq\frac{d^2}{d^2-1}\,\frac{w\,\Var(m)}{4\,\bar m},
\end{equation}
where the variance is over the $d$ values, for $\Var(m)\ll\bar m^2$.
For two neighbouring values this is $w/(12\bar m)$, smaller again by
$1/\bar m$. It is of the order of $\bar m$, and the ratio to the area of
order one, only when the spread of $m$ is of the order of $\bar m$
itself, which is outside the expansion: the proto-area of a surface with
many punctures depends appreciably on the logical state only if the
logical system grows with the number of punctures.

For the qubit of $m$
and $m+1$ pairs the model gives, sector by sector as
in~\eqref{eq:gasclosed},
\begin{multline}\label{eq:pairs}
V\epsilon^2=\tfrac14\Big[\tfrac32\big(\sqrt{n-cm}-\sqrt{n-c(m+1)}\big)^2\\
+\tfrac12\big(\sqrt{n-2m}-\sqrt{n-2m-2}\big)^2+w\big(\sqrt{m+1}-\sqrt m\big)^2\Big],
\end{multline}
and $b_2=\tfrac43\epsilon^2$ for $m\ge1$. The model, analysed as the other
codes are, reproduces~\eqref{eq:pairs}, numerically, with
$b_2/\epsilon^2=1.646$ at $m=0$. So one pair among none is a map into new
sectors, and one pair more among several is the mechanism of~\cite{CCKLP}
exactly, with a skew five to thirty times smaller. This is a statement about
the model.

\paragraph{At finite density.} The transfer matrix of \S\ref{sec:density}
gives the same quantities for up to $24$ strings, for the qubit $[0,2]$ on
the longest ring available at each density from $0.006$ to $0.3$.
The punctures remain mostly of spin $\tfrac12$: spin one rises from $2$ to
$9\%$ of spin $\tfrac12$ at density $0.3$, and the ratio
$\langle\hA\rangle/\langle a\rangle$ falls from $0.7995$ to $0.7965$, against
$0.8004$ for spin $\tfrac12$ alone, numerically.

The ratio of the response to the area
keeps the form of~\eqref{eq:kappa}: for four strings or more
$n\,b_2/\langle\hA\rangle=0.50\pm0.06$ over the $28$ rows with
both qubits, at densities from $0.006$ to $0.3$ ($0.35$ to $0.62$, with no
trend in the density). So $\varrho\approx0.50/n$ on the ring at finite
density, against $0.27/n$ for the triangle of the torus in the model,
although $b_2/\epsilon^2$ falls from $1.5$ to about one over the same
range: the fall of the coefficient is offset by the rise of $k\epsilon^2$
and the fall of the area per string. The dependence of the proto-area of
the surface on one logical qubit remains a correction of relative order
one over the number of punctures.

Near the maximally mixed logical state the response is linear in the
logical entropy, by~\eqref{eq:f12flat} and~\eqref{eq:rank1flat}:
\begin{equation}
S_{PA}(\lambda)-S_{PA}(\tfrac1d)\simeq-\Big[\tfrac23\,\tfrac{d^2}{d^2-1}\,\epsilon^2_{\rm in}+\tfrac{d^2}{d^2-1}\,\epsilon^2_{\rm out}\Big]\big(\log d-S(\lambda)\big),
\end{equation}
with $\epsilon^2_{\rm in}$ and $\epsilon^2_{\rm out}$ the parts of
$\mathfrak m$ within the eigenspaces of the reference state and outside
its support (the latter for a single map). In this range the bracket divided by $\langle\hA\rangle$ is
the change of the proto-area per unit area and per unit of logical
entropy. For purer logical states the response grows beyond this, without
bound as an eigenvalue vanishes, through the terms of~\eqref{eq:f12ent}
in $\tr\log\rho$ and in the squared trace of the resolvent, and through
$S-\sum_j\log\lambda_j$ in~\eqref{eq:rank1}. These have the form of the
logarithm of a determinant and of a double trace, as corrections of one
loop do.

These statements are an analogy and a dictionary, not a derivation of an
entropy of horizons. The surface is the boundary of a region of a
lattice of the gauge theory, the punctures are flux of the colour group
and not of a gravitational connection, the distribution of spins is that
of a code of protected operators and not a microcanonical ensemble, and
no area spectrum $\sqrt{j(j+1)}$ is derived here: it enters only in the
ratio quoted. What the comparison shows is that the area operator of
\S\ref{sec:quiver}, evaluated on the lattice codes, is the puncture
count of loop gravity for a gas of spins $\tfrac12$, and that the
quantity of~\cite{CCKLP} adds to it a dependence on the logical state
which is of order one for each puncture at two strings and is diluted as
their number grows.

\section{Scaling of $n$ and of the penalty $\beta$}\label{sec:scaling}
The computations so far are at a few quanta and small rank, while
holography concerns large $N$. This section places each of them in a
regime of the occupation $n$ relative to $N$, and fixes the scale of the
penalty $\beta$ of $\Lambda_\beta$ (\S\ref{sec:magic}) so that its values
can be compared across quivers, ranks and occupations.
\paragraph{Occupation $n$.} The computations distinguish three regimes.
(i) $n$ fixed: $\hA=2n\log N+\hA_0+\hA_1/N$, with $O(1)$ fluctuation from
$\hA_0$ for $n\ge3$ and $O(1/N^2)$ from $\hA_1$; this is the supergravity
regime of a few quanta. (ii) $n\sim N$: the expansion of
Proposition~\ref{prop:thooft} fails and row-length constraints matter
(conifold, $n=3$, $N=3$: $\Var(\hA)=3.26$). (iii) $n\sim N^2$: area and
variance are $O(N^2)$; this is the only regime with holographic scaling.
The response of the proto-area is computed in regime
(i), where the skew is of order $n/N^3$ for a block of colour indices
and the inverse length for a ring, and on the ring at rank two for a
finite density of strings (\S\ref{sec:density}); in regime (iii) we have the area and its
response (\S\ref{sec:arearesp}, \S\ref{sec:colour}), a measure of how
well a block of colour indices tells two diagrams apart
\eqref{eq:blockchi}, and the proto-area for a block of one colour only (Proposition~\ref{prop:corner}, \eqref{eq:cornerskew}).
For this reason $n$ is kept in the datum and the code is defined as a graded
family, while the primary object is the grand-canonical ensemble, in which
a single parameter replaces the choice of $n$. In the light of
\S\ref{sec:direct} the intrinsic parameter is the fugacity $\fq$ per quantum,
conjugate to $n$ and held fixed as $N\to\infty$. For the Colour model the
corresponding choice is the Casimir weight $e^{-tC_2}$ with $t=\lambda/N$;
fixed $n$ is then the strong-coupling expansion and the geometric regime is
$\lambda$ below the transition.

\paragraph{Penalty $\beta$.} The natural scale is the inverse area variance:
$\beta\propto N^2$ at level two, $O(1)$ for fixed $n\ge3$, and
$\propto1/N^2$ in the geometric regime, where it matches the gravitational
expectation that area is resolved at the scale of its fluctuation.
We therefore standardize, setting $\beta=b/\Var_{\rm ref}(\hA)$ with the
variance taken in the Choi state, so that $b$ is dimensionless and
comparable across $(Q,N,n)$; in the $\dP_0$ data the kink of $\Lambda_\beta$
then sits at $b\approx1$ for each $N$ (\S\ref{sec:lambdabeta}). For networks $\Lambda_\beta$
is not extensive while the variance is; the definition of \S\ref{sec:plan} accordingly carries
the capacity, with its decomposition, as the extensive invariant and
$\Lambda_b$ as an intensive one.

\section{Fayet--Iliopoulos parameters and wall crossing}\label{sec:fi}
This section and the next ask how a code changes when the theory moves in
its space of parameters. A Fayet--Iliopoulos (FI) parameter is a constant
added to the D-term of the $U(1)$ factor at a node; it decides which
representations of the quiver are stable, and its space is divided by
walls across which the moduli space changes~\cite{GLR}, for the conifold by a flop,
and across which BPS states decay~\cite{DGR}.
In the code it selects a charge sector of the Gauss law. The spectrum of
the area operator does not change across a wall (Lemma~\ref{lem:fi}); the
code dimension has a kink there, and the area operator leaks least out of
the code on the wall.
\subsection{FI parameters in the code}
With $U(N)$ nodes each node has a $U(1)$ factor and admits a
Fayet--Iliopoulos parameter $\zeta_v$, with $\sum_v\zeta_v=0$. In the
holomorphic quantization used here $\zeta$ is an integer and replaces
invariants by semi-invariants: states transform under $U(N)_v$ by the character
$\det^{\zeta_v}$, as in King's $\theta$-stability~\cite{King,ReinekeModuli}. Equivalently, the Gauss law
at node $v$ fixes
\begin{equation}
\#\{\text{outgoing quanta}\}-\#\{\text{incoming quanta}\}=N\zeta_v .
\end{equation}
Thus $\zeta$ labels the baryonic sectors, which were excluded at $\zeta=0$.
Definitions~\ref{def:quiver} and~\ref{def:homological} are unchanged otherwise.

\begin{lemma}\label{lem:fi}
At a boundary node with $\zeta_v\ge0$, the sector labels on the two sides of the
cut are related by $\alpha=\alpha'+(\zeta_v^N)$, the diagram $\alpha'$ with
$\zeta_v$ columns of height $N$ adjoined. Since
$\dim S_{\alpha}(\C^N)=\dim S_{\alpha'}(\C^N)$, Lemma~\ref{lem:block} holds with
the same area eigenvalues as at $\zeta=0$ for the mesonic part $\alpha'$.
\end{lemma}
\begin{proof}
$S_\alpha(V)\otimes S_{\alpha'}(V)^*$ contains $\det^{\zeta}$ exactly when
$\alpha=\alpha'+(\zeta^N)$, with multiplicity one.
\end{proof}
So crossing a wall cannot change the spectrum of the area operator at fixed
mesonic level. It changes the code space, the weights of the area sectors, and
the reduced states.

\subsection{Abelian case}
For $N=1$ the conifold has $W=0$ and the code at occupations $(n_A,n_B)$ has
dimension $(n_A+1)(n_B+1)$. With mesonic level $n=\min(n_A,n_B)$ and
$\zeta=n_A-n_B$,
\begin{equation}
\dim\cC(\zeta)_n=(n+1)(n+|\zeta|+1),
\end{equation}
which is not a polynomial in $\zeta$: the kink at $\zeta=0$ is the flop wall
between the two small resolutions. For $\dP_0$ at $N=1$ the code dimension is
$\binom{n_X+n_Y+n_Z+2}{2}$ and depends only on the total occupation; there is
no kink, in accordance with the fact that all chambers give the same crepant
resolution.

\subsection{Conifold, $N=2$: an F-term example}
\begin{figure}[t]
\centering
\includegraphics[width=0.86\textwidth]{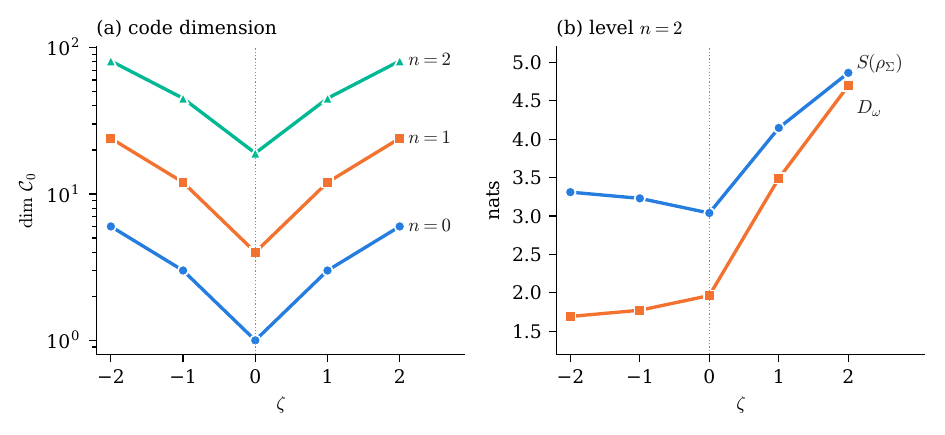}
\caption{The conifold code at $N=2$ against the Fayet--Iliopoulos parameter
$\zeta$; the flop wall is at $\zeta=0$. (a) Dimension of the code at mesonic
levels $n=0,1,2$, on a logarithmic scale: symmetric, with a kink at the wall.
(b) Entropy of the $A$ arrows and relative entropy of non-Gaussianity at
$n=2$ for the maximally mixed code state: continuous across the wall and not
symmetric, since the cut is the $A$ arrows and they carry the baryonic excess
only for $\zeta>0$.}
\label{fig:wall}
\end{figure}

Occupations are $(n_A,n_B)=(n+2\zeta,n)$ for $\zeta\ge0$ and $(n,n+2|\zeta|)$ for
$\zeta<0$. All quantities refer to the $A$ arrows and the maximally mixed code
state; occupations are definite, so relative and ordinary capacity coincide.
The table gives mesonic level $n=2$; figure~\ref{fig:wall} shows the
dimensions and entropies against $\zeta$.
\begin{center}
\begin{tabular}{crrrrr}
\toprule
$\zeta$ & $-2$ & $-1$ & $0$ & $1$ & $2$\\
\midrule
$\dim\cH^G$ & 96 & 51 & 20 & 51 & 96\\
$\dim\cC_0$ & 81 & 45 & 19 & 45 & 81\\
$\langle\hA\rangle$ & 1.370 & 1.282 & 1.099 & 1.282 & 1.370\\
$\Var(\hA)$ & 1.044 & 1.093 & 1.143 & 1.093 & 1.044\\
weight of symmetric sector & 0.586 & 0.550 & 0.474 & 0.550 & 0.586\\
type functional $\Theta_\Sigma$ & 0.534 & 0.598 & 0.747 & 0.598 & 0.534\\
defect (leakage of $\hA$) & 0.108 & 0.060 & 0 & 0.060 & 0.108\\
\midrule
$C=C_\omega$ & 0.680 & 0.877 & 1.304 & 1.280 & 1.223\\
\bottomrule
\end{tabular}
\end{center}

At level $n=1$ the code dimensions are $24,12,4,12,24$ and the code is
area-definite for every $\zeta$; at $n=0$ they are $6,3,1,3,6$ (the dibaryons).
At $n=3$, writing $\dim\cH^G\to\dim\cC_0$: $\zeta=0$ gives $60\to52$ with $\Var(\hA)=0.404$ and defect $0.009$;
$\zeta=\pm1$ gives $144\to112$ with $\Var(\hA)=0.432$ and defect $0.026$.
The defect is the mean squared norm of the component of $\hA\psi$ outside the
code.
The computation is described in Appendix~\ref{app:m-impl}; the column
$\zeta=0$ reproduces the polynomial implementation. The dimensions of $\cH^G$
and $\cC_0$ in this section are exact, with ranks certified as described in
Appendix~\ref{app:m-impl}.

\paragraph{Even quantities.} The code dimension, the distribution of the area
operator and the defect depend on $|\zeta|$, by the exchange $A\leftrightarrow B$.
The dimension is not a polynomial in $\zeta$; the values at $n=2$ are consistent
with $5\zeta^2+21|\zeta|+19$, which also gives the value $127$ found at
$|\zeta|=3$. The kink at $\zeta=0$ is the flop wall.

\paragraph{The area operator is closest to logical at the wall.} The defect
vanishes at $\zeta=0$ for $n=2$, for every $N$
(Proposition~\ref{prop:flopwall}), and grows with $|\zeta|$; that it is
nonzero at $|\zeta|=1,2$ and at $n=3$ is exact for $N=2$. Turning on the FI
parameter makes the F-terms mix area sectors.
\begin{proposition}[area operator at the flop wall]\label{prop:flopwall} %
For the conifold with gauge group $U(N)\times U(N)$, $N\ge2$, at $\zeta=0$ and
level two, $\cC_0$ is the orthogonal complement of $W$ in the
$20$-dimensional space of invariants, and $\hA$ maps $\cC_0$ to itself. The
maximally mixed code state has weight $\frac9{19}$ on each of the two sectors in
which both nodes carry $\Sym^2$ or both carry $\Lambda^2$, and
$\frac1{38}$ on each of the two mixed sectors.
\end{proposition}
\begin{proof}
The F-term ideal is $G$-stable, so its invariant part is the average over
$G$ of its elements. At occupations $(2,2)$ these are combinations of an
arrow entry times an entry of an F-term, whose averages are spanned by
$\tr(A_m\,\partial W/\partial A_i)$ and $\tr(B_m\,\partial W/\partial B_k)$.
Each is the derivative of $W$ along a generator of the flavour group: zero
for $m\ne i$, since $W$ is a flavour singlet, and $W$ for $m=i$, since every
term of $W$ has one quantum of each of $A_1,A_2,B_1,B_2$. So the ideal meets
the invariants in the line of $W$, which is nonzero for $N\ge2$. With $U$ the
colour bifundamental, the quadratic polynomials in the $A$ arrows are
$\Sym^2U\otimes\Sym^2\C^2\oplus\Lambda^2U\otimes\Lambda^2\C^2$,
and $W$, a singlet of the flavour $SU(2)$ of $A$, lies in the second summand.
There the colour group acts by
$\Lambda^2U=\Sym^2\otimes\Lambda^2\oplus\Lambda^2\otimes\Sym^2$,
on which $\hA=\log\frac{N^2(N^2-1)}4$. So $W$ is an eigenvector of $\hA$, which
is self-adjoint and commutes with $G$, and $\hA$ preserves
$\cH^G\ominus\C W=\cC_0$. In the four sectors the invariants have dimensions
$9$, $9$, $1$, $1$: flavour $\Sym^2\C^2\otimes\Sym^2\C^2$ in the
two pure sectors and $\Lambda^2\C^2\otimes\Lambda^2\C^2$ in the mixed ones. The
code contains the pure ones, and $W$ lies in the sum of the mixed ones. The
transposition of every arrow together with the exchange of the two nodes
preserves the quiver, the Fock form and the ideal ($W\mapsto-W$), and exchanges
the two mixed sectors, so the two components of $W$ have equal norm and the
code vector orthogonal to $W$ in their sum has weight $\frac12$ in each.
\end{proof}
\noindent The proposition is also checked in exact arithmetic at $N=2,3,4$.

\paragraph{Quantities that are not even.} Entropy, capacity and the relative entropy of
non-Gaussianity of the $A$ arrows are not symmetric. The side carrying the
baryonic excess is hotter: the matched fugacity is
$\fq_A=n_A/(2N^2+n_A)$, equal to $1/5,1/3,3/7$ for $\zeta=0,1,2$, and $D_\omega$
grows from $1.97$ to $4.70$. Across the wall the excess moves to the other side.
The capacity is largest at the wall.

\paragraph{Type functional.} The type functional of \S\ref{sec:type} is
even in $\zeta$, like the area distribution, but it is a maximum at the wall
at $n=2$, where the exact weights $\tfrac9{19},\tfrac9{19},\tfrac1{38},\tfrac1{38}$
of the sectors of dimension $1$, $9$, $3$, $3$ give $\Theta_\Sigma=\log\tfrac{19}9$,
and a minimum at $n=3$, where it rises from $0.425$ at $\zeta=0$ to $0.546$ at
$|\zeta|=1$. What is monotonic in $|\zeta|$ in both cases is the mean area, which is
smallest on the wall, $1.099$ at $n=2$ and $1.840$ at $n=3$, so that moving
away from the wall in either direction increases the area of the cut; at
$n=0$ and $n=1$ the code lies in a single sector for every $\zeta$ and
$\Theta_\Sigma=0$.

\paragraph{Origin of the symmetry.} Gauge invariance
forces the colour representation of the $A$ quanta to be the dual of that of
the $B$ quanta, so for $\zeta>0$ the sector labels are those of the $n$
quanta of $B$ tensored with $\det^{\zeta}$ at each node: the Fayet--Iliopoulos
parameter shifts the labels by a power of the determinant and does not change
the dimensions $d_\alpha$. For the rank vector $(1,2)$ of \S\ref{sec:vector}
the comparison is empty: off the wall the code is spanned by powers of the
baryon, and on the wall at $(n_A,n_B)=(2,2)$ the nine states lie in one
sector, the antisymmetric sector being removed by the F-term.

\paragraph{Scope.} The parameter varied here is the GIT stability parameter at
fixed rank vector $(N,N)$, so this is wall crossing in the sense of variation of
GIT. General rank vectors, Bridgeland stability and BPS indices are taken up in
\S\ref{sec:vector}. The computations at $\zeta\neq0$ are in degree zero.

\section{Rank vectors, BPS indices and Bridgeland stability}\label{sec:vector}
A rank vector with unequal entries describes a bound state of fractional
branes, $d_v$ of the kind of the node $v$. At a rank vector and an FI
parameter the code is a space of sections on the moduli space of stable
representations (Proposition~\ref{prop:king}), and the BPS index, the
signed count of supersymmetric bound states, is computed from the
cohomology of the same space. The question for codes is whether the code
counts these states and what the area operator does on them: for Kronecker
quivers the code is the space of BPS states and the area operator is
diagonal on it.
\subsection{Codes for a rank vector}
Replace the common rank $N$ by a rank vector $d=(d_v)_{v\in Q_0}$, with
gauge group $G_d=\prod_vU(d_v)$ acting on
$\mathrm{Rep}(Q,d)=\bigoplus_a\mathrm{Hom}(\C^{d_{s(a)}},\C^{d_{t(a)}})$.
Definitions~\ref{def:quiver} and~\ref{def:homological} and
Lemmas~\ref{lem:fterm},~\ref{lem:block},~\ref{lem:fi} hold verbatim, with FI
parameter $\zeta\in\Z^{Q_0}$, $\zeta\cdot d=0$, and area operator
$\sum_v\log\dim S_{\alpha_v}(\C^{d_v})$. We write $\cC(d,\zeta)$ for the
degree-zero code of semi-invariants of weight $\zeta$.

\begin{proposition}[King~\cite{King}]\label{prop:king}
$\bigoplus_{k\ge0}\cC(d,k\zeta)$ is the ring of semi-invariants of the
quotient $\C[\mathrm{Rep}(Q,d)]/I_W$, and its $\mathrm{Proj}$ is the moduli space
$M_\zeta(d)$ of $\zeta$-semistable representations of the Jacobian algebra.
The level-$k$ code is the space of sections of the $k$-th power of the
polarization.
\end{proposition}
\begin{proof}
Lemma~\ref{lem:fterm} identifies $\cC(d,k\zeta)$ with the semi-invariants of
weight $k\zeta$ in the quotient ring; the rest is King's construction.
\end{proof}

\subsection{Bridgeland stability on the standard heart}
Stability conditions in the sense of~\cite{Bridgeland} are used here only on the standard heart,
to place the FI parameter of \S\ref{sec:fi} among them and to connect wall
crossing with the Seiberg duality of \S\ref{sec:seiberg}.
On the heart of finite-dimensional modules over the Jacobian algebra, a
stability condition is a central charge $Z(e)=\sum_vz_ve_v$ with
$\operatorname{Im}z_v>0$. A module of class $d$ is $Z$-stable if and only if
it is $\theta_Z$-stable in King's sense, where
\begin{equation}
\theta_Z(e)=-\operatorname{Im}\frac{Z(e)}{Z(d)},\qquad\theta_Z(d)=0 ,
\end{equation}
and stability requires $\theta_Z(e)>0$ on proper submodules. The integer FI
parameter of \S\ref{sec:fi} lies on the ray of $\theta_Z$ (up to the sign
convention for characters). Walls of marginal stability for $d=d_1+d_2$ are the
loci where $Z(d_1)$ and $Z(d_2)$ are parallel. For a two-node quiver and fixed
$d$ there is a single wall, $\zeta=0$, at which the phases of the two simple
modules coincide. Stability conditions outside this heart are reached by
tilting, which is Seiberg duality (mutation) of the quiver.

\subsection{BPS indices}
The BPS index $\Omega(d;\zeta)$ counts, with signs, the supersymmetric bound
states of charge $d$ at the stability parameter $\zeta$. It is the (signed) Euler characteristic of the
cohomology of $M_\zeta(d)$, with vanishing-cycle coefficients when $W\neq0$. It
jumps across walls; in the primitive case
$\Delta\Omega(d_1+d_2)=(-1)^{\langle d_1,d_2\rangle-1}|\langle d_1,d_2\rangle|\,\Omega(d_1)\Omega(d_2)$,
and the states gained are $V_j\otimes\cH(d_1)\otimes\cH(d_2)$ with
$2j+1=|\langle d_1,d_2\rangle|$. The index is a property of the cohomology of
$M_\zeta(d)$, whereas the code is a space of sections on it; the two are related
by localization, and coincide in dimension in the cases below.

\begin{proposition}[Kronecker quiver]\label{prop:kronecker}
Let $Q=K_m$ have two nodes and $m$ arrows $1\to2$, $W=0$, $d=(1,k)$ with
$k\le m$. On the side of the wall where stable representations exist,
$M_\zeta(d)=\mathrm{Gr}(k,m)$ and the level-one code is
\begin{equation}
\cC_1(d)=\Lambda^k\C^m,\qquad\dim\cC_1=\binom mk=\chi(\mathrm{Gr}(k,m))=|\Omega(d)| ,
\end{equation}
spanned by the Pl\"ucker coordinates $p_I$. This is the halo Fock space~\cite{Denef,DenefMoore}: $k$
fermionic constituents of class $(0,1)$, each in the spin-$\tfrac{m-1}2$
multiplet $\C^m$. The level-$n$ code is $H^0(\mathrm{Gr}(k,m),\mathcal O(n))$.
On the other side of the wall the code is zero.
\end{proposition}
\begin{proof}
First fundamental theorem of invariant theory for $SL(k)$; on the other side
the required character has no semi-invariants because there are no arrows
$2\to1$.
\end{proof}
The implementation reproduces these dimensions with exact ranks.

\begin{proposition}[area operator on BPS states]\label{prop:bpsarea}
In the setting of Proposition~\ref{prop:kronecker}, let $\Sigma\subset\{1,\dots,m\}$
be the arrows on one side of a cut. Then
\begin{equation}
\hA\,p_I=\log\binom{k}{|I\cap\Sigma|}\,p_I .
\end{equation}
\end{proposition}
\begin{proof}
In $p_I$ the $r=|I\cap\Sigma|$ quanta on the $\Sigma$ side lie in $\Lambda^r\C^k$ and
the others in $\Lambda^{k-r}\C^k$, paired to the determinant; apply
Lemmas~\ref{lem:block} and~\ref{lem:fi}.
\end{proof}
So the BPS states are area eigenstates and the area operator is exactly logical
on the halo Fock space; its value counts how the constituents' arrows are
distributed across the cut. For $m=4$, $k=2$, $|\Sigma|=2$ the eigenvalues are $0$
(twice) and $\log2$ (four times), with variance $0.107$ in the maximally mixed
state.

The Pl\"ucker quantization of a Grassmannian also appears as a physical space
in~\cite{QuiverModuli}, where $\Lambda^2\C^6$ on $\mathrm{Gr}(2,6)$ arises from
a two-node chain of bundles on $\mathbb P^1$ and is decomposed under two
different noise algebras. The space is the same as $\cC_1$ for $K_6$ with
$d=(1,2)$. The differences are that here it arises from King stability at a
rank vector and vanishes across the wall, that it is identified with the halo
Fock space, and that the structure placed on it is the area operator of
Proposition~\ref{prop:bpsarea} rather than a noise algebra.

\subsection{Conifold with rank vector $(1,2)$}
Here the F-terms act decisively: away from the wall they remove every state with a meson.
Write $a_i\in\C^2$ for $A_i$ and
$b_k\in(\C^2)^*$ for $B_k$, $x_{ki}=b_ka_i$ for the mesons, and
$\beta_A=\det(a_1,a_2)$, $\beta_B=\det(b_1,b_2)$ for the baryons.
\begin{proposition}[conifold, $d=(1,2)$]\label{prop:conifold12} %
For $b\ge1$ the code at occupations $(n+2b,n)$ is spanned by $\beta_A^b$ if
$n=0$ and is zero if $n\ge1$, and likewise at $(n,n+2b)$ with $\beta_B^b$. On
the wall, at $(n,n)$, the invariants are the polynomials of degree $n$ in the
four $x_{ki}$, and $\cC_0$ is the orthogonal complement of
$\det x\cdot\C[x]_{n-2}$, of dimension $(n+1)^2$. The same holds for
$d=(2,1)$.
\end{proposition}
\begin{proof}
By the first fundamental theorem for $SL(2)$ the semi-invariants are spanned
by the monomials $\beta_A^p\beta_B^qx^\mu$, at occupations
$(2p+|\mu|,2q+|\mu|)$, and $\beta_A\beta_B=\det x$. With a node of rank one,
$\tr(A_iB_kA_jB_l)=x_{kj}x_{li}$, so $W=-2\det x$ and the F-terms are
$\partial W/\partial b_k\propto\sum_i\mathrm{cof}(x)_{ki}\,a_i$ and
$\partial W/\partial a_i\propto\sum_k\mathrm{cof}(x)_{ki}\,b_k$. Pairing
$\partial W/\partial b_k$ with $b_k$ gives $\pm\det x$, and its determinant
with $a_j$ gives $\pm x_{k'j}\beta_A$ ($k'\ne k$); the same with $a$ and $b$
exchanged. So $\det x$ and every $x_{ki}\beta_A$ and $x_{ki}\beta_B$ lie in the
ideal. At $(n+2b,n)$ the monomials have $p=q+b\ge1$. For $n=0$ the only one is
$\beta_A^b$, and every element of the ideal contains a $B$ quantum, since
every F-term does. For $n\ge1$ every monomial contains $\beta_A\beta_B$ or
$\beta_Ax_{ki}$ and lies in the ideal. On the wall $p=q$, the invariants are
$\C[x]_n$ (the $x_{ki}$ are algebraically independent, since every $2\times2$
matrix is a product of two), and the ideal contains $\det x\cdot\C[x]_{n-2}$.
Conversely the F-terms vanish at $a_2=\lambda a_1$, $b_2=\nu b_1$, where $x$
runs over a dense set of the matrices of rank one; so every invariant of the
ideal vanishes where $\det x=0$ and is divisible by $\det x$, which is
irreducible. Hence $\dim\cC_0=\binom{n+3}3-\binom{n+1}3=(n+1)^2$. For
$d=(2,1)$ exchange vectors and covectors.
\end{proof}
Off the wall the semi-invariant ring is that of a reduced point:
$M_\zeta(1,2)$ is a point and $|\Omega(1,2)|=1$ on both sides, the value quoted
in the literature for the D2--D0 bound states of the resolved conifold,
$\Omega(\pm\beta+n\,\delta)=1$~\cite[eq.~(5.5)]{JafferisMoore}. On the
wall the code has dimension $(n+1)^2$ at mesonic level $n$: it is the code of
the class $(1,1)$, the functions on the conifold, with the simple module of
class $(0,1)$ decoupled. Crossing the wall therefore collapses an infinite
tower to a single state per baryon level. For $d=(1,1)$ the code has dimension
$(n+1)(n+|\zeta|+1)$ (\S\ref{sec:fi}), $M_\zeta$ is the resolved conifold with
two torus-fixed points, and the index is $-2$ up to sign conventions.
The dimensions in this section were computed with the occupation-number
implementation for general $(d_1,d_2)$ and arrow numbers, and those quoted
are certified as described in Appendix~\ref{app:m-impl}.

\section{Seiberg duality and mutation}\label{sec:seiberg}
Seiberg duality gives two descriptions of one theory with different
elementary fields. For codes it asks whether two encodings of the same
logical space are equivalent: which of the code, the area operator and the
correctable errors depend on the description. The code is preserved (in
the stable range by Theorem~\ref{thm:stable}, given a hypothesis); the area
operator and the weight of errors (\S\ref{sec:dualweight}) are not.

\paragraph{Seiberg duality and mutation.}\label{sec:bgseiberg}
Seiberg duality~\cite{SeibergDuality} relates two gauge theories with
different gauge groups and field content that flow to the same theory at
long distance. Applied at a node $k$ of a quiver it replaces the rank by
$d_k'=\sum_{a:\,t(a)=k}d_{s(a)}-d_k$, reverses the arrows that meet it, adds for each pair of an
incoming and an outgoing arrow a meson, which is their product in the
original variables and an elementary field in the new ones, and adds cubic
terms to the superpotential, after which massive fields are removed. The
toric phases of a singularity are related in this way~\cite{FHH,BeasleyPlesser,FHHU}.
Mathematically the operation is the mutation of a quiver with
potential~\cite{DWZ}, and it induces an equivalence of the derived
categories, of representations of the quivers~\cite{BerensteinDouglas} and of the
associated Ginzburg algebras~\cite{KY}. The two theories
have the same chiral ring, but not the same elementary fields, and the
weight of an error depends on which fields are elementary.

\subsection{Kronecker quivers: the code is preserved, the area operator is not}
For $K_m$ with $d=(1,k)$, mutation at the second node is the reflection
$k\mapsto m-k$, the duality $\mathrm{Gr}(k,m)\cong\mathrm{Gr}(m-k,m)$.
\begin{proposition}\label{prop:reflection}
(i) The level-$n$ codes of $d=(1,k)$ and $d=(1,m-k)$ are dual to each other as
representations of the flavour group $GL(m)$, up to a power of the determinant;
the dualization corresponds to the reversal of the arrows under mutation. At
level one the isomorphism is the Hodge map $p_I\mapsto\pm p_{I^c}$,
$\Lambda^k\C^m\cong(\Lambda^{m-k}\C^m)^*\otimes\det$.
(ii) For a cut with arrow set $\Sigma$, the area operators in the two descriptions
have eigenvalues $\log\binom{k}{|I\cap\Sigma|}$ and
$\log\binom{m-k}{|\Sigma|-|I\cap\Sigma|}$ on corresponding states, and are different
operators in general.
\end{proposition}
\begin{proof}
(i) Both are $H^0(\mathcal O(n))$ on the same variety, described once as
$\mathrm{Gr}(k,\C^m)$ and once as $\mathrm{Gr}(m-k,(\C^m)^*)$. (ii)
Proposition~\ref{prop:bpsarea} in each description, with
$|I^c\cap\Sigma|=|\Sigma|-|I\cap\Sigma|$.
\end{proof}
For example, with $m=4$ and $|\Sigma|=1$: for $k=1$ the gauge group is abelian and
the area operator vanishes, while for $k=3$ it has eigenvalues $0$ (once) and
$\log3$ (three times) on the same four-dimensional code. The code dimensions
agree, numerically, for $m=4$ at levels one and two and for $m=5$ at level one.
A related observation is made in~\cite{QuiverModuli}: on a fixed space
$\Lambda^2\C^6$ the protected dimensions depend on which noise algebra is
chosen. In both cases the vector space alone does not determine the code
structure; here the additional datum is the colour group of the duality frame.

\subsection{Conifold: rank vectors related by mutation}
For the conifold each node has two incoming multiplets, so
$d_k'=2d_j-d_k$. The class $(N,N)$ is self-dual, while
$(1,2)\mapsto(3,2)$ at the first node and $(1,2)\mapsto(1,0)$ at the second.
Off the wall we find:
\begin{center}
\begin{tabular}{lccc}
\toprule
$d$ & baryon level one & baryon level two & one meson added\\
\midrule
$(1,2)$ & $1\to1$ & $1\to1$ & $4\to0$\\
$(3,2)$ & $1\to1$ & $1\to1$ & $12\to0$\\
$(2,3)$ & $1\to1$ & & \\
\bottomrule
\end{tabular}
\end{center}
(entries are $\dim\cH^G\to\dim\cC_0$); the baryon levels were checked on both
sides of the wall. All three classes give a reduced point, as does the trivial
class $(1,0)$. On the wall the classes differ: at mesonic levels one and two,
$(1,2)$ has dimensions $4,9$, the code of $(1,1)$, and $(3,2)$ has $4,19$, the
code of $(2,2)$, as expected from the polystable decompositions
$(1,1)\oplus(0,1)$ and $(2,2)\oplus(1,0)$.

\subsection{Toric phases of $\mathbb P^1\times\mathbb P^1$ at $N=1$}
The two toric phases of $\mathbb P^1\times\mathbb P^1$ are the simplest dual
pair in which mesons remain as elementary fields, and they are the test
case for the rest of this section.
Phase I has arrows $A_i,B_k,C_i,D_k$ around a square and
$W=\varepsilon^{ij}\varepsilon^{kl}A_iB_kC_jD_l$. Dualizing the fourth node (node $3$) gives
phase II, with mesons $M_{jl}=C_jD_l$, dual quarks $d_k,c_i$ and
$W=\varepsilon^{ij}\varepsilon^{kl}A_iB_kM_{jl}+M_{ik}d_kc_i$. For $N=1$ the mesonic
codes are:
\begin{center}
\begin{tabular}{cccc}
\toprule
level & phase I & phase II & $(2n+1)^2$\\
\midrule
1 & $16\to9$ & $32\to9$ & 9\\
2 & $81\to25$ & $340\to25$ & 25\\
3 & $256\to49$ & $2080\to49$ & 49\\
\bottomrule
\end{tabular}
\end{center}
The physical sectors differ in size by up to a factor of eight, and the codes
agree with each other and with the coordinate ring of the cone.

\subsection{Non-abelian comparison and higher homology}\label{sec:nonab}
A general implementation of the Koszul--Tate complex for an arbitrary quiver
with potential (\S\ref{sec:qcoh}) allows the two phases to be compared at
$N\ge2$ and in every homological degree. The code is the homology in degree
zero; the higher degrees record relations among the gauge and F-term
constraints, through which protected states are lifted on the walls of
\S\ref{sec:betalift}, so their agreement tests the duality beyond the code.
Sectors are fixed by the level $n$
(R-charge $2n$) and, where indicated, by the flavour weight. The table gives
the dimensions of $H'_\bullet$, the homology with the overall $U(1)$ removed.
\begin{center}\small
\begin{tabular}{cclll}
\toprule
$N$ & level & sector & phase I & phase II\\
\midrule
1 & 1 & all & $9,\ 6$ & $9,\ 6$\\
1 & 2 & all & $25,\ 39,\ 17$ & $25,\ 39,\ 16$\\
1 & 3 & weight $(0,0)$ & $1,\ 3,\ 3,\ 1,\ 1$ & $1,\ 3,\ 3,\ 3,\ 0$\\
2 & 1 & all & $9,\ 6$ & $9,\ 6$\\
2 & 2 & all & $70,\ 84,\ 24$ & $70,\ 84,\ 24$\\
2 & 3 & weight $(0,0)$ & $10,\ 35,\ 37,\ 10$ & $10,\ 36,\ 34,\ 10$\\
3 & 2 & weight $(0,0)$ & $6,\ 8,\ 4$ & $6,\ 8,\ 4$\\
\bottomrule
\end{tabular}
\end{center}

\paragraph{The code is invariant at $N=2$.} At level two both phases give
$\dim\cC_0=70=25+45$, the single-particle states and the symmetric square of
the nine level-one states, as required for functions on the symmetric square
of the cone. In the weight-zero sector the spaces of gauge invariants have
dimensions $40$ and $152$ in the two phases, and both give $6$.

\paragraph{The higher homology is invariant when the level does not exceed $N$.} For $N=2$ at level two the two phases agree in every degree,
$(70,84,24)$, and likewise for $N=3$ in the weight-zero sector. At level one
the six classes in degree one are the $SU(2)\times SU(2)$ flavour currents in
both phases.

\paragraph{It is not invariant beyond that range.} For $N=1$ the phases agree
at level one and differ at levels two and three, by a flavour-singlet class in
degree two and by classes in degrees three and four. The degree-zero code still
agrees there. For $N=2$ the phases agree at levels one and two and differ at
level three, the first level beyond the stable range: in the weight-zero sector
the code has dimension $10$ in both, while the homology in degrees one and two
is $(35,37)$ against $(36,34)$. That the two homologies differ is established without any rank computation:
the Euler characteristics of the chain groups in this sector are $4$ and $0$
for the full complex and $2$ and $-2$ for $H'_\bullet$, the rows of the table,
and that of the homology equals that of the complex. The dimensions of the
chain groups and the ranks of the differentials are certified over $\mathbb Q$
for every row of the table (Appendix~\ref{app:m-dual}). So the phases
differ by one class in degree one and three in degree two, while agreeing in
degree zero and in degrees three and above.

The exact count of chain groups also gives the Euler characteristic of the
complex in every flavour sector. For $N=2$ the two phases have the same Euler
characteristic in all $9$ sectors at level one and all $25$ at level two, with
totals $4$ and $14$. At level three they differ in $9$ of the $49$ sectors,
with totals $52$ and $36$: the difference is $4$ at flavour weight $(0,0)$,
$2$ at $(\pm2,0)$ and $(0,\pm2)$, and $1$ at $(\pm2,\pm2)$, and vanishes
elsewhere. These are the weight multiplicities of
$(\mathbf 1\oplus\mathbf 3,\mathbf 1\oplus\mathbf 3)=(\mathbf 2\otimes\mathbf
2,\mathbf 2\otimes\mathbf 2)$ of the flavour group $SU(2)\times SU(2)$, of
dimension $16$. The failure of duality at the first level outside the stable
range is thus confined to a single small representation of the flavour group
at the level of the Euler characteristic. The certified homology in all $49$
sectors locates it: summed over sectors, $H'_\bullet$ is $(274,571,409,74)$
against $(274,572,394,74)$; in degrees zero and three the two phases carry the
same representation of $SU(2)\times SU(2)$, phase II has one flavour singlet
more in degree one, and phase I has
$(\mathbf3,\mathbf3)\oplus(\mathbf3,\mathbf1)\oplus(\mathbf1,\mathbf3)$ more in
degree two. The $16$ of the Euler characteristic is this singlet and this
fifteen-dimensional representation. At level four the chain groups of the
weight-zero sector, counted exactly by the Weyl formula, have Euler
characteristics $-11$ and $-15$, so the homologies of the two phases differ
there as well. %
At $N=3$ the weight-zero chain groups at level four have Euler
characteristics $20$ and $8$, against $9$ in the stable range, so there
too the two phases differ. %

The boundary of the stable range is sharp in the three cases probed: $N=1$
at level two, $N=2$ at level three and $N=3$ at level four. In the first
two, where the homology is known, the degree-zero code is the same in the
two phases.

\subsection{Duality in the stable range}\label{sec:stable}
The comparisons above are at small rank and level. Here we show that for
levels not above the smallest rank the homological code does not depend on
the ranks and is the same in two dual descriptions, given a graded form
(H2) of the Keller--Yang equivalence.
The Koszul--Tate complex of Definition~\ref{def:homological} is the ring of
functions on the representation scheme of the Ginzburg dg algebra
$\Gamma=\Gamma(Q,W)$~\cite{Ginzburg}: $\Gamma$ is free over the vertex
idempotents on the arrows $a$, the reversed arrows $a^*=\theta_a$ in degree one
and loops $t_v=c^*_v$ in degree two, with $da^*=\partial_aW$ and
$dt_v=\sum_{s(a)=v}aa^*-\sum_{t(a)=v}a^*a$. Let $\Gamma_{\rm cyc}$ be the complex
of non-trivial closed paths modulo graded cyclic rotation. Taking traces gives
a map of complexes
\begin{equation}
\mathrm{Tr}:\ \Sym(\Gamma_{\rm cyc})\longrightarrow K_\bullet(Q,W,d)^{G_d} .
\end{equation}
We assume a weight grading with $W$ homogeneous, and normalize the \emph{level}
of a closed path as its weight divided by that of $W$.

\medskip\noindent\textbf{(H1)} Every non-trivial closed path of generators has
level at least one.

\medskip\noindent This holds for the R-charge gradings used here.

\begin{proposition}[stable range]\label{prop:stable}
Assume (H1). For every rank vector $d$ and every level $n\le\min_vd_v$, the map
$\mathrm{Tr}$ is an isomorphism of complexes in level $n$. In particular the
homological code in that sector does not depend on $d$.
\end{proposition}
\begin{proof}
\emph{Surjectivity.} By polarization, valid in characteristic zero for even and
odd variables alike, it suffices to treat multilinear invariants. By the first
fundamental theorem for $GL(V_v)$, the invariants of a tensor product of copies
of $V_v$ and $V_v^*$ are spanned by complete contractions, and a contraction
pattern at all nodes is a product of traces of closed paths
\cite{Procesi,LBP}.
\emph{Injectivity.} Consider multilinear invariants in a fixed multiset of
letters, with $m_v$ letters leaving the node $v$. Contraction patterns are
labelled by $\bigotimes_v\C[S_{m_v}]$, and the map to invariants is the tensor
product of the maps $\C[S_{m_v}]\to\mathrm{End}(V_v^{\otimes m_v})$, each of
which is injective exactly when $m_v\le d_v$, by Schur--Weyl duality. Cutting
the closed paths of a monomial at each visit to $v$ produces $m_v$ closed
paths based at $v$, each of level at least one by (H1); hence $m_v\le n\le d_v$.
Passing from multilinear invariants to polynomial ones is the functor of
coinvariants under the finite group permuting equal letters (with signs), which
is exact in characteristic zero and is the same operation on both sides.
\emph{Differentials.} The trace of the universal representation is a morphism
of dg algebras, so $\mathrm{Tr}$ commutes with the differentials.
\end{proof}
This is the finite-rank, graded counterpart of the stabilization theorem for
representation homology~\cite{BR}, with an explicit range.

\begin{theorem}[duality in the stable range]\label{thm:stable}
Let $(Q,W)$ and $(Q',W')$ be quivers with potential carrying weight gradings
satisfying (H1), and assume

\smallskip\noindent\textbf{(H2)} the Ginzburg dg algebras $\Gamma$ and $\Gamma'$
are derived equivalent by an equivalence compatible with the weight gradings up
to regrading by a function on the vertices.

\smallskip\noindent Then for all rank vectors $d$, $d'$ and every level
$n\le\min(\min_vd_v,\min_vd'_v)$, the homological codes $\cC_\bullet(Q,W,d)$ and
$\cC_\bullet(Q',W',d')$ in level $n$ are isomorphic as graded vector spaces.
\end{theorem}
\begin{proof}
By Proposition~\ref{prop:stable} both are the level-$n$ part of the homology of
$\Sym(\Gamma_{\rm cyc})$, respectively $\Sym(\Gamma'_{\rm cyc})$. Since $\Gamma$
is free over the semisimple algebra of idempotents, the homology of
$\Gamma_{\rm cyc}$ is the reduced cyclic homology $\overline{HC}_\bullet(\Gamma)$
\cite{BKR}, and in characteristic zero the homology of the symmetric algebra is
the symmetric algebra of the homology. Cyclic homology of dg algebras is
invariant under derived equivalence~\cite{Keller98}. Under (H2) the isomorphism
respects the weight; regrading by a function on the vertices does not change
the weight of a closed path. Finally, cyclic chains are closed sequences of composable elements, so by (H1)
the only cyclic chains of weight zero are built from idempotents; hence in
positive weight reduced and unreduced cyclic homology coincide.
\end{proof}

\paragraph{Status of (H2).} For quivers with potential related by mutation,
Keller and Yang~\cite{KY} prove a derived equivalence of the \emph{complete}
Ginzburg algebras. Amiot and Oppermann~\cite{AO} define mutation of graded
quivers with homogeneous potential, show that it preserves homogeneity, and
prove that gradings are tracked correctly through sequences of mutations for
Jacobian algebras arising from algebras of global dimension at most two; they
do not state a graded derived equivalence of Ginzburg algebras in general, and
their setting requires finite-dimensional Jacobian algebras, which ours are
not. The published statements therefore do not cover the weight-graded,
non-complete algebras needed here, and (H2) is a hypothesis. When all generators have positive
weight, as here, each weight component is finite-dimensional and the complete
and graded algebras have the same components, which is why we expect (H2) to
hold. Note that the theorem does not require the rank vectors to be related by
the mutation rule: in the stable range the answer is independent of the ranks.

\paragraph{Direct verification.} The complex $\Gamma_{\rm cyc}$ is small and can
be computed without matrices.
\begin{center}\small
\begin{tabular}{llll}
\toprule
 & level 1 & level 2 & level 3\\
\midrule
$\overline{HC}$, $\dP_0$ & $10,\ 8,\ 1$ & $28,\ 35,\ 10$ & $55,\ 80,\ 28$\\
$\overline{HC}$, $\mathbb P^1\times\mathbb P^1$ phase I & $9,\ 6,\ 1$ & $25,\ 30,\ 9$ & $49,\ 70,\ 25$\\
$\overline{HC}$, $\mathbb P^1\times\mathbb P^1$ phase II & $9,\ 6,\ 1$ & $25,\ 30,\ 9$ & $49,\ 70,\ 25$\\
\bottomrule
\end{tabular}
\end{center}

\paragraph{Agreement with the matrix computations.} $\Sym(\overline{HC})$, taken at the level of graded dimensions, reproduces exactly the matrix computations of
\S\ref{sec:qcoh} and \S\ref{sec:nonab} whenever the level is at most $N$
(before removal of the overall $U(1)$; $\dP_0$ at $N=2,3$, $\mathbb P^1\times\mathbb P^1$ at $N=2$), as
Proposition~\ref{prop:stable} requires.

\paragraph{Agreement between the phases.} The two phases have the same $\overline{HC}$ at levels one to four, certified over $\mathbb Q$, in total and in each of the $49$ flavour sectors at level three, where
$25$ sectors have $\overline{HC}=(1,2,1)$, $20$ have $(1,1,0)$ and $4$ have
$(1,0,0)$ in both phases, although the numbers of cyclic words differ greatly
($136$ against $1072$ in degree zero of the sector of weight zero). This is the consequence of
(H2) needed in Theorem~\ref{thm:stable}, checked beyond the range accessible to
the matrix computation.

\paragraph{Representation content.} For $\mathbb P^1\times\mathbb P^1$ the values fit
$\big((2n+1)^2,\ 2(4n^2-1),\ (2n-1)^2\big)$ at level $n$, and in every case
computed the Euler characteristic of $\overline{HC}$ at fixed level equals the
number of nodes ($4$, and $3$ for $\dP_0$). The sector counts at level three
are those of the representations $(\mathbf7,\mathbf7)$,
$(\mathbf7,\mathbf5)\oplus(\mathbf5,\mathbf7)$ and $(\mathbf5,\mathbf5)$ of the
flavour group $SU(2)\times SU(2)$ in degrees zero, one and two, which suggests
$(\mathbf{2n+1},\mathbf{2n+1})$,
$(\mathbf{2n+1},\mathbf{2n-1})\oplus(\mathbf{2n-1},\mathbf{2n+1})$ and
$(\mathbf{2n-1},\mathbf{2n-1})$ at level $n$; the Euler characteristic is then
carried by the four extreme weights. For $\dP_0$ the values fit
$\big(\binom{3n+2}{2},\ 9n^2-1,\ \binom{3n-1}{2}\big)$, the dimensions of the
$SU(3)$ representations with Dynkin labels $(3n,0)$, $(3n-2,1)$ and $(3n-3,0)$.

The fit for $\dP_0$, of dimensions, was made at levels one to three, and
level four gives $(91,143,55)$ as it predicts, certified over $\mathbb Q$
(Appendix~\ref{app:m-dual}). Level five, with $1.2\times10^8$ cyclic words in
$136$ charge sectors, gives $(136,224,91)$ with the ranks taken modulo the primes
$2^{31}-1$ and $10^9+7$, again as the fit predicts; since a rank modulo a prime is
at most the rank over $\mathbb Q$, these values bound the homology over $\mathbb Q$
from above.

The invariance of the homological code under toric duality in the stable
range is thus reduced to (H2), and for the pair of phases it holds
unconditionally through level four. At level four both phases give
$\overline{HC}=(81,126,49)$, as the pattern predicts, and they agree in each
of the $81$ flavour sectors, of which $49$ have $(1,2,1)$, $28$ have $(1,1,0)$
and $4$ have $(1,0,0)$; these are again the counts for
$(\mathbf9,\mathbf9)$, $(\mathbf9,\mathbf7)\oplus(\mathbf7,\mathbf9)$ and
$(\mathbf7,\mathbf7)$. We prove these values over $\mathbb Q$ at levels one
to four, for both phases and in every flavour sector, by a certificate on
$\Gamma_{\rm cyc}$ itself: ranks modulo a prime bound the ranks of the
differentials from below, and an integral cocycle in degree zero and
integral cycles in degree two, checked in exact arithmetic, bound them from
above (Appendix~\ref{app:m-dual}). Through level two the values are also
fixed by the certified matrix computations at $N=1$ and $N=2$ through
Proposition~\ref{prop:stable}. %
In general the
sectors with $(1,2,1)$ are the $(2n-1)^2$ weights of
$(\mathbf{2n-1},\mathbf{2n-1})$, those with $(1,1,0)$ the $8n-4$ further
weights on the boundary of $(\mathbf{2n+1},\mathbf{2n-1})\oplus
(\mathbf{2n-1},\mathbf{2n+1})$, and those with $(1,0,0)$ the four corners.

The rank certificates are described in Appendix~\ref{app:m-dual}.

\subsection{Duality and the weight of errors}\label{sec:dualweight}
The degree-zero codes of the two phases have the same dimension and the same
flavour content in every case computed, but they sit in different Fock spaces:
$8N^2$ oscillators and $4n$ quanta at level $n$ in phase I, $12N^2$ oscillators
and $3n$ quanta in phase II. We now compare them as codes against the loss of
quanta. The comparison rests on a criterion which extends
Corollary~\ref{cor:loss} to codes that are not of fixed occupations.

\begin{proposition}[one-quantum criterion]\label{prop:onebody}
Let $\cC\subset\cH^G$ lie in a single weight of the flavour torus $T$, and
suppose that parallel arrows have distinct $T$-charges. Then the loss of one
quantum, that is, the set of all $a_{f,ij}$, is exactly correctable on $\cC$ if
and only if the compression $PN_fP$ of the number operator of each arrow $f$
is a multiple of $P$.
\end{proposition}
\begin{proof}
By Theorem~\ref{thm:charged} the Knill--Laflamme matrix
$Pa^\dagger_{f,ij}a_{f',i'j'}P$ vanishes unless $f$ and $f'$ have the same
source and target, and is then $\delta_{ii'}\delta_{jj'}(d_sd_t)^{-1}
P\,\Gamma(a_f,a_{f'})P$ with $\Gamma(a_f,a_{f'})=\sum_{ij}a^\dagger_{f,ij}
a_{f',ij}$. For $f\ne f'$ this operator changes the $T$-weight and its
compression vanishes, as for any superselection rule~\cite{BCCCZ}; for
$f=f'$ it is $N_f$.
\end{proof}

\begin{proposition}[phase I]\label{prop:phaseI}
For phase I of $\mathbb P^1\times\mathbb P^1$ with gauge group $U(N)^4$, the
degree-zero code at any rank, level $n$ and flavour weight $(q_1,q_2)$
corrects the loss of one quantum, with $PN_{A_0}P=PN_{C_0}P=\tfrac12
(n+\tfrac12q_1)P$ and similarly for the other arrows.
\end{proposition}
\begin{proof}
Gauge invariance gives $N_{A_0}+N_{A_1}=N_{C_0}+N_{C_1}=n$, and the weight
fixes $N_{A_0}-N_{A_1}+N_{C_0}-N_{C_1}=q_1$, so $N_{A_0}+N_{C_0}$ is the
constant $n+\frac12q_1$. The rotation $\rho$ of the quiver by two nodes,
$A\leftrightarrow C$, $B\leftrightarrow D$, preserves $W$, the flavour charges
and the inner product, hence commutes with the differential and its adjoint,
and acts on the harmonic space as it acts on homology. In degree zero the
homology is spanned by products of traces of closed paths in the Jacobian
algebra, and $\rho$ maps a closed path to a closed path with the same
charges; in the Jacobian algebra of this quiver two paths with the same
endpoints and charges are equal, so $\rho$ acts trivially on $\cC$. Then
$P(N_{A_0}-N_{C_0})P$, which changes sign under $\rho$, vanishes.
\end{proof}
\noindent The same argument applies to $B$ and $D$ with $q_2$. Without the
potential the rotation still exists but does not act trivially, and the space
of all invariants at the same flavour weight does not satisfy the criterion:
the F-term constraint is what makes the single loss correctable at fixed
flavour weight rather than at fixed occupations.

In phase II the arrows $M_{jl}$ from node $2$ to node $0$ form the
representation $(\mathbf 2,\mathbf 2)$ of the flavour group, and their four number
operators are not fixed by the weight; the flavour Weyl group permutes them
but, unlike the rotation $\rho$ of phase I, does not make their compressions
scalar. The
following table gives the spread (largest minus smallest eigenvalue) of the
compressed number operators, maximized over arrows, for $N=2$.
\begin{center}
\begin{tabular}{cccccc}
\toprule
level & weight & $\dim\cC$ & phase I & phase II & worst arrow\\
\midrule
2 & $(0,0)$ & 6 & $0$ & $1.000$ & $M_{jl}$\\
2 & $(2,0)$ & 4 & $0$ & $0.536$ & $M_{00}$\\
2 & $(2,2)$ & 3 & $0$ & $0.319$ & $M_{00}$\\
2 & $(4,0)$ & 3 & $0$ & $0$ & \\
3 & $(0,0)$ & 10 & $0$ & $0.812$ & $M_{11}$\\
3 & $(4,4)$ & 5 & & $0.307$ & $M_{11}$\\
3 & $(6,2)$ & 4 & & $0$ & \\
\bottomrule
\end{tabular}
\end{center}
At weight $(0,0)$ and level two the failure holds at every rank.
\begin{proposition}[phase II]\label{prop:phaseII}
For phase II of $\mathbb P^1\times\mathbb P^1$ with gauge group $U(N)^4$,
$N\ge2$, the degree-zero code at level two and flavour weight $(0,0)$ has
dimension $6$, and each compression $PN_{M_{jl}}P$ has eigenvalues
$(0,\frac12,\frac12,\frac12,\frac12,1)$. The eigenvalue $0$ belongs to a code
vector with no $M_{jl}$ quantum, so the loss of one quantum is not
correctable.
\end{proposition}
\begin{proof}
Every closed path passes through node $0$, which is entered only by the
$M_{jl}$, and runs from one $M$ to the next through $A_iB_k$ or $d_kc_i$, so
every invariant at level two has two $M$ quanta: $\sum_{jl}N_{M_{jl}}=2$. At
level two each node is entered by at most two letters of a word, so for
$N\ge2$ there are no trace relations, and the $152$ multi-trace words of weight
$(0,0)$ are a basis of the invariants. The invariant part $I$ of the F-term
ideal is spanned by the words with one F-term inserted; in word coordinates it
does not depend on $N$, and it has dimension $146$. The code is its orthogonal
complement for the Fock inner product, so $\dim\cC=6$. The inner product
depends on $N$, but words with different letters are orthogonal. The $32$
words whose $M$ letters are $M_{01}$ and $M_{10}$ span a space $V'$ onto which
$I$ projects with rank $31$, so $\cC\cap V'$ is a line, spanned by a code
vector $\psi$ with $N_{M_{00}}\psi=N_{M_{11}}\psi=0$. Let $\sigma_1$ act by
$\varepsilon$ on the index $i$ of $A_i$, $c_i$ and on the first index of
$M_{jl}$, and $\sigma_2$ likewise on $B_k$, $d_k$ and the second index. They are
elements of the flavour group, preserve $W$, the inner product and the weight,
and are involutions on the invariants of this sector; $\psi'=\sigma_1\psi$ is a
code vector whose $M$ letters are $M_{00}$ and $M_{11}$. In word coordinates,
$\cC\cong V/I$ splits under $(\sigma_1,\sigma_2)$ into five states even under
both and one odd under both. Write
$4N_{M_{00}}=\sum_{jl}N_{M_{jl}}+S_1+S_2+T$, where $S_1$ is the occupation of
$M_{0l}$ minus that of $M_{1l}$, $S_2$ that of $M_{j0}$ minus $M_{j1}$, and
$T=N_{M_{00}}+N_{M_{11}}-N_{M_{01}}-N_{M_{10}}$. $S_1$ is odd under
$\sigma_1$ and even under $\sigma_2$, $S_2$ the reverse, and $T$ odd under
both, so $PS_1P=PS_2P=0$ and $PTP$ has rank at most two. Since
$T\psi=-2\psi$ and $T\psi'=2\psi'$, $PTP$ has eigenvalues $(-2,0,0,0,0,2)$, and
$PN_{M_{00}}P=\frac12P+\frac14PTP$ has the stated spectrum; the flavour Weyl
group gives the other $M_{jl}$. Proposition~\ref{prop:onebody} concludes.
\end{proof}
\noindent The loss of one $M_{00}$ quantum annihilates $\psi$ and not $\psi'$:
it is a measurement of the logical state. The dimensions $146$ and $31$ and the
parity decomposition are computed once, in exact arithmetic; at $N=2,3,4$ the
code and the compressions were also computed directly over $\mathbb Q$, with
the same characteristic polynomials and with $PN_fP=\frac12P$ for every other
arrow. %
At
weight $(2,2)$ the number operators of the other arrows of phase II are not
scalar either (spread $0.036$ at $N=2$ and $0.015$ at $N=3$), because the
number of closed paths through node $1$ rather than node $3$ is not fixed. So
the phase II codes do not in general correct the loss of one quantum, while
the phase I codes always do.

The reason is visible in the duality map. Phase II is obtained from phase I
by dualizing node $3$, and $M_{jl}$ is the meson $C_jD_l$. The loss of one
$M$ quantum in phase II corresponds in phase I to the loss of a pair
contracted at node $3$, with Knill--Laflamme operator
$\sum_{ac}m^\dagger_{ac}m_{ac}$, $m_{ac}=\sum_ba_{C_j,ab}a_{D_l,bc}$. This is
a two-body operator, and on the phase I code at level two and weight $(0,0)$
it has eigenvalues $(0,\,0.54,\,0.71,\,0.80,\,1.46,\,1.60)$ at $N=2$: not
scalar, with one null vector as in phase II, though not proportional to the
phase II spectrum, the inner products of the two Fock spaces being
different. In phase I, however, this error has weight two. In terms of
representations: a one-body operator on an arrow multiplet in the flavour
representation $R$ transforms in $R\otimes\bar R$; for the doublets of phase
I this is the singlet and the adjoint, whose compressions to the code are
fixed by the flavour charges and by $\rho$, whereas for
$R=(\mathbf 2,\mathbf 2)$ it contains $(\mathbf 3,\mathbf 3)$, which is not a
symmetry generator and distinguishes the flavour multiplets within the code.

We conclude that Seiberg duality preserves the logical space and the action
of the flavour group on it, and does not preserve the weight of errors: an
elementary quantum on one side is a composite on the other, and the smallest
weight of an uncorrectable loss is two in phase I and one in phase II. The
two phases are different encodings of the same logical information, and by
this measure phase I is the better code. In
neither phase is the loss of two quanta correctable when $\dim\cC>1$ in the cases
computed; the two-body operators $N_fN_{f'}$ and $\sum n(n-1)$ over
oscillators have non-scalar compressions. At level three and weight $(0,0)$ both codes have $\dim\cC=10$, with $12$ quanta
in phase I and $9$ in phase II. In phase I the compressed number operators
are scalar to $4\times10^{-15}$, as Proposition~\ref{prop:phaseI} requires, and
$PN_{A_0}^2P$ has spread $0.536$; in phase II the spread of $PN_{M_{11}}P$ is
$0.812$ and that of $PN_{M_{11}}^2P$ is $1.36$.
The two blank entries for phase I in the table above are zero by Proposition~\ref{prop:phaseI}.

\paragraph{Dualities without surviving mesons.} The other examples of this
section behave differently, and show that it is the mesons that lower the
weight. For the Kronecker quiver the mutation is a reflection at a sink, and
no meson appears.
\begin{proposition}[Kronecker quivers]\label{prop:kronloss}
For $K_m$ with $d=(1,k)$ and $d=(1,m-k)$, the level-$n$ codes at flavour
weights $\mu$ and $n-\mu$ have the same loss-correction data: for every $t$
the loss of $t$ quanta is correctable in one description if and only if it is
in the other, and the compressed Knill--Laflamme operators correspond.
\end{proposition}
\begin{proof}
A Knill--Laflamme operator for the loss of $t$ quanta is, by
Theorem~\ref{thm:charged}, a $U(k)$-invariant normally ordered operator with
$t$ creation and $t$ annihilation operators. By Howe duality~\cite{Howe} for the pair
$(GL(k),GL(m))$ the invariant operators are generated by
$E_{fg}=\sum_ia^\dagger_{f,i}a_{g,i}$, and those with at most $t$ pairs are
the polynomials of degree at most $t$ in the $E_{fg}$. The flavour weight
fixes all occupations $E_{ff}=\mu_f$. By
Proposition~\ref{prop:reflection}(i) the reflected code is the dual
representation times $\det^n$, on which $E_{fg}$ acts as $n\delta_{fg}-E_{gf}$;
this substitution preserves the degree and maps the weight space $\mu$ to
$n-\mu$.
\end{proof}
\noindent In particular one loss is always correctable on both sides, and
$PE_{fg}E_{gf}P$ on one side equals the corresponding compression on the other
shifted by $\mu_f-\mu_g$, which the implementation reproduces, numerically,
for $(m,k)=(5,2)$, $(5,3)$ at levels two and three and for $(6,2)$, $(6,4)$.
Thus the reflection changes the area
operator (Proposition~\ref{prop:reflection}(ii)) but not the correction of
losses.

For the conifold the mesons created by dualizing a node are massive and are
integrated out, and the quiver returns to itself. At $d=(N,N)$ the flavour
weight fixes the four occupations, so Corollary~\ref{cor:loss} applies
directly, with or without the potential. For the rank vectors $(1,2)$ and
$(3,2)$ related by mutation the codes off the wall are one-dimensional and
the comparison is empty. For $\dP_0$ with gauge group $U(N)^3$ the argument
of Proposition~\ref{prop:phaseI} applies with the rotation of the quiver by
one node, which permutes $X_i,Y_i,Z_i$ and acts trivially on the mesonic
code: $PN_{X_i}P=PN_{Y_i}P=PN_{Z_i}P=\frac13n_iP$, with $n_i$ the number of
quanta of flavour $i$, which exact arithmetic confirms at level two for $N=2$
and $3$; without the potential their spread is $2$.

The evidence is therefore as follows. A reflection, which creates no mesons,
preserves the loss-correction data exactly; the phases in which every arrow
multiplet is a fundamental representation of a flavour factor and is related
to the others by a symmetry of the quiver (conifold, $\dP_0$, phase I)
correct one loss at fixed flavour weight; and the one case computed in which
mesons survive as elementary fields in a product representation, phase II,
does not.

\section{The $\C^3/\Z_3$ theory: weak coupling and discrete symmetries}\label{sec:dp0}
The theory $\dP_0$ of D3-branes at $\C^3/\Z_3$ is the simplest chiral quiver
with a known holographic dual~\cite{KS}: three nodes, three arrows between
each pair and a cubic superpotential. More can be said for it than for a
general quiver, because the theory is an orbifold of $\mathcal N=4$ super
Yang--Mills and has a weakly coupled description, in which the inner product
of the code is the physical one and the code is the space of operators
protected at one loop. This section establishes this, treats the abelian
factors of the gauge group, and determines the action of the discrete
symmetries on the codes; these supply a qutrit Pauli group, whose relation
to the magic functionals is then determined. The general discussion of the inner product is in
\S\ref{sec:inner}.

\paragraph{Conformal manifolds and protected operators.}\label{sec:bgconf}
A conformal field theory may have exactly marginal couplings, and the
space of their values is its \emph{conformal manifold}. For theories with
four supercharges the exactly marginal operators are the marginal ones
that are not removed by a broken symmetry~\cite{LeighStrassler,GKSTW}. The
$\mathcal N=4$ theory has the complexified gauge coupling $\tau$, which
preserves all the supersymmetry, and two further complex directions that
preserve $\mathcal N=1$, one of which, the $\beta$-deformation, multiplies the two
orderings in $\tr X[Y,Z]$ by different factors. Orbifolds of
$\mathcal N=4$ inherit a weakly coupled point and marginal
directions~\cite{KS,LNV,BJ,AhR,MPS}; for $\C^3/\Z_3$ the $\beta$-deformation
survives and is the family studied in \S\ref{sec:beta}.

In a superconformal theory an operator annihilated by half of the
supercharges, a \emph{chiral primary}, has its dimension fixed by its
R-charge, and belongs to a short multiplet. Other operators acquire
anomalous dimensions. At weak coupling these are the eigenvalues of the
dilatation operator, computed in perturbation
theory~\cite{BKS}; on holomorphic gauge-invariant polynomials in the
scalars its one-loop part comes from the F-term potential alone and is a
sum of squares of the F-term operators, so that its kernel is the space of
chiral primaries at that order. As the couplings vary, short multiplets
can combine into long ones and leave the protected spectrum. This
\emph{recombination} happens only in groups whose total contribution to
the superconformal index vanishes, and on the special loci where it is
undone the protected spectrum is larger~\cite{KMMR,Romelsberger,MPS}.

\paragraph{The Konishi anomaly.}
Classically $\tr\phi\,\partial W/\partial\phi$ is a descendant; in the
quantum theory it acquires a gaugino bilinear, the Konishi
anomaly~\cite{Konishi}, whose generalizations correct the relations of the
chiral ring~\cite{CDSW} (\S\ref{sec:betaloop}).

\subsection{The two-point function and the one-loop dilatation operator}\label{sec:twopoint}
The code is an orthogonal complement, so it depends on the inner product.
The physically preferred one is the two-point function of the
superconformal theory, which by the state--operator map is the inner product of
states on $S^3$. For $\dP_0$ this can be identified. Its conformal
manifold is three-dimensional~\cite{AhR,MPS} and is described perturbatively:
it contains the direction of the overall gauge coupling $g$ at equal couplings
of the three nodes, with the superpotential coupling fixed in terms of $g$, and
along this direction it reaches the free point $g=0$. Three statements follow;
the role of the abelian factors of the gauge group is discussed afterwards.

(i) At $g=0$ the elementary fields are free with dimension one, the two-point
function of polynomials in them is the sum over Wick contractions, and this is
the Bargmann--Fock product. For quiver theories these free two-point functions,
and the counting of invariants, are known at finite $N$, with an orthogonal
basis of quiver characters~\cite{PasukonisRamgoolam}. The oscillators $a_{f,ij}$ are the lowest modes of
the scalar fields on $S^3$, the Gauss law on the compact space imposes
invariance under $G$, and $\cH$ with its factorization over arrows is a
subsector of the physical Hilbert space before the constraint. So for $\dP_0$
at weak coupling the free inner product, including its lift to $\cH$, is the
physical one, and the arrow bipartition is a division of physical degrees of
freedom.

(ii) In the holomorphic sector of the parent theory the one-loop dilatation
operator is~\cite{BKS}
\begin{equation}
H_1=-\frac{g^2}{8\pi^2}\sum_{i<j}\tr\,[\Phi_i,\Phi_j][\partial_i,\partial_j]
=\frac{g^2}{8\pi^2}\sum_fD_f^\dagger D_f ,
\end{equation}
where $D_f$ are the adjoint F-term operators of Definition~\ref{def:quiver} for
$W=\tr\Phi_1[\Phi_2,\Phi_3]$, which restricts to the $\dP_0$ potential on the
invariant fields, and the adjoint is taken in the free two-point function. The
operator $\sum_fD_f^\dagger D_f$ is the Laplacian $\delta\delta^\dagger$ of the
complex of Definition~\ref{def:final} in degree zero. Hence the code $\cC_0$ is
the space of operators that remain BPS at one loop, the prescription
``orthogonal complement of the F-term ideal in the free two-point function'' is
the standard characterization of BPS operators at weak coupling, and the
non-zero spectrum of the Laplacian is the spectrum of one-loop anomalous
dimensions. We verified the normalization on the Konishi descendant
$\tr[X,Z]^2$, on which $\sum_fD_f^\dagger D_f=6N$ for $N=2,3$, giving
$3g^2N/4\pi^2$, in agreement with~\cite{BKS}, where the operator is given for
finite $N$ in the form $-2g^2{:}\tr[\phi,Z][\check\phi,\check Z]{:}$ with
$g^2=g_{\rm YM}^2/16\pi^2$. For the orbifold the operator is the same expression
on the invariant fields, with the coupling fixed as described below.

(iii) For $\dP_0$ at level two and $N\ge2$ the gauge-invariant space $\cH^G$
has dimension $756$, and the spectrum of $\sum_fD_f^\dagger D_f$ on it has
$83$ zero modes, the code, and a gap: divided by $N$, the lowest non-zero
level, of multiplicity $54$, is at $1.0908$, $1.2829$ and $1.3505$ for
$N=2,3,4$, numerically.
The spectrum is obtained from the Gram
matrix of the F-term images in an orthonormal basis of $\cH^G$, which the
implementation of Appendix~\ref{app:m-impl} already computes.
The planar limit can be computed exactly. At large $N$ the operator $\sum_fD_f^\dagger D_f/N$ acts on a %
single trace $\tr(X_iY_jZ_kX_lY_mZ_n)$ as the Hamiltonian
$\sum_{a=1}^6(1-P_{a,a+1})$ of a closed chain of six flavour spins, restricted
to states invariant under the shift by three sites, and on double traces as
the sum of two chains of length three; the shift by one site is the node
permutation $\gA$ of \S\ref{sec:discrete}. Diagonalizing these gives $83$ zero
modes, of which $28$ are single traces and $55$ double traces, and a lowest
level
\begin{equation}
\tfrac12\big(7-\sqrt{17}\big)=1.4384
\end{equation}
of multiplicity $54$, followed by $2$ (multiplicity $10$) and $2.7639$
(multiplicity $27$), with $756$ states in all.

\begin{figure}[t]
\centering
\includegraphics[width=0.66\textwidth]{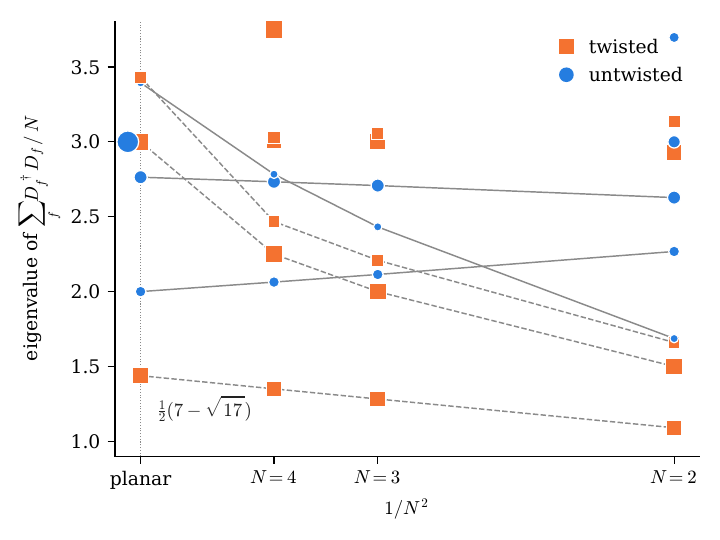}
\caption{Non-zero eigenvalues of $\sum_fD_f^\dagger D_f/N$ below $3.75$ on the
gauge-invariant space of $\dP_0$ at level two, for
$N=2,3,4$, and their planar values from the spin chain. In units of
$g^2N/8\pi^2$ these are one-loop anomalous dimensions. Squares are levels on
which the node permutation $\gA$ acts non-trivially (twisted sector), circles
those on which it acts trivially; the area of a symbol grows with the
multiplicity, and lines join levels of equal multiplicity. The lowest level,
of multiplicity $54$ at every $N$, is the gap. The $83$ zero modes,
which form the code, are not shown. Planar double-trace levels are displaced
slightly to the left.}
\label{fig:spectrum}
\end{figure}

The finite-$N$ data converge to
these values with the same multiplicities: at $N=4$ the levels of multiplicity $54$, $10$ and $27$ are at
$1.3505$, $2.0635$ and $2.7333$; two further levels, of multiplicity $70$ and
$16$, lie below the last of these at $N=4$ and have planar limits $3$ and
$3.4312$. The lowest level consists entirely of states on which $\gA$
has eigenvalue $e^{2\pi i/3}$ or $e^{-2\pi i/3}$, twenty-seven of each, that is, of
twisted-sector operators of the orbifold; the levels $2$ and $2.7639$ are
untwisted. The code is therefore the ground space of a gapped Hamiltonian with
physical meaning, with gap $\tfrac12(7-\sqrt{17})\,g^2N/8\pi^2$ at large $N$ in
this sector, set by the twisted sector. This is the planar Hamiltonian of
$\mathcal N=4$ type on the orbifold, as in~\cite{MPS}; we have compared with
the chain computed here and not with the numbers of that reference. The
approach to the planar limit is shown in figure~\ref{fig:spectrum}.

Beyond one loop the inner product on $\cH^G$ is the Zamolodchikov metric on
the conformal manifold. In the planar limit the correlators of untwisted
operators of an orbifold are inherited from the parent
theory~\cite{BJ}, in which two-point functions of BPS operators are not
renormalized; and the operators of the mesonic code are untwisted, since the
node permutation acts on them trivially (Proposition~\ref{prop:discrete}),
although non-BPS mesonic operators need not be, as the lowest level above
shows. So at leading order in $1/N$ the
free inner product on the code is expected to be exact along this direction
of the conformal manifold. For the parent theory the absence of corrections to
two-point functions of chiral primaries has been checked at finite $N$ to low
orders~\cite{DFS}. Away from $g=0$ the lift to $\cH$ is a choice. The planar one-loop dilatation operator of this and other
$\mathcal N=1$ orbifolds, in all sectors and over the conformal manifold, has
recently been constructed in~\cite{MPS}, where the BPS spectrum is recovered as
its kernel in sample sectors.

\subsection{Abelian factors}\label{sec:abelian}
The orbifold projection gives the gauge group $U(N)^3$, and the definition of
\S\ref{sec:plan} uses unitary nodes, so the status of the three abelian
factors must be stated.

\paragraph{The abelian factors are not gauged in the conformal theory.} The
diagonal factor acts trivially and decouples. The two others have positive
one-loop beta function and are free in the infrared~\cite{AhR,MPS}. They also
have mixed anomalies with the non-abelian factors: the fields charged under
$U(1)_1$ and $SU(N)_2$ are the three $X_i$, all of charge $+1$, giving a
coefficient $3N/2$ for $U(1)_1$--$SU(N)_2^2$, and $-3N/2$ for
$U(1)_1$--$SU(N)_3^2$ from the $Z_i$. In the brane system these are cancelled
by a Green--Schwarz mechanism and the abelian gauge fields are massive. In
the field theory the gauge group of the conformal theory is
$SU(N)^3$~\cite{GRW}, and the abelian charges are global charges, conserved
in perturbation theory.

\paragraph{Instantons break them to a discrete group.} An instanton of
$SU(N)_2$ has one zero mode for each of the $3N$ fermions in the $X_i$ and in
the $Y_i$, so it changes $Q_1=\#X-\#Z$ by $3N$ and $Q_3=\#Z-\#Y$ by $-3N$,
leaving $Q_2$ unchanged. Since the Gauss law gives $Q_v=N\zeta_v$:
\begin{itemize}[nosep]
\item instantons shift $\zeta$ by $(3,0,-3)$ and its cyclic images;
\item what is conserved exactly is the class of $\zeta$ in
$\Z_3\times\Z_3$.
\end{itemize}
This agrees with~\cite{GRW}. Rephasings $(X,Y,Z)\to(aX,bY,cZ)$ with $abc=1$
are free of anomalies when $a^{3N}=b^{3N}=c^{3N}=1$ and are gauge
transformations when $a^N=b^N=c^N=1$. The quotient is a group
$\Z_3\times\Z_3$ that acts trivially on mesonic operators and non-trivially
on dibaryons. Together with the cyclic permutation of the nodes it generates
a non-abelian group of order~$27$, whose action on the codes is given in
Proposition~\ref{prop:discrete}.

\paragraph{The codes are unchanged.} Invariants of $SU(N)^3$ decompose by
these charges,
\[
\cH^{SU(N)^3}=\bigoplus_\zeta\cH^{G,\zeta},
\]
so a unitary node with character $\zeta$ is a special unitary node together
with a choice of baryonic charge sector. The Gauss constraint of the abelian
factors is a selection of superselection sector and not a dynamical
constraint. The area operator is unaffected, since abelian factors contribute
no dimension.

Beyond perturbation theory the label of the sector is the class of $\zeta$
modulo three. Codes whose characters differ by a multiple of three, at the
same total R-charge, are therefore not separated by an exact symmetry. An
example is the pair
\begin{center}
\begin{tabular}{cc}
\toprule
$\zeta$ & occupations of $(X,Y,Z)$\\
\midrule
$(3,0,-3)$ & $(m+3N,\ m+3N,\ m)$\\
$(0,0,0)$ & $(m+2N,\ m+2N,\ m+2N)$\\
\bottomrule
\end{tabular}
\end{center}
The mesonic code at $\zeta=0$ below level $2N$ has no such partner.

\paragraph{The fixed line changes.} With the one-loop anomalous dimension of
the elementary fields as given in~\cite{AhR}, proportional to
$N|h|^2-2g^2(N^2-1)/N$ in their normalization, the fixed line for special
unitary nodes is
\[
|h|^2=2g^2\bigl(1-N^{-2}\bigr),
\]
whereas with unitary nodes the last factor is absent and the abelian
couplings run.

\paragraph{The form of the dilatation operator does not change.} The
contribution of gauge boson exchange and D-terms between two holomorphic
fields cancels generator by generator, as it must by holomorphy, since a
superpotential coupling is renormalized only through wave functions.
Removing the abelian generators therefore leaves
\[
H_1=\sum_f\gamma_f\,\hat n_f+c\,|h|^2\sum_fD_f^\dagger D_f ,
\]
with $\gamma_f=0$ on the fixed line. The code is the kernel in either case,
and the anomalous dimensions for $SU(N)^3$ are those of \S\ref{sec:twopoint}
multiplied by $1-N^{-2}$ when expressed through $g$.

This last statement is our own heuristic argument. The remark in~\cite{BJ}
that orbifold theories are in general conformal only at large $N$ concerns
the same effects.

\subsection{Discrete symmetries of the $\dP_0$ codes}\label{sec:discrete}
For $\dP_0$ the conformal theory has a discrete symmetry group $F$ of order
$27$~\cite{GRW}, and its action on the codes can be worked out completely. A
symmetry that preserves the code acts on it as a logical operator, which is
the reason for determining this action. Let
$\eta=e^{2\pi i/3N}$ and $\omega=\eta^N$. The generators are the cyclic
permutation $\gA{}:(X,Y,Z)\to(Y,Z,X)$ of the nodes and the rephasings
\begin{equation}
\gB{}:(X,Y,Z)\to(\eta X,\eta^{-1}Y,Z),\qquad
\gC{}:(X,Y,Z)\to(\eta^{-2}X,\eta Y,\eta Z),
\end{equation}
with $\gA{}\gB{}=\gB{}\gA{}\gC{}$, $\gC{}$ central, and $\gB{}^3=\gC{}^3=1$ up to gauge transformations. All
three preserve $W$, and they are unitary for the free inner product, so they
act on the codes of Definition~\ref{def:final}. This group is the Heisenberg
group of $\Z_3\times\Z_3$, that is, the Pauli group of a qutrit, with $\gA{}$ the
shift, $\gB{}$ the clock and $\gC{}$ the phase.

\begin{proposition}\label{prop:discrete}
Let $\cC(\zeta)_n$ be the $\dP_0$ code with character $\zeta$ and occupations
$n=(n_X,n_Y,n_Z)$, so that $n_X-n_Z=N\zeta_1$, $n_Y-n_X=N\zeta_2$,
$n_Z-n_Y=N\zeta_3$.
\begin{enumerate}[nosep]
\item $\gB{}$ and $\gC{}$ act on $\cC(\zeta)_n$ as the scalars $\omega^{-\zeta_2}$ and
$\omega^{\zeta_2-\zeta_1}$, which depend only on $\zeta$ modulo three; $\gA{}$ maps
$\cC(\zeta_1,\zeta_2,\zeta_3)_{(n_X,n_Y,n_Z)}$ unitarily onto
$\cC(\zeta_3,\zeta_1,\zeta_2)_{(n_Z,n_X,n_Y)}$.
\item On the mesonic codes, $\zeta=0$, the whole group acts trivially.
\item If $\zeta_1\not\equiv\zeta_2$ modulo three, the three codes in the orbit
of $\gA{}$ form $\cC(\zeta)_n\otimes\C^3$, with $F$ acting on $\C^3$ by the
irreducible representation with central character $\omega^{\zeta_2-\zeta_1}$.
\item If $\zeta\ne0$ and $\zeta_1\equiv\zeta_2$ modulo three, the orbit is
$\cC(\zeta)_n\otimes\C^3$ with $\gB{}$ the scalar $\omega^{-\zeta_1}$, $\gC{}=1$, and
$\gA{}$ acting on $\C^3$ by the regular representation of $\Z_3$.
\end{enumerate}
\end{proposition}
\begin{proof}
(1) $\gB{}=\eta^{n_X-n_Y}$ and $\gC{}=\eta^{n_Y+n_Z-2n_X}$, and the Gauss law converts
the exponents; $\gA{}$ is a substitution that preserves $W$, the inner product and
gauge invariance. (2) $\gB{}=\gC{}=1$ by (1). At $\zeta=0$ the invariants are
generated by traces of closed paths. The F-terms give $X_iY_j=X_jY_i$,
$Y_jZ_k=Y_kZ_j$, $Z_kX_i=Z_iX_k$, so modulo the ideal $I_W$ a trace depends
only on the multiset of its flavour indices; $\gA{}$ rotates the positions and
therefore acts as the identity on $\cH^G/I_W$. Since $\gA{}$ is unitary and
preserves $I_W\cap\cH^G$, it preserves the orthogonal complement $\cC_0$, and
for $\psi\in\cC_0$ the vector $\gA{}\psi-\psi$ lies in both $I_W$ and its
complement. (3), (4) The three sectors are distinct, and are distinguished by
the eigenvalue of $\gB{}$ exactly in case (3).
\end{proof}

Three consequences follow. First, for the mesonic code the compressed area
operators of the three cuts $\{X\}$, $\{Y\}$, $\{Z\}$ coincide:
$P\hA_XP=P\,\gA{}^\dagger\hA_Y\,\gA{}\,P=P\hA_YP$, since $\gA{}$ commutes with $P$ and acts
as the identity on its range. The sector weights, the area variance and the
defect computed in \S\ref{sec:quiver} for one cut are therefore those of all
three. More strongly, since $\gA{}\psi=\psi$ for every code state, its reduced
states on $X$, on $Y$ and on $Z$ are identified by the relabelling, and all
entropic quantities agree for the three cuts state by state.

Second, the dibaryons give the
simplest instance of case (3). The semi-invariants of degree $N$ in $X$ alone
are the coefficients of $\det(\sum_it_iX_i)$; no F-term operator acts on them,
so $\cC(1,-1,0)_{(N,0,0)}=\Sym^N\C^3$, of dimension $\binom{N+2}{2}$, and
together with the $Y$ and $Z$ dibaryons it forms $\Sym^N\C^3\otimes\C^3$ under
$SU(3)\times F$, with central character $\omega$; this is the
three-dimensional representation found in~\cite{GRW}.

Third, in the baryonic
sectors with non-trivial central character the code acquires a tensor factor
$\C^3$ on which the exact symmetry acts as a qutrit Pauli group. On this factor
there is a stabilizer structure in the usual sense: the eigenstates of $\gB{}$ are
the codes of definite $\zeta$, those of $\gA{}$ are the node-symmetric
combinations, and the two are mutually unbiased. According to~\cite{GRW},
S-duality acts on $F$ by $\gA{}\to \gA{}^a\gB{}^b$, $\gB{}\to \gA{}^c\gB{}^d$, which on this qutrit is
the action of the Clifford group modulo phases. The relation to the magic functionals of \S\ref{sec:magic} is
the subject of \S\ref{sec:paulimagic}.

At level two, for $N=1,2,3$, the matrix of $\gA{}$ on the code differs from %
the identity by at most $4\times10^{-15}$, numerically.

\subsection{The symmetry Pauli group and the magic functionals}\label{sec:paulimagic}
On the factor $\C^3$ of a baryonic orbit there are now two notions of
non-stabilizerness: the standard one for the qutrit Pauli group $F$, and the
functionals of \S\ref{sec:magic} for an arrow cut. Since here the theory
itself supplies a Pauli group, the functionals, which were built for codes
without one, can be tested against the standard notion. We determine how they are
related. Write $|k\rangle$, $k=0,1,2$, for the three sectors of the orbit, so
that $\gB{}$ is diagonal and $\gA{}|k\rangle=|k+1\rangle$; for the dibaryons these are
the $X$, $Y$ and $Z$ dibaryons, and for definiteness we describe that case.

\paragraph{Locality.} For the cut $\{X\}$ the rephasings $\gB{}$ and $\gC{}$ are
products of a unitary on $X$ and a unitary on $\{Y,Z\}$, and commute with
$\hA$. They are therefore free operations for every $\Lambda_\beta$
(Proposition~\ref{prop:lambdabeta}). The shift $\gA{}$ is not of this form: it
exchanges the two sides and permutes the three cuts. So the Pauli group is not
a product of Pauli groups of the two sides. Correspondingly the algebras of
operators on the orbit that can be realized on one side are not generated by
Pauli operators. The $Y$ and $Z$ dibaryons both have the vacuum on $X$, so the
algebra realized on $X$ is spanned by $P_0=|0\rangle\langle0|$ and $1-P_0$,
and the algebra realized on $\{Y,Z\}$ is its commutant $\C\oplus M_2$. The
centre is generated by $P_0$, which is a projector of rank one and not a
function of any single Pauli operator. This is a code with complementary
recovery and a centre that is not of stabilizer type, although its area
operator vanishes because all the charges are abelian: for $\psi=\sum_kc_k|k\rangle$, with $|\mathrm{vac}\rangle$ the vacuum on $X$,
\begin{equation}
\rho_X=|c_0|^2\,|{\det}\rangle\langle{\det}|\ \oplus\ (1-|c_0|^2)\,|\mathrm{vac}\rangle\langle\mathrm{vac}| ,
\qquad S(X)=H\big(|c_0|^2\big),
\end{equation}
which is entirely the entropy of the syndrome type in the sense of
Proposition~\ref{prop:regionloss}.

\begin{figure}[t]
\centering
\includegraphics[width=0.6\textwidth]{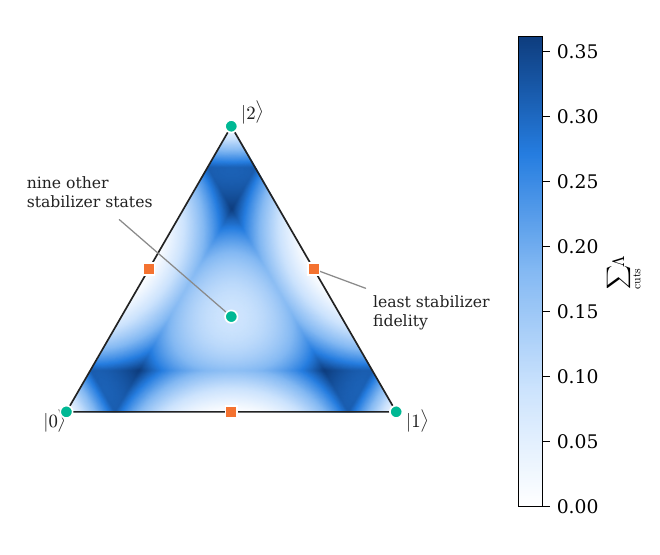}
\caption{The orbit qutrit of the dibaryons. A point of the triangle gives the
probabilities $|c_k|^2$ of the three sectors, and the shading is the flatness
functional summed over the three cuts, which depends only on these
probabilities. It vanishes at the corners, which are the eigenstates of
$\gB$, and at the midpoints of the edges, which include the state of least
stabilizer fidelity. The other nine stabilizer states all lie at the centre,
where it is $0.087$. Stabilizer states of the symmetry group and free states
of the flatness functionals are therefore different sets.}
\label{fig:qutrit}
\end{figure}

\paragraph{Independence.} Neither notion implies the other.
\begin{center}\small
\begin{tabular}{lcccc}
\toprule
state & stabilizer fidelity & $\Lambda$ per cut & capacity per cut & $\Theta$\\
\midrule
$|0\rangle$ (eigenstate of $\gB{}$) & 1 & 0 & 0 & 0\\
$(|0\rangle+|1\rangle+|2\rangle)/\sqrt3$ (eigenstate of $\gA{}$) & 1 & 0.0290 & 0.1068 & $\log3$\\
eigenstate of $\gA{}\gB{}$ & 1 & 0.0290 & 0.1068 & $\log3$\\
$(|1\rangle+|2\rangle)/\sqrt2$ & $2/3$ & 0 & 0 & $\log2$\\
$(|1\rangle-|2\rangle)/\sqrt2$ & $1/2$ & 0 & 0 & $\log2$\\
\bottomrule
\end{tabular}
\end{center}
Here the stabilizer fidelity is the largest overlap with the twelve stabilizer
states of $F$, $\Lambda$ is the flatness functional (equal to $\Lambda_\beta$
for all $\beta$, since $\hA=0$), and $\Theta$ is the type functional of Definition~\ref{def:type} for the three cuts jointly. The eigenstates of
$\gA{}$ are stabilizer states with a non-flat spectrum $(\tfrac13,\tfrac23)$ for
every cut, with $\Lambda=-\log\big((\sqrt{2/3}+\sqrt{1/3})^2/2\big)$ and
capacity $\tfrac29\log^22$. The state $(|1\rangle-|2\rangle)/\sqrt2$ is the
qutrit state of smallest stabilizer fidelity, yet it is a product state for the
cut $\{X\}$ and has flat spectrum $(\tfrac12,\tfrac12)$ for the other two, so
it is free for every $\Lambda_\beta$ and every cut. The reason is the one
given above: flatness refers to a factorization, and $F$ does not respect it.
Figure~\ref{fig:qutrit} shows the flatness functional over the whole qutrit.

\paragraph{What does match.} The comparison becomes exact if the free states
are taken to be those of definite sector rather than of flat spectrum, the
sector-definite endpoint of \S\ref{sec:type}. The relevant quantity is $\Theta$, which unlike
$\Lambda_\beta$ sees superpositions of baryonic charges, although these carry
no area.
\begin{proposition}\label{prop:type}
For any baryonic orbit of $\dP_0$ and a state $\psi=\sum_kc_k|k\rangle\otimes\phi$
with $\phi$ of definite sector, $\psi$ has definite sector for all three cuts
$\{X\}$, $\{Y\}$, $\{Z\}$ if and only if it is supported on a single sector $k$
of the orbit, and the largest fidelity of $\psi$ with such a state is
$\max_k|c_k|^2$. In case (3) of Proposition~\ref{prop:discrete} these are the
eigenstates of $\gB{}$; in case (4), where $\gB{}$ is a scalar on the orbit, the
two conditions differ and what follows applies to case (3).
\end{proposition}
\begin{proof}
The occupations of the three sectors are the cyclic rotations of
$(n_X,n_Y,n_Z)$, which is not constant when $\zeta\ne0$. Two sectors therefore
differ in the occupation of some multiplet, and the cut at that multiplet
assigns them different abelian charges.
\end{proof}
So in a given description the states that are free for the sector-definite
criterion, applied to the orbit of the cut under $\gA{}$, are exactly one of the
four mutually unbiased stabilizer bases. Now the action of S-duality
proposed in~\cite{GRW}, recalled above, permutes the four bases transitively through $SL(2,\Z_3)$. If one grants
that in the dual description labelled by $g\in SL(2,\Z_3)$ the roles of $\gB{}$ and of the cuts
are played by their images, then the states of definite sector in some duality
frame are precisely the twelve stabilizer states of $F$, and
\begin{equation}
-\log\max_{\text{stabilizer }s}|\langle s|\psi\rangle|^2
=\min_g\,\Theta^{(g)}(\psi),\qquad \Theta^{(g)}=-\log\max_k|\langle k_g|\psi\rangle|^2 .
\end{equation}
The stabilizer fidelity of the symmetry Pauli group is thus the type functional
minimized over duality frames. The equality itself is a restatement of the
definition of stabilizer fidelity for a qutrit; the content is the
identification of the four bases with duality frames, which rests on the
proposal of~\cite{GRW} and on the assumption just stated, and concerns
descriptions that are not simultaneously weakly coupled.

\paragraph{Interpretation.} Three points emerge. (i) The functionals
$\Lambda_\beta$ are blind to the baryonic qutrit except through the type
entropy, because abelian sectors have no area; a functional that penalizes
indefinite sector, namely $\Theta$, is needed to see it, and the two endpoints
``flat'' and ``sector-definite'' of \S\ref{sec:magic} genuinely differ on
baryonic states. (ii) Magic with respect to $F$ is invariant under the
Clifford action and hence, on the assumption above, under S-duality, whereas
$\Lambda_\beta$ and $\Theta$ belong to a description. This is the same division as
for Seiberg duality in \S\ref{sec:seiberg}: the code and its symmetry
structure are invariant, the area structure and the factorization are not.
(iii) Within one description the stabilizer states of $F$ other than the
eigenstates of $\gB{}$ are superpositions of dibaryon types with equal weights;
they have maximal type functional $\log3$, while the most magical state for
$F$ has a smaller one. The frame-dependent and frame-independent measures are
therefore not monotonically related, and a bound between them does not exist
on this factor.

\section{The marginal deformation: a family of codes}\label{sec:beta}
This section follows the codes along an exactly marginal deformation, the
$\beta$-deformation, which keeps the theory superconformal and so gives a
one-parameter family of codes in one Fock space. Two things can happen along
such a family. The code dimension can jump, where chiral operators stop or
start being protected; and where it does not, the codes form a vector bundle,
and transport of the logical states around a closed loop of couplings
returns them rotated by a unitary, the holonomy, as in holonomic quantum
computation~\cite{ZanardiRasetti}. The curvature of this bundle is the Berry
curvature of BPS states, proposed in~\cite{CCMP} as a probe of black-hole
microstates; that work names the present setting as an open direction. The
results are: walls at sixth roots of unity, where the code enlarges
(\S\ref{sec:betawalls}), and the positive operator that the deformation
induces on the undeformed code (\S\ref{sec:betalift}); holonomy that is
non-abelian on one logical qubit (\S\ref{sec:betahol}), with its relation
to the gauge theory in \S\ref{sec:betagauge}; the curvature at leading order, in closed form,
as a Chern connection (\S\ref{sec:betacurv}), additive over products at
large rank, with one line an exact coherent state at every rank
(\S\ref{sec:betaprod}); agreement at level one with the curvature of the
conformal manifold (\S\ref{sec:betageom}); no equations of $tt^*$ form
(\S\ref{sec:betatt}); the comparison with~\cite{CCMP}
(\S\ref{sec:betaccmp}); and the next order in the coupling
(\S\ref{sec:betaloop}).

\paragraph{Bundles of states and their curvature.}\label{sec:bgbundle}
When a subspace of a Hilbert space depends on parameters, transport of
states that stays within the subspace and adds no component along it
defines a connection, the Berry connection~\cite{Berry}, and its curvature
is a two-form with values in the operators on the subspace. If the family
is holomorphic, the subspace is a Hermitian holomorphic vector bundle and
the Berry connection is its Chern connection, the unique one compatible
with the metric and the holomorphic structure. For a sub-bundle or a
quotient of a bundle whose curvature is known, the curvature is the
compression of that of the ambient bundle corrected by a term quadratic in
the second fundamental form, negative for sub-bundles and positive for
quotients~\cite{GH}; both propositions on curvature in this paper are
instances.

For conformal field theories the operators of given type form bundles over
the conformal manifold, with the two-point function as metric, and the
connection defined by conformal perturbation theory agrees with the Berry
connection of the corresponding states~\cite{BNPberry}. For chiral
primaries of two-dimensional $(2,2)$ theories and for the Coulomb branch
operators of four-dimensional $\mathcal N=2$ theories the curvature obeys the
$tt^*$ equations, first found in two dimensions~\cite{CecottiVafa} and
established in four in~\cite{Ptt}: it equals the commutator of the
operators of multiplication by the marginal chiral primaries with their
adjoints, up to a multiple of the identity. The Berry connection of the
supersymmetric ground states of quantum mechanics with four supercharges
obeys the same equations when it depends on chiral multiplets~\cite{SonnerTong};
the argument uses a Hamiltonian that commutes with all four supercharges,
its ground states, and parameters in background chiral multiplets of the
same supersymmetry. The chiral primaries of a four-dimensional
$\mathcal N=1$ theory are instead, by the state--operator map, states on
$S^3$ of energy $\Delta$, which the Poincar\'e supercharges change by
$\frac12$, and the gauge coupling and the parameter of the
$\beta$-deformation are couplings of the four-dimensional theory; the
result therefore does not apply to them, and it is consistent with the
absence of $tt^*$ form found in \S\ref{sec:betatt}.
For chiral primaries of three- and four-dimensional theories with four
supercharges no such equations are known~\cite{NP}.

\subsection{The family and its symmetries}\label{sec:betafam}
The theory has an exactly marginal deformation inherited from the
$\beta$-deformation of $\mathcal N=4$,
\begin{equation}\label{eq:Wq}
W_q=\sum_{(ijk)\ \mathrm{even}}\tr\,X_iY_jZ_k
-q\sum_{(ijk)\ \mathrm{odd}}\tr\,X_iY_jZ_k ,
\end{equation}
with $q=1$ the undeformed potential. Applying Definition~\ref{def:final}
with $W_q$ gives a family of codes $\cC(q)$ in a fixed Fock space, the kernels
of $G(q)=\sum_fD_f(q)^\dagger D_f(q)$, which is a quadratic polynomial in
$q,\bar q$. The flavour group is broken to its torus, so the codes split by
flavour content $(n_1,n_2,n_3)$, the numbers of arrows with each flavour
index. The relation of $G(q)$ to the one-loop dilatation operator for $q\ne1$ is
discussed at the end of this section; the statements before that concern
the codes.

Two symmetries reduce the parameter. With $\omega=e^{2\pi i/3}$ (from
\S\ref{sec:betacurv} on, $\omega$ denotes instead the Fubini--Study form),
the diagonal flavour transformation
$X_i\to\omega^{i}X_i$, $Y_j\to\omega^{2j}Y_j$, $Z_k\to Z_k$ multiplies the even
terms of \eqref{eq:Wq} by $\omega^2$ and the odd terms by $\omega$, so
$\cC(\omega q)$ is unitarily equivalent to $\cC(q)$ by a transformation that
preserves the colour sectors; and an odd permutation of the flavours
exchanges the two sums, giving $\cC(1/q)\cong\cC(q)$. The parameter is
therefore $q^3$ up to inversion.

\subsection{Walls}\label{sec:betawalls}
For the $q$-deformation of $\mathcal N=4$ it has long been known that the
chiral ring and the moduli space change at roots of unity~\cite{BJL}, and
recombination of protected operators on special loci of the conformal
manifolds of $\mathcal N=1$ orbifolds is observed at one loop
in~\cite{MPS}. The walls found here are an instance of this for the present
quiver, seen in the code. At level two the code has dimension $83$ for
$q^3=1$, $20$ for $q^3=-1$, $57$ at $q=0$ and $14$ elsewhere.
These dimensions hold for every $N\ge2$, and anywhere in the complex plane
the dimension differs from $14$ only at the sixth roots of unity and at
$q=0$; we prove both statements in Appendix~\ref{app:m-beta}. There a code
state is described by its pairings with the trace words, and the conditions
on the pairings have two terms each and do not involve $N$. The code is
then counted by the connected components of a graph on the words: at
$q\ne0$ a component contributes one state if $\bar q^{\,d}=1$ for an
integer $d\ge0$ attached to it, and none otherwise. At level two there are
$14$ components with $d=0$, $63$ with $d=3$ and $6$ with $d=6$, which gives
$14$, $83$ and $20$. %
The generic code
has content $(6,0,0)$ with multiplicity two, $(3,3,0)$, $(4,1,1)$ and
$(2,2,2)$ with multiplicities one, one and two, and permutations; at
$q^3=-1$ the six permutations of $(4,2,0)$ are added. Within the generic
locus the sector weights vary slowly, and they are discontinuous at the walls: as
$q\to1$ the generic code tends to a $14$-dimensional subcode of $\cC(1)$
whose weights are not those of $\cC(1)$. %
For the maximally mixed code state and the cut $\{X\}$ used in
\S\ref{sec:quiver} the type functional is larger on each wall than at
generic $q$, for $N=2$ and $3$, numerically.

\subsection{The Hamiltonian induced on the undeformed code}\label{sec:betalift}
Near $q=1$ the
$83$ lowest eigenvalues of $G(q)$ are $|1-q|^2\mu_j+O(|1-q|^3)$, uniformly
in the phase of $1-q$, where the $\mu_j$ are the eigenvalues of a positive
operator $h$ on $\cC(1)$: fourteen zeros and $69$ positive values, the smallest of which,
$\mu_{\min}$, is given exactly below; the largest is $5.446$ for $N=2$ and
$7.342$ for $N=3$.
To see this, write $D_f(q)=D_f(1)+(1-q)D_f'$, with $D_f'$ the part of $D_f$
that comes from the odd terms of \eqref{eq:Wq}, so that
$G=G_0+(1-q)G_1+(1-\bar q)G_1^\dagger+|1-q|^2G_2$ with
$G_1=\sum_fD_f(1)^\dagger D_f'$. Since $D_f(1)P=0$, the terms of first
order and those in $(1-q)^2$ and $(1-\bar q)^2$ vanish on $\cC(1)$, and
second-order perturbation theory gives the effective Hamiltonian
\begin{equation}\label{eq:liftop}
h=PG_2P-PG_1^\dagger G_0^+G_1P=P\,D'^\dagger(1-Q)\,D'\,P ,
\end{equation}
with $D'=(D_f')_f$ and $Q$ the projector on the range of
$D(1)=(D_f(1))_f$. It does not depend on the phase of $1-q$, and it is
positive. The compression $PG_2P$ alone has only nine zeros ($N=2,3,4$), so
the term through the excited states is essential. The operator $h$
preserves the flavour content and has the same spectrum on permuted
contents, and we obtain its characteristic polynomial in closed form for
every $N\ge2$ (Appendix~\ref{app:m-beta}). It is $\lambda^2$ on $(6,0,0)$,
$(\lambda-N+1)(\lambda-N-1)$ on $(5,1,0)$, and $\lambda^2(\lambda-a)^2(\lambda-b)$
on $(2,2,2)$, with
\begin{equation*}
a=\frac{9N(N^2-1)(10N^2-3)}{(3N^2-1)(15N^2-1)},\qquad
b=\frac{18(5N^6+2N^4+3N^2-2)}{5N(9N^4-1)} ;
\end{equation*}
on $(3,3,0)$ and $(4,1,1)$ it is $\lambda$ times a quadratic, on $(4,2,0)$
a cubic and on $(3,2,1)$ a quartic. So for every $N\ge2$ the kernel of $h$
has dimension $14$ and the other $69$ eigenvalues are positive; their
multiplicities are six for the permutations of $(5,1,0)$, $(4,2,0)$ and
$(3,2,1)$, three for $(3,3,0)$ and $(4,1,1)$, and two for the root $a$. In
the gauge theory this is the lifting of chiral operators that cease to be
protected, and the gap above $\cC(q)$ closes as $\mu_{\min}|1-q|^2$, where
$\mu_{\min}$ is the smallest root of the quartic of content $(3,2,1)$:
$0.3229$ for $N=2$, $0.7623$ for $N=3$, and $2N/5-493/(240N)+O(N^{-3})$ at
large $N$. Every other positive eigenvalue of $h$ is at least $N/2$.

\paragraph{States that are BPS only on a wall.} The states of $\cC(1)$ that
are lifted for $q\ne1$ can be characterized in two ways.

The first is homological. The chain groups of the Koszul--Tate complex do
not depend on $q$, so the Euler characteristic of each flavour sector is
constant along the family, and a state can leave the degree-zero homology
only together with classes of other degrees. For $N=2$ and $3$, level two
and content $(2,2,2)$, the homology at $q=1$ exceeds the generic homology by
$(3,6,3,0,0)$, three copies of $(1,2,1)$, numerically.
Each of the three chiral operators that are lifted leaves the
homology with two classes of degree one and one of degree two. This is the
recombination of short multiplets into a long one, seen in the complex, the
pattern $(1,2,1)$ being that of a state acted on by two anticommuting
supercharges. The wall $q^3=-1$ does
not affect this flavour sector.

The second is the splitting of the wall code. As $q\to1$ the generic code
has a limit that does not depend on the direction of approach and lies in
$\cC(1)$. The operator $h$ of \eqref{eq:liftop} does not depend on the %
direction, and its kernel has dimension $14$ for every $N\ge2$; since its
zero eigenvalue is isolated, the projector on $\cC(q)$ converges to the
projector on $\ker h$ as $q\to1$ from every direction. The wall code therefore carries a
canonical positive operator $h$, whose kernel is the limit of the generic
code and whose positive eigenspaces are the states that are BPS only on the
wall; its spectrum on each block is given by the characteristic polynomials
above and in Appendix~\ref{app:m-beta}. In
the language of codes, leaving the wall imposes the energy penalty $h$ and
selects the subcode $\ker h$; the logical states removed are those that pair
with classes of higher degree.

\subsection{Holonomy}\label{sec:betahol}
Over the generic locus the codes form a bundle of
rank $14$ with the connection induced by the projectors. The holonomy of a
loop of couplings is the unitary that this transport applies to the logical
states, a logical gate implemented by varying the coupling. It is
trivial in the blocks of content $(6,0,0)$ and $(3,3,0)$, a phase in
$(4,1,1)$, and non-abelian in the two-dimensional block $(2,2,2)$: for
$N=2$, the loops of radius $0.3$ through $q=\frac12$ centred at
$\frac12+0.3i$ and at $0.2$, the second of which encloses the wall at
$q=0$, have eigenphases $(-0.402,-0.197)\pi$ and
$(-0.467,-0.309)\pi$ and commutator of norm $0.0140$. The phases vanish %
with the area of the loop (for a circle
around $q=1$, $-0.126\pi$ at radius $0.3$ and $-0.013\pi$ at radius $0.1$),
so there is curvature and no monodromy concentrated at the wall.

Loops that are contractible in the generic locus and enclose no wall give
small, nearly coaxial rotations of the logical qubit that do not commute
and have non-trivial determinant, for $N=2$ and $3$, numerically.
The restricted holonomy group is a connected Lie
subgroup of $U(2)$, and a connected non-abelian subgroup of $U(2)$ contains
$SU(2)$; with the non-trivial determinant it is all of $U(2)$. Transport
around loops in the space of couplings therefore generates every unitary on
the $(2,2,2)$ logical qubit, although the individual rotations found are
small and nearly coaxial, so that long products are needed. This holonomy is computed with the
free inner product and is not the connection on the conformal manifold of
the interacting theory.

\subsection{Relation to the gauge theory}\label{sec:betagauge}
Three points bear on whether
$G(q)$ is the one-loop dilatation operator and whether the holonomy has a
meaning in the conformal field theory.

\paragraph{Conformality.} For the $\beta$-deformation of $\mathcal N=4$ with gauge
group $SU(N)$ and real $\beta$, with $q=e^{-2\pi i\beta}$ in~\eqref{eq:Wq},
the one-loop condition is
$|h|^2\bigl[1-|1-q|^2/N^2\bigr]=g^2$, where $|1-q|^2=4\sin^2\pi\beta$, in the
normalization of~\cite{MPPSZ},\footnote{Reference~\cite{MPPSZ} writes the
superpotential with $q=e^{i\pi\beta}$, in which the condition reads
$|h|^2\bigl[1-|q-\bar q|^2/N^2\bigr]=g^2$.} with $h$ the overall coefficient of
the superpotential; at
large $N$ and complex $\beta$ the condition involves
$|q|+|q|^{-1}$~\cite{FRT}. For the orbifold the corresponding large-$N$
condition is given in~\cite{MPS}. In each case the effect on our construction
is to multiply $W_q$ by a function of $q$, which rescales $G(q)$ and changes
neither the code nor the projectors, and hence neither the walls nor the
holonomy; the lifting spectrum near $q=1$ is unchanged at leading order,
since the factor is $1+O(|1-q|^2)$. Whether the planar theory is conformal for
complex $\beta$ has been debated in the literature cited in~\cite{MPPSZ}, so
the statements with the firmest footing are those on $|q|=1$.

\paragraph{The code is the space of one-loop chiral primaries.} In~\cite{MPPSZ}
the operators protected at one loop are determined as the combinations
orthogonal, in the tree-level two-point function, to the descendants
obtained from the equations of motion; this is the definition of $\cC(q)$.
As a check, for $\mathcal N=4$ with $SU(N)$ the descendant at weight three is
$q\,T_{123}-\bar q\,T_{132}$ with $T_{123}=\tr\,\Phi_1\Phi_2\Phi_3$,
the free two-point functions satisfy $\langle T_{123},T_{132}\rangle/\langle
T_{123},T_{123}\rangle=-2/(N^2-2)$, which we verified numerically for
$N=2,\ldots,5$, and the orthogonal combination is $T_{123}+\alpha T_{132}$
with $\alpha=\bigl((N^2-2)\bar q^2+2\bigr)/\bigl(N^2-2+2\bar q^2\bigr)$, which
is the coefficient found in~\cite{MPPSZ}. That the one-loop operator on the
whole holomorphic sector is the sum of squares $G(q)$, with the gauge and
self-energy contributions cancelling on the conformal locus as in
$\mathcal N=4$~\cite{BKS,BC}, we take from the literature without having
rederived it for the orbifold; it enters the lifting spectrum but not the
code.

\paragraph{Curvature.} The connection of conformal perturbation theory is the
Berry connection of the corresponding states (\S\ref{sec:bgbundle}), and
for four-dimensional $\mathcal N=1$ chiral primaries its curvature is
expected to be non-trivial~\cite{NP}. The
holonomy computed above is that of the Berry connection of the kernel of $g^2G(q)$ in
the free Fock space. It is independent of $g$: the derivative of the
Hamiltonian and the gaps to the lifted operators are both of order $g^2$, so
the mixing with operators whose anomalous dimensions are small is of order
one. We therefore expect it to be the leading term at weak coupling of the
connection on the chiral-primary bundle in the directions of $q$, up to the
universal abelian part associated with the supercharges in~\cite{NP}; this
identification is an expectation and not a result.

\subsection{The curvature at leading order}\label{sec:betacurv}
The connection can be
evaluated in closed form and identified geometrically. Write $\partial G$ and
$\bar\partial G$ for the derivatives of $G(q)$ with respect to $q$ and $\bar
q$, $G^+$ for the pseudo-inverse and $P$ for the projector on the code.
\begin{proposition}\label{prop:curvature}
(i) The curvature of the code bundle is
\begin{equation}\label{eq:Fformula}
F_{q\bar q}=P\,\partial G\,(G^+)^2\,\bar\partial G\,P
-P\,\bar\partial G\,(G^+)^2\,\partial G\,P ,
\end{equation}
a sum over the lifted states $m$ of
$\langle\psi|\partial G|m\rangle\langle m|\bar\partial G|\psi'\rangle/\gamma_m^2$
for code states $\psi,\psi'$,
minus the same with $\partial$ and $\bar\partial$ exchanged, $\gamma_m$ being
the eigenvalues of $G$.
(ii) The code bundle is isomorphic to the bundle of chiral rings
$\cH^G/I(q)$, where $I(q)$ is the image of multiplication by the F-terms.
$I(q)$ depends holomorphically on $s=\bar q$, a fixed polynomial $f$ defines
a holomorphic section $[f]$, and the connection is the Chern connection of
the metric $g=f^\dagger Pf$:
$F_{s\bar s}=\partial_{\bar s}\bigl(g^{-1}\partial_sg\bigr)$.
\end{proposition}
\begin{proof}
(i) From $GP=0$ one has $\partial P=-G^+\partial G\,P-P\,\partial G\,G^+$,
and $F=P[\partial P,\bar\partial P]P$. (ii) $\cC(q)$ is the orthogonal
complement of $I(q)$, and the orthogonal projection identifies it with the
quotient; the coefficients of $D_f(q)^\dagger$ are antiholomorphic in $q$.
The connection induced by orthogonal projection on the orthogonal complement
of a holomorphic subbundle of a trivial Hermitian bundle is the Chern
connection of the quotient metric.
\end{proof}
\noindent Part (i) is the standard expression of a Berry curvature as a sum
over the states outside the degenerate subspace, with squared energy
denominators (see for instance~\cite{CCMP}), specialized to the kernel of
$G(q)$; what is particular to the present case is that the intermediate
states are the lifted chiral operators of the same free level, with
denominators of the order of the coupling. The metric $g$ is the matrix of tree-level two-point functions of
the one-loop chiral primaries in the classes $[f]$. The two expressions and %
the Wilson loops agree to five digits, numerically. Since $\partial G$ and $G$ carry the same power
of the gauge coupling, \eqref{eq:Fformula} is independent of the coupling.

In units of the Fubini--Study form
$\omega=2\,dx\wedge dy/(1+|q|^2)^2$, $q=x+iy$, the results by flavour content are as follows.
We quote $-iF_{xy}$ and Chern numbers $\frac1{2\pi}\int(-iF)$: the first Chern
class in the orientation of $\bar q$, in which the code bundle is holomorphic;
in the complex orientation of $q$ every sign below is reversed. %

\paragraph{Contents $(6,0,0)$ and $(3,3,0)$.} The curvature vanishes: for every
$N\ge2$ the code is spanned by sections that do not depend on $q$
(Appendix~\ref{app:m-beta}).

\paragraph{Content $(4,1,1)$.} The curvature is $-\omega$ at every point tested,
for $N=2$ and $N=3$, and the first Chern number over the $q$-sphere is $-1$
for every $N\ge2$ (Appendix~\ref{app:m-beta}). The same holds at level one for the
content $(1,1,1)$, where the code is spanned by $\bar q\,E+O$, with $E$ and
$O$ the sums of the even and odd traces; this is the chiral primary whose
descendant is the marginal operator. These logical states are spin-$\frac12$
coherent states on the sphere of couplings.

\paragraph{Content $(2,2,2)$.} The curvature has two distinct eigenvalues, both %
negative; the first Chern number of the rank-two bundle is $-6$ for every
$N\ge2$ (\S\ref{sec:betaprod}). One eigenvalue is close to $-2\omega$,
as for the square of the content-$(1,1,1)$ state; the other varies
between $-2.5\omega$ and $-8.1\omega$ for $N=2$, and is largest near
$q^3=-1$, where lifted states come down. The curvature is finite on the
walls: as $q\to1$ the eigenvalues tend to $(-2.609,-1.855)\,\omega$ for
$N=2$.

\subsection{Products, coherent states and large rank}\label{sec:betaprod}
The eigenvalue close to $-2\omega$ is explained by the limit of large rank,
in which the curvature is additive over products.
\begin{proposition}[products at large $N$]\label{prop:additive}
Fix the level and let $N\to\infty$, for $q$ in a compact subset of the
generic locus on which the gap of $G(q)$ is bounded below uniformly in $N$,
in the normalized basis. Then the code of content $(2,2,2)$ tends to the orthogonal
sum of the line spanned by the square of the level-one state
$v(q)=\bar q\,E+O$ and a line of single-trace states, the curvature is block
diagonal in the limit, and on the first line it equals $-2\omega$. More
generally, a product of $k$ code states of level one whose lines have
curvatures $F_1,\ldots,F_k$ spans in the limit a line of curvature
$F_1+\cdots+F_k$.
\end{proposition}
\begin{proof}
The differential is a derivation and vanishes on the arrows, so the ideal at
level two is exactly $I_2=I_2^{\rm st}+I_1\cdot\cH^G_1$, with $I_2^{\rm st}$
spanned by the single traces $\tr(w\,\partial_fW)$; this holds for
every $N$. As $N\to\infty$ at fixed level the trace relations disappear and
the Gram matrix of single and double traces tends to that of a Fock space
on the single traces: $\cH^G_2\to\cH^{\rm st}_2\oplus\Sym^2\cH^G_1$
isometrically, with corrections of relative order $1/N^2$ in the Gram
matrix. In the limit the orthogonal complement of $I_1\cdot\cH^G_1$ in
$\Sym^2\cH^G_1$ is $\Sym^2\cC_1$. At level one the code has content
$(1,1,1)$ or a permutation of $(3,0,0)$; for content $(2,1,0)$ the three
generators of the ideal have determinant $q^3-1$ in the basis of the three
traces, so the code is empty for $q^3\ne1$. The part of $\Sym^2\cC_1$ of
content $(2,2,2)$ is therefore the line of $v\otimes v$. Since
$\langle v\otimes v|d(v\otimes v)\rangle=2\langle v|dv\rangle$ for a unit
vector $v$, its connection is twice that of $v$, and its curvature is
$-2\omega$. The spaces are finite dimensional and, by hypothesis, the gap of
$G(q)$ is bounded below uniformly in $N$, so the projectors and their derivatives converge. The
same argument applies to $\Sym^k$.
\end{proof}
\paragraph{An exact coherent state at finite rank.} The argument gives corrections that vanish as $N\to\infty$, of
order $1/N^2$ at most. The observed approach is much faster, as $N^{-6}$,
and the reason is a structure that is exact at finite $N$. For every rank
$N\ge2$ the code of content $(2,2,2)$ contains exactly one section
that is a polynomial of degree two in $\bar q$,
\begin{equation}\label{eq:spinone} %
w(q)=\mathfrak a_0+\bar q\,\mathfrak a_1+\bar q^2\mathfrak a_2 ,\qquad
\langle \mathfrak a_i,\mathfrak a_j\rangle=\binom2i\,\delta_{ij}\,\|\mathfrak a_0\|^2 ,
\end{equation}
with $\|\mathfrak a_0\|^2=9(N^2+1)/\bigl(2N^2(N^2-1)^3\bigr)$ when $w$ is normalized by
$\langle\tr A\,\tr B,w\rangle=1$ for two odd traces $A,B$ of content $(1,1,1)$. The proof is in
Appendix~\ref{app:m-beta}: each term of $\|w\|^2$ is a multiple of $(1+|q|^2)^2$. So $w$ is a
spin-one coherent state on the sphere of couplings, as the states of content
$(1,1,1)$ and $(4,1,1)$ are spin-$\frac12$ coherent states, and the line it
spans has curvature exactly $-2\omega$ at every rank. It is not the square
of the level-one state $v=a_0+\bar q\,a_1$: the polynomial $v^2$ has the same
Gram matrix $\mathrm{diag}(1,2,1)$ at every rank, but it does
not lie in the code, and its three coefficients make a fixed angle with
$\mathfrak a_0,\mathfrak a_1,\mathfrak a_2$, of cosine $(N^2-1)^{3/2}/\bigl(N(N^2+1)\bigr)$.
The eigenvalue of the full curvature differs from $-2\omega$ only through the
coupling of this line to the other code state $u$. In the frame $(w,u)$ the %
coupling is of order $N^{-3}$ and enters the eigenvalue
quadratically, which gives $N^{-6}$. Both orders are exact: the components are
$F_{ww}+2=16\,|q^3-1|^2\,|q^2+\bar q|^2/\Delta$ and $|F_{wu}|^2=16\,|A|^2/\Delta^3$
in units of $\omega$, where $\Delta$ and $A$ are polynomials of degree six in $N$ and
$\Delta=3N^6(1+|q|^2)^2(2|q|^8+7|q|^6+12|q|^4+7|q|^2+2)+O(N^4)$
(Appendix~\ref{app:m-beta}); $F_{ww}+2$ vanishes exactly on the walls. The fast approach is therefore a
consequence of \eqref{eq:spinone} and of the weakness of the mixing, and
involves nothing beyond the free inner product. For every $N\ge2$ the
code has a second polynomial section of degree four; the two sections are
linearly independent at every $q$, and so are their leading coefficients, which
span the limit of the code at $q=\infty$. The bundle is therefore
$\mathcal O(-2)\oplus\mathcal O(-4)$, and its first Chern number is $-6$ for every
$N\ge2$ (Appendix~\ref{app:m-beta}). The curvature of the second line is not constant in
the limit: $F_{uu}$ approaches its limit as $1/N^2$, and the limit is
$-4.112$ at $q=\frac12$ and $-4.087$ at $q=0.3+0.6i$, around the mean
$-4$ required by the Chern number.

\paragraph{Level three.} The same analysis at level three and content %
$(3,3,3)$, where the code has rank four for every $N\ge3$, tests whether
the pattern continues. For every $N\ge3$ the polynomial sections are generated
by four sections, of degrees $0$, $3$, $5$ and $9$, which are linearly independent
at every $q$ and have independent leading coefficients, so the bundle is
$\mathcal O\oplus\mathcal O(-3)\oplus\mathcal O(-5)\oplus\mathcal O(-9)$ and its first
Chern number is $-17$ (Appendix~\ref{app:m-beta}). The statement holds for every
$N\ge3$ because the trace words of this content are linearly independent from
$N=3$ on and the conditions on their pairings with a code state do not involve $N$.

The degrees are those expected from additivity. With the lines of degree
$1$ at level one and of degrees $2$ and $4$ at level two, the products of
the marginal primary with the two level-two states have degrees $3=1+2$ and
$5=1+4$, and the remaining line of degree $9$ is the single-trace state of
this level.

The section of degree three, taken orthogonal to the flat one, is close to
a spin-$\frac32$ coherent state but is not one: the deviation of the Gram
matrix of its coefficients from the binomial values $(1,3,3,1)$ decreases
by a factor $5.9$ between $N=3$ and $N=4$, close to $(4/3)^6=5.6$, numerically.
So the exact structure \eqref{eq:spinone} of
level two does not persist at level three, where it is approached at the
rate at which the eigenvalue approaches $-2\omega$ at level two. The
generators of degrees five and nine, and that of degree four at level two,
are not coherent states; their Gram matrices also move toward the binomial
values with $N$, more slowly.

The section of degree zero is a state of the code that does not depend on
$q$. It is present for $N=3$ and for $N=4$, so it is not the product of
determinants $\det X\,\det Y\,\det Z$, which exists only for $N=3$. It can
be identified as follows. A vector lies in $\cC(q)$ for every $q$ if and only
if it is orthogonal to the even and to the odd part of the ideal separately,
that is to the ideal $J$ generated by the F-terms of $E$ and of $O$ taken
as two independent potentials. These F-terms are the monomials $Y_jZ_k$,
$Z_kX_i$, $X_iY_j$ with two different flavour indices, so in the quotient by
$J$ a product of consecutive arrows vanishes unless the flavours agree, and
the only closed paths that survive are the powers of $X_iY_iZ_i$. The flat
states are therefore the harmonic representatives, with respect to $J$, of
products of the single-flavour mesons $\tr\,(X_iY_iZ_i)^k$:
\begin{itemize}[nosep]
\item at content $(3,3,3)$ the only such product is $T_0T_1T_2$, with
$T_i=\tr\,X_iY_iZ_i$, and the flat state is its projection on the
orthogonal complement of $J$;
\item this requires three mutually annihilating blocks, hence $N\ge3$, which
is why there is no flat state at $N=2$, where the code of this content is
empty;
\item the same description accounts for the flat blocks found at level two:
content $(3,3,0)$, of rank one, is $T_0T_1$, and content $(6,0,0)$, of rank
two, is $T_0^2$ and $\tr\,(X_0Y_0Z_0)^2$.
\end{itemize}
The flat state is not
the chiral primary in the class of $T_0T_1T_2$ for the potential $W_q$:
of the projection of $T_0T_1T_2$ on $\cC(q)$ it carries the fraction $0.91$
at $q=\frac12$ for $N=3$, and $0.975$ for $N=4$, numerically. The component of
$T_0T_1T_2$ in $J$ decreases with $N$, as it should if the product of
single traces becomes the flat state at large $N$.
The two differ because $J$ is larger than the ideal of $W_q$: the flat state
is $T_0T_1T_2$ corrected by descendants of both potentials, and the
primary of $W_q$ by descendants of the one combination $E-qO$. The
complement of $J$ at this content is one-dimensional for every $N\ge3$:
every trace word other than $T_0T_1T_2$ has two consecutive arrows of
different flavours and lies in $J$, and $T_0T_1T_2$ does not, since at
$X_i=Y_i=Z_i=E_{ii}$ every generator of $J$ vanishes and $T_0T_1T_2=1$. The
normalized $T_0T_1T_2$ has overlap
$\bigl[(N^2-1)(N^2-4)/\bigl(N^2(N^2-2)\bigr)\bigr]^{3/2}$ with the flat state,
which is $1-9/(2N^2)+O(N^{-4})$ at large $N$.

\subsection{Comparison with the geometry of the conformal manifold}\label{sec:betageom}
The curvatures found above can be compared with the geometry of the conformal manifold.
Near the free point the conformal manifold is a K\"ahler quotient of the space
of couplings~\cite{GKSTW}; on the two coefficients of $W_q$ this is
$\mathbb{CP}^1$ with a multiple of the Fubini--Study metric, with coordinate
$q$. The potential $W_q=E-qO$ spans a line $L_W$ with curvature $+\omega$, a
tangent vector is a homomorphism from $L_W$ to its complement, so the
tangent bundle is $L_W^*\otimes\cC_{(1,1,1)}$, with curvature
$-\omega-\omega=-2\omega$ and Chern number $-2$ in the orientation of $\bar q$
used here ($+2$ in the complex orientation of $q$):
the Ricci form of the Fubini--Study metric. The code bundle at level one,
twisted by the line of the potential, thus reproduces the curvature of the
leading-order Zamolodchikov metric, as the identification of marginal
operators with tangent vectors requires~\cite{NP}. This is a check of the
identification of the code connection with the connection of conformal
perturbation theory, at the level of the marginal operator.

\subsection{Comparison with equations of $tt^*$ form}\label{sec:betatt}
For $\mathcal N=2$
theories the curvature of the chiral-primary bundles is a combination of
the commutator $[C_i,\bar C_{\bar\jmath}]$ and of $g_{i\bar\jmath}$ times
the identity, with a coefficient depending on the R-charge, where
$C_i$ is the chiral-ring multiplication by the primary of the marginal
operator and $g_{i\bar\jmath}$ its two-point function; for $\mathcal N=1$ it
is stated in~\cite{NP} that no such equations are known. In the cases
treated in~\cite{CCMP} the curvature of half-BPS states has this form, and
for $\mathcal N=4$ Yang--Mills the commutator is a multiple of the identity
that cancels the metric term. Such an equation would fix the curvature, and
with it the holonomy of the code, from chiral-ring data alone, without the
lifted states of \eqref{eq:Fformula}. Here every term can
be computed. Let $\hat\varphi$ be the unit-norm state of the level-one code,
$C$ the multiplication by $\hat\varphi$ followed by projection on the code
(a map from $\cC_n$ to $\cC_{n+1}$), and $X=[C,C^\dagger]$. The norm of the
marginal primary is proportional to the Fubini--Study density, so an
equation of the above form would read, on the code at level $n$,
\begin{equation}\label{eq:ttform}
F/\omega=\alpha_n\,\mathbf 1+\beta\,X ,
\end{equation}
with constants $\alpha_n$ and a constant $\beta$ common to all levels. We
computed $X$ at levels one and two for $N=2$ and $N=3$ from the codes of %
content $(n,n,n)$ up to level three, built independently as in
\S\ref{sec:nonab}; they reproduce the curvature above.

\paragraph{The ring is truncated at $N=2$.} For generic $q$ the code at level three and content $(3,3,3)$ is
empty for $N=2$: the dimensions at levels one, two, three are $(1,2,0)$,
against $(1,5,11)$ at $q=1$, $(1,2,1)$ at $q=-1$ and $(3,12,22)$ at $q=0$. The
marginal primary is nilpotent of order three in the chiral ring, and
$X=CC^\dagger$ on $\cC_2$, a projector on the class of $\hat\varphi^2$ times
$x(q)=\|P\hat\varphi^2\|^2$.

\paragraph{The norm of the square varies.} $x(q)$ is not constant. It is a
rational function of $N$, $|q|^2$ and $\mathrm{Re}\,q^3$, given in
Appendix~\ref{app:m-beta}; for example
$x(\frac12)=450(N^2-1)^3(197N^2+346)/\bigl(N^2(44325N^6+20925N^4+22950N^2-7442)\bigr)$,
which exceeds $x(\frac13)$ for every $N\ge2$.

\paragraph{Level one.} Here $X=1-x(q)$, while $F/\omega=-1$ for all $q$. Equation
\eqref{eq:ttform} then requires $\beta=0$.

\paragraph{Level two.} Here $F$ and $X$ do not commute, numerically, and the
commutator is comparable with $F/\omega$ itself, at five points of the
generic locus for $N=2$. %
So $F$
is not of the form \eqref{eq:ttform} for any $\alpha_2$ and $\beta$; and
with $\beta=0$ it would have to be a multiple of the identity, which it is
not. The last step is exact for every $N\ge2$: at $q=\frac12$ the coupling
of \S\ref{sec:betaprod} is, in units of $\omega$,
\begin{equation*}
|F_{wu}|^2=\frac{32\,(1730475N^6+454275N^4+1300725N^2-731939)^2}{(44325N^6+20925N^4+22950N^2-7442)^3}>0 .
\end{equation*}
With the exact statement at level one this proves that \eqref{eq:ttform}
fails for every $N\ge2$.

\paragraph{Rank three.} For $N=3$ the code dimensions at levels one, two,
three are $(1,2,4)$ at generic $q$, so the ring is not truncated at level
three and both terms of $X$ contribute. The conclusion is the same: the
commutator is smaller than at $N=2$, but the curvature is not a function of
$X$, numerically.

\paragraph{Conclusion.} In this example, for every $N\ge2$ and at leading order in the coupling, the curvature
of the chiral-primary bundles in the direction of $q$ is not given by an
equation of the $\mathcal N=2$ form, with or without a twist of the bundles
by powers of the line $L_W$, which only shifts $\alpha_n$. What replaces it
is \eqref{eq:Fformula}: the curvature is produced by the states that are
lifted with small anomalous dimension, and these have no counterpart when the
one-loop mixing matrix depends on the marginal couplings only through an
overall factor. The same conclusion follows from counting powers of the
coupling: the curvature is of order one in the coordinate $q$ at arbitrarily
weak coupling, while the two-point function of the marginal operator, and
with it both terms of the $\mathcal N=2$ equation, is proportional to
$g^2N$.

\paragraph{Scope.} The failure of \eqref{eq:ttform} is proved for every
$N\ge2$ from levels one and two; the sizes of the commutator, for $N=2$
and $N=3$, are numerical. The statement concerns one
direction on the conformal manifold, and it rests on
the identification of the code connection with the connection of
conformal perturbation theory, checked above for the marginal operator.

\subsection{Relation to the Berry curvature of BPS microstates}\label{sec:betaccmp}
The Berry curvature of BPS states under deformations of the couplings is
proposed in~\cite{CCMP} as a means of distinguishing black-hole microstates,
for which it is expected to resemble a random matrix, from states dual to
horizonless geometries, for which it should be structured. We collect here
how the results of this section relate to that work.

\paragraph{What is computed and left open there.} In~\cite{CCMP} the
curvature is obtained for the half-BPS states of the D1--D5 theory, where it
is block diagonal and of $tt^*$ form; for half- and quarter-BPS states of
$\mathcal N=4$ Yang--Mills in the direction of the gauge coupling, where it
vanishes at any coupling and rank; and for supersymmetric SYK models, where
it is random and its first Chern numbers over spheres of couplings grow
exponentially. States with less supersymmetry in $\mathcal N=4$ are left
open because the Ward identities used do not suffice. Among other moduli
spaces, $\mathcal N=1$ holographic theories and the $\beta$-deformation of
$\mathcal N=4$ are named, with the remarks that many quarter-BPS states are
lifted along the $\beta$-deformation, that new BPS states appear at rational
values of the real part of $\beta$, which could be sources of curvature, and
that Chern numbers could be computed there.

\paragraph{What the present computation adds.} We work with an
$\mathcal N=1$ orbifold of $\mathcal N=4$, along its $\beta$-deformation, at
weak coupling and low level. The difficulty with integrated correlators does
not arise, because at leading order the curvature is a problem of degenerate
perturbation theory inside one level of the free theory: the code is the
kernel of the one-loop operator, the intermediate states of
\eqref{eq:Fformula} are the chiral operators of the same level that are
lifted, and the result does not depend on the coupling. Four statements can
then be set against the expectations of~\cite{CCMP}.

First, the curvature of these light states is neither zero nor random. It is
built from coherent states on the sphere of couplings, with first Chern
numbers $-1$, $-6$ and $-17$ in the blocks computed, at every rank at which the
trace words of the block are independent, and it is additive over
products at large $N$. This is the structured behaviour expected of states
below the black-hole threshold, in a case where the curvature does not
vanish.

Second, the points where new BPS states appear are, in the present family,
$q^3=\pm1$ and $q=0$, and at level two there are no others, at any rank
(\S\ref{sec:betawalls}). They are not sources of curvature for the bundle of
states that are BPS at generic $q$: the curvature of that bundle has a finite
limit on the walls, and the holonomy around a wall tends to the identity with
the size of the loop (\S\ref{sec:betahol}, \S\ref{sec:betacurv}). The Chern
numbers are carried by a smooth curvature, proportional to the
Fubini--Study form in the simplest blocks, and not by the special points.
The states that are BPS only on a wall (\S\ref{sec:betalift}) are not part
of this bundle. The spectral projector
on the $83$ lowest states is smooth across $q=1$, so a bundle that includes
them has no singularity there either.

Third, the lifting of BPS states is what generates the curvature. Near the
free point the conformal manifold has coordinates $(\tau,q)$, and on it the
one-loop operator in the holomorphic sector is $g^2c(q,N)\,G(q)$, with
$c(q,N)$ fixed by the condition of conformality (\S\ref{sec:betagauge}). The
projector on its kernel is $P(q)$, independent of $\tau$. Hence, at leading
order, the components $F_{\tau\bar\tau}$, $F_{\tau\bar q}$ and $F_{q\bar\tau}$
of the curvature vanish identically, and $F_{q\bar q}$ does not depend on
$\tau$. The vanishing in the direction of the gauge coupling is thus
immediate at this order, and consistent with the vanishing found for
$\mathcal N=4$ at any coupling in~\cite{CCMP}; what is involved beyond leading order, and the part of it that can be
settled, are the subject of \S\ref{sec:betaloop}. In the
direction of $q$ the kernel rotates inside the free level, at a rate that is
of order one however small the coupling.

Fourth, the curvature is not of the $tt^*$ form that holds in the cases
of~\cite{CCMP} with more supersymmetry (\S\ref{sec:betatt}).

\paragraph{Limits of the comparison.} Our statements are at leading order
in the coupling and for one complex direction of the conformal manifold.
Within these limits the following hold for every $N\ge2$, or every
$N\ge3$ at level three: the code dimensions on and off the walls, the
operator that lifts the states of the wall $q=1$, the binomial Gram matrix
of the spin-one line and the order of its coupling to the other code state,
the first Chern numbers, and the failure of the $tt^*$ form. The values of
the curvature at given points are computed numerically, for $N\le10$ at
level two and $N\le4$ at level three, and the holonomy is computed for
$N=2$ and $3$. The vanishing in the direction of the gauge
coupling is a statement about the leading order only, and rests on the form
of the one-loop operator, which we take from the literature
(\S\ref{sec:betagauge}); for the operators of length two of the parent
$\beta$-deformed theory it fails at two loops when $q\ne1$,
by~\eqref{eq:Ftwoloop}.

\subsection{Beyond leading order: gaugino bilinears and the gauge coupling}\label{sec:betaloop}
A dependence of the code on the gauge coupling can first appear at the next
order. Write the dilatation operator on a free level as
$H=g^2H_2+g^3H_3+g^4H_4+\cdots$, with $H_2$ proportional to $G(q)$ on
holomorphic scalar operators. A Lorentz-singlet bilinear in the gaugino
$\lambda_\alpha$ of a node has the classical dimension and $R$-charge of
three scalars around a triangle of the quiver, so that level $n$ acquires
sectors with $3(n-k)$ scalars and $2k$ gauginos; the term $H_3$ exchanges
three scalars with two gauginos, and is the form taken in the dilatation
operator by the Konishi anomaly~\cite{Konishi,CDSW}. We show that the mixing
with gaugino bilinears is settled by an argument on the supercharge, compute
the effect of the anomaly on the complex at level one, and state what
remains.

\paragraph{The supercharge.} We use $H=\{Q,Q^\dagger\}$.
At leading order $Q=g\,\delta$, the Koszul--Tate differential of
\S\ref{sec:qcoh}. It is then enough to know the supercharge one order
further,
\begin{equation}
Q=g\,\delta+g^3\bigl(Q_3^{A}+Q_3^{S}\bigr)+\cdots ,
\end{equation}
which is a one-loop computation and gives $H$ through order $g^4$. The
term $Q_3^{A}$ is the anomaly: for an arrow $a$ from the node $s$ to the node
$t$, with gauge group $SU(N)$ at the nodes,
\begin{equation}\label{eq:konishi}
Q\,\tr\theta_a\phi_a=g\,\tr\phi_a\frac{\partial W}{\partial\phi_a}
+\kappa\,g^3N\bigl(S_s+S_t\bigr),\qquad S_v=\tr\lambda_v^\alpha\lambda_{v\alpha},
\end{equation}
with $\kappa=1/32\pi^2$ when the gauge coupling is absorbed in the field
strength. This is the anomaly of~\cite{Konishi} in the form of eqs.~(3.4)
and~(3.14) of~\cite{CDSW}, which are written there for an adjoint field,
$\frac{1}{32\pi^2}\bigl[(W_\alpha W^\alpha)_{il}\delta_{jk}+(W_\alpha W^\alpha)_{jk}\delta_{il}
-2(W_\alpha)_{il}(W^\alpha)_{jk}\bigr]$ being inserted in place of the pair
$\bar\Phi_{ij}\Phi_{kl}$; the extension to bifundamental fields is stated
in~\cite{CDSW} to be direct and~\eqref{eq:konishi} is our transcription of
it, the two indices of the arrow carrying the field strengths of its two
nodes and the term with two traces vanishing for special unitary nodes. In
general $Q_3^{A}$ removes an antifield $\theta_a$ and a field $\phi_a$ and
inserts this expression. It is shown in~\cite{CDSW}, for the adjoint theory,
that the anomaly has no further corrections among chiral operators, the
contributions of higher loops being scheme dependent and not chiral. The
term $Q_3^{S}$, the one-loop correction to the action of the supercharge on
$\theta_a$ within the scalar sector, is of that kind.

\begin{proposition}\label{prop:nogaugino}
Let $P$ project on the code $\cC_0(q)$ in a sector of scalar operators.
Then $H_3P=0$: at first order in the coupling beyond the leading one, the
states of the code do not mix with operators containing gaugino bilinears.
\end{proposition}
\begin{proof}
The supercharge $Q$ lowers by $\frac12$ the component of the spin under which
$\theta_a$ has weight $\frac12$ and $\phi_a$ and the singlet bilinears have
weight $0$; none of the letters of the level has negative weight, the
covariant derivatives $D_{\alpha\dot\alpha}\phi_a$ that enter at higher levels,
and impose there the relations by which the gaugino commutes with the
scalars in the chiral ring~\cite{CDSW}, having weight $\frac12$ or more. Hence, to
every order, $Q$ lowers the homological degree by one and annihilates degree
zero, and on degree zero $H=QQ^\dagger$. The term of order $g^3$ is
$\delta\,Q_3^\dagger+Q_3\,\delta^\dagger$. On a state of the code
$\delta^\dagger$ vanishes. The adjoint of $Q_3^{A}$ removes a gaugino
bilinear, and vanishes on a state of scalars; the adjoint of $Q_3^{S}$
contributes to $H_4$ and not to $H_3$, since it does not change the length.
\end{proof}
The anomaly therefore acts on the ideal and not on the code. Operators of
the form $\phi\,\partial W$, which are descendants at leading order, mix with
gaugino bilinears; the chiral primaries do not, and the second-order terms
that would pass through $H_3$ vanish for the same reason.

\paragraph{The complex at level one.} With the anomaly included the complex
can be computed directly at level one, in the sector of
flavour weight $(1,1,1)$. Degree zero consists of
the six operators $\tr X_iY_jZ_k$ with $ijk$ a permutation and the three
bilinears $S_v$; degree one of the nine states $\tr\theta_a\phi_a$. The
ranks do not depend on $N$ or on $\kappa\ne0$:
\begin{center}
\begin{tabular}{lcccc}
\toprule
& \multicolumn{2}{c}{degree-zero classes} & \multicolumn{2}{c}{closed in degree one}\\
& classical & with anomaly & classical & with anomaly\\
\midrule
$q$ generic, $q=\pm1$ & $1+3$ & $1+1$ & $4$ & $2$\\
$q=0$ & $3+3$ & $3+1$ & $6$ & $4$\\
\bottomrule
\end{tabular}
\end{center}
where $a+b$ denotes $a$ scalar classes and $b$ classes with gauginos. The
closed states of degree one are the currents of the symmetries of $W_q$: the
two flavour rotations, and the two rotations of $X$, $Y$, $Z$ by phases of
product one, which are the relative abelian factors of
\S\ref{sec:abelian}. The latter two are anomalous. They cease to be closed
and are paired with two combinations of the $S_v$ of vanishing sum, which
cease to be classes; this is recombination of the kind found on the walls in
\S\ref{sec:betalift}, here with the coupling as parameter and with the Euler
characteristic again unchanged. The scalar code is not affected, in
agreement with Proposition~\ref{prop:nogaugino}. One class with gauginos
survives, represented by $S_0+S_1+S_2$ together with an admixture of scalars
of order $g^2$ lying in the ideal. The two classes of degree zero are the
two marginal operators: the state of the code is the deformation in the
direction of $q$, and the surviving bilinear is the gauge coupling.

\paragraph{Nilpotency and unitary nodes.} With unitary nodes the complex
contains the generators $\tr c^*_v$, with $\delta\,\tr c^*_v=\tr\mu_v$. The
anomaly of $\tr\mu_v$ is $3\kappa N$ times the difference of the two
bilinears at the other two nodes, together with terms bilinear in the
abelian gauginos, and no state of degree one with gauginos at this level
cancels it. The corrected supercharge therefore
does not square to zero on $\tr c^*_v$ for the two relative abelian
factors: this is the mixed anomaly of \S\ref{sec:abelian}, appearing as an
obstruction to the complex with unitary nodes beyond leading order, and the
computation above is made with special unitary nodes for that reason. At
leading order the distinction does not arise.

\paragraph{What remains.} After Proposition~\ref{prop:nogaugino} the
dependence of the code on the gauge coupling is governed at the next order
by the block $(1-P)H_4P$, to which only $Q_3^{S}$ contributes, since
$H_4P=\delta\,Q_3^{S\dagger}P$. Equivalently, in a scheme in which the
chiral ring relations are holomorphic in the couplings, the ideal is
independent of the gauge coupling, the bundle of codes is the quotient
$V/I(q)$ as in Proposition~\ref{prop:curvature}, and all dependence on the
gauge coupling is carried by the corrections to the two-point function that
serves as metric. At one loop the correction to the two-point function of
holomorphic scalar operators is, on the conformal locus, given by the
interaction of the superpotential alone, the remaining diagrams
cancelling as in~\cite{DFS}; if, as this suggests, its finite part is
proportional to $G(q)$ as its logarithm is, then it preserves the ideal and
its orthogonal complement, and the code does not move at this order either.
In the $\beta$-deformed $\mathcal N=4$ theory the two- and three-point
functions of the chiral primaries examined receive no correction at this
order~\cite{FreedmanGursoy,PSZ}, and in the sectors examined the protected
combinations fixed at tree level remain protected at the next order~\cite{MPPSZ}.
The first dependence on the gauge coupling then comes from the finite
part of the two-loop two-point functions of the chiral primaries: for a
block of rank one the curvature in the direction of the gauge coupling is
$-\partial_\tau\partial_{\bar\tau}$ of the logarithm of that normalization.
For $\mathcal N=4$ the two-point functions of the
operators concerned are not renormalized and the result of~\cite{CCMP} is
recovered. For the $\beta$-deformed theory with gauge group $SU(N)$ the
finite part is known for $\tr\Phi_1^2$ and $\tr\Phi_1\Phi_2$~\cite{PSZ}. Each
is the only chiral operator of its charges and dimension, so there is no
mixing and the block has rank one. Relative to tree level the normalization
is $1+\delta$, with $\delta$ proportional to $\zeta(3)\,|h|^4N^2$ times
$\frac{N^2-4}{N^2}\sin^2\pi\beta\bigl(\frac{N^2-1}{N^2}\sin^2\pi\beta-1\bigr)$
and $\frac{N^2-4}{N^4}\sin^4\pi\beta$ respectively, where $q=e^{-2\pi i\beta}$.
On the conformal locus $|h|^2=g^2/(1-4\sin^2\pi\beta/N^2)$ through two
loops~\cite{PSZ}, so at fixed $q$ one has $\delta\propto g^4\propto(\mathrm{Im}\,\tau)^{-2}$ and
\begin{equation}\label{eq:Ftwoloop}
F_{\tau\bar\tau}(q)-F_{\tau\bar\tau}(1)=-\partial_\tau\partial_{\bar\tau}\log(1+\delta)
=-\frac{6\,\delta}{4\,(\mathrm{Im}\,\tau)^2}\bigl(1+O(g^2)\bigr).
\end{equation}
In units of $d\tau\wedge d\bar\tau/4(\mathrm{Im}\,\tau)^2$ this component is $-6\delta$. It is of order
$(g^2N)^2$ for $\tr\Phi_1^2$, where it survives at large $N$ with
$\delta\propto\sin^2\pi\beta\cos^2\pi\beta=|1-q^2|^2/16$, and of order
$(g^2N)^2/N^2$ for $\tr\Phi_1\Phi_2$. Both vanish at $q=1$, as the statement for
$\mathcal N=4$ requires, and at $N=2$, where $d_{abc}=0$ and the deformed
theory is $\mathcal N=4$. The overall constant of $\delta$ and its sign
relative to tree level are not given in~\cite{PSZ} (the two corrections have
the same sign), so only the orders and the zeros are asserted. A finite
normalization depends on the scheme, but its first non-vanishing term is
unchanged by redefinitions of the couplings, a holomorphic rescaling of the
operator drops out of $\partial_\tau\partial_{\bar\tau}\log$, and the
dependence on $q$ comes from a diagram with chiral vertices only, the
renormalization of the fields being that of $\mathcal N=4$~\cite{PSZ}. We
assume that the operators so normalized are holomorphic sections up to
factors of these kinds. The parent operators of length two have no image
in the orbifold, whose invariants have length divisible by three
(\S\ref{sec:open}).

\paragraph{A check in the planar $\mathcal N=4$ theory.} For $q=1$ and in
the planar limit the two-loop operator is known: Table~1 of~\cite{Bsu23}
gives it for the sector of three scalars and two gauginos, together with
the term of order $g^3$, which exchanges three scalars for two gauginos
through the tensor $\varepsilon^{abc}$. Let $h_{l}=1-P_{l,l+1}$ be the
one-loop density on the link $l$, with $P$ the transposition. With the
coupling normalized as there, the part of the two-loop density acting on
three adjacent scalars is, as we read the table,
\begin{equation}
-2+\tfrac32\bigl(P_{12}+P_{23}\bigr)-\tfrac12\bigl(P_{12}P_{23}+P_{23}P_{12}\bigr)
=-\tfrac12\bigl(h_1h_2+h_2h_1\bigr)-\tfrac12\bigl(h_1+h_2\bigr),
\end{equation}
up to a multiple of the one-loop operator that redefines the coupling.
The planar code at $q=1$ consists of the states annihilated by every
$h_l$, the symmetric ones. They are annihilated by the term of order $g^3$,
in agreement with Proposition~\ref{prop:nogaugino}, and by the two-loop
density acting from the left, so that in this scheme $H_4P=0$ and not only
$PH_4P=0$: the code does not move, as~\cite{CCMP} requires.

The check is
limited. Among the coefficients of the table that the symmetry algebra
leaves free, four have no effect on the energies and only rotate the
eigenstates~\cite{Bsu23}; this is the scheme dependence noted above, and it
is the reason that the dependence of the code on the gauge coupling cannot
be read from the dilatation operator alone. The results of~\cite{Bsu23} are
planar and for $q=1$. They also assume states at least as long as the range
of the interaction, which at two loops is three sites: on shorter states an
interaction that is not planar in general can become planar by passing
around the trace, as the structure of eq.~(4.17) of~\cite{Bsu23}, written there in the
notation of~\cite{BKS}, does on states of length two, and the operator is then different (eq.~(4.16)
there). The single traces of level one, of length three, are at this
boundary, as are the products of two such traces at level two. Short
operators and small rank both lie outside the range of the planar
asymptotic operator, and the codes computed here are of this kind, so the
check concerns the structure and does not replace the computation at finite
$N$.

The step from one loop
to two is therefore not removed by the use of the supercharge, but it is
reduced to a single quantity, the two-loop normalization of the chiral
primaries, and the mixing with gauginos is disposed of.

\section{Supersymmetry and protection: $\mathcal N=4$, $2$ and $1$}\label{sec:susy}
It is suggested in~\cite{BCCCZ} that the number of conserved supercharges
should correspond, in the language of codes, to the degree of protection
and, inversely, to the freedom of logical operations. In the codes of this paper supersymmetry decides
membership: the code states are protected chiral operators, and an operator
that a deformation lifts (gives an anomalous dimension) leaves the code. The
comparison asks how the size of the code, the errors it corrects and its
holonomy depend on the number of supercharges. The construction of
this paper allows the suggestion to be examined in three theories that are
orbifolds of one another and treated by the same computation: the $\mathcal N=4$
theory with gauge group $U(N)$, the $\mathcal N=2$ quiver of
$\C^2/\Z_2\times\C$, and the $\mathcal N=1$ quiver of $\C^3/\Z_3$; the mass
deformation of the first to $\mathcal N=2^*$ is treated in
\S\ref{sec:n2star}. The
second has a marginal direction that preserves $\mathcal N=2$, the ratio of
its two gauge couplings, and this is the case of main interest. The
results are for $N=2$ and $N=3$ at levels one and two, that is for operators
of dimension three and six.

\paragraph{Supersymmetry multiplets.}\label{sec:bgsusy}
In the language of four supercharges, a theory with eight has for each
gauge group a vector multiplet, which contains an adjoint chiral field,
and matter in hypermultiplets, each a pair of chiral fields in conjugate
representations. Gauge-invariant polynomials in the adjoint scalars alone
are the \emph{Coulomb branch} operators; they are the chiral primaries of
the larger algebra and the operators to which the $tt^*$ equations apply.
Polynomials in the hypermultiplet scalars are \emph{Higgs branch}
operators, and mixed ones are protected, when they are, only as chiral
operators of a subalgebra with four supercharges. The $\mathcal N=4$ theory
is the case of one hypermultiplet in the adjoint, and its orbifold by
$\Z_2$ is the $\mathcal N=2$ quiver of this section.

\subsection{The three theories and their codes}
The $\mathcal N=4$ theory is the quiver with one node, three loops $X,Y,Z$
and $W=\tr X[Y,Z]$; its deformation $\tr XYZ-q\,\tr XZY$ preserves
$\mathcal N=1$. The quiver of $\C^2/\Z_2\times\C$ has two nodes, an adjoint
$Z_v$ at each, and arrows $X_{01},Y_{01}$ and $X_{10},Y_{10}$ between them,
with
\begin{equation}\label{eq:Wkappa}
W_\kappa=\tr Z_0\bigl(X_{01}Y_{10}-Y_{01}X_{10}\bigr)
+\kappa\,\tr Z_1\bigl(X_{10}Y_{01}-Y_{10}X_{01}\bigr).
\end{equation}
With canonically normalized fields $\kappa=g_1/g_0$ is the ratio of the
gauge couplings; $\kappa=1$ is the orbifold point, and every $\kappa$
preserves $\mathcal N=2$. The same quiver has a deformation that preserves
only $\mathcal N=1$, in which the second term of each bracket is multiplied
by $q$. For each theory the code is the complement of the F-term ideal in
the gauge invariants of a given dimension, as in
Definition~\ref{def:quiver}. The dimensions are as follows; the entries
for $\C^3/\Z_3$ reproduce those of \S\ref{sec:betawalls}.
\begin{center}\small
\begin{tabular}{llcccc}
\toprule
& & invariants & undeformed & $\mathcal N=2$ direction & $\mathcal N=1$ direction\\
\midrule
$\mathcal N=4$, one node & $N=2$ & $29,\ 328$ & $28,\ 236$ & & $13,\ 27$\\
& $N=3$ & $39,\ 819$ & $38,\ 562$ & & $23,\ 85$\\
$\C^2/\Z_2\times\C$ & $N=2$ & $24,\ 479$ & $17,\ 142$ & $17,\ 142$ & $13,\ 52$\\
& $N=3$ & $26,\ 741$ & $19,\ 262$ & $19,\ 262$ & $15,\ 111$\\
$\C^3/\Z_3$ & $N=2,3$ & $27,\ 756$ & $10,\ 83$ & & $4,\ 14$\\
\bottomrule
\end{tabular}
\end{center}
Each entry gives levels one and two; the deformed columns are for generic
values of the parameter. Two things are seen. At the undeformed point the
fraction of the invariants that is protected increases with the
supersymmetry: at level two and $N=2$ it is $0.72$, $0.30$ and $0.11$.
And under a deformation that preserves only $\mathcal N=1$ most of the code
is lost in every case (at level two and $N=2$, $27$ of $236$, $52$ of $142$
and $14$ of $83$ states remain), whereas along the direction that preserves
$\mathcal N=2$ nothing is lost.

\subsection{The $\mathcal N=2$ marginal line}
\begin{proposition}\label{prop:n2line} %
For the quiver of $\C^2/\Z_2\times\C$ with the potential~\eqref{eq:Wkappa}
and any $\kappa\ne0$, in every sector,
\begin{equation}
\cC(\kappa)=\bar\kappa^{\,-N_{Z_1}}\,\cC(1),
\end{equation}
where $N_{Z_1}$ is the number operator of the adjoint at the second node.
In particular the dimension of the code does not depend on $\kappa$, and
the line has no walls other than $\kappa=0$ and $\kappa=\infty$.
\end{proposition}
\begin{proof}
$W_\kappa(Z_0,Z_1)=W_1(Z_0,\kappa Z_1)$, so the ideal of $W_\kappa$ is the
image of the ideal of $W_1$ under the invertible map $\kappa^{N_{Z_1}}$,
which is diagonal on monomials and preserves gauge invariance. The
orthogonal complement of the image of a subspace under an invertible map
$D$ is the image of its orthogonal complement under $(D^\dagger)^{-1}$.
\end{proof}
The statement is verified numerically to $10^{-15}$ in every sector at
levels one and two for $N=2,3$. At $\kappa=0$ the second adjoint decouples
and the code is larger ($18$ and $177$ for $N=2$). In contrast with the
deformation of \S\ref{sec:beta}, no state is lifted: the states that are
protected at the orbifold point remain so, and the family is generated by a
number operator.

The simplest state that moves is at level one. In the sector with one
adjoint and the pair $X_{01},X_{10}$, the invariants are $\tr Z_0\,\tr
X_{01}X_{10}$, $\tr Z_1\,\tr X_{01}X_{10}$, $\tr Z_0X_{01}X_{10}$ and $\tr
Z_1X_{10}X_{01}$, the ideal is spanned by $\tr Z_0X_{01}X_{10}-\kappa\,\tr
Z_1X_{10}X_{01}$, and the code contains the state
$\bar\kappa\,\tr Z_0X_{01}X_{10}+\tr Z_1X_{10}X_{01}$. Like the marginal
operator of \S\ref{sec:betacurv} it is a coherent state of spin $\frac12$
in the parameter.

\subsection{Curvature in the gauge couplings}
The parameter $\kappa$ is not a holomorphic coordinate on the conformal
manifold, whose coordinates are the complexified couplings $\tau_0,\tau_1$
of the two nodes. In the normalization in which the potential does not
depend on the couplings, the ideal is constant and the two-point function
of $Z_v$ is proportional to $y_v=g_v^2\propto1/\mathrm{Im}\,\tau_v$, so
that the space $V$ of invariants carries the metric
$y_0^{N_{Z_0}}y_1^{N_{Z_1}}$ times the Fock metric. The bundle of codes is
$V/I$ with the quotient metric, as in Proposition~\ref{prop:curvature}(ii),
now with a constant ideal and a varying metric.
\begin{proposition}\label{prop:n2curv}
At leading order the Chern curvature of the bundle of codes over the
couplings $(\tau_0,\tau_1)$ is
\begin{equation}\label{eq:n2curv}
F=\sum_{v,w}\Bigl[-\delta_{vw}\,PN_{Z_v}P+PN_{Z_v}(1-P)N_{Z_w}P\Bigr]
\frac{d\tau_v\wedge d\bar\tau_w}{4\,\mathrm{Im}\,\tau_v\,\mathrm{Im}\,\tau_w},
\end{equation}
where $P$ is the projector on the code at the given couplings.
\end{proposition}
\begin{proof}
The trivial bundle $V$ with the metric $H=y_0^{N_{Z_0}}y_1^{N_{Z_1}}$ has
Chern connection $H^{-1}\partial H=\sum_vN_{Z_v}\partial\log y_v$ and
curvature $\sum_vN_{Z_v}\bar\partial\partial\log y_v$. For a quotient by a
holomorphic subbundle the curvature is the compression of the curvature of
$V$ plus $\mathrm{I\!I}\wedge\mathrm{I\!I}^*$, with $\mathrm{I\!I}=P\,(H^{-1}\partial H)(1-P)$ the
second fundamental form~\cite{GH}. With $\partial_\tau\log y=i/(2\,\mathrm{Im}\,\tau)$
and $\partial_{\bar\tau}\partial_\tau\log y=1/(4\,(\mathrm{Im}\,\tau)^2)$ this
is~\eqref{eq:n2curv}.
\end{proof}
The two operators in~\eqref{eq:n2curv} are those of the theory of the code.
The first, $PN_{Z_v}P$, is the compression whose being a multiple of $P$ is
the condition of Proposition~\ref{prop:onebody} for the correction of the
loss of an adjoint quantum. The second, $PN_{Z_v}(1-P)N_{Z_w}P$, is the
leakage out of the code, of the form of the defect of \S\ref{sec:defect}.
Three consequences follow.

On the diagonal $\tau_0=\tau_1$ the sum over $v,w$ involves
$N_{Z_0}+N_{Z_1}$, which is constant in a sector, and the curvature is
$-n_Z$ times the identity: the direction inherited from the coupling of
$\mathcal N=4$ is projectively flat, as in~\cite{CCMP}.

In the sectors made of adjoints alone, the Coulomb branch operators, and in
those with no adjoint, there is no leakage; the curvature of the first is
$-N_{Z_v}$ on each node, the value that follows from the dependence
$(\mathrm{Im}\,\tau)^{-n}$ of the tree-level two-point function of
$\tr Z^n$.

In the sectors that contain both adjoints and bifundamentals the code is
not graded by $N_{Z_1}$, and both operators are non-trivial. For the
state of level one above, with $p=y_0/(y_0+y_1)$ the weight of its
component along $Z_1$, the coefficient of
$d\tau_1\wedge d\bar\tau_1/4(\mathrm{Im}\,\tau_1)^2$ is $-p+p(1-p)=-p^2$,
as is found also from its norm $y_0y_1/(y_0+y_1)$. At $\kappa=1$ the leakage
operator has largest eigenvalue $\frac14$ in the mixed sectors of level
one, and $0.64$ and $1.22$ in those of level two with two and four adjoints
($N=2$; $0.63$ and $1.41$ for $N=3$).

\subsection{Loss of a quantum}
By Proposition~\ref{prop:onebody} the loss of one quantum of the arrow $f$
is exactly correctable on a code of fixed flavour weight if and only if
$PN_fP$ is a multiple of $P$. For the three theories:
\begin{center}\small
\begin{tabular}{lll}
\toprule
& occupations fixed by the weight & $PN_fP$\\
\midrule
$\mathcal N=4$, one node & all & scalar\\
$\C^2/\Z_2\times\C$ & bifundamentals & scalar for bifundamentals;\\
& & not scalar for $Z_0,Z_1$ in mixed sectors\\
$\C^3/\Z_3$ & none separately & scalar (\S\ref{sec:dualweight})\\
\bottomrule
\end{tabular}
\end{center}
In the $\mathcal N=2$ quiver the flavour weight fixes the number of each
bifundamental and the total number of adjoints, but not their distribution
over the nodes. In the mixed sectors the spectrum of $PN_{Z_1}P$ extends
from $0$ to $n_Z$; at level one it is $(0,\frac12,1)$. Of the $142$ states
of level two at $N=2$, $90$ lie in such sectors ($181$ of $262$ for $N=3$).
The loss of a quantum of the vector multiplet is therefore not exactly
correctable there, while the loss of a quantum of a hypermultiplet is.

The failure and the curvature have the same origin. The marginal
deformation that preserves $\mathcal N=2$ is generated by $N_{Z_1}$
(Proposition~\ref{prop:n2line}). If the loss of an adjoint quantum were
correctable in the strong sense that $N_{Z_1}$ acted on the code as a
scalar without leakage, the code would not move and the non-central part of
the curvature~\eqref{eq:n2curv} would vanish. A marginal direction
generated by a number operator is thus an obstruction to the correction of
the corresponding loss, measured by the curvature of the code bundle. For
$\C^3/\Z_3$ the marginal direction is not generated by a number operator
and there is no such obstruction; for $\mathcal N=4$ the only direction is
the coupling, generated by the total number, which is central.

\subsection{Comparison with the $tt^*$ equations}\label{sec:n2tt}
For chiral primaries of an $\mathcal N=2$ theory, the Coulomb branch
operators, the curvature of the bundle over the conformal manifold obeys the
$tt^*$ equations~\cite{Ptt}: it is the commutator of the chiral ring
coefficients of the marginal operators with their adjoints, plus a multiple
of the identity. This gives a control for the comparison of
\S\ref{sec:betatt}, made with the same quantities: the
curvature~\eqref{eq:n2curv}, and the operators $C_v$ of multiplication by
the marginal operator $\tr Z_v^2$ followed by projection on the code. We
compute, at equal couplings and in the units of~\eqref{eq:n2curv},
\begin{equation}
R_{vw}=F_{vw}-\tfrac14\,[C_v,C_w^\dagger].
\end{equation}

\paragraph{Coulomb branch operators.} In the sectors of adjoints alone the %
$tt^*$ form holds exactly, with $R_{vw}=\frac12N^2\,\delta_{vw}$ times the
identity: here the code is the whole space of invariants, $C_v^\dagger$ is
$\tr(\partial/\partial Z_v)^2$, and the statement is the identity
$[\tr\partial_Z^2,\tr Z^2]=4N_Z+2N^2$ together with $F_{vv}=-N_{Z_v}$.

\paragraph{Operators that are chiral only for $\mathcal N=1$.} In the
sectors that contain bifundamentals the operators of the code are chiral
for an $\mathcal N=1$ subalgebra but are not chiral primaries of the
$\mathcal N=2$ algebra, and the $tt^*$ equations make no statement about
them. There $R_{vw}$ is not a multiple of the identity, and $F$ is
not of the form $a+b\,[C,C^\dagger]$ for any $a,b$: in the five mixed
sectors computed, at $N=2$ and $3$, the best fit of $F_{00}$ by the identity
and the commutator leaves $0.26$ to $0.43$ of its traceless part, and
$[F,[C,C^\dagger]]$ has norm $0.61$ to $1.45$, numerically; for the Coulomb
sectors the residual vanishes with $b=\frac14$.

The outcome is that the method reproduces the $tt^*$ form where it is a
theorem and departs from it, within one and the same theory, exactly on the
operators that are protected by $\mathcal N=1$ alone. The negative result
of \S\ref{sec:betatt} for $\C^3/\Z_3$ is therefore not an artefact of the
computation, and the form of the curvature is tied to chirality under the
larger algebra. The check is at tree level, where the Coulomb sector is a
statement about free fields; it tests the conventions and the procedure,
not the interacting equations.

\subsection{The mass deformation $\mathcal N=2^*$}\label{sec:n2star}
The breaking of $\mathcal N=4$ to $\mathcal N=2$ within one theory is the
mass deformation
\begin{equation}
W=\tr Z[X,Y]+m\,\tr XY ,
\end{equation}
which is relevant. The F-terms $[X,Y]$, $[Y,Z]+mY$ and $[Z,X]+mX$ are not
homogeneous, and the complex is filtered by the degree and graded only by
the charge $n_X-n_Y$. For a cutoff $L$ we take $V_{\le L}$, the invariants of
degree at most $L$, and the code $V_{\le L}\ominus(I\cap V_{\le L})$, where
the intersection is computed from the elements of the ideal of degree at
most $L'$, with $L'$ increased until the result is stable; $L'=L+1$
suffices by Proposition~\ref{prop:n2star}.
\begin{proposition}\label{prop:n2star} %
For $m\ne0$, every $N$ and every cutoff $L$, the code is the space of
invariant polynomials in $Z$ alone of degree at most $L$, and $L'=L+1$
suffices. The code is graded by the degree.
\end{proposition}
\begin{proof}
Every term of each of the three F-terms contains $X$ or $Y$, hence so does
every monomial of every element of the ideal. Monomials with different
contents are orthogonal in the Fock metric, so a polynomial in $Z$ alone is
orthogonal to the ideal. Conversely, write $f\equiv_dg$ if $f-g$ is a
combination of elements $\tr(uF_av)\,q$ of degree at most $d$, with $u,v$
words, $F_a$ an F-term and $q$ a product of traces. Inside a trace of degree
$d$ the F-terms give, modulo $\equiv_d$, the rules $XY=YX$, $ZX=X(Z-m)$ and
$ZY=Y(Z+m)$, which bring every trace of degree $d$ to a combination of traces
$\tr X^aY^bZ^c$ of degree at most $d$. By cyclicity
$\tr(ZX^aY^bZ^c)=\tr(X^aY^bZ^{c+1})$, and moving the first $Z$ to the right
gives $m(b-a)\tr X^aY^bZ^c\equiv_{d+1}0$, with $d=a+b+c$. For $a=b\ge1$, the
identity $\tr(X\cdot X^{a-1}Y^aZ^{c+1})=\tr(X^{a-1}Y^aZ^{c+1}\cdot X)$ gives in
the same way $\tr X^aY^a\big(Z^{c+1}-(Z-m)^{c+1}\big)\equiv_{d+1}0$, whose
leading term is $(c+1)m\tr X^aY^aZ^c$, and induction on $c$ gives
$\tr X^aY^aZ^c\equiv_{d+1}0$. Multiplying by traces, every product of traces
of degree at most $L$ that contains $X$ or $Y$ is $\equiv_{L+1}0$. These
products span the invariants of degree at most $L$ that are orthogonal to the
polynomials in $Z$, which proves the converse with $L'=L+1$.
\end{proof}
The code therefore has dimension $\sum_{k\le L}p_N(k)$, with $p_N(k)$ the
number of partitions of $k$ into parts at most $N$, which equals the number into at most $N$ parts used in Proposition~\ref{prop:condensate}. For $N=2$ and $L=6$ the
invariants number $604$, and the code has $472$ states at $m=0$ and $16$ at
$m\ne0$, from certified ranks over $\mathbb Q$.
The bound $L'=L+1$ is
attained: for $N=2$, $L=3$ the elements of degree at most $L'=3$ leave $32$
states. Every operator that contains a
field of the massive hypermultiplet lies in the ideal, as expected from the
decoupling of the hypermultiplet, and the code of $\mathcal N=2^*$ is the
Coulomb branch chiral ring.

This case stands against the marginal line of Proposition~\ref{prop:n2line}, on
which nothing is lifted. Both deformations preserve $\mathcal N=2$. What
decides how much of the code survives is therefore not the number of
supercharges alone but the nature of the deformation: the relevant one
removes $456$ of $472$ states at $N=2$, $L=6$, the marginal one none. In
the terms of~\cite{BCCCZ}, the mass breaks the conservation of the degree,
which at $m=0$ separated the code into sectors; the surviving code is
nevertheless still graded by it.

\subsection{Assessment}
With respect to the suggestion of~\cite{BCCCZ}: the fraction of protected
states does increase with the supersymmetry, and a marginal deformation that
preserves more supersymmetry lifts fewer states, none along the
$\mathcal N=2$ line and most of them along the $\mathcal N=1$ directions.
The ordering does not extend to relevant deformations: the mass
deformation preserves $\mathcal N=2$ and removes all of the code but the
Coulomb branch operators (\S\ref{sec:n2star}).
The second half of the suggestion, that less supersymmetry allows more
logical operations, is supported in the sense of \S\ref{sec:betahol}, where
the $\mathcal N=1$ direction has non-abelian holonomy. But protection
against the loss of quanta is not ordered by supersymmetry: the
$\mathcal N=2$ quiver fails for vector-multiplet quanta where the
$\mathcal N=4$ and the $\mathcal N=1$ theories do not, and the reason is the
existence of its additional marginal direction.

These statements are at leading order; Propositions~\ref{prop:n2line}
and~\ref{prop:n2star} hold for every $N$, the rest at low level and rank. The
couplings enter the code only through $|\kappa|$ at this order, so the
family of projectors depends on one real parameter and the content of
Proposition~\ref{prop:n2curv} lies in the metric of the holomorphic bundle.
The comparison with the $tt^*$ equations is at tree level only, and the
treatment of the mass deformation by a cutoff in the degree is a
definition adopted here, not a derivation from the infrared theory.

\section{The quiver code in full}\label{sec:plan}
This section states the definition of a quiver code in the form that the
preceding sections support, explains its terms and the choices made, and
describes the freedom in the inner product. Section~\ref{sec:physics}
then says what the definition determines and what depends on the
description.

\subsection{The definition in full}
\begin{definition}[quiver code]\label{def:final}
The \emph{datum} is $(Q,W,d,\zeta)$: a finite quiver $Q$ with vertex set $Q_0$
and arrow set $Q_1$; a potential $W$, a linear combination of oriented cycles;
a rank vector $d\in\Z_{>0}^{Q_0}$; and a character
$\zeta\in\Z^{Q_0}$ with $\sum_v\zeta_vd_v=0$. Let $G=\prod_vU(d_v)$ and
$\chi_\zeta(g)=\prod_v\det(g_v)^{\zeta_v}$, and let $T$ be the torus of
rescalings of the arrows that preserve $W$ up to an overall factor.
\begin{enumerate}[nosep]
\item The \emph{physical space} is the Fock space $\cH$ of one oscillator
$a_{f,ij}$ for each arrow $f:s\to t$ and each pair of colour indices, that is,
the polynomial ring $\C[\mathrm{Rep}(Q,d)]$ with the Bargmann--Fock inner
product. The \emph{extended space} is
$K=\C[\phi,c^*]\otimes\Lambda[\theta]$, with an antifield $\theta_f$ for each
arrow in the representation conjugate to it, and a ghost antifield $c^*_v$ in
the adjoint at each node, with the Fock inner product.
\item The \emph{Gauss constraint} selects the subspace $K^{G,\zeta}$ on which
$G$ acts by $\chi_\zeta$.
\item The \emph{differential} is $\delta\theta_f=\partial W/\partial\phi_f$,
$\delta c^*_v=\mu_v$, with $\mu_v$ the moment map at node $v$ extended to the
antifields; $T$ acts on $K$ so that $\delta$ is homogeneous.
\item The \emph{code} in the grading $n$, a weight of $T$, is the harmonic
space
\begin{equation}
\cC_\bullet(Q,W,d,\zeta)_n=\ker\big(\delta\delta^\dagger+\delta^\dagger\delta\big)
\big|_{K^{G,\zeta}_n}\ \cong\ H_\bullet\big(K^{G,\zeta}_n,\delta\big).
\end{equation}
Its degree-zero part is $\cC_0=\{\psi\in\cH^{G,\zeta}_n:\ D_f\psi=0\ \text{for all }f\}$,
the gauge-invariant, F-flat subspace of Definition~\ref{def:quiver}.
\end{enumerate}
\end{definition}

\begin{definition}[area structure]\label{def:area}
An \emph{area structure} on a quiver code is a subset $\Sigma\subset Q_1$. It
determines the factorization $\cH=\cH_\Sigma\otimes\cH_{\bar\Sigma}$, the decomposition
$\cH_\Sigma=\bigoplus_\alpha M_\alpha\otimes R_\alpha$ under the groups of the nodes
met by both $\Sigma$ and $\bar\Sigma$, the \emph{central algebra} $Z_\Sigma$ generated by the
Casimir operators of those groups acting on $\Sigma$, and the \emph{area operator}
$\hA=\sum_\alpha\log\dim R_\alpha\,P_\alpha\in Z_\Sigma$. The \emph{defect} $\dfc$
of \S\ref{sec:defect} measures the failure of $Z_\Sigma$ to preserve $\cC_0$.
\end{definition}

\begin{definition}[ensemble and reference]\label{def:ensemble}
For a fugacity $\fq\in[0,1)^{\mathrm{rk}\,T}$ the \emph{code ensemble} is the
state $\rho_\fq\propto\sum_n\fq^n\,P_n$, with $P_n$ the projector onto
$\cC_0(Q,W,d,\zeta)_n$, and its purification is the Choi state at fugacity
$\fq$. The \emph{reference} is the Gaussian state of
Definition~\ref{def:relative} matched to the one-body density matrix. The
invariants attached to a state and an area structure are the entropy with its
decomposition (Lemma~\ref{lem:block}); the capacity $C$ and relative
capacity $C_\omega$; the relative entropy $D_\omega$; and two magic
functionals: $\Lambda_b$, the functional $\Lambda_\beta$ at
$\beta=b/\Var_{\rm ref}(\hA)$, and the type functional $\Theta$ of
Definition~\ref{def:type}, for the cut or for its orbit under the symmetries
of the quiver, in the relative form $\Theta_\omega$ of
Proposition~\ref{prop:thetarel} when the state is not of fixed occupation.
\end{definition}
When $n$ is a full weight of $T$ the code is what \S\ref{sec:kl} calls a
\emph{subcode of fixed flavour weights}; coarser gradings, by total occupation
or by R-charge alone, give direct sums of such codes. For the conifold $T$
contains the number operator of every arrow, so the two notions of fixed
weight and fixed occupation coincide. A \emph{holographic quiver code} is a network in the sense of
\S\ref{sec:network} with quiver codes on its bonds, coupled as in the Flavour
or the Colour model.

\subsection{Explanation of the terms}
\paragraph{Oscillators.} Each arrow is a bifundamental chiral field, and its
holomorphic quantization is a set of oscillators, $d_sd_t$ for an arrow from
$s$ to $t$. A state is a polynomial in the matrix entries, and the number
operators give the grading. The inner product is the free one; it is what makes
``code space'' a subspace rather than a quotient, as explained next.

\paragraph{Gauss constraint and $\zeta$.} Invariance under $G$ is the Gauss
law. With unitary rather than special unitary groups each node has an abelian
factor, and $\zeta$ is the charge under it: the integrated form of a
Fayet--Iliopoulos parameter, and King's stability parameter. The condition
$\sum_v\zeta_vd_v=0$ holds because the diagonal $U(1)$ acts trivially. At
$\zeta=0$ only mesonic operators survive; $\zeta\ne0$ selects a baryonic sector
(\S\ref{sec:fi}).

\paragraph{F-terms as checks.} The chiral ring is the quotient of the
invariant polynomials by the ideal of F-terms. A quotient is not a subspace of
the physical Hilbert space, but its dual is: by Lemma~\ref{lem:fterm} the
states annihilated by the adjoint operators $D_f$ form the orthogonal complement
of the ideal. The constraints $D_f$ do not commute with the Gauss projectors
term by term, nor are they Pauli operators; they are the analogue of one family
of checks.

\paragraph{Homological form.} The antifields $\theta$ impose the F-terms and
$c^*$ the relations among them that follow from gauge invariance; the complex
is the gauge-invariant part of the Koszul--Tate resolution, and its homology
is the representation homology of the Ginzburg algebra of $(Q,W)$
(\S\ref{sec:qcoh}). The harmonic space is the ground space of
$\{\delta,\delta^\dagger\}$, so the code is the space of supersymmetric ground
states of a quantum-mechanical model, and $\delta$, $\delta^\dagger$ are the two
families of checks of a construction of CSS type. Degree zero is the bosonic
code; the higher degrees contain fermionic partners and are needed for
invariance statements (\S\ref{sec:stable}).

\paragraph{Grading and fugacity.} The torus $T$ contains the R-symmetry and the
abelian flavour symmetries. A fixed weight $n$ gives a finite-dimensional
code. Since no single $n$ is preferred, and the regimes $n$ fixed, $n\sim N$
and $n\sim N^2$ are physically different (\S\ref{sec:scaling}), the primary
object is the family over $n$, weighted by a fugacity $\fq$ held fixed as
$N\to\infty$.

\paragraph{Area structure.} A subset of arrows is the only bipartition natural
for every quiver; a division of the colour indices is available as well
(\S\ref{sec:colour}), with the unitary group of a block in the place of
the nodes. The nodes at which arrows of both sides meet are the
entangling surface; their Casimirs restricted to one side generate the centre,
and Lemma~\ref{lem:block} is the resulting decomposition of the entropy. The
area structure is not part of the code: the same code admits several, and dual
descriptions of one code have different ones.

\paragraph{Fixed flavour weights.} Occupation numbers of individual modes are
visible to anyone who holds them, so flavour charges are never protected
against erasure. Fixing them leaves the sector labels as the logical
information, and it is for these subcodes that Theorems~\ref{thm:single},
\ref{thm:row} and Corollary~\ref{cor:loss} hold.

\subsection{Choices and their reasons}
\begin{enumerate}[nosep]
\item \emph{Harmonic space of the full complex, not only the bosonic code.}
The bosonic code is its degree-zero part, so nothing is lost; the complex is
what is invariant under mutation in the stable range, given (H2)
(Theorem~\ref{thm:stable}), and it identifies the code with a
standard object, the derived representation scheme.
\item \emph{Unitary nodes with integer $\zeta$, the diagonal $U(1)$ removed.}
Special unitary nodes would mix baryonic sectors that $\zeta$ separates, and
would hide the wall-crossing structure. The diagonal $U(1)$ contributes a
factor to the homology that is removed by the K\"unneth argument of
\S\ref{sec:qcoh}. This choice is made at leading order. With the Konishi
anomaly included the differential does not square to zero on the generators
$\tr c^*_v$ of the relative abelian factors (\S\ref{sec:betaloop}), so that
beyond leading order the complex requires special unitary nodes or a
treatment of the anomalous factors.
\item \emph{A general rank vector.} Equal ranks describe branes at the
singularity; general $d$ is needed for fractional branes, BPS bound states, and
for Seiberg duality, which changes the ranks.
\item \emph{The free inner product.} It is canonical, makes the F-term
operators differential operators, and is the inner product of the weakly
coupled theory. Whether it is physical depends on the quiver, and the
alternatives are described in \S\ref{sec:inner}. Quantities that depend only
on the decomposition into sectors, such as the spectrum of $\hA$ and the
dimension of the code, do not depend on this choice; the weights $p_\alpha$ do.
\item \emph{Grand-canonical ensemble.} A single parameter $\fq$ replaces the
choice of $n$, and the squeezed state of \S\ref{sec:direct} shows that fixed
$\fq$ gives entropies of order $N^2$.
\item \emph{Standardized $\beta$.} The natural scale of $\beta$ is the inverse
area variance, which ranges from $N^2$ to $N^{-2}$ across regimes; with
$\beta=b/\Var_{\rm ref}(\hA)$ the parameter $b$ is dimensionless and comparable
across quivers. The capacity is the extensive invariant and $\Lambda_b$ an
intensive one.
\item \emph{Magic relative to a Gaussian reference.} There is no Pauli group,
and flatness alone would count free-field states as magical. The matched
reference removes the free-field contribution.
\item \emph{Two magic functionals.} $\Lambda_b$ measures the failure of
flatness together with fluctuations of the area, and is intensive. $\Theta$
measures indefiniteness of the sector, including abelian charges that carry no
area, and is additive. Neither bounds the other (\S\ref{sec:paulimagic}), and
their combination $\Lambda^{\rm sec}$ of Proposition~\ref{prop:theta} is the
sector-definite endpoint. On the baryonic orbits of $\dP_0$ it is $\Theta$,
not $\Lambda_b$, that is related to the stabilizer structure of the discrete
symmetry group.
\item \emph{Coupled cells.} In the Flavour model the coupling is that of the
five-dimensional gauge field of the isometry group and vanishes in the
infrared; the Colour model is a separate construction (\S\ref{sec:models}).
\end{enumerate}

\subsection{The inner product}\label{sec:inner}
The weights $p_\alpha$ require an inner product on the physical space $\cH$,
not only on gauge-invariant states, because the bipartition factorizes $\cH$
and not $\cH^G$. Suppose the inner product is invariant under $G$ and is a
product over the two sides of the cut. On
$\cH_\Sigma=\bigoplus_\alpha M_\alpha\otimes R_\alpha$ it is then
$h_\alpha\otimes\langle\cdot,\cdot\rangle_{R_\alpha}$ with $h_\alpha$ a positive
form on the multiplicity space, the form on $R_\alpha$ being unique up to
scale. The freedom is therefore a positive operator $h=\bigoplus_\alpha
h_\alpha$ on each side, commuting with $G$. The gauge-invariant theory
determines at most the restriction to $\cH^G$, so the lift to $\cH$ is
additional data, as for the measure on edge modes in a lattice gauge theory.
The spectrum of $\hA$, the dimension of the code, Lemma~\ref{lem:block},
Theorems~\ref{thm:single} and~\ref{thm:charged} and Corollary~\ref{cor:loss}
(with constants computed in the new form) use only invariance and hold for
every such choice. The weights $p_\alpha$, the capacity, the constant in
Theorem~\ref{thm:row}, and the code as a subspace do depend on it: the
orthogonal complement of the F-term ideal with respect to
$\langle\cdot,h\,\cdot\rangle$ is $h^{-1}\cC_0$.

\paragraph{Wave-function renormalization.} A K\"ahler potential
$\sum_fZ_f\tr\phi_f^\dagger\phi_f$ multiplies a state by
$\prod_fZ_f^{-n_f/2}$. At fixed occupations nothing changes; in the ensemble
the fugacities are rescaled. Anomalous dimensions of the elementary fields are
in this sense harmless.

\paragraph{Casimir weight.} The simplest choice that is not of this kind is
$h=e^{-tC}$, with $C$ the sum of the quadratic Casimirs of the boundary nodes
acting on $\Sigma$. It is the weight produced by an electric energy at the
entangling nodes, and is the measure of the Colour model
(\S\ref{sec:models}); $t=0$ is the free inner product. For $\dP_0$ at level
two it moves the sector weights by order one for $t$ of order one but
changes $N^2\Var(\hA)$ by at most $8.3\%$ for $N\le4$, numerically, as the
band of figure~\ref{fig:variance} in \S\ref{sec:quiver} shows.

\paragraph{The conformal theory.} The physically preferred inner product is the
two-point function of the superconformal theory. For $\dP_0$ it can be
identified at weak coupling and is the free one, and the code is the space of
one-loop BPS operators (\S\ref{sec:twopoint}).

\paragraph{Other quivers.} The conifold theory has no free point: the
elementary fields have dimension $3/4$, and the normalization of two-point
functions within a charge sector is not fixed by symmetry. The same holds for
the higher del Pezzo quivers. There the free inner product is a choice, and the
family above parametrizes the alternatives; the supergravity inner product on
holomorphic functions of the Calabi--Yau cone would fix the restriction to
$\cH^G$ at strong coupling.

\section{Time dependence, extremal cuts and the JLMS relation}\label{sec:dynamics}
Every quiver code of the preceding sections is the kernel of the positive
operator $G=\sum_aD_a^\dagger D_a$ built from the F-terms, which for $\C^3/\Z_3$ is the one-loop dilatation operator (\S\ref{sec:skew}), and every cut is fixed in advance
(\S\ref{sec:physics}), so of the corrections to the Ryu--Takayanagi
formula~\cite{RT} only the layer at a fixed surface~\cite{FLM,JLMS,Harlow} has
a counterpart in them, and Lemma~\ref{lem:block} is its code form. This
section supplies what the other corrections need: evolution outside the
kernel of $G$, and families of cuts among which the state selects one. Three
different things can be meant by a dynamical correction, and they separate
cleanly in a code. The first is the dependence of the state on time, which
the covariant prescription~\cite{HRT,WallMaximin} addresses; in a code the
area operator then moves as $d\hA/dt=i[H,\hA]$, and
\S\ref{sec:evolve} and~\S\ref{sec:quench} take states off the kernel of $G$.
The second is the response of the area to the state at a fixed surface, the
content of~\cite{FLM,JLMS,Harlow} at order $G_N^0$, which in an exact code is
a central operator linear in the state; its defect in a skewed code is the
subject of \S\ref{sec:jlms}. The third is a dependence on the state beyond a
linear operator: the extremization of the generalized
entropy~\cite{EngelhardtWall}, which moves the surface and adds a term that is
the expectation of no fixed operator~\cite{WittenEWR}, treated in
\S\ref{sec:qes}; and the exchange of dominance between two candidate surfaces,
where the naive minimum fails by an amount set by the fluctuations of the
areas~\cite{DongWang,MWW,AkersPeningtonLO} and, over a window, by
more~\cite{AkersPeningtonQMS}, treated in \S\ref{sec:qestie}
and~\S\ref{sec:twocut}. The area as the generator of a relative boost of the
two wedges~\cite{BCRS,KaplanMarolf} has its code form in \S\ref{sec:agen}, and
the capacity of entanglement, which a superposition of
areas~\cite{AlmheiriDongSwingle,DHM,AR,dBJKV} makes non-zero, its relation
to $\mathfrak m$ in \S\ref{sec:qescapacity}.

Two remarks fix the scope. The quiver codes are built at weak 't~Hooft
coupling with the free-field inner product, so of the two axes $G_N\sim1/N^2$
and $\alpha'$ that organize the corrections in gravity only the first is open
to them. And in a skewed code one parameter sets both the error of recovery
and the response of the proto-area, whereas in gravity the corrections to
reconstruction are exponentially small compared with the perturbative
dependence of the area function on the state~\cite{WittenEWR};
\S\ref{sec:qes} shows that the response to a skew is tied to the recovery
error while the displacement of an extremal cut is governed by a stiffness
that is not, so a dictionary that identifies the squared skew with $G_N$ is
not supported.

\subsection{The JLMS defect}\label{sec:jlms}
In an exact code the relative entropy of two logical states equals that of
their images on a region that recovers them~\cite{JLMS,Harlow}. In a skewed
code it is larger, and we call the difference the JLMS defect. We find,
numerically on the codes of \S\ref{sec:qutrit}, \S\ref{sec:intrec},
\S\ref{sec:ring} and \S\ref{sec:colour} and on synthetic codes with a skew of
a known kind, that the JLMS defect is of second order in the skew and is the
product of a coefficient of the code and of one function of the pair of
states, the same for every code of a given logical dimension and for both
kinds of skew, and that the coefficient follows the response coefficient
$b_2$ of the proto-area and not the tripartite part $\mathfrak m$ of the
skew. We prove that the JLMS defect is exactly the Bregman divergence of
minus the proto-area, which accounts for the single profile, gives it in
closed form where the response is $b_2f_2$, and shows why the coefficient
follows $b_2$; for a qubit code that is a direct sum of single maps, such as
the colour cut, the JLMS defect is in closed form at every order in the skew,
and for the ring it is in closed form exactly.

\paragraph{The defect and its averages.}\label{sec:jlmssetting}
Let a code of logical dimension $d$ be recovered from a region $A$ by a
unitary $Q$ on $A$, block-diagonal in the sectors of the flux through the
cut, after which $A=A_1\otimes A_2$ with $A_1$ a copy of the logical system
(\S\ref{sec:bgskew}). For a logical state $\rho$ let $\rho_A$ be its image on
$A$ and $\rho_L=\tr_{A_2}(Q\rho_AQ^\dagger)$ the recovered logical state on
$A_1$. For two logical states $\rho$ and $\sigma$ the \emph{JLMS defect} is
\begin{equation}\label{eq:jlmsdefect}
\Delta(\rho,\sigma)=S(\rho_A\|\sigma_A)-S(\rho_L\|\sigma_L).
\end{equation}
Both $\rho\mapsto\rho_A$ and $\rho_A\mapsto\rho_L$ are channels, so by the
monotonicity of relative entropy
$S(\rho\|\sigma)\ge S(\rho_A\|\sigma_A)\ge S(\rho_L\|\sigma_L)$ and
$\Delta\ge0$. In an exact code $\Delta=0$, the form the equality of boundary and
bulk relative entropies takes in a code~\cite{JLMS,Harlow}; by~\cite{Petz},
$\Delta(\rho,\sigma)=0$ exactly when the channel $\rho_A\mapsto\rho_L$ can be
reversed on the pair. The proto-area is $S_{PA}(\rho)=S(\rho_A)-S(\rho_L)$. As
$\sigma=\rho+t\delta$ approaches $\rho$, with $\delta$ Hermitian of zero
trace, $\Delta=\tfrac12t^2F(\rho;\delta)+O(t^3)$ with
$F(\rho;\delta)=g_{\rho_A}(\delta_A,\delta_A)-g_{\rho_L}(\delta_L,\delta_L)$
and $g$ the Bogoliubov--Kubo--Mori metric; since both maps are linear and
$\tfrac{d^2}{ds^2}S(\tau+sX)=-g_\tau(X,X)$,
\begin{equation}\label{eq:jlmsfisher}
F(\rho;\delta)=-\frac{d^2}{ds^2}\,S_{PA}(\rho+s\delta)\Big|_{s=0}
\end{equation}
at every logical state: the Fisher limit of the JLMS defect is minus the
Hessian of the proto-area, the loss of metric noted after
Proposition~\ref{prop:levels}. We work in the frame of the nearest exact code
of \S\ref{sec:response}, where $\epsilon^2$ is the squared skew and $b_2$ the
coefficient of the fit of $S_{PA}(\tfrac1d)-\langle S_{PA}(\lambda)\rangle$ by
$b_2f_2$ on the spectra of Appendix~\ref{app:numerics}. The JLMS defect
depends on the logical basis, and we average it over $U(d)$ with the Haar
measure: for a \emph{pair shape} $(\rho_0,\sigma_0)$ we average
$\Delta(U\rho_0U^\dagger,U\sigma_0U^\dagger)$, on $27$ qubit and $31$ qutrit
pair shapes, the pairs that do not commute included, and likewise $F$ on $12$
and $14$ directions. The twenty codes are the colour cut of one colour at
$N=4,5,6,8$ and the ring with two strings at rank two, $k=16$ and $32$, as
qubit codes; the link-cut qutrit at $N=2,3$ and the six-leg code of spin two
at four deformations of \S\ref{sec:intrec}, as qutrit codes; and for $d=2$
and $3$ four synthetic codes with a flat reference state of rank four and a
skew of the first kind, of the first kind between levels of unequal weight,
of the second kind, and of both kinds in equal parts. The averages are converged:
on the link-cut and synthetic qutrit codes, product rules on $U(3)$ with $6^8$ and
$8^8$ points in place of $4^8$ change the defect by at most $1.6\times10^{-4}$ of its
largest value and $b_2$ by at most $2.2\times10^{-4}$, numerically.

\begin{figure}[t]
\centering
\includegraphics[width=0.78\textwidth]{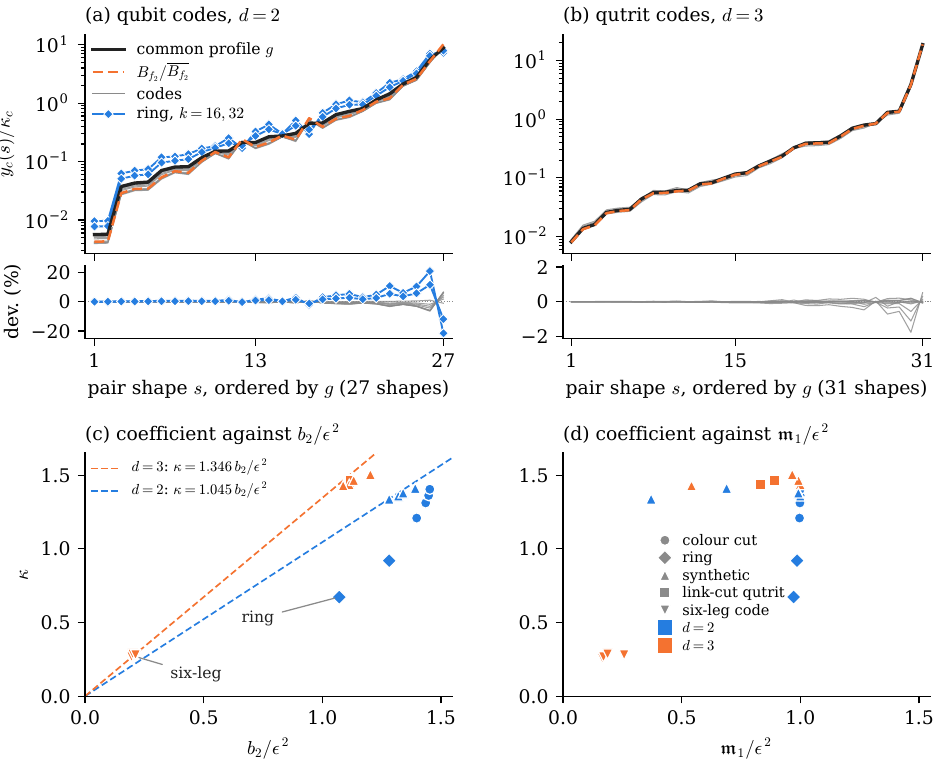}
\caption{The JLMS defect on the twenty codes of \S\ref{sec:jlms}, in the frame
of the nearest exact code. (a),~(b)~The profile $y_c(s)/\varkappa_c$ over the $27$
qubit and the $31$ qutrit pair shapes, ordered by the common profile $g$, which
is drawn as a line together with the closed form $B_{f_2}$
of~\eqref{eq:jlmstprofile} normalized to mean one; the strips give the deviation
from $g$ relative to the largest value of $y_c/\varkappa_c$. The two ring codes, $k=16$ and
$32$, are the only ones visibly off the common profile. (c),~(d)~The coefficient
$\varkappa$ against $b_2/\epsilon^2$ and against $\mathfrak m_1/\epsilon^2$,
with the lines of slope $1.346$ for
$d=3$ and $1.045$ for $d=2$ that the second-order response gives in the
normalization of $g$.}
\label{fig:jlmsprofile}
\end{figure}

\paragraph{One profile for all codes.}\label{sec:jlmsprofile}
For each code $c$ let $y_c(s)=\langle\Delta\rangle_c(s)/\epsilon_c^2$ be its
profile over the pair shapes $s$. We fit
\begin{equation}\label{eq:jlmsform}
\langle\Delta\rangle_c(s)=\varkappa_c\,\epsilon_c^2\,g(s)
\end{equation}
with one $g$ for all codes of a logical dimension, the leading right singular
vector of the matrix of profiles of the six non-synthetic codes of that
dimension, normalized to mean one over the shapes, and $\varkappa_c$ the
projection of $y_c$ on $g$. The fraction of the squared norm of that matrix
in the leading singular value is $0.999985$ for $d=3$ and $0.9938$ for $d=2$,
numerically. The largest deviation $|y_c-\varkappa_cg|$, relative to the
largest value of $y_c$, is at most $1.8\%$ in every qutrit code and $1.1\%$
to $6.7\%$ in the qubit codes except the ring, which departs from the common
profile by $22\%$ and $12\%$ at $k=16$ and $32$. On the six-leg code
$\epsilon^2$ grows by a factor $66$ over the four deformations while
$\varkappa$ stays between $0.26$ and $0.29$, so the JLMS defect is of second
order in the skew. The two synthetic codes of a single kind have profiles of
cosine $0.99999$ with each other: the kind of skew shows only in
$\varkappa$. Figure~\ref{fig:jlmsprofile} shows the profiles and the
coefficients.

\emph{The coefficient follows $b_2$.} Over the ten qutrit codes
$\varkappa\epsilon^2/b_2=1.315\pm0.042$, a relative spread of $3.2\%$, while
$\varkappa\epsilon^2/\mathfrak m_1=1.62\pm0.38$, a spread of $23\%$, with
$\mathfrak m_1$ the regularized tripartite part of
Definition~\ref{def:regtripartite} at $\eta=1$. The decisive code is the
synthetic one with a skew between levels of unequal weight: it has
$\mathfrak m_1/\epsilon^2=0.54$ at $d=3$, yet its $\varkappa$ is that of the
synthetic code of the first kind with $\mathfrak m_1=\epsilon^2$, $1.429$
against $1.437$. A skew between levels of unequal weight has no
tripartite part and still contributes to $b_2$, as
Proposition~\ref{prop:tripartite}, statement~1, and
Corollary~\ref{cor:unequal} show; it contributes to the JLMS defect in the
same proportion. For the qubit codes $\varkappa\epsilon^2/b_2=0.91\pm0.13$, lowest
on the ring. In the Fisher limit the
same holds, with profiles of rank one to $0.99959$ or better and
$\varkappa_F\epsilon^2/b_2=70.5\pm3.3$ for $d=3$, numerically; the frame of
largest coherent information gives the same to within $1\%$.

\paragraph{The Hessian at the flat state.}\label{sec:jlmshessian}
By~\eqref{eq:jlmsfisher} the Fisher limit $F$ at $\rho=\tfrac1d$ is minus the
Hessian of the proto-area at the flat logical state. Computed exactly,
$F$ has full rank $d^2-1$ in every code, with its smallest eigenvalue at least
$0.05$ of its largest, so no code comes near the rank one of a displaced cut
of Proposition~\ref{prop:hessians}(b); where the skew lies within levels of
nearly equal weight, $F$ agrees to $0.2\%$ to $1.3\%$ with
\begin{equation}\label{eq:jlmshesspred}
F_{\rm pred}(D,D)=\frac d3\sum_{m,n}\mu_n\big\|[D,H^{mn}]\big\|^2 ,
\end{equation}
the form of Proposition~\ref{prop:hessians}(a), with $H^{mn}$ the blocks of
the Hermitian part of the skew, numerically.

\paragraph{The JLMS defect as a Bregman divergence.}\label{sec:jlmst}
These findings follow from one identity. After the average over the logical
bases the JLMS defect is the Bregman divergence of the averaged response
$R(\lambda)=S_{PA}(\tfrac1d)-\langle S_{PA}(\lambda)\rangle$, a function of
the spectrum alone, so the profile of a code is fixed by its response, the
coefficients $\varkappa$ and $b_2$ are two linear functionals of the same
function, and $\mathfrak m$ is not a functional of it.

\begin{proposition}[the defect and the response]\label{prop:jlmstbregman}
Let $\sigma$ be a logical state of full rank.
\begin{enumerate}[label=(\alph*),nosep]
\item For every logical state $\rho$, in any code and any frame,
\begin{equation}\label{eq:jlmstbregman}
\Delta(\rho,\sigma)=S_{PA}(\sigma)-S_{PA}(\rho)+\frac{d}{dt}\,S_{PA}\big(\sigma+t(\rho-\sigma)\big)\Big|_{t=0}.
\end{equation}
\item For a pair shape $(\rho_0,\sigma_0)$ let $\lambda$ be the spectrum of
$\rho_0$, $s_i$ and $|i\rangle$ the eigenvalues and eigenvectors of $\sigma_0$,
and $p_i=\langle i|\rho_0|i\rangle$. Then
\begin{equation}\label{eq:jlmstavg}
\langle\Delta\rangle(\rho_0,\sigma_0)=R(\lambda)-R(s)-\sum_i\partial_iR(s)\,(p_i-s_i).
\end{equation}
In particular $\langle\Delta\rangle(\rho_0,\tfrac1d)=R(\lambda)$: the averaged
JLMS defect of a state against the maximally mixed state is the response itself.
\item For a Fisher direction $(\rho_0,\delta_0)$, in the eigenbasis of
$\rho_0$ with eigenvalues $\lambda_i$,
\begin{equation}\label{eq:jlmstfisher}
\langle F\rangle(\rho_0;\delta_0)=\sum_{i,j}\partial_i\partial_jR(\lambda)\,\delta_{ii}\delta_{jj}
+\sum_{i\ne j}\frac{\partial_iR(\lambda)-\partial_jR(\lambda)}{\lambda_i-\lambda_j}\,|\delta_{ij}|^2 ,
\end{equation}
with $\partial_i^2R-\partial_i\partial_jR$ in the place of the quotient where
$\lambda_i=\lambda_j$.
\end{enumerate}
\end{proposition}
\noindent The proof is in Appendix~\ref{app:dynbregman}. So the profiles of two codes are proportional exactly when the
Bregman divergences of their responses are, on the shapes used; the entries
of a profile at the pairs of a spectrum with the flat state are the data from
which $b_2$ is fitted; and a pair enters only through the spectra of its two
states and the diagonal of the first in the eigenbasis of the second. On the
twenty codes, in both frames, \eqref{eq:jlmstavg} and~\eqref{eq:jlmstfisher}
with $R$ computed from the proto-area at diagonal states alone reproduce the
averaged JLMS defect and the off-diagonal Fisher metric to the error of the
quadrature, numerically.

The profile has a closed form where the response is that of
Corollary~\ref{cor:universal}.
\begin{corollary}[the profile for a response $b_2f_2$]\label{cor:jlmstprofile}
If $R=b_2f_2$ then $\langle\Delta\rangle(\rho_0,\sigma_0)=b_2\,B_{f_2}(\rho_0,\sigma_0)$
with, in the notation of~\eqref{eq:jlmstavg},
\begin{equation}\label{eq:jlmstprofile}
\begin{aligned}
B_{f_2}(\rho_0,\sigma_0)&=S(\rho_0\|\sigma_0)
+\frac1d\Big[\tr\sigma_0^{-1}\rho_0-d-\log\det\sigma_0^{-1}\rho_0\Big]
+\frac2d\Big[T(\lambda)-\sum_it_i(s)\,p_i\Big],\\
T(\lambda)&=\sum_{i,j}\Lambda(\lambda_i,\lambda_j),\qquad
t_i(s)=2\sum_j\varpi(s_i,s_j),\qquad
\varpi(x,y)=\frac{y\,\big(1-y\,L(x,y)\big)}{x-y},
\end{aligned}
\end{equation}
where $L(x,y)=(\log x-\log y)/(x-y)$, $\Lambda(x,y)=xy\,L(x,y)$ and
$\varpi(x,x)=\tfrac12$; and
$\langle F\rangle$ is~\eqref{eq:jlmstfisher} with
$\partial_if_2=\log\lambda_i+1-\tfrac1{d\lambda_i}+\tfrac2d\,t_i(\lambda)$. To second
order in the skew this holds with $b_2=\tfrac{d^2}{d^2-1}\epsilon^2$ for a
Hermitian skew that commutes with the reference state.
\end{corollary}
\noindent The proof is in Appendix~\ref{app:dynbregman}. The second term of~\eqref{eq:jlmstprofile} grows as $p_k/(d\,s_k)$
when an eigenvalue $s_k$ of $\sigma_0$ tends to zero and the other two terms
grow at most logarithmically, so the steepest shapes dominate a profile: the
pair of the flat state against the steepest spectrum carries $38\%$ of the sum
of $B_{f_2}$ over the qubit shapes and $61\%$ over the qutrit shapes, and the
diagonal direction at the steepest spectrum $86\%$ and $87\%$ of the Fisher
sums.

Before the average the JLMS defect is, at second order in the skew, the Bregman
divergence of the explicit second-order response, a quadratic form in the
skew, for a skew inside the supports of the
levels and for a skew into new sectors, with the two contributions adding;
Proposition~\ref{prop:jlmstsecond} in Appendix~\ref{app:dyn} states it, with
its proof.

The reason that $\varkappa$ follows $b_2$ and not $\mathfrak m$ is the following.
\begin{proposition}[the singular part of the response]\label{prop:jlmstsingular}
In the frame of the nearest exact code, for a skew inside the supports of the
reference levels, with Hermitian and anti-Hermitian parts and between levels
of any weights, to second order and for every $j\ne k$,
\[
\lim_{\lambda_k\to0}\lambda_k\big(\partial_jR-\partial_kR\big)(\lambda)=\frac{d}{d^2-1}\,\epsilon^2 ,
\]
the other eigenvalues staying positive: the response is
$\tfrac{d^2}{d^2-1}\epsilon^2\cdot\big(-\tfrac1d\log\lambda_k\big)$ plus a
bounded function, as for $\tfrac{d^2}{d^2-1}\epsilon^2f_2$. Consequently
$s_k\langle\Delta\rangle(\rho_0,\sigma_0)\to\tfrac{d}{d^2-1}\epsilon^2\,p_k$ and
$s_k^2\langle F\rangle(\sigma_0;\delta_0)\to\tfrac{d}{d^2-1}\epsilon^2\,\delta_{kk}^2$
as $s_k\to0$.
\end{proposition}
\noindent The proof is in Appendix~\ref{app:dynsingular}. The singular part thus counts all of the skew inside the levels,
whereas $\mathfrak m$ keeps the Hermitian part within levels of equal weight,
and likewise for a skew into new sectors by
Proposition~\ref{prop:multimap}. Both fits weigh mainly the singular part: $\varkappa$ through the steepest shapes, and $b_2$
because $f_2$ grows as $-\tfrac1d\log\lambda_{\min}$. By
Corollary~\ref{cor:between} a pair of levels with weights in the ratio $t$
enters $b_2$ with a factor $\phi(t)$ that stays near one unless $t$ is
small, $0.97$ and $0.86$ at $t=\tfrac12$ and $\tfrac15$ on the qutrit
spectra, and enters
$\mathfrak m$ not at all; this is why $b_2$ stays proportional to
$\epsilon^2$ along the evolution of \S\ref{sec:evolvequtrit} while
$\mathfrak m_1$ does not. For a response $b_2f_2$ the ratio
$\varkappa\epsilon^2/b_2$ is the mean of $B_{f_2}$ over the pair shapes,
$1.332$ for the qutrit shapes, which the synthetic codes approach as their
skew is scaled to zero, numerically. The six-leg code, whose skew lies
mostly outside the supports and partly in light levels of its sectors, gives
$1.297$ to $1.404$ in the normalization of the closed form, on both sides
of $1.332$. In the normalization of $g$, the link-cut codes and the synthetic
codes with part of their skew inside the levels give $1.290$ to $1.314$, the
second-order value $1.346$ lowered by the terms of higher order in the skew.

\paragraph{Direct sums of single maps; the colour cut.}
The colour cut of one colour is a code of a special structure, for which the
response, the JLMS defect and the Hessian have closed forms at every order in
the skew. We prove them for every qubit code of that structure. Let $H(t)$ be
the entropy of the distribution $\big(\tfrac{1+t}2,\tfrac{1-t}2\big)$, and
\begin{equation}\label{eq:jlmstw}
\begin{gathered}
\omega(x)=\frac{1+x^2}2-\frac{(1-x^2)^2}{2x}\,\mathrm{artanh}\,x=\frac43\,x^2-w(x),\\
w(x)=\sum_{k\ge2}\frac{4\,x^{2k}}{(2k-3)(2k-1)(2k+1)},
\end{gathered}
\end{equation}
so that $w(x)=\tfrac4{15}x^4+\tfrac4{105}x^6+\dots$, $w(1)=\tfrac13$ and
$\omega(1)=1$.

\begin{proposition}[a qubit code that is a direct sum of single maps]\label{prop:jlmstdirect}
Let the code of a logical qubit be $V=\sum_n|v_n\rangle\otimes G_n$, with
$|v_n\rangle$ orthonormal states of $\bar A$, each in one sector, and $G_n$
maps from the logical system to $A$ whose ranges are mutually orthogonal.
Write $M_n=(G_n^\dagger G_n)^{1/2}=\sqrt{\mu_n}\,\big(1+x_n\,\hat n_n\!\cdot\!\sigma\big)$
with $\mu_n>0$, $0\le x_n\le1$ and $\hat n_n$ a unit vector, and put
\begin{gather*}
e=\sum_n\mu_nx_n^2,\qquad
P=\sum_n\mu_nx_n^2\,\hat n_n\hat n_n^{T},\\
P_\omega=\sum_n\mu_n\,\omega(x_n)\,\hat n_n\hat n_n^{T},\qquad
\mathsf A=(1-2e)\,\mathbf 1+2P,
\end{gather*}
\[
\Lambda_{\rm tot}=\sum_n\Lambda\big(\mu_n(1+x_n)^2,\mu_n(1-x_n)^2\big)=1-2\sum_n\mu_n\,\omega(x_n),
\]
with $\Lambda(x,y)=xy\,L(x,y)$ as in~\eqref{eq:jlmstprofile} and $\Lambda(x,0)=0$.
\begin{enumerate}[label=(\alph*),nosep]
\item The frame of the nearest exact code is the one in which
$QG_n=M_n\otimes|a_n\rangle$ with $|a_n\rangle$ orthonormal in $A_2$. In it the
reference state has the levels $\mu_n/(1-e)$, the skew is
$x_n\,\hat n_n\!\cdot\!\sigma$ within level $n$, Hermitian and of zero trace,
no part of it lies between two levels or outside them,
$\epsilon^2=2\big(1-\sqrt{1-e}\big)$, and the isometry of the code is
$\sum_n\mu_n(1+x_n^2)=1$ together with $\sum_n\mu_nx_n\hat n_n=0$.
\item In that frame $\rho_A$ is the direct sum of the $M_n\rho M_n$ and
$\rho_L=\mathcal N(\rho)=\sum_nM_n\rho M_n$, a unital channel that multiplies
the Bloch vector of $\rho$ by $\mathsf A$. Hence
\begin{equation}\label{eq:jlmstdirect}
\begin{gathered}
S_{PA}(\rho)=\sum_n\tilde S\big(M_n\rho M_n\big)-S\big(\mathcal N(\rho)\big),\\
\Delta(\rho,\sigma)=\sum_nS\big(M_n\rho M_n\,\big\|\,M_n\sigma M_n\big)-S\big(\mathcal N(\rho)\,\big\|\,\mathcal N(\sigma)\big),
\end{gathered}
\end{equation}
with $\tilde S(\tau)=-\tr\tau\log\tau$ and
$S(\tau\|\tau')=\tr\tau(\log\tau-\log\tau')$ for the unnormalized states: the
JLMS defect is the relative entropy lost when the index of the level is forgotten.
\item With $r=\lambda_1-\lambda_2$, $\hat u$ uniform on the unit sphere and $T$
the function of~\eqref{eq:jlmstprofile}, for which $2-T=f_1-f_2$,
\begin{equation}\label{eq:jlmstexact}
R(\lambda)=\Big\langle H\big(r\,|\mathsf A\hat u|\big)\Big\rangle_{\hat u}-H(r)
-\tfrac12\big(1-\Lambda_{\rm tot}\big)\big(2-T(\lambda)\big),
\end{equation}
the average gain of entropy under $\mathcal N$ less a multiple of $f_1-f_2$.
Consequently, in the notation of~\eqref{eq:jlmstavg},
\begin{equation}\label{eq:jlmstexactdefect}
\langle\Delta\rangle(\rho_0,\sigma_0)=S(\rho_0\|\sigma_0)-\big\langle S\big(\mathcal N(\rho)\,\big\|\,\mathcal N(\sigma)\big)\big\rangle
+\tfrac12\big(1-\Lambda_{\rm tot}\big)\Big[T(\lambda)-\sum_it_i(s)\,p_i\Big].
\end{equation}
\end{enumerate}
\end{proposition}
\noindent The proof, the Fisher limit at the flat state and the expansion in
the skew, which has no odd orders, are in Appendix~\ref{app:dyn}
(Proposition~\ref{prop:jlmstdirectfourth}). Its terms of fourth order are of two kinds: one of
relative size $\epsilon^2/\mu$, the skew in a level over the weight of the
level, bounded and positive, and others of relative size
$\epsilon^2/\lambda_{\min}$, negative at steep spectra. In the limit $e\to0$ at fixed $x_n$,
\begin{equation}\label{eq:jlmstlimit}
R(\lambda)=\epsilon^2\Big[\big(\tfrac43-\bar w\big)f_2+\bar w\,f_1\Big],\qquad
\bar w=\frac1e\sum_n\mu_nw(x_n)\in\big[0,\tfrac13\big],
\end{equation}
which is the law of~\cite{CCKLP} with $b_1/b_2=\bar w/(\tfrac43-\bar w)$: it
is $\tfrac43\epsilon^2f_2$ when every $x_n$ is small and the limit
$\epsilon^2(f_2+\tfrac13f_1)$ of the colour cut found in \S\ref{sec:colour}
when the skew lies in maps of rank one, for which $x_n=1$. A Hermitian skew
within a degenerate level is outside the structure.

\emph{The colour cut.} For the cut that isolates one colour the states of the
block are the occupation numbers of its three oscillators, the reduced
operators of the block are diagonal in them by
Proposition~\ref{prop:corner}(a), and the number of quanta on each link is
fixed, so that the parts of a code state with different occupation numbers
are orthogonal on $A$ as well. The code is therefore a direct sum of single
maps at every $N$, one for each cell of occupation numbers, and
Proposition~\ref{prop:jlmstdirect} applies to it with no fit. On the codes at
$N=4$ to $8$ the closed form reproduces the measured response, JLMS defect
and Hessian to the error of the quadrature, and its terms of fourth order
account for the departure from the second-order profile, numerically; the
value of $b_2/\epsilon^2$ near $1.45$ is~\eqref{eq:jlmstlimit}.

\paragraph{The ring.} For the ring the exact form~\eqref{eq:exactpa} of the
proto-area applies without approximation, and with it the JLMS defect has a
closed form. In the frame of the nearest exact code, with the heaviest
Schmidt level of $\chi$ as the only reference level and the others counted as
outside, the ring codes have no part with exactly one of $A_2$, $\bar A$
outside the supports, to $10^{-24}$ of $\epsilon^2$, and the block on the
reference level is $C=(\mathbf 1-N)^{1/2}$ with $N=Y^\dagger Y$, so that the
hypotheses of Proposition~\ref{prop:fourth} hold. Since $\rho_A$ is then the
direct sum of $C\rho C\otimes|u_0\rangle\langle u_0|$ and of the images
$\Phi_l(\rho)$ in the sectors, by~\eqref{eq:jlmstbregman}
\begin{equation}\label{eq:jlmstring}
\Delta(\rho,\sigma)=S\big(C\rho C\,\big\|\,C\sigma C\big)+\sum_lS\big(\Phi_l(\rho)\,\big\|\,\Phi_l(\sigma)\big)-S(\rho_L\|\sigma_L),
\qquad \rho_L=C\rho C+\Psi(\rho),
\end{equation}
with the relative entropies of unnormalized states as in
Proposition~\ref{prop:jlmstsecond}. It reproduces the averaged JLMS defect of
the ring at $k=16$ and $32$ to $10^{-12}$, numerically. Its departures from
the common profile come from the steep spectra, on which the leaked weight
exceeds the smallest logical eigenvalue and no expansion in the leaked weight
converges, as in \S\ref{sec:ring}.

With the skew scaled by $s$ and the isometry restored, the departure is of
higher order in the skew, and its leading part has a closed form. In this frame the ring has the structure of the following proposition, to
$10^{-24}$ of $\epsilon^2$, numerically, and the proposition gives the term of third order.
\begin{proposition}[the third order of a qubit code with a part outside on $\bar A$ only]\label{prop:jlmstodd}
Let $d=2$ and $A_1=\C^2$, let $\chi=\sum_m\sqrt{\mu_m}\,|u_m\rangle|v_m\rangle$ be
a normalized state of $A_2\otimes\bar A$ with all $\mu_m>0$, and let
\[
K=\sum_mh_m\otimes|u_m\rangle|v_m\rangle+\sum_{m,b}W_{m,b}\otimes|u_m\rangle|b\rangle
\]
map the logical qubit to $A_1\otimes A_2\otimes\bar A$, with $h_m$ Hermitian and
traceless, $W_{m,b}$ traceless, and the $|b\rangle$ orthonormal and orthogonal
to every $|v_m\rangle$. Let $\mathbf 1\otimes\chi+K$ be a multiple of an
isometry, write $K^\dagger K=e\,\mathbf 1+G_0$ with $\tr G_0=0$, and put
\begin{gather*}
T(s)=(\mathbf 1\otimes\chi+sK)\,g(s)^{-1/2},\qquad g(s)=(1+s^2e)\mathbf 1-s(1-s)G_0,\\
x_m=\frac{h_m}{\sqrt{\mu_m}}+\tfrac12G_0,\qquad\Omega_m=\sum_bW_{m,b}W_{m,b}^\dagger .
\end{gather*}
Then $T(s)$ is an isometry for small $s$, $\sum_m\mu_mx_m=0$, and for the
proto-area $S_{PA}(\rho)=S(\rho_A)-S(\rho_{A_1})$ of $T(s)$:
\begin{enumerate}[label=(\alph*),nosep]
\item the averaged response is
\begin{equation}\label{eq:jlmstodd}
\begin{gathered}
S_{PA}(\tfrac12)-\langle S_{PA}(\lambda)\rangle=b_2(s)\,f_2(\lambda)+O(s^4),\\
b_2(s)=\tfrac23\Big[s^2\sum_m\mu_m\tr x_m^2+s^3\sum_m\tr\big(x_m\Omega_m\big)\Big],
\end{gathered}
\end{equation}
for every spectrum $\lambda$ of full rank, and the remainder is of fourth
order together with its derivatives in $\lambda$, uniformly on compact sets
of such spectra;
\item for every pair shape with $\sigma_0$ of full rank,
$\langle\Delta\rangle(\rho_0,\sigma_0)=b_2(s)\,B_{f_2}(\rho_0,\sigma_0)+O(s^4)$
with $B_{f_2}$ of~\eqref{eq:jlmstprofile}, and for every Fisher direction
$\langle F\rangle$ is $b_2(s)$ times that of $f_2$ up to $O(s^4)$;
\item the skew relative to the nearest exact code is
$\epsilon^2(s)=s^2\big(e-\tfrac18\tr G_0^2\big)+\tfrac12s^3\tr G_0^2+O(s^4)$.
\end{enumerate}
\end{proposition}
\noindent The proof is in Appendix~\ref{app:jlmstodd}. In the proposition
$h_m$ is the block of the skew on the level $m$ and $W_{m,b}$ are its blocks from
the level $m$ of $A_2$ to the states $b$ of $\bar A$ outside the levels, the
part $Y'$ of the remark after Proposition~\ref{prop:fourth}; the code has no part
with $A_2$ outside the levels.
The term of third order leaves the profile unchanged and multiplies
$b_2/\epsilon^2$ by $1+a\,s$, with
\[
a=\frac{\sum_m\tr(x_m\Omega_m)}{\sum_m\mu_m\tr x_m^2}-\frac{\tfrac12\tr G_0^2}{e-\tfrac18\tr G_0^2},
\]
which is $0.09404$ and $0.04553$ at $k=16$ and $32$, that is $0.30\,\epsilon$
and $0.22\,\epsilon$; this is the term of third order of the remark after
Proposition~\ref{prop:fourth}, carried by the part of the skew with $A_2$
inside the levels and $\bar A$ outside, $8.7\%$ and $4.4\%$ of $\epsilon^2$
in the limit, since the skew inside the levels alone gives none by
Proposition~\ref{prop:third} and $\sum_m\mu_mx_m=0$. As $s\to0$ the profile
of the ring tends to that of~\eqref{eq:jlmstprofile}, and $b_2/\epsilon^2$
tends to $\tfrac43$ times the share of the skew inside the levels,
$1.2175$ and $1.2751$, and the odd part of the exact profile in $s$ agrees
with $a$, numerically.

\subsection{Evolution off the kernel and the flow of the area}\label{sec:evolve}
Every state of a quiver code is annihilated by $G$
(\S\ref{sec:skew}), so under $e^{-iGt}$ nothing in those codes moves. Here states of
$\C^3/\Z_3$ at level two that lie outside $\ker G$ are evolved by
$e^{-iGt}$. The entropy of the cut keeps its exact division into an area
term, a Shannon term and a bulk term at every time, and the area term moves
at the rate $i\langle[G,\hA]\rangle_t$. A code pushed off the kernel by the
flow of the area operator leaks out of it by an amount that does not depend
on time and is, at leading order, the defect $\dfc^2$ of \S\ref{sec:defect}
in its dynamical form~\eqref{eq:defectdyn}. Along the evolution of the
link-cut qutrit the skew changes by a factor $2.3$ while $b_2/\epsilon^2$
changes by about one per cent: $b_2$ follows $\epsilon^2$. The flow of the
area is the code counterpart of the relative boost: it leaves the state of
each side unchanged and twists the operators that cross the cut.

\paragraph{Setting.}\label{sec:evolvesetting}
The theory is $\C^3/\Z_3$ at level two and the cut $\Sigma$ is the set of
arrows $X$, as in \S\ref{sec:quiver}: for $N=2,\dots,5$ the gauge-invariant
space $\cH^G$ has dimension $756$ and the code $\cC=\ker G$ dimension
$K=83$, and $P$ is the projector on $\cC$. The area operator
$\hA=\sum_\alpha a_\alpha\Pi_\alpha$ takes three values, one on the sector $SS$,
one on $SA$ and $AS$, and one on $AA$ (\S\ref{sec:skew}), spaced by
$\Delta_N=\log\frac{N+1}{N-1}$. A state evolves as
$\rho(t)=e^{-iGt}\rho\,e^{iGt}$, and $\langle\cdot\rangle_t$ is the
expectation in $\rho(t)$. The states are two Haar-random vectors of $\cH^G$,
the maximally mixed code state moved off the kernel by the flow of the area,
$\rho_\theta=e^{i\theta\hA}(P/K)e^{-i\theta\hA}$ with $\theta$ from $0.025$
to $0.2$, and the link-cut qutrit of \S\ref{sec:qutrit} moved in the same
way, over two periods of the slowest mode of $G$. Since $G$ is gauge
invariant, $\rho(t)$ stays in $\cH^G$, and Lemma~\ref{lem:block} applies at
every time:
\begin{equation}\label{eq:evolvesplit}
S_\Sigma(t)=\langle\hA\rangle_t+H(p_t)+S_{\rm bulk}(t),\qquad
S_{\rm bulk}(t)=\sum_\alpha p_\alpha(t)\,S\big(\sigma_\alpha(t)\big);
\end{equation}
computed directly in the Fock space of $\Sigma$, $S_\Sigma(t)$ agrees with
the right-hand side to $5.0\times10^{-14}$, numerically. The area operator does not depend on time, so
\begin{equation}\label{eq:evolverate}
\frac{d}{dt}\langle\hA\rangle_t=i\big\langle[G,\hA]\big\rangle_t ,
\end{equation}
which vanishes for a state on $\cC$: the area term moves only because the
dynamics does not commute with the area, and the same commutator gives the
defect~\eqref{eq:defectdyn}.

\paragraph{The split and the motion of the area.}\label{sec:evolvesplitarea}
For a code moved off the kernel by the flow of the area the motion is
controlled by two numbers.
\begin{proposition}[the area flow]\label{prop:evolveflow}
Let $\rho$ be a state on $\cC$, $\Pi_\omega$ the spectral projector of $G$ at the
eigenvalue $\omega>0$, $\rho_\theta=e^{i\theta\hA}\rho\,e^{-i\theta\hA}$ and
$\rho_\theta(t)=e^{-iGt}\rho_\theta e^{iGt}$. Put
\begin{align*}
\dfc^2(\rho)&=\tr\big(\rho\hA(1-P)\hA\big)=\tr\big(\rho\,[G,\hA]^\dagger(G^+)^2[G,\hA]\big),\\
\gamma(\rho)&=\tr\big(\rho\hA G\hA\big)=\tr\big(\rho\,[G,\hA]^\dagger G^+[G,\hA]\big).
\end{align*}
\begin{enumerate}[label=(\alph*),nosep]
\item The leakage $\ell=\tr\big((1-P)\rho_\theta(t)\big)$ does not depend on $t$,
and $\ell=\theta^2\dfc^2(\rho)+O(\theta^3)$.
\item $\langle\hA\rangle_t=\tr(\rho\hA)+2\theta\sum_{\omega>0}\sin(\omega t)\,
\tr\big(\rho\hA\Pi_\omega\hA\big)+O(\theta^2)$; the weights
$\tr(\rho\hA\Pi_\omega\hA)$ sum to $\dfc^2(\rho)$, so the area term moves by at
most $2\theta\dfc^2(\rho)$ at this order.
\item At $t=0$, $d\langle\hA\rangle_t/dt=2\theta\gamma(\rho)+O(\theta^2)$, and the
error is $O(\theta^3)$ when $\rho$, $\hA$ and $G$ are real.
\end{enumerate}
\end{proposition}
\noindent The proof is in Appendix~\ref{app:dynflow}. So the leakage out of the code is conserved by the evolution, and
at leading order it is the defect in the dynamical
form~\eqref{eq:defectdyn}, whose metric reading follows that equation; the
area term oscillates with the frequencies of $G$, weighted by a measure of
mass $\dfc^2(\rho)$ and first moment $\gamma(\rho)$. Numerically, the
leakage is constant in $t$ to $9\times10^{-14}$ relative, $\ell/\theta^2$
tends to $\dfc^2$ of~\eqref{eq:defectdyn} with a correction of relative order
$\theta^2$, and the mean frequency $\gamma/\dfc^2$ of the leaked part lies at
$2.2$ to $1.8$ times the gap of $G$ for $N=2$ to $5$.

The slope at $t=0$ has a closed form in these states, because at level two
no term of $G$ changes the area by $\pm2\Delta_N$: at every $\theta$
\begin{equation}\label{eq:evolveslope}
\frac{d}{dt}\langle\hA\rangle_t\Big|_{t=0}=\frac{2\gamma(\rho)}{\Delta_N}\,\sin(\theta\Delta_N),
\end{equation}
which the computed slope obeys to $3\times10^{-14}$ relative at $N=2$ and $3$,
numerically.

\paragraph{The near-wall family.}\label{sec:evolvenearwall}
Near the wall $q=1$ of the marginal deformation~\eqref{eq:Wq} the $83$ lowest
eigenvalues of $G(1-\delta)$ are $\delta^2\mu_j+O(\delta^4)$, with $\mu_j$
those of the operator $h$ of~\eqref{eq:liftop}, and the states of the lifted
space follow $e^{-i\delta^2ht}$ over a full period of its slowest mode to
$2.2\times10^{-2}$ for $\delta\le0.1$ at $N=2$ and $3$, numerically: leaving
the wall acts on the code as the energy penalty $\delta^2h$ of
\S\ref{sec:betalift}.

\begin{figure}[t]
\centering
\includegraphics[width=0.78\textwidth]{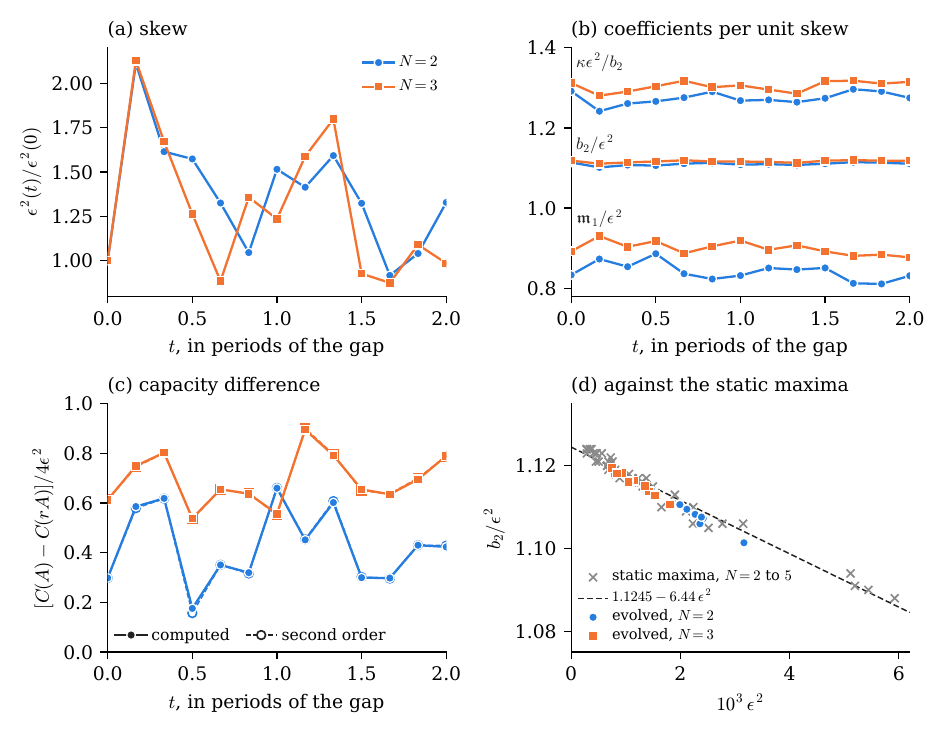}
\caption{The link-cut qutrit moved by the flow of the area, $\theta_c=0.1$,
and evolved by $G$, at $13$ times over two periods of the gap, for $N=2$ and
$3$, in the frame of the nearest exact code re-optimized at each time:
$\epsilon^2(t)/\epsilon^2(0)$, $b_2/\epsilon^2$, $\mathfrak m_1/\epsilon^2$,
$\varkappa\epsilon^2/b_2$, and the capacity difference
$[C(A)-C(rA)]/4\epsilon^2$ with its second-order
value~\eqref{eq:mdynreading} from the blocks of the skew. The skew more than
doubles while $b_2/\epsilon^2$ stays within about one per cent of
$\tfrac98$; the capacity moves with the place of the skew among the levels
of the reference state and not with $\mathfrak m_1$.}
\label{fig:evolvedqutrit}
\end{figure}

\paragraph{The evolved logical qutrit.}\label{sec:evolvequtrit}
The link-cut qutrit $V_q$, moved by the flow of the area with $\theta_c=0.1$
and evolved, gives a family of codes $V(t)=e^{-iGt}e^{i\theta_c\hA}V_q$,
computed at $13$ times over two periods of the gap. At each time the recovery
is optimized afresh in the frame of the nearest exact code, and $\epsilon^2(t)$,
$\mathfrak m_1(t)$ and $b_2(t)$ are computed in it, $b_2$ with a product rule
on $U(3)$. By Proposition~\ref{prop:agenflow} below the flow leaves the state
of each side unchanged, so what changes is due to $G$.
Figure~\ref{fig:evolvedqutrit} shows the result. Along the evolution
$\epsilon^2$ changes by a factor $2.3$ at $N=2$, $2.4$ at $N=3$ and $3.1$ at $N=4$ while
$b_2/\epsilon^2$ stays within $1.2\%$, $0.8\%$ and $0.6\%$, $\mathfrak m_1/\epsilon^2$
varies by $9\%$, $6\%$ and $8\%$, and $f_2$ fits the response with $R^2\ge0.9998$ at
every time, numerically; the evolved values lie within $0.3\%$ of the
line~\eqref{eq:ccklpfit} on which the local maxima of the static qutrit lie.
The JLMS defect follows $b_2$ in the same way at $N=2$ and $3$: at each time its profile is
$\varkappa\epsilon^2g$ to $0.9\%$, and $\varkappa\epsilon^2/b_2$ stays between
$1.24$ and $1.32$, numerically.

\paragraph{The area as a generator.}\label{sec:agen}
The flow $e^{i\theta\hA}$ that moves the states off the kernel is the code
counterpart of the relative boost that the area of an extremal surface
generates in gravity~\cite{BCRS,KaplanMarolf}, in the following sense. Let $\cH^G=\bigoplus_\alpha\cH_A^\alpha\otimes\cH_{\bar A}^\alpha$ be the
gauge-invariant space with the sectors $\alpha$ of the flux through the cut,
$\Pi_\alpha$ the projector on the sector $\alpha$,
$\hA=\sum_\alpha a_\alpha\Pi_\alpha$ and $U_\theta=e^{i\theta\hA}$, and let
$\Pi^A_\alpha$ and $\Pi^{\bar A}_\alpha$ be the projectors on
$\cH_A^\alpha$ and on $\cH_{\bar A}^\alpha$.
\begin{proposition}[the flow of the area]\label{prop:agenflow}
\begin{enumerate}[label=(\alph*),nosep]
\item On $\cH^G$, $U_\theta=U^A_\theta\otimes\mathbf 1=\mathbf 1\otimes U^{\bar A}_\theta$
with $U^A_\theta=\sum_\alpha e^{i\theta a_\alpha}\Pi^A_\alpha$ and
$U^{\bar A}_\theta$ likewise.
\item For every state $\rho$ of $\cH^G$ and a reference $R$, the reduced
states of $U_\theta\rho\,U_\theta^\dagger$ on $RA$ and on $R\bar A$ are those
of $\rho$. For a code $V$ and the moved code $V_\theta=U_\theta V$ the
entropies, coherent informations and relative entropies of logical states on
either side, the proto-area, the skew and the JLMS defect are therefore the
same, and a decoder that acts on one side has the same entanglement fidelity.
\item An operator $W$ with $W=\Pi_\beta W\Pi_\alpha$ obeys
$U_\theta WU_\theta^\dagger=e^{i\theta(a_\beta-a_\alpha)}W$; the operators of
either side that preserve the sectors are fixed. With $P$ the projector on a
code of dimension $d$,
$\tfrac1d\tr\big(PU_\theta PU_\theta^\dagger\big)=1-\theta^2\dfc^2+O(\theta^4)$
with $\dfc^2=\tfrac1d\tr\big(P\hA(1-P)\hA\big)$, the defect of
\S\ref{sec:defect}, and a pure state $\psi$ has
$|\langle\psi|U_\theta|\psi\rangle|^2=\big|\sum_\alpha p_\alpha e^{i\theta a_\alpha}\big|^2$,
the characteristic function of its distribution of areas.
\item If $-\log\rho_A=\hA+h$ on the support of $\rho_A$, with $h$ the
logarithm of the sector weights and the modular Hamiltonian within the
sectors, then $\rho_A^{-i\theta}=U^A_\theta\,e^{i\theta h}$: the flow is the
modular flow of one side less its part within the sectors.
\end{enumerate}
\end{proposition}
\noindent The proof is in Appendix~\ref{app:dynflow}. So nothing that one side can measure detects the flow, which by (d) is
generated by the area term of the modular Hamiltonian of~\cite{JLMS}; what it
moves is the code subspace, by the leakage of
Proposition~\ref{prop:evolveflow}, and the operators that cross the cut. This
is the structure of the boost of~\cite{BCRS,KaplanMarolf}, and the proposition proves the
reading of the flow $e^{it\hA}$ in \S\ref{sec:skew}.

\emph{Four legs: the twist.} For four legs of spin $j$ the space of
intertwiners has the basis $|J\rangle$ of the spin $J=j_{12}$ through the cut
$12|34$, and an area $\hA=a(J)$. The Casimir $C_{13}=(S_1+S_3)^2$ of the
crossing cut is tridiagonal in this basis, $C_{13}=D+T+T^\dagger$ with $T$
raising $J$ by one, and, by the identity of \S\ref{sec:pr} with the legs
relabelled, $[C_{12},C_{13}]=4i\,\mathcal V$ with
$\mathcal V=S_1\cdot(S_2\times S_3)$.
\begin{proposition}[the twist of a node of four legs]\label{prop:agentwist}
\begin{enumerate}[label=(\alph*),nosep]
\item Conjugation by $U_\theta$ gives
\[
U_\theta C_{13}U_\theta^\dagger=D+\sum_J\big(e^{i\theta(a_{J+1}-a_J)}T_J+\text{h.c.}\big)
\]
with $T_J$ the part of $T$ from $J$ to $J+1$, and
\[
[\hA,C_{13}]=2i\sum_J\frac{a_{J+1}-a_J}{J+1}\,\mathcal V_J ,
\]
with $\mathcal V_J$ the part of $\mathcal V$ between $J$ and $J+1$.
\item $e^{i\pi J}$ is $(-1)^{2j}$ times the exchange of the legs $1$ and $2$.
\end{enumerate}
\end{proposition}
\noindent The proof is in Appendix~\ref{app:dynflow}. The phase between neighbouring values of $J$ is the dihedral angle
of the tetrahedron at the edge dual to the cut~\cite{BianchiHaggard}, so the
flow shifts that angle by $\theta(a_{J+1}-a_J)$, and (b) is the value at the
angle $\pi$ of the bending flow that the length of a diagonal of a closed
polygon generates~\cite{KapovichMillson}. For a coherent
intertwiner~\cite{LS} the flow of the label $J+\tfrac12$ by $\theta$ agrees
with that bending to a fidelity of at least $0.998$ for $\theta\le2$,
numerically, while the area $\log(2J+1)$ turns each sector by its own angle.

The flow thus shares with the boost that it is generated by the area, acts
trivially on both sides, changes their relative frame and does not commute
with the areas of crossing surfaces. It differs in that its angle is compact,
in that its turn $\theta\,a'(J)$ is not rigid, since the area of these codes
is the logarithm of a dimension and not the label conjugate to the angle, and
in that it carries a code subspace out of itself at the rate $\dfc^2$.

\subsection{The displacement of an extremal cut}\label{sec:qes}
The response of the proto-area to the logical spectrum found in~\cite{CCKLP},
$b_2f_2$ with $b_2$ of second order in the skew, is not the displacement of an
extremal cut. The two differ in the form of their dependence on the logical
state, in the order at which they appear, and in what they displace. In a
discrete family of cuts the displacement term $-(\partial_x S_{\rm bulk})^2/2A''$
of a quantum extremal surface~\cite{EngelhardtWall} is absent at every order
until two cuts tie, and at a tie it is replaced by a term whose stiffness is
the inverse density of the difference of the modular energies of the two cuts.
One code of intertwiners contains a family of cuts whose extremal cut is
interior.

\paragraph{A family of cuts.}\label{sec:qesfamily}
Let $\rho$ be a logical state of a code. A \emph{cut} $x$ is a pair of a
Hermitian logical operator $L_x$, the area operator of the cut compressed to the
code, and a subalgebra $\mathcal B_x$ of the logical algebra, the part of the
logical system on the side of the region; its generalized entropy is
\begin{equation}\label{eq:sgenx}
\Sgen(x;\rho)=\tr(\rho L_x)+S(\rho;\mathcal B_x),
\end{equation}
with $S(\rho;\mathcal B)$ the entropy of $\rho$ on $\mathcal B$. For a family
$X$ of cuts put
\begin{equation}\label{eq:smin}
\mathcal S(\rho)=\min_{x\in X}\Sgen(x;\rho),
\end{equation}
and call a minimizer $x^*(\rho)$ an extremal cut. In a network $X$ is the set
of cuts homologous to a boundary region and $\mathcal S$ is its entropy at
leading order; on the gauge-invariant space of a quiver each $\Sgen(x;\cdot)$ is
the entropy of a region of arrows, by Lemma~\ref{lem:block}, and $\mathcal S$
is the least of them. For a reference state $\rho_0$ with extremal cut $x_0$,
the proto-area of the family is $\mathcal S(\rho)-S(\rho;\mathcal B_{x_0})$,
the entropy less the bulk entropy of the reference wedge, and
\begin{equation}\label{eq:displacement}
D(\rho)=\mathcal S(\rho)-\Sgen(x_0;\rho)=\min_{x\in X}\big[\Sgen(x;\rho)-\Sgen(x_0;\rho)\big]\le0
\end{equation}
is the \emph{displacement term}: the part of the proto-area that is not the
expectation $\tr(\rho L_{x_0})$ of an operator. For a smooth one-parameter
family with $\Sgen(x;\rho)=\Sgen(x_0;\rho)+c(\rho)(x-x_0)+\tfrac12\kappa(x-x_0)^2$,
$\kappa>0$, it is $D=-c^2/2\kappa$, with $c(\rho)=\partial_x\Sgen(x_0;\rho)$,
which vanishes at $\rho_0$, and the stiffness $\kappa=\partial_x^2\Sgen$.

\begin{proposition}[discrete displacement]\label{prop:qesdiscrete}
\begin{enumerate}[label=(\alph*),nosep]
\item $\mathcal S$ is concave in $\rho$, and $D=0$ on the open set of states
for which $x_0$ is the unique minimizer. If $x_0$ is the unique extremal cut of
$\rho_0$, the proto-area of the family is linear in $\rho$ in a neighbourhood of
$\rho_0$: the displacement term vanishes there identically.
\item For cuts at the points $x_0+ak$, $k\in\Z$, of a profile
$\Sgen(x_0;\rho)+c\,(x-x_0)+\tfrac12\kappa(x-x_0)^2$,
\[
D=-\frac{c^2}{2\kappa}+\frac{\kappa a^2}{2}\,\mathrm{dist}\Big(\frac{c}{\kappa a},\Z\Big)^{2},\qquad
-\frac{c^2}{2\kappa}\le D\le-\frac{c^2}{2\kappa}+\frac{\kappa a^2}{8},
\]
the extremal cut is at the integer nearest to $-c/\kappa a$, and $D=0$ for
$|c|\le\kappa a/2$.
\end{enumerate}
\end{proposition}
\noindent The proof is in Appendix~\ref{app:dynqes}. So in a discrete family the displacement of the extremal cut is not a
perturbative effect: the cut stays where it is until the change of the gradient
of the generalized entropy exceeds half the second difference of the area, and
the only nonlinearity is the kink $\min(0,\Delta_{12})$ at a tie of two cuts,
with $\Delta_{12}$ the difference of their generalized entropies; the continuum
term $-c^2/2\kappa$ is recovered when many cuts are crossed, $|c|\gg\kappa a$.
The cuts of \S\ref{sec:colour}, \S\ref{sec:ring} and \S\ref{sec:singlet} are of
three kinds in this respect. The blocks of $M$ of $N$ colours form a family
with $x=M/N$ in which the area is $N^2a(x)$, with a second difference in $M$
between $-17$ and $-76$ at occupations $N^2$ to $10N^2$ by the table
after~\eqref{eq:areamacro}, so a logical system of a few qubits does not move the cut; on the orbifold ring
$\kappa=0$ exactly, by Proposition~\ref{prop:extring} below, and there is no
restoring force; and for a node of four spins $\tfrac12$ the three pairings
tie at the maximally mixed logical state, where the average over logical
bases of the least entropy at Bloch radius $t$ is
$\log2+\tfrac12\log3-\tfrac{3\sqrt3}{16}\log3\;t+O(t^2)$, of first order in
$t$, while $f_2=t^2/3+O(t^4)$.

\paragraph{A tie of two cuts.}\label{sec:qestie}
The kink is smoothed when the areas fluctuate. Let $K_1$, $K_2$ be the
modular energies of two cuts, random variables over the joint sectors of the two
cuts with means $\Sgen(1)$ and $\Sgen(2)$, and consider the average of the
minimum over the sectors~\cite{DongWang,MWW,AkersPeningtonLO},
\begin{equation}\label{eq:emin}
\bar{\mathcal S}=\mathbb E\min(K_1,K_2)=\Sgen(1)+m(\Delta_{12}),\qquad m(u)=\mathbb E\min(0,u+\xi),
\end{equation}
with $\Delta_{12}=\Sgen(2)-\Sgen(1)$ and $\xi=K_2-K_1-\Delta_{12}$.
\begin{proposition}[the averaged minimum]\label{prop:emin}
The function $m$ is concave and non-decreasing, with
\[
\min(0,u)-\tfrac12\mathbb E|\xi|\le m(u)\le\min(0,u),\qquad
m(0)=-\tfrac12\mathbb E|\xi|,\qquad m'(u)=\mathbb P(\xi<-u),
\]
the last wherever $\xi$ has no atom at $-u$; and if $\xi$ has a density
$f$ continuous at $-u$, then $m''(u)=-f(-u)$. For a Gaussian
$\xi$ of variance $\sigma^2$, $m(0)=-\sigma/\sqrt{2\pi}$ and
$m(u)=m(0)+\tfrac12u-u^2/(2\sqrt{2\pi}\,\sigma)+O(u^4/\sigma^3)$.
If a logical state $\rho$ with eigenvalues $\lambda_i$, independent of the
sectors, lies in the wedge of the cut~$2$, so that $K_2=K_2^{(0)}-\log\lambda_i$
with probability $\lambda_i$, then
\begin{equation}\label{eq:tracefn}
\bar{\mathcal S}(\rho)-\Sgen(2;\rho)=-\tr\big[\rho\,\tau(-\log\rho)\big],\qquad
\tau(s)=\mathbb E\big(s-\eta\big)_+,\quad \eta=K_1-K_2^{(0)} .
\end{equation}
\end{proposition}
\noindent The proof is in Appendix~\ref{app:dynqes}. At a tie the counterpart of $-c^2/2\kappa$ is therefore
$-\tfrac12f(0)\,\delta^2$ for a change $\delta$ of $\Delta_{12}$: the
stiffness $A''$ is replaced by the inverse of the density, at zero, of the
difference of the modular energies of the two cuts, $\sqrt{2\pi}\,\sigma$ for
a Gaussian, and the deficit at the tie is half the mean absolute deviation of
that difference. By~\eqref{eq:tracefn} the dependence on the logical state is
through a trace function of $\rho$; in the Gaussian window it is
$-\big[(\Delta_{12}^{(0)}+S(\rho))^2+C(\rho)\big]/(2\sqrt{2\pi}\,\sigma)$ up to
a term linear in $S(\rho)$, with $C(\rho)=\Var_\rho(-\log\rho)$ the capacity of
the logical state and $\Delta_{12}^{(0)}$ the value of $\Delta_{12}$ without
it. The identification of the entropy of a network with~\eqref{eq:emin} is the
approximation of fixed-area sectors of~\cite{DongWang,MWW,AkersPeningtonLO},
which holds at leading order for large $\sigma$; \S\ref{sec:twocut} tests it.

\paragraph{Comparison with the response to a skew.}\label{sec:qesf2}
For a skewed code under the hypotheses of Corollary~\ref{cor:universal}, with
blocks $H^{mn}$ between levels of equal weight $\mu_n$ and logical dimension
$d$, the second-order formula~\eqref{eq:levels} for the proto-area reads, in
the eigenbasis of $\rho$,
\begin{equation}\label{eq:skewkernel}
\begin{gathered}
S_{PA}(\rho)=S(\chi_{A_2})+\ell(\rho)-\tfrac12\sum_{i,j}\tilde g(\lambda_i,\lambda_j)\sum_{m,n}\mu_n\big|H^{mn}_{ij}\big|^2,\\
\tilde g(x,y)=(x+y)^2L(x,y)-2(x+y),
\end{gathered}
\end{equation}
with $\ell$ linear and $L(x,y)=(\log x-\log y)/(x-y)$.
\begin{proposition}[the two Hessians]\label{prop:hessians}
\begin{enumerate}[label=(\alph*),nosep]
\item For $\rho=\tfrac1d+D$ with $D$ Hermitian of zero trace,
\eqref{eq:skewkernel} is
$S_{PA}(\tfrac1d)+\text{linear}-\tfrac d6\sum_{m,n}\mu_n\big\|[D,H^{mn}]\big\|^2+O(D^3)$.
The quadratic form vanishes exactly on the $D$ that commute with every block of
the skew, and if some block is not a multiple of the identity its rank is at
least $2(d-1)$.
\item For a family of cuts with $k$ real parameters and a positive definite
matrix $\kappa$ of second derivatives, $D(\rho)=-\tfrac12\,c(\rho)^{T}\kappa^{-1}c(\rho)$
with $c$ smooth and $c(\rho_0)=0$, and the Hessian of $D$ at $\rho_0$ has rank at
most $k$. For one parameter it is minus the square of a linear function.
\item Averaged over the unitaries of the logical system at a fixed spectrum
$\lambda$, with $\rho_0=\tfrac1d$ and $c(\rho)=\tr\big((\rho-\rho_0)a\big)+s\,\big(S(\rho)-\log d\big)$
for a logical operator $a$ and a number $s$,
\[
-\langle D\rangle=\frac1{2\kappa}\Big[s^2\big(\log d-S(\lambda)\big)^2
+\frac{d\,v_a}{d^2-1}\Big(\sum_i\lambda_i^2-\frac1d\Big)\Big],\qquad
v_a=\frac{\tr a^2}{d}-\Big(\frac{\tr a}{d}\Big)^{2},
\]
which is bounded on the simplex of spectra, whereas $f_2$ grows as
$-\tfrac1d\log\lambda_{\min}$. Near the flat spectrum, with $\lambda_i=\tfrac1d+\delta_i$
and $q=\sum_i\delta_i^2$, the functions $f_2$, $\sum_i\lambda_i^2-\tfrac1d$ and
$C(\lambda)$ are $\tfrac d3q$, $q$ and $d\,q$ at leading order.
\end{enumerate}
\end{proposition}
\noindent The proof is in Appendix~\ref{app:dynqes}. The response to a skew and the displacement of a cut are thus
different functions of the logical state. Before the average the first is a
sum of squares of commutators with the skew, of rank at least $2(d-1)$, and the
second the square of one linear function for each parameter of the family;
the Hessians of \S\ref{sec:jlmshessian} have full rank in every code. After
the average they agree at leading order near the flat spectrum, as any two
symmetric functions with a minimum there do, and differ away from it, so that
they are told apart by steep spectra, by a qutrit, or by the Hessian before
the average, and not by a fit at moderate spectra. They also differ in order:
the response to a skew has the coefficient $b_2=\tfrac{d^2}{d^2-1}\epsilon^2$
with the same $\epsilon^2$ that sets the error of recovery, while the
displacement term has coefficient $1/\kappa$, independent of that error, which
is the separation of the two in gravity noted in~\cite{WittenEWR}.

The two have a common variational form, which shows what each displaces. With
$\sigma=\rho\otimes\chi_{A_2}$, $\delta$ the first-order change of the state of
$A$ under the skew, and $g_\sigma$ the Bogoliubov--Kubo--Mori metric, the
second-order term of the proto-area of a skewed code is
\begin{equation}\label{eq:variational}
-\tfrac12\big[g_\sigma(\delta,\delta)-g_\rho(\tr_{A_2}\delta,\tr_{A_2}\delta)\big]
=\min_{y:\ \tr_{A_2}y=0}\big[g_\sigma(\delta,y)+\tfrac12g_\sigma(y,y)\big],
\end{equation}
because $g_\sigma(\zeta\otimes\chi_{A_2},y)=g_\rho(\zeta,\tr_{A_2}y)$ for every
$\zeta$, so that the operators with $\tr_{A_2}y=0$ are the orthogonal complement
of the changes of the logical state; the left-hand side is the loss of metric
of the remark after Proposition~\ref{prop:levels}~\cite{LiProto}. This has the
form of~\eqref{eq:displacement} with the position of the cut replaced by the
state of $A$ at a fixed recovered logical state, and the second difference of
the area replaced by the metric at $\rho\otimes\chi_{A_2}$, which depends on
the logical state and diverges as $1/\lambda_{\min}$; the logarithm in $f_2$
comes from this. The stiffness of a displaced cut is a property of the family
of cuts and does not depend on the logical state at leading order.

\paragraph{An extremal cut inside one code.}\label{sec:extcut}
The statements above are about a family of cuts; we now ask whether one
quiver code contains a family whose generalized entropy has an interior
minimum, so that they become statements about the gauge theory itself. It
does. In the codes of intertwiners the nested cuts, which cut off the legs one
at a time in a fixed order, all commute, and when the reference and the
logical labels sit on the internal links of the coupling tree the generalized
entropy of every cut has a closed form. Let the legs $1,\dots,n$ carry spins
$j_1,\dots,j_n$ and couple them in the order $((j_1j_2)j_3)\cdots$, so that $J_k$
is the total spin of the legs $1,\dots,k$. The paths $(J_1,\dots,J_{n-1})$ with
$J_1=j_1$, $J_{k+1}\in j_{k+1}\otimes J_k$ and $J_{n-1}=j_n$ label an orthonormal
basis of the invariants, and the cut $k$, between the regions $\{1,\dots,k\}$
and $\{k+1,\dots,n\}$, is diagonal in it for every $k$: by the block structure
of \S\ref{sec:intrec} its area operator is $\hA_k=\log(2J_k+1)$, its centre is
$J_k$, and $\mathcal B_k$ is the algebra of the prefixes $(J_2,\dots,J_{k-1})$
of the paths through $J_k$. The leg $1$ is maximally mixed, so for every state
$\rho$ of the code
\begin{equation}\label{eq:extends}
\Sgen(1;\rho)=\log(2j_1+1),\qquad \Sgen(n-1;\rho)=\log(2j_n+1)+S(\rho),
\end{equation}
because $J_1$ and $J_{n-1}$ are fixed and $\mathcal B_{n-1}$ is the whole logical
algebra; the two end cuts tie for every pure logical state.

\begin{lemma}[codes of spin-network states]\label{lem:extpaths}
Let a set of paths agree outside a set $M$ of internal links and contain every
combination of values $J_m\in V_m$, $m\in M$, so that their span is
$\bigotimes_{m\in M}\C^{V_m}$. For a logical state $\omega$ on it let $\omega_{<k}$
be its reduction to the factors with $m<k$, $L_k=\sum_{J\in V_k}\log(2J+1)\,|J\rangle\langle J|$
and $\Delta_k$ the dephasing of the factor $k$. Then
\begin{equation}\label{eq:extpaths}
\Sgen(k;\omega)=\begin{cases}\log(2J_k+1)+S(\omega_{<k}),& k\notin M,\\
\tr(\omega L_k)+S\big(\Delta_k\,\omega_{<k+1}\big),& k\in M.\end{cases}
\end{equation}
\end{lemma}
\noindent The proof is in Appendix~\ref{app:dynqes}. So a label left of a cut is in its wedge, a label at the cut is in
its centre and enters through its distribution alone, and a label right of it
is outside; for a path state the generalized entropy is the area, and an
interior minimum of the area along a path is an interior extremal cut.

\begin{proposition}[the six-leg code]\label{prop:extsixleg}
Let $|i\rangle=\sum_J\sqrt{p_J}\,|k_0,J;k_i,J\rangle$, $p_J\propto2J+1$, be the code of
six legs of spin $j$ of \S\ref{sec:intrec}, with $j_{12}=k_0$, $J=j_{123}$ and
the logical label $k_i=j_{45}$, and take the nested cuts in the order
$1,2,3,6,4,5$ of the legs. For every logical state $\rho$ with diagonal $q$,
\begin{multline}\label{eq:extsixleg}
\Sgen=\Big(\log(2j+1),\ \log(2k_0+1),\ \log\textstyle\sum_J(2J+1),\\
\textstyle\sum_iq_i\log(2k_i+1)+H(q),\ \log(2j+1)+S(\rho)\Big).
\end{multline}
At $j=2$, where $k_0=2$ and $k_i=1,2,3$, the fourth cut is the unique extremal cut
exactly when $q_1\log3+q_2\log5+q_3\log7+H(q)<\log5$, the displacement term is
$D=\min\big(0,\log5-q_1\log3-q_2\log5-q_3\log7-H(q)\big)$ relative to it, and the
first two cuts tie for every logical state.
\end{proposition}
\noindent The proof is in Appendix~\ref{app:dynqes}. At the logical state $|1\rangle$ the profile is $\log(5,5,15,3,5)$:
the minimum is interior, with $\kappa=\log\tfrac{25}3$ in the generalized
entropy. The cut competing with it is the first or second cut, not a
neighbour, and the threshold is the gap $\log\tfrac53$ to them, not
$\kappa/2$: the profile is not convex, and the quadratic picture of
Proposition~\ref{prop:qesdiscrete}(b) does not describe it. For general $j$
the gap at $|1\rangle$ is $\log\frac{2j+1}{2j-1}$ for integer and
$\log\frac{2j+1}{2j}$ for half-integer $j$, so at large spin the logical
system moves the cut with an entropy of order $1/j$.

\emph{The tie.} At the tie the code gives the bare kink $\min(0,\Delta_{12})$
of Proposition~\ref{prop:emin} with $\xi=0$, and no smoothing, for a
structural reason. In a network the entropy of one region is, in the
approximation of fixed-area sectors, the average over the sectors of the
least modular energy~\cite{DongWang,MWW,AkersPeningtonLO}, and fluctuations
lower it below the least average. In one code every region has a single cut,
by Lemma~\ref{lem:block}, so $\mathcal S$ is a minimum of exact entropies of
different regions, taken after the average, and a fluctuating area enters the
generalized entropy of its own cut through the Shannon entropy of its
distribution, which raises it: in~\eqref{eq:extsixleg} the third cut, the only
one whose area fluctuates in the reference, pays $H(p)$ and is never
extremal. The smoothing of Proposition~\ref{prop:emin} therefore needs a
network, as in \S\ref{sec:twocut}, in which these codes are cells. The same
Shannon term pins the extremal cut of the nested family to the end
cuts~\eqref{eq:extends} in most Haar-random states and coherent
intertwiners~\cite{LS}, although their area often has an interior minimum,
numerically.

\emph{The orbifold ring.} On the ring the area of a window has no interior
minimum, for a reason that holds for any translation-invariant code.
\begin{proposition}[windows of the ring]\label{prop:extring}
Let every state of a code on a ring of $k$ nodes be invariant under the
translation of the nodes, and let $\Sigma_{i,w}$ be the arrows with both ends among
the nodes $i,\dots,i+w$. For every logical state, $\langle\hA\rangle$, the bulk
entropy and $\Sgen$ of $\Sigma_{i,w}$ do not depend on $i$; and for the orbifold
$\C^3/\Z_k$ with weights $(1,1,-2)$, $\langle\hA(\Sigma_{i,w})\rangle$ does not depend on
$w$ for $3\le w\le k-5$.
\end{proposition}
\noindent The proof is in Appendix~\ref{app:dynqes}. The hypothesis holds for the ring code of \S\ref{sec:ring} with $n$
strings and $k>2n$: by Proposition~\ref{prop:condensate} every state of that
code is invariant under the translations. So in every logical state all
windows of a given length tie, $\kappa=0$ along the length, and the bulk
entropy alone orders the cuts. The same argument applies to the translations
of the torus.

\subsection{The tripartite part of the skew and the capacity}\label{sec:qescapacity}
For a flat reference state $\mathfrak m$ is a quarter of the capacity of
entanglement that the skew creates; for unequal levels no functional of the
modular spectrum reduces to $\mathfrak m$, and the capacity measures where in
the spectrum of the reference state the skew lies. Let $A=A_1\otimes A_2$
recover a logical system of dimension $d$, let the code be
$(1+X)(\mathbf 1\otimes\chi)$ with $\chi=\sum_m\sqrt{\mu_m}\,u_mv_m$ and $X$
acting on $A_1$ times the span of the $u_m$, with blocks $X^{mn}$ of zero
trace on $A_1$, and let $H$ be the Hermitian part of $X$. Let the area
operator $\hA$ take the value $a_m$ on the level $m$, the same on both sides,
and let $X$ preserve its sectors. For the Choi state write $C(A)$, $C(rA)$ for
the capacities of its reduced states on $A$ and on $A$ with the reference
$r$, and $-\log\rho=\hA+h$ on each side. Put $k_m=-\log\mu_m$,
$S=S(\chi_{A_2})$, $\bar a=\langle\hA\rangle$ and
\[
\mathfrak h_{mn}=\frac1d\,\Lambda(\mu_m,\mu_n)\,\big\|H^{mn}\big\|^2,\qquad
\Lambda(x,y)=xy\,L(x,y),\quad\Lambda(x,x)=x .
\]
\begin{proposition}[capacity of a skewed code]\label{prop:capacity}
To second order in the skew,
\begin{align}
C(A)-C(rA)&=4\sum_{m,n}\mathfrak h_{mn}\Big[1-\Big(\tfrac{k_m+k_n}2-S\Big)\Big],\label{eq:dcap}\\
2\operatorname{Cov}_A(\hA,h)-2\operatorname{Cov}_{rA}(\hA,h)&=-4\sum_{m,n}\mathfrak h_{mn}\,(a_m-\bar a),\label{eq:dcov}
\end{align}
and $\Var(\hA)$ is the same on the two sides, exactly. The anti-Hermitian part
of the skew does not enter. In particular, for a flat reference state
$C(A)-C(rA)=4\,\mathfrak m$, which is~\eqref{eq:capm}, since $C(rA)=C(\bar A)$
for the pure Choi state; and for a Hermitian skew
within the eigenspaces $E$ of $\chi_{A_2}$, with $\mathfrak m=\sum_E\mathfrak m_E$,
$\mathfrak m_E=\mu_E\|H_E\|^2/d$, the capacity created inside the levels is
$4\,\mathfrak m$, and relative to the nearest exact code, with reference state
$\chi'$,
\begin{align*}
\Var(\hA)-\Var_{\chi'}(\hA)&=\sum_E\mathfrak m_E\big[(a_E-\bar a)^2-\Var_{\chi'}(\hA)\big],\\
C(A)-C(\chi')&=\sum_E\mathfrak m_E\big[4-6(k_E-S)+(k_E-S)^2-C(\chi')\big].
\end{align*}
A skew of weight $\ell$ into sectors that the reference state does not occupy
contributes to~\eqref{eq:dcap}
$-2\ell\log\tfrac1\ell\,\big(\log d-I_c\big)+O(\ell)$, with $I_c$ the coherent
information toward $A$ of the leaked part.
\end{proposition}
\noindent The proof is in Appendix~\ref{app:dyn}. So $\mathfrak m$ is a
quarter of the capacity that the skew creates inside the levels, and for a
flat reference state a quarter of the difference $C(A)-C(rA)$, a functional
of the Choi state that needs no recovery and no parameter; this is the
counterpart of the relation $\mathcal M_2^{NL}=4\,\mathfrak m$ of
Proposition~\ref{prop:nlstab} at a stabilizer Choi state, in line with the
relation of non-local magic to the flatness of the
spectrum~\cite{CaoMagical}. The cross term is not a function of
$\mathfrak m$: it is present in exact codes, where $\mathfrak m=0$, and a skew
changes it by the covariance of the area with the distribution of the
Hermitian skew over the sectors. On the codes of \S\ref{sec:jlms},
$[C(A)-C(rA)]/4\epsilon^2$ is $0.99$ and $1.00$ for the synthetic codes with a
flat reference, $0.30$ and $0.61$ for the link-cut qutrit at $N=2$ and $3$, and
negative for the codes whose response is of the second kind, $-2.6$ to $-4.8$
on the colour cut and $-1.9$ and $-2.6$ on the ring, numerically; these
reference states have unequal levels, for which the sign is the subject of
the next paragraph.

\paragraph{Unequal levels, leakage and the evolution.}\label{sec:mdyn}
For a function $g$ of class $C^2$ on the real line and a state $\sigma$ put
$F_g(\sigma)=\tr\sigma\,g\big(-\log\sigma-S(\sigma)\big)$ on the support of
$\sigma$, so that the capacity is $F_g$ with $g(x)=x^2$. These are the
functionals of the spectrum of the modular Hamiltonian that do not change when
$\sigma$ is multiplied by a maximally mixed state, and therefore agree on $A$
and on $rA$ in an exact code. In the setting of
Proposition~\ref{prop:capacity}, with the skew inside the supports of the
levels, write $x_m=k_m-S$ and $\langle u\rangle_\chi=\sum_m\mu_mu(x_m)$.
\begin{proposition}[modular functionals of a skewed code]\label{prop:mdynforms}
\begin{enumerate}[label=(\alph*),nosep]
\item To second order in the skew,
\begin{equation}\label{eq:mdynforms}
F_g(A)-F_g(rA)=2\sum_{m,n}\mathfrak h_{mn}\,\bar\omega_g(x_m,x_n),\qquad
\omega_g=g''-g'+\langle g'\rangle_\chi ,
\end{equation}
with $\bar\omega_g(x,x')$ the mean of $\omega_g$ over the interval between $x$
and $x'$. For $g(x)=x^2$ this is~\eqref{eq:dcap}, and for a flat reference
state it is $2g''(0)\,\mathfrak m$ for every $g$.
\item The form~\eqref{eq:mdynforms} is non-negative for every skew if
$\omega_g\ge0$ between the levels and only if $\omega_g\ge0$ at the levels.
If it is non-negative for every reference state and every skew, then either
$g$ is affine and $F_g$ is constant, or there is $c>0$ with
$g'(x)\ge c\,e^x$ for all large $x$; in the second case a level whose weight
tends to zero contributes at least $c\,e^{-S}$ to $F_g$, which is then not
continuous in the state. In particular no polynomial $g$ of degree two or more
gives a non-negative form, and the functions $g(x)=e^{ax}$ with $a\ge1$ do.
\item The entropy gives $\log d-I_c=2\sum_{m,n}\mathfrak h_{mn}$ with
$I_c=S(A)-S(rA)$, which is the second-order form~\eqref{eq:icskew} of the
coherent information, and with~\eqref{eq:dcap}
\begin{equation}\label{eq:mdynreading}
C(A)-C(rA)=2\,\big(\log d-I_c\big)\,\big(1-\bar x\big),\qquad
\bar x=\frac{\sum_{m,n}\mathfrak h_{mn}\tfrac12(x_m+x_n)}{\sum_{m,n}\mathfrak h_{mn}},
\end{equation}
the mean modular energy, above the entropy of the reference state, of the
levels that the skew connects. The weights $\bar\omega_g(x_m,x_n)$ are
continuous in the pair of levels, so $\mathfrak m$, the sum of the
$\mathfrak h_{mn}$ over the pairs of equal weight, is the second-order form of
no $F_g$ unless the skew lies within levels of equal weight.
\end{enumerate}
\end{proposition}
\noindent The proof is in Appendix~\ref{app:dynmdyn}. For $g(x)=e^x$ the functional is the rank times $e^{-S}$ and its
form is the entropy statement of~(c) again, so the positive forms add nothing
to the coherent information. The capacity weighs a pair of levels by
$2-x_m-x_n$, which is negative for levels lighter than $e^{-(S+1)}$ on
average.
So in a reference state with unequal
levels the capacity does not measure how much of the skew is tripartite;
by~\eqref{eq:mdynreading} it measures where in the spectrum of the reference
state the Hermitian skew lies, and the sign of $C(A)-C(rA)$ is that of
$1-\bar x$.

\emph{Leakage on one side.} In the frame of the nearest exact code the skew
can have a part $Y'$ with $A$ inside the support of the exact code and
$\bar A$ outside the support of $\chi_{\bar A}$; the converse part is removed
by the frame. Let $q_\beta$ be the eigenvalues of
$\tfrac1d\tr_A Y'Y'^\dagger$ and $\ell'=\sum_\beta q_\beta$.
\begin{proposition}[leakage on one side]\label{prop:mdynleak}
As the skew tends to zero at a fixed reference state,
\[
C(A)-C(rA)=-\sum_\beta q_\beta\Big(\log\frac1{q_\beta}-S\Big)^{2}+O\big(\epsilon^2\log\tfrac1{\epsilon^2}\big),\qquad
\log d-I_c=\sum_\beta q_\beta\log\frac1{q_\beta}+O(\epsilon^2).
\]
\end{proposition}
\noindent The proof is in Appendix~\ref{app:dynmdyn}. This is larger by a
logarithm than the term $-2\ell\log(1/\ell)$ of a leak into sectors that both
sides read, and it accounts for the six-leg code, whose values of
$[C(A)-C(rA)]/4\epsilon^2$, $-18.4$ to $-5.6$ over the four deformations, are
those of the light eigenvalues that the volume operator moves, on $\bar A$
alone, out of the levels within the occupied sectors, to $0.03$ with the
form of Proposition~\ref{prop:mdynleak}, numerically; on the colour cut the
leak into new sectors dominates instead.

\emph{Along the evolution.} For the evolved link-cut qutrit of
\S\ref{sec:evolvequtrit} the skew stays inside the levels of the reference
state and $\log3-I_c=2\epsilon^2$ to within $0.9\%$ at $N=2,3,4$, while
$[C(A)-C(rA)]/4\epsilon^2$ moves between $0.18$ and $0.89$ at $N=2,3$ and
between $0.76$ and $0.95$ at $N=4$. It follows~\eqref{eq:mdynreading} through
the change of $\bar x$, with correlation at least $0.998$, and is not
governed by $\mathfrak m_1/\epsilon^2$: their correlation is $+0.02$ and
$-0.16$ at $N=2,3$ and $+0.64$ at $N=4$, numerically. As $N$ grows, $\bar x$
decreases ($0.34$ to $0.84$ at $N=2$, $0.05$ to $0.24$ at $N=4$) and
$C(A)-C(rA)$ approaches $2(\log3-I_c)$; figure~\ref{fig:evolvedqutrit} shows
$N=2,3$. So
$\mathfrak m$ keeps the meaning that its definition gives it, the part of the
skew that no unitary on two of the three factors removes, and the reading as
a capacity belongs to a flat reference state.

The JLMS defect and $b_2$, Bregman divergences of the proto-area, do not
contain its value at the flat logical state, which belongs to the Choi state:
$S_{PA}(\tfrac1d)=S(\bar A)-(\log d-I_c)+\big(\log d-S(\rho_L)\big)$, with
the last term of fourth order in the skew. So $b_2$ governs the dependence of
the proto-area on the logical state, the coherent information its value at
the flat state, and the capacity the fluctuation of the modular energy.

\subsection{Two competing cuts}\label{sec:twocut}
We test the statements of \S\ref{sec:qestie} on random tensor networks with
two competing cuts and a quiver cell on every bond. At the crossing of the
cuts the deficit is set by the capacity of the cells, not by the variance of
their area operators, and across the crossing the proto-area responds
linearly to the entropy deficit of the logical state, with the sign of the
displacement term~\eqref{eq:displacement}.

\paragraph{The network.}\label{sec:twocutnet}
Two vertices $u$ and $v$ carry tensors of independent standard complex Gaussian
entries~\cite{HNQTWY}. A link $a$ joins the boundary region $R$ to $u$, a link
$e$ joins $u$ to $v$, and a flat link $f$ joins $v$ to $\bar R$; its dimension
is at least three times the rank of $e$, so the cuts through it are never
minimal. The vertex $u$ carries a bulk leg: a logical system of dimension $d$
with spectrum $\lambda$, purified by a reference $\bar B$, times a maximally
mixed ballast of dimension $d'$. The links $a$ and $e$ are bundles of $n_a$ and
$n_e$ bonds; a bond is a maximally entangled pair of dimension $D$ times a
quiver cell in its reference state, cut through its middle, a link with a
nontrivial spectrum in the sense of~\cite{CLPWW}. By Lemma~\ref{lem:block} the
spectrum of a cell is block-flat: the sector $\alpha$ has weight $p_\alpha$ and
rank $m_\alpha d_\alpha$, and $-\log\rho=\hA+h$ with $\hA=\log d_\alpha$ and
$h=-\log(p_\alpha/m_\alpha)$, so that the capacity $C=\Var(-\log\rho)$ is
$\Var(\hA)+2\Cov(\hA,h)+\Var(h)$, as in \S\ref{sec:capacity}. We use the flat
cell of $\C^3/\Z_3$ at level one, whose area is constant; the $\dP_0$ cells of
$\C^3/\Z_3$ at level two for the link cut of the Choi state, with the exact
weights~\eqref{eq:dp0weights}, at $N=2,3,4$; and the heat-kernel
links~\eqref{eq:hk} of the Colour model of \S\ref{sec:models} at $t=1$ for
$U(2)$ and $U(3)$. The area variance is $0.53$ to $0.67$ of the capacity in
the $\dP_0$ cells and $0.12$ and $0.18$ of it in the colour cells.
The candidate cuts for $R$ are $\gamma_1$, through $a$, with an empty wedge, and $\gamma_2$,
through $e$ and the bulk leg, with the wedge $\{u\}$:
\begin{equation}\label{eq:twocutsgen}
\Sgen(\gamma_1)=n_a\big(\log D_a+S_{\rm cell}\big),\qquad
\Sgen(\gamma_2)=n_e\big(\log D_e+S_{\rm cell}\big)+S(\lambda)+\log d'.
\end{equation}
As in~\eqref{eq:emin}, $\Delta_{12}=\Sgen(\gamma_2)-\Sgen(\gamma_1)$ is the
distance from the crossing, tuned by $d'$, and the deficit is
\begin{equation}\label{eq:twocutdeficit}
\delta(\Delta_{12})=\min\big(\Sgen(\gamma_1),\Sgen(\gamma_2)\big)-S(R).
\end{equation}
In the approximation~\eqref{eq:emin} of fixed-area
sectors~\cite{DongWang,MWW,AkersPeningtonLO}, $\delta=\min(0,\Delta_{12})-m(\Delta_{12})$
and, by Proposition~\ref{prop:emin}, $\delta(0)=\tfrac12\mathbb E|\xi|$. For a
Gaussian $\xi$ of variance $\sigma^2$, with $\varphi$ and $\Phi$ the standard
normal density and distribution function,
\begin{equation}\label{eq:twocutgauss}
\delta_G(\Delta_{12})=\sigma\,\varphi(\Delta_{12}/\sigma)-|\Delta_{12}|\,\Phi(-|\Delta_{12}|/\sigma),\qquad
\delta_G(0)=\sigma/\sqrt{2\pi},
\end{equation}
and with $n$ independent cells per cut, each of variance $V$, $\sigma^2=2nV$
and $\delta_G(0)=\sqrt{nV/\pi}$. The fixed-area analyses take for $V$ the
variance of the area; by \S\ref{sec:qestie} it is the capacity $C$. Neither
choice has a free parameter. We compare with the free multiplicative
convolution of the link spectra with a Marchenko--Pastur law~\cite{CLPWW},
evaluated with the deterministic equivalent of~\cite{HachemLoubatonNajim},
which has no fitted parameter.

\begin{figure}[t]
\centering
\includegraphics[width=0.78\textwidth]{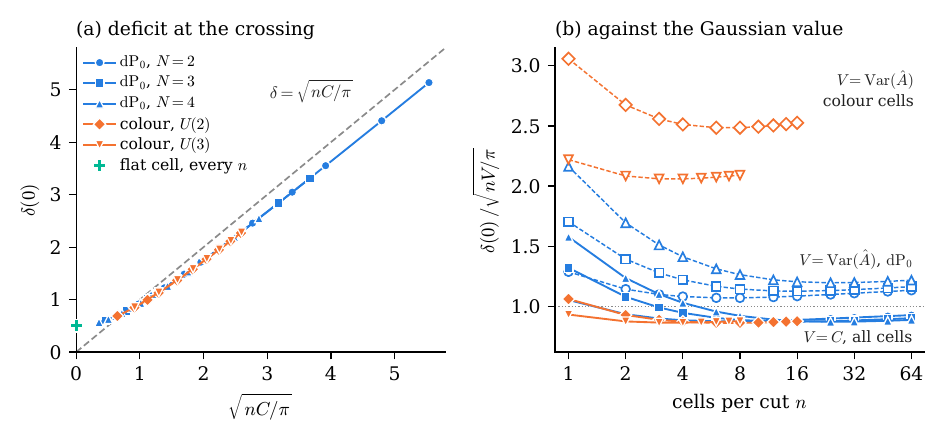}
\caption{The deficit $\delta(0)$ at the crossing of two cuts with $n$ quiver
cells per cut, at infinite bond dimension, against $\sqrt n$: the flat cell of
$\C^3/\Z_3$ at level one, which stays at $\tfrac12$, the $\dP_0$ cells at
level two for $N=2,3,4$, $n\le64$, and the colour cells $U(2)$, $n\le16$, and
$U(3)$, $n\le8$. Dashed lines are the Gaussian value $\sqrt{nC/\pi}$ with
the capacity $C$ of the cell, dotted lines $\sqrt{n\Var(\hA)/\pi}$ with the
variance of its area operator; the data follow the first in slope, with a
negative offset.}
\label{fig:twocutdeficit}
\end{figure}

\paragraph{Away from the crossing and at the crossing.}\label{sec:twocutcross}
Away from the crossing $S(R)$ approaches $\min\Sgen$ on both sides, with the
gap of the free-probability spectrum, numerically; at one cell per cut neither
Gaussian value describes the deficit at the crossing and the free-probability
value does. With $n$ cells per cut, at infinite bond dimension, where the
free-probability spectrum is exact, figure~\ref{fig:twocutdeficit} shows
$\delta(0)$. A flat cell gives the deficit $\tfrac12$ of Page's
formula~\cite{Page} for every $n$ from $1$ to $64$, and so does a flat cell
whose area operator has variance $0.427$: the deficit sees the spectrum, not
the area operator. For the $\dP_0$ and colour cells
$\delta(0)/\sqrt{nC/\pi}$ lies between $0.86$ and $0.93$ for $8\le n\le64$,
while $\delta(0)/\sqrt{n\Var(\hA)/\pi}$ is $1.07$ to $1.26$ for the $\dP_0$
cells and $2.1$ to $2.7$ for the colour cells; fits
$\delta(0)=c_{1/2}\sqrt n+c_0+c_{-1/2}/\sqrt n$ give
$\pi c_{1/2}^2/C=0.96$ to $1.00$ over the largest windows, with a negative
offset $c_0$ between $-0.31$ and $-0.45$, numerically. The law
$\delta(0)\simeq\sqrt{nV/\pi}$ thus holds with no free parameter only for
$V=C$, the variance of the whole modular energy $\hA+h$ of a cell, and only as
the slope at large $n$: what fluctuates between the cuts in the derivations
of~\cite{DongWang,MWW} is $-\log\rho$ of the bonds, and $\Var(\hA)$ suffices
only for cells in which $h$ is constant.

\paragraph{A logical state of two blocks.}\label{sec:twocutwindow}
With a logical state of weight $\tfrac12$ on one state and $\tfrac12$ spread
evenly over $d_{\rm big}$ states the entropy follows neither cut over a
window~\cite{AkersPeningtonQMS}, and at $d_{\rm big}=128$ it stays $0.73$
below $\min\Sgen$ for the $\dP_0$ cell and $0.64$ for the flat cell, against
$0.347$ for the block formula with flat areas, numerically.

\paragraph{The response of the proto-area.}\label{sec:twocutresponse}
Let the logical system be a qutrit with $\lambda\propto(1,r,r^2)$,
$r=1,0.8,0.6,0.4,0.25,0.1$, with the $\dP_0$ cell at $N=2$, one cell per cut,
$D_a=16$, $D_e=1$, and $d'$ from $1$ to $24$, so that $\Delta_{12}$ at the
flat spectrum runs from $-1.67$ to $1.50$. As in \S\ref{sec:qesfamily}, the
proto-area subtracts the bulk entropy of the reference wedge, here the wedge
$\{u\}$ of $\gamma_2$, which contains the logical system:
$S_{PA}(\lambda)=S(R)-S(\lambda)$, with response
\begin{equation}\label{eq:twocutresponse}
\mathcal R(\lambda)=S_{PA}(\tfrac1d)-S_{PA}(\lambda).
\end{equation}
With $\epsilon^2$ defined at the flat spectrum by $\log d-I_c=2\epsilon^2$, as
in~\eqref{eq:icskew}, the response is linear in $\log3-S(\lambda)$ with
$R^2\ge0.9996$ at every $d'$ and coefficient $k$ with $k/\epsilon^2$ between
$-1.34$ and $-1.09$, of the sign of the displacement term, while a fit by
$b_2f_2$ has $R^2\le0.921$ and a coefficient of the sign opposite to that of a code of the first kind,
numerically. This is the form that \S\ref{sec:qestie} predicts: in the
approximation~\eqref{eq:emin}, expanding~\eqref{eq:tracefn} about the mean
$S(\lambda)$ of $-\log\lambda$ and then about $\log d$,
\begin{equation}\label{eq:twocutrespexp}
\mathcal R(\lambda)=-\tau'(\log d)\,\big(\log d-S(\lambda)\big)+\tfrac12\,\tau''(\log d)\,C(\lambda)+\dots,
\end{equation}
with $\tau'(s)=\mathbb P(\eta<s)$, $\tau''(s)$ the density of $\eta$ at $s$,
and $C(\lambda)=2(\log d-S(\lambda))$ at leading order by
Proposition~\ref{prop:hessians}(c), so $f_2$ does not enter. The first term,
the shift of the crossing by the change of bulk entropy, has the sign of the
displacement term of~\eqref{eq:displacement} and dominates in the data. The
comparison of~\cite{CCKLP} would need the recovery of the network, which was
not constructed here.

\subsection{Quenches on the ring}\label{sec:quench}
A few strings released from fixed plaquettes on the long ring of
\S\ref{sec:ring} at $N=1$ entangle an interval with its complement at the
speed of a free string, and almost all of the entropy they create is bulk
entropy. At rank one every sector of the interval has dimension one, so the
area term vanishes; at $N=2$ it switches on and accounts for the entropy in
excess of rank one, at one small size.

\begin{figure}[t]
\centering
\includegraphics[width=0.78\textwidth]{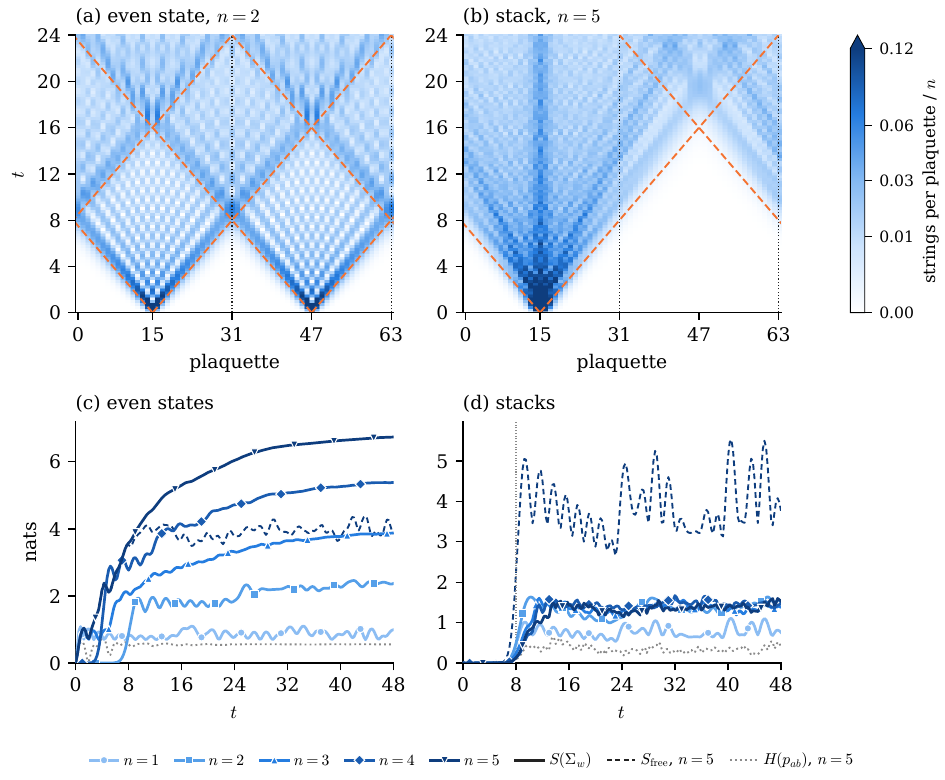}
\caption{Quenches on the ring of $k=64$ nodes at $N=1$, interval of half the
ring. (a)~The density of strings per plaquette against $t\le48$ for the stack
of $n=5$ strings and the even state of $n=2$, with the two straddling
plaquettes $31$ and $63$ marked and lines of speed $2$. (b)~The entropy $S$
of the interval, the entropy $H(p_{ab})$ of the sectors and the bulk entropy
$S_{\rm bulk}$ against $t$ for the even quench with $n=1,\dots,5$, with the
sum $S_{\rm free}$ over free strings dashed.}
\label{fig:quenchcone}
\end{figure}

\paragraph{Strings on the ring at rank one.}\label{sec:quenchsetup}
On the ring $\C^3/\Z_k$ of \S\ref{sec:ring} a string is the closed path $p_i=\Phi_i\Phi_{i+1}Z_{i+2}$ around the plaquette of the nodes
$i$, $i+1$, $i+2$. At $N=1$ a closed path with $2n$ quanta $\Phi$ and $n$
quanta $Z$ cannot wind around the ring when $2n<k$, so every invariant with
$n$ strings is a product of $n$ plaquette loops, and an orthonormal basis of
the invariant states is given by the multisets of $n$ plaquettes, $|m\rangle$
with occupations $m_p\ge0$ and $\sum_pm_p=n$, of size $D=\binom{k+n-1}{n}$. The
one-loop dilatation operator built from the F-term operators of
\S\ref{sec:ring} at $N=1$ moves a string from one plaquette to the next; with
$a_m(p)=\sqrt{m_p(m_p+m_{p-1})}$ and $b_m(p)=\sqrt{m_p(m_p+m_{p+1})}$ its
matrix elements are
\begin{equation}\label{eq:quenchG}
\begin{gathered}
\langle m|G|m\rangle=\sum_pm_p\,(2m_p+m_{p-1}+m_{p+1}),\\
\langle m'|G|m\rangle=-a_m(p)\,b_{m'}(p+1)\quad\text{for } m'=m-e_p+e_{p+1},
\end{gathered}
\end{equation}
and it has no other entries. For one string $G=2-T-T^\dagger$, with $T$ the
translation by one plaquette, a free string of group velocity at most $2$;
with several strings the amplitudes depend on the occupations of
neighbouring plaquettes, and this is the interaction.

The interval $\Sigma_w$ consists of the arrows with both ends among the nodes
$0,1,\dots,w$. The plaquettes $0,\dots,w-2$ lie inside it, the plaquettes
$k-1$ and $w-1$ straddle its two ends, and the others lie outside. Its
boundary nodes are $0,1,w-1,w$; at rank one the groups there are $U(1)$, with
charges $(-a,a,-b,b)$ on $\Sigma_w$, where $a=m_{k-1}$ and $b=m_{w-1}$ are the
occupations of the two straddling plaquettes. The sectors of
Lemma~\ref{lem:block} are therefore $\alpha=(a,b)$, all with $d_\alpha=1$, so
that $\langle\hA\rangle=0$ identically. Each $\sigma_\alpha$ is further block
diagonal in the number $j$ of strings inside, and
\begin{equation}\label{eq:quenchsplit}
S(\Sigma_w)=H(p_{ab})+S_{\rm bulk},\qquad
S_{\rm bulk}=H(j|ab)+S_q,\qquad
S_q=\sum_{a,b,j}p_{abj}\,S(\sigma_{abj}),
\end{equation}
with $H(j|ab)$ the conditional entropy of $j$ and $\sigma_{abj}$ the
normalized state of the inside in the block $(a,b,j)$, a matrix whose rows are
the multisets of $j$ inside plaquettes and whose columns are the multisets of
$n-a-b-j$ outside plaquettes. We take $k=64$ and $w=32$, and two initial basis
states, product states across the cut: the \emph{even} state, with the $n$
strings spread evenly, and the \emph{stack}, with all $n$ strings on the
plaquette $15$, at distance $16$ from both straddling plaquettes. The state
$e^{-iGt}\psi(0)$ is computed by Krylov steps with $G$ applied row by row
from~\eqref{eq:quenchG}, for $n\le5$ and $0\le t\le48$. For $n=8$, where
$D=\binom{71}{8}\approx1.06\times10^{10}$, the even state is evolved on the
shorter interval $w=12$ for $0\le t\le32$ by a port of the same Krylov steps
to Rust, distributed over $16$ nodes with the Lamellar
runtime~\cite{Lamellar}; it agrees with the Python code to
$5\times10^{-13}$ at $k=48$, $n=6$, numerically.

\paragraph{The light cone and the growth.}\label{sec:quenchcone}
Figure~\ref{fig:quenchcone} shows the result. The front moves at the speed
$2$ of a single string for $n\le5$ strings and energies from $2$ to $50$, in
agreement with a Lieb--Robinson bound~\cite{LiebRobinson} set by the
single-string hop, and in the even quench the bulk entropy carries $76\%$ to
$92\%$ of the late entropy, numerically; the entropy of the sectors is
$0.21$ to $0.56$ at late times and oscillates with the occupations of the two
straddling plaquettes. After a global quench the entropy of an interval grows linearly
until it saturates~\cite{CalabreseCardy,HartmanMaldacena,LiuSuh}; here it
grows linearly only as the envelope of a staircase of single-string fronts,
when the strings reach the cuts at staggered times, and in the growth window it follows the
sum $S_{\rm free}$ over free strings to within $3\%$, numerically. Eight
strings in the even state on the interval $w=12$ behave in the same way: one
starts on a straddling plaquette and the others reach the cuts at staggered
times, $S$ grows linearly from $t=0.5$ to $5.5$ with slope $0.56$ and
$R^2=0.96$, with $S/S_{\rm free}=1.00$ in that window, and saturates near
$4.92$, of which the bulk entropy carries $84\%$, with the entropy of the
sectors at $0.78$, numerically.
Strings released from one plaquette cross
the cut as one object, held together by bosonic bunching and the diagonal
energy $2n^2$ of a multiply occupied plaquette: in the growth window
$S/S_{\rm free}$ falls from $0.56$ for two strings to $0.15$ for five.

\paragraph{The area term at $N=2$.}\label{sec:quenchNtwo}
At $N=2$ the groups at the boundary nodes are $U(2)$ and $d_\alpha>1$ is
possible. For two strings on the ring with $k=16$ and the interval $w=8$,
starting from the double trace $\tr(p_3)\tr(p_{11})$, Lemma~\ref{lem:block}
holds at every time to $7\times10^{-14}$, and the area term switches on and
accounts for the excess $0.36$ of the entropy over rank one, while the
entropy of the sectors and the bulk entropy stay close to their rank-one
values, numerically, at this one size.

\section{Discussion and conclusion}\label{sec:physics}

\subsection{Area Operators}

We have utilized three kinds of cuts in the studies above. We most often divided 
the arrows of the quiver, not a region of space, and $S(\Sigma)$ is
then an entanglement between matrix degrees of freedom of the brane system
arising when the internal space, rather than the boundary, is
divided. We also partitioned colour indices (\S\ref{sec:colour}), as
in~\cite{FrenkelHartnoll,MazencRanard,DKLMT,GHJP} -- that is a cut of the target
space of the matrices.  We also partitioned a long orbifold quiver, whose nodes
are the sites of a lattice (\S\ref{sec:ring}), into regions of a
deconstructed direction.  This third kind
is both spatial and compatible with
invariance under the flavour group. With that understood,
Lemma~\ref{lem:block} has the form of a Ryu--Takayanagi
formula~\cite{RT,FLM} with quantum corrections: a term $\langle\hA\rangle$
fixed by an operator in the centre, a term $H(p)$ from fluctuations of that
operator, and a term from the gauge-invariant data on one side.

The area operator is the logarithm of the dimension of the colour
representation through which the two sides are joined. It is of order
$n\log N$ for a few quanta and of order $N^2$ in the squeezed state of
\S\ref{sec:direct}, the scaling of a classical area in units of the Newton
constant, and an added quantum changes it by a potential evaluated at the
level it joins (\S\ref{sec:arearesp}): matter acts on the area linearly and
as an operator, which is the form of a first-order back-reaction.

Proposition~\ref{prop:regionloss} implies that 
if the quanta on one side of a partition are lost, what remains carries a colour
charge of type $\alpha$, and $\log d_\alpha$ is the entropy of that charge.
In the language of edge modes~\cite{DonnellyFreidel}, the area term is the entropy of the
surface charge that restores gauge invariance of a subregion. This is the sense
in which the non-abelian Gauss law, and not the stabilizer structure, supplies
a non-trivial area operator, as in tensor networks with bulk gauge
symmetry~\cite{DMW}.  In the abelian case the charge has in contrast no internal
dimension and the area term is absent (\S\ref{sec:related}).

\subsection{Proto-area, magic and back-reaction}\label{sec:dualconc}
In the half-BPS sector the area sectors are Young diagrams~\cite{CJR}, and Schur states
are area eigenstates: the bubbling geometries~\cite{LLM} and their
superpositions~\cite{BM} are described in the same basis, and the states
near an LLM geometry form a code subspace~\cite{BMcode}. In our terms a state
with flat entanglement spectrum and definite area is free for
every $\beta$ (Proposition~\ref{prop:lambdaprops}).  A 
coherent superposition of sectors with different areas
is penalized by $\beta\Var(\hA)$: in these functionals fluctuations of the
area operator take the place of the stabilizer measures of~\cite{CaoMagical}. The parameter $\beta$ records a choice that
gravity leaves open at this level: whether a classical geometry together with
its back-reaction counts as being free. 

At $\beta=0$ every flat state is free and
superpositions of areas cost nothing; as $\beta\to\infty$ only fixed-area
states are free, as in~\cite{DHM,AR}. The standardized choice
$\beta=b/\Var_{\rm ref}(\hA)$ places the transition between the two at
$b\approx1$ in the $\dP_0$ data, that is, where the area is resolved at the
scale of its own fluctuation.

The comparison with a Gaussian reference (\S\ref{sec:relative}) matters
physically because flatness and non-Gaussianity are different properties. A
free-field state can have a strongly non-flat spectrum, and a gauge-invariant
state with flat spectrum is far from Gaussian. The relative quantities remove
the part of the capacity that a test field in the same background would have,
and what remains is attributable to the gauge constraint and the F-terms.

\paragraph{Recovery and the proto-area.} Where a quiver code is recoverable
only up to a small skew, the second-order theory of \S\ref{sec:response} sorts
the response by where the skew lies, and the codes realize both kinds. On the
link-cut qutrit the response is, numerically, of the first kind, the mechanism
of~\cite{CCKLP} with a reference state that is not flat, and so is that of a
block of one colour at occupation of order $N^2$
(Proposition~\ref{prop:corner}). On the lattice cuts with few strings it is
of the second kind and follows the volume of the region: the region tells
the logical states apart by the weight they put in sectors of the flux where
the reference state has none. At finite density on the ring the coefficient
falls to about one at density $0.3$ on rings of length up to $80$ and below one on longer ones, below $\tfrac43$, the least that either
kind of skew gives alone; from $k=80$ the fall is that of the regularized
$\mathfrak m_1$, and on shorter rings the value near one is not explained
(\S\ref{sec:density}).

Of the three cuts only the lattice cut is a spatial cut of a code invariant
under the flavour group, and there the response is not carried by the area
operator of Lemma~\ref{lem:block}: a coupling on the colour links at the cut
removes that operator while the response keeps its form
(\S\ref{sec:colourlink}). The qutrit of the link cut does not survive the
gauging of the flavour group (\S\ref{sec:gaugedcell}). For the colour block
and the lattice the logical system is the Young diagram, that is, the
geometry in the sense of~\cite{LLM}; so in these examples the area of a
region responds to a choice among a few geometries, which is the logical
state, and not to the state of matter on one fixed geometry.

\paragraph{Non-local magic.} In every code here the tripartite part
$\mathfrak m$ takes the place of the tripartite non-local magic
of~\cite{CCKLP}: it needs no Pauli group, it is a quarter of that magic where
the recovered Choi state is a stabilizer state, and it carries the response
within the eigenspaces of the reference state. For a reference state that is
not flat, part of the response is not carried by $\mathfrak m$: a skew between
levels of unequal weight is undone by a unitary on the logical factor and the
complement, yet the proto-area responds to it (Corollary~\ref{cor:between}).
And $\mathfrak m$ depends on the resolution with which the levels of the
reference state are told apart, which matters when their splittings are no
larger than the skew, as on the link-cut qutrit. For a flat reference state
$\mathfrak m$ is a functional of the Choi state alone: at second order it is a
quarter of the capacity of entanglement that the skew
creates~\eqref{eq:capm}.

\subsection{Error correction and duality}
\paragraph{The code and duality.} The code $\cC_0$ depends only on the
Jacobian algebra of $(Q,W)$ together with $d$, $\zeta$ and $n$, and in every
case tested off a wall of stability, inside and outside the stable range, it
is unchanged by mutation as a graded representation of the flavour group, for
Kronecker quivers up to dualization (Proposition~\ref{prop:reflection}). For
the code in all degrees the results of \S\ref{sec:seiberg} separate three
objects: the cyclic homology of the Ginzburg algebra, the same in the two
phases of $\mathbb P^1\times\mathbb P^1$ wherever computed; the homological
code in the stable range, which is the symmetric algebra on it
(Proposition~\ref{prop:stable}, \S\ref{sec:stable}); and the code beyond the
stable range, where the phases differ (\S\ref{sec:nonab}). Since the cyclic
homology still agrees there, the disagreement comes not from the duality
but from the map from the symmetric algebra to the finite-rank homology, that
is, from trace relations, which are different in the two descriptions.

\paragraph{What depends on the description.} The physical Hilbert space is
not invariant under duality, and neither is the area operator
(Proposition~\ref{prop:reflection}). Entropy, capacity and the magic
functionals are computed from the physical factorization and are therefore
properties of a duality frame and not that of the code alone. 

In a duality
cascade~\cite{KlebanovStrassler} the ranks change from step to step, and with
them the scale $\log N$ of the area and the scale $1/N^2$ of its
fluctuations; in the language of~\cite{CCKLP} the skew becomes scale
dependent. Agreement of the code as a space is not agreement as an
error-correcting code either: the weight of errors is not preserved by the
duality, and the phases differ in whether the loss of one quantum is
correctable (\S\ref{sec:dualweight}).

The degree-zero code is in every
case we tested an invariant of the singularity with its stability data, while a
quiver code with its area structure and its correctable errors is an
invariant of a gauge theory.  The code is defined by classical F-terms. Recall 
that for theories that are not conformal, Seiberg duality is not a classical
equivalence. In SQCD the bound on the rank of the meson matrix is a
classical statement on the electric side and a quantum one on the magnetic
side. The invariance observed here should therefore be expected for the
conformal quivers and for mutations of representations in matching
stability chambers, not in general.

\paragraph{Error correction.} The exact statements of \S\ref{sec:kl} and
\S\ref{sec:dualweight} protect single arrows and single quanta on subcodes of
fixed flavour weight; larger regions are corrected approximately, with errors
controlled by powers of $1/N$ in the cases computed, and the sector labels
are not protected against the loss of a whole side
(Proposition~\ref{prop:regionloss}). Across $\mathcal N=4$, $2$ and $1$ the
protected fraction of the invariants grows with the supersymmetry, but how
much of the code a deformation lifts, and which losses are correctable,
depend on which deformations a theory admits and not on the number of its
supercharges alone (\S\ref{sec:susy}).

\subsection{Finite $N$, baryonic sectors and BPS states}
\paragraph{Finite $N$.} At level two the variance of the area is of order
$1/N^2$, and on a conifold subcode the erasure of a colour row leaks
$\log3/(N(N+1))+O(N^{-3})$ (Theorem~\ref{thm:row}): in these two respects the code becomes exact
as $N\to\infty$ with corrections of the order of the Newton constant, as
expected of a holographic code. The expansion of the area of a link cut in
$1/N$ (Proposition~\ref{prop:thooft}) holds for $n$ fixed; when $n$ is
comparable to $N$ it fails and row-length constraints on the Young diagrams
enter ($\Var(\hA)=3.26$ for the conifold at $n=N=3$, \S\ref{sec:scaling}),
the regime of the stringy exclusion principle~\cite{MaldacenaStrominger,MST}
and of giant gravitons. The stable range of \S\ref{sec:stable} is the same
statement in homological terms: for level at most $N$ there are no trace
relations and the code is independent of $N$, while the geometric regime
$n\sim N^2$ lies far outside it.

\paragraph{Baryonic sectors and the flop.} A baryon contributes columns of
height $N$, which are determinants and carry no colour entropy, so
Fayet--Iliopoulos parameters do not change the spectrum of the area operator
at fixed mesonic level (Lemma~\ref{lem:fi}), and a state of baryons alone is
free for every $\beta$. At the flop of the conifold the code dimension has a
kink while the entropic quantities are, numerically, continuous, and the area
operator has the same spectrum on both sides and is exactly logical on the
wall at level two (Proposition~\ref{prop:flopwall}): the two resolutions are
distinguished by which semi-invariants exist, not by the area operator.

\paragraph{BPS states.} For Kronecker quivers the level-one code is the Fock
space of a halo, and the area operator is diagonal on the Pl\"ucker basis and
counts the constituents bound through arrows on one side of the cut
(Proposition~\ref{prop:bpsarea}): bound states of D-branes provide codes in
which the area operator is exactly logical. On crossing a wall of marginal
stability the Kronecker code disappears altogether and the conifold code of
rank vector $(1,2)$ collapses to one state per baryon level, effects much
stronger than the kink at the flop (\S\ref{sec:vector}).

\subsection{The radial direction}
The network of \S\ref{sec:network} places quiver cells on the bonds of a
HaPPY code.

In the Flavour model the cells are coupled through the isometry
group of the internal space by a five-dimensional gauge field that is free in
the infrared, so independent cells are the infrared limit and the corrections
are computable.  The capacity is then additive over the cells cut by a minimal
surface, which is the extensive quantity, while $\Lambda_\beta$ grows only
logarithmically with the number of cells. 

The Colour model, with $U(N)$ link
variables and the two-dimensional Yang--Mills measure, gives each link the
area $\log d_R$ of its flux $R$ with weight $d_R^2e^{-tC_2(R)}$, and its
Douglas--Kazakov transition separates a regime of small representations from
one in which the area is of order $N^2$.

With the flavour symmetry gauged the
area of a cut responds to the enclosed charge as a Gauss law requires
(\S\ref{sec:gaugedcell}), and a long orbifold quiver is itself a lattice in a
deconstructed direction (\S\ref{sec:ring}). These statements are about
flavour flux at weak five-dimensional coupling, or about a few strings, or a
finite density of them at rank two (\S\ref{sec:density}); none is a
statement about an emergent gravitational field.

\subsection{Families of codes}
Definition~\ref{def:final} is that of a
single code. 
When the potential depends on parameters we have a bundle of codes, with
walls where the dimension jumps and a curvature elsewhere
(\S\ref{sec:beta}). In the directions generated by number operators the
curvature is given by the same compressions that decide the correction of
losses (Proposition~\ref{prop:n2curv}). The homology in positive
degree, which the definition includes for the sake of invariance, records
the recombination of short multiplets, on the walls and under the anomaly
(\S\ref{sec:betalift}, \S\ref{sec:betaloop}).

\subsection{Limitations}
The area operator is not related here to a geometric area or to the volume
of a cycle; the one such conjecture tested, a scaling of the area variance
with the central charge, was not supported (\S\ref{sec:quiver}). 
The inner product is that of free fields: for $\dP_0$ the conformal two-point
function at weak coupling (\S\ref{sec:twopoint}), for the conifold and the
other quivers a choice. The results at $n\sim N^2$ are for
one squeezed state, for the area of single Young diagrams and for a block of one colour between two diagrams, not for the
code as a whole.

The dependence of the proto-area on
the logical spectrum is computed at a few quanta per link, or up to
$32$ strings on the ring and three on the torus, where the areas are of order $\log N$ or
smaller. 

Corollary~\ref{cor:universal} and
Propositions~\ref{prop:sector}--\ref{prop:rank1} are of second order in
the skew (higher orders: Propositions~\ref{prop:third}, \ref{prop:fourth} and~\ref{prop:sixth}); their comparison with the codes is numerical, to $0.1\%$ to $3.1\%$
on the link-cut qutrit, where $b_2/\epsilon^2=1.124-6.4\,\epsilon^2$ along its local maxima, to $0.4\%$ on the torus at $32\times32$ and $4\%$ on the
ring at $k=192$, to $1\%$ on the six-leg code at the smallest
deformation (and to $3\times10^{-4}$ extrapolated to zero, at every spin up to $40$) and to
$0.6\%$ to $2\%$ on the colour cut for $N\ge6$.

For the code of coherent intertwiners the
second-order formulas give the response from $j=7$ on, but the share of
$\mathfrak m$ in the skew, and with it $b_2/\epsilon^2$, is computed only to
$j=30$, where no limit is in sight.

The model of a gas of strings is of first
order in the density and treats one pair of logical states. On the ring
its error in $\epsilon^2$ is $a/k$, of first order in $n^2/k$, with $a$,
from exact local data, between $0.88$ and $1.08$ times
$2n(n-2)$ for $3\le n\le64$ and $a\simeq2.21\,n^2$ at large $n$, and it is
checked against exact codes of up to $32$ strings; on the torus it is compared
with exact codes of two and three strings only.

Finite
density is computed on the ring alone, at rank two, to $k=640$, and to
$k=320$ at density $0.3$, with a truncation of the number of quanta on an arrow that is
checked but not removed, and the division of the skew by kind is quoted
there at one size (\S\ref{sec:response}, \S\ref{sec:lattice}).

The area of a macroscopic
block is obtained by sampling a semiclassical ensemble. The heat-kernel weight of the flux is the central limit of independent
charges (Proposition~\ref{prop:fluxclt}); its use for the vacuum flux is the
Gaussian approximation, and its parameter rests on the normalization of
the flavour current two-point function, which we took
from~\cite{AFGJ,FMMR} and checked against free fields and $\mathcal N=4$
only, and on an undetermined constant $n_b$ of the network.

No gravitational back-reaction is derived: the responses found are of an
entropy of colour or flavour charge. Every quiver code of
\S\S\ref{sec:quiver}--\ref{sec:plan} is the kernel of a positive operator built from the F-terms,
the one-loop dilatation operator for $\C^3/\Z_3$, so every state considered there is stationary under it,
and every cut is fixed in advance; time dependence~\cite{HRT} and the
extremization of the area together with the bulk
entropy~\cite{EngelhardtWall} are the subject of \S\ref{sec:dynamics}. 

The corrections in $\alpha'$, in which a Wald-like
functional replaces the area~\cite{DongHD,Camps}, and the islands of
evaporating black holes~\cite{Penington,AEMM} lie outside these codes, which
are built at weak coupling and contain no non-gravitating bath.
What Lemma~\ref{lem:block} contains is the content
of~\cite{FLM,JLMS,Harlow} at one fixed cut: the expectation of a central
operator, linear in the state, the entropy of its distribution, and the
entropy of the gauge-invariant data.

The results on the families of codes are at leading order in the coupling.
The curvature of \S\ref{sec:beta} is that of the kernel of the one-loop
operator with the tree-level inner product; it is not a computation in the
interacting theory, and the statements on the gauge coupling at the next
order concern the mixing with gaugino bilinears and, through~\cite{PSZ}, the
operators of length two of the parent $\beta$-deformed theory, which are not
in the orbifold code (\S\ref{sec:betaloop}). The agreement with
the $tt^*$ equations for the Coulomb branch operators of the
$\mathcal N=2$ quiver is a statement about free fields and tests the
procedure, not the equations (\S\ref{sec:n2tt}).

The other limits of the
comparison across supersymmetry are those of \S\ref{sec:susy}, and that comparison is
for $N=2,3$ and operators of dimension at most six. The holonomy that is
universal on one logical qubit is a property of the leading-order
connection; its realization as an operation is not considered, and its
rotations are small and nearly coaxial.

Nothing here bears on heavy states
or on black holes. Within these limits the statements on the $\beta$-family
that \S\ref{sec:beta} proves hold for every $N\ge2$, or every $N\ge3$ at
level three. The values of the curvature at given points are numerical, for
ranks at most ten at level two and at most four at level three, and so are
the holonomy and the Gram matrices of the sections at level three.

\subsection{Future Work}\label{sec:open}
Given those limitations of the current work, open problems as directions for future research
fall into a few areas, described below.

\paragraph{Large occupation.} The recovery and the proto-area at occupation of
order $N^2$, where the area and its fluctuations are of order $N^2$, for
blocks of more than one colour and for strings at finite density
(\S\ref{sec:colour}, \S\ref{sec:density}). For a block of one colour the
response is, numerically, that of~\cite{CCKLP}; for larger blocks and for
strings at those occupations it is open. On the ring at finite density the
coefficient falls below one on long rings, and its limit and its dependence
on the density are open.

\paragraph{The coefficient and the functional.} The limits of the coefficient
on the torus and on the long ring, and a theory of the share of $\mathfrak m$
in the skew (\S\ref{sec:ring}, Corollary~\ref{cor:between}); a form of
$\mathfrak m$ with no parameter; and a functional of the Choi state that
equals $\mathfrak m$ for a reference state with unequal levels, where the
capacity does not (Proposition~\ref{prop:mdynforms}).

\paragraph{Error correction and duality.} A criterion, in terms of the quiver
and its symmetries, for the compressed number operators $PN_fP$ to be scalar,
which by Proposition~\ref{prop:onebody} characterizes the codes that correct
the loss of one quantum; the loss of several quanta short of
a whole region; and whether, among the phases related by duality, one always
corrects single losses.

\paragraph{Invariance.} Hypothesis (H2) of Theorem~\ref{thm:stable} in
general; what replaces invariance beyond the stable range, where it fails for
the two phases of $\mathbb P^1\times\mathbb P^1$ (\S\ref{sec:nonab}); and
whether the complex corrected by the Konishi anomaly (\S\ref{sec:betaloop})
is invariant where the classical one is not.

\paragraph{The family of codes and the gauge coupling.} The uniform gap
assumed in Proposition~\ref{prop:additive}; an equation that
replaces the $tt^*$ equations for operators that are chiral only under
$\mathcal N=1$ (\S\ref{sec:betatt}); the two-loop normalization of the chiral
primaries of the orbifold at finite $N$ and $q\ne1$, the first quantity
through which the code can depend on the gauge coupling
(\S\ref{sec:betaloop}); and the comparison with the $tt^*$ equations beyond
tree level for the $\mathcal N=2$ quiver, for which two-point functions are
available from localization~\cite{GGIKKP,GalvagnoPreti}.

\paragraph{Dynamics.} The JLMS defect beyond second order for a skew within a
degenerate level and for logical systems of dimension three or more; an
extremal cut with fluctuating areas, which needs a network glued from codes
(\S\ref{sec:extcut}, \S\ref{sec:twocut}); the flow of the area in the quiver
codes (\S\ref{sec:agen}); and evolution driven from a boundary on a network
with competing cuts, a code version of maximin~\cite{WallMaximin}, along the
lines of the dynamics on holographic codes
of~\cite{OsborneStiegemann,KohlerCubitt}.

\paragraph{Magic, large $N$, BPS states and networks.} Monotonicity of
$\Lambda_\beta$ and $\Theta$ under more general channels; comparison with
Kaluza--Klein spectra and giant gravitons; refined indices and stability
conditions outside the standard heart (\S\ref{sec:fi}, \S\ref{sec:vector});
and networks with three-type cells and a cascade~\cite{KlebanovStrassler}.

Of these the most informative appear to be the proto-area at occupation of
order $N^2$, the criterion for the correction of losses across dual phases,
the two-loop normalization, and (H2). The first, settled here numerically for a block of one colour, would decide whether the
mechanism of~\cite{CCKLP} persists where the area is large for blocks of
more than one colour and for strings; the second
would say what, in the gauge theory, selects a good encoding; the third is
the first place where the gauge coupling can act on the code; and the
fourth controls whether the code in all degrees is, in the stable range, an
invariant of the singularity.

\section*{Data availability}
The Lean~4 checks, with the versions of Lean and Mathlib against which they were
checked and the list of axioms of every theorem, are included with this paper as
ancillary files. The Rust and Rust + Lamellar implementations of the larger
computations are published with the Lamellar examples~\cite{Lamellar}. The Python
reference code, the logs of its recorded output, the full tables and the detailed
methods of each section are available from the author on reasonable request.

\section*{Acknowledgments}
This work made extensive use of Claude Fable~5.2 and Opus~5.5 (Anthropic) AI models
to develop and check numerical computations, develop and draft arguments, check proofs in Lean,
and search the literature.  
Pacific Northwest National Laboratory (PNNL) is a multi-program national
laboratory operated for the U.S. Department of Energy (DOE) by Battelle
Memorial Institute under Contract No.~DE-AC05-76RL01830.

\appendix
\section{Del Pezzo data}\label{app:dp}
This appendix gives, for the cones over del Pezzo surfaces of
\S\ref{sec:quiver}, the central charge $a$, the number of nodes of the
quiver and the number of baryonic symmetries. The central charge, of
order $N^2$, counts the degrees of freedom of the gauge theory; it is the
scale against which the area variance is compared
(figure~\ref{fig:variance}).
For D3-branes at the cone over a surface $B$ with Sasaki--Einstein base $Y_5$,
$a=\pi^3N^2/(4\,\mathrm{Vol}(Y_5))$. When $B$ admits a K\"ahler--Einstein
metric, $\mathrm{Vol}(Y_5)=\pi^3K_B^2/27$ and $a=27N^2/(4K_B^2)$, with $K_B$
the canonical class of $B$, $K_B^2=9-k$ for
$\dP_k$ and $K_B^2=8$ for $\mathbb P^1\times\mathbb P^1$.
\begin{center}\small
\begin{tabular}{lcccc}
\toprule
Surface & $\mathrm{Vol}(Y_5)/\pi^3$ & $a/N^2$ & nodes & baryonic\\
\midrule
$\dP_0=\mathbb P^2$ & $1/3$ & $3/4$ & 3 & 0\\
$\mathbb P^1\times\mathbb P^1$ & $8/27$ & $27/32$ & 4 & 1\\
$\dP_1$ & $(46+13\sqrt{13})/324$ & $13\sqrt{13}-46\approx0.8722$ & 4 & 1\\
$\dP_2$ & $(59+11\sqrt{33})/486$ & $\tfrac{243}{1024}(11\sqrt{33}-59)\approx0.9944$ & 5 & 2\\
$\dP_3$ & $2/9$ & $9/8$ & 6 & 3\\
$\dP_k$, $4\le k\le8$ & $(9-k)/27$ & $27/(4(9-k))$ & $k+3$ & $k$\\
\bottomrule
\end{tabular}
\end{center}
The toric entries ($\dP_0$ to $\dP_3$ and $\mathbb P^1\times\mathbb P^1$) and
the conifold value $a=27N^2/64$ used in the text agree to six digits with the
minimum of the Martelli--Sparks--Yau volume function over the Reeb vector,
numerically. %
For $\dP_1$ and $\dP_2$ the
Reeb vector is irrational and there is no K\"ahler--Einstein metric on the
base. The entries for $4\le k\le8$ are not toric and rest on the
K\"ahler--Einstein formula alone. The node count
is the Euler characteristic of the surface and the number of baryonic $U(1)$
symmetries is $b_2(B)-1$, with $b_2(B)$ the second Betti number of the surface.

The superpotential of model~III of $\dP_3$ used in Remark~\ref{rem:loops} is that
of~\cite[(12.14)]{HananySeong}. Here $X^k_{ij}$ is the $k$-th arrow from node $i$ to
node $j$ (the superscript is a label), terms are written in path order with the
trace implicit, and every arrow appears in exactly two terms, with opposite signs:
\begin{align*}
W={}&X_{41}X_{13}X^2_{34} + X_{42}X_{23}X^1_{34} + X^1_{45}X_{52}X_{26}X^2_{64}\\
& + X_{51}X_{16}X^1_{64}X^2_{45} - X_{41}X_{16}X^2_{64} - X_{42}X_{26}X^1_{64}\\
& - X^2_{45}X_{52}X_{23}X^2_{34} - X_{51}X_{13}X^1_{34}X^1_{45}.
\end{align*}
Giving each arrow the number of perfect matchings at corners of the toric diagram
that contain it, $X_{13}$, $X_{16}$, $X_{23}$, $X_{26}$, $X_{51}$, $X_{52}$ have degree one,
$X^1_{34}$, $X^2_{34}$, $X^1_{45}$, $X^2_{45}$, $X^1_{64}$, $X^2_{64}$ degree two and
$X_{41}$, $X_{42}$ degree three, and $W$ is homogeneous of degree six.

\section{Numerical methods}\label{app:numerics}
The computations were done in Python with NumPy and Numba, with ports of the
heaviest kernels to Rust that agree with the Python code where both run.
Dimensions, ranks and homology that the text states as certified are
computed in exact arithmetic, over the rationals or modulo primes, from
integer matrices: the Gauss law and the F-terms in the monomial basis, and
the differentials of the Koszul--Tate complex and of the cyclic complex
$\Gamma_{\rm cyc}$; elsewhere ranks are numerical, with the tolerances
stated below. A rank modulo a prime
is at most the rank over $\mathbb Q$ and so bounds it from below; explicit
integer vectors in the kernel, cycles or cocycles, constructed by elimination
modulo the prime and rational reconstruction and verified in integer
arithmetic, bound it from above. Where the two bounds meet, the rank, and
with it the dimension or the homology, is certified over $\mathbb Q$.
Spectra, entropies, recoveries and the fits of the response are computed in
double precision, with the tolerances and checks stated where each number
appears, and checked in higher-precision arithmetic where digits are lost.
The code, the logs of its recorded output and the full tables are available as
described in the data availability statement.

\subsection{The response of the proto-area}
\emph{Frame and skew.} After a recovery, a unitary on $A$ chosen as below, the code is
$\mathbf 1\otimes\chi+K$ with $\chi$ the normalized logical average, and
$\epsilon^2=\|K\|^2/d$. The in-support part of $K$ divides, for each pair
of Schmidt levels $a,b$ of $\chi$ with weights $\mu_a,\mu_b$, into
\[
J_{ab}=\frac{\sqrt{\mu_b}K_{ab}-\sqrt{\mu_a}\,\overline{K_{ba}}}{\sqrt{\mu_a+\mu_b}},\qquad
D_{ab}=\frac{\sqrt{\mu_a}K_{ab}+\sqrt{\mu_b}\,\overline{K_{ba}}}{\sqrt{\mu_a+\mu_b}},
\]
with $|K_{ab}|^2+|K_{ba}|^2=|J_{ab}|^2+|D_{ab}|^2$: $J$ is the part that a
unitary on $A$ removes at first order and $D$ the part that it does not.
For a flat $\chi$ these are the anti-Hermitian and Hermitian parts of
$K\chi^{+}$; for a $\chi$ with levels of very different weight in one
sector that simpler division is not orthogonal and its two parts are
large and cancel.

\emph{Recovery and the choice of frame.}\label{par:frame} For an exact
code a unitary on $A$ brings every code state to
$|i\rangle_{A_1}\otimes|\chi\rangle$; for a skewed code the skew is what is
left after such a unitary, block-diagonal in $\mu$, so the choice of the
unitary fixes what is called the skew. Two choices are natural. The first
maximizes the overlap of the recovered code with $\mathbf 1\otimes\chi$. It
is reached by repeated polar alignment, it is the frame in which
$\epsilon^2$ is smallest, the squared distance from the code to the nearest
exactly recoverable one~\cite{BenyOreshkov}, and in it the part $J$ of the
skew vanishes identically. The second maximizes the coherent information of
the recovered channel into $A_1$, which is the definition of~\cite{CCKLP}
(their Eq.~(3.3)). For a flat $\chi$ the two agree at leading order (their
Lemma~4.1); for a $\chi$ with unequal levels they differ, and the coherent
information is nearly flat along the directions that create $J$.
For unequal levels a Hermitian skew that no recovery removes contributes to
$f_1$ through~\eqref{eq:levelsJD}. Proposition~\ref{prop:levels} and
Theorem~4.5 of~\cite{CCKLP} hold in either frame (\S\ref{sec:levels}).

The numbers for the ring, with two strings and at finite density, and for
the colour cut at two quanta, are in the frame of the nearest exact code;
there the outside, stored compressed to the span of the code in each
sector, is padded with zeros to dimension $d\,d_m$, so that the compression
does not cap the rank of $\chi$. The other numbers are at the recovery
reached by $400$ iterations of ascent of the coherent information from an
alignment. Where the levels of $\chi$ are not very unequal the two frames
give $b_2/\epsilon^2$ within a few per cent, numerically; on the ring at
finite density, where they are very unequal, the coefficient at the ascent is below its
value at the nearest exact code by $3\%$ at $k=20$ with four strings and by
$7\%$ at $k=80$ with eight. %
On the ring at $k=80$ with eight strings, $20{,}000$ iterations of Riemannian
ascent from the overlap optimum raise $\epsilon^2$ by $45\%$ for a gain of
$10^{-3}\log2$ in $I_c$, while $b_2$ changes by $1.5\%$, the squared norm of
$D$ by less than $0.7\%$, and $b_1$ rises, numerically: $\epsilon^2$ at the
optimum of the coherent information is ill-conditioned where $\chi$ is far
from flat, the response is not, and the part in $f_1$ is not a residue of an
unconverged recovery. %

\emph{Response.} $S_{PA}(\rho)$ is computed exactly for logical states
$\rho=U\Lambda U^\dagger$ and averaged over $U$ for a fixed set of spectra
$\Lambda$: nine non-flat spectra for a qubit, $\Lambda\propto(1,x)$ with
$x=0.8$, $0.6$, $0.45$, $0.3$, $0.2$, $0.12$, $0.07$, $0.04$, $0.02$, and twelve
for a qutrit, $\Lambda\propto(1,1,0.6)$, $(1,0.7,0.5)$, $(1,0.6,0.3)$, $(1,1,0.2)$,
$(1,0.4,0.2)$, $(1,0.3,0.1)$, $(1,1,0.05)$, $(1,0.2,0.05)$, $(1,0.1,0.1)$,
$(1,0.1,0.02)$, $(1,0.03,0.03)$, $(1,0.02,0.005)$. The
difference from the flat spectrum is fitted to $b_1f_1+b_2f_2$ and to
$f_2$ alone by least squares with no constant term, so that the coefficient of
$f_2$ alone for a response $y$ is $\sum_\Lambda f_2(\Lambda)y(\Lambda)/\sum_\Lambda f_2(\Lambda)^2$. Two refinements matter. (a) For a reference state that is not %
flat, $S_{PA}$ contains
$-\tr[(\rho_{A_2}(\rho)-\rho_{A_2}(\tfrac1d))\log\rho_{A_2}(\tfrac1d)]$,
linear in $\rho$ and of first order in the skew, whose average vanishes
and whose fluctuation is far larger than the response; it is subtracted
sample by sample, and the corresponding term is subtracted from the
exact block of Proposition~\ref{prop:sector}. (b) For a logical qubit
$\rho$ depends on $U$ through $c=|U_{11}|^2$, uniform on $[0,1]$, and one
phase, and the average is done by quadrature (midpoint rule in $c$, a
uniform grid in the phase; $800$ to $1600$ points, most often $1488$, and $992$ for the colour cut), which leaves no sampling
error; on the colour cut $496$, $992$ and $2000$ points give the same coefficient to four digits.
With sampled unitaries the ratio of predicted to measured response has an
error of $3$ to $4\%$ at $600$ unitaries and $1\%$ at $6000$ when the skew
depends strongly on the logical state; every figure for a logical qubit is
by quadrature, and for a qutrit the figures quoted with a number of
unitaries are sampled and the others are by a product rule.

\subsection{Quiver codes and their homology}
\emph{Two implementations.}\label{app:m-impl}
Two independent implementations were used. In the first, the polynomial
implementation, states are polynomials in the matrix entries: a spanning set
of gauge invariants is generated from index contractions and written in the
orthonormal monomial basis, the rank of its Gram matrix gives $\dim\cH^G$,
the code is the null space of $\sum_aD_a^\dagger D_a$ restricted to $\cH^G$,
sector projectors are the central idempotents of $S_n$ acting on the colour
indices at a node, and spectra of reduced states are reconstructed from
Lemma~\ref{lem:block} on a block of monomials with fixed colour content that
meets every sector once. In the second, the occupation-number
implementation, used in \S\ref{sec:fi} and \S\ref{sec:vector}, each arrow
multiplet has an occupation-number basis, the gauge and F-term constraints
are sparse matrices, and the code is the null space of the stacked
constraints; the largest case, $(n_A,n_B)=(6,2)$ in \S\ref{sec:fi}, has a
physical sector of dimension $61{,}776$. Ranks and null spaces are computed
in double precision with relative tolerance $10^{-8}$, and in every case the
spectrum has a clear gap. The dimensions of $\cH^G$ agree with the counts from
Kronecker coefficients and those of $\cC_0$ with the Hilbert series of
$\Sym^N$ of the cone, and the two implementations agree on the conifold at
$N=2$ at levels two and three; the range reached is $N\le6$ for $\dP_0$ at
level two, $N\le4$ at level three and $N\le5$ for the conifold at level two. The dimensions of \S\ref{sec:fi} and \S\ref{sec:vector} are
certified in the monomial basis, where the Gauss law and the F-terms are
integer matrices: the rank modulo a prime bounds the rank over $\mathbb Q$
from below, and explicit integer kernel vectors, with unit entries on the
free columns and checked in exact arithmetic, bound it from above.

\emph{The Koszul--Tate and cyclic complexes.}\label{app:m-koszul}
Elements of $K_\bullet$ are polynomials in commuting and anticommuting
variables; for each multiset of letters of the given charge all gauge
invariants are generated by contracting indices with a permutation at each
node, with signs from reordering the odd letters, and $\delta$ acts as an odd
derivation. The homology in degree $p$ is
$\dim K_p-\operatorname{rk}\delta_p-\operatorname{rk}\delta_{p+1}$, with
numerical ranks of the sparse matrices, singular values above $10^{-8}$ of
the largest, after a random projection when the number of monomials is large;
$\delta^2=0$ was verified in every degree, and the ranks behind
\S\ref{sec:nonab} are certified in exact arithmetic as described below.
For the matrix computations the complex is split into flavour-charge
sectors; for $\Gamma_{\rm cyc}$ closed paths of the required weight are
enumerated up to rotation with the Koszul sign, and $\Sym$ is taken at the
level of graded dimensions.

\emph{Rank certificates.}\label{app:m-dual} For $N=2$ at level three
(\S\ref{sec:nonab}) the dimensions of the chain groups were obtained in two
independent ways which agree: as numerical ranks of spanning sets of
invariants, and exactly, from the weight multiplicities of the space of
polynomials by the Weyl integration formula, in integer arithmetic. The
ranks of the differentials are certified over $\mathbb Q$. Let
$c_k=\dim K_k$ and let $r_k$ be the rank modulo $p=1048573$ of a random
integer combination of the rows of the matrix of $\delta_k$, so that
$\operatorname{rk}\delta_k\ge r_k$. In each degree $c_k-r_k-r_{k+1}$
integral chains, constructed by $p$-adic lifting and rational
reconstruction, are verified to be cycles in integer arithmetic and to span
modulo $p$, together with the image of $\delta_{k+1}$, a space of dimension
$c_k-r_k$; since $\delta^2=0$, verified exactly, this space lies in
$\ker\delta_k$, so $\operatorname{rk}\delta_k\le r_k$. The two bounds meet
in every degree, for both phases, at levels one and two in every flavour
sector and at level three in the dominant sectors, the others being their
images under the flavour Weyl group; for $N=1$ and for $N=3$ at level two the
spanning invariants are linearly independent modulo $p$, and the same
certificate gives every row of the table. %

For both phases of $\mathbb P^1\times\mathbb P^1$ at levels one to four the
cyclic homology is certified over $\mathbb Q$ in every flavour sector, as
follows. In a sector let $c_k$ be the number of cyclic words of degree $k$,
$D_k$ the integer matrix of $\delta_k$ in the bases of cyclic words, $r_k$ its
rank modulo $p=2^{31}-1$, which is at most its rank over $\mathbb Q$, and
$h_k=c_k-r_k-r_{k+1}$. We verify $\delta_k\delta_{k+1}=0$ in integer arithmetic
on every row, so that $\dim\overline{HC}_k=c_k-\operatorname{rk}D_k-\operatorname{rk}D_{k+1}$
lies between $0$ and $h_k$; where $h_k=0$ both ranks therefore equal their values
modulo $p$. In degree zero we choose signs $s(a)=\pm1$ on the arrows such that
each arrow lies in one term $T$ of $W$ with $c_T\prod_{b\in T}s(b)=1$ and in one
with $-1$, $c_T$ being the coefficient of $T$, and verify in integer arithmetic
that the functional $w\mapsto\prod_{a\in w}s(a)$ on cyclic words of degree zero
vanishes on the image of $\delta_1$; hence $\operatorname{rk}D_1\le c_0-1=r_1$,
since $h_0=1$ in every sector. In each sector with $(h_0,h_1,h_2)=(1,2,1)$ we
construct an integral chain $z$ of degree two, by elimination modulo $p$ and
rational reconstruction, verify $\delta_2z=0$ in integer arithmetic, and verify
modulo $p$ that $z$ and the rows of $D_3$ span a space of dimension
$r_3+1=c_2-r_2$; this space lies in $\ker\delta_2$, so
$\operatorname{rk}D_2\le r_2$. These bounds fix every rank over $\mathbb Q$, and
the homology equals $h$ in every sector: $(9,6,1)$, $(25,30,9)$, $(49,70,25)$
and $(81,126,49)$ at levels one to four, in both phases. The cycles have integer
coefficients of absolute value at most $11$. The same certificate holds for
$\dP_0$ at levels one to four and for phase I at level five. %

\section{Proof of Proposition~\ref{prop:fourth} and the higher orders}\label{app:fourth}
This appendix proves Propositions~\ref{prop:fourth}, \ref{prop:third}
and~\ref{prop:sixth}, which give the terms beyond the second-order formulas
of \S\ref{sec:response} and so the size of skew at which those formulas hold.
\emph{The exact form.} With no part of the code having exactly one of
$A_2$, $\bar A$ outside the supports, the code is $V_{\rm in}+Y$ with
$V_{\rm in}=(1+X)(\mathbf 1\otimes|\chi\rangle)$ supported on the levels on
$\bar A$ and $Y$ outside them, so the cross terms of $V\rho V^\dagger$
vanish under $\tr_{\bar A}$, and $\rho_A$ is the direct sum of
$(1+X)\tilde\rho(1+X)^\dagger$, on $A_1$ times the span of the levels on
$A_2$, and $\Phi(\rho)$, on $A_1$ times its complement. The entropy is
additive over the sum and $\rho_{A_1}$ is the partial trace of both,
which is~\eqref{eq:exactpa}. A part $Z$ with $A_2$ outside and $\bar A$
inside is removed by a unitary on $A$ in each sector (the vectors
$(\mathbf 1\otimes\langle v_n|)V|i\rangle$ span a subspace of dimension at
most that of $A_1$ times the span of the $u_m$), that is, by the choice of
the recovery; with $Z$ present and the recovery fixed it contributes at
second order.

\emph{The expansion.} Put $\delta=X\tilde\rho+\tilde\rho X^\dagger+X\tilde\rho X^\dagger$
and $\Delta=\tr_{A_2}\delta+\Psi$. For $\Upsilon>0$ and $\|E\|<\lambda_{\min}(\Upsilon)$,
$\tilde S(\Upsilon+E)=\tilde S(\Upsilon)-\tr((\log \Upsilon+1)E)+\sum_{n\ge2}T_n(\Upsilon;E)$ with
$T_n(\Upsilon;E)=-\tfrac1n\sum\log[a_{i_1},\dots,a_{i_n}]E_{i_1i_2}\cdots E_{i_ni_1}$,
the divided differences of $\log$ at the eigenvalues of $\Upsilon$ (Dalecki\u{\i} and Kre\u{\i}n~\cite{DaleckiiKrein}).
The terms $n=1$ of the two smooth entropies in~\eqref{eq:exactpa}
cancel up to $\tr(\Psi\log\rho)$ and terms linear in $\rho$, since
$\tr((\log\rho\otimes\mathbf 1)\delta)=\tr(\log\rho\,\tr_{A_2}\delta)$, so that
\[
S_{PA}(\rho)=(\text{linear})+\tilde S(\Phi)+\tr(\Psi\log\rho)+\sum_{n\ge2}\big[T_n(\tilde\rho;\delta)-T_n(\rho;\Delta)\big].
\]
To fix the orders, a logical unitary, which does not change the response,
brings the code to $V_0C+K$ with $V_0=\mathbf 1\otimes|\chi\rangle$,
$V_0^\dagger K=0$ and $C=(1-K^\dagger K)^{1/2}$, and the family
$V_0(1-s^2K^\dagger K)^{1/2}+sK$ joins the exact code to it. The terms of
second order are~\eqref{eq:levels} and~\eqref{eq:multimappa}; those of third
order are $T_3$ in the first-order part $\delta_1$ of $\delta$ and the
cross terms of $T_2$ between $\delta_1$ and the second-order part, on both
sides; those of fourth order are explicit in the same way.

\emph{Proof of Proposition~\ref{prop:third}.} In the frame of the nearest
exact code $\sum_m\mu_mX^{mm}=0$, so the first-order part of $\Delta$,
$\tr_{A_2}\delta_1=\sum_m\mu_m(X^{mm}\rho+\rho X^{mm\dagger})$, vanishes and
the side of $A_1$ has no term of third order; the terms with $n=1$ at
third order are linear in $\rho$. The part
$-\tfrac12\{K^\dagger K\otimes\mathbf 1,\tilde\rho\}$ of $\delta_2$ enters through
$\tfrac12\sum_{a,b}L(p_a,p_b)(p_a+p_b)\,\mathrm{Re}\big(\delta_{1,ab}(K^\dagger K\otimes\mathbf 1)_{ba}\big)$,
which, by $L(\lambda_i\mu,\lambda_j\mu)=L(\lambda_i,\lambda_j)/\mu$, depends on $X$
only through $\sum_m\mu_mX^{mm}=0$. What is left is the term of third
order of $\tilde S\big((1+sX)\tilde\rho(1+sX)^\dagger\big)$, which is that of
$\tilde S\big(\tilde\rho^{1/2}(1+sX)^\dagger(1+sX)\tilde\rho^{1/2}\big)$, the two matrices
having the same spectrum. Since $(1+sX)^\dagger(1+sX)=1+2sH+s^2(H^2+Q)$,
the part $Q$ gives the second sum of~\eqref{eq:third}; for $X=H$ the terms
of Dalecki\u{\i} and Kre\u{\i}n are
$-\sum L(p_a,p_b)(p_a+p_b)p_c\,H_{ab}H_{bc}H_{ca}-\tfrac13\sum\log[p_a,p_b,p_c](p_a+p_b)(p_b+p_c)(p_c+p_a)\,H_{ab}H_{bc}H_{ca}$,
and their weight, symmetrized in $(a,b,c)$, is $K$: collecting the
coefficients of $\log x$, $\log y$, $\log z$ gives
$K=-\tfrac23\big(e_2\,\varphi[x,y,z]+e_3\log[x,y,z]\big)$, $\varphi(t)=t\log t$,
$e_2=xy+yz+zx$, $e_3=xyz$, which is the integral, and
$K(x,x,y)=-\tfrac23\big[y+x(x+y)L+(x+y)^2(1-xL)/(x-y)\big]$ with
$L=L(x,y)$, whose sum with $K(y,y,x)$ is $-\tfrac23(x+y)$.

Under the
hypotheses of Corollary~\ref{cor:universal} $H$ has no blocks between
levels of different weight and $K$ is homogeneous of degree one, so the
first sum is $\sum_gw_g\sum_{i,j,k}K(\lambda_i,\lambda_j,\lambda_k)\,T^g_{ijk}$ with
$T^g_{ijk}=\tr(h^g_{ij}h^g_{jk}h^g_{ki})$. The average of $T^g_{ijk}$ over the
logical unitary depends only on which of $i,j,k$ coincide, the Haar
measure being invariant under permutations of the basis, and
$T^g_{iij}=T^g_{iji}=T^g_{jii}$. With $\sum_i\lambda_i=1$ the two identities for $K$
make the terms with $i=j=k$ and with exactly two equal indices
independent of $\lambda$, and the terms with three distinct indices give
$c\,f_3$; for $d=2$ there are none. The value of $c$ for $d\ge3$ is the
Weingarten formula for the third moments of the unitary group. If the
levels split into two classes and $X$ connects only different classes,
the unitary $\pm1$ on the two classes commutes with $\tilde\rho$ and changes
the sign of $X$; the term of third order, odd in $X$ and invariant under
that unitary, then vanishes for every $\rho$. %

\emph{The outside block.} If $X$ has no part orthogonal to $V_0$, then
$\delta=\tau\otimes\chi_{A_2}-\tilde\rho$ and
$\tilde S(\tau\otimes\chi_{A_2})=\tilde S(\tau)+\tr\tau\,S(\chi_{A_2})$, so
$S_{PA}=S(\chi_{A_2})(1-\ell)+\tilde S(\Phi)+\tilde S(\tau)-\tilde S(\tau+\Psi)$
exactly, with
$\tilde S(\tau)-\tilde S(\tau+\Psi)=\int_0^1\tr[\Psi(\log(\tau+t\Psi)+1)]\,dt$,
a form that can be evaluated without subtracting entropies of order one.
With $R_u=(\tau+u)^{-1}$,
$\log(\tau+E)-\log\tau=\int_0^\infty R_uE(\tau+E+u)^{-1}du$; since
$(\tau+t\Psi+u)^{-1}\le R_u$ and $\Psi R_u\Psi\ge0$, the integrand of the
remainder of the second order lies between $0$ and $t\tr(\Psi R_u\Psi R_u)$,
which gives its sign and bound. For~\eqref{eq:fourth} the remainder splits
into $\int_0^1\tr\Psi[\log(\tau+t\Psi)-\log\tau-tD\log_\tau[\Psi]]dt$,
$\tfrac12\tr\Psi(D\log_\tau-D\log_\rho)[\Psi]$ and
$\tr\Psi(\log\tau-\log\rho-D\log_\rho[\tau+\tfrac12\{N,\rho\}-\rho])$, where
$D\log_\rho[E]_{ij}=L(\lambda_i,\lambda_j)E_{ij}$; the resolvent identities,
H\"older's inequality and $\int_0^\infty(m+u)^{-3}du=1/(2m^2)$ give the four
terms of the bound. The levels of $\chi$ drop out of the fourth order
because $L(\lambda_i\mu,\lambda_j\mu)=L(\lambda_i,\lambda_j)/\mu$ and
$\sum_m\mu_m=1$.

\emph{Proof of Proposition~\ref{prop:sixth}.} Replace $Y$ by $sY$, so that
$N$ and $\Psi$ are of order $s^2$ and $\tau=\rho+D_2+D_4+O(s^6)$. In
$\tilde S(\tau)-\tilde S(\tau+\Psi)=\int_0^1\tr[\Psi(\log(\tau+t\Psi)+1)]\,dt$
put $\tau+t\Psi=\rho+E$, $E=D_2+t\Psi+D_4+O(s^6)$, and expand
$\log(\rho+E)=\log\rho+\int_0^\infty R_uER_u\,du-\int_0^\infty R_uER_uER_u\,du+O(E^3)$
by the resolvent identity. The term of order $s^4$ is the integral over
$t$ and $u$ of $\tr\Psi R_u(D_2+t\Psi)R_u$, which is~\eqref{eq:fourth}; the
term of order $s^6$ is~\eqref{eq:sixth}; $O(E^3)$ is of order $s^8$, and
there are no odd orders. The other terms of the exact form,
$\tilde S(\Phi)$ and $S(\chi_{A_2})(1-\ell)$, are of second order up to
terms linear in $\rho$, so $\chi$ does not enter. In the eigenbasis of
$\rho$, $\int_0^\infty R_iR_j\,du=L(\lambda_i,\lambda_j)$ and
$\int_0^\infty R_iR_jR_k\,du=-\log[\lambda_i,\lambda_j,\lambda_k]$, and the
cyclic traces with $\int_0^1t\,dt=\tfrac12$, $\int_0^1t^2dt=\tfrac13$ give
the second form, which is also the sum of the terms of sixth order of
$T_2$ and $T_3$ in the expansion of Dalecki\u{\i} and Kre\u{\i}n of both entropies
about $\rho$. At $\rho=\tfrac1d$, $\int R_u^2du=d$, $\int R_u^3du=\tfrac{d^2}2$
and $D_4=0$, which gives $S_6(\tfrac1d)$. For the average write
$\Psi(\rho)=\sum_\alpha M_\alpha\rho M_\alpha^\dagger$. In the eigenbasis
$U|i\rangle$, $\Psi_{ij}=\sum_l\lambda_l\sum_\alpha(U^\dagger M_\alpha U)_{il}(U^\dagger M_\alpha^\dagger U)_{lj}$
and $N_{ij}=(U^\dagger NU)_{ij}$, so each term of~\eqref{eq:sixth} is a
sum over closed cycles of indices $c_1,\dots,c_n$, $n\le6$, of a function
of $\lambda_{c_1},\dots,\lambda_{c_n}$ times
$\prod_r(U^\dagger A_rU)_{c_rc_{r+1}}$, whose average is
$\sum_{\sigma,\pi\in S_n}\mathrm{Wg}(\sigma\pi^{-1})\,\prod_{\text{cycles }(r_1\dots r_m)\text{ of }\sigma}\tr(A_{r_1}\cdots A_{r_m})$
over the assignments with $c_{r+1}=c_{\pi(r)}$ for every $r$, with the
Weingarten function of $U(d)$ (for $d<n$ the pseudo-inverse of the matrix
$d^{\#\text{cycles}(\sigma\pi^{-1})}$). %

\emph{A part $Y'$ with $A_2$ inside and $\bar A$ outside.} Then $\rho_A$ has
the off-diagonal block $G=\tr_{\bar A}(Y'\rho Y^\dagger)$ between the two
blocks. If $BT-TF-TG^\dagger T=-G$, with $B$ and $F$ the diagonal blocks,
the graph of $T$ is invariant and the light eigenvalues are those of
$F+G^\dagger T=F-G^\dagger B^{-1}G+O(\|G\|^2\|F\|+\|G\|^4)$; for $\|G\|,\|F\|\le
\lambda_{\min}(B)/4$ the solution exists with $\|T\|\le2\|G\|/\lambda_{\min}(B)$, and
the remainder is at most $2\|G\|^2\|F\|/\lambda_{\min}(B)^2+4\|G\|^4/\lambda_{\min}(B)^3$. %
Since the range of $G^\dagger$ lies in that of $\Phi$, the light block
contributes $\tilde S(\Phi-\Gamma)$, $\Gamma=G^\dagger\tilde\rho^{-1}G$, and
the heavy block $-\tr((\log B+1)GG^\dagger B^{-1})$, which gives the coupling
term quoted after Proposition~\ref{prop:fourth}, of fourth order, with
$\tr\Gamma\log\epsilon^2$ in it; at second order $Y'$ enters only through terms linear in $\rho$. On the block
of the levels $Y'$ adds $\mathcal G=\tr_{\bar A}(Y'\rho Y'^\dagger)$, of second
order, whose partial trace over $A_2$ it adds to the state on $A_1$. At third
order the cross term of $T_2$ between $\delta_1$ and $\mathcal G$ is
$-\sum_{a,b}L(p_a,p_b)\,\mathrm{Re}\big(\delta_{1,ab}\,\mathcal G_{ba}\big)$, and
the side of $A_1$ has none in the frame of the nearest exact code, where
$\tr_{A_2}\delta_1=0$; this is the term of third order quoted after
Proposition~\ref{prop:fourth}, which is absent when $X$ has no part
orthogonal to the reference.

On the rings with four and eight strings the third order vanishes, and the
terms through sixth order reduce the excess of the second order over the
measured response to $0.2$--$2.3\%$ on the shortest rings and to $0.002\%$ at
$k=320$, numerically. %

\section{Proofs for Section~\ref{sec:beta}}\label{app:m-beta}
This appendix proves the statements of \S\ref{sec:beta} that hold at every
rank.
\emph{The spin-one line (\S\ref{sec:betaprod}).} A state of level two is
determined by its pairings $u_M=\langle M,\psi\rangle$ with the trace words
$M$, which are linearly independent for every $N\ge2$, and it lies in
$\cC(q)$ if and only if $u_M=\bar q\,u_{M'}$ for every word $M$ with two
consecutive arrows of flavours $(c+1,c+2)$, $M'$ being $M$ with the two
flavours exchanged. These conditions do not involve $N$, so neither do the
polynomial sections: at content $(2,2,2)$ there is one of degree at most two
and there are four of degree at most four. The section $w$ has $u=0$ on single traces and
$u(\tr A\,\tr B)=f(A)f(B)$, with $f=\bar q$ on the three even and $f=1$ on the
three odd traces of content $(1,1,1)$ and $f=0$ on the others. Write a state
of level two as $\iota(T)+\kappa(T')$, the double traces $\tr A\,\tr B$ and
the single traces $\tr AB$ weighted by tensors $T,T'$ with two copies of each
type of arrow. The free inner product is $\sum_hN^{c(h)}R(h)$, where
$h\in\Z_2^3$ chooses which copy of each type is contracted with which, $R(h)$
exchanges the corresponding tensor factors and $c(h)$ counts colour cycles. On
the joint eigenspaces of the $R(h)$ it acts as a $2\times2$ matrix $g_\epsilon(N)$
on (single, double), with $\det g_\epsilon=4N^6(N^2-1)^3$ for the four characters
$\epsilon$ trivial on the exchange of the two traces. Hence
$\|w\|^2=\sum_\epsilon (g_\epsilon^{-1})_{\rm dd}\,\|\Pi_\epsilon(f\otimes f)\|^2$,
and $\langle f\otimes f,R(h)\,f\otimes f\rangle$ equals $9(1+|q|^2)^2$ or
$3(1+|q|^2)^2$, because each flavour of each type occurs in exactly one even
and one odd trace. So $\|w\|^2=9(N^2+1)(1+|q|^2)^2/\bigl(2N^2(N^2-1)^3\bigr)$,
which is \eqref{eq:spinone}; with the same blocks
$\|v^2\|^2=18N^4(N^2+1)(1+|q|^2)^2$ and $\langle v^2,w\rangle=9(1+|q|^2)^2$. With
the section of degree four the metric of the frame is a $2\times2$ matrix of
polynomials in $q,\bar q$ with coefficients rational in $N$, which gives the
formulas for $F_{ww}$ and $F_{wu}$; at $q=\frac12$,
$N^6(F_{ww}+2)=14112N^6/(44325N^6+20925N^4+22950N^2-7442)$, and
$N^3|F_{wu}|$ tends to $1.049$.

\emph{The Chern numbers (\S\ref{sec:betaprod}).} Each condition
$u_M=\bar q\,u_{M'}$ relates two words, so the pairs $(M,M')$ are the edges of a
graph on the trace words of a given content. On a connected component $C$ on
which there is a function $\phi$ with $\phi(M)=\phi(M')+1$ on every edge,
normalized to minimum $0$, the solutions are $u=c\,\bar q^{\,\phi}$ for every
$q\ne0$, and the polynomial sections supported on $C$ are the multiples of
$u_C=\bar q^{\,\phi}$, of degree $e_C=\max\phi$. On any other component some
closed path has net flow $f\ne0$, and $u$ vanishes there unless $\bar q^{\,f}=1$;
at the contents $(2,2,2)$ and $(3,3,3)$ every such component has a closed path of
flow $3$, so for $q\ne0$ and $q^3\ne1$ the code has one state for each graded
component. Content $(2,2,2)$ has two, the $21$ products of two traces of content
$(1,1,1)$ and the $48$ single traces, with $e_C=2$ and $4$; content $(3,3,3)$ has
four, $T_0T_1T_2$ alone and those of the $56$ triple, $288$ double and $564$
single traces, with $e_C=0$, $3$, $5$ and $9$. The number of sections of degree
at most $D$ is $\sum_C\max(0,D-e_C+1)$, which is $1,2,3,5,7,10,13,16,19,23$ for
$D=0,\ldots,9$ at content $(3,3,3)$. The sections $u_C$ have disjoint supports, with
value $1$ at a word with $\phi=0$ and $\bar q^{\,e_C}$ at a word with $\phi=e_C$,
so they are linearly independent at every $q\in\C$, and so are their leading
coefficients. The code bundle is therefore $\bigoplus_C\mathcal O(-e_C)$ in the
orientation of $\bar q$, with first Chern number $-\sum_Ce_C$, that is
$\frac{1}{2\pi}\int(-iF)=-\frac1\pi\int\partial_{\bar q}\partial_q\log\det\gamma\,dx\,dy
=-\sum_Ce_C$ by Stokes' theorem, since $\log\det\gamma-2\sum_Ce_C\log|q|$ is smooth at
$q=\infty$. At content $(2,2,2)$ the determinant of the metric $\gamma$ of the frame of sections is
$\det\gamma=\frac94N^{-6}(N^2-1)^{-6}\Delta$, where $\Delta$ is a polynomial in $N^2$,
$|q|^2$ and $\mathrm{Re}\,q^3$, concave in $\mathrm{Re}\,q^3$, which is positive for
every real $N\ge2$ and every $q$: by concavity it suffices to take $q$ real, where
its coefficients in powers of $N^2-4$ are sums of positive terms. The same graph gives the code dimensions of
\S\ref{sec:betawalls}; the count is given below.
At contents $(1,1,1)$ and $(4,1,1)$ there is
one graded component, with $e_C=1$, and at $(6,0,0)$ and $(3,3,0)$ the graded
components have $e_C=0$.

\emph{Walls (\S\ref{sec:betawalls}).} %
Take the graph of the paragraph on the Chern numbers, whose vertices are the
words of a given content and whose edges are the two-term conditions
$u_M=\bar q\,u_{M'}$. For $q\ne0$ a solution is fixed on each
connected component by its value at one word, and it exists if and only if
$\bar q^{\,e}=1$ for the number $e$ of edges traversed forwards minus
backwards along every closed path. These numbers are the multiples of an
integer $d\ge0$, so the component contributes one state if $d=0$ or
$\bar q^{\,d}=1$, and none otherwise. At $q=0$ the conditions set $u_M=0$
on every word with two consecutive arrows of flavours $(c+1,c+2)$, and the
other words are free. At level two ($756$ words) there are $14$ components
with $d=0$, $63$ with $d=3$ and $6$ with $d=6$, one in each permutation of
$(4,2,0)$, and $57$ words have no such pair of arrows. Hence for every
$N\ge2$ the dimension of $\cC(q)$ is $57$ at $q=0$, $83$ for $q^3=1$, $20$
for $q^3=-1$ and $14$ for every other $q\in\C$.

\emph{The lifting operator (\S\ref{sec:betalift}).} %
On trace words $G(q)$ acts by cutting and joining. For a letter of one
type and a letter of the next type, with distinct flavours $a'$ and $b'$,
it removes both, inserts the two letters with flavours $(a,b)$, equal to
$(a',b')$ or $(b',a')$, between the left neighbour of the first and the
right neighbour of the second, joins the left neighbour of the second to
the right neighbour of the first, and multiplies by
$\sigma_{a'b'}\bar\sigma_{ab}$, where $\sigma_{ab}=1$ if $b=a+1$ modulo
$3$ and $\sigma_{ab}=-q$ otherwise, and by $N$ if the second letter
followed the first. In the basis of words the entries of $G$ are
therefore polynomials of degree at most one in $N$, and $h$ is computed
from \eqref{eq:liftop} with the Riesz projector and the reduced resolvent
of $G_0$, which need no inner product. Up to sign, the coefficient of
$r^{2k}$ in $\det\bigl(G(1-r)-r^2\lambda\bigr)$, with $k$ the dimension of
$\cC(1)$ in the content, is the product of the nonzero eigenvalues of
$G_0$ times the characteristic polynomial of $h$. So each coefficient of
the latter is a ratio of polynomials in $N$ of degree at most the number
of words, at most $96$, and the exact computation at $N=2,\ldots,217$
determines it for every $N$. Besides the polynomials of
\S\ref{sec:betalift}, the characteristic polynomial of $h$ is, up to a
factor, $\lambda[5N(3N^2-1)\lambda^2-(57N^4-18N^2-3)\lambda+54N^3(N^2-1)]$
on $(3,3,0)$,
$\lambda[5N(9N^4-1)\lambda^2-(117N^6+24N^4+3N^2-24)\lambda+18N(N^2-1)(N^2+1)(3N^2+2)]$
on $(4,1,1)$,
$5N(3N^2-1)\lambda^3-(69N^4-41N^2+4)\lambda^2+2N(N^2-1)(51N^2-11)\lambda-16(N^2-1)^2(3N^2-1)$
on $(4,2,0)$, and on $(3,2,1)$
\begin{multline*}
20N^2(3N^2-1)^2(3N^2+1)(15N^2-1)\lambda^4\\
-2N(3N^2-1)(5940N^8-801N^6-1122N^4-129N^2+32)\lambda^3\\
+(N^2-1)(53460N^{10}+16362N^8-17856N^6+615N^4+304N^2+35)\lambda^2\\
-6N(N^2-1)^2(5400N^8+2943N^6-1410N^4-92N^2+19)\lambda\\
+(N^2-1)^3(6480N^8-4050N^6+450N^4-201N^2+16).
\end{multline*}
For $N=2$ the roots on $(2,2,2)$ are $a=1998/649$ and $b=3258/715$. The
polynomials are real-rooted, since $h$ is self-adjoint, so Descartes' rule
counts their roots exactly: for every $N\ge2$ the roots outside $(3,2,1)$
are at least $N/2$, and the quartic has exactly one root below $N/2$.
That root is therefore the gap; the leading coefficients in $N$ give the
roots $N(\frac25,1,1,2)$ of the quartic at large $N$.

\emph{The $tt^*$ comparison (\S\ref{sec:betatt}).} %
With $u=|q|^2$, $\rho=\mathrm{Re}\,q^3$ and $\Delta$ the polynomial of
\S\ref{sec:betaprod}, the projection of $v^2$ on the code, computed in the
frame of the sections of degrees two and four, gives
\begin{equation*}
x(q)=\frac{6(N^2-1)^3(1+u)^2}{N^2\,\Delta}\bigl[N^2(2u^4+7u^3+12u^2+7u+2)+3u(5u^2+12u+5)+12(1+u)\rho\bigr],
\end{equation*}
where $\Delta=N^6\Delta_6+N^4\Delta_4+N^2\Delta_2+\Delta_0$ with
\begin{align*}
\Delta_6&=3(1+u)^2(2u^4+7u^3+12u^2+7u+2),\\
\Delta_4&=6u^6-3u^5-42u^4-66u^3-42u^2-3u+6+36(1+u)^3\rho,\\
\Delta_2&=27u(1+u)^2(1+u^2),\\
\Delta_0&=-u(u^4+16u^3+30u^2+16u+1)-4(1+u)(u^2+6u+1)\rho-16\rho^2 .
\end{align*}
So $x\to2$ as $N\to\infty$, and
$x(\frac13)=50(N^2-1)^3(9631N^2+8613)/\bigl(N^2(240775N^6+152350N^4+83025N^2-14406)\bigr)$,
which is smaller than $x(\frac12)$ for every $N\ge2$.

\section{Spin networks: phases and large-spin proofs}\label{app:spinnet}
This appendix is for readers who know intertwiners as the nodes of spin
networks. It fixes the phases of the basis used for the six-leg code of
\S\ref{sec:intrec} and \S\ref{sec:intresponse}, shows that they are those
of the usual spin-network evaluation, and gives the values for the one
other choice that changes the code. Appendix~\ref{app:m-cohconst} proves
Corollary~\ref{cor:cohconst}, the large-spin expansion for the regular coherent
tetrahedron, and Appendix~\ref{app:largespin} proves the large-spin limits of
Proposition~\ref{prop:largespin}, for the code in this basis.

\emph{Why the phases matter.} An orthonormal vector $|k,J;k',J\rangle$ of
the six-leg intertwiner space is fixed by its labels up to a sign, and the
code $|i\rangle=\sum_J\sqrt{p_J}\,|k_0,J;k_i,J\rangle$ is a sum over $J$,
so the relative signs of its terms are a choice. No property of the exact
code depends on it: a change of the sign of the term with spin $J$ through
the cut is a unitary $U$ diagonal in $J$, which can be taken on either side
of the cut, since on the singlets the spin of the legs $123$ equals that of
the legs $456$. The skewed code does depend on it. The deformation
$\exp(\epsilon[C_{23},C_{34}])$ is fixed on the legs and $U$ does not
commute with $C_{34}$, so two choices of signs give the code skewed by
$[C_{23},C_{34}]$ and by $U^\dagger[C_{23},C_{34}]U$. Signs left to a
numerical eigensolver are arbitrary, and need not even be reproducible
between runs; with them $\epsilon^2$ at $j=2$ varied by a factor $1.5$.

\emph{The Condon--Shortley basis.} The vectors used in the text are
\begin{multline*}
|k,J;k',J\rangle=\sum_{m_1,\dots,m_6}
\langle j m_1\,j m_2|k\,\mu\rangle\langle k\,\mu\,j m_3|J\,M\rangle\\
\times\langle j m_4\,j m_5|k'\,\mu'\rangle\langle k'\,\mu'\,j m_6|J\,{-M}\rangle
\langle J\,M\,J\,{-M}|0\,0\rangle\;|m_1\cdots m_6\rangle ,
\end{multline*}
with $\mu=m_1+m_2$, $M=\mu+m_3$, $\mu'=m_4+m_5$ and the Clebsch--Gordan
coefficients of the Condon--Shortley convention~\cite[(34.1.1)]{DLMF}.

\emph{Spin networks.} The same labels define a spin network on a tree with
four trivalent nodes, $(j_1j_2k)$, $(kj_3J)$, $(j_4j_5k')$ and $(k'j_6J)$,
joined by the links $k$, $J$ and $k'$. Its usual evaluation~\cite{MartinDussaud,RovelliVidotto}
puts a Wigner $3j$ symbol at each node, with the spins in the order just
written, and contracts each internal link $l$ with
$\varepsilon^{(l)}_{mn}=(-1)^{l-m}\delta_{m,-n}$. With
\[
\begin{pmatrix}a&b&c\\ \alpha&\beta&\gamma\end{pmatrix}
=\frac{(-1)^{a-b-\gamma}}{\sqrt{2c+1}}\,\langle a\,\alpha\,b\,\beta|c\,{-\gamma}\rangle
\]
the phases of the four symbols and the three contractions combine to
$(-1)^{2M-j_3-j_6}$, which is $1$ when all legs carry the same spin $j$,
since $2M\equiv6j$ modulo $2$; the normalizations are positive. So the
normalized spin network is the Condon--Shortley vector, at every $j$. The
orientation of the links does not enter either: $\varepsilon^{(l)}$ is
symmetric for integer $l$ and antisymmetric for half-integer $l$, and only
$J$ can be half-integer, where reversing it changes the sign of every
vector. The codes built with the Condon--Shortley phases and with the
$3j$ symbols agree at $j=2,\tfrac52,3$, numerically.

\emph{The colour pair.} In each sector the code carries, besides $\bar M_J$,
the pair of dimension $2J+1$ in its singlet, a fixed maximally entangled
state that does not depend on the logical state. The recovery is taken to
act on $\bar M_J$ alone, as $q_J\otimes1$, and this loses nothing: by
Uhlmann's theorem and the concavity of the fidelity, averaging any recovery
over the unitaries $u\otimes\bar u$ that fix the pair does not lower it,
and the averaged recovery can be taken of the form $q_J\otimes1$. With it the frame of the nearest
exact code is that of the code without the pair, tensored with the pair,
so that $\epsilon^2$ and $\mathfrak m$ are unchanged, and $S_{PA}$ gains
only $\sum_Jw_J(\rho)\log(2J+1)$, with $w_J(\rho)$ the weight of the sector
$J$ on the recovering side: a term linear in the logical state, which
cancels from the response. This agrees with the code written out with the
pair and an unrestricted recovery to $10^{-10}$, numerically. %

\emph{The other choice.} What remains is the cyclic order of the spins at
each node: an odd permutation of the columns of a $3j$ symbol multiplies it
by $(-1)^{a+b+c}$. At $(j_1j_2k)$ and $(j_4j_5k')$ this is $(-1)^{2j+k}$
and $(-1)^{2j+k'}$; every codeword has $k=k_0$, and $k'=k_i$ labels the codeword, so these change only the phases of the logical basis, and the
code is the same subspace. At $(kj_3J)$ or $(k'j_6J)$ it is
$(-1)^{k+j+J}$, which depends on $J$: the code becomes
$\sum_J(-1)^{k_0+j+J}\sqrt{p_J}\,|k_0,J;k_i,J\rangle$, which is $U$
applied to the code of the text with $U=(-1)^{k_0+j+\hat J}$, a function of
the area operator. This is the only other code that the spin-network
conventions produce. Skewed in the same way at the smallest deformation,
$\epsilon\|\mathcal V\|=0.03$, the reversed convention roughly doubles the
skew; the share of the skew in $\mathfrak m$ changes at $j=2$ and hardly at
$j=\tfrac52$ and $3$, and $b_2/\mathfrak m$ is $1.25$ to $1.27$ against $1.18$
to $1.21$ at $j=2,\tfrac52,3$, so the conclusions of \S\ref{sec:intresponse}
hold in both conventions, numerically.

\subsection{The coherent tetrahedron at large spin: proof of Corollary~\ref{cor:cohconst}}\label{app:m-cohconst}
This subsection proves Corollary~\ref{cor:cohconst}, the expansion of the
cumulants of $j_{12}$ for the regular coherent tetrahedron, whose
coefficients were first identified numerically
from extrapolated high-precision sums. The steps are the asymptotics of the
Legendre factor, the expansion of the weight on a window about its peak,
bounds on the tails, and Poisson summation. Write $N=2j$, an integer of
either parity, $x=k/j$, $x_0=2/\sqrt3$, $\rho=2+\sqrt3$,
$\varpi=\rho^{-2}=7-4\sqrt3$ and $c_n=\binom{2n}n4^{-n}$. The weight of
$j_{12}=k$, $0\le k\le N$, is $p(k)\propto(2k+1)w_k^2Q_k^2$ with
$w_k=N!^2/((N-k)!\,(N+k+1)!)$ and $Q_k=|P_k(i\sqrt3)|$. Nothing below
uses the parity of $N$.

\emph{The Legendre factor.} At $z=i\sqrt3$ and $t=-iu$ the generating
function $(1-2zt+t^2)^{-1/2}$ of the $P_k$ is
$(1-2\sqrt3u-u^2)^{-1/2}=(1-\rho u)^{-1/2}(1+u/\rho)^{-1/2}$, so
\begin{equation}\label{eq:Qconv}
\begin{gathered}
i^{-k}P_k(i\sqrt3)=\rho^kF_k,\qquad g(u)=(1+\varpi u)^{-1/2},\\
F_k=\sum_{b=0}^kc_{k-b}\,c_b\,(-\varpi)^b=[u^k]\,(1-u)^{-1/2}g(u).
\end{gathered}
\end{equation}
The recurrence $(k+1)Q_{k+1}=(2k+1)\sqrt3\,Q_k+kQ_{k-1}$, whose coefficients
are positive, with $Q_0=1$, $Q_1=\sqrt3$, shows that $\rho^kF_k=Q_k>0$.
Since $g$ is analytic for $|u|<1/\varpi$, Darboux's method applies: with
$g(u)=\sum_{m<M}g_m(u-1)^m+(u-1)^Mh_M(u)$, $h_M$ analytic there, the
coefficients of $(1-u)^{M-1/2}h_M(u)$ are $O(k^{-M-1/2})$, and
$[u^k](1-u)^{m-1/2}=(-1)^mc_k\prod_{i=1}^m(i-\frac12)/(k-i+\frac12)$. With
$c_k=(\pi k)^{-1/2}(1-\frac1{8k}+\dots)$ this gives, for every $M$ and
uniformly in $k\ge1$,
\begin{equation}\label{eq:Qasym}
\begin{gathered}
Q_k=C\rho^kk^{-1/2}\Big(1+\sum_{m=1}^{M-1}\frac{c_m'}{k^m}+O(k^{-M})\Big),\\
C=\sqrt{\frac\rho{4\pi}},\quad
c_1'=-\frac18-\frac \varpi{4(1+\varpi)}=-\frac{4-\sqrt3}{16},
\end{gathered}
\end{equation}
since $g_0=(1+\varpi)^{-1/2}$, $g_1=-\frac \varpi2(1+\varpi)^{-3/2}$ and
$\varpi/(1+\varpi)=(2-\sqrt3)/4$; next, $c_2'=\frac{43}{512}-\frac{3\sqrt3}{64}$. For
all $k\ge0$, moreover, $Q_k\le\rho^k\sum_bc_bc_{k-b}\varpi^b\le\rho^k/(1-\varpi)$,
and $Q_k\ge c_*\rho^k(k+1)^{-1/2}$ with $c_*>0$, by positivity
and~\eqref{eq:Qasym}.

\emph{The window.} Stirling's series
\[
\log n!=(n+\tfrac12)\log n-n+\tfrac12\log2\pi+\sum_{m=1}^{M-1}\frac{B_{2m}}{2m(2m-1)n^{2m-1}}+\theta\,\frac{B_{2M}}{2M(2M-1)n^{2M-1}},
\]
with $0<\theta<1$, for $n=N-k$ and $n=N+k+1$, both larger than $j/2$ when
$|x-x_0|<\frac1{10}$, together with~\eqref{eq:Qasym} and
$\log(2k+1)=\log2k+\log(1+\frac1{2k})$, gives for every $M$
\begin{equation}\label{eq:logpx}
\log p(k)=a_j+\sum_{l=-1}^{M}j^{-l}f_l(x)+O(j^{-M-1}),\qquad |x-x_0|<\tfrac1{10},
\end{equation}
uniformly, with $a_j$ independent of $k$,
$f_{-1}=\phi=2x\log\rho-2(2-x)\log(2-x)-2(2+x)\log(2+x)$,
$f_0=\psi=-\log(2-x)-3\log(2+x)$, and for $l\ge1$ rational functions
$f_l$ with poles only at $x=0,\pm2$; for instance
$f_1=\frac1{2x}-\frac1{6(2-x)}-\frac{13}{6(2+x)}+\frac{2c_1'}x$. Here
$\phi'=2\log\frac{\rho(2-x)}{2+x}$ vanishes at $x_0$, and
$\phi''=-8/(4-x^2)\le-2$, with $\phi''(x_0)=-3$. Put
$k=jx_0+\sqrt j\,y$ and expand each $f_l$ about $x_0$: the term
$y^n$ of $j^{-l}f_l$ comes with $j^{-(n+2l)/2}$, so for
$|y|\le j^{\delta}$, $\delta<\frac16$,
\begin{equation}\label{eq:wexp}
\log p(k)=a_j'-\tfrac32y^2+\sum_{m=1}^{2M}j^{-m/2}w_m(y)+O\big(j^{-M-1/2}(1+|y|)^{2M+3}\big),
\end{equation}
where $w_m$ is a polynomial of degree at most $m+2$ containing only powers
$y^n$ with $n\equiv m\pmod 2$. The first two are
$w_1=\psi'y+\frac16\phi'''y^3$ and $w_2=\frac12\psi''y^2+\frac1{24}\phi''''y^4$,
with the derivatives at $x_0$.

\emph{Tails.} Since $\log n!=n\log n-n+O(\log(n+2))$ for all $n\ge0$, and
by the bounds on $Q_k$, $\log p(k)=b_j+j\phi(k/j)+O(\log j)$ uniformly
for $0\le k\le N$. As $\phi''\le-2$ on $[0,2]$,
$\phi(x)\le\phi(x_0)-(x-x_0)^2$; comparing with the integer nearest $jx_0$,
the weight of $|k-jx_0|>j^{1/2+\delta}$, even multiplied by $k^n\le N^n$,
is $O(e^{-j^{2\delta}/2})$ relative to the total.

\emph{The sum.} On the window the sum in~\eqref{eq:wexp} is
$O(j^{3\delta-1/2})$, and expanding its exponential gives
\[
p(k)=Z_j\,e^{-3y^2/2}\Big(\sum_{m=0}^{2M}j^{-m/2}\pi_m(y)+O\big(j^{-M-1/2}(1+|y|)^{K_M}\big)\Big),
\]
with $\pi_0=1$ and polynomials $\pi_m$ of the parity of $m$. Outside the
window the Gaussian approximant is as small as $p$, so up to
$O(j^{-M})$, relatively, the moments $\langle(k-jx_0)^r\rangle$ are ratios of sums
over all $k\in\Z$ of functions $G(k)$, each a Gaussian of variance $j/3$
centred at $jx_0$ times a polynomial. By Poisson summation
$\sum_{k\in\Z}G(k)=\sum_{\nu\in\Z}\hat G(2\pi\nu)$, where
$\hat G(\xi)=e^{-i\xi jx_0}e^{-j\xi^2/6}$ times a polynomial in $\xi$,
$j^{1/2}$ and $j^{-1/2}$; the terms $\nu\ne0$ are $O(j^{c}e^{-2\pi^2j/3})$, and the term
$\nu=0$ is the integral. The lattice, that is, the fractional part of
$2j/\sqrt3$ and the parity of $N$, enters only through these terms and the
tails, which are smaller than any power of $j$.

\emph{The cumulants.} Hence, with $E_0$ the Gaussian average of variance
$s^2=-1/\phi''(x_0)=\frac13$ and $\Pi=\sum_mj^{-m/2}\pi_m$,
$\langle y^r\rangle=E_0[y^r\Pi]/E_0[\Pi]+O(j^{-M})$ for every $M$.
Since $E_0[y^r\pi_m]=0$ unless $r+m$ is even, $\langle y^r\rangle$ is a
series in powers $j^{-m/2}$ with $m\equiv r\pmod2$, and the $n$-th cumulant
of $j_{12}=jx_0+\sqrt j\,y$, which is $j^{n/2}$ times that of $y$ for
$n\ge2$, is a series in integer powers of $j$; so is the mean. From $w_1$
and $w_2$,
\begin{gather*}
\langle j_{12}\rangle=jx_0+s^2\psi'+\tfrac12s^4\phi'''+O(j^{-1}),\\
\Var(j_{12})=js^2+s^4\psi''+s^6\big(\tfrac12\phi''''+\psi'\phi'''\big)+s^8\phi'''^2+O(j^{-1}),
\end{gather*}
and at $x_0$, $\psi'=\sqrt3-\frac32$, $\psi''=3-\frac{3\sqrt3}4$,
$\phi'''=-\frac{3\sqrt3}2$ and $\phi''''=-\frac{27}4$, which give
$-\frac{2-\sqrt3}4$ and $\frac18$. The terms in $1/j$ need $w_3$ and $w_4$,
that is, $c_1'$ and the terms $1/12n$ of Stirling's series; exact algebra
in $\mathbb Q(\sqrt3)$ gives $-\sqrt3/64$ and $\frac1{16}$, and, from
$w_5,w_6$, $-5\sqrt3/512$ and $\frac{29}{512}$ at order $j^{-2}$, with
$\kappa_3(j_{12})=-\sqrt3\,(\frac j{18}+\frac1{48}+\frac7{256j})+O(j^{-2})$ and
$\kappa_4(j_{12})=\frac{11}{128j}+O(j^{-2})$. These agree with the
coefficients identified numerically. %
The proof gives the lattice terms as smaller than any power of $j$; that
they are of order $e^{-2\pi^2j/3}$, as for the Gaussian approximant, would
need bounds on an analytic continuation of $p(k)$ in $k$, which we have
not made.

\subsection{Proof of Proposition~\ref{prop:largespin}}\label{app:largespin}
The proof is for the code of \S\ref{sec:intrec} in the basis above, whose
phases enter through the coherent sum over sectors in~\eqref{eq:ls-single}.
Throughout $e=\epsilon\|\mathcal V\|$ and $h=1/j$; every statement concerns the limit
$e\to0$ at fixed $j$, followed by $j\to\infty$, and nothing is claimed at
fixed $e$.
The proof bounds $\|\mathcal V\|$, writes each component of the skew as a sum of
at most three products of reduced matrix elements, finds the outside
block from the selection rules, and takes the limit of the components in
the bulk of the range of $J$, where the sums of items~1 and~2 become
Riemann sums; item~3 is the response of the outside block, item~4 the
two edge sectors.

\emph{What is assumed.} At leading order the skew is $e\,T_1$, with
$T_1|i\rangle=\mathcal V|i\rangle/\|\mathcal V\|$, and the quantities of the proposition are
the following functionals of $T_1$. $\epsilon^2$ is the squared skew in the
frame of the nearest exact code (Appendix~\ref{app:numerics},
\emph{Recovery and the choice of frame}), which removes what a unitary on $A$
or a change of $\chi$ produces and, on the block outside the supports on both
sides, is the frame that maximizes $t_2$, so that
$\epsilon_{oo}^2=(t_1-t_2/d)/d$ (Proposition~\ref{prop:multimap}).
The tripartite part $\mathfrak m$ is given by Proposition~\ref{prop:tripartite}, with one
eigenspace, since $\chi$ is flat. And $b_2$ is $\tfrac98$ times the part within the eigenspace
(statement~3 of Proposition~\ref{prop:tripartite}) plus
$c_{oo}\epsilon_{oo}^2$, with $c_{oo}$ the coefficient of~\eqref{eq:multimap}
for the outside block, the parts that leave the support on one side only
giving no response at second order (the remarks after
Proposition~\ref{prop:fourth}). The colour pair is carried along as above and
suppressed.

\emph{The code.} For integer $j$, $k_0=j$, $(k_1,k_2,k_3)=(j-1,j,j+1)$ and
$J$ runs over $O=\{1,\dots,2j-1\}$; for half-integer $j$, $k_0=j+\tfrac12$,
$(k_1,k_2,k_3)=(j-\tfrac12,j+\tfrac12,j+\tfrac32)$ and
$O=\{\tfrac32,\dots,2j-\tfrac12\}$, the values of $J$ that all three $k_i$
reach. In both cases $p_J=(2J+1)/Z$ with $Z=\sum_{J\in O}(2J+1)=4j^2+O(j)$,
and $\chi$ is flat on its support: $J\in O$, with $k=k_0$ on $\bar A$ and
$k'\in\{k_1,k_2,k_3\}$ on $A$. Write $t_J[k,k',i]$ for the component of
$T_1|i\rangle$ on $|k,J;k',J\rangle$.

\emph{The norm.} $\mathcal V=[C_{23},C_{34}]=4i\,S_2\cdot(S_4\times S_3)$ acts on the
legs $2,3,4$ and commutes with rotations. On
$\Inv=\bigoplus_LM_L(234)\otimes M_L(156)$ it acts on the first factor, and
the same spins $L$ occur for the legs $234$ and $156$, so $\|\mathcal V\|=4\|H\|$ with
$H=S_2\cdot(S_3\times S_4)=\det(S_2,S_3,S_4)$ on $V_j^{\otimes3}$. In a
product of coherent states along a right-handed orthonormal triad
$\langle H\rangle=j^3$. The $P$-symbol of $S_a$ is $(j+1)\,n_a$, and symbols
multiply over distinct legs, so $H$ has the symbol
$(j+1)^3\,n_2\cdot(n_3\times n_4)$ and $|\langle\psi|H|\psi\rangle|\le(j+1)^3$
for every unit $\psi$. Hence
\begin{equation}\label{eq:ls-norm}
4j^3\le\|\mathcal V\|\le4(j+1)^3 .
\end{equation}

\emph{The single-product form.} With
$C_{123}-C_{12}=S_3^2+2(S_1+S_2)\cdot S_3$ and
$[S_2\cdot S_3,S_2\cdot S_4]=i\,S_2\cdot(S_3\times S_4)$,
\begin{equation}\label{eq:ls-closed}
\mathcal V=2\,[S_2\cdot S_4,\;C_{123}-C_{12}] .
\end{equation}
The operator $C_{123}-C_{12}$ is diagonal, with eigenvalue
$D(k,J)=J(J+1)-k(k+1)$, and $S_2\cdot S_4$ is a scalar product across the
cut, with matrix element
$-\langle\|S_2\|\rangle\langle\|S_4\|\rangle/\sqrt{(2J+1)(2\tilde J+1)}$
between the singlets of the sectors $J$ and $\tilde J$~\cite[\S7.1]{Edmonds}.
Since $\sqrt{p_J/(2J+1)}=Z^{-1/2}$ for every $J$,
\begin{multline}\label{eq:ls-single}
\langle\tilde k,\tilde J;\tilde k',\tilde J|\mathcal V|i\rangle
=\frac{2}{\sqrt{Z(2\tilde J+1)}}\sum_{J\in O,\,|J-\tilde J|\le1}
\big[D(\tilde k,\tilde J)-D(k_0,J)\big]\\
\times\langle(\tilde kj)\tilde J\|S_2\|(k_0j)J\rangle\,
\langle(\tilde k'j)\tilde J\|S_4\|(k_ij)J\rangle ,
\end{multline}
with the reduced matrix elements of the coupled scheme~\cite[\S7.1]{Edmonds}
\[
\begin{aligned}
\langle(\tilde kj)\tilde J\|S_2\|(kj)J\rangle&=(-1)^{\tilde k+j+J+1}\sqrt{(2J+1)(2\tilde J+1)}
\begin{Bmatrix}\tilde k&\tilde J&j\\J&k&1\end{Bmatrix}\langle(jj)\tilde k\|S_2\|(jj)k\rangle,\\
\langle(jj)\tilde k\|S_2\|(jj)k\rangle&=(-1)^{2j+\tilde k+1}\sqrt{(2k+1)(2\tilde k+1)}
\begin{Bmatrix}j&\tilde k&j\\k&j&1\end{Bmatrix}\sqrt{j(j+1)(2j+1)},
\end{aligned}
\]
and the same for $S_4$, which acts on the first leg of $(j_4j_5)k'$, with
$(-1)^{2j+k'+1}$ in place of $(-1)^{2j+\tilde k+1}$. Every $6j$ symbol here
has an entry $1$ and is elementary. The bracket in~\eqref{eq:ls-single} is
$O(j)$, so a component of size $j^3$ is a sum of at most three products,
with no cancellation between large terms. %

\emph{Selection rules and the outside block.} $S_2$ and $S_4$ are vector
operators in each coupling, so $\mathcal V$ changes $k$, $k'$ and $J$ by at most one
each, and $T_1$ reaches the sectors $O$ and the two edges, $J=0$ and $2j$
(integer $j$) or $\tfrac12$ and $2j+\tfrac12$. In a sector $J\in O$ the
states of $A$ outside the logical set are $k_1-1$, reached only from $i=1$,
and $k_3+1$, reached only from $i=3$, so the outside block is two maps of
rank one,
\begin{equation}\label{eq:ls-block}
Y_J=|k_1-1\rangle\langle1|\otimes r_1+|k_3+1\rangle\langle3|\otimes r_3,
\qquad r_1,r_3\in\operatorname{span}\{|k_0-1\rangle,|k_0+1\rangle\}.
\end{equation}
For it $t_2=t_1+2|r_1\cdot r_3|$ exactly, with $t_1=|r_1|^2+|r_3|^2$: a frame
sends the two states of $A$ to orthonormal $q_1,q_3\in A_1\otimes A_2^o$,
$\tr_{A_1}$ of the block is $x\otimes r_1+y\otimes r_3$ with
$x=\langle1|q_1\rangle$ and $y=\langle3|q_3\rangle$ of norm at most one, so
$t_2\le t_1+2|\langle x,y\rangle||r_1\cdot r_3|$, with equality for
$q_1=|1\rangle\otimes f$, $q_3=\pm|3\rangle\otimes f$. The maximum over frames
may be taken sector by sector, because the states of $\bar A$ in different
sectors are orthogonal. Finally, since
$P_{\tilde J}\mathcal V|i\rangle=\sum_{|J-\tilde J|\le1}P_{\tilde J}\mathcal VP_J|i\rangle$ and
$\|P_J|i\rangle\|^2=p_J$,
\begin{equation}\label{eq:ls-crude}
\|P_{\tilde J}T_1|i\rangle\|^2\le3\sum_{J\in O,\,|J-\tilde J|\le1}p_J\le C\,\frac{\tilde J+1}{j^2} .
\end{equation}

\emph{The bulk.} Put $\tilde J=xj$, $\cos\beta=x/2$ and
$u=\cos\theta=x^2/2-1$, so that $\theta=2\beta$ is the angle between
$j_{12}$ and $S_3$ and $p_{\tilde J}=\tfrac x2h\,(1+O_\delta(h))$, that is
$p_J\,dJ=du/2$. For $\sigma,\nu\in\{0,\pm1\}$ and $k=k_0+O(1)$,
\begin{equation}\label{eq:ls-s}
\frac{\langle(k+\sigma\;j)\tilde J\|S_2\|(k\,j)\,\tilde J-\nu\rangle}{j\sqrt{2\tilde J+1}}
=s_{\sigma\nu}(x)+O_\delta(h)\qquad\text{uniformly for }x\in[\delta,2-\delta],
\end{equation}
and the same for $S_4$ with $(-1)^\sigma s_{\sigma\nu}$, where
$s_{00}=\tfrac12\cos\beta$, $s_{0,\pm1}=\pm\sin\beta/(2\sqrt2)$,
$s_{\pm1,0}=\tfrac{\sqrt3}4\sin\beta$ and
$s_{\sigma\nu}=-\sigma\,\tfrac{\sqrt3}{4\sqrt2}\,(1+\sigma\nu\cos\beta)$ for
$\sigma,\nu=\pm1$. Indeed the square of each element in~\eqref{eq:ls-s} is a
rational function $R(x,h)$ without poles on $[\delta,2-\delta]\times[0,h_0]$,
with $R(x,0)=s_{\sigma\nu}^2$ (computed symbolically; e.g.\ $3(x+2)^2/128$
for $\sigma=\nu=1$), and $s_{\sigma\nu}$ does not vanish on $(0,2)$, so the
square root is analytic in $h$. The sign is $(-1)$ to a linear form in the
spins times the sign of a factor that does not vanish on the window, so it is
fixed on each class of parities of $j$ and $\tilde J$ and is read off once per
class. %
In~\eqref{eq:ls-single}
$D(k_0+\sigma,\tilde J)-D(k_0,\tilde J-\nu)=2j(x\nu-\sigma)+O(1)$, so that
\begin{equation}\label{eq:ls-bulk}
t_{\tilde J}[k_0+\sigma,k_i+\sigma',i]=\frac{4j^3}{\|\mathcal V\|}\sqrt{p_{\tilde J}}\,
\big[a_{\sigma\sigma'}(u)+O_\delta(h)\big],\qquad
a_{\sigma\sigma'}=\sum_\nu(x\nu-\sigma)\,s_{\sigma\nu}\,(-1)^{\sigma'}s_{\sigma'\nu},
\end{equation}
uniformly on the window and for every $i$, with
\[
a_{\pm\pm}=\mp\tfrac38\,u,\qquad
a_{\pm0}=\mp\tfrac{\sqrt3}8\sqrt{1-u^2},\qquad
a_{0\pm}=\pm\tfrac{\sqrt3}8\sqrt{1-u^2},\qquad
a_{\pm\mp}=a_{00}=0 .
\]
For instance
$a_{11}=\tfrac3{16}\sin^2\beta-\tfrac3{32}\big[(x-1)(1+\cos\beta)^2-(x+1)(1-\cos\beta)^2\big]=-\tfrac38u$,
and in $a_{1,-1}$ the term $\nu=0$ cancels the other two. These are the
amplitudes of the vector model quoted after the proposition; at this order
they do not depend on $i$, since $k_i-k_0=O(1)$. %

\emph{Items~1 and~2.} Each quantity of these items is
$\sum_{\tilde J}F(t_{\tilde J})$ with $F$ homogeneous of degree two and
locally Lipschitz: the squared norm of a class of components; the
complement-only part less its part proportional to $\mathbf 1_{A_1}$,
$I_{io}=\sum_{J\in O}\sum_{k\ne k_0}\big[\sum_{i,i'}t_J[k,k_{i'},i]^2-\tfrac1d\big(\sum_it_J[k,k_i,i]\big)^2\big]$;
the part within,
$I_{ii}=\sum_{J\in O}\big[\|\tfrac12(X_J+X_J^T)\|^2-\tfrac1d(\tr X_J)^2\big]$ with
$X_J[i',i]=t_J[k_0,k_{i'},i]$; $t_1=\sum_J\|Y_J\|^2$, with $Y_J$ the whole of
$t_J$ for $J\notin O$; and $|r_1\cdot r_3|$. The parts with $k=k_0$ and $k'$
outside the logical set are removed by a unitary on $A$, so
$\epsilon^2/e^2=(I_{io}+I_{ii})/d+\epsilon_{oo}^2$ and
$\mathfrak m/e^2=I_{ii}/d+\epsilon_{oo}^2$. On the window $x\in[\delta,2-\delta]$,
\eqref{eq:ls-bulk} makes the sum a Riemann sum of mesh $h$ for
$(4j^3/\|\mathcal V\|)^2\int_\delta^{2-\delta}\tfrac x2F(a(u))\,dx$, up to
$O_\delta(h)$; by~\eqref{eq:ls-crude} the sectors with $x<\delta$ or
$x>2-\delta$, the edges included, contribute at most $C(\delta+h)$. With
\eqref{eq:ls-norm}, $\sum_{\tilde J}F\to\int_{-1}^1F(a(u))\,du/2$. With
$\langle u^2\rangle=\tfrac13$:
\begin{itemize}[nosep]
\item each logical state has two correlated moves of mean square
$\tfrac9{64}\langle u^2\rangle=\tfrac3{64}$ and four moves of $k$ or $k'$
alone of mean square $\tfrac3{64}\langle1-u^2\rangle=\tfrac1{32}$: in all
$\tfrac3{32}+\tfrac1{16}+\tfrac1{16}=\tfrac7{32}$, in the shares $\tfrac37$,
$\tfrac27$, $\tfrac27$, with the opposite moves and $(0,0)$ tending to zero
(item~1);
\item four of the six correlated moves keep $k'$ in the logical set ($i=1$
up, $i=2$ both, $i=3$ down), so $I_{io}/d\to\tfrac13\cdot4\cdot\tfrac3{64}=\tfrac1{16}$;
the moves of $k$ alone, of weight $\tfrac1{16}$ per logical state, lie on the
diagonal $i'=i$ with the same amplitude for every $i$, so they tend to the
form $\mathbf 1_{A_1}\otimes y$, a change of $\chi$, and add nothing in the
limit;
\item $X_J$ tends to an antisymmetric matrix ($a_{0+}=-a_{0-}$, $a_{00}=0$),
so $I_{ii}\to0$;
\item in~\eqref{eq:ls-block}, in units of $4j^3\sqrt{p_J}/\|\mathcal V\|$ and in the
basis $|k_0-1\rangle,|k_0+1\rangle$, $r_1\to(\tfrac38u,0)$ and
$r_3\to(0,-\tfrac38u)$, so $t_1/d\to\tfrac13\cdot2\cdot\tfrac3{64}=\tfrac1{32}$
and $\sum_J|r_1\cdot r_3|\to0$; hence $\tau\to1$ and
$\epsilon_{oo}^2\to\tfrac29\cdot\tfrac3{32}=\tfrac1{48}$.
\end{itemize}
So $\epsilon^2/e^2\to\tfrac1{16}+\tfrac1{48}=\tfrac1{12}$ and
$\mathfrak m/\epsilon^2\to\tfrac14$ (item~2). %

\emph{Item~3.} Consider a block~\eqref{eq:ls-block}, with $w_1=|r_1|^2$,
$w_3=|r_3|^2$, $c=r_1\cdot r_3$ and $d=3$. Then
$\epsilon_J^2=\tfrac29(t_1-|c|)$, $a_J=\tfrac1{12}(t_1+3|c|)$, and
\begin{equation}\label{eq:ls-dE}
E_\Phi=t_1\,e_1(\lambda)+\Delta E(\lambda),\qquad
0\le\Delta E(\lambda)\le\frac{|c|^2}d\Big(\frac1{w_1}+\frac1{w_3}\Big)\le\frac{t_1}d ,
\end{equation}
with $e_1=\tfrac1d(\Delta_d-H_d+1)+\tfrac1d\log d$ the function of
statement~2 of Proposition~\ref{prop:multimap}. Indeed $\Phi(\rho)$ is the
$2\times2$ matrix $M$ with diagonal $p=w_1\rho_{11}$, $p'=w_3\rho_{33}$ and
off-diagonal entry $\gamma=\rho_{13}\bar c$; its diagonal part $\Delta$ is the
$\Phi$ of two maps with orthogonal records, whose $E_\Phi$ is $t_1e_1$ by
statement~2; and $M=\Delta$ at $\rho=\tfrac1d$. So
$\Delta E=\langle\tilde S(\Delta)-\tilde S(M)\rangle=\langle D(M\|\Delta)\rangle\ge0$.
The relative entropy is at most the Petz--R\'enyi divergence of order two
(applied to $M$ and $\Delta$ divided by their common trace), and
$\log x\le x-1$, so
$D(M\|\Delta)\le\tr(M^2\Delta^{-1})-\tr M=|\gamma|^2(1/p+1/p')\le|c|^2(\rho_{33}/w_1+\rho_{11}/w_3)$
by $|\rho_{13}|^2\le\rho_{11}\rho_{33}$; the average of $\rho_{ii}$ is
$\tfrac1d$, and $|c|^2\le w_1w_3$. %

Let $\kappa(y)$ be the coefficient of $f_2$ in the fit by $f_2$ alone of
a function $y$ of the spectrum, on the spectra of Appendix~\ref{app:numerics}; it is a
linear functional with $|\kappa(y)|\le C\sup_\lambda|y|$. The argument below uses
nothing else, so it holds as well with $\kappa(y)=y(\lambda)$ for one spectrum
$\lambda$ of full rank, which gives the response of the outside block
spectrum by spectrum. Since $E_\Phi$
is additive over sectors, whose images on $A$ are orthogonal,
$c_{oo}\epsilon_{oo}^2=\sum_J[\tfrac98\kappa_h\epsilon_J^2-a_J\kappa_g+\kappa(E_J)]$,
and with $t_1=\tfrac92\epsilon_J^2+|c|$ an occupied sector contributes
\begin{equation}\label{eq:ls-NJ}
c_s\,\epsilon_J^2+|c|\big(\kappa_{E_1}-\tfrac13\kappa_g\big)+\kappa(\Delta E_J),
\qquad c_s=\tfrac98\kappa_h-\tfrac38\kappa_g+\tfrac92\kappa_{E_1},
\end{equation}
with $\kappa_{E_1}=\kappa(e_1)$. By statement~2 of
Proposition~\ref{prop:multimap} ($\alpha=\tfrac38$ at $\tau=1$, and
$\epsilon^2=\tfrac29w$), $c_s$ is the coefficient of~\eqref{eq:rank1}. So
$(c_{oo}-c_s)\,\epsilon_{oo}^2$ is the sum over $J\in O$ of the last two terms
of~\eqref{eq:ls-NJ} plus the edge terms, and each part tends to zero.

(i)~$\sum_J|c_J|\to0$ by the Riemann sums. (ii)~On the window with
$|u|\ge\eta$, $w_1,w_3\ge\tfrac9{128}\eta^2\,16j^6p_J/\|\mathcal V\|^2$ for large $j$, while
$|c_J|=O_\delta(h)\,16j^6p_J/\|\mathcal V\|^2$, so $\Delta E_J=O_{\delta,\eta}(h^2)\,p_J$
by~\eqref{eq:ls-dE}; elsewhere $\Delta E_J\le t_{1,J}/d$, of total
$O(\eta+\delta+h)$. So $\sum_J|\kappa(\Delta E_J)|\to0$. (iii)~For an edge
every term is at most $C\,t_{1,e}$, $E_\Phi$ being homogeneous of degree one
and bounded on blocks of norm one and bounded size, and $t_{1,e}=O(1/j)$
(item~4). Since $\epsilon_{oo}^2\to\tfrac1{48}>0$, $c_{oo}\to c_s$, the three
terms tending to $\tfrac98\kappa_h$, $-\tfrac38\kappa_g$ (as $\tau\to1$) and
$\tfrac92\kappa_{E_1}$. Then
\[
\frac{b_2}{\mathfrak m}-c_s=\frac{(\tfrac98-c_s)\,I_{ii}/d+(c_{oo}-c_s)\,\epsilon_{oo}^2}{I_{ii}/d+\epsilon_{oo}^2}\to0,
\qquad
\frac{b_2}{\epsilon^2}\to c_s\,\frac{1/48}{1/12}=\frac{c_s}4 .
\]
On the twelve qutrit spectra $\kappa_h=1.16367$, $\kappa_g=0.67752$ and
$\kappa_{E_1}=0.05667$, so that $c_s=1.30913-0.25407+0.25500=1.31006$ and
$c_s/4=0.32752$. %
On a block $\mathbf 1_{A_1}\otimes y$, to which the edge block tends,
$\epsilon^2=0$, $a=t_1/d$ and $\Phi(\rho)=\rho\otimes\sigma$ with
$\tr\sigma=t_1/d$, so $E_\Phi=\tfrac{t_1}d\,g$ and the three terms
of~\eqref{eq:multimap} cancel: the edge adds to the second and third terms and
nothing to their sum.

\emph{Item~4.} The top edge $J=2j$ (integer $j$) is fed by $J=2j-1$ alone,
where $\theta=0$. Its block has two states of $\bar A$, $k_0$ and $k_0+1$, and
three of $A$, $k_i+1$. The three correlated up-moves
$t_{2j}[k_0+1,k_i+1,i]$ have squares
$\tfrac94j^6p_{2j-1}(1+O(h))/\|\mathcal V\|^2$, the value $|a_{++}|^2=\tfrac9{64}$ at
$u=1$, and the other nine components carry a fraction $O(1/j)$ of that weight.
Summing the squares of the exact components~\eqref{eq:ls-single},
\begin{equation}\label{eq:ls-We}
W_e(j)=\frac13\sum_i\|P_{2j}\mathcal V|i\rangle\|^2
=\frac{(6j^4+3j^3+6j^2+3j+2)\,Q(j)}{12\,(2j-1)(2j+1)(2j+3)^2(2j+5)},
\end{equation}
with $Q(j)=144j^6+612j^5+896j^4+489j^3-54j^2-103j-24$, so that $jW_e/(4j^3)^2=\tfrac9{64}-\tfrac{27}{256j}+O(j^{-2})$. For
half-integer $j=n+\tfrac12$ the edge $J=2j+\tfrac12$ is fed by
$J=2j-\tfrac12$ alone, and
\[
W_e=\frac{(n+1)\,Q_1(n)\,Q_2(n)}{6n\,(2n+3)(2n+5)^2(2n+7)(4n+3)^2},
\]
$Q_1=48n^5+140n^4+256n^3+355n^2+248n+45$,
$Q_2=72n^6+606n^5+1969n^4+3121n^3+2385n^2+626n-85$, with $jW_e/(4j^3)^2=\tfrac9{64}-\tfrac{15}{64j}+O(j^{-2})$. With
\eqref{eq:ls-norm}, $w_e=W_e/\|\mathcal V\|^2$ has $jw_e\to\tfrac9{64}$ on both
branches. %
The bottom edge is fed by the lowest sector of $O$, of weight $O(j^{-2})$. In
the frame that sends the state $k_i+1$ of $A$ to $\pm|i\rangle\otimes f$,
$\tr_{A_1}$ of the top block is the sum of the three leading components,
along $f\otimes|k_0+1\rangle$, and of components along $f\otimes|k_0\rangle$;
so $t_2\ge\big(\sum_i|t_{2j}[k_0+1,k_i+1,i]|\big)^2$ and, with $t_2\le d\,t_1$,
$\tau_e=t_2/t_1=3-O(1/j)$: the block tends to $\mathbf 1_{A_1}\otimes y$, a
change of the reference state into the new sector. Finally
\[
\tau-1=\frac{2\sum_{J\in O}|r_1\cdot r_3|_J+(\tau_e-1)\,t_{1,e}+(\tau_b-1)\,t_{1,b}}{t_1},
\]
with $b$ the bottom edge. The first term is non-negative,
$(\tau_e-1)\,t_{1,e}/d=2w_e\,(1+O(1/j))$, $|\tau_b-1|\,t_{1,b}=O(j^{-2})$ and
$t_1/d\to\tfrac1{32}$, so $\liminf j(\tau-1)\ge2\cdot\tfrac9{64}\cdot32=9$. %

\section{Proofs for Section~\ref{sec:dynamics}}\label{app:dyn}

\subsection{The JLMS defect as a Bregman divergence}\label{app:dynbregman}
\begin{proof}[Proof of Proposition~\ref{prop:jlmstbregman}]
(a) For positive operators $a$, $b$ of equal trace with the support of $a$ in
that of $b$, $S(a\|b)=-S(a)-\tr a\log b$ and
$\tfrac{d}{dt}S(b+t(a-b))|_{t=0}=-\tr(a-b)\log b$, so that
$S(a\|b)=S(b)-S(a)+\tfrac{d}{dt}S(b+t(a-b))|_{t=0}$: the relative entropy is the
Bregman divergence of minus the entropy. The maps $\rho\mapsto\rho_A$ and
$\rho\mapsto\rho_L$ are linear and preserve the trace, and $\rho\le c\,\sigma$
gives the condition on the supports; the difference of the two identities
is~\eqref{eq:jlmstbregman}. (b) The function
$\hat S(\tau)=\langle S_{PA}(U\tau U^\dagger)\rangle$ is invariant under
conjugation, so $\hat S(\tau)=S_{PA}(\tfrac1d)-R(\operatorname{spec}\tau)$, and
the average of~\eqref{eq:jlmstbregman} is the same expression for $-R$. The
differential of $\tau\mapsto R(\operatorname{spec}\tau)$ at $\sigma_0$ is
$\eta\mapsto\tr(G\eta)$ with $G$ Hermitian and invariant under every unitary
that commutes with $\sigma_0$; hence $G$ is a function of $\sigma_0$, with
eigenvalues $\partial_iR(s)$ by the diagonal directions. (c) By~(b) the
differential at $\rho_0$ is $\tr(G\,\cdot\,)$ with $G=\sum_i\partial_iR\,|i\rangle\langle i|$.
Differentiating the invariance along $e^{iK}$ with $K$ Hermitian gives, for
$\eta=i[K,\rho_0]$, the second derivative $-\tr\big(G\,i[K,\eta]\big)
=\sum_{i\ne j}(\partial_iR-\partial_jR)(\lambda_i-\lambda_j)|K_{ij}|^2$, and
$|\eta_{ij}|=|\lambda_i-\lambda_j|\,|K_{ij}|$; the diagonal directions give the
first sum, and the mixed terms vanish by the invariance under the diagonal
unitaries. Equal eigenvalues follow by continuity. The derivatives are those of any differentiable
extension of $R$ off the simplex; the three expressions do not depend on it.
\end{proof}

\begin{proof}[Proof of Corollary~\ref{cor:jlmstprofile}]
By~\eqref{eq:f12ent},
$f_2=\big(\log d-S\big)+h+\tfrac2dT-2$ with
$h=-\log d-\tfrac1d\sum_i\log\lambda_i$. The Bregman divergence is linear in
the function. That of $\log d-S$ is the relative entropy, that of $h$ is the
second term, and $T$ is homogeneous of degree one with
$\partial_iT=t_i$, since $\partial_x\Lambda=\varpi$, so that
$\sum_it_i(s)s_i=T(s)$.
\end{proof}

\subsection{Second order of the JLMS defect}
\begin{proposition}[second order]\label{prop:jlmstsecond}
\begin{enumerate}[label=(\alph*),nosep]
\item Let the skew lie inside the supports of the reference levels, with $X$,
$H$, $\mu_m$ as in Proposition~\ref{prop:capacity}, and let
$W(\rho)=\tfrac12\big[g_{\tilde\rho}(\delta,\delta)-g_\rho(\tr_{A_2}\delta,\tr_{A_2}\delta)\big]$
with $\tilde\rho=\rho\otimes\chi_{A_2}$ and
$\delta=X\tilde\rho+\tilde\rho X^\dagger$, the form of~\eqref{eq:variational}.
Then
\[
\Delta(\rho,\sigma)=W(\rho)-W(\sigma)-\frac{d}{dt}\,W\big(\sigma+t(\rho-\sigma)\big)\Big|_{t=0}+O(X^3).
\]
\item Let the skew go into sectors that the reference state does not occupy,
with $\Phi(\rho)$ the state of $A$ in those sectors and $\Psi(\rho)$ its image
on $A_1$ under the recovery. Then, up to terms of fourth order,
\[
\Delta(\rho,\sigma)=S\big(\Phi(\rho)\big\|\Phi(\sigma)\big)-\tr\Psi(\rho)\big(\log\rho-\log\sigma\big)
+\tr\Psi(\sigma)\,\Omega_\sigma(\rho-\sigma),
\]
with $S(P\|P')=\tr P(\log P-\log P')-\tr P+\tr P'$ and
$\Omega_\sigma(\eta)=\int_0^\infty(\sigma+u)^{-1}\eta\,(\sigma+u)^{-1}du$.
The two contributions add at this order.
\end{enumerate}
\end{proposition}
For a Hermitian skew that commutes with the reference state, with $\tilde g$
of~\eqref{eq:skewkernel}, $\eta=\rho-\sigma$ and
$\tilde g[x,x'|y]=\big(\tilde g(x,y)-\tilde g(x',y)\big)/(x-x')$, the form of
Proposition~\ref{prop:jlmstsecond}(a) is
\begin{equation}\label{eq:jlmstkernel}
\begin{aligned}
\Delta(\rho,\sigma)&=\tfrac12\sum_{m,n}\mu_n\,\mathcal K_{\rho,\sigma}\big(H^{mn}\big)+O(X^3),\\
\mathcal K_{\rho,\sigma}(B)&=k_\rho(B)-k_\sigma(B)-k'_\sigma(B;\eta),\\
k_\rho(B)&=\sum_{i,j}\tilde g(\lambda_i,\lambda_j)\,|B_{ij}|^2,\\
k'_\sigma(B;\eta)&=\mathrm{Re}\sum_{i,j,k}\overline{B_{ij}}\,\Big(\tilde g[s_i,s_k|s_j]\,\eta_{ik}B_{kj}+\tilde g[s_j,s_k|s_i]\,B_{ik}\eta_{kj}\Big),
\end{aligned}
\end{equation}
the first sum in the eigenbasis of $\rho$ and the second in that of $\sigma$.

\begin{proof}[Proof of Proposition~\ref{prop:jlmstsecond} and of~\eqref{eq:jlmstkernel}]
By~\eqref{eq:jlmstbregman} the terms of the proto-area that are affine in the
state drop out and the term of each order in the skew contributes its own
Bregman divergence. In~(a) the proto-area is real-analytic in the skew and the
state together, for states of full rank, so the remainder of its second-order
form is of third order together with its derivative along the state; that form
is $-W$ up to affine terms, by Proposition~\ref{prop:levels} and the remark
after it. The kernel of~\eqref{eq:jlmstkernel} is the derivative of
$\tilde g(\mathsf L_\sigma,\mathsf R_\sigma)$, a function of the commuting left
and right multiplications by $\sigma$, along $\eta$. In~(b) the second-order
form~\eqref{eq:multimappa} is, up to affine terms,
$-\tr\Phi\log\Phi+\tr\Psi(\rho)\log\rho$; the first term is kept exactly and
the rest is analytic, the Bregman divergence of $\tr\Phi\log\Phi$ composed with
a linear map is the relative entropy of the images, and the derivative of
$\log$ at $\sigma$ is $\Omega_\sigma$.
\end{proof}
\noindent On the synthetic codes and the link-cut qutrit, at single logical
bases, the form of~(a) agrees with the JLMS defect to $0.8\%$ to $1.6\%$ at
$\epsilon^2$ near $10^{-3}$ and to $0.1\%$ to $0.2\%$ at $\epsilon^2=10^{-4}$,
\eqref{eq:jlmstkernel} agrees with it to about $10^{-4}$, the accuracy of the
derivative taken numerically, and the form of~(b) differs from it by $6$ to
$15$ times $\epsilon^2$, a multiple that is constant to three digits along each
family of codes, numerically.

\subsection{The singular part of the response}\label{app:dynsingular}
\begin{proof}[Proof of Proposition~\ref{prop:jlmstsingular}]
After the average the second-order form of the response is a sum over pairs
of levels $m$, $n$ and of eigenvalues $i\ne j$ of
$\tfrac12L(p,p')\big\langle|H^{mn}_{ij}(p+p')-\Xi^{mn}_{ij}(p-p')|^2\big\rangle$
with $p=\lambda_i\mu_m$, $p'=\lambda_j\mu_n$ and $\Xi$ the anti-Hermitian part
of $X$, and the average $\langle\overline{A_{ij}}B_{ij}\rangle
=[d\,\tr A^\dagger B-\overline{\tr A}\,\tr B]/(d(d^2-1))$ does not depend on
$i\ne j$. Each term is $a\log\lambda_k+b$ with $a$, $b$ analytic at
$\lambda_k=0$. For $i=k$ the coefficient of $-\log\lambda_k$ is
$\tfrac12\lambda_j\mu_n\langle|X^{mn}_{kj}|^2\rangle$ and for $j=k$ it is
$\tfrac12\lambda_i\mu_m\langle|X^{nm}_{ki}|^2\rangle$, since
$H^{mn}-\Xi^{mn}=(X^{nm})^\dagger$. In this frame the blocks have zero trace
and the terms on $A_1$ vanish, and $\sum_{m,n}\mu_n\|X^{mn}\|^2=d\,\epsilon^2$,
so the sum is $\tfrac{d}{d^2-1}\epsilon^2(1-\lambda_k)(-\log\lambda_k)$.
The limits follow from~\eqref{eq:jlmstavg} and~\eqref{eq:jlmstfisher}.
\end{proof}

\subsection{Direct sums of single maps}
In the setting of Proposition~\ref{prop:jlmstdirect} minus the Hessian of the
proto-area at the flat state and the expansion of the response in the skew
are as follows.
\begin{proposition}[the flat state and the fourth order]\label{prop:jlmstdirectfourth}
\begin{enumerate}[label=(\alph*),nosep]
\setcounter{enumi}{3}
\item At the flat state, for a direction $\delta=\tfrac12\beta\!\cdot\!\sigma$,
\begin{equation}\label{eq:jlmstflat}
F(\tfrac12;\delta)=\beta^{T}\big(\Lambda_{\rm tot}\,\mathbf 1+2P_\omega-\mathsf A^2\big)\beta ,
\end{equation}
whose second-order form is $\tfrac43\,\beta^{T}(e\,\mathbf 1-P)\,\beta$ and whose
average over the directions of $\beta$ is
$\tfrac43\big[\tfrac23e-e^2-\tr P^2+\sum_n\mu_nw(x_n)\big]|\beta|^2$.
\item The expansion in the skew has no odd orders. With
$\zeta=\sum_n\mu_nx_n^4/e^2$ and $\vartheta=\tr P^2/e^2$,
\begin{equation}\label{eq:jlmstfourth}
R(\lambda)=\tfrac43\,\epsilon^2f_2+\epsilon^4\Big[\tfrac4{15}\,\zeta\,(f_1-f_2)-\tfrac2{15}(3\vartheta-1)\,f_1
-\tfrac1{15}(3+\vartheta)\big(\tr\rho^{-1}-4\big)-\tfrac13f_2\Big]+O(\epsilon^6),
\end{equation}
and the term of fourth order of $\langle\Delta\rangle(\rho_0,\sigma_0)$ is
$\epsilon^4$ times
\begin{equation}\label{eq:jlmstfourthdefect}
-\tfrac4{15}\,\zeta\Big[T(\lambda)-\sum_it_i(s)p_i\Big]-\tfrac2{15}(3\vartheta-1)\,B_{f_1}
-\tfrac1{15}(3+\vartheta)\Big[\tr\rho_0^{-1}-2\tr\sigma_0^{-1}+\sum_i\frac{p_i}{s_i^2}\Big]-\tfrac13B_{f_2},
\end{equation}
with $B_{f_1}$ the first two terms of~\eqref{eq:jlmstprofile}. The part of the
expansion that comes from $A$ is $\sum_n\mu_nw(x_n)\,(f_1-f_2)$; it converges
for every $x_n\le1$, and what the fourth order leaves of it lies between $0$
and $\tfrac1{15}\sum_n\mu_nx_n^6\,(f_1-f_2)$. The part that comes from $A_1$ is
the expansion of the first two terms of~\eqref{eq:jlmstexact}, which converges
for $e<\lambda_{\min}$.
\end{enumerate}
\end{proposition}
\begin{proof}[Proof of Propositions~\ref{prop:jlmstdirect} and~\ref{prop:jlmstdirectfourth}]
(a) For a unitary $Q$ on $A$ that preserves the sectors, the squared overlap
of the recovered code with the nearest code $\mathbf 1\otimes\chi$ is
$\sum_n\|\tfrac12\tr_{A_1}(QG_n)\|^2$, the squared norms of vectors of $A_2$,
and $\|\tfrac12\tr_{A_1}(QG_n)\|=\max_a\tfrac12|\tr(B_aQG_n)|\le\tfrac12\tr M_n$,
the maximum being over unit vectors $a$ of $A_2$ and
$B_a=(\mathbf 1\otimes\langle a|)Q$ a contraction; the stated frame attains
every bound at once, since the ranges are orthogonal. Then
$\chi\propto\sum_n\sqrt{\mu_n}\,|v_n\rangle|a_n\rangle$, the rest of $M_n$ is
the skew, and $\sum_nM_n^2=\mathbf 1$ with $(\hat n\!\cdot\!\sigma)^2=\mathbf 1$
gives the two conditions and $1-e$ for the squared overlap. (b) The ranges
are orthogonal, the entropy and the relative entropy are additive over a
direct sum, and
$(\hat n\!\cdot\!\sigma)(\hat u\!\cdot\!\sigma)(\hat n\!\cdot\!\sigma)=2(\hat n\!\cdot\!\hat u)\,\hat n\!\cdot\!\sigma-\hat u\!\cdot\!\sigma$,
so $\mathcal N$ is unital and acts on the Bloch vector as
$(1-e)\mathbf 1+2P-e\mathbf 1$~\cite{KingRuskai}. (c) For
$\rho=\tfrac12(1+r\,\hat u\!\cdot\!\sigma)$ the matrix $M_n\rho M_n$ has trace
$\mu_n(1+x_n^2+2x_nr\,c)$, with $c=\hat n_n\!\cdot\!\hat u$, and determinant
$\mu_n^2(1-x_n^2)^2(1-r^2)/4$, and under the Haar measure $c$ is uniform on
$[-1,1]$. The integral of the entropy over the trace at fixed determinant is
that of Proposition~\ref{prop:multimap}, statement~3, and for $2\times2$
positive $G$ and $\rho$ with eigenvalues $e_{1,2}$ and $\lambda_{1,2}$ it is
\begin{equation}\label{eq:jlmstsym}
\big\langle\tilde S\big(G^{1/2}U\rho U^\dagger G^{1/2}\big)\big\rangle
=\tfrac14\,s_es_\lambda-\tfrac12\,s_e\,\mathcal U(\lambda)-\tfrac12\,s_\lambda\,\mathcal U(e)+\Lambda(e_1,e_2)\,\Lambda(\lambda_1,\lambda_2),
\end{equation}
with $s$ the sum of the two eigenvalues and
$\mathcal U(a,b)=(a^2\log a-b^2\log b)/(a-b)$. Summed over the levels with
$\sum_ns_{e_n}=2$, and with
$\mathcal U(\lambda)-\mathcal U(\tfrac12,\tfrac12)=\log2-H(r)-\tfrac12(2-T(\lambda))$
and $\Lambda(\lambda_1,\lambda_2)=\tfrac12(T-1)$, the side of $A$ contributes
$\log2-H(r)-\tfrac12(1-\Lambda_{\rm tot})(2-T)$ to the response, and the side of
$A_1$ contributes $\langle H(r|\mathsf A\hat u|)\rangle-\log2$.
Equation~\eqref{eq:jlmstexactdefect} is~\eqref{eq:jlmstavg} for this $R$,
since the Bregman divergence of minus the entropy is the relative entropy.
(d) To second order in the Bloch vector $b$ of $\rho$ the entropy of
$(1+x\,\hat n\!\cdot\!\sigma)\rho(1+x\,\hat n\!\cdot\!\sigma)$ is an affine
function less
$\big[\tfrac12(1+x^2)-\omega(x)\big]|b|^2+\omega(x)(\hat n\!\cdot\!b)^2$, and
$H(|\mathsf Ab|)=\log2-\tfrac12|\mathsf Ab|^2$. (e) All of~\eqref{eq:jlmstexact}
depends on the $x_n$ through their squares. The series of $w$
is~\eqref{eq:jlmstw}, whose coefficients are positive and sum to $\tfrac13$.
With $\eta_k=e-p_k$ for the eigenvalues $p_k$ of $P$,
$|\mathsf A\hat u|^2=1-4\sum_k\eta_k(1-\eta_k)\hat u_k^2$, and
$\langle\hat u_k^2\rangle=\tfrac13$, $\langle\hat u_k^4\rangle=\tfrac15$,
$\langle\hat u_k^2\hat u_l^2\rangle=\tfrac1{15}$ give the terms in $f_1=r\,\mathrm{artanh}\,r$
and in $r^2/(1-r^2)=\tfrac14\tr\rho^{-1}-1$; the last term is the difference
between $e=\epsilon^2-\tfrac14\epsilon^4$ and $\epsilon^2$. The series of
$H(rq)$ about $q=1$ converges when $r(1-q)<1-r$, and $1-|\mathsf A\hat u|\le2e$.
\end{proof}
\noindent At the flat state the relative correction of fourth order is
$\big(\tfrac25\zeta-\tfrac32\vartheta-\tfrac74\big)\epsilon^2$. On the colour
cut at $N=4$ to $8$, \eqref{eq:jlmstflat} agrees with minus the Hessian of
\S\ref{sec:jlmshessian} to $10^{-11}$, and the coefficients of the relative
deviation of the profile from $\tfrac43\epsilon^2B_{f_2}$ measured along the
family in which the skew is scaled to zero agree
with~\eqref{eq:jlmstfourthdefect} to $4\times10^{-4}$ of the largest,
numerically.

\subsection{The odd term of the ring}\label{app:jlmstodd}
\begin{proof}[Proof of Proposition~\ref{prop:jlmstodd}]
Throughout $\rho=U\,\mathrm{diag}(\lambda)\,U^\dagger$ has full rank, $s$ is
small, $L=L(\lambda_1,\lambda_2)$, the average is over $U$, and $\doteq$ means
equality up to terms that are affine in $\rho$ before the average, which do
not enter the response, and up to $O(s^4)$.

\emph{The family and the blocks.} Since the $|b\rangle$ are orthogonal to the
$|v_m\rangle$, $(\mathbf 1\otimes\chi)^\dagger K=\sum_m\sqrt{\mu_m}\,h_m$, which
is Hermitian. If $(\mathbf 1\otimes\chi+K)^\dagger(\mathbf 1\otimes\chi+K)=c\,\mathbf 1$,
the trace gives $c=1+e$ and then $2\sum_m\sqrt{\mu_m}\,h_m=-G_0$, so that
$\sum_m\mu_mx_m=0$ and
$(\mathbf 1\otimes\chi+sK)^\dagger(\mathbf 1\otimes\chi+sK)=g(s)$: $T(s)$ is an
isometry. Put $M_m=(\sqrt{\mu_m}+sh_m)\,g^{-1/2}$ and
$\rho_g=g^{-1/2}\rho\,g^{-1/2}$. The state of $A$ lies on $A_1$ times the span
of the $|u_m\rangle$ and is $D+s^2\mathcal G$, with
$D=\bigoplus_mM_m\rho M_m^\dagger$ and
$\mathcal G_{mm'}=\sum_bW_{m,b}\,\rho_g\,W_{m',b}^\dagger$, the operator
$\mathcal G$ of the remark after Proposition~\ref{prop:fourth}; the state of
$A_1$ is $\Lambda_s(\rho)=\sum_m\big(M_m\rho M_m^\dagger+s^2\mathcal G_{mm}\big)$,
and $\sum_mM_m^\dagger M_m=\mathbf 1-s^2N$ with
$N=g^{-1/2}\sum_{m,b}W_{m,b}^\dagger W_{m,b}\,g^{-1/2}$. For a qubit the
anticommutator of two traceless Hermitian matrices is a multiple of
$\mathbf 1$, and $g^{-1/2}=\mathbf 1+\tfrac12sG_0+s^2(\tfrac38G_0^2-\tfrac12G_0-\tfrac12e)+O(s^3)$, so
\begin{equation}\label{eq:jlmstoddn}
\begin{gathered}
M_m=\sqrt{\mu_m}\,\big(\mathbf 1+sx_m+O(s^2)\big),\\
M_m^\dagger M_m=\mu_mq_m(\mathbf 1+n_m),\qquad n_m=2sx_m-s^2G_0+O(s^3),
\end{gathered}
\end{equation}
with $q_m=1+O(s^2)$ a number and $n_m$ Hermitian and traceless. Hence
$\sum_m\mu_mq_m=1-s^2t$ with $t=\tfrac12\tr N$, and, by $\sum_m\mu_mx_m=0$,
$\sum_m\mu_mq_m\tr n_m^2=4s^2X_2+O(s^4)$ with $X_2=\sum_m\mu_m\tr x_m^2$.

\emph{The expansion.} $D$ is positive definite and block-diagonal, so
$S(D+s^2\mathcal G)=S(D)-s^2\sum_m\tr\mathcal G_{mm}\big(\log(M_m\rho M_m^\dagger)+1\big)+O(s^4)$.
By~\eqref{eq:jlmstoddn} and the derivative of the logarithm,
$\log(M_m\rho M_m^\dagger)=\log\mu_m+\log\rho+s\,\Omega_\rho(\{x_m,\rho\})+O(s^2)$,
with $\Omega_\rho$ of Proposition~\ref{prop:jlmstsecond}, whose entries in
the eigenbasis of $\rho$ are $L(\lambda_i,\lambda_j)$ times those of its
argument. With $\mathcal W_m(\rho)=\sum_bW_{m,b}\rho W_{m,b}^\dagger$, the
value of $\mathcal G_{mm}$ at $s=0$,
\begin{equation}\label{eq:jlmstoddA}
S(\rho_A)\doteq\sum_mS\big(M_m\rho M_m^\dagger\big)-s^2\sum_m\tr\mathcal G_{mm}\log\rho
-s^3\sum_m\sum_{i,j}L(\lambda_i,\lambda_j)(\lambda_i+\lambda_j)\,(x_m)_{ij}\,\mathcal W_m(\rho)_{ji} .
\end{equation}
The last term is the term of third order of the remark after
Proposition~\ref{prop:fourth}, with $\delta_1=\bigoplus_m\mu_m\{x_m,\rho\}$. On
the side of $A_1$ the map $\Lambda_s$ preserves the trace and
$\Lambda_s(\rho)-\rho=O(s^2)$, since its first order is
$\sum_m\mu_m\{x_m,\rho\}=0$, so that
$S(\rho_{A_1})=S(\rho)-\tr\big(\Lambda_s(\rho)-\rho\big)\log\rho+O(s^4)$.

\emph{Three averages for a qubit.} (i) For a map
$\Theta(\rho)=\sum_kA_k\rho A_k^\dagger$ the average of
$U^\dagger\Theta(U\cdot U^\dagger)U$ is $a\,\rho+b\,\tr\rho$ with
$a=\tfrac16\big(2\sum_k|\tr A_k|^2-\tr\sum_kA_k^\dagger A_k\big)$ and
$a+2b=\tfrac12\tr\sum_kA_k^\dagger A_k$, so that
$\langle\tr\Theta(\rho)\log\rho\rangle=-a\,S(\lambda)+b\log(\lambda_1\lambda_2)$.
(ii) For $n$ Hermitian, traceless and small,
\[
\big\langle S\big(\rho^{1/2}(\mathbf 1+n)\rho^{1/2}\big)\big\rangle=S(\lambda)+e_2(\lambda)\,\tr n^2+O(n^4),\qquad
e_2\doteq-\tfrac16S(\lambda)-\tfrac1{12}\log(\lambda_1\lambda_2)-\tfrac1{12}L .
\]
The left side is analytic in $n$ and invariant under $n\mapsto VnV^\dagger$
for unitary $V$, and $-n$ is of this form, so it is even in $n$. For the
second order, $\rho^{1/2}(\mathbf 1+n)\rho^{1/2}$ has the spectrum of
$\rho+\delta_1+\delta_2+O(n^3)$ with $\delta_1=\tfrac12\{n,\rho\}$ and
$\delta_2=\tfrac14n\rho n-\tfrac18(\tr n^2)\rho$; the entropy is
$S(\rho)-\tr\delta_2(\log\rho+1)-\tfrac12\sum_{i,j}L(\lambda_i,\lambda_j)|\delta_{1,ij}|^2$
to this order, as in~\eqref{eq:levels}, and
$\langle|n_{11}|^2\rangle=\langle|n_{22}|^2\rangle=\tfrac16\tr n^2$,
$\langle|n_{12}|^2\rangle=\tfrac13\tr n^2$. (iii) For $x$ Hermitian and
traceless and $\mathcal W$ linear with $\Omega=\mathcal W(\mathbf 1)$,
\[
\Big\langle\sum_{i,j}L(\lambda_i,\lambda_j)(\lambda_i+\lambda_j)\,x_{ij}\,\mathcal W(\rho)_{ji}\Big\rangle=\tfrac13(1+L)\tr(x\,\Omega) .
\]
Indeed with $\rho=\tfrac12(\mathbf 1+r\,\hat\nu\cdot\sigma)$ the sum is
$2\sum_ix_{ii}\mathcal W(\rho)_{ii}+2L\,\mathrm{Re}\big(x_{12}\mathcal W(\rho)_{21}\big)$,
and $\mathcal W(\rho)=\tfrac12\Omega+\tfrac r2\mathcal W(\hat\nu\cdot\sigma)$; the
terms with $\mathcal W(\hat\nu\cdot\sigma)$ are of odd degree in the direction
$\hat\nu$ and average to zero, and each of the two terms with $\Omega$
averages to $\tfrac13\tr(x\,\Omega)$, by
$\langle\hat\nu_a\hat\nu_b\rangle=\tfrac13\delta_{ab}$.

\emph{Assembly.} $M_m\rho M_m^\dagger$ has the nonzero spectrum of
$\mu_mq_m\,\rho^{1/2}(\mathbf 1+n_m)\rho^{1/2}$, so by~(ii)
and~\eqref{eq:jlmstoddn}
$\langle\sum_mS(M_m\rho M_m^\dagger)\rangle\doteq(1-s^2t)\,S+4s^2X_2\,e_2$.
By~(i) for the map with the operators $W_{m,b}\,g^{-1/2}$, with
coefficients $a_W$, $b_W$ and $a_W+2b_W=t$,
$\langle\sum_m\tr\mathcal G_{mm}\log\rho\rangle=-a_WS+b_W\log(\lambda_1\lambda_2)$.
By~(i) for $\Lambda_s$, whose average is $(1-\theta)\rho+\tfrac\theta2\tr\rho$
with $3\theta=4-\sum_m|\tr M_m|^2-s^2\tau$ and
$\tau=\sum_{m,b}|\tr(W_{m,b}\,g^{-1/2})|^2$,
$\langle S(\rho_{A_1})\rangle\doteq S-\theta\,\big(S+\tfrac12\log(\lambda_1\lambda_2)\big)$.
With~(iii) in~\eqref{eq:jlmstoddA}, and $X_\Omega=\sum_m\tr(x_m\Omega_m)$,
\begin{gather*}
-\langle S_{PA}(\lambda)\rangle\doteq\tfrac13\big(s^2X_2+s^3X_\Omega\big)\,L
+2c\,\big(S+\tfrac12\log(\lambda_1\lambda_2)\big),\\
6c=\sum_m|\tr M_m|^2-4+4s^2t+2s^2X_2 ,
\end{gather*}
where $a_W=\tfrac13(\tau-t)$ and $t-a_W=2b_W$ were used. Now $c=O(s^4)$: by~\eqref{eq:jlmstoddn}
the unitary factor of $M_m$ is $\mathbf 1+O(s^2)$, so
$|\tr M_m|^2=\big(\tr(M_m^\dagger M_m)^{1/2}\big)^2+O(s^4)$, which is
$\mu_mq_m\big(4-\tfrac12\tr n_m^2\big)+O(s^4)$, and the sum over $m$ is
$4-4s^2t-2s^2X_2+O(s^4)$. For a qubit $f_2=\tfrac12L-1$, since
$-S-\tfrac12\log(\lambda_1\lambda_2)=\tfrac12(\lambda_1-\lambda_2)^2L$ and
$\lambda_1\lambda_2=\tfrac14\big(1-(\lambda_1-\lambda_2)^2\big)$; both sides
of~\eqref{eq:jlmstodd} vanish at $\lambda=\tfrac12$, which fixes the constant.
For $\rho$ of full rank and $s$ small all the operators above are positive
definite on supports that do not depend on $s$, so $S_{PA}$ is analytic in
$s$ and $\rho$ together; the remainder of~\eqref{eq:jlmstodd} is then $s^4$
times an analytic function, which gives the statement on its derivatives.
This is~(a), and~(b) follows from it by
Proposition~\ref{prop:jlmstbregman}~(b) and~(c) and
Corollary~\ref{cor:jlmstprofile}.

\emph{The skew.} The nearest exact code of $T(s)$ has the reference state
$\chi_u(s)/\|\chi_u(s)\|$, $\chi_u(s)=\tfrac12\tr_{\rm log}T(s)$, and
$\epsilon^2(s)=2\big(1-\|\chi_u(s)\|\big)$. Since $h_m$ and $W_{m,b}$ are
traceless, $\tr(h_mg^{-1/2})$ and $\tr(W_{m,b}g^{-1/2})$ are $O(s)$, and
\[
\|\chi_u(s)\|^2=\tfrac14\big(\tr g^{-1/2}\big)^2-\tfrac14s\,\tr g^{-1/2}\,\tr\big(G_0g^{-1/2}\big)+O(s^4) .
\]
With the eigenvalues $1+s^2e\mp s(1-s)\gamma$ of $g$, $\gamma^2=\tfrac12\tr G_0^2$,
this is $1-s^2(e-\tfrac14\gamma^2)-s^3\gamma^2+O(s^4)$, which gives~(c).
\end{proof}

\subsection{Evolution and the flow of the area}\label{app:dynflow}
\begin{proof}[Proof of Proposition~\ref{prop:evolveflow}]
(a) $[G,P]=0$, so $e^{-iGt}$ commutes with $1-P$ and $\ell$ is its value at $t=0$.
Expand $e^{i\theta\hA}\rho\,e^{-i\theta\hA}$ to second order and use
$(1-P)\rho=\rho(1-P)=0$: the terms of order zero and one have zero trace against
$1-P$, and the term of order two gives $\theta^2\tr(\rho\hA(1-P)\hA)$. Since
$G\rho=\rho G=0$, $\rho[G,\hA]^\dagger=\rho\hA G$ and $[G,\hA]\rho=G\hA\rho$, and
$G(G^+)^2G=1-P$, $GG^+G=G$ give the second forms of $\dfc^2$ and $\gamma$.
(b) At first order $\langle\hA\rangle_t$ gains
$i\theta\tr\big(\rho\,[\hA(t),\hA]\big)$, with $\hA(t)=e^{iGt}\hA e^{-iGt}$; since
$\rho\,e^{\pm iGt}=\rho$ this is $i\theta\tr\big(\rho\hA(e^{-iGt}-e^{iGt})\hA\big)
=2\theta\tr(\rho\hA\sin(Gt)\hA)$, and $\sin(Gt)$ vanishes on $\cC$.
(c) By~\eqref{eq:evolverate} the slope is
$i\tr\big(\rho\,e^{-i\theta\hA}[G,\hA]e^{i\theta\hA}\big)$; its first-order term is
$\theta\tr(\rho[\hA,[G,\hA]])=2\theta\tr(\rho\hA G\hA)$, and its second-order term is
$3\theta^2\operatorname{Im}\tr(\rho\hA^2G\hA)$.
\end{proof}

\begin{proof}[Proof of Proposition~\ref{prop:agenflow}]
(a) On $\cH^G$ the flux is the same on the two sides, so
$\Pi_\alpha=\Pi^A_\alpha\otimes\mathbf 1=\mathbf 1\otimes\Pi^{\bar A}_\alpha$.
(b) By~(a) the flow is a unitary on $\bar A$, which does not change the state
of $RA$, and a unitary on $A$, which does not change the state of $R\bar A$;
the quantities listed are functions of these two states for the logical
states purified by $R$, and the recovery of $V_\theta$ is that of $V$, since
the reference state of a frame changes by the phases $e^{i\theta a_\alpha}$ on
its sectors. (c) The first statement is immediate, and the operators of a
side that act within $\cH^G$ and preserve the sectors commute with the
$\Pi_\alpha$. Expanding to second order,
$\tfrac1d\tr(PU_\theta PU_\theta^\dagger)=1-\tfrac{\theta^2}d\big[\tr(P\hA^2)-\tr(P\hA P\hA)\big]$,
and the term of third order vanishes because the trace is even in $\theta$. (d) $\hA$ and $h$
commute.
\end{proof}

\begin{proof}[Proof of Proposition~\ref{prop:agentwist}]
(a) Proposition~\ref{prop:agenflow}(c) gives the phases and the commutator
$\sum_J(a_{J+1}-a_J)(T_J-T_J^\dagger)$; for $a=J(J+1)$ this is
$4i\,\mathcal V$ with $a_{J+1}-a_J=2(J+1)$, so
$T_J-T_J^\dagger=2i\,\mathcal V_J/(J+1)$. (b) The exchange of two spins $j$
multiplies their state of total spin $J$ by $(-1)^{2j-J}$.
\end{proof}

\begin{proof}[Proof of~\eqref{eq:evolveslope}]
Write $G=\sum_\omega G_\omega$ by the change of the area,
with
$G_\omega=\sum_{a_\beta-a_\alpha=\omega}\Pi_\beta G\,\Pi_\alpha$, so that
$e^{-i\theta\hA}G_\omega e^{i\theta\hA}=e^{-i\theta\omega}G_\omega$ and
$[G_\omega,\hA]=-\omega G_\omega$. At level two the area differences are $0$,
$\pm\Delta_N$ and $\pm2\Delta_N$, but $G_{\pm2\Delta_N}=0$ identically. Each term of
$G=\sum_fD_f^\dagger D_f$ annihilates a quantum $X$ next to a quantum $Z$ or $Y$
and creates one in its place, and it keeps the colour index of $X$ that is not
contracted with that neighbour. A term therefore changes the symmetry of at most
one of the two pairs of colour indices, and no term joins $SS$ with $AA$, or $SA$
with $AS$. The slope is therefore
$2\Delta_N\operatorname{Im}\big(e^{-i\theta\Delta_N}\tr(\rho G_{\Delta_N})\big)$; it vanishes at
$\theta=0$, where $\rho$ is stationary, so $\tr(\rho G_{\Delta_N})$ is real, and
comparison with Proposition~\ref{prop:evolveflow}(c) gives~\eqref{eq:evolveslope}.
\end{proof}

\subsection{Displacement, ties and extremal cuts}\label{app:dynqes}
\begin{proof}[Proof of Proposition~\ref{prop:qesdiscrete}]
(a) Each $\Sgen(x;\cdot)$ is the sum of a linear function and of an entropy on a
subalgebra, hence concave, and a minimum of concave functions is concave; the
functions are continuous and $X$ is finite, so strict inequalities persist on an
open set. (b) Complete the square: $ck a+\tfrac12\kappa a^2k^2
=\tfrac12\kappa a^2(k+c/\kappa a)^2-c^2/2\kappa$.
\end{proof}

\begin{proof}[Proof of Proposition~\ref{prop:emin}]
$\min(0,y)=\tfrac12(y-|y|)$, so $m(u)=\tfrac12(u-\mathbb E|u+\xi|)$,
which is concave; $\big||u+\xi|-|u|\big|\le|\xi|$ gives the lower bound and
Jensen's inequality the upper one; $\tfrac{d}{du}\mathbb E|u+\xi|
=1-2\,\mathbb P(\xi<-u)$. For~\eqref{eq:tracefn},
$\min(K_1,K_2)=K_2-(K_2-K_1)_+$ and $K_2-K_1=-\log\lambda_i-\eta$.
\end{proof}

\begin{proof}[Proof of Proposition~\ref{prop:hessians}]
(a) $\tilde g(x,y)=(x-y)^2/\big(3\cdot\tfrac12(x+y)\big)+O\big((x-y)^4\big)$, and in
the eigenbasis of $D$ the sum $\sum_{i,j}(D_i-D_j)^2|H_{ij}|^2$ is $\|[D,H]\|^2$.
The blocks are closed under the adjoint, so their commutant is a unital
$*$-subalgebra of the $d\times d$ matrices, proper if a block is not scalar,
and such a subalgebra has dimension at most $(d-1)^2+1$. (b) The minimum of
$c\cdot y+\tfrac12y^T\kappa y$ over $y\in\R^k$. (c) For Hermitian $B$, $B'$ of zero
trace the average of $\tr(UBU^\dagger B')^2$ over the unitary group is
$\tr B^2\,\tr B'^2/(d^2-1)$, and the cross term averages to zero.
\end{proof}

\begin{proof}[Proof of Lemma~\ref{lem:extpaths}]
Across the cut $k$ a path state is a prefix vector, which depends only on the
values at the links $m<k$, times the invariant of $J_k\otimes J_k$, times a suffix
vector, which depends only on the values at the links $m>k$; distinct values
give orthogonal vectors. Hence the state of the legs $1,\dots,k$ is
$\omega_{<k}\otimes\mathbf 1/(2J_k+1)$ if $k\notin M$, and
$\bigoplus_{J\in V_k}\big(\langle J|\omega_{<k+1}|J\rangle\big)\otimes\mathbf 1/(2J+1)$
if $k\in M$, with the matrix element taken in the factor $k$.
\end{proof}

\begin{proof}[Proof of Proposition~\ref{prop:extsixleg}]
In the order $1,2,3,6,4,5$ the spins at the five cuts are $j$, $k_0$, $J$,
$j_{45}$ and $j_5$, so up to signs that depend on the labels and drop out of the
entropies the code is spanned by the path states $(j,k_0,J,k_i,j)$ with the
label at the third link in the fixed state $\sum_J\sqrt{p_J}|J\rangle$ and the
logical label at the fourth; the set of $J$ is the one for which every
combination occurs. Lemma~\ref{lem:extpaths} gives~\eqref{eq:extsixleg}, and
$\sum_J p_J\log\big((2J+1)/p_J\big)=\log\sum_J(2J+1)$ because $p_J\propto2J+1$.
\end{proof}

\begin{proof}[Proof of Proposition~\ref{prop:extring}]
The translation maps the region and its operators to those of the translated
window and leaves the state invariant. For the second statement, the area is
$\sum_v\hA_v$ over the boundary nodes, with $\hA_v$ a function of the Casimir
operators of the group at $v$ acting on the arrows of the region at $v$. For
$3\le w\le k-5$ the boundary nodes are $i,i+1$ and $i+w-1,i+w$, the arrows of the
region at $i,i+1$ are the same for every $w$, namely $\Phi_i,Z_{i+2}$ and
$\Phi_i,\Phi_{i+1},Z_{i+3}$, and those at $i+w-1,i+w$, namely
$\Phi_{i+w-2},\Phi_{i+w-1},Z_{i+w-1}$ and $\Phi_{i+w-1},Z_{i+w}$, are the translates by
$w-3$ of those at $i+2,i+3$ for $w=3$; the expectations of the two pairs of
terms are therefore independent of $w$.
\end{proof}

\subsection{Capacity of a skewed code}
The proof of Proposition~\ref{prop:capacity} is also the proof
of~\eqref{eq:capm}.
\begin{proof}[Proof of Proposition~\ref{prop:capacity}]
The capacity is $F(\sigma)=\tr\sigma\log^2\sigma-(\tr\sigma\log\sigma)^2$, with
gradient $\phi(\sigma)$, $\phi(x)=(k-S)^2-2(k-S)$ at $k=-\log x$. To second
order $F$ changes by $\sum_a\phi(p_a)\delta^{(2)}_{aa}+\tfrac12\sum_{a\ne b}\phi[p_a,p_b]\,|\delta^{(1)}_{ab}|^2$,
with $\phi[\cdot,\cdot]$ the divided difference. On $A$ the state is
$(1+X)(\tfrac1d\otimes\chi_{A_2})(1+X)^\dagger$, with
$\delta^{(1)}_{(im),(jn)}=\tfrac1d\big[H^{mn}_{ij}(\mu_m+\mu_n)-\Xi^{mn}_{ij}(\mu_m-\mu_n)\big]$
for $X=H+\Xi$, and the level $m$ gains the weight
$e_m=\tfrac1d\sum_n\mu_n\|X^{mn}\|^2$; on the other side the first-order change
vanishes because the blocks have zero trace on $A_1$, and the level $n$ gains
$o_n=\tfrac{\mu_n}d\sum_m\|X^{mn}\|^2$; the terms fixed by the isometry are common
to both. The difference is
$\tfrac1d\sum_{m,n}\phi[\mu_m,\mu_n]\big\{\mu_n(\mu_m-\mu_n)\|X^{mn}\|^2
+\tfrac12\|H^{mn}(\mu_m+\mu_n)-\Xi^{mn}(\mu_m-\mu_n)\|^2\big\}$, and the sum of the
terms $(m,n)$ and $(n,m)$ in the braces is $4\mu_m\mu_n\|H^{mn}\|^2$. With
$\mu_m\mu_n\phi[\mu_m,\mu_n]=2\Lambda(\mu_m,\mu_n)\big[1-(\tfrac{k_m+k_n}2-S)\big]$
this is~\eqref{eq:dcap}. For~\eqref{eq:dcov} the same computation applies to
$\Cov(\hA,-\log\sigma)=\sum_\alpha(\bar a-a_\alpha)\tr\sigma_\alpha\log\sigma_\alpha$
over the sectors $\alpha$, with $(\bar a-a_\alpha)L$ in the place of
$\phi[\cdot,\cdot]$, and the distribution of $\hA$ is the same on the two sides.
The statements relative to the nearest exact code follow from the law of total
variance over the eigenspaces, whose weights are $w_E=w'_E(1-\mathfrak m)+\mathfrak m_E$
and inside which the spectrum of $(1+H_E)^2$ has variance $4\,\mathfrak m_E/w_E$
and mean modular energy $-2\,\mathfrak m_E/w_E$. The last statement is the
variance of a mixture of two blocks of weights $1-\ell$ and $\ell$.
\end{proof}

\subsection{Modular functionals and leakage on one side}\label{app:dynmdyn}
\begin{proof}[Proof of Proposition~\ref{prop:mdynforms}]
(a) The proof of Proposition~\ref{prop:capacity} uses only the gradient
$\phi$ of the functional, a function of the eigenvalue, and gives
$\tfrac2d\sum_{m,n}\mu_m\mu_n\,\phi[\mu_m,\mu_n]\,\|H^{mn}\|^2$ for the
difference; the terms with second derivatives of the functional contain the
trace of a block $H^{mm}$ on $A_1$ and vanish. For $F_g$ the gradient is
$\phi=g-g'-\langle g'\rangle_\chi\,x$ up to a constant, as a function of
$x=-\log\mu-S$, and
$\mu_m\mu_n\,\phi[\mu_m,\mu_n]=-\Lambda(\mu_m,\mu_n)\,\big(\phi(x_m)-\phi(x_n)\big)/(x_m-x_n)$,
with $-\phi'=\omega_g$. (c) For $g(x)=x$ the
functional is not of the kind above, and the same computation with
$\phi=-\log\mu$ gives $S(A)-\log d-S(rA)=-2\sum\mathfrak h_{mn}$; in the frame
of the nearest exact code this is~\eqref{eq:icskew}, since there
$H^{mn}=\tfrac12(1+\mu_n/\mu_m)X^{mn}$. A function $\bar\omega_g$ that is one on the
diagonal and vanishes off it is not continuous. Statement~(b) is proved below.
\end{proof}

\begin{proof}[Proof of Proposition~\ref{prop:mdynforms}(b)]
A block $H^{mm}$ of zero trace can be chosen freely, which gives the condition
at the levels. A reference state with $n_j$ levels of weight $p_j/n_j$ has the
values $x_j=\log(n_j/p_j)-S$ with the weights $p_j$, and $\sum_jp_jx_j=0$;
taking $n_j$ proportional to $p_je^{x_j}$ and large, these are dense in the
distributions of finite support and mean zero. Letting the weight of one point
tend to zero, non-negativity for all reference states is
$u'-u+\langle u\rangle_\nu\ge0$ on the line for $u=g'$ and every such
distribution $\nu$, that is $u'-u+m\ge0$ with $m$ the infimum of
$\langle u\rangle_\nu$, which must be finite. Then $h=e^{-x}(u-m)$ does not
decrease. If $h(x_0)>0$ then $u\ge m+h(x_0)e^x$ beyond $x_0$. Otherwise
$u\le m\le\langle u\rangle_\nu$ for every $\nu$, so $u=m$ everywhere and $g$
is affine, and $F_g=g(0)$ because the mean of $x$ vanishes. A polynomial does
not grow as $e^x$. For $g=e^{ax}$,
$\omega_g=a(a-1)e^{ax}+a\langle e^{ax}\rangle_\chi>0$.
\end{proof}
\begin{proof}[Proof of Proposition~\ref{prop:mdynleak}]
In this frame $\tr_{A_1}K$ is proportional to $\chi$, so the block of the
state of $\bar A$ between the support and its complement vanishes at first
order, and the state of $\bar A$ is its block on the support, of weight
$1-\ell'$ and analytic in the skew, plus the block $\tfrac1d\tr_AY'Y'^\dagger$
on the complement, up to eigenvalue shifts of fourth order. The state of $A$
stays in the support of the exact code and is analytic. The new eigenvalues
add $q_\beta(k_\beta-S')^2$ to the capacity of $\bar A$ and
$q_\beta k_\beta$ to its entropy, with $S'-S$ of order
$\epsilon^2\log(1/\epsilon^2)$; the rest is of the order stated, by
Proposition~\ref{prop:capacity}.
\end{proof}

\bibliographystyle{JHEP}
\bibliography{quiver-qecc}

\end{document}